\documentclass[11pt,letterpaper]{article}

\usepackage[T1]{fontenc}
\usepackage{lmodern}
\usepackage[margin=1in]{geometry}
\usepackage{amsmath,amssymb,amsthm,mathtools}
\usepackage{microtype,booktabs,enumitem,xcolor,tikz,needspace}
\usepackage{etoolbox,array,colortbl}
\usepackage[font=small,labelfont=bf,labelsep=period,margin=1.2em,skip=8pt,tableposition=bottom]{caption}
\usetikzlibrary{arrows.meta,positioning,fit,backgrounds,decorations.pathreplacing}

\definecolor{hlink}{RGB}{28,55,120}
\definecolor{hcite}{RGB}{23,95,70}
\definecolor{hurl}{RGB}{15,85,110}

\usepackage[
  colorlinks=true,
  linkcolor=hlink,
  citecolor=hcite,
  urlcolor=hurl,
  linktoc=page,
  bookmarksnumbered=true,
  pdftitle={Classical Verification of Quantum Computation without Structure},
  pdfauthor={Atul Mantri},
  pdfsubject={Quantum Random Oracle Model, Classical Verification, QMA}
]{hyperref}

\theoremstyle{plain}
\newtheorem{theorem}{Theorem}[section]
\newtheorem{lemma}[theorem]{Lemma}
\newtheorem{proposition}[theorem]{Proposition}
\newtheorem{corollary}[theorem]{Corollary}
\newtheorem{claim}[theorem]{Claim}

\theoremstyle{definition}
\newtheorem{definition}[theorem]{Definition}

\theoremstyle{remark}
\newtheorem{remark}[theorem]{Remark}

\newcounter{protocol}
\newcounter{qalg}
\newcommand{\protohead}[2]{%
  \par\addvspace{1.0\bigskipamount}%
  \Needspace{8\baselineskip}%
  {\parskip=0pt\relax
  \noindent\rule{\linewidth}{0.9pt}\par\nobreak\vspace{0.5pt}%
  \noindent\phantomsection\textbf{#1.}\enspace #2\par\nobreak\vspace{-1.5pt}%
  \noindent\rule{\linewidth}{0.4pt}\par\nobreak\vspace{3pt}}}
\newcommand{\protofoot}{%
  {\parskip=0pt\relax\par\nopagebreak[4]\kern-2pt\noindent\rule{\linewidth}{0.9pt}\par}\addvspace{1.0\bigskipamount}}
\newcommand{\protosetup}{%
  \interlinepenalty=5000\relax\setlength{\parskip}{0pt}%
  \setlist[enumerate,1]{label=\arabic*., leftmargin=1.9em, topsep=4pt, itemsep=4pt, parsep=0pt, beginpenalty=0, midpenalty=0, endpenalty=10000}%
  \setlist[itemize,1]{leftmargin=1.9em, topsep=4pt, itemsep=4pt, parsep=0pt, beginpenalty=0, midpenalty=0, endpenalty=10000}%
  \setlist[enumerate,2]{beginpenalty=0, midpenalty=0, endpenalty=10000}%
  \postdisplaypenalty=0\relax}
\newenvironment{protocol}[2]{%
  \refstepcounter{protocol}\protohead{Protocol~\theprotocol}{#1\label{#2}}%
  \begingroup\protosetup
}{\par\nopagebreak[4]\endgroup\protofoot}
\newenvironment{qalgorithm}[2]{%
  \refstepcounter{qalg}\protohead{Algorithm~\theqalg}{#1\label{#2}}%
  \begingroup\protosetup
}{\par\nopagebreak[4]\endgroup\protofoot}
\newenvironment{protosketch}[2]{%
  \protohead{#1}{#2}%
  \begingroup\protosetup
}{\par\nopagebreak[4]\endgroup\protofoot}
\newcommand{\protoinput}[2]{\par\noindent\textbf{#1.}\enspace #2\par\nobreak\vspace{2pt}}
\makeatletter
\newcommand{\protoparty}[1]{\par\penalty-200\vspace{6pt}\noindent\textbf{#1}\par\nobreak\vspace{2pt}\@afterindentfalse\@afterheading}
\makeatother

\newcommand{\Fq}{\mathbb{F}_q}
\newcommand{\Ftwo}{\mathbb{F}_2}
\newcommand{\C}{\mathbb{C}}
\newcommand{\R}{\mathbb{R}}
\newcommand{\Q}{\mathbb{Q}}
\newcommand{\N}{\mathbb{N}}
\newcommand{\E}{\mathbb{E}}
\newcommand{\Tr}{\operatorname{Tr}}
\newcommand{\rank}{\operatorname{rank}}
\newcommand{\im}{\operatorname{im}}
\newcommand{\diag}{\operatorname{diag}}
\newcommand{\negl}{\operatorname{negl}}
\newcommand{\poly}{\operatorname{poly}}
\newcommand{\ket}[1]{\lvert #1 \rangle}
\newcommand{\bra}[1]{\langle #1 \rvert}
\newcommand{\braket}[2]{\langle #1 \vert #2 \rangle}
\newcommand{\ketbra}[2]{\lvert #1 \rangle\!\langle #2 \rvert}
\newcommand{\proj}[1]{\ketbra{#1}{#1}}
\newcommand{\bits}{\{0,1\}}
\newcommand{\ind}{\mathbf{1}}

\newcommand{\BQP}{\mathsf{BQP}}
\newcommand{\SampBQP}{\mathsf{SampBQP}}
\newcommand{\NP}{\mathsf{NP}}
\newcommand{\MA}{\mathsf{MA}}
\newcommand{\IP}{\mathsf{IP}}
\newcommand{\PSPACE}{\mathsf{PSPACE}}
\newcommand{\QMA}{\mathsf{QMA}}
\newcommand{\QCMA}{\mathsf{QCMA}}
\newcommand{\QPT}{\textup{QPT}}
\newcommand{\PPT}{\textup{PPT}}
\newcommand{\NIZK}{\textup{NIZK}}
\newcommand{\QROM}{\textup{QROM}}
\newcommand{\Dec}{\mathsf{Dec}}
\newcommand{\QFT}{\mathsf{QFT}}
\newcommand{\FS}{\mathsf{FS}}
\newcommand{\salt}{\mathsf{salt}}
\newcommand{\Sim}{\mathcal{S}}
\newcommand{\Ext}{\mathcal{E}}

\newcommand{\cA}{\mathcal{A}}
\newcommand{\cB}{\mathcal{B}}
\newcommand{\cC}{\mathcal{C}}
\newcommand{\cD}{\mathcal{D}}
\newcommand{\cI}{\mathcal{I}}
\newcommand{\cL}{\mathcal{L}}
\newcommand{\cM}{\mathcal{M}}
\newcommand{\cO}{\mathcal{O}}
\newcommand{\cR}{\mathcal{R}}
\newcommand{\cV}{\mathcal{V}}
\newcommand{\cX}{\mathcal{X}}

\newcommand{\sM}{\Pi_{\mathrm{pass}}}
\newcommand{\sQ}{\Pi_{\mathrm{ext}}}
\newcommand{\sB}{B_{\mathrm{ext}}}
\newcommand{\sD}{\mathsf{D}}

\newcommand{\arx}[1]{\mbox{\href{https://arxiv.org/abs/#1}{arXiv:#1}}}

\allowdisplaybreaks[2]
\setlist{itemsep=3pt,topsep=4pt,parsep=0pt}

\makeatletter
\renewcommand*{\@pnumwidth}{2.2em}
\renewcommand*{\@tocrmarg}{3.0em}
\renewcommand*\l@subsection{\@dottedtocline{2}{1.5em}{2.6em}}
\makeatother

\newcommand{\proofstep}[1]{\par\addvspace{4pt plus 2pt}\noindent\textit{#1}\enspace\ignorespaces}

\newcommand{\why}[1]{&&\text{#1}}

\makeatletter
\AtBeginEnvironment{table}{\appto\@floatboxreset{\small}}
\makeatother

\makeatletter
\let\cvqc@Tref\T@ref
\def\T@ref#1{\cvqc@Tref{#1}\ifhmode\spacefactor\@m\fi}
\makeatother

\definecolor{rowshade}{RGB}{232,238,247}

\begin{document}
\hypersetup{pageanchor=false}

\title{Classical Verification of Quantum Computation without Structure}
\author{Atul Mantri\thanks{atulmantri@vt.edu}\\[10pt]
  {\normalsize Department of Computer Science, Virginia Tech, Blacksburg, VA 24061, USA}}
\date{}
\maketitle
\thispagestyle{empty}

\vspace{1.2em}
{\linespread{1.0}\selectfont\setlength{\parskip}{0pt}%
\begin{abstract}
We show that a public random oracle alone suffices for classical verification of quantum computation. An untrusted quantum prover sends one classical string that anyone can check. Prior single-prover classical-verifier protocols without quantum setup rely on structured assumptions such as learning with errors, or on homomorphic encryption and obfuscation.

In the quantum random oracle model, we give publicly verifiable one-message classical protocols for $\BQP$ and $\SampBQP$, sound against computationally unbounded quantum provers making up to $2^\lambda$ queries for security parameter $\lambda$. The verifier's test is deterministic. For $\SampBQP$, fresh public coins select a sample whose subnormalized state on acceptance, averaged over oracle and coins, is within inverse-polynomial trace distance of an ideal sample independent of any external quantum reference.

For $\QMA$, we give a publicly verifiable $\NIZK$ argument of quantum knowledge with classical proofs, using polynomially many witness copies. Given one copy of an efficient prover's state and black-box access to its unitaries, inverses, and controlled versions, an expected polynomial-time extractor outputs a witness, up to complex conjugation, accepted by an amplified verifier with probability at least the prover's minus negligible loss. A variant gives strict polynomial-time extraction on fixed statements.

Our prover runs a variant of the Yamakawa--Zhandry algorithm [FOCS~2022] on encoded copies of a Feynman--Kitaev history state. The codeword's oracle bits are distributed, up to small error, as outcomes of one fixed measurement estimating both $X$ and $Z$, so no state commitment is needed. We also show that in the $\QROM$, no classical qubit commitment in the syntax of Gunn et al.\ [STOC~2025] (with polynomial-query honest algorithms and vanishing correctness error) is binding against computationally unbounded polynomial-query committers.

\end{abstract}}

\newpage
\pagestyle{empty}
\setcounter{tocdepth}{2}
{\linespread{1.0}\selectfont\setlength{\parskip}{0pt}\tableofcontents}
\newpage
\pagestyle{plain}
\setcounter{page}{1}
\hypersetup{pageanchor=true}

\section{Introduction}\label{sec:intro}

Quantum computers are expected to solve problems beyond classical reach, including decision problems in $\BQP$ such as factoring~\cite{Sho97} and sampling problems in $\SampBQP$, which ask for an approximate sample from a quantum circuit's output distribution~\cite{Aar14}. A classical client cannot simulate general quantum circuits, so delegating quantum computation raises a foundational question posed by Gottesman in 2004~\cite{AV13,Mah}: whether a purely classical verifier can check the computation of an untrusted quantum prover. Early protocols either gave the verifier a small quantum device~\cite{ABEM17,BFK09,FK17,Bro18,MF13,HM15,MNS16,FHM18,MF16} or used multiple entangled provers~\cite{RUV13,McK16,GKW15,CGJV19,Gri17}. Mahadev~\cite{Mah} resolved Gottesman's question for a single prover under the quantum hardness of learning with errors (LWE)~\cite{Reg09}, though that four-message protocol is only privately verifiable, relying on a secret trapdoor. Later single-prover protocols reduced interaction~\cite{ACGH,CCY}, used homomorphic encryption~\cite{NZ23}, achieved succinctness~\cite{BKL,MNZ24}, or verified $\SampBQP$ interactively with private coins~\cite{CLLW,KKRb,KMSW}. Public verifiability, however, still required program obfuscation~\cite{BM22,GGHL} or protocol-specific structured oracles~\cite{BGMS}.

Beyond $\BQP$ and $\SampBQP$, one also wishes to verify $\QMA$, the quantum analog of $\NP$, where the prover holds a quantum witness state such as a low-energy state of a local Hamiltonian~\cite{KSV}. In cryptographic settings, one seeks a publicly verifiable non-interactive zero-knowledge ($\NIZK$) argument of quantum knowledge for $\QMA$. Such a protocol produces a single classical proof that anyone can check without any secret, reveals nothing about the witness, and lets an extractor recover a valid quantum witness from any efficient prover that convinces the verifier~\cite{CVZ20,VZ20,VZ,KKR}. Both known publicly verifiable $\NIZK$ constructions for $\QMA$ rely on post-quantum obfuscation. One uses an obfuscated program in a trusted common reference string to check classical proofs~\cite{BM22}, while the other produces quantum proofs using ideal obfuscation in the quantum pseudorandom oracle model (or post-quantum indistinguishability obfuscation under a heuristic) and a uniform random string~\cite{BJRT}.

To our knowledge, across all three tasks, every prior single-prover protocol with a classical verifier and no quantum setup or preprocessing relies on structured assumptions such as LWE or primitives such as homomorphic encryption and obfuscation. If an efficient quantum algorithm were to break those assumptions (much as Shor's algorithm broke factoring and discrete logarithms~\cite{Sho97}), soundness would fail.

In a different direction, Yamakawa and Zhandry~\cite{YZ} showed that unstructured randomness alone, modeled by a public random oracle, suffices for a publicly verifiable non-interactive proof of quantumness. Their search problem, however, is unrelated to any target computation and is hard only against classical algorithms, whereas a cheating prover in verification is quantum. Moreover, a natural route to commit-and-measure verification~\cite{Mah,GKNV}, where the prover commits classically to a quantum state and opens it in whichever basis ($X$ or $Z$) the verifier requests, uses a binding classical commitment to a qubit. As we prove in Theorem~\ref{thm:nocommitintro}, no such binding commitment (in the syntax of~\cite{GKNV}, with polynomial-query honest algorithms and vanishing correctness error) exists in the quantum random oracle model ($\QROM$) against computationally unbounded committers making polynomially many queries, even when checking openings uses a secret key.

\Needspace{6\baselineskip}This leaves open the following central question:
\begin{center}\vspace{3pt}
\parbox{0.92\linewidth}{\centering\itshape
Can an untrusted quantum prover certify arbitrary $\BQP$ and $\SampBQP$ computations, or give a $\NIZK$ argument of quantum knowledge for $\QMA$, in a single classical message that anyone can verify, using only a public random oracle?}\vspace{3pt}
\end{center}

In this work, we answer this question affirmatively in the $\QROM$ for all three tasks, without any computational assumptions (Section~\ref{sec:results}). Soundness holds against computationally unbounded provers making a bounded number of oracle queries.

Our protocols require no commitment to a quantum state. The honest prover prepares copies of a Feynman--Kitaev history state, encodes each qubit into a small block, and runs the Yamakawa--Zhandry algorithm~\cite{YZ} in superposition controlled on the encoded state, outputting a classical codeword whose oracle bits are distributed (up to small error) as outcomes of one fixed measurement of the encoded state. This single measurement already lets the verifier estimate both Pauli $X$ and $Z$ observables to test the history state~\cite{MF16,FHM18}.

The difficulty is that the verifier has no secret. A cheating prover can evaluate the verifier's test on any candidate proof, and accepting proofs exist even on no-instances, so soundness can come only from the number of queries needed to find one.

We measure a prover's progress by the sum-rank weight in the Fourier basis of the oracle at the oracle inputs of a proof (a sum of linear ranks over qubit blocks). Each query changes this weight by a bounded amount, while honest decoding succeeds only when this weight is small. We choose linear dependencies among the oracle inputs of each block so that, among states supported on the verifier's allowed outcomes, encoded states have the least sum-rank weight. A low-weight state that also passes the energy test for the Feynman--Kitaev Hamiltonian must therefore overlap a valid encoded witness at clock step~$0$, which does not exist on a no-instance. Although a cheating prover can raise this weight with many queries, both the verifier's test and every oracle query act diagonally in the oracle's computational basis, so the test commutes past later queries. We therefore commute a projector onto low-weight oracle states through the prover's queries and apply the verifier's test right after each query where a candidate's weight crosses the cutoff. List recovery of the error-correcting code bounds how many candidates cross this cutoff in any query.

\subsection{Our Results}\label{sec:results}

In the $\QROM$, all parties query a public random function $\cO \colon \bits^* \to \bits$. Unless stated otherwise, provers hold an oracle-independent initial state and may query $\cO$ in superposition, while the verifier makes classical queries and holds no secret. As in Section~\ref{sec:prelims}, instances $x$ have length at most $\lambda$ and specify oracle-free quantum circuits.

\paragraph{1. Publicly verifiable classical arguments for $\BQP$.}
Our first result gives single-message classical verification of $\BQP$ in the $\QROM$ without computational assumptions.

\begin{theorem}[Classical Verification of $\BQP$, informal; see Theorems~\ref{thm:bqp-formal} and~\ref{thm:bqp-exact}]\label{thm:cvqc}
In the $\QROM$, every promise problem in $\BQP$ admits a non-interactive, publicly verifiable classical argument with a uniform quantum polynomial-time ($\QPT$) honest prover and a deterministic polynomial-time classical verifier. It achieves completeness error $2^{-\Omega(\lambda^2)}$ and adaptive soundness error $2^{-\Omega(\lambda^2)}$ (even when the no-instance is chosen adaptively) against computationally unbounded quantum provers making at most $2^\lambda$ queries.
\end{theorem}

We give two constructions for Theorem~\ref{thm:cvqc}. The first uses a four-qubit trine encoding with an averaged energy test in Sections~\ref{sec:testing} and~\ref{sec:raw}. The second, in Section~\ref{sec:exact}, uses a $12$-qubit encoding with a local-term test that requires only $\Theta(\lambda^2 (T+1)^2)$ copies of the history state, where $T$ is the gate count of the amplified verification circuit compiled to real $\{X, Z\}$-diagonal gates. By Propositions~\ref{prop:classical} and~\ref{prop:classical-exact}, on every fixed instance, including yes-instances, no computationally unbounded classical prover making at most $2^\lambda$ queries is accepted with non-negligible probability. In particular, Corollary~\ref{cor:poq} gives a publicly verifiable proof of quantumness~\cite{YZ}. Given polynomially many independent copies of a $\QMA$ witness, both protocols also give publicly verifiable, non-zero-knowledge arguments for $\QMA$ by Corollary~\ref{cor:rawqma} and Theorem~\ref{thm:bqp-exact}.

Both the query bound and oracle-independent initial state in Theorem~\ref{thm:cvqc} are inherent, since Proposition~\ref{prop:exist} shows that accepting proofs exist for almost every oracle on every fixed no-instance. As in~\cite{YZ}, prepending a uniformly random $\lambda$-bit verifier salt to all oracle inputs gives a two-message protocol that, by Corollary~\ref{cor:salt} and~\cite[Theorem~7.5]{Liu}, has negligible soundness error on every fixed no-instance against polynomial-size oracle-dependent quantum advice and polynomially many online queries.

\paragraph{2. Publicly verifiable classical arguments for $\SampBQP$.}
In a sampling problem ($\SampBQP$)~\cite{Aar14,CLLW}, the verifier seeks a sample within total variation distance $\varepsilon$ of a circuit's output distribution $\cD_C$. Prior single-prover protocols~\cite{CLLW,KKRb,KMSW} are interactive and use private coins (Table~\ref{tab:prior}).

\begin{theorem}[Classical Verification of $\SampBQP$, informal; see Theorems~\ref{thm:sampling} and~\ref{thm:samp-exact}]\label{thm:samplingintro}
In the $\QROM$, for every polynomial-size quantum circuit $C$ with output distribution $\cD_C$ and every inverse-polynomial accuracy $\varepsilon$, there is a one-message classical argument for sampling (Definition~\ref{def:sampling}) with deterministic public verification, output selection using fresh public coins, and completeness error $2^{-\Omega(\lambda^2)}$. For every computationally unbounded quantum prover making at most $2^\lambda$ queries and entangled with an external quantum reference system $\cR$, the subnormalized joint state $\omega_{Y\cR}$ of the verifier's output register $Y$ and the reference $\cR$ on acceptance, averaged over $\cO$ and the fresh public coins, satisfies
\[
  \tfrac{1}{2} \bigl\| \omega_{Y\cR} - \cD_C \otimes \omega_{\cR} \bigr\|_1 \;\le\; \varepsilon\, p + 2^{-\Omega(\lambda^2)},
\]
where $p = \Tr \omega_{Y\cR}$ is the acceptance probability and $\omega_{\cR} = \Tr_Y \omega_{Y\cR}$.
\end{theorem}

Compared with~\cite{CLLW}, Theorem~\ref{thm:samplingintro} allows an entangled reference $\cR$ and scales the sampling error proportionally to $p$, on average over $\cO$ and the fresh public coins (Remark~\ref{rem:samp-scope}). By Corollary~\ref{cor:samp-many} and Remark~\ref{rem:samp-pauli}, one accepted proof certifies the expectations of up to $2^\lambda$ fixed bounded functions of the output simultaneously, as well as of all local Pauli observables using classical shadows. With our $12$-qubit encoding, the protocol of Theorem~\ref{thm:samp-exact} uses $O(\lambda^2 (T+1)^2 \varepsilon^{-2})$ copies of the history state for a compiled $T$-gate circuit (Table~\ref{tab:encodings}). Fresh public coins are essential, since deterministic selection lets a prover abort on unfavorable outputs. Theorem~\ref{thm:coins} shows that $\Theta(\log(\lambda/\varepsilon))$ fresh public coins are both necessary and sufficient for accuracy $\varepsilon$ and additive error $2^{-\Omega(\lambda^2)}$, regardless of the circuit size $|C|$.

\paragraph{3. Publicly verifiable $\NIZK$ arguments of quantum knowledge for $\QMA$.}
As shown in Sections~\ref{sec:leak} and~\ref{sec:bqp-exact}, the protocols of Theorem~\ref{thm:cvqc} are not zero knowledge for $\QMA$, since anyone can read the proof's oracle bits. The prover therefore hides these bits with a random mask (a one-time pad), commits to the mask, and attaches a classical MPC-in-the-head proof~\cite{IKOS07,ZKBoo}, compiled using Fiat--Shamir~\cite{FS86}, that the unmasked bits pass the verifier's test. Since Fiat--Shamir is applied only to this classical proof, the impossibility results of~\cite{ST} for quantum protocols do not apply.

\begin{theorem}[$\NIZK$ Argument of Quantum Knowledge for $\QMA$, informal; see Theorem~\ref{thm:main}]\label{thm:zkintro}\label{thm:extractintro}
In the $\QROM$, every promise problem in $\QMA$ admits a non-interactive, publicly verifiable classical argument satisfying:
\begin{enumerate}
  \item \emph{Completeness.} Given polynomially many independent copies of a witness accepted by the $\QMA$ verifier $V_x$ with probability at least $2/3$, the honest $\QPT$ prover outputs an accepting classical proof with probability $1 - \negl(\lambda)$.
  \item \emph{Adaptive soundness.} Any computationally unbounded quantum prover making polynomially many queries outputs a no-instance together with an accepting proof only with negligible probability.
  \item \emph{Adaptive multi-theorem zero knowledge.} In the programmable $\QROM$ (Definition~\ref{def:nizk}), a classical probabilistic polynomial-time ($\PPT$) simulator answers polynomially many sequential, adaptively chosen proof requests with negligible distinguishing advantage whenever each request is accompanied by polynomially many independent copies of a valid witness, even against polynomial-query quantum distinguishers entangled with the witnesses (and, for arbitrary witness registers, with advantage bounded by the sum of the honest prover's failure probabilities across the requests, plus $\negl(\lambda)$).
  \item \emph{Quantum knowledge extraction from one copy.} If a polynomial-size quantum prover $P^*$ is accepted on an instance $x$ with probability $p$, an expected polynomial-time quantum extractor with black-box access to $P^*$ and one copy of its initial state outputs a state (up to complex conjugation when $V_x$ uses complex gates) that the Marriott--Watrous amplified verifier $R_x$~\cite{MW} accepts with probability at least $p - \negl(\lambda)$.
\end{enumerate}
\end{theorem}

In Definition~\ref{def:ext}, black-box access lets the extractor run $P^*$'s unitaries, their inverses, and controlled versions. The extractor does not need to know or estimate $p$. When $V_x$ uses complex gates, the extractor also outputs a bit indicating complex conjugation (Section~\ref{sec:real-circuits}). By Corollary~\ref{cor:slack}, $V_x$ accepts the extracted state with probability at least $\frac{13}{24}p - \negl(\lambda)$, and tuning public parameters raises $13/24$ to $2/3 - \Delta$ for any inverse-polynomial $\Delta > 0$. By Theorem~\ref{thm:simext}, the protocol is simulation extractable, giving \emph{signatures of quantum knowledge}~\cite{CL}. For a hard $\QMA$ relation, Proposition~\ref{prop:sign} gives bounded-use digital signatures with quantum signing keys and classical verification keys and signatures satisfying strong existential unforgeability under chosen-message attack (sEUF-CMA), Corollary~\ref{cor:ring} gives anonymous ring signatures, and Corollary~\ref{cor:isolated} prepares any unique (spectrally isolated) witness from a succeeding prover in oracle-free $\QPT$. Separately, Proposition~\ref{prop:copies} rules out $O(\log\lambda)$ witness copies for negligible completeness error on every valid witness unless $\QMA = \BQP$.

By Corollary~\ref{cor:extract-regimes}, truncating the extractor of Theorem~\ref{thm:zkintro}(4) gives a strict polynomial-time extractor with inverse-polynomial knowledge error $\delta$ and runtime scaling in $1/\delta$. On fixed statements, Section~\ref{sec:strict} reduces this knowledge error to $\negl(\lambda)$ using one extra oracle bit for each history-state copy (evaluated on its codeword symbols), and Corollary~\ref{cor:boost} quadratically reduces calls to the base extraction subroutine.

\begin{theorem}[Strict Polynomial-Time Extraction, informal; see Theorem~\ref{thm:strict}]\label{thm:strictintro}
In the $\QROM$, extending the trine-based $\QMA$ argument of Theorem~\ref{thm:zkintro} with one extra oracle bit for each history-state copy, evaluated on all codeword symbols of that copy, preserves items~(1)--(3). Moreover, on every fixed statement $x$ and for any polynomial-size prover accepted with probability $p$, an extractor running in strict polynomial time outputs a witness state (up to complex conjugation when $V_x$ uses complex gates) accepted by $R_x$ with probability at least $p - \negl(\lambda)$.
\end{theorem}

\paragraph{4. Impossibility of classical commitments to a qubit.}
Finally, we show that classical commitments to a qubit in the syntax of~\cite{GKNV} (with polynomial-query honest algorithms and vanishing correctness error) cannot be binding in the $\QROM$ against computationally unbounded polynomial-query committers.

\begin{theorem}[Impossibility of Binding Classical Commitments to a Qubit in the $\QROM$, informal; see Theorem~\ref{thm:no-commit} and Corollary~\ref{cor:public-decoding}]\label{thm:nocommitintro}
In the $\QROM$, no classical commitment to a qubit in the syntax of~\cite{GKNV} with polynomial-query honest algorithms and vanishing correctness error is binding (in the sense of~\cite{GKNV}, meaning a committer cannot open the same commitment to two orthogonal states) against computationally unbounded committers making polynomially many queries. In the plain model, the same holds for polynomial-time honest algorithms against efficient quantum committers whenever $Z$-basis openings can be decoded in polynomial time without a secret key.
\end{theorem}

Committing to $\ket{b}$ ($b \in \bits$) and opening in the $Z$ basis acts as public-key encryption with classical keys, whose encrypted bit $b$ a computationally unbounded polynomial-query attacker can predict~\cite{CKT,Coj}. Running the $Z$-basis opener and this predictor coherently on a commitment to $\ket{+}$, applying a phase kickback $(-1)^b$, and uncomputing maps it close to a commitment to $\ket{-}$ with the same commitment string, which breaks $X$-basis binding. In the plain model, the same attack applies whenever $Z$-basis openings are efficiently publicly decodable. By Corollary~\ref{cor:public-decoding} and Remark~\ref{rem:secret-decoding}, this answers an open question of~\cite{GKNV} and shows that binding schemes with vanishing correctness error need a secret key to decode $Z$-basis openings.

\subsection{Related Work}\label{sec:related}

\begin{table}[tp]
\centering
\begin{tabular}{>{\raggedright\arraybackslash}p{5.55em}
                >{\raggedright\arraybackslash}p{11.65em}
                >{\raggedright\arraybackslash}p{6.05em}
                >{\raggedright\arraybackslash}p{4.9em}
                >{\raggedright\arraybackslash}p{\dimexpr\linewidth-28.15em-10\tabcolsep\relax}}
\toprule
Work & Task and properties & Messages & Verification & Assumptions and model \\
\midrule
\cite{Mah}  & $\BQP$ & 4 & private & LWE \\
\addlinespace[2pt]
\cite{ACGH} & $\BQP$ & preprocessing, then 1 & private & LWE, $\QROM$ \\
            & $\QMA$, zero knowledge & preprocessing, then 1 & private & LWE, $\QROM$, circuit-private FHE \\
\addlinespace[2pt]
\cite{CCY}  & $\BQP$ & 2 & private & LWE, $\QROM$ \\
\addlinespace[2pt]
\cite{BM22} & $\QMA$, $\NIZK$ & CRS, then 1 & public & LWE, iO, $\QROM$ (obfuscated program in CRS) \\
\addlinespace[2pt]
\cite{BKL}  & $\BQP$, $\QMA$, succinct & 12 & private & LWE, iO \\
            & & 2 & private & LWE, iO, FHE, $\QROM$ \\
\addlinespace[2pt]
\cite{BGMS} & $\BQP$, blind & 2 & public & LWE, protocol-specific structured classical oracle \\
\addlinespace[2pt]
\cite{KKR}  & $\QMA$ (1 witness copy), knowledge extraction & $\poly(\lambda)$ & private & LWE \\
\addlinespace[2pt]
\cite{GGHL} & $\BQP$ & 2 & private & quantum iO \\
            & & 2 & public & quantum iO, one-way functions \\
\addlinespace[2pt]
\cite{BJRT} & $\QMA$, $\NIZK$, knowledge extraction & URS, then 1 (quantum) & public & LWE, ideal obfuscation (QPrO) / heuristic use of iO \\
\addlinespace[2pt]
\cite{CH}   & $\QMA$, succinct & interactive (quantum) & public & $\QROM$ \\
\addlinespace[2pt]
\cite{CLLW} & $\SampBQP$ (inverse-polynomial statistical error) & 4 & private & LWE \\
\addlinespace[2pt]
\cite{KKRb} & $\SampBQP$ (negligible computational error) & interactive & private & LWE \\
\addlinespace[2pt]
\cite{KMSW} & $\SampBQP$ (inverse-polynomial statistical error) & interactive & private & nonlocal game compilation using OSP or TCF \\
\midrule
\rowcolor{rowshade}Theorem~\ref{thm:cvqc} & $\BQP$ & 1 & public & $\QROM$ ($\le 2^\lambda$ adversarial queries) \\
\rowcolor{rowshade}Theorem~\ref{thm:samplingintro} & $\SampBQP$ (inverse-polynomial statistical error) & 1 & public & $\QROM$ ($\le 2^\lambda$ adversarial queries) \\
\rowcolor{rowshade}Theorem~\ref{thm:zkintro} & $\QMA$ ($\poly(\lambda)$ witness copies), $\NIZK$, knowledge extraction & 1 & public & $\QROM$ ($\poly(\lambda)$ queries; programmable for zero knowledge; $\le 2^{\lambda/8}$ for soundness, Remark~\ref{cor:exp}) \\
\bottomrule
\addlinespace[4pt]
\multicolumn{5}{@{}p{\linewidth}@{}}{The verifier and all messages are classical in every row except in~\cite{BJRT} (quantum proof) and~\cite{CH} (quantum messages). Verification is private if checking a transcript requires a verifier secret. In Theorem~\ref{thm:samplingintro}, verification is deterministic and public, followed by public-coin output selection. CRS and URS denote common and uniform random strings; iO, FHE, OSP, and TCF denote indistinguishability obfuscation, fully homomorphic encryption, oblivious state preparation, and trapdoor claw-free functions.}
\end{tabular}
\caption{Selected protocols for verifying quantum computations, with our protocols shaded.}\label{tab:prior}
\end{table}

\paragraph{Classical verification from cryptographic assumptions or quantum setup.}
Table~\ref{tab:prior} summarizes selected prior single-prover verification protocols. Mahadev~\cite{Mah} builds on post hoc verification~\cite{MF16} using LWE trapdoor claw-free functions. Related assumptions give proofs of quantumness~\cite{BCMVV21} and remote state preparation~\cite{GV19,CCKW19,BCC20}, while~\cite{BM26} gives succinct $\QMA$ arguments from collapsing hash functions for a quantum verifier. With quantum setup or preprocessing, information-theoretic non-interactive verification is achieved using a trusted center that distributes BB84 states~\cite{Mor20}, and classically verifiable $\NIZK$ arguments for $\QMA$ exist in the $\QROM$~\cite{MY22}. In contrast, we need neither quantum setup nor preprocessing (see~\cite{GKK19} for a survey of quantum-channel verification and~\cite{BFKW13,DNM24,KW17,TM18,LMKO21} for experimental and resource studies).

\paragraph{Verification of $\SampBQP$.}
Chung, Lee, Lin, and Wu~\cite{CLLW} verify sampling~\cite{Aar14} in four messages with inverse-polynomial error under LWE. Later interactive protocols achieve negligible computational error with private coins under LWE~\cite{KKRb}, or compile nonlocal games into single-prover protocols using oblivious state preparation or trapdoor claw-free functions~\cite{KMSW}. Over a quantum channel, single-qubit measurements suffice~\cite{HM15,HKSE17,IPW26}, whereas testing general (for example, flat) output distributions from samples alone requires exponentially many samples~\cite{HKEG19} (see also~\cite{CGGHHM,VRS}).

\paragraph{Codes, measurements, and $\QROM$ protocols.}
To build our code, we combine interleaved linearized Reed--Solomon codes in the sum-rank metric~\cite{LL88,Mar17,BP25} and Metzner--Kapturowski support recovery~\cite{MK90,JHB23} with folded Reed--Solomon list recovery~\cite{GR}. Recent works also extend decoded quantum interferometry~\cite{DQI} beyond the Hamming metric~\cite{KKRR26} and beyond single-coordinate constraints~\cite{RS26}. In the $\QROM$, recent protocols certify entropy or randomness~\cite{KRT,CK,JMR}, and Chiesa and Hu~\cite{CH} give interactive $\QMA$ arguments with quantum messages, whereas we construct non-interactive protocols with classical messages. In a related direction, Mantri~\cite{Man} gives a classical-oracle interactive proof with a classical verifier and efficient quantum prover for a language outside the polynomial hierarchy. Symmetric three-outcome measurements~\cite{PW91} and informationally complete POVM estimators~\cite{ASS21} are standard in tomography.

\paragraph{Zero knowledge and arguments of quantum knowledge for $\QMA$.}
Zero-knowledge arguments and arguments of quantum knowledge for $\QMA$ were studied interactively in~\cite{VZ20,VZ,KKR} and non-interactively (with preprocessing or quantum proofs) in~\cite{CVZ20,BJRT}. Vidick and Zhang~\cite{VZ} extract with high probability in expected time polynomial in $1/(p - \kappa)$, where $p$ is the prover's acceptance probability and $\kappa$ is the knowledge error, while Kalai, Khurana, and Raizes~\cite{KKR} obtain strict polynomial-time interactive extraction with extraction probability proportional to $p$. In our extractor, we repeat failed attempts using alternating reflections~\cite{MW,Wat09}. For $\QMA$ soundness, we apply the measure-and-reprogram theorem of~\cite{DFM20} (see~\cite{Wat09,CMSZ} for quantum rewinding and~\cite{Unr17,DFMS19,LZ19,DFMS22a,DFMS22b} for Fiat--Shamir and $\NIZK$ arguments in the $\QROM$).

\paragraph{Impossibility results.}
Assuming the existence of a problem separating $\QMA$ from $\QCMA$, Barhoush, Morimae, Nishimaki, and Yamakawa~\cite{BMNY} rule out quantum black-box reductions to falsifiable assumptions for non-interactive classical verification of $\QMA$ after instance-independent setup. Tomer and Zhandry~\cite{TZ} give a related barrier for proofs of quantumness. In the $\QROM$, polynomial-query attacks by unbounded adversaries rule out public-key encryption with classical keys~\cite{CKT,Coj} and constant-round oblivious state preparation (and hence constant-round blind delegation) with negligible correctness error~\cite{KNVY,BK}.

\subsection{Discussion and Open Problems}\label{sec:discussion}

We highlight two open problems: avoiding all computational assumptions and removing the random oracle.

\paragraph{Classical verification without any assumptions.}
Whether a classical polynomial-time verifier can unconditionally check $\BQP$ computations performed by a $\QPT$ prover in the plain model remains open~\cite{AV13,Mah}. The interactive proof from $\BQP \subseteq \PSPACE = \IP$~\cite{LFKN92,Sha92} uses a prover not known to run in $\QPT$, while a non-interactive proof would place $\BQP$ in $\MA$ (or $\NP$ for a deterministic verifier). Even against $\QPT$ provers, it is open whether post-quantum one-way functions suffice without structured assumptions. As Remark~\ref{rem:public-seeds} shows, replacing the random oracle by short public seeds already preserves average-case completeness while breaking soundness completely.

\paragraph{Removing the random oracle.}
Replacing $\cO$ by a concrete polynomial-size classical circuit separates our two uses of the oracle. The honest prover can still evaluate such a circuit in superposition, yet a cheating prover can exploit its description arbitrarily, breaking the one-entry-at-a-time Fourier-database sparsity bound of Section~\ref{sec:boundary}. Even if honest codeword sampling survived instantiation, soundness would require a new mechanism.

In addition, our Fourier-weight restriction is independent of the circuit being verified, which enters only through the classical acceptance predicate. It remains open whether an analogous restriction can be derived from the computation itself, enforcing consistency with a single computation history while still letting an honest prover generate proofs efficiently.

Black-box barriers also constrain plain-model instantiations. Barhoush et al.~\cite{BMNY} give a conditional separation for non-interactive $\QMA$ verification, while Tomer and Zhandry~\cite{TZ} (Theorem~7.4) rule out black-box reductions from three-message inefficiently verifiable proofs of quantumness to falsifiable assumptions against non-uniform quantum adversaries. Whether interaction and explicit use of the circuit description can overcome these barriers for $\BQP$ without structured assumptions remains open.

\subsection{Organization}\label{sec:organization}

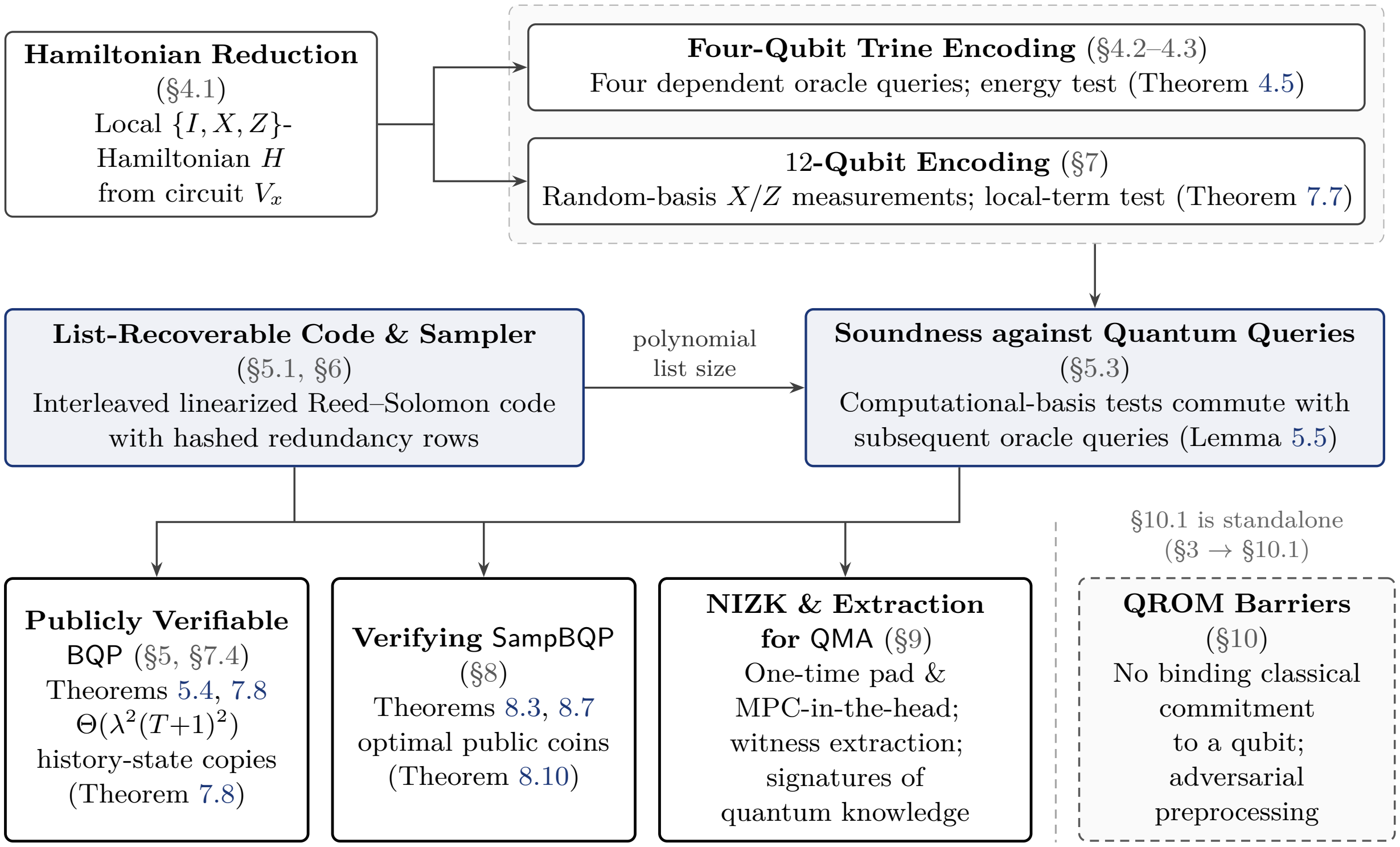
\begin{figure}[!htb]
\centering
\begin{tikzpicture}[
    every node/.style={font=\footnotesize},
    stage/.style={draw=black!75, line width=0.65pt, rounded corners=2.5pt, fill=white,
      align=center, inner xsep=4.5pt, inner ysep=4pt},
    pillar/.style={stage, draw=hlink, fill=hlink!7, line width=0.8pt},
    app/.style={stage, draw=black, line width=0.9pt},
    extbox/.style={stage, draw=black!65, fill=black!2, densely dashed, line width=0.65pt},
    arr/.style={-{Stealth[length=5pt]}, black!75, line width=0.65pt},
    wire/.style={black!75, line width=0.65pt},
    lab/.style={font=\scriptsize, text=black!80, inner sep=1.5pt, align=center}
  ]
  \node[stage, text width=9.4cm] (trine) at (10.95, 0)
    {\textbf{Four-Qubit Trine Encoding} ({\color{black!65}\S\ref*{sec:encoding}--\ref*{sec:threebit}})\\
     Four dependent oracle queries; energy test (Theorem~\ref{thm:energy-test})};

  \node[stage, text width=9.4cm, below=0.30cm of trine] (exact)
    {\textbf{$12$-Qubit Encoding} ({\color{black!65}\S\ref*{sec:exact}})\\
     Random-basis $X/Z$ measurements; local-term test (Theorem~\ref{thm:violation})};

  \begin{scope}[on background layer]
    \node[draw=black!30, fill=black!2, densely dashed, rounded corners=3pt,
          inner xsep=6pt, inner ysep=6pt, fit=(trine)(exact)] (encbox) {};
  \end{scope}

  \coordinate (hamX) at (2.175, 0);
  \path (trine.west) -- (exact.west) coordinate[midway] (encmid);
  \node[stage, text width=4.0cm] (ham) at (hamX |- encmid)
    {\textbf{Hamiltonian Reduction}\\ ({\color{black!65}\S\ref*{sec:history}})\\
     Local $\{I, X, Z\}$-Hamiltonian $H$\\ from circuit $V_x$};

  \node[pillar, text width=6.4cm, minimum height=1.82cm] (code) at (3.375, -3.72)
    {\textbf{List-Recoverable Code \& Sampler}\\ ({\color{black!65}\S\ref*{sec:interface}, \S\ref*{sec:codesampler}})\\
     Interleaved linearized Reed--Solomon code\\ with hashed redundancy rows};

  \node[pillar, text width=6.4cm, minimum height=1.82cm] (cross) at (12.675, -3.72)
    {\textbf{Soundness against Quantum Queries}\\ ({\color{black!65}\S\ref*{sec:boundary}})\\
     Computational-basis tests commute with\\ subsequent oracle queries (Lemma~\ref{lem:raw})};

  \node[app, text width=3.20cm, minimum height=3.05cm, anchor=north] (bqp) at (1.775, -5.92)
    {\textbf{Publicly Verifiable}\\ \textbf{$\BQP$} ({\color{black!65}\S\ref*{sec:raw}, \S\ref*{sec:bqp-exact}})\\
     Theorems~\ref{thm:bqp-formal}, \ref{thm:bqp-exact}\\ $\Theta(\lambda^2(T{+}1)^2)$\\ history-state copies\\ (Theorem~\ref{thm:bqp-exact})};

  \node[app, text width=3.20cm, minimum height=3.05cm, anchor=north] (samp) at (5.575, -5.92)
    {\textbf{Verifying $\SampBQP$}\\ ({\color{black!65}\S\ref*{sec:sampling}})\\
     Theorems~\ref{thm:sampling}, \ref{thm:samp-exact}\\ optimal public coins\\ (Theorem~\ref{thm:coins})};

  \node[app, text width=4.00cm, minimum height=3.05cm, anchor=north] (qma) at (9.775, -5.92)
    {\textbf{$\NIZK$ \& Extraction}\\ \textbf{for $\QMA$} ({\color{black!65}\S\ref*{sec:qma}})\\
     One-time pad \&\\ MPC-in-the-head;\\ witness extraction;\\ signatures of\\ quantum knowledge};

  \node[extbox, text width=3.35cm, minimum height=3.05cm, anchor=north] (ext) at (14.325, -5.92)
    {\textbf{$\QROM$ Barriers}\\ ({\color{black!65}\S\ref*{sec:extensions}})\\
     No binding classical\\ commitment to a qubit;\\ adversarial \mbox{preprocessing}};

  \draw[black!35, densely dashed, line width=0.6pt] (12.22, -5.28) -- (12.22, -9.00);
  \node[lab, text=black!60, anchor=south] at ([yshift=0.10cm]ext.north)
    {\S\ref*{sec:commitments} is standalone\\ (\S\ref*{sec:prelims} $\to$ \S\ref*{sec:commitments})};

  \draw[arr] (ham.east) -- ++(0.65, 0) coordinate (hsplit) |- (trine.west);
  \draw[arr] (hsplit) |- (exact.west);

  \draw[arr] (encbox.south -| cross.north) -- (cross.north);
  \draw[arr] (code.east) -- node[lab, above=2pt] {polynomial\\ list size} (cross.west);

  \coordinate (crossDrop) at ([xshift=-1.575cm]cross.south);
  \coordinate (busY) at (0, -5.28);
  \draw[arr] (crossDrop) |- (bqp.north |- busY) -- (bqp.north);
  \draw[wire] (code.south) -- (code.south |- busY);
  \draw[arr] (samp.north |- busY) -- (samp.north);
  \draw[arr] (qma.north |- busY) -- (qma.north);
\end{tikzpicture}
\vspace{-4pt}
\caption{Organization of our results and techniques. Encoding the history Hamiltonian (top) gives a classical test against low-weight states, either by averaging estimated energy across copies (the energy test) or by checking local Hamiltonian terms for violations (the local-term test). Combined with our code, sampler, and query analysis (middle), this produces protocols for $\BQP$, $\SampBQP$, and $\QMA$ (bottom left), alongside $\QROM$ barriers (bottom right).}\label{fig:roadmap}
\vspace{-6pt}
\end{figure}

We begin with a self-contained technical overview in Section~\ref{sec:overview} and set up our conventions and security definitions in Section~\ref{sec:prelims}. Figure~\ref{fig:roadmap} outlines the rest of the paper, with supporting proofs collected in the appendices.
\begin{itemize}
  \item For $\BQP$ alone (Theorem~\ref{thm:cvqc}), one may treat the codeword sampler (Theorem~\ref{thm:code-sampler}, Section~\ref{sec:codesampler}) as a black box and read through Section~\ref{sec:raw}.
  \item From there, the paper branches into the $12$-qubit encoding (Section~\ref{sec:exact}), $\SampBQP$ (Section~\ref{sec:sampling}), and $\QMA$ (Section~\ref{sec:qma}). The trine-based $\SampBQP$ and $\QMA$ protocols do not depend on Section~\ref{sec:exact}. Section~\ref{sec:commitments} (impossibility of classical qubit commitments) is self-contained and can be read after Section~\ref{sec:prelims}.
\end{itemize}

\subsection{Acknowledgments, AI Disclosure, and Revision Notes}\label{sec:ack}

\paragraph{Acknowledgments.}
The author thanks Keshav Bhateja for discussions on verification of quantum computation, Ezekiel Cochran for discussions on the Yamakawa--Zhandry framework and certified randomness, and Mehdi Esmaili for discussions on random oracles, reprogramming, and related techniques. This project was supported by credits from Anthropic's AI for Science program, access through Google's Antigravity for Science program, and the author's faculty startup grant from Virginia Tech.

\paragraph{AI disclosure.}
The constructions and proofs in this paper were developed by the author in interaction with AI systems: GPT Astra 6 and GPT Astra 6.2 for the main result, and GPT Astra 6.3 and Opus 5.5 for subsequent improvements. The work began during a separate project of the author on barriers to classical verification of quantum computation via coSimon (Permutation vs.\ Simon), together with the author's investigation of remote state preparation, certified randomness, and proofs of quantumness in the framework of Yamakawa and Zhandry~\cite{YZ} and what would be needed to certify a single qubit within that framework; in that discussion, an AI system proposed an $18$-qubit encoding. Further interaction reduced it to the $4$-qubit and $14$-qubit encodings of version~1 (the latter simplified to $12$ qubits in version~2). The author directed the AI systems to prove adaptive soundness, and further discussions led to the applications, including the $\NIZK$ arguments and the impossibility of classical commitments to qubits. The manuscript was drafted, reviewed, and edited by the author together with Gemini 4 Neon and Opus 5.5, and AI systems were also used to check the proofs independently. The author supervised the project, reviewed the arguments, and takes full responsibility for the manuscript. Comments are welcome, and we hope to further improve the exposition in future versions.

\paragraph{Changes from version~1.}
Relative to version~1, this revision replaces the $14$-qubit encoding with a simpler $12$-qubit encoding (Section~\ref{sec:exact}) that requires the same $\Theta(\lambda^2(T+1)^2)$ copies of the history state while using fewer codeword symbols in each block and simplifying the spectral-gap proof. We also streamline the exposition, figures, and appendices, cite standard results rather than reproving them, and correct minor technical inaccuracies in the sampling, zero-knowledge, extraction, and commitment sections. Finally, we add three brief supplementary results developed with AI assistance and verified by the author: a lower bound on the number of witness copies needed for small completeness error on every valid witness (Proposition~\ref{prop:copies}), a quadratic reduction in the number of subroutine calls needed for strict polynomial-time extraction (Corollary~\ref{cor:boost}), and a remark showing that replacing the random oracle with short public seeds preserves average-case completeness (though not soundness; Remark~\ref{rem:public-seeds}).
\par

\section{Technical Overview}\label{sec:overview}\label{sec:approach}

Sections~\ref{sec:ov-glance}--\ref{sec:ov-soundness} outline our core $\BQP$ protocol under four temporary simplifications (removed later): real-valued gates, a fixed no-instance, an idealized linear code where each bit queries its own symbol, and suppressed rounding and exponentially small errors. We then turn to the $12$-qubit encoding (Section~\ref{sec:ov-exact}), $\SampBQP$ (Section~\ref{sec:ov-sampling}), and $\QMA$ (Section~\ref{sec:ov-zk}).

\subsection{Verification from Quantum Codeword Sampling}\label{sec:ov-glance}

Given an instance $x$ specifying a real-valued verification circuit $V_x$, we first amplify $V_x$ by parallel repetition to obtain a $T$-gate circuit $C_x$. Using the Feynman--Kitaev reduction~\cite{KSV,BL08}, we construct an $m$-qubit local Hamiltonian
\[
  H = \sum_\ell h_\ell P_\ell, \qquad P_\ell \in \{I, X, Z\}^{\otimes m},
\]
with real coefficients $h_\ell$, where each $P_\ell$ acts nontrivially on at most six qubits (Lemma~\ref{lem:ham}). For inverse-polynomial thresholds $a < b$ with $b - a = 1/\poly(T)$, the honest history state has energy at most $a$ on a yes-instance, whereas $H \succeq b\,I$ on a no-instance.

Over a quantum channel, a verifier checks $H$ by measuring $N$ history-state copies in the $X$ and $Z$ bases~\cite{FHM18,MF16}. With a classical verifier and only a public oracle $\cO$, hashing a prover message to choose bases fails immediately: a cheating prover evaluates the hash in advance, learns every basis, and fabricates consistent outcomes.

Commit-and-measure verification using binding classical commitments to a qubit~\cite{GKNV} is also unavailable in the $\QROM$, since Theorem~\ref{thm:nocommitintro} rules out such commitments against computationally unbounded polynomial-query committers (Section~\ref{sec:commitments}).

\begin{figure}[t]
\centering
\begin{tikzpicture}[
    every node/.style={font=\small},
    box/.style={draw=black!70, line width=0.6pt, rounded corners=2pt, fill=white,
      align=flush center, inner sep=3pt, minimum height=1.62cm},
    arr/.style={-{Stealth[length=5pt]}, black!70, line width=0.6pt},
    qarr/.style={{Stealth[length=5pt]}-{Stealth[length=5pt]}, hlink, line width=0.6pt},
    lab/.style={font=\footnotesize, inner sep=2pt},
    party/.style={font=\small\bfseries, anchor=west, inner sep=0pt},
  ]
  \node[party] at (0,0) {Prover (quantum)};
  \node[box, text width=1.45cm] (circ) at (0.82,-1.15) {circuit $V_x$};
  \node[box, text width=5.05cm] (ham) at (4.82,-1.15)
    {local Hamiltonian $H$\\[1pt] {\footnotesize products of $X$ and $Z$\\ with real coefficients}};
  \node[box, text width=4.35cm] (state) at (10.28,-1.15)
    {$N$ copies of the history state,\\ each qubit encoded into\\ four qubits};
  \node[box, text width=2.15cm] (samp) at (14.28,-1.15) {quantum\\ codeword\\ sampler};
  \draw[arr] (circ) -- (ham);
  \draw[arr] (ham) -- (state);
  \draw[arr] (state) -- (samp);
  \node[draw=hlink, fill=hlink!10, rounded corners=2pt, minimum width=4.55cm,
    minimum height=0.42cm, inner sep=0pt] (orc) at (11.85,-2.86) {};
  \node at (orc) {random oracle $\cO$};
  \node[box, text width=1.45cm] (dec) at (0.82,-4.57) {accept\\ or reject};
  \node[box, text width=5.05cm] (pred) at (4.82,-4.57)
    {energy test\\[1pt] {\footnotesize allowed four-bit blocks and\\ low average energy}};
  \node[box, text width=4.35cm] (bits) at (10.28,-4.57) {oracle bits\\ $z(M)$};
  \node[box, text width=2.15cm] (cw) at (14.28,-4.57) {codeword\\ $y(M)$};
  \draw[arr] (cw) -- (bits);
  \draw[arr] (bits) -- (pred);
  \draw[arr] (pred) -- (dec);
  \node[party] at (0,-5.72) {Verifier (classical and deterministic)};
  \draw[arr, black, line width=0.7pt] (samp.east) -- (15.72,-1.15) -- (15.72,-4.57) -- (cw.east);
  \node[lab, anchor=east] at (15.6,-2.86) {proof $M$};
  \draw[qarr] (13.85,-1.975) -- (13.85,-2.65);
  \node[lab, anchor=east] at (13.7,-2.3125) {superposition queries};
  \draw[qarr] (9.85,-3.745) -- (9.85,-3.07);
  \draw[qarr] (13.85,-3.745) -- (13.85,-3.07);
  \node[lab] at (11.85,-3.4075) {classical queries};
  \draw[black!70, dashed, line width=0.6pt] (8.70,-1.975) -- (8.70,-3.745);
  \node[lab, anchor=east, align=right] at (8.56,-2.86)
    {honest $z(M)$ is distributed as a\\ computational-basis measurement\\ of the encoded state};
\end{tikzpicture}
\caption{Overview of Protocol~\ref{proto:raw} for $\BQP$. Top: the honest quantum prover. Bottom (right to left): the deterministic classical verifier, which reads $z(M)$ from $\cO$ and runs the energy test.}\label{fig:glance}
\end{figure}
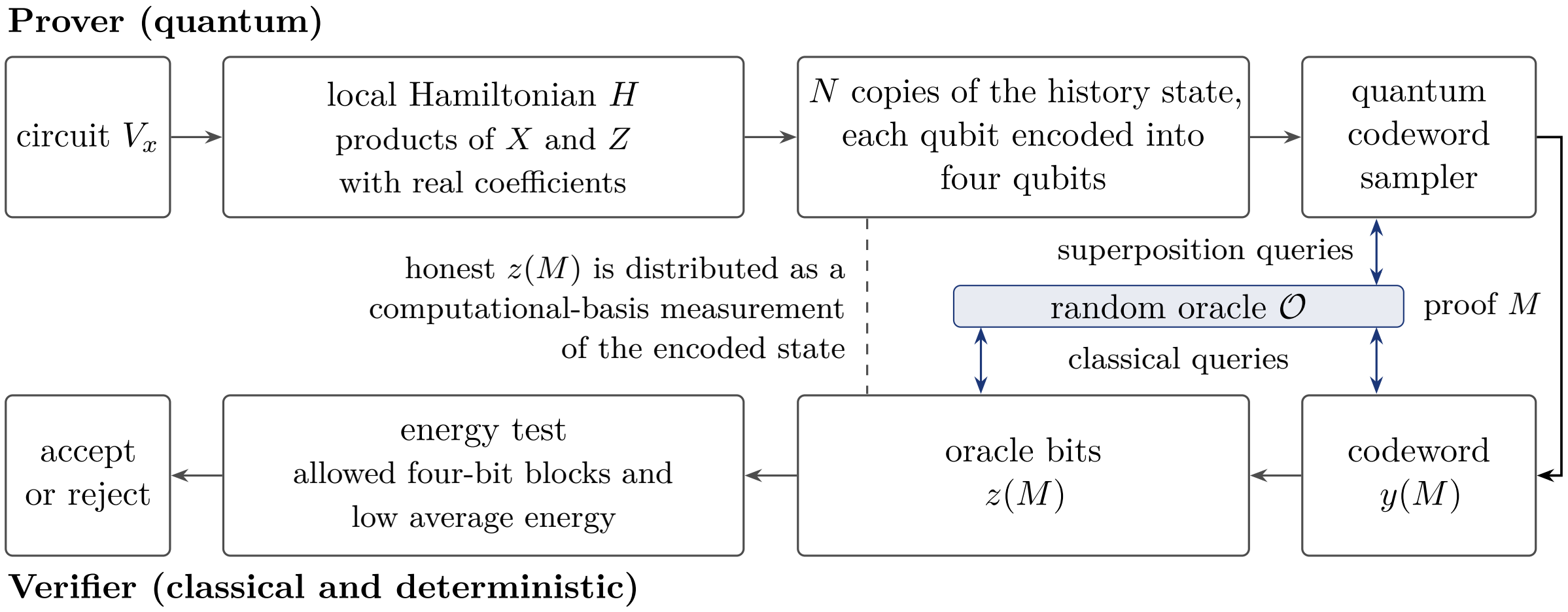

We therefore avoid commitments and build on the Yamakawa--Zhandry algorithm~\cite{YZ} and decoded quantum interferometry~\cite{DQI} (Figure~\ref{fig:glance}). Rather than targeting a fixed classical string~\cite{YZ,CK}, we run quantum syndrome decoding controlled on an encoded state $\ket{\psi}$, calling this algorithm the \emph{codeword sampler}.

\Needspace{15\baselineskip}
\begin{protosketch}{Protocol~\ref{proto:raw}, informal version}{Non-Interactive Classical Verification of $\BQP$}
\protoparty{Prover (quantum)}
\begin{enumerate}
  \item Prepare $N$ copies of the $m$-qubit history state and encode each qubit into four qubits to form a $4n$-qubit state $\ket{\psi}$ ($n = mN$).
  \item Run the codeword sampler on $\ket{\psi}$ (querying $\cO$ in superposition) to obtain a classical message $M$ with codeword $y(M)$, and send $M$.
\end{enumerate}
\protoparty{Verifier (classical and deterministic)}
\begin{enumerate}
  \item Compute $4n$ oracle inputs from $y(M)$ and query independent sub-oracles $H_1, \dots, H_{4n}$ obtained from $\cO$ by domain separation to obtain $z(M) \in \bits^{4n}$.
  \item Accept if and only if every four-bit block of $z(M)$ lies in $R = \{0000, 1010, 0101\}$ (Section~\ref{sec:ov-obstruction}) and the estimated energy, averaged over the $N$ copies, is at most a threshold between $a$ and $b$.
\end{enumerate}
\end{protosketch}

\paragraph{Applying the Yamakawa--Zhandry algorithm to a quantum state.}
We illustrate the sampler on an idealized linear code whose alphabet is an exponentially large vector space $\cB$ over a field $\Fq$ of characteristic two, with generator matrix $G \in \Fq^{k \times 4n}$ mapping $M \in \cM = \cB^k$ to $y(M) = G^{\top} M \in \cB^{4n}$. We write $z(y)_j = H_j(y_j)$, so $z(M) = z(y(M))$. Expanding $\ket{\psi} = \sum_{s \in \bits^{4n}} \alpha_s \ket{s}_X$ in the Hadamard basis, the honest prover runs three reversible steps:
\begin{enumerate}
  \item \emph{Oracle phases.} Map $\ket{s}_X$ to $\ket{s}$ using $\mathsf{H}^{\otimes 4n}$ and, controlled on $s$, prepare the uniform superposition over $y \in \cB^{4n}$ with phase $(-1)^{s \cdot z(y)}$ (using one phase query to $H_j$ wherever $s_j = 1$).
  \item \emph{Fourier transform.} Apply the quantum Fourier transform ($\QFT$) over $\cB^{4n}$ to map $y$ to a dual (error) vector $E \in \cB^{4n}$. Since $E_j = 0$ deterministically when $s_j = 0$ and $E_j \ne 0$ with overwhelming probability when $s_j = 1$, $\operatorname{supp}(E)$ identifies $s$ and lets us uncompute $\ket{s}$.
  \item \emph{Coherent syndrome decoding.} Viewing $G$ as the parity-check matrix of the dual code $C^\perp = \ker(G)$, compute the syndrome $S = GE \in \cM$, run a classical syndrome decoder on $S$ in superposition to uncompute $E$, and apply $\QFT^{-1}$ over $\cM$ to $\ket{S}$.
\end{enumerate}

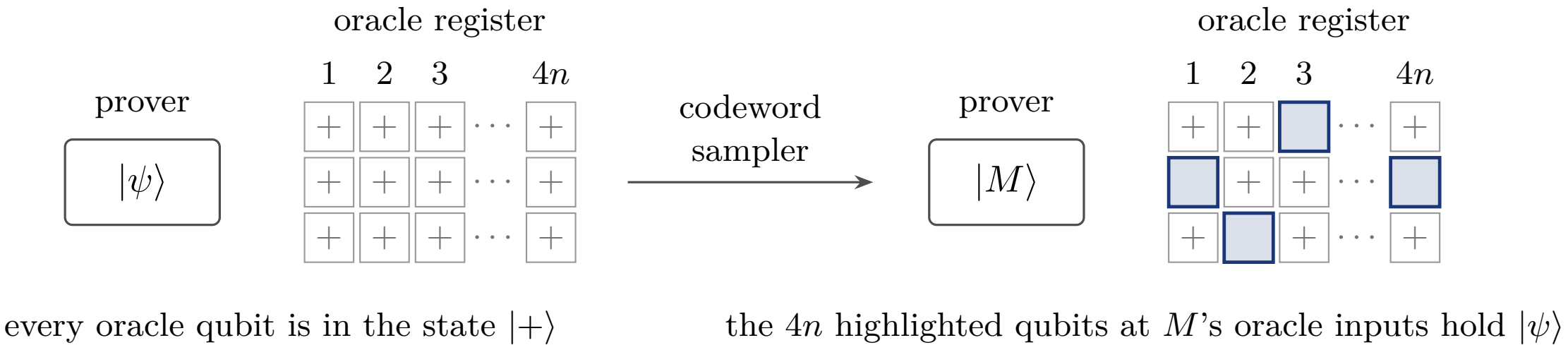
\begin{figure}[t]
\centering
\begin{tikzpicture}[x=1cm, y=1cm, font=\small,
    cell/.style={draw=black!40, line width=0.4pt, minimum size=0.46cm, inner sep=0pt,
      font=\footnotesize, text=black!55},
    hold/.style={draw=hlink, line width=0.9pt, fill=hlink!16, minimum size=0.46cm, inner sep=0pt},
    reg/.style={draw=black!70, line width=0.6pt, rounded corners=2pt, minimum width=1.45cm,
      minimum height=0.8cm, inner sep=3pt},
    lab/.style={font=\footnotesize, inner sep=1pt},
    arr/.style={-{Stealth[length=5pt]}, black!70, line width=0.6pt}]
  \newcommand{\oraclegrid}[2]{%
    \foreach \c in {0,1,2,4} {
      \foreach \r in {0,...,2} {
        \node[cell] at (#1+0.52*\c,-0.52*\r) {$+$};
      }
    }
    \foreach \r in {0,...,2} {
      \node[lab, text=black!55] at (#1+0.52*3,-0.52*\r) {$\cdots$};
    }
    \foreach \c/\r in {#2} {
      \node[hold] at (#1+0.52*\c,-0.52*\r) {};
    }
    \foreach \c/\l in {0/1, 1/2, 2/3, 4/4n} {
      \node[lab] at (#1+0.52*\c,0.5) {$\l$};
    }
    \node[lab] at (#1+1.04,0.98) {oracle register};
  }
  \node[reg] (p0) at (1.0,-0.52) {$\ket{\psi}$};
  \node[lab] at (1.0,0.18) {prover};
  \oraclegrid{2.75}{}
  \node[lab] at (2.3,-1.88) {every oracle qubit is in the state $\ket{+}$};
  \draw[arr] (5.55,-0.52) -- (7.85,-0.52);
  \node[lab, align=center] at (6.7,-0.04) {codeword\\ sampler};
  \node[reg] (p1) at (9.1,-0.52) {$\ket{M}$};
  \node[lab] at (9.1,0.18) {prover};
  \oraclegrid{10.85}{0/1, 1/2, 2/0, 4/1}
  \node[lab] at (10.4,-1.88) {the $4n$ highlighted qubits at $M$'s oracle inputs hold $\ket{\psi}$};
\end{tikzpicture}
\caption{The compressed-oracle register (in the Fourier basis) before and after running the codeword sampler, for one term $\ket{M}$ of the output superposition. Each column represents one sub-oracle, and each box represents the oracle qubit for one input.}\label{fig:register}
\end{figure}

By $\QFT$ duality (where the additive characters satisfy $\chi_{GE}(M) = \chi_E(y(M))$) and Fourier inversion ($\sum_s \alpha_s (-1)^{s \cdot z(M)} = 2^{2n}\braket{z(M)}{\psi}$), this produces a superposition over $M \in \cM$ in which $\ket{M}$ has amplitude proportional to $\braket{z(M)}{\psi}$. Viewing $\cO$ as the oracle register of Zhandry's compressed oracle~\cite{Zha} with qubits initialized to $\ket{+}$, the $2^{2n}$ factor cancels the initial amplitude $2^{-2n}$ on the $4n$ distinct oracle qubits queried by $M$. We obtain
\[
  \frac{1}{\sqrt{|\cM|}} \sum_{M \in \cM} \ket{M} \otimes \ket{\psi}_{\text{inputs of } M} \otimes \ket{+ \cdots +}_{\text{other inputs}} .
\]
The sampler writes $\ket{\psi}$ into the oracle qubits at the oracle inputs of $M$, so reading $z(M)$ from $\cO$ measures $\ket{\psi}$ in the computational basis (Figure~\ref{fig:register}). For our actual code, whenever $\ket{\psi}$ has exponentially small tail probability above the decoding radius (as for honest encoded states), Theorem~\ref{thm:code-sampler}(3) (with Lemma~\ref{lem:ideal}) bounds the trace distance from this ideal state as exponentially small.

Step~3 succeeds only when $E$ lies below a weight threshold $K$ (within decoding radius $K - 2\rho n$ in our actual code). This restricts $\ket{\psi}$ to the low-eigenvalue subspace of the weight operator $F = \sum_j \proj{-}_j$ (which generalizes to the sum-rank weight operator below). Yet this same restriction enables our soundness proof. In Zhandry's compressed oracle~\cite{Zha} (Section~\ref{sec:qrom}), a Hadamard-basis state $\ket{D}_X$ records the database $D$ of queried inputs currently in $\ket{-}$. Each query alters $D$ by at most one input, so $|D| \le J$ after $J$ queries. A list-recovery property of our code then bounds the number of high-weight messages $M$ on any database $D$ of size at most $J$ by $L_J = \poly(n, J)$. We therefore split soundness into a single-codeword low-weight overlap bound (Section~\ref{sec:ov-obstruction}) and a reduction from adaptive quantum provers (Section~\ref{sec:ov-soundness}).

\subsection{One Measurement for Both \texorpdfstring{$X$}{X} and \texorpdfstring{$Z$}{Z}}\label{sec:ov-obstruction}

To estimate both $X$ and $Z$ from a single computational-basis measurement, we encode each qubit of $H$ into a small block using an isometry $U$. Two non-commuting operators act on each block: a projector $\Pi_R$ onto a set $R$ of allowed computational-basis strings, and a sum-rank weight operator $f = \sum_s w(s)\proj{s}_X$, diagonal in the Hadamard basis, where $w(s)$ is the sum-rank weight of $s$ defined below. On $\im(\Pi_R)$, we want $f_R = \Pi_R f \Pi_R$ to have two-dimensional ground space $\im(U)$ with constant spectral gap $g > 0$, ensuring that states in $\im(\Pi_R)$ of near-minimal weight lie close to encoded qubits. We also want real estimators $d_X, d_Z \colon R \to \R$ satisfying $U^\dagger \diag(d_X)\, U = X$ and $U^\dagger \diag(d_Z)\, U = Z$.

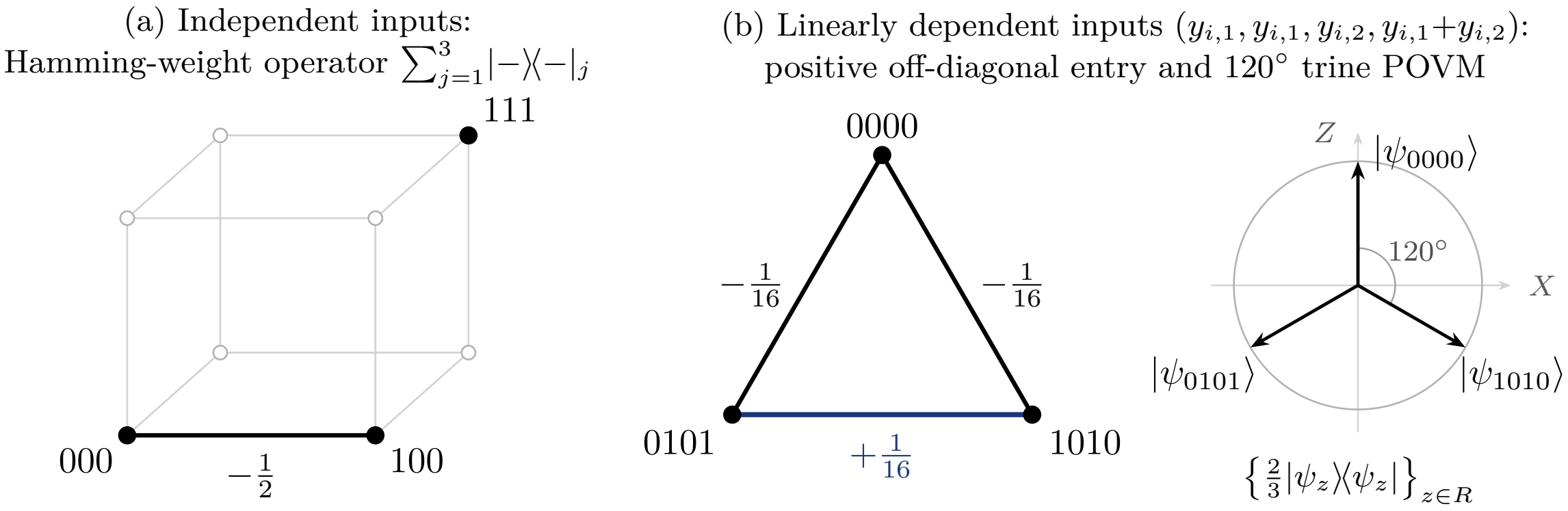
\begin{figure}[t]
\centering
\begin{tikzpicture}[scale=1.0, every node/.style={font=\small}]
  \coordinate (000) at (0,0);     \coordinate (100) at (2.4,0);
  \coordinate (010) at (0.9,0.8); \coordinate (110) at (3.3,0.8);
  \coordinate (001) at (0,2.1);   \coordinate (101) at (2.4,2.1);
  \coordinate (011) at (0.9,2.9); \coordinate (111) at (3.3,2.9);
  \draw[gray!35, line width=0.5pt]
    (000)--(100)--(110)--(010)--cycle (001)--(101)--(111)--(011)--cycle
    (000)--(001) (100)--(101) (010)--(011) (110)--(111);
  \foreach \v in {010,110,001,101,011}{
    \filldraw[draw=gray!60, fill=white, line width=0.5pt] (\v) circle (1.9pt);}
  \draw[black, line width=1.2pt] (000)--(100) node[midway, below=1pt] {$-\tfrac{1}{2}$};
  \foreach \v in {000,100,111} {\fill[black] (\v) circle (2.5pt);}
  \node[below left=0pt] at (000) {$000$};
  \node[below right=0pt] at (100) {$100$};
  \node[above right=0pt] at (111) {$111$};
  \node[font=\footnotesize, align=center] at (1.65,3.75) {(a) Independent inputs:\\ Hamming-weight operator $\sum_{j=1}^{3} \proj{-}_j$};

  \begin{scope}[xshift=7.3cm]
    \coordinate (r0) at (0,2.71);
    \coordinate (r1) at (1.45,0.2);
    \coordinate (r2) at (-1.45,0.2);
    \draw[black, line width=1.2pt] (r2)--(r0) node[midway, left=2pt] {$-\tfrac{1}{16}$};
    \draw[black, line width=1.2pt] (r0)--(r1) node[midway, right=2pt] {$-\tfrac{1}{16}$};
    \draw[hlink, line width=1.4pt] (r2)--(r1) node[midway, below=1pt, text=hlink] {$+\tfrac{1}{16}$};
    \foreach \v in {r0,r1,r2} {\fill[black] (\v) circle (2.5pt);}
    \node[above=1pt] at (r0) {$0000$};
    \node[below right=1pt] at (r1) {$1010$};
    \node[below left=1pt] at (r2) {$0101$};
  \end{scope}

  \begin{scope}[xshift=11.9cm, yshift=1.45cm]
    \draw[gray!35, line width=0.45pt, -{Stealth[length=3.5pt]}] (-1.42,0) -- (1.48,0)
      node[right=1pt, font=\scriptsize, text=black!65] {$X$};
    \draw[gray!35, line width=0.45pt, -{Stealth[length=3.5pt]}] (0,-1.42) -- (0,1.48)
      node[left=2pt, font=\scriptsize, text=black!65] {$Z$};
    \draw[gray!60, line width=0.5pt] (0,0) circle (1.2);
    \draw[gray!75, line width=0.45pt] (90:0.36) arc (90:-30:0.36);
    \node[font=\scriptsize, text=black!70] at (30:0.68) {$120^\circ$};
    \draw[black, line width=0.9pt, -{Stealth[length=5pt]}] (0,0) -- (90:1.2);
    \node[anchor=west, inner sep=1pt] at (0.10,1.28) {$\ket{\psi_{0000}}$};
    \foreach \a/\an/\z in {-30/150/1010, 210/30/0101}{
      \draw[black, line width=0.9pt, -{Stealth[length=5pt]}] (0,0) -- (\a:1.2)
        node[anchor=\an, inner sep=2pt] {$\ket{\psi_{\z}}$};}
    \node[font=\footnotesize, anchor=north] at (0,-1.52) {$\bigl\{\tfrac{2}{3} \proj{\psi_z}\bigr\}_{z \in R}$};
  \end{scope}
  \node[font=\footnotesize, align=center] at (9.65,3.75) {(b) Linearly dependent inputs $(y_{i,1}, y_{i,1}, y_{i,2}, y_{i,1}{+}y_{i,2})$:\\ positive off-diagonal entry and $120^\circ$ trine POVM};
\end{tikzpicture}
\caption{Off-diagonal entries of the sum-rank weight operator $f$ on allowed outcomes (filled vertices). \textbf{(a)}~For independent inputs on $R = \{000, 100, 111\}$, $\sum_j \proj{-}_j$ has nonzero off-diagonal entries $-1/2$ only on hypercube edges, so $111$ is disconnected. \textbf{(b)}~For dependent inputs $(y_{i,1}, y_{i,1}, y_{i,2}, y_{i,1} + y_{i,2})$ on $R = \{0000, 1010, 0101\}$, $f_R$ has a positive entry $+1/16$ (left) and a two-dimensional ground space $\im(U)$ realizing the $120^\circ$ trine POVM $U^\dagger \proj{z} U = \frac{2}{3}\proj{\psi_z}$ (right).}
\label{fig:threebit}
\end{figure}

\paragraph{Obstruction for independent queries.}
When every bit queries an independent codeword symbol, this weight is the Hamming weight $w(s) = \operatorname{wt}(s)$, so $f = \sum_j (I - X_j)/2$. In the computational basis, the off-diagonal entries of $f_R$ equal $-1/2$ along hypercube edges inside $R$ and $0$ elsewhere (Figure~\ref{fig:threebit}(a)). Since every off-diagonal entry is nonpositive, $f_R$ is stoquastic. By the Perron--Frobenius theorem, each connected component of $R$ has a unique strictly positive ground state, so any multi-dimensional ground space admits an orthonormal basis with disjoint supports. Every classical estimator is diagonal in the computational basis and preserves those supports. All classical estimators therefore commute on the ground space, so we can never realize both $X$ and $Z$.

\paragraph{Linearly dependent queries and the trine encoding.}
To avoid the Perron--Frobenius obstruction, $f_R$ must be non-stoquastic, meaning it must have a positive off-diagonal entry. Suppose block $i$ of the codeword holds symbols $(y_{i,1}, y_{i,2}, \dots)$ in $\cB$, and bit $t$ queries an independent sub-oracle at an $\Ftwo$-linear combination $e_t \cdot (y_{i,1}, y_{i,2}, \dots)$, where $e_t$ is a fixed binary query vector. Expanding the random phases in additive characters $\chi$ of $\cB$ shows how dependence reduces this weight. For three bits querying $y_{i,1}$, $y_{i,2}$, and $y_{i,1} + y_{i,2}$, we have
\[
  \chi_{u_1}(y_{i,1})\,\chi_{u_2}(y_{i,2})\,\chi_{u_3}(y_{i,1} + y_{i,2}) = \chi_{u_1 + u_3}(y_{i,1})\,\chi_{u_2 + u_3}(y_{i,2}).
\]
Even when $s = 111$ (all three bits active), the error is supported on only two coordinates. More generally, the sum-rank weight of $s$ is the $\Ftwo$-rank
\[
  w(s) = \dim\operatorname{span}_{\Ftwo}\{e_t : s_t = 1\}.
\]
The classical query pattern thus determines the spectrum of $f$.

With a single minimal $\Ftwo$-dependency on $r$ bits, the off-diagonal entry of $f$ between $0^r$ and $1^r$ first becomes positive at $r = 3$. Querying $(y_{i,1}, y_{i,2}, y_{i,1} + y_{i,2})$ gives a positive off-diagonal entry $+1/8$ between $000$ and $111$. Still, three bits do not suffice. To realize $\{I, X, Z\}$ we need $|R| \ge 3$, and isolating a two-dimensional ground space requires the third string to couple symmetrically to both endpoints of the positive off-diagonal pair $\{000,111\}$. On the $3$-cube, however, any third vertex has Hamming distance $1$ from one endpoint and $2$ from the other, which breaks symmetry. In fact, Proposition~\ref{rem:four-bits} rules out any three-bit encoding, for every subset $R \subseteq \bits^3$.

\begin{figure}[t]
\centering
\begin{tikzpicture}[
    every node/.style={font=\small},
    line/.style={black!70, line width=0.6pt},
    arr/.style={black!70, line width=0.6pt, -{Stealth[length=5pt]}},
    addr/.style={draw=black!70, line width=0.6pt, rounded corners=2pt,
      minimum width=1.8cm, minimum height=0.62cm, inner sep=2pt},
    orc/.style={draw=hlink, line width=0.6pt, fill=hlink!10, rounded corners=2pt,
      minimum width=1.3cm, minimum height=0.62cm, inner sep=2pt},
    head/.style={font=\footnotesize, align=center, inner sep=1pt},
  ]
  \def\ya{1.8}\def\yb{0.6}\def\yc{-0.6}\def\yd{-1.8}
  \def\xa{5.0}\def\xh{7.1}\def\xz{9.05}
  \fill[black!4] (0.8,-1.5) rectangle (2.4,-0.9);
  \draw[line] (0,-1.5) rectangle (3.2,-0.9);
  \foreach \x in {0.8,1.6,2.4} \draw[line] (\x,-1.5) -- (\x,-0.9);
  \node at (0.4,-1.2) {$\cdots$};
  \node at (1.2,-1.2) {$y_{i,1}$};
  \node at (2.0,-1.2) {$y_{i,2}$};
  \node at (2.8,-1.2) {$\cdots$};
  \node[head, anchor=east] at (-0.1,-1.2) {codeword $y(M)$};
  \node[addr, minimum height=1.82cm] (Aa) at (\xa,1.2) {$y_{i,1}$};
  \node[addr] (Ab) at (\xa,\yc) {$y_{i,2}$};
  \node[addr] (Ac) at (\xa,\yd) {$y_{i,1} + y_{i,2}$};
  \foreach \t/\y in {1/\ya, 2/\yb, 3/\yc, 4/\yd}{
    \node[orc] (H\t) at (\xh,\y) {$H_{i,\t}$};
    \node      (Z\t) at (\xz,\y) {$z(M)_{i,\t}$};
    \draw[arr] (H\t) -- (Z\t);
  }
  \draw[arr] (Aa.east |- H1) -- (H1);
  \draw[arr] (Aa.east |- H2) -- (H2);
  \draw[arr] (Ab) -- (H3);
  \draw[arr] (Ac) -- (H4);
  \draw[arr, rounded corners=4pt] (1.2,-0.9) |- (Aa.west);
  \draw[arr, rounded corners=4pt] (2.0,-0.9) |- (Ab.west);
  \draw[arr, rounded corners=4pt] (1.2,-1.5) |- (Ac.west);
  \draw[arr, rounded corners=4pt] (2.0,-1.5) |- (Ac.west);
  \node[head, anchor=south] at (\xa,2.22) {oracle\strut\\inputs\strut};
  \node[head, anchor=south] at (\xh,2.22) {sub-oracles\strut};
  \node[head, anchor=south] at (\xz,2.22) {oracle\strut\\bits\strut};
  \node[head, anchor=base] at (\xa,-2.6) {three $\Ftwo$-linear combinations of rank at most $2$};
  \draw[line, decorate, decoration={brace, amplitude=5pt}]
    (9.9,\ya+0.3) -- (9.9,\yd-0.3);
  \node[head, align=left, anchor=west] at (10.15,0) {must lie in\\$R = \{0000, 1010, 0101\}$};
\end{tikzpicture}
\caption{Oracle queries for block $i$ in the trine encoding. From two codeword symbols $(y_{i,1}, y_{i,2})$, four independent sub-oracles $H_{i,1}, \dots, H_{i,4}$ (derived from $\cO$ by domain separation) are evaluated at $y_{i,1}$, $y_{i,1}$, $y_{i,2}$, and $y_{i,1} + y_{i,2}$. Querying $y_{i,1}$ twice allows the three strings in $R = \{0000, 1010, 0101\}$ to take distinct two-bit prefixes $(00, 10, 01)$ on the first two coordinates (Section~\ref{sec:encoding}).}\label{fig:block}
\end{figure}
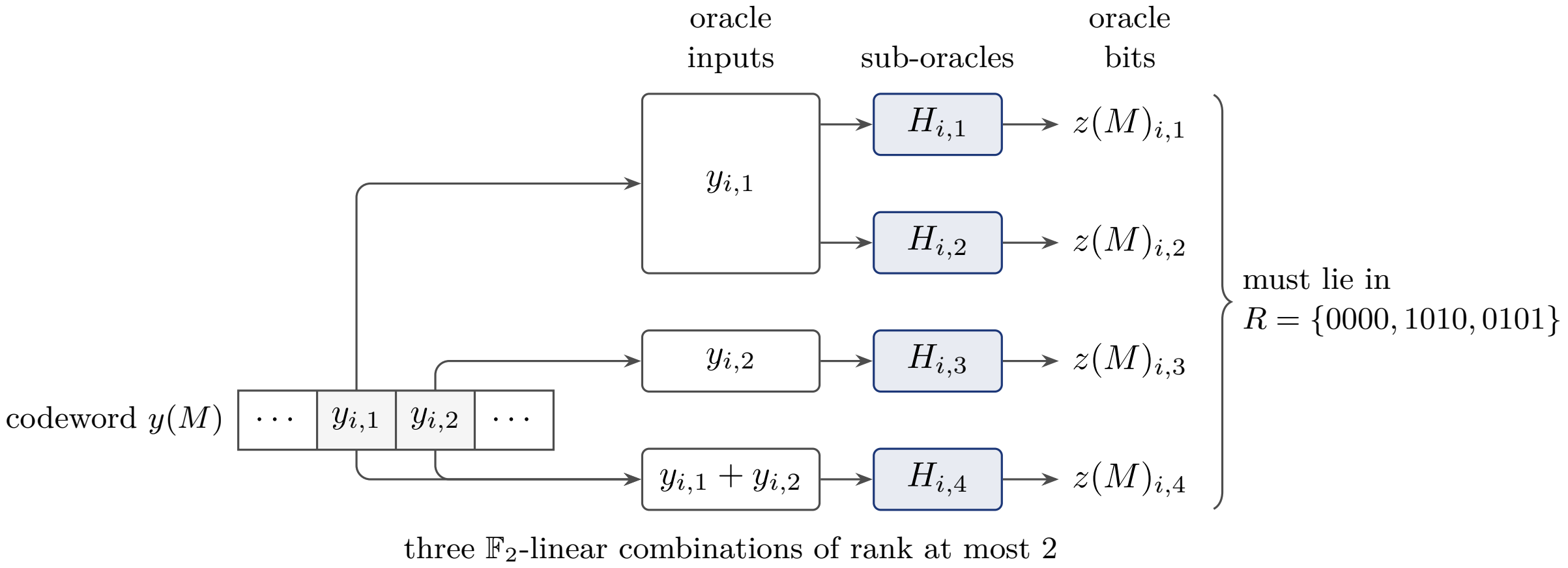

We restore symmetry without raising the rank above $2$ by querying $y_{i,1}$ twice: we evaluate two independent sub-oracles at $y_{i,1}$, one at $y_{i,2}$, and one at $y_{i,1} + y_{i,2}$ (Figure~\ref{fig:block}). By inclusion--exclusion over the three distinct inputs, the $\Ftwo$-rank equals the number of distinct inputs with an active bit ($s_t = 1$), minus $1$ if all three are active. Repeating $y_{i,1}$ provides two bits on that input, allowing three distinct prefixes $00, 10, 01$ for $R = \{0000, 1010, 0101\}$. Every pair in $R$ therefore differs on the $y_{i,1}$ input (in at least one of its two bits), whereas only $(1010, 0101)$ differs on all three distinct inputs.

On $\im(\Pi_R)$, the operator $f_R$ has diagonal entries $25/16$ and off-diagonal entries of equal magnitude: $-1/16$, $-1/16$, and $+1/16$ (Figure~\ref{fig:threebit}(b)). Its ground space is a two-dimensional subspace $\im(U)$ with eigenvalue $3/2$ and spectral gap $g = 3/16$. Computational-basis measurement on $\im(U)$ implements the symmetric $120^\circ$ \emph{trine POVM}~\cite{PW91}. This gives unbiased real estimators for $X$ and $Z$ with state-independent expected weight $U^\dagger f U = \frac{3}{2}I$ (Section~\ref{sec:encoding}). Since two bits share $y_{i,1}$, the support of $E$ no longer identifies the local Hadamard-basis string $s$ on each block, so in Lemma~\ref{code:prepare} we uncompute $s$ before the Fourier transform using the near-orthogonality of random phase states.

This block also explains why the honest prover must stay coherent rather than measure first. Even though the all-zero string $(0000)^n$ passes the energy test on every statement (Proposition~\ref{prop:exist}), every fixed string in $R$ has expected weight $25/16$, whereas interference across the off-diagonal entries of $f_R$ lowers the expected weight of encoded states to $3/2$ (Remark~\ref{rem:coherent}).

\paragraph{Estimating energy across copies and the low-weight overlap bound.}
Encoding one history state with $U_m = U^{\otimes m}$ and multiplying the single-block estimators $d_X, d_Z$ across each local term of $H$ gives an unbiased classical energy estimator $\widetilde{H}$ on $R^m$ with $U_m^\dagger \widetilde{H} U_m = H$. Scaling by a small factor $\eta > 0$, we set $\widehat{H} = \eta\widetilde{H}$ and analyze $F + \widehat{H}$ on $\im(\Pi_R^{\otimes m})$, where $F = \sum_{j=1}^m f_j$. A component orthogonal to $\im(U_m)$ can lower the scaled energy estimate at most linearly in its amplitude and proportionally to $\eta$, whereas the spectral gap $g$ raises its sum-rank weight quadratically. Completing the square bounds the net reduction quadratically in $\eta$, below the linear-in-$\eta$ gap of $H$ for small $\eta$. Thus $F + \widehat{H}$ preserves a gap between honest encoded history states and states whose clock-$0$ component is orthogonal to all valid encoded witnesses (Lemma~\ref{lem:single-gap}). No valid witnesses exist on $\BQP$ no-instances, while the same gap later enables $\QMA$ extraction (Section~\ref{sec:ov-zk}).

Across $N$ copies ($n = mN$ blocks), let $F_N$ and $\widehat{H}_N$ denote the sums of $F$ and $\widehat{H}$ over all $N$ copies. For a margin $\rho > 0$ with $\rho m$ proportional to this single-copy gap, we set the weight threshold $K$ just above $\frac{3}{2}n$ and let $Q_K$ be the projector for the verifier's \emph{energy test}, which checks that $z \in R^n$ and $\widehat{H}_N(z) \le N\tau_{\mathrm{E}} - K$, where $\tau_{\mathrm{E}}$ lies midway between the yes- and no-instance thresholds of $F + \widehat{H}$. Since $U^\dagger f U = \frac{3}{2}I$, this threshold requires no knowledge of the state or witness. Although $F_N$ and $\widehat{H}_N$ do not commute and a prover may entangle all $N$ copies, for any parameter $t > 0$, an exponential-moment factorization (Lemma~\ref{lem:factor}) cancels $K$ and factors the operator norm across the $N$ copies:
\[
  \Bigl\| \Pi_{\mathrm{cut}} \prod_{i=1}^N \bigl(I - G_{\mathrm{wit}}^{(i)}\bigr)\, Q_K \Bigr\|
  \le e^{t(N\tau_{\mathrm{E}} + 2\rho n)} \bigl\| e^{-t F}(I - G_{\mathrm{wit}}) \Pi_R^{\otimes m} e^{-t \widehat{H}} \bigr\|^N ,
\]
where $\Pi_{\mathrm{cut}} = \Pi_{\le K+2\rho n}$ projects onto eigenstates of $F_N$ with weight at most $K + 2\rho n$, and $G_{\mathrm{wit}}^{(i)}$ projects onto valid encoded witnesses at clock step $0$ on copy $i$. Bounding $e^{-2t(f - \frac{3}{2}I)}$ block by block (Lemma~\ref{lem:chord}) keeps the effective variance of each copy linear in $m$, so for polynomially many copies $N$ this norm decays as $2^{-\Omega(\lambda^2)}$ (Theorem~\ref{thm:energy-test}). On a no-instance, $G_{\mathrm{wit}}^{(i)} = 0$, so $\|\Pi_{\mathrm{cut}} Q_K\| \le 2^{-\Omega(\lambda^2)}$.

\subsection{Adaptive Soundness from List Recovery}\label{sec:ov-soundness}

Three obstacles separate the single-codeword low-weight overlap bound from $J \le 2^\lambda$ adaptive quantum queries: evaluating one proof's oracle bits takes $\poly(\lambda)$ queries, accepting proofs exist even on no-instances (Proposition~\ref{prop:exist}), and there are too many messages for a union bound. We fix a weight cutoff $w_*$ just above $K + \rho n$ and below $K + 2\rho n$, decompose the prover's final state by commuting the cutoff projector through the prover's queries, and apply the verifier's test immediately after each query.

\paragraph{Classical provers.}
For a classical prover, the sum-rank weight of a message $M$ is the sum over all blocks of the $\Ftwo$-rank of its queried inputs in each block, which rises by at most $1$ in each query. At the query where $M$'s weight first reaches the cutoff near $\frac{3}{2}n$, a constant fraction of blocks still have weight at most $1$ (since each block has maximum weight $2$). Each such block fails to lie in $R$ independently with probability at least $3/4$, so $z(M)$ fails to lie in $R^n$ with all but exponentially small probability. Except with an exponentially small failure probability $\epsilon_{\mathrm{code}}$ over the randomized hash functions in our code (Section~\ref{sec:codesampler}), list recovery bounds the number of messages reaching the cutoff at any query by $L_J = \poly(n, J)$. A union bound over all $J$ queries keeps the acceptance probability of any classical prover exponentially small on every instance (Proposition~\ref{prop:classical}, adapting~\cite{YZ}).

\paragraph{Adaptive quantum provers.}
In the quantum setting, the database $D$ ($|D| \le J$) of the compressed oracle replaces the classical transcript, and each query $O_a$ changes $M$'s weight $w_M(D)$ by at most $1$ (for the four-qubit trine encoding). We set $\Pi_M = \sum_{D : w_M(D) \le w_*} \proj{D}_X$. Since $\Pi_M$ fixes $\ket{\varnothing}_X$ and commutes with inter-query unitaries, commuting $\Pi_M$ through $O_1, \dots, O_J$ decomposes the final state $\ket{\psi_f}$ as
\[
  \ket{\psi_f} = \Pi_M \ket{\psi_f} + \sum_{a=1}^J U_{>a} \ket{\phi_{a,M}},
  \qquad
  \ket{\phi_{a,M}} = [O_a, \Pi_M]\, \ket{\psi_{a-}},
\]
where $\ket{\psi_{a-}}$ is the joint state immediately before query $a$ and $U_{>a}$ is the remaining evolution. Let $P_{\mathrm{out}, M}$ project onto outputting $M$, let $(Q_K)_M$ denote the projector $Q_K$ acting on the oracle qubits of $M$, and set $\epsilon_Q = \|\Pi_{\mathrm{cut}} Q_K\|$. The first term $\Pi_M P_{\mathrm{out}, M} \ket{\psi_f}$ already has final weight at most $w_* \le K + 2\rho n$, so orthogonality of $\{P_{\mathrm{out}, M}\}$ bounds its contribution to the acceptance probability by $\epsilon_Q^2$.

On query $a$, the commutator vector $\ket{\phi_{a,M}}$ is supported on databases where query $a$ causes $w_M(D)$ to cross $w_*$, so its weight remains at most $K + 2\rho n$. The key observation is that although later queries $U_{>a}$ can increase $M$'s weight up to $2n$, both $(Q_K)_M$ and every subsequent query act diagonally on the oracle register in the computational basis. Hence $(Q_K)_M$ commutes with $U_{>a}$ and $P_{\mathrm{out}, M}$ (Lemma~\ref{lem:raw}), so we can apply the energy test immediately after query $a$:
\[
  \bigl\| (Q_K)_M P_{\mathrm{out}, M} U_{>a} \ket{\phi_{a,M}} \bigr\|
  = \bigl\| P_{\mathrm{out}, M} U_{>a}\, (Q_K)_M \ket{\phi_{a,M}} \bigr\|
  \le \bigl\| (Q_K)_M \ket{\phi_{a,M}} \bigr\|
  \le \epsilon_Q \bigl\| \ket{\phi_{a,M}} \bigr\| .
\]
Each database $D$ in $\ket{\psi_{a-}}$ has size at most $J$ and contributes only when $w_M(D)$ lies near $w_*$, so list recovery gives $\sum_M \|\ket{\phi_{a,M}}\|^2 \le L_J$ outside the code failure event of probability $\epsilon_{\mathrm{code}}$. Summing over $a \in [J]$ by the triangle inequality gives
\[
  \Pr[\text{accept}] \le \epsilon_{\mathrm{code}} + \bigl(1 + J\sqrt{L_J}\bigr)^2 \epsilon_Q^2 .
\]
Since $\epsilon_Q$ and $\epsilon_{\mathrm{code}}$ are $2^{-\Omega(\lambda^2)}$, the acceptance probability remains exponentially small for all $J \le 2^\lambda$, and a union bound over all $|x| \le \lambda$ gives adaptive soundness (Section~\ref{sec:boundary}).

\paragraph{Constructing the code.}
In Section~\ref{sec:codesampler}, we build a code and coherent sampler combining four properties: efficient decoding up to decoding radius $K - 2\rho n$, combinatorial list-recoverability with output list size $L_J = \poly(n, J)$ for messages of weight at least $K + \rho n$, a decoding metric matching the blockwise $\Ftwo$-rank, and a randomized structure compatible with efficient linear decoding.

First, standard Reed--Solomon codes fail, since querying $y_{i,1} + y_{i,2}$ sums two generator-matrix columns, which breaks Vandermonde structure ($(\alpha + \beta)^r \ne \alpha^r + \beta^r$). We instead use an interleaved \emph{linearized Reed--Solomon code}~\cite{Mar17,BP25} over a cubic extension $\Fq = \mathbb{F}_{q_0^3}$ (with $q_0$ a power of two). Since Frobenius powers are $\Ftwo$-linear, $\Ftwo$-sums of columns within a block remain valid columns, and Gaussian elimination on block-Hankel (shifted) syndrome matrices recovers the error support~\cite{MK90,JHB23} (Lemma~\ref{code:decode}).

Second, purely linear codes lack polynomial output list size when input lists have exponential size $J \le 2^\lambda$, whereas unstructured hashing destroys linear decoding. We view $M$ as a polynomial, group evaluations into folded Reed--Solomon segments, and adjoin a few auxiliary rows obtained by hashing those segments. Folded Reed--Solomon list recovery~\cite{GR} forces any large candidate list to contain many distinct segment values, giving $L_J = (nJ)^{O(1)}$ (Lemma~\ref{lem:lists}). In Algorithm~\ref{alg:coherent}, the Fourier transform of these hashed redundancy rows adds only a sparse sum of rank-one perturbations to the block-Hankel syndrome matrix, which our decoder handles when recovering $E$ and uncomputing the auxiliary-syndrome register (Lemma~\ref{code:decode}).

\subsection{Local-Term Tests and the 12-Qubit Encoding}\label{sec:ov-exact}

The trine protocol requires a high-degree polynomial number of history-state copies for two reasons. Its sum-rank weight fluctuates around its expectation $3/2$, and its averaged energy estimator must be scaled down by a small factor $\eta$. We remove both causes by designing an encoding $U$ that maps every single-qubit state into a single eigenspace of $f$ (so $f U = c_0 U$ for an integer $c_0$). Its computational-basis outcomes map deterministically to Pauli basis-outcome pairs $(P, \zeta) \in \{X, Z\} \times \{\pm 1\}$ with POVM elements $(I + \zeta P)/4$. Every encoded state then has exact sum-rank weight $c_0 n$ with zero variance. Moreover, we can test a local term such as $\frac{1}{2}(I - X_i Z_j)$ on individual copies: whenever the two blocks produce bases $X$ and $Z$, we record a failure if $\zeta \zeta' = -1$, since
\[
  \sum_{\zeta \zeta' = -1} \frac{I + \zeta X}{4} \otimes \frac{I + \zeta' Z}{4} = \frac{1}{4}\cdot\frac{I - X \otimes Z}{2}.
\]
This local-term test eliminates both $\widetilde{H}$ and the scaling factor $\eta$.

\paragraph{The $12$-qubit encoding and quadratic number of copies.}
In Section~\ref{sec:exact}, we construct this encoding on $12$ qubits (Theorem~\ref{thm:exact}, Figure~\ref{fig:exactblock}). Its building block is a $K_4$ construction converting three-bit parity into $\Ftwo$-rank. Identifying the six edges of $K_4$ with $\Ftwo^3 \setminus \{000, 111\}$ using its reduced incidence matrix, we group them into three opposite pairs $\{001, 110\}$, $\{010, 101\}$, and $\{011, 100\}$ summing to $111$. Choosing one vector from each pair according to $(c_A, c_B, c_C) \in \bits^3$ gives a triangle (rank~$2$) for even parity and a spanning tree (rank~$3$) for odd parity. The rank is therefore $2 + (c_A \oplus c_B \oplus c_C)$, and swapping the order of one pair flips the parity. We call one copy of this construction a \emph{cell}, and say it is \emph{unsatisfied} if its rank is $3$.

To build a $12$-qubit block, we group the $12$ qubits into six pairs and arrange four such $K_4$ cells in an unsatisfiable $2 \times 2$ parity square (three even corners and one odd corner), so every string selecting one qubit from each pair leaves at least one cell unsatisfied. Restricting outcomes to a parity-check subspace penalizes pairs where zero or two qubits are active, and a fifth even cell breaks the remaining tie. Combining Hadamard-basis strings whose unique unsatisfied cell lies at opposite corners of the square then produces exact weight-$11$ eigenstates $U\ket{0}$ and $U\ket{1}$, and excluding the computational-basis outcomes on which both $U\ket{0}$ and $U\ket{1}$ vanish leaves an allowed set $R$ with deterministic $X/Z$ measurement outcomes and spectral gap~$1/4$ (Section~\ref{sec:exact-block}).

To check propagation terms from single-qubit $X/Z$ measurement outcomes, we need each gate to be real $\{X, Z\}$-diagonal (a real unitary diagonal in a product of single-qubit $X$ and $Z$ bases, hence a Hermitian involution with eigenvalues $\pm 1$). In Lemma~\ref{lem:compile}, we compile any real-valued verification circuit into such gates on at most three qubits (up to a tunable compilation error $\delta_{\mathrm{maj}}$) using the identity of Ma and Natarajan~\cite{MN25} for $\mathsf{H} \otimes \mathsf{H}$ and a reversible majority circuit preparing a $+1$ eigenstate of $\mathsf{H}$. Since non-consecutive propagation terms act on orthogonal clock subspaces, we check all terms compatible with the measured bases simultaneously without losing an extra factor of $T$ (Lemma~\ref{lem:visible}). On each copy, the local-term test rejects any encoded state orthogonal to valid witnesses at clock step $0$ with probability $\Omega(1/(T+1)^2)$. This reduces the number of history-state copies to $\Theta(\lambda^2(T+1)^2)$ while keeping the soundness error exponentially small (Theorem~\ref{thm:bqp-exact}, Table~\ref{tab:encodings}).

\begin{table}[t]
\centering
\setlength{\tabcolsep}{4.3pt}%
\renewcommand{\arraystretch}{1.25}%
\begin{tabular}{>{\raggedright\arraybackslash}p{126pt}
                >{\raggedright\arraybackslash}p{156pt}
                >{\raggedright\arraybackslash}p{\dimexpr\linewidth-282pt-6\tabcolsep\relax}}
\toprule
Property & Four-qubit trine encoding & $12$-qubit encoding \\
\midrule
Single-block measurement & $120^\circ$ trine POVM (spectral gap $3/16$) & uniform random-basis $X/Z$ measurement (spectral gap~$1/4$) \\
\addlinespace[2pt]
Sum-rank weight of one qubit & $3/2$ in expectation & $11$ (exact eigenstate) \\
\addlinespace[2pt]
Verifier's test & allowed four-bit outcomes and average energy below threshold & allowed $12$-bit outcomes and few copies (for $\SampBQP$, none) failing a local term \\
\addlinespace[2pt]
History-state copies ($\BQP$) & $O(\lambda^2 (T+1)^8 m^5)$ (Theorem~\ref{thm:bqp-formal}) & $\Theta(\lambda^2 (T+1)^2)$ (Theorem~\ref{thm:bqp-exact}) \\
\addlinespace[2pt]
History-state copies ($\SampBQP$) & $O(\lambda^2 (T+1)^8 m^5 \varepsilon^{-8})$ (Theorem~\ref{thm:sampling}) & $O(\lambda^2 (T+1)^2 \varepsilon^{-2})$ (Theorem~\ref{thm:samp-exact}) \\
\bottomrule
\end{tabular}
\caption{Comparison of our two qubit encodings, where $\lambda$ is the security parameter, $m$ is the number of qubits in one history state, $\varepsilon$ is the sampling accuracy, and $T$ is the gate count of the underlying circuit (the amplified circuit $C_x$ or its real $\{X, Z\}$-diagonal compilation $C'_x$ for $\BQP$, and the padded circuit of Section~\ref{sec:samp-history} or Section~\ref{sec:samp-exact} for $\SampBQP$).}\label{tab:encodings}
\end{table}

\subsection{Verifying Quantum Sampling (\texorpdfstring{$\SampBQP$}{SampBQP})}\label{sec:ov-sampling}

One-message publicly verifiable sampling might seem paradoxical. Suppose $\cD_C$ is uniform on $2^\lambda$ strings. For any fixed oracle $\cO$ and any accepted polynomial-size proof $M$, the verifier selects from only polynomially many candidates, so the conditional distribution has statistical distance almost $1$ from $\cD_C$. Our guarantee therefore holds averaged over $\cO$ and fresh public coins, jointly with an external quantum reference $\cR$ held outside the protocol (disjoint from $M$, $\cO$, and the coins; see Remark~\ref{rem:samp-scope}).

In Section~\ref{sec:sampling}, following~\cite{HKSE17} for final-time readout and~\cite{BC18,CLN18} for clock weighting, we bias the history state toward the final clock step $T$ and copy each output qubit in the computational basis using CNOT gates into two small replica groups of ancilla qubits. We encode the first replica group with $U$ and the second (along with clock bit $T$) with $UX$. Under $U$, the outcome $0000$ never occurs on $\ket{1}$ (its POVM element is proportional to $\proj{0}$), whereas under $UX$ it never occurs on $\ket{0}$. We call a copy \emph{heralded} when its final clock block equals $0000$ and, for each output qubit, exactly one of the two replica groups gives $0000$ on at least one ancilla. Each honest copy is heralded with constant probability and decodes to an exact sample from $\cD_C$ (Lemma~\ref{lem:samp-read}). The verifier runs the energy test, checks that at least a constant fraction $L_{\mathrm{out}} = \Omega(N)$ of copies are heralded, and uses fresh public coins to select a uniformly random copy among the first $L_{\mathrm{out}}$ heralded copies and output its decoded sample.

To prove the trace-distance bound jointly with an arbitrarily large reference $\cR$, we test against oracle-independent operators on $\cR$ (Lemma~\ref{lem:block-td}) and partition acceptance by the index of the $L_{\mathrm{out}}$-th heralded copy. Since these operators need not commute and the bound must be independent of $\dim \cR$, we bound high operator moments of the deviation of these $L_{\mathrm{out}}$ copies from $\cD_C$ and show exponential decay (Lemma~\ref{lem:samp-moment}, Theorem~\ref{thm:sampling}). With the $12$-qubit encoding, Theorem~\ref{thm:samp-exact} reduces the number of history-state copies to $O(\lambda^2(T+1)^2\varepsilon^{-2})$.

We also show that $\Theta(\log(\lambda/\varepsilon))$ fresh public coins are both necessary and sufficient, independently of $|C|$ (Theorem~\ref{thm:coins}). If the public coins take only $K_0$ possible values, a prover can inspect all $K_0$ candidate outputs and abort unless a fixed subset of outputs is overrepresented. Keeping the resulting additive soundness error below $2^{-\Omega(\lambda^2)}$ forces $K_0 = \Omega(\lambda^2/\varepsilon^2)$, and hashing the proof $M$ with $\cO$ to select $K_0$ candidate indices into the heralded copies (then choosing uniformly among them using the public coins) matches this bound (Appendix~\ref{app:coins}).

\subsection{Zero Knowledge and Witness Extraction for \texorpdfstring{$\QMA$}{QMA}}\label{sec:ov-zk}

Revealing $z(M)$ for a $\QMA$ instance leaks information about the witness (Section~\ref{sec:leak}). To achieve zero knowledge in Protocol~\ref{proto:nizk} (Section~\ref{sec:nizk}), we sample a random mask (one-time pad) $k_{\mathrm{mask}}$ and a random salt, and commit to additive shares of $k_{\mathrm{mask}}$ in $\mathsf{cm}$ using statistically binding random-oracle commitments (injective with overwhelming probability). We run the codeword sampler using the coordinate sub-oracles XORed with $k_{\mathrm{mask}}$ to obtain $z(M) = u \oplus k_{\mathrm{mask}}$, where $u$ is distributed as the outcome of a computational-basis measurement of the encoded history state. We then attach a three-party MPC-in-the-head proof~\cite{IKOS07,ZKBoo}, compiled with the Fiat--Shamir transform, showing that $u$ passes the verifier's test.

We include $\mathsf{cm}$ in the coordinate sub-oracle inputs so that the mask is fixed before $z(M)$ is determined, while omitting $\mathsf{cm}$ from the code's redundancy-row hashes so that list recovery holds across all $\mathsf{cm}$. Since the MPC-in-the-head proof opens only two of the three shares, the simulator can replace the third commitment with a random string. The hidden share still masks $u$ completely, letting the simulator sample $M$ uniformly without a witness. A classical $\PPT$ simulator chooses the Fiat--Shamir challenge first and programs the Fiat--Shamir sub-oracle $\FS$ at one point for each proof (Lemma~\ref{lem:zk}).

\begin{figure}[t]
\centering
\begin{tikzpicture}[
  every node/.style={font=\footnotesize},
  box/.style={draw=black!70, line width=0.6pt, rounded corners=2pt, align=center,
    inner xsep=3pt, inner ysep=3pt, minimum height=1.22cm, fill=white},
  gate/.style={draw=black!70, line width=0.6pt, rounded corners=1.5pt, fill=white,
    minimum width=0.56cm, minimum height=0.52cm, inner sep=1pt},
  query/.style={gate, draw=hlink, fill=hlink!10},
  arr/.style={-{Stealth[length=5pt]}, line width=0.6pt, draw=black!70},
  lab/.style={text=black, inner sep=1.5pt},
  note/.style={font=\footnotesize\itshape, inner sep=0pt},
  link/.style={line width=0.5pt, draw=black!70, densely dotted}]
  \node[note, anchor=south west] at (0,7.62) {compressed-oracle execution of $P^*$};
  \draw[line width=0.6pt, draw=black!70] (0.52,6.72) -- (6.50,6.72);
  \node[anchor=east, inner sep=1pt] at (0.52,6.72) {$\ket{\psi_0}$};
  \node[gate]  at (0.85,6.72) {$U_0$};
  \node[query] at (1.51,6.72) {$O_1$};
  \node[gate]  at (2.17,6.72) {$U_1$};
  \node[fill=white, inner sep=1pt] at (2.77,6.72) {$\cdots$};
  \node[query, line width=0.7pt, fill=hlink!25] (Oa) at (3.37,6.72) {$O_a$};
  \node[gate]  at (4.15,6.72) {$U_a$};
  \node[fill=white, inner sep=1pt] at (4.75,6.72) {$\cdots$};
  \node[query] at (5.35,6.72) {$O_J$};
  \node[gate]  (UJ) at (6.00,6.72) {$U_J$};
  \node[box, minimum height=0.85cm, anchor=west] (lab) at (6.50,6.72)
    {candidate $c$ and\\ recovered masks};
  \draw[arr] (lab.east) -- ++(3.50,0) node[midway, above=3pt, lab] {project onto $\im(\sM)$}
    node[right, inner sep=3pt] {$\ket{\widehat{\alpha}} \in \im(\sM)$};
  \draw[hlink, densely dashed, line width=0.8pt] (3.76,5.96) -- (3.76,7.02);
  \draw[decorate, decoration={brace, amplitude=4pt}, line width=0.5pt, draw=black!70]
    (3.76,7.10) -- (6.30,7.10) node[midway, above=4pt, lab] {$U_{>a}$};
  \draw[arr] (6.30,5.84) -- (3.76,5.84) node[midway, above=1pt, lab] {$U_{>a}^\dagger$};
  \fill[black!4, rounded corners=3pt] (0.65,3.3) rectangle (13.18,4.9);
  \node[note, anchor=south west] at (0.65,4.97) {base extraction unitary $V_{\mathrm{ext}}$};
  \node[box, minimum width=2.08cm] (b1) at (1.89,4.1) {superposition:\\ query $a$, copy $i$,\\ witness $b$};
  \node[box, minimum width=2.24cm] (b2) at (4.55,4.1) {rewind by $U_{>a}^\dagger$\\ to just after $O_a$};
  \node[box, minimum width=3.35cm] (b3) at (7.85,4.1)
    {remove mask at\\ $M$'s oracle inputs;\\ invert encoding on copy $i$};
  \node[box, minimum width=2.95cm] (b4) at (11.50,4.1)
    {check clock $= 0$ and\\ ancillas $= \ket{0}$; apply\\ witness filter};
  \draw[arr] (b1) -- (b2);
  \draw[arr] (b2) -- (b3);
  \draw[arr] (b3) -- (b4);
  \coordinate (rewindY) at (0,5.84);
  \draw[link] (b2.north) -- (b2.north |- rewindY);
  \draw[arr] (0.35,4.1) node[left, inner sep=1pt] {$\ket{\widehat{\alpha}}$} -- (b1);
  \node[box, minimum width=1.60cm] (meas) at (14.35,4.1) {measure\\ success\\ qubit};
  \node[box, minimum height=0.85cm] (out) at (14.35,5.65) {output\\ witness};
  \node[box, minimum height=0.85cm] (fail) at (14.35,2.45) {apply $V_{\mathrm{ext}}^\dagger$,\\ reflect about $\im(\sM)$};
  \draw[arr] (b4) -- (meas);
  \draw[arr] (meas) -- (out) node[midway, right=1pt, lab] {success};
  \draw[arr] (meas) -- (fail) node[midway, right=1pt, lab] {failure};
  \draw[arr] (fail.west) -- (b1.south |- fail.west)
    node[pos=0.5, below, lab] {repeat by alternating-projections rewinding} -- (b1.south);
\end{tikzpicture}
\caption{One-copy witness extraction for $\QMA$ (Algorithm~\ref{alg:ext}, Section~\ref{sec:extraction}). After a coherent compressed-oracle execution of $P^*$ with mask recovery and projection onto $\im(\sM)$, each application of $V_{\mathrm{ext}}$ rewinds in uniform superposition over query $a$, unmasks and decodes copy $i$ (and selects witness register $b$) in superposition, and applies the coherent witness filter; on failure, the extractor applies $V_{\mathrm{ext}}^\dagger$, reflects about $\im(\sM)$, and repeats (alternating-projections rewinding).}\label{fig:extract}
\end{figure}
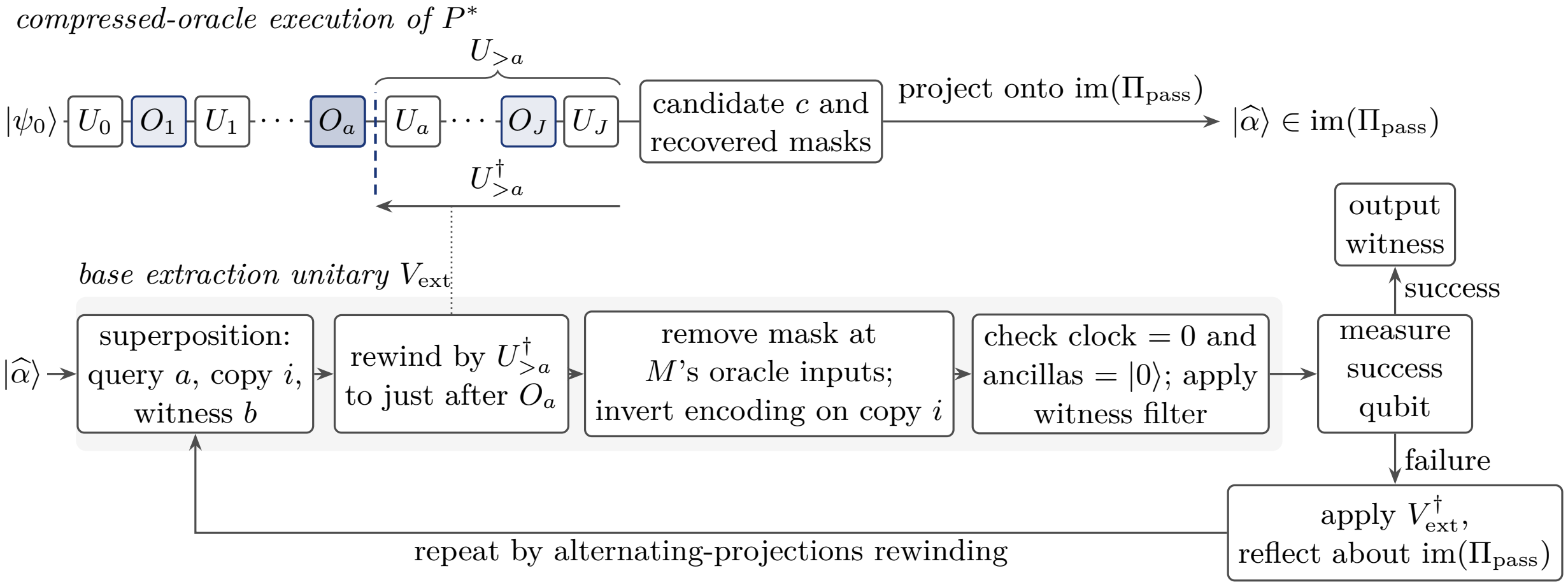

\paragraph{Extracting a witness by quantum rewinding.}
Since our soundness proof evaluates the test immediately after each query $a$ in the commutator expansion, we extract a witness from any polynomial-size $J$-query prover $P^*$ (accepted with probability $p$) by running that argument in reverse (Section~\ref{sec:extraction}, Figure~\ref{fig:extract}). We run $P^*$ coherently against Zhandry's compressed oracle, recover the committed masks from the sparse database, and project with $\sM$ onto accepting executions to obtain $\ket{\widehat{\alpha}} \in \im(\sM)$ with $\|\ket{\widehat{\alpha}}\|^2 \ge p - \negl(\lambda)$. The base extraction unitary $V_{\mathrm{ext}}$ prepares a uniform superposition over a stopping index $a \in [J + 1]$ (with $U_{>J+1} = I$), a copy $i \in [N]$, and one of the parallel-repetition witness registers $b$, and rewinds $P^*$ by $U_{>a}^\dagger$. It then removes the mask at the oracle inputs of $M$, inverts the qubit encoding on copy $i$, checks that the clock is $0$ and the ancillas are $\ket{0}$, and applies a coherent Marriott--Watrous witness verification step~\cite{MW} with success projector $P_{\mathrm{succ}}$.

Set $\sQ = V_{\mathrm{ext}}^\dagger P_{\mathrm{succ}} V_{\mathrm{ext}}$ and $\sB = \sM\sQ\sM$. Repeating failed attempts by alternating measurements of $\sQ$ with reflections about $\im(\sM)$ amplifies the extraction probability to $p - \negl(\lambda)$. The difficulty is the running time. A lower bound on average base extraction success alone does not bound the expected number of attempts, since an eigenstate of $\sB$ with a tiny eigenvalue $\mu > 0$ takes $\Theta(1/\mu)$ attempts (compare~\cite{VZ,KKR}). Applying our commutator decomposition to an arbitrary test vector $\ket{y} \in \im(\sM)$ gives the subspace extraction bound of Lemma~\ref{lem:dual}:
\[
  \bigl|\braket{y}{\widehat{\alpha}}\bigr| \le \poly(\lambda, J)\, \|\sQ\ket{y}\| + 2^{-\Omega(\lambda)} \|\ket{y}\|.
\]
Truncating the loop at a subexponential attempt bound $N_{\mathrm{att}}$, we evaluate Lemma~\ref{lem:dual} on the vector $\ket{y} \in \im(\sM)$ obtained by scaling each $\mu$-eigenspace component of $\ket{\widehat{\alpha}}$ by its truncated expected number of attempts. This gives $\bar{t} \le \poly(\lambda, J)\sqrt{\bar{t}} + \negl(\lambda)$ for the expected number of attempts $\bar{t}$, independent of $p$. Hence $\bar{t} = \poly(\lambda, J)$, and the truncation failure probability is at most $\bar{t}/N_{\mathrm{att}} = \negl(\lambda)$, without ever estimating $p$ (Lemma~\ref{lem:rewind}).

\paragraph{Extraction in strict polynomial time and simulation extractability.}
On fixed statements, we remove rewinding within the extraction subroutine by adding one extra oracle bit for each history-state copy, evaluated on all codeword symbols of that copy (a \emph{full-copy} oracle bit; Section~\ref{sec:strict}, Appendix~\ref{app:strict}). Let $E_{\mathrm{acc}}$ and $E_{\mathrm{succ}}$ be the POVM elements on the prover's initial state for acceptance and for a successful one-shot straight-line extraction run, respectively. Three ingredients then give strict polynomial-time extraction:
\begin{enumerate}
  \item Any nonzero compressed-oracle database entry for a copy's full-copy oracle bit specifies all block inputs of that copy without knowing $M$, so one straight-line (non-rewinding) run locates and decodes a copy.
  \item Such a nonzero entry fixes that copy's sum-rank weight (including the full-copy bit) at its maximum, so its witness projector commutes with commutators from queries on other copies (Lemma~\ref{lem:strict-saturation}), giving $E_{\mathrm{acc}} \preceq \poly(\lambda, J)\, E_{\mathrm{succ}} + \negl(\lambda)\, I$ (Theorem~\ref{thm:strict-forward}).
  \item Interleaving coherent Marriott--Watrous value estimation~\cite{MW,Zha20,CMSZ} with each straight-line run keeps the outer alternating reflections aligned despite the non-commutativity of $E_{\mathrm{acc}}$ and $E_{\mathrm{succ}}$, amplifying extraction probability to $p - \negl(\lambda)$ in strict polynomial time (Theorem~\ref{thm:strict-amp}).
\end{enumerate}

Finally, our simulator programs $\FS$ only at commitment transcripts that uniquely determine all openings. Verifying any fresh accepting proof therefore queries $\FS$ at an unprogrammed input, giving simulation extractability, signatures of quantum knowledge, and bounded-use sEUF-CMA signatures with classical verification keys and signatures (Section~\ref{sec:applications}).
\par

\section{Preliminaries}\label{sec:prelims}

We fix notation, recall $\QMA$, $\SampBQP$, and the $\QROM$, and state our security definitions. Readers familiar with these preliminaries may skip to the compressed oracle (Section~\ref{sec:qrom}) and Section~\ref{sec:defs}.

Let $\lambda \in \N$ be the security parameter. We use standard notation for $\negl(\lambda)$, $\PPT$, and $\QPT$, write $[k] = \{1,\dots,k\}$ and $u \leftarrow S$ for uniform sampling from a finite set $S$, and take natural logarithms unless stated otherwise. We write $|x|$ for bit length, $\ket{z}$ for computational-basis states, and $\ket{s}_X = 2^{-t/2}\sum_{z \in \bits^t} (-1)^{s \cdot z}\ket{z}$ for Hadamard-basis states on $t$ qubits ($s \in \bits^t$). We write $\operatorname{wt}(s)$ for the Hamming weight of $s$ and define the \emph{sum-rank weight} $w(s)$~\cite{Mar17,BP25} in Section~\ref{sec:encoding}. The Pauli operators are $I, X, Y, Z$, and we write $\ket{\pm} = (\ket{0} \pm \ket{1})/\sqrt{2}$ and $\ket{\pm Y} = (\ket{0} \pm i\ket{1})/\sqrt{2}$ for the eigenstates of $X$ and $Y$.

We use standard Euclidean ($\|\ket{\psi}\|$), operator ($\|A\|$), and trace ($\|A\|_1$) norms (with trace distance $\frac{1}{2}\|\rho - \sigma\|_1$), Loewner order $A \succeq B$, spectral projectors $\Pi_S(A)$ of a Hermitian operator $A$ onto eigenvalues in $S \subseteq \R$ (with shorthand $\Pi_{\ge \alpha}(A), \Pi_{\le \alpha}(A), \Pi_{> \alpha}(A)$), and indicator functions $\ind\{\cdot\}$. Across $N$ copies, superscript $(i)$ denotes an operator on copy $i$. Throughout, $H$ denotes a local Hamiltonian, whereas $H_\alpha$ or $H_{i,t}$ denotes a sub-oracle of $\cO$ (Section~\ref{sec:qrom}). We omit $\otimes I$ on other registers in operator inequalities and operator norms (never in trace norms, which scale by register dimension).

\subsection{\texorpdfstring{$\BQP$, $\SampBQP$, and $\QMA$}{BQP, SampBQP, and QMA}}\label{sec:qma-prelim}

\begin{definition}[$\QMA$ and $\BQP$]\label{def:qma}
A promise problem $\mathsf{L} = (\mathsf{L}_{\mathrm{yes}}, \mathsf{L}_{\mathrm{no}})$ lies in $\QMA$ if there is a uniform family of polynomial-size circuits $\{V_x\}$ with ancilla-initialization isometry $J_x \colon \ket{\psi} \mapsto \ket{\psi} \otimes \ket{0 \cdots 0}_{\mathrm{anc}}$ and acceptance POVM element $E_x = J_x^\dagger V_x^\dagger (\proj{1}_{\mathrm{out}} \otimes I) V_x J_x$ such that every $x \in \mathsf{L}_{\mathrm{yes}}$ admits a witness $\sigma$ with $\Tr(E_x\sigma) \ge 2/3$, while every $x \in \mathsf{L}_{\mathrm{no}}$ satisfies $\|E_x\| \le 1/3$. The class $\BQP$ is the case with no witness register.
\end{definition}

An \emph{instance} (or \emph{statement}) $x$ is a \emph{yes-instance} (true statement) if $x \in \mathsf{L}_{\mathrm{yes}}$ and a \emph{no-instance} (false statement) if $x \in \mathsf{L}_{\mathrm{no}}$. Throughout, $|x| \le \lambda$ and $V_x$ is an oracle-free circuit over $\{\mathsf{H}, \mathsf{CNOT}, \mathsf{T}\}$. By witness-preserving amplification~\cite{MW} and Solovay--Kitaev~\cite{DN}, any $\QMA$ verifier over a fixed finite universal gate set with efficiently computable matrix entries compiles into $\{\mathsf{H}, \mathsf{CNOT}, \mathsf{T}\}$ with the same thresholds $2/3$ and $1/3$.

\begin{definition}[$\SampBQP$~\cite{Aar14,CLLW}]\label{def:sampbqp}
A sampling problem $\{\cD_x\}_{x \in \bits^*}$, where each $\cD_x$ is a distribution on $\bits^{n_{\mathrm{out}}(x)}$, belongs to $\SampBQP$ if there is a family of quantum circuits $\{C_{x,\varepsilon}\}$ generated uniformly in time $\poly(|x|, 1/\varepsilon)$ such that, for every $x \in \bits^*$ and $\varepsilon > 0$, measuring the $n_{\mathrm{out}}(x)$ designated output qubits of $C_{x,\varepsilon}\ket{0 \cdots 0}$ in the computational basis produces a distribution within total variation distance $\varepsilon$ of $\cD_x$.
\end{definition}

For a fixed oracle-free sampling circuit $C$ over $\{\mathsf{H}, \mathsf{CNOT}, \mathsf{T}\}$ acting on $\ket{0 \cdots 0}$ with $n_{\mathrm{out}} \ge 1$ output qubits, we write $\cD_C$ for both its exact output distribution and the diagonal state $\sum_y \cD_C(y) \proj{y}$. Throughout, $|C|$, $1/\varepsilon$, and the bit length of the rational parameter $\varepsilon \in (0, 1/2]$ are bounded by $\poly(\lambda)$, where $|C|$ is the description size of $C$ (counting its gates and wires).

\begin{remark}[Ideal Gates and Clock Preparation]\label{rem:impl}
We specify our honest prover and extractor circuits using ideal gates and implement them as follows.
\begin{itemize}
  \item \textbf{Gate synthesis.} We synthesize each constant-size unitary to accuracy $2^{-\lambda^2}$ over an inverse-closed universal gate set using Solovay--Kitaev~\cite{DN}. This changes completeness error, zero-knowledge distinguishing advantage, and extraction success probability by at most $\poly(\lambda)\, 2^{-\lambda^2}$ (suppressed below) without affecting soundness.
  \item \textbf{Exact clock preparation.} When compiling a verification or sampling circuit into a Feynman--Kitaev history state, we pad it with trailing identity gates so that its clock-register superposition can be prepared exactly without postselection. For the uniform clock of Section~\ref{sec:history}, we make $T + 1$ a power of two. For the weighted clock of Section~\ref{sec:samp-history} (with final-step weight $\mu = \sqrt{T}$), we make $T$ a power of four so that $T + \mu^2 = 2T$ is a power of two. In both cases, we prepare the clock superposition in binary using Hadamard gates (and one controlled layer for the weighted clock) and convert it reversibly to unary.
\end{itemize}
\end{remark}

\subsection{The Quantum Random Oracle Model}\label{sec:qrom}

\begin{definition}[Quantum Random Oracle Model ($\QROM$)]\label{def:qrom}
In the $\QROM$, a uniformly random function $\cO \colon \bits^* \to \bits$ is chosen once at the outset. Quantum algorithms query $\cO$ coherently using $O \colon \ket{z, b} \mapsto \ket{z, b \oplus \cO(z)}$, interleaved with arbitrary oracle-independent unitaries. Classical algorithms make classical queries $z \mapsto \cO(z)$.
\end{definition}

We derive independent random functions (\emph{sub-oracles}) from $\cO$ by canonical domain separation. A canonical injective encoding of the sub-oracle tag, public parameters, input string, and (for multi-bit outputs) output-bit index maps each sub-oracle query to a single-bit query to $\cO$. A cheating prover may query $\cO$ in arbitrary superposition across different sub-oracle domains and instances, and every single-bit query to $\cO$ counts toward its query bound $J$. Unless stated otherwise (as in Section~\ref{sec:preprocessing}), the prover's initial state and any entangled external reference are independent of $\cO$.

\paragraph{The compressed oracle.}
We use Zhandry's compressed oracle~\cite{Zha} for $\cO$. When we purify $\cO$ into a register of oracle qubits initialized to $\ket{+}$, every query is diagonal in the computational basis of that register and commutes with measuring it at the end. For single-bit entries, we use the \emph{compressed phase (Fourier) oracle} representation~\cite{Zha,DFMS22a}: in the Hadamard basis, a state $\ket{D}_X$ is indexed by a \emph{database} $D$, the finite set of inputs whose oracle qubit is in $\ket{-}$ (a \emph{nonzero entry}). A query on input $\ket{z}$ with answer qubit in $\ket{\hat b}_X$ applies Pauli $Z$ to the oracle qubit at $z$ when $\hat b = 1$ (mapping $\ket{D}_X \mapsto \ket{D \mathbin{\triangle} \{z\}}_X$) and acts as the identity when $\hat b = 0$. Hence $|D| \le J$ after $J$ queries from an oracle-independent state.

By~\cite[Section~4]{Zha}, the compressed-oracle simulator stores the database on a fixed-capacity register as a sorted list of at most $B_{\mathrm{cap}}$ entries and acts as the identity on overflow or invalid encodings, so each simulated query is an exact polynomial-time unitary involution. For grouped $\ell$-bit sub-oracle entries (used for commitments of length $\ell_{\mathrm{com}}$ in Section~\ref{sec:nizk}), we use Zhandry's \emph{compressed standard oracle} ($\mathsf{CStO}$) representation~\cite{Zha}: each unlisted entry holds an empty symbol $\diamond$ (playing the role of Zhandry's $\bot$ to avoid colliding with abort $\bot$), each non-$\diamond$ entry is a \emph{recorded entry}, and Zhandry's local decompression involution $\mathsf{StdDecomp}$ swaps $\ket{\diamond} \leftrightarrow \ket{+}^{\otimes \ell}$ and acts as the identity on the orthogonal complement of $\ket{+}^{\otimes \ell}$ in $\C^{2^\ell}$. The isometric truth-table embedding $\cI_{\mathrm{db}}$ applies $\mathsf{H}$ to every bit entry (mapping listed $\ket{1} \mapsto \ket{-}$ and unlisted $\ket{0} \mapsto \ket{+}$) and $\mathsf{StdDecomp}$ to every grouped entry (mapping unlisted $\ket{\diamond}$ to $\ket{+}^{\otimes \ell}$ in $\C^{2^\ell}$). For at most $B_{\mathrm{cap}}$ queries, $\cI_{\mathrm{db}}$ intertwines the compressed-oracle and purified-oracle query unitaries. To extract an oracle qubit into a fresh $\ket{0}$ qubit in the computational basis, we swap its Fourier-basis bit out of the database and apply $\mathsf{H}$, which cannot increase the number of nonzero entries and never causes overflow.

\begin{lemma}[Reprogramming a Rarely Queried Set~\cite{BBBV}]\label{lem:reprogram}
Consider a quantum algorithm run from the same initial state (possibly entangled with a reference system) against two coupled oracles $\cO$ and $\cO'$ agreeing outside a random subset $S$ of inputs. Suppose that, immediately before each of its $J$ quantum queries against $\cO$, the expected query magnitude on $S$ is at most $p$. Then the expected trace distance between the final joint states of the algorithm and its reference system under $\cO$ and $\cO'$ is at most $2J\sqrt{p}$.
\end{lemma}
This follows from the hybrid argument of~\cite{BBBV} and Jensen's inequality.

\subsection{Security Definitions}\label{sec:defs}

\begin{definition}[Publicly Verifiable Non-Interactive Classical Argument]\label{def:arg}
A publicly verifiable non-interactive classical argument for $\mathsf{L} = (\mathsf{L}_{\mathrm{yes}}, \mathsf{L}_{\mathrm{no}}) \in \QMA$ in the $\QROM$ consists of:
\begin{itemize}
  \item A uniform $\QPT$ prover $P^{\cO}(1^\lambda, x, \sigma^{\otimes K_w})$ taking $K_w = \poly(\lambda)$ witness copies ($K_w = 0$ for $\BQP$) and outputting a classical proof $\pi$ or an abort symbol $\bot$.
  \item A deterministic classical polynomial-time verifier $V^{\cO}(1^\lambda, x, \pi) \in \bits$ rejecting $\pi = \bot$.
\end{itemize}
With $E_x$ from Definition~\ref{def:qma}, we require:
\begin{itemize}
  \item \textbf{Completeness ($\epsilon_{\mathrm{comp}}$).} For every $x \in \mathsf{L}_{\mathrm{yes}}$ with $|x| \le \lambda$ and every witness $\sigma$ with $\Tr(E_x \sigma) \ge 2/3$,
  \[
    \Pr_{\cO, P}\bigl[V^{\cO}(1^\lambda, x, P^{\cO}(1^\lambda, x, \sigma^{\otimes K_w})) = 1\bigr] \ge 1 - \epsilon_{\mathrm{comp}}(\lambda).
  \]
  \item \textbf{Adaptive $J$-query soundness ($\epsilon_{\mathrm{snd}}$).} For every quantum prover $P^*$ (even computationally unbounded between queries) making at most $J$ adaptive queries to $\cO$ from an oracle-independent initial state,
  \[
    \Pr_{\substack{\cO \\ (x, \pi) \leftarrow (P^*)^{\cO}(1^\lambda)}}\bigl[x \in \mathsf{L}_{\mathrm{no}} \wedge |x| \le \lambda \wedge V^{\cO}(1^\lambda, x, \pi) = 1\bigr] \le \epsilon_{\mathrm{snd}}(\lambda).
  \]
\end{itemize}
The argument satisfies \emph{classical soundness} if, on every fixed $x$ (including $x \in \mathsf{L}_{\mathrm{yes}}$), any computationally unbounded classical prover making $\poly(\lambda)$ queries is accepted with probability $\negl(\lambda)$.
\end{definition}

\begin{definition}[Adaptive Multi-Theorem Zero Knowledge in the Programmable $\QROM$]\label{def:nizk}
A publicly verifiable non-interactive classical argument $(P, V)$ for $\mathsf{L} \in \QMA$ with $\epsilon_{\mathrm{comp}} = \negl(\lambda)$ satisfies \emph{adaptive multi-theorem zero knowledge in the programmable $\QROM$} if there is a classical $\PPT$ simulator $\Sim^{\cO}(1^\lambda, x)$ such that:
\begin{enumerate}
  \item On input $(1^\lambda, x)$, $\Sim^{\cO}$ outputs a simulated proof $\pi$ together with a programming pair $(\theta, e)$ specifying a single input $\theta$ of a designated sub-oracle and an output string $e \in \bits^{O(\lambda)}$.
  \item Consider any quantum distinguisher $\sD$ initialized independently of $\cO$ (whose internal state may be entangled with the witness registers it submits). Suppose $\sD$ makes $\poly(\lambda)$ quantum queries to the current oracle (with subsequent quantum queries answered coherently using the updated oracle) and adaptively issues $n_{\mathrm{req}} = \poly(\lambda)$ sequential proof requests $(x_1, \mathsf{W}_1), \dots, (x_{n_{\mathrm{req}}}, \mathsf{W}_{n_{\mathrm{req}}})$ with $|x_i| \le \lambda$. We compare two experiments, writing $\sD^{\cO}_{\mathrm{real}}(1^\lambda)$ and $\sD^{\cO}_{\mathrm{sim}}(1^\lambda)$ for $\sD$'s output bit in each:
  \begin{itemize}
    \item $\sD_{\mathrm{real}}$: on request $(x_i, \mathsf{W}_i)$, the honest prover $P^{\cO}(1^\lambda, x_i, \cdot)$ is run on register $\mathsf{W}_i$, and $\sD$ receives the resulting proof.
    \item $\sD_{\mathrm{sim}}$: on request $(x_i, \mathsf{W}_i)$, $\mathsf{W}_i$ is discarded, $\sD$ receives $\pi_i$ from $(\pi_i, \theta_i, e_i) \leftarrow \Sim^{\cO}(1^\lambda, x_i)$, and the designated sub-oracle is updated by setting its value at $\theta_i$ to $e_i$ (overwriting any previous entry on a collision).
  \end{itemize}
  Then
  \[
    \Bigl|\Pr\bigl[\sD^{\cO}_{\mathrm{real}}(1^\lambda) = 1\bigr] - \Pr\bigl[\sD^{\cO}_{\mathrm{sim}}(1^\lambda) = 1\bigr]\Bigr| \le \sum_{i=1}^{n_{\mathrm{req}}} p_{\mathrm{abort}, i} + \negl(\lambda),
  \]
  where $p_{\mathrm{abort}, i}$ is the honest prover's abort probability on the $i$-th request in $\sD_{\mathrm{real}}$.
\end{enumerate}
We further require that whenever each $\mathsf{W}_i$ has reduced state $\sigma_i^{\otimes K_w}$ for a valid witness $\sigma_i$ of $x_i \in \mathsf{L}_{\mathrm{yes}}$ (even if $\mathsf{W}_i$ is entangled with $\sD$'s internal state), each $p_{\mathrm{abort}, i}$ is $\negl(\lambda)$, so the distinguishing advantage is $\negl(\lambda)$.
\end{definition}

\begin{definition}[Extractor Access in the $\QROM$]\label{def:ext}
In an \emph{argument of quantum knowledge} (a proof system equipped with a quantum extractor that recovers a witness from any succeeding prover) in the $\QROM$, a quantum knowledge extractor $\Ext$ for a unitary prover $P^*$ making $J$ queries on qubit width $w$ (with standard circuit size $|P^*|$ on an explicit circuit) operates as follows:
\begin{enumerate}
  \item It receives black-box access to $P^*$'s inter-query unitaries $U_0, \dots, U_J$, their inverses, and their controlled versions (all efficiently implementable from any explicit unitary circuit for $P^*$).
  \item It receives one copy of $P^*$'s initial quantum state $\sigma_{\mathrm{adv}}$ (comprising all workspace registers not initialized to a fixed basis state), without access to any external reference entangled with $\sigma_{\mathrm{adv}}$.
  \item It initializes all simulation ancillas to $\ket{0}$ and answers $P^*$'s queries internally using a simulated quantum oracle register, without querying an external oracle.
\end{enumerate}
The extractor $\Ext$ outputs a quantum witness state or $\bot$ (treated as rejected by the verifier). Black-box extractor complexity counts oracle calls to $U_0, \dots, U_J$, their inverses, and controlled versions plus residual time; a bound of $\poly(\lambda, J, w)$ on both automatically gives runtime $\poly(\lambda, |P^*|)$ on any explicit circuit $P^*$.
\end{definition}

\begin{definition}[One-Message Classical Argument for Sampling]\label{def:sampling}
A \emph{one-message classical argument for sampling} in the $\QROM$ consists of three algorithms:
\begin{itemize}
  \item A uniform $\QPT$ prover $P^{\cO}(1^\lambda, C, \varepsilon)$ outputting a classical proof $\pi$.
  \item A deterministic classical polynomial-time public verifier $V^{\cO}(1^\lambda, C, \varepsilon, \pi) \in \bits$.
  \item A classical polynomial-time output-selection algorithm that, when $V^{\cO}$ accepts, computes $Y \in \bits^{n_{\mathrm{out}}}$ from $\pi$ and fresh public coins (independent uniform random bits) using classical queries to $\cO$, and outputs $\bot$ on rejection.
\end{itemize}
We require:
\begin{itemize}
  \item \textbf{Completeness ($\epsilon_{\mathrm{comp}}$).} The honest proof is accepted by $V^{\cO}$ with probability at least $1 - \epsilon_{\mathrm{comp}}$.
  \item \textbf{Soundness ($\varepsilon, \epsilon_{\mathrm{snd}}$ against $J$ queries).} Consider any quantum prover making at most $J$ adaptive queries to $\cO$ from an oracle-independent initial state. This state may be entangled with an external quantum reference $\cR$ on which the prover never acts (and which is disjoint from the registers holding $\pi$, $\cO$, and the fresh public coins). Let $\omega_{Y\cR}$ denote the subnormalized joint state of $(Y, \cR)$ restricted to acceptance and averaged over $\cO$ and the fresh public coins. Then
  \begin{equation}\label{eq:samp-goal}
    \frac{1}{2} \bigl\| \omega_{Y\cR} - \cD_C \otimes \omega_{\cR} \bigr\|_1 \le \varepsilon\, p + \epsilon_{\mathrm{snd}},
  \end{equation}
  where $p = \Tr(\omega_{Y\cR})$ is the acceptance probability and $\omega_{\cR} = \Tr_Y(\omega_{Y\cR})$.
\end{itemize}
\end{definition}

\begin{remark}[Scope of Oracle-Averaged Sampling Soundness]\label{rem:samp-scope}
For a fixed oracle $\cO$ and accepted proof $\pi$, the output-selection algorithm picks $Y$ from only a small candidate set, which cannot approximate a high-entropy distribution $\cD_C$. Thus~\eqref{eq:samp-goal} averages over $\cO$ and the fresh public coins (excluding them and $\pi$ from $\cR$). Equivalently, it bounds the advantage of distinguishing tests on $(Y, \cR)$ chosen independently of $\cO$.
\end{remark}

\begin{lemma}[Trace Distance of Classical-Quantum States]\label{lem:block-td}
Let $\omega = \sum_y \proj{y} \otimes \omega_y$ and $\omega' = \sum_y \proj{y} \otimes \omega'_y$ be classical-quantum positive semidefinite operators of equal trace. Then
\[
  \frac{1}{2}\,\|\omega - \omega'\|_1 = \max_{\Gamma} \Tr\bigl(\Gamma(\omega - \omega')\bigr),
\]
where the maximum ranges over block-diagonal operators $\Gamma = \sum_y \proj{y} \otimes \Gamma_y$ with $0 \preceq \Gamma_y \preceq I$, attained at $\Gamma_y = \Pi_{\ge 0}(\omega_y - \omega'_y)$.
\end{lemma}
This applies Helstrom's theorem blockwise to $\omega - \omega'$. When $\omega$ and $\omega'$ are averaged over $\cO$, the maximizing $\{\Gamma_y\}$ are oracle-independent, so bounding $\Tr(\Gamma(\omega - \omega'))$ over oracle-independent $\{\Gamma_y\}$ bounds $\frac{1}{2}\|\omega - \omega'\|_1$ without depending on $\dim(\cR)$ or discretizing tests on $\cR$.
\par

\section{Testing Local Hamiltonians with One Measurement}\label{sec:testing}

Without the random oracle or any code, we construct a classical test on one computational-basis measurement that checks whether an encoded state has low local-Hamiltonian energy. We first reduce a $\QMA$ verifier to a local $\{I, X, Z\}$-Hamiltonian with real coefficients and energy at least an inverse polynomial on states orthogonal to valid time-zero witnesses (Section~\ref{sec:history}), and encode each qubit into a four-qubit trine block so one measurement estimates both $X$ and $Z$ (Section~\ref{sec:encoding}). Our main technical result is Theorem~\ref{thm:energy-test} (Section~\ref{sec:threebit}). It proves that low sum-rank weight states without a valid witness pass the $N$-copy test only with exponentially small amplitude, and Section~\ref{sec:raw} converts this low-weight overlap bound into adaptive $\QROM$ soundness.
\par

\subsection{Reduction to a Local \texorpdfstring{$\{I, X, Z\}$}{\{I, X, Z\}}-Hamiltonian}\label{sec:history}

\subsubsection{Real-Valued Verification Circuits}\label{sec:real-circuits}

Since our trine encoding estimates only Pauli $X$ and $Z$, we eliminate complex gates using the real-amplitude simulation of Kalai, Khurana, and Raizes~\cite[Appendix~C and Section~7.1]{KKR}. We adjoin one auxiliary \emph{conjugation qubit} encoding the imaginary phase and replace each $\mathsf{T}$ gate on a wire $q$ by $\mathsf{CZ}$ followed by controlled-$\mathsf{H}$, both controlled on $q$ and targeting that qubit. Since $\mathsf{H}Z\ket{\mp Y} = e^{\pm i\pi/4}\ket{\mp Y}$, the resulting real-valued circuit acts as $V_x$ on $\ket{-Y}$ and as its entrywise conjugate $\overline{V}_x$ on $\ket{+Y}$. For $\BQP$ and sampling, initializing the conjugation qubit in $\ket{0} = (\ket{-Y} + \ket{+Y})/\sqrt{2}$ leaves the computational-basis output distribution unchanged. For $\QMA$, the honest prover appends $\ket{-Y}$ to each witness copy, while on a no-instance the acceptance probability remains at most $1/3$ on both the $\ket{-Y}$ and $\ket{+Y}$ subspaces. During extraction, measuring the conjugation qubit in $\{\ket{-Y}, \ket{+Y}\}$ produces a \emph{conjugation bit} recording whether the extracted state is accepted by $V_x$ or $\overline{V}_x$~\cite{KKR}. Every gate in this circuit (as well as the Toffoli gates used in the amplified circuit below) is real symmetric and applies a single-qubit gate in $\{\mathsf{H}, X, Z\}$ controlled on at most two wires in the computational basis. Each gate therefore expands as a real linear combination of tensor products of $\{I, X, Z\}$ with no Pauli $Y$ factor, and so does the resulting Feynman--Kitaev Hamiltonian (Appendix~\ref{app:hist}).

\subsubsection{Local Hamiltonian Construction}\label{sec:clock}

From here on, $V_x$ denotes this real-valued circuit with acceptance POVM element $E_x$ (Definition~\ref{def:qma}). To push the honest history-state energy below the $\Omega(1/T^2)$ Feynman--Kitaev gap, we let $C_{x, k}$ run $V_x$ in parallel on $k$ witness registers, check that at least a $3/5$ fraction accept, and pad its gate count $T(k)$ with identity gates so $T(k) + 1$ is a power of two (Remark~\ref{rem:impl}). We pick a power of two $\ell_0 = \Theta(\log |V_x|)$ large enough that $C_x = C_{x, \ell_0}$ and $T = T(\ell_0)$ satisfy
\begin{equation}\label{eq:ell0}
  e^{-2\ell_0 / 225} \le \frac{c_{\mathrm{amp}}}{(T + 1)^3}
\end{equation}
for a small universal constant $c_{\mathrm{amp}} > 0$ (Appendix~\ref{app:ham}). By Hoeffding's inequality, the left-hand side bounds the rejection probability on $\ell_0$ valid witnesses. Write $J_0$ for the ancilla-initialization isometry of $C_x$, $E_{C_x}$ for its acceptance POVM element, and $\Pi_{\ge 1/2} = \Pi_{\ge 1/2}(E_{C_x})$. We round the Pauli coefficients of the unary-clock Feynman--Kitaev Hamiltonian $H_{\mathrm{FK}}$~\cite{KSV} to rationals of polynomial bit length (Appendix~\ref{app:ham}) to obtain an $m$-qubit local Hamiltonian $H = \sum_\ell h_\ell P_\ell$. The construction is standard except for item~(3) below, which bounds the energy of every state orthogonal to valid time-zero witnesses (reducing to the usual $H \succeq bI$ bound on no-instances).

\begin{lemma}[$\{I, X, Z\}$ Local Hamiltonian]\label{lem:ham}
Given $x$ and $C_x$ as above, we can construct in polynomial time an $m$-qubit local Hamiltonian $H = \sum_\ell h_\ell P_\ell$ with $m = \poly(|V_x|) = \poly(\lambda)$ and inverse-polynomial rational thresholds $0 < a < b$, given explicitly by
\[
  b_0 = \frac{1}{100(T+1)^2}, \qquad a = \frac{b_0}{4}, \qquad b = \frac{b_0}{2},
\]
such that the following hold.
\begin{enumerate}
  \item Each term $P_\ell = \bigotimes_{j=1}^m P_{\ell, j} \in \{I, X, Z\}^{\otimes m}$ acts nontrivially on at most $k_0 = 6$ qubits, and each coefficient $h_\ell$ is a rational number of polynomial bit length.
  \item The threshold projector $\Pi_{\ge 1/2} = \Pi_{\ge 1/2}(E_{C_x})$ satisfies
  \begin{equation}\label{eq:slots}
    \Pi_{\ge 1/2} \preceq \sum_{j=1}^{\ell_0} \Pi_{\ge 7/12}\bigl(E_x^{(j)}\bigr),
  \end{equation}
  where $E_x^{(j)}$ acts as $E_x$ on the $j$-th witness register and as the identity on the remaining $\ell_0 - 1$ registers. In particular, $\Pi_{\ge 1/2} = 0$ on no-instances.
  \item Let $G_0 = \proj{0^T} \otimes J_0 \Pi_{\ge 1/2} J_0^\dagger$ be the time-zero witness projector (where $\ket{0^T}$ is the time-$0$ unary clock state). Then
  \begin{equation}\label{eq:ham-gap}
    (I - G_0) H (I - G_0) \succeq b(I - G_0).
  \end{equation}
  \item Given $\sigma^{\otimes \ell_0}$ with $\Tr(E_x \sigma) \ge 2/3$ (and no witness input on a $\BQP$ yes-instance), a uniform polynomial-size quantum circuit prepares a state $\sigma_{\mathrm{hist}}$ with $\Tr(H \sigma_{\mathrm{hist}}) \le a$.
\end{enumerate}
\end{lemma}

The $7/12$ threshold in item~(2) is used by the witness filter of Section~\ref{sec:filter}, while power-of-two $\ell_0$ enables uniform register sampling in Appendix~\ref{app:strict}. Note that item~(3) applies even on nonzero clock steps $1, \dots, T$, as extraction requires (Section~\ref{sec:extraction}). We prove Lemma~\ref{lem:ham} in Appendix~\ref{app:ham} from Hoeffding's inequality and Lemma~\ref{lem:hist-witness}.
\par

\subsection{The Four-Qubit Trine Encoding}\label{sec:encoding}

To estimate every $\{I, X, Z\}$ term of $H = \sum_\ell h_\ell P_\ell$ (Lemma~\ref{lem:ham}) from one measurement, we encode each qubit into four oracle bits whose allowed outcomes give unbiased estimators of $X$ and $Z$ and make the encoded states the gapped ground space of the sum-rank weight (Section~\ref{sec:ov-obstruction}). Each block queries four linearly dependent inputs $y_1, y_1, y_2, y_1 + y_2$ from two codeword symbols $(y_1, y_2)$ (Figure~\ref{fig:block}), with query vectors $e_1 = e_2 = (1, 0)$, $e_3 = (0, 1)$, and $e_4 = (1, 1)$ in $\Ftwo^2$. Here repeating $y_1$ separates the three allowed outcomes on bits $1, 2$, while $y_1 + y_2$ creates a positive off-diagonal entry in the weight operator. The sum-rank weight of a Hadamard-basis string $s \in \bits^4$ and its Hadamard-diagonal operator $f$ are
\[
  w(s) = \dim\operatorname{span}_{\Ftwo}\{e_t : s_t = 1\} = \min\bigl\{2,\, \max(s_1, s_2) + s_3 + s_4\bigr\}, \qquad
  f = \sum_{s \in \bits^4} w(s)\, \proj{s}_X .
\]

\begin{protosketch}{Summary}{The Four-Qubit Trine Encoding}
\begin{itemize}
  \item \textbf{Allowed outcomes.} We fix $R = \{0000, 1010, 0101\}$ with allowed subspace $\mathcal{H}_R = \operatorname{span}\{\ket{z} : z \in R\}$ and computational-basis projector $\Pi_R = \sum_{z \in R} \proj{z}$.
  \item \textbf{Projected weight operator.} In the ordered basis $\{\ket{0000}, \ket{1010}, \ket{0101}\}$ of $\mathcal{H}_R$, the projected weight operator $f_R = \Pi_R f \Pi_R$ has the $3 \times 3$ matrix
  \[
    f_R = \frac{1}{16} \begin{pmatrix} 25 & -1 & -1 \\ -1 & 25 & 1 \\ -1 & 1 & 25 \end{pmatrix},
  \]
  with spectral decomposition
  \begin{equation}\label{eq:enc-block}
    \Pi_R f \Pi_R = \frac{3}{2}\,\Pi_R + g\,\proj{v},
    \qquad g = \frac{3}{16},
    \qquad \ket{v} = \frac{\ket{0000} - \ket{1010} - \ket{0101}}{\sqrt{3}}.
  \end{equation}
  \item \textbf{Encoding isometry.} We define the real isometry $U \colon \C^2 \to (\C^2)^{\otimes 4}$ with image in $\mathcal{H}_R$ by
  \[
    U\ket{0} = \frac{2\ket{0000} + \ket{1010} + \ket{0101}}{\sqrt{6}}, \qquad
    U\ket{1} = \frac{\ket{1010} - \ket{0101}}{\sqrt{2}}.
  \]
  We call $U$ the \emph{trine encoding}. It maps $\C^2$ onto the two-dimensional weight-$3/2$ ground space $\im(U) = \ket{v}^\perp \cap \mathcal{H}_R$.
  \item \textbf{Classical Pauli estimators.} We define $d_I \equiv 1$ on $R$, and $d_X, d_Z \colon R \to \R$ by
  \[
    \begin{aligned}
      d_X(0000) &= 0, &\quad d_X(1010) &= \sqrt{3}, &\quad d_X(0101) &= -\sqrt{3}, \\
      d_Z(0000) &= 2, &\quad d_Z(1010) &= -1,       &\quad d_Z(0101) &= -1,
    \end{aligned}
  \]
  and for each $P \in \{I, X, Z\}$, we let $\widetilde{P} = \sum_{z \in R} d_P(z)\,\proj{z}$ be the corresponding computational-basis diagonal operator (vanishing outside $\mathcal{H}_R$).
\end{itemize}
\end{protosketch}

\paragraph{Verifying the spectral gap.}
We group the four bits by their oracle input into three \emph{coordinate classes} (bits $1, 2$ for $y_1$, bit $3$ for $y_2$, and bit $4$ for $y_1 + y_2$) and define the Hadamard-basis projectors
\[
  \Pi^+_1 = \proj{++} \otimes I \otimes I, \qquad
  \Pi^+_2 = I^{\otimes 2} \otimes \proj{+} \otimes I, \qquad
  \Pi^+_3 = I^{\otimes 3} \otimes \proj{+}.
\]
By inclusion--exclusion over these three coordinate classes (Section~\ref{sec:ov-obstruction}),
\[
  f = 2I - \Pi^+_1 \Pi^+_2 - \Pi^+_1 \Pi^+_3 - \Pi^+_2 \Pi^+_3 + \Pi^+_1 \Pi^+_2 \Pi^+_3.
\]
From this expansion, we read off the computational-basis matrix elements of $f$ for all $z, z' \in \bits^4$:
\[
  \bra{z} f \ket{z'}
  = 2\,\delta_{z, z'} - \frac{1}{8}\,\delta_{z_4, z'_4} - \frac{1}{8}\,\delta_{z_3, z'_3}
    - \frac{1}{4}\,\delta_{(z_1, z_2), (z'_1, z'_2)} + \frac{1}{16}.
\]
Every distinct pair in $R$ differs on $(z_1, z_2)$, while $(0000, 1010)$ agrees on bit~$4$, $(0000, 0101)$ agrees on bit~$3$, and $(1010, 0101)$ agrees on no class. For this last pair, nothing cancels the $+1/16$ term, which becomes a positive off-diagonal entry of $f_R$. Thus $f_R$ is non-stoquastic in the computational basis, and the Perron--Frobenius obstruction of Section~\ref{sec:ov-obstruction} does not apply. Direct evaluation of $\bra{z} f \ket{z'}$ on $R$ gives $f_R$ and its spectral decomposition~\eqref{eq:enc-block}.

Since $U\ket{0}$ and $U\ket{1}$ are orthonormal and orthogonal to $\ket{v}$, we have $\Pi_R = U U^\dagger + \proj{v}$, and~\eqref{eq:enc-block} gives
\begin{equation}\label{eq:enc-weight}
  U^\dagger f U = \frac{3}{2}\, I , \qquad
  \Pi_R\Bigl(f - \frac{3}{2}\, I\Bigr)\Pi_R = g\bigl(\Pi_R - U U^\dagger\bigr).
\end{equation}

\paragraph{Trine POVM and Pauli estimators.}
Measuring an encoded block in the computational basis induces the symmetric trine POVM~\cite{PW91} (Figure~\ref{fig:threebit}(b)):
\[
  U^\dagger \proj{z} U = \frac{2}{3}\proj{\psi_z} \qquad (z \in R),
\]
where the three unit vectors
\[
  \ket{\psi_{0000}} = \ket{0}, \qquad
  \ket{\psi_{1010}} = \frac{\ket{0} + \sqrt{3}\ket{1}}{2}, \qquad
  \ket{\psi_{0101}} = \frac{\ket{0} - \sqrt{3}\ket{1}}{2}
\]
have Bloch vectors at mutual angles $120^\circ$ in the $(X, Z)$ plane. In particular, outcome $0000$ induces the POVM element
\begin{equation}\label{eq:enc-zero}
  U^\dagger \proj{0000}\, U = \frac{2}{3}\, \proj{0},
\end{equation}
which is used to demonstrate witness leakage in Protocol~\ref{proto:raw} (Section~\ref{sec:leak}) and to read out heralded copies in our sampling protocol (Section~\ref{sec:sampling}). A direct calculation from these three POVM elements confirms that
\begin{equation}\label{eq:enc-pauli}
  U^\dagger \widetilde{P}\, U = P \qquad \text{for every } P \in \{I, X, Z\},
\end{equation}
with $|d_P(z)| \le 2$ for all $z \in R$.

\paragraph{Necessity of four oracle bits.}
To estimate both $X$ and $Z$, the projected diagonal operators on the ground space must not commute. The next proposition shows that three oracle bits in a block never allow this, over any field.

\begin{proposition}[Necessity of Four Oracle Bits]\label{rem:four-bits}
For any three query vectors $e_1, e_2, e_3$ in a vector space over any field (allowing $e_t = 0$), let $f = \sum_{s \in \bits^3} (\dim\operatorname{span}\{e_t : s_t = 1\})\,\proj{s}_X$. For every nonempty $R \subseteq \bits^3$, if $\Pi_R f \Pi_R$ on $\mathcal{H}_R$ has a two-dimensional ground space $\mathcal{G}$ with orthogonal projector $\Pi_{\mathcal{G}}$, then all projected diagonal operators $\{\Pi_{\mathcal{G}}\diag(d)\Pi_{\mathcal{G}} : d \colon R \to \R\}$ commute pairwise.
\end{proposition}

We prove Proposition~\ref{rem:four-bits} in Appendix~\ref{app:four-bits} using the Perron--Frobenius theorem and a Gram-matrix bound.

\begin{remark}[Necessity of Coherence and Real Gates]\label{rem:coherent}
Every computational-basis state $\ket{z}$ of a trine block has weight $\bra{z} f \ket{z} = 25/16$, whereas every encoded state has expected weight $3/2$ by~\eqref{eq:enc-weight}. Computational-basis dephasing removes all off-diagonal couplings in $f_R$ (both $-1/16$ and $+1/16$) and raises the expected weight on $n$ blocks from $3n/2$ to $25n/16$. This exceeds the weight bound $K + 2\rho n = (\frac{3}{2} + o(1))n$ of Section~\ref{sec:overlap} by $\Omega(n)$, so quantum coherence is indispensable. Moreover, since $|R| = 3$ and $U$ is real, the effective observables $U^\dagger \diag(d) U$ span only $\operatorname{span}_{\R}\{I, X, Z\}$ (omitting Pauli $Y$), which is why Section~\ref{sec:history} introduces the conjugation qubit. The duplicated vector in $\Ftwo^2$, the choice of $R$ up to symmetry, and the orthonormal basis of $\im(U)$ are arbitrary conventions.
\end{remark}
\par

\subsection{The Energy Test and Its Low-Weight Overlap Bound}\label{sec:threebit}

We now extend the trine encoding to an $N$-copy energy test and prove its completeness and low-weight overlap bound (Theorem~\ref{thm:energy-test}). For independent classical samples, the low-weight overlap bound would be a Chernoff bound. However, a prover may entangle all $N$ copies, and the two thresholded operators, the total sum-rank weight $F_N$ and scaled energy estimator $\widehat{H}_N$, do not commute. Even so, exponential moments factor the multi-copy norm across copies (Section~\ref{sec:cutoff}), and what remains is a single-copy spectral gap for $F + \widehat{H}$ (Lemma~\ref{lem:single-gap}).

\subsubsection{Classical Energy Estimator}\label{sec:test-single}

Let $B_H = \bigl\lceil \max\{1,\, 2^{k_0}\sum_\ell |h_\ell|\}\bigr\rceil$. Since $H_{\mathrm{FK}}$ has $O(m)$ local terms of bounded norm and $k_0 = 6$, we have $B_H = O(m)$, and by definition $b < 1 \le B_H$. For each allowed single-copy string $z = (z_1, \dots, z_m) \in R^m$, we define the classical energy estimator $\widetilde{H}(z)$, the scaled energy estimator $\widehat{H}(z)$, and the scaling factor $\eta$ by
\[
  \widetilde{H}(z) = \sum_\ell h_\ell \prod_{j=1}^m d_{P_{\ell, j}}(z_j), \qquad
  \widehat{H}(z) = \eta\, \widetilde{H}(z), \qquad
  \eta = \frac{g(b - a)}{8 B_H^2}.
\]
We also write $\widetilde{H} = \sum_\ell h_\ell \bigotimes_{j=1}^m \widetilde{P}_{\ell, j}$ and $\widehat{H} = \eta\widetilde{H}$ for the computational-basis diagonal operators vanishing outside $\im(\Pi_R^{\otimes m})$. Since $|d_P(z)| \le 2$, we have $\|\widetilde{H}\| \le B_H$ and $\|\widehat{H}\| \le \eta B_H \le g/8$. We take $\eta$ small because an unencoded component can lower $\widetilde{H}$ linearly in its norm, whereas the weight gap $g$ penalizes it quadratically (Lemma~\ref{lem:single-gap}(ii)). On one $4m$-qubit copy, we set
\[
  F = \sum_{j=1}^m f_j, \qquad
  \Pi = \Pi_R^{\otimes m}, \qquad
  U_m = U^{\otimes m}, \qquad
  \Pi_{\mathrm{enc}} = U_m U_m^\dagger,
\]
where $f_j$ denotes $f$ acting on block $j$, so $U_m^\dagger \widetilde{H} U_m = H$ and $U_m^\dagger F U_m = \kappa I$ for $\kappa = 3m/2$ by~\eqref{eq:enc-weight} and~\eqref{eq:enc-pauli}. We define the single-copy combined threshold $\tau_{\mathrm{E}}$ (for $F + \widehat{H}$) and gap parameter $\rho$ by
\[
  \tau_{\mathrm{E}} = \kappa + \eta a + \frac{\eta(b - a)}{2}, \qquad
  \rho = \frac{\eta(b - a)}{16m},
\]
so $\tau_{\mathrm{E}}$ lies $8\rho m = \eta(b - a)/2$ above the honest bound $\kappa + \eta a$ and $4\rho m$ below the no-witness lower bound of Lemma~\ref{lem:single-gap}(iii). For sufficiently small $c_{\mathrm{amp}}$ in~\eqref{eq:ell0}, $T$ is large enough that $\rho \le \rho m = O(T^{-4})$ meets the small-constant bound~\eqref{code:regime} of Section~\ref{sec:interface}. Finally, set $G_{\mathrm{wit}} = U_m G_0 U_m^\dagger \preceq \Pi_{\mathrm{enc}} \preceq \Pi$ (the single-copy encoded witness projector) and $\Pi_\perp = \Pi - G_{\mathrm{wit}}$. Since $\widehat{H}(z) \in \Q(\sqrt{3})$ has rational coordinates (in the basis $\{1, \sqrt{3}\}$) of polynomial bit length, the verifier can test threshold inequalities on sums of $\widehat{H}(z_i)$ exactly.

\subsubsection{Energy-Test Predicate and Main Bound}\label{sec:overlap}

Across $N \ge 1$ copies, we define the total sum-rank weight operator $F_N = \sum_{i=1}^N F^{(i)}$, the total scaled energy $\widehat{H}_N = \sum_{i=1}^N \widehat{H}^{(i)}$, and the shorthand $\Pi_{\le w_0} = \Pi_{\le w_0}(F_N)$ for any real threshold $w_0$. Definition~\ref{def:cutoff} allows an external quantum reference $\cR$ (for Section~\ref{sec:sampling}) and a subset $S \subseteq [N]$ of at most one excluded copy (used in Section~\ref{sec:strict} during extraction). For $\BQP$, $S = \varnothing$ and $\cR$ is trivial.

\begin{definition}[Tests and Low-Weight Overlap Bounds]\label{def:cutoff}
Fix on one copy a computational-basis diagonal projector $\Pi$, a Hadamard-diagonal operator $F$, and a projector $G_{\mathrm{wit}}$. A \emph{test} on $N \ge 1$ copies (possibly with an external quantum reference register $\cR$) is a fixed (oracle-independent) block-diagonal projector
\[
  Q = \sum_z \proj{z} \otimes Q_z \preceq \Pi^{\otimes N} \otimes I_{\cR},
\]
where each $Q_z$ is a projector on $\cR$. When $\cR$ is trivial, $Q \preceq \Pi^{\otimes N}$ is diagonal in the computational basis.

Given an integer $m \ge 1$ (the number of blocks in one copy), $n = mN$, and real parameters $K, \rho$, we set
\[
  \Pi_{\mathrm{cut}} = \Pi_{\le K + 2\rho n}(F_N), \qquad
  G_{\perp, S} = \prod_{i \notin S} \bigl(I - G_{\mathrm{wit}}^{(i)}\bigr)
  \quad (S \subseteq [N]).
\]
We say that $Q$ has \emph{low-weight overlap bound} $\epsilon_*$ if
\begin{equation}\label{eq:cutoff}
  \bigl\|\Pi_{\mathrm{cut}}\, G_{\perp, S}\, Q\bigr\| \le \epsilon_* \qquad \text{for every } S \subseteq [N] \text{ with } |S| \le 1 .
\end{equation}
\end{definition}

Thus any state of sum-rank weight at most $K + 2\rho n$ passes $Q$ with amplitude at most $\epsilon_*$, up to its overlap with encoded witnesses outside $S$ (Lemma~\ref{lem:cutoff-vectors}). On no-instances, $G_{\mathrm{wit}} = 0$ by Lemma~\ref{lem:ham}(2), so~\eqref{eq:cutoff} reduces to $\|\Pi_{\mathrm{cut}} Q\| \le \epsilon_*$. Note also that Definition~\ref{def:cutoff} does not require $G_{\mathrm{wit}} \preceq \Pi$, a relaxation used in Appendix~\ref{app:strict}.

\paragraph{The energy-test predicate.}
We choose the number of copies $N$ to be the least power of two with $n\rho^2 \ge C\lambda^2$ ($n = mN$) for a sufficiently large universal constant $C$, and set the weight threshold
\[
  K = \lceil N\kappa + 4\rho n \rceil = \Bigl\lceil \Bigl(\frac{3}{2} + 4\rho\Bigr) n \Bigr\rceil.
\]
Then $N = \Theta(\lambda^2/(m\rho^2)) = \Theta(\lambda^2 m B_H^4 T^8) = \poly(\lambda)$, $\rho n = \Omega(\lambda^2)$ meets~\eqref{code:regime} (Section~\ref{sec:interface} and Appendix~\ref{app:code-params}), and $n < K < K + \rho n < 2n$. Our deterministic polynomial-time predicate $A_K \colon \bits^{4n} \to \bits$ accepts $z$ if and only if $z \in R^n$ and $\widehat{H}_N(z) \le N\tau_{\mathrm{E}} - K$, with test projector
\[
  Q_K = \Pi^{\otimes N}\, \Pi_{\le N\tau_{\mathrm{E}} - K}(\widehat{H}_N).
\]
Equivalently, $A_K$ accepts when $z \in R^n$ and the average estimated energy $\frac{1}{N}\sum_{i=1}^N \widetilde{H}(z_i)$ is at most $a + (b - a)/4 - \delta/(N\eta)$, where $\delta = K - (N\kappa + 4\rho n) \in [0, 1)$. If $F_N$ and $\widehat{H}_N$ commuted, adding the weight bound $K + 2\rho n$ to the energy bound $N\tau_{\mathrm{E}} - K$ would cancel $K$ and force $F_N + \widehat{H}_N \le N\tau_{\mathrm{E}} + 2\rho n$, which is $2\rho n$ below the no-witness lower bound $N(\tau_{\mathrm{E}} + 4\rho m)$ of Lemma~\ref{lem:single-gap}(iii). However, $F_N$ and $\widehat{H}_N$ do not commute, so Section~\ref{sec:cutoff} replaces this addition with exponential moments.

\begin{theorem}[Completeness and Low-Weight Overlap Bound of the Energy Test]\label{thm:energy-test}
With $N$, $n$, $K$, $\tau_{\mathrm{E}}$, $\rho$, and $Q_K$ as above and $\Pi_{\mathrm{cut}}$ as in Definition~\ref{def:cutoff}, the following hold with universal hidden constants independent of $x$ and $\lambda$:
\begin{enumerate}
  \item \emph{Weight bound on encoded states.} Every state $\omega$ supported on $\im(U_m^{\otimes N}) \otimes \cR$ (for any external reference $\cR$, whether $\omega$ is mixed or entangled across copies and with $\cR$) satisfies
  \[
    \Tr\bigl(\bigl(\Pi_{> K - 2\rho n}(F_N) \otimes I_{\cR}\bigr)\, \omega\bigr) \le e^{-\Omega(n\rho^2)} = 2^{-\Omega(\lambda^2)}.
  \]
  \item \emph{Completeness.} Every product state $\omega = \omega_1 \otimes \cdots \otimes \omega_N$ with each $\omega_i$ supported on $\im(U_m)$ and $\Tr(\widehat{H} \omega_i) \le \eta a$ satisfies
  \[
    \Tr\bigl((I - Q_K)\, \omega\bigr) \le e^{-\Omega(n\rho^2)} = 2^{-\Omega(\lambda^2)}.
  \]
  \item \emph{Low-weight overlap bound.} $Q_K$ has low-weight overlap bound $\epsilon_* = e^{-\Omega(n\rho^2)} = 2^{-\Omega(\lambda^2)}$ uniformly over $|x| \le \lambda$:
  \[
    \bigl\|\Pi_{\mathrm{cut}}\, G_{\perp, S}\, Q_K\bigr\| \le e^{-\Omega(n\rho^2)} = 2^{-\Omega(\lambda^2)} \qquad \text{for every } S \subseteq [N] \text{ with } |S| \le 1.
  \]
\end{enumerate}
\end{theorem}

By Lemma~\ref{lem:ham}(4),
\[
  \Tr(\widehat{H}\, U_m \sigma_{\mathrm{hist}} U_m^\dagger) = \eta\Tr(H\sigma_{\mathrm{hist}}) \le \eta a,
\]
so honest encoded history states $(U_m \sigma_{\mathrm{hist}} U_m^\dagger)^{\otimes N}$ satisfy items~(1) and~(2). Thus their sum-rank weight is at most $K - 2\rho n$ except with probability $2^{-\Omega(\lambda^2)}$ (needed for Theorem~\ref{thm:code-sampler}(3) in Section~\ref{sec:interface}), and they pass $Q_K$ with probability at least $1 - 2^{-\Omega(\lambda^2)}$.

\subsubsection{Proof of the Low-Weight Overlap Bound}\label{sec:cutoff}

The key step in proving Theorem~\ref{thm:energy-test} is a single-copy spectral gap (Lemma~\ref{lem:single-gap}). We pair it with three routine tools: multi-copy factorization (Lemma~\ref{lem:factor}), a blockwise exponential-moment bound (Lemma~\ref{lem:chord}), and a second-order exponential expansion (Claim~\ref{cl:exp-taylor}). Lemma~\ref{lem:cutoff-vectors} then records a vector-overlap corollary.

\begin{lemma}[Spectral Gap on One Copy]\label{lem:single-gap}
Set $\Delta_{\mathrm{enc}} = g(\Pi - \Pi_{\mathrm{enc}})$ and $\gamma_0 = \eta\bigl(a + \tfrac{3}{4}(b - a)\bigr) = \tau_{\mathrm{E}} - \kappa + 4\rho m$.
\begin{enumerate}[leftmargin=2.4em]
  \item[(i)] For $\sigma_{\mathrm{hist}}$ from Lemma~\ref{lem:ham}(4), the encoded honest history state $U_m \sigma_{\mathrm{hist}} U_m^\dagger$ satisfies
  \[
    \Tr\bigl((F + \widehat{H})\, U_m \sigma_{\mathrm{hist}} U_m^\dagger\bigr) \le \kappa + \eta a = \tau_{\mathrm{E}} - 8\rho m.
  \]
  \item[(ii)] Fix any $\eta' > 0$ (with $\widehat{H}' = \eta' \widetilde{H}$), any $c \le B_H$ with $\eta'(c + B_H) \le g/2$, and any projector $G$ on $m$ qubits. For every $\ket{\xi} \in \im(\Pi)$ whose decoded component $\ket{\psi} = U_m^\dagger \ket{\xi}$ satisfies $\bra{\psi} H \ket{\psi} \ge c\,\bra{\psi}(I - G)\ket{\psi}$, we have
  \[
    \bra{\xi}(\Delta_{\mathrm{enc}} + \widehat{H}')\ket{\xi}
    \ge \eta' c\,\bra{\xi}\bigl(\Pi - U_m G U_m^\dagger\bigr)\ket{\xi}
        - \frac{2(\eta')^2 B_H^2}{g}\,\bigl\|\ket{\xi}\bigr\|^2 .
  \]
  In particular, setting $(\eta', c, G) = (\eta, b, G_0)$ gives
  \begin{equation}\label{eq:gap-centered}
    \Pi_\perp (\Delta_{\mathrm{enc}} + \widehat{H}) \Pi_\perp \succeq \gamma_0\, \Pi_\perp .
  \end{equation}
  \item[(iii)] Let $\Pi_{\mathrm{enc},j}$ act as $U U^\dagger$ on block $j$ and as $\Pi_R$ elsewhere, and set $\Delta_F = g\sum_{j=1}^m (\Pi - \Pi_{\mathrm{enc},j})$. Then $\Pi F \Pi = \kappa \Pi + \Delta_F$, the operators $\Delta_F$ and $\Delta_{\mathrm{enc}}$ commute, and $\Delta_F \succeq \Delta_{\mathrm{enc}}$. Therefore,
  \begin{equation}\label{eq:gap}
    \Pi_\perp (F + \widehat{H}) \Pi_\perp \succeq (\tau_{\mathrm{E}} + 4\rho m)\, \Pi_\perp .
  \end{equation}
\end{enumerate}
\end{lemma}

Note that the weaker single-projector penalty $\Delta_{\mathrm{enc}}$ (of constant norm $g = 3/16$) preserves the single-copy gap $\gamma_0$ in~\eqref{eq:gap-centered}, since a state lies outside $\im(\Pi_{\mathrm{enc}})$ as soon as any block lies outside $\im(U)$. This constant norm is essential when the proof of Theorem~\ref{thm:energy-test}(3) expands the exponential product using Claim~\ref{cl:exp-taylor}. With $\Delta_F$ (of norm $gm$), expanding $e^{-t\Delta_F} e^{-2t\widehat{H}} e^{-t\Delta_F}$ would incur an $O(m^2 t^2)$ remainder on each copy ($O(m n t^2)$ across $N$ copies), whereas $\Delta_{\mathrm{enc}}$ keeps it $O(t^2)$ on each copy, independent of $m$. We also reuse item~(ii) for sampling in Section~\ref{sec:sampling}.

\begin{proof}
Item~(i) is immediate from $U_m^\dagger F U_m = \kappa I$, $U_m^\dagger \widetilde{H} U_m = H$, and $\Tr(H\sigma_{\mathrm{hist}}) \le a$.

For item~(ii), write $\ket{\xi} = \ket{\xi_0} + \ket{\xi_1}$ with $\ket{\xi_0} = \Pi_{\mathrm{enc}}\ket{\xi} = U_m\ket{\psi}$, $\ket{\xi_1} = (\Pi - \Pi_{\mathrm{enc}})\ket{\xi}$, and $r = \|\ket{\xi_1}\|$, and set $G_{\mathrm{enc}} = U_m G U_m^\dagger$. By hypothesis,
\[
  \bra{\xi_0}\widetilde{H}\ket{\xi_0} = \bra{\psi}H\ket{\psi} \ge c\,\bra{\xi_0}(\Pi_{\mathrm{enc}} - G_{\mathrm{enc}})\ket{\xi_0} = c(\bra{\xi}(\Pi - G_{\mathrm{enc}})\ket{\xi} - r^2).
\]
We expand $\bra{\xi}\widetilde{H}\ket{\xi}$ and use $\|\widetilde{H}\| \le B_H$ to bound the cross term $2\operatorname{Re}\bra{\xi_0}\widetilde{H}\ket{\xi_1}$ and diagonal term $\bra{\xi_1}\widetilde{H}\ket{\xi_1}$. This gives
\[
  \bra{\xi}\widetilde{H}\ket{\xi} \ge c\,\bra{\xi}(\Pi - G_{\mathrm{enc}})\ket{\xi} - (c + B_H)r^2 - 2B_H\|\ket{\xi}\|r.
\]
Next, we multiply by $\eta'$, add $\bra{\xi}\Delta_{\mathrm{enc}}\ket{\xi} = gr^2$, and use $\eta'(c + B_H) \le g/2$ so at least $\frac{g}{2} r^2$ remains. We then complete the square in $r$ to absorb the linear energy drop $-2\eta' B_H \|\ket{\xi}\| r$:
\begin{align*}
  \bra{\xi}(\Delta_{\mathrm{enc}} + \widehat{H}')\ket{\xi}
  &\ge \eta' c\,\bra{\xi}(\Pi - G_{\mathrm{enc}})\ket{\xi}
       + \frac{g}{2}\, r^2 - 2\eta' B_H \bigl\|\ket{\xi}\bigr\| r \\
  &\ge \eta' c\,\bra{\xi}(\Pi - G_{\mathrm{enc}})\ket{\xi}
       - \frac{2(\eta')^2 B_H^2}{g}\,\bigl\|\ket{\xi}\bigr\|^2 .
\end{align*}
In particular, for $(\eta', c, G) = (\eta, b, G_0)$ on $\im(\Pi_\perp)$ (where~\eqref{eq:ham-gap} holds and $\eta(b + B_H) \le g/4$), we obtain $\eta b - 2\eta^2 B_H^2/g = \gamma_0$, which establishes~\eqref{eq:gap-centered}.

For item~(iii),~\eqref{eq:enc-weight} gives $\Pi F \Pi = \kappa\Pi + \Delta_F$. Since the commuting projectors $\{\Pi_{\mathrm{enc},j}\}$ satisfy $\prod_j \Pi_{\mathrm{enc},j} = \Pi_{\mathrm{enc}}$, we have $\Delta_F \succeq \Delta_{\mathrm{enc}}$ and $[\Delta_F, \Delta_{\mathrm{enc}}] = 0$. Since $\kappa + \gamma_0 = \tau_{\mathrm{E}} + 4\rho m$,~\eqref{eq:gap-centered} then implies~\eqref{eq:gap}.
\end{proof}

To lift Lemma~\ref{lem:single-gap} to $N$ entangled copies, we dominate each threshold by an exponential weight. Since the exponential of a sum over copies is a tensor product, the norm factors across copies regardless of entanglement. We prove two general moment lemmas reused in Sections~\ref{sec:violation} and~\ref{sec:sampling} and Appendix~\ref{app:strict}.

\begin{lemma}[Moment Factorization across Copies]\label{lem:factor}
Let $\Pi$, $F$, $G_{\mathrm{wit}}$, $N$, $F_N$, and a test $Q$ be as in Definition~\ref{def:cutoff}, and fix $w_0, \kappa \in \R$ and $t > 0$. Let $\Gamma$ be a computational-basis diagonal operator on one copy with $\Gamma = \Pi \Gamma \Pi$ and $\Gamma(z) > 0$ whenever $\Pi\ket{z} = \ket{z}$. Then for every $S \subseteq [N]$,
\begin{align}\label{eq:factor}
  \bigl\|\Pi_{\le w_0}\, G_{\perp, S}\, Q\bigr\|
  &\le e^{t(w_0 - N\kappa)}
      \cdot \Bigl(\max_{z :\, Q_z \ne 0} \prod_{i=1}^N \Gamma(z_i)^{-1}\Bigr) \notag\\
  &\quad \cdot \bigl\|e^{-t(F - \kappa I)}(I - G_{\mathrm{wit}})\Pi\Gamma\bigr\|^{N - |S|}
      \cdot \bigl\|e^{-t(F - \kappa I)}\Pi\Gamma\bigr\|^{|S|},
\end{align}
where $z = (z_1, \dots, z_N)$ ranges over strings with $Q_z \ne 0$ (accepted strings when $\cR$ is trivial, with the maximum equal to $0$ if $Q = 0$).
\end{lemma}

\begin{proof}
Define $\Gamma^{-1} = \sum_{z :\, \Pi\ket{z} = \ket{z}} \Gamma(z)^{-1}\proj{z}$ (the inverse of $\Gamma$ on $\im(\Pi)$, vanishing on $\im(\Pi)^\perp$), so $\Gamma\Gamma^{-1} = \Pi$. Since $Q \preceq \Pi^{\otimes N} \otimes I_{\cR}$ and $\Pi\Gamma = \Gamma$,
\[
  \Pi_{\le w_0}\, G_{\perp, S}\, Q
  = \bigl(\Pi_{\le w_0}\, e^{t(F_N - N\kappa I)}\bigr)
    \Bigl(e^{-t(F_N - N\kappa I)}\, G_{\perp, S}\, \Pi^{\otimes N}\, \Gamma^{\otimes N}\Bigr)
    \bigl((\Gamma^{-1})^{\otimes N}\, Q\bigr).
\]
The first factor has norm at most $e^{t(w_0 - N\kappa)}$, the middle factor decomposes as a tensor product of $N - |S|$ copies of $e^{-t(F-\kappa I)}(I-G_{\mathrm{wit}})\Pi\Gamma$ and $|S|$ copies of $e^{-t(F-\kappa I)}\Pi\Gamma$, and the block-diagonal third factor has norm at most $\max_{z :\, Q_z \ne 0} \prod_{i=1}^N \Gamma(z_i)^{-1}$. Submultiplicativity gives~\eqref{eq:factor}.
\end{proof}

\begin{lemma}[Exponential Moment of One Block]\label{lem:chord}
Let $f$ be a Hermitian operator whose eigenvalues lie in an interval of length $L$, let $\Pi_R$ be a projector, let $k \in \R$, and set $\Delta = \Pi_R (f - kI) \Pi_R$. Then for every $u \in \R$,
\begin{equation}\label{eq:chord}
  \Pi_R\, e^{u(f - kI)}\, \Pi_R \preceq e^{u^2 L^2/8}\, e^{u\Delta}\, \Pi_R .
\end{equation}
In particular, if $U$ is an isometry with $U^\dagger f U = kI$, then for every $u \in \R$,
\begin{equation}\label{eq:chord-honest}
  U^\dagger e^{u(f - kI)}\, U \preceq e^{u^2 L^2/8}\, I .
\end{equation}
\end{lemma}

\begin{proof}
Assume $L > 0$ (the case $L = 0$ is immediate) and let $[\alpha, \alpha + L]$ contain $\operatorname{spec}(f - kI)$. On $[\alpha, \alpha + L]$, convexity bounds $e^{ux}$ above by its secant line
\[
  \ell(x) = \frac{(\alpha + L - x)\, e^{u\alpha} + (x - \alpha)\, e^{u(\alpha + L)}}{L}.
\]
Since $\ell$ is affine, functional calculus and conjugation by $\Pi_R$ give $\Pi_R e^{u(f - kI)} \Pi_R \preceq \ell(\Delta)\Pi_R$. On $\im(\Pi_R)$, every eigenvalue $\mu$ of $\Delta$ lies in $[\alpha, \alpha + L]$ and satisfies $\ell(\mu) = \E[e^{uV}]$ for the two-point random variable $V \in \{\alpha, \alpha + L\}$ of mean $\mu$. We apply Hoeffding's lemma~\cite{Hoe} to get $\ell(\mu) \le e^{u^2 L^2/8 + u\mu}$. Hence $\ell(\Delta)\Pi_R \preceq e^{u^2 L^2/8} e^{u\Delta}\Pi_R$, which establishes~\eqref{eq:chord}. Finally, we set $\Pi_R = U U^\dagger$ (where $\Delta = 0$) and apply $U^\dagger(\cdot)U$ to~\eqref{eq:chord} to obtain~\eqref{eq:chord-honest}.
\end{proof}

\begin{claim}[Second-Order Operator-Exponential Bound]\label{cl:exp-taylor}
For Hermitian operators $A$ and $B$ satisfying $\|A\| + \|B\| \le 1/2$ and any $t \in (0, 1]$,
\[
  e^{-tA}\, e^{-2tB}\, e^{-tA} \preceq (1 + 2t^2)I - 2t(A + B).
\]
\end{claim}

\begin{proof}
We expand $e^{-tA} e^{-2tB} e^{-tA}$ as a power series in $t$. The degree-$0$ and degree-$1$ terms sum to $I - 2t(A + B)$, while the degree-$j$ term (for $j \ge 2$) has norm at most $\bigl(t(2\|A\| + 2\|B\|)\bigr)^j/j! \le t^j/j!$. Hence the Hermitian remainder has norm at most $\sum_{j \ge 2} t^j/j! = e^t - 1 - t \le 2t^2$ on $(0, 1]$.
\end{proof}

\begin{proof}[Proof of Theorem~\ref{thm:energy-test}]
Recall that $n\rho^2 \ge C\lambda^2$ with hidden constants independent of $x$.

\proofstep{Item (1).}
We apply~\eqref{eq:chord-honest} with $k = 3/2$, $L = 2$ (since $\operatorname{spec}(f) \subseteq [0, 2]$), and $u = 2\rho$ on each block and tensor across all $n$ blocks to get $(U^{\otimes n})^\dagger e^{u(F_N - N\kappa I)} U^{\otimes n} \preceq e^{nu^2/2} I$. Since $\Pi_{> w}(F_N) \preceq e^{u(F_N - wI)}$ at $w = K - 2\rho n \ge N\kappa + 2\rho n$, we obtain
\[
  \Tr((\Pi_{> w}(F_N) \otimes I_{\cR})\,\omega) \le e^{-u(w - N\kappa) + nu^2/2} \le e^{-2n\rho^2} = 2^{-\Omega(\lambda^2)}.
\]

\proofstep{Item (2).}
A computational-basis measurement of $\omega$ produces independent strings $z_1, \dots, z_N \in R^m$ with $\widehat{H}(z_i) \in [-1, 1]$ (since $\|\widehat{H}\| \le g/8 < 1$). Since $\Tr(\widehat{H}\omega_i) \le \eta a = \tau_{\mathrm{E}} - \kappa - 8\rho m$, $K \le N\kappa + 4\rho n + 1$, and $\rho n \ge 1$, the expected sum $\sum_{i=1}^N \E[\widehat{H}(z_i)] \le N(\tau_{\mathrm{E}} - \kappa) - 8\rho n$ lies at least $3\rho n$ below the threshold $N\tau_{\mathrm{E}} - K$. Hoeffding's inequality~\cite{Hoe} therefore gives
\[
  \Tr\bigl((I - Q_K)\,\omega\bigr) \le e^{-\Omega((3\rho n)^2/N)} = e^{-\Omega(m n\rho^2)} = 2^{-\Omega(\lambda^2)}.
\]

\proofstep{Item (3).}
First, fix $t \in (0, 1]$. We apply~\eqref{eq:chord} with $k = 3/2$, $L = 2$, and $u = -2t$ to each block (using~\eqref{eq:enc-weight}) and tensor across the $m$ blocks of one copy to obtain
\begin{align}
  \Pi\, e^{-2t(F - \kappa I)}\, \Pi
  &= \bigotimes_{j=1}^m \bigl(\Pi_R\, e^{-2t(f - \frac{3}{2}I)}\, \Pi_R\bigr) \notag\\
  &\preceq e^{2m t^2}\, e^{-2t\Delta_F}\,\Pi \notag\\
  &\preceq e^{2m t^2}\, e^{-2t\Delta_{\mathrm{enc}}}\,\Pi .
     \why{since $\Delta_F \succeq \Delta_{\mathrm{enc}}$ and $[\Delta_F, \Delta_{\mathrm{enc}}] = 0$} \label{sec4:copy-moment}
\end{align}

Next, we bound the two single-copy factors in Lemma~\ref{lem:factor}. For an excluded copy ($i \in S$), we conjugate~\eqref{sec4:copy-moment} by $e^{-t\widehat{H}}$ and use $\Delta_{\mathrm{enc}} \succeq 0$ to get $\|e^{-t(F - \kappa I)}\Pi e^{-t\widehat{H}}\|^2 \le e^{2mt^2 + 2t\|\widehat{H}\|}$. For a remaining copy ($i \notin S$), we instead keep $\Delta_{\mathrm{enc}}$ and place $\Pi_\perp = \Pi - G_{\mathrm{wit}} \preceq \Pi$ on the outside so that we can invoke~\eqref{eq:gap-centered}. Note that $\Pi_\perp$ commutes with $\Delta_{\mathrm{enc}}$ (since $G_{\mathrm{wit}} \preceq \Pi_{\mathrm{enc}}$ gives $\Delta_{\mathrm{enc}} G_{\mathrm{wit}} = 0$), though not with $\widehat{H}$. We conjugate~\eqref{sec4:copy-moment} by $\Pi_\perp e^{-t\widehat{H}}$ and apply $\|V^\dagger V\| = \|V V^\dagger\|$ to $V = e^{-t\Delta_{\mathrm{enc}}}\Pi_\perp e^{-t\widehat{H}}$:
\begin{align*}
  \bigl\|e^{-t(F - \kappa I)}\, \Pi_\perp\, e^{-t\widehat{H}}\bigr\|^2
  &\le e^{2mt^2}\,\bigl\|e^{-t\widehat{H}}\, \Pi_\perp\, e^{-2t\Delta_{\mathrm{enc}}}\, \Pi_\perp\, e^{-t\widehat{H}}\bigr\| \\
  &= e^{2mt^2}\,\bigl\|\Pi_\perp\, e^{-t\Delta_{\mathrm{enc}}}\, e^{-2t\widehat{H}}\, e^{-t\Delta_{\mathrm{enc}}}\, \Pi_\perp\bigr\|.
\end{align*}
Since $\|\Delta_{\mathrm{enc}}\| + \|\widehat{H}\| \le g + g/8 < 1/2$, Claim~\ref{cl:exp-taylor} with $(A, B) = (\Delta_{\mathrm{enc}}, \widehat{H})$ and~\eqref{eq:gap-centered} bound this norm by $e^{2mt^2}(1 + 2t^2 - 2t\gamma_0) \le e^{4mt^2 - 2t\gamma_0}$ (using $1 + x \le e^x$ and $m \ge 1$).

Finally, we substitute both bounds into Lemma~\ref{lem:factor} at $t = \rho/4$ with $w_0 = K + 2\rho n$, $\kappa = 3m/2$, and $\Gamma = \Pi e^{-t\widehat{H}}$ (so $\prod_i \Gamma(z_i)^{-1} \le e^{t(N\tau_{\mathrm{E}} - K)}$ whenever $Q_K\ket{z} = \ket{z}$). Then $K$ cancels, and $\tau_{\mathrm{E}} - \kappa - \gamma_0 = -4\rho m$ gives
\[
  \log\bigl\|\Pi_{\mathrm{cut}}\, G_{\perp, S}\, Q_K\bigr\|^2
  \le -4t\rho n + 4nt^2 + 2t|S|(\gamma_0 + \|\widehat{H}\|)
  \le -\frac{n\rho^2}{2},
\]
where the second inequality uses $|S| \le 1$ and $\gamma_0 + \|\widehat{H}\| \le g/4 \le \rho n / 2$. Hence $\|\Pi_{\mathrm{cut}}\, G_{\perp, S}\, Q_K\| \le e^{-n\rho^2/4} = 2^{-\Omega(\lambda^2)}$ uniformly over $|x| \le \lambda$.
\end{proof}

Finally, we record a corollary of Definition~\ref{def:cutoff} used in Section~\ref{sec:qma} and Appendix~\ref{app:strict} to turn low-weight overlap bounds into witness-overlap lower bounds, even after conjugating by any Pauli-$X$ string $X^{k_{\mathrm{mask}}}$ (a classical random mask in Section~\ref{sec:qma}).

\begin{lemma}[Witness Projection from a Low-Weight Bound]\label{lem:cutoff-vectors}
Let a test $Q$ have low-weight overlap bound $\epsilon_*$, and let $S \subseteq [N]$ with $|S| \le 1$. Every vector $\ket{\phi}$ with $Q \ket{\phi} = \ket{\phi}$ and every vector $\ket{\phi'}$ with $\Pi_{\mathrm{cut}} \ket{\phi'} = \ket{\phi'}$ satisfy
\begin{align}
  \bigl\|\Pi_{\mathrm{cut}} \ket{\phi}\bigr\| &\le \epsilon_* \bigl\|\ket{\phi}\bigr\| + \biggl(\sum_{i \notin S} \bigl\|G_{\mathrm{wit}}^{(i)} \ket{\phi}\bigr\|^2\biggr)^{1/2}, \label{eq:cutoff-vec}\\
  \bigl\|Q \ket{\phi'}\bigr\| &\le \epsilon_* \bigl\|\ket{\phi'}\bigr\| + \biggl(\sum_{i \notin S} \bigl\|G_{\mathrm{wit}}^{(i)} \ket{\phi'}\bigr\|^2\biggr)^{1/2}. \label{eq:cutoff-vec-dual}
\end{align}
For every bit string $k_{\mathrm{mask}}$ indexed by the qubits of the $N$ copies (with $X^{k_{\mathrm{mask}}} = \bigotimes_q X_q^{(k_{\mathrm{mask}})_q}$), the bounds~\eqref{eq:cutoff}, \eqref{eq:cutoff-vec}, and~\eqref{eq:cutoff-vec-dual} remain valid when $Q$ and every $G_{\mathrm{wit}}^{(i)}$ are conjugated by $X^{k_{\mathrm{mask}}}$.
\end{lemma}

\begin{proof}
We write $\ket{\phi} = G_{\perp, S} Q \ket{\phi} + (I - G_{\perp, S})\ket{\phi}$ and apply~\eqref{eq:cutoff} to get $\|\Pi_{\mathrm{cut}}\ket{\phi}\| \le \epsilon_*\|\ket{\phi}\| + \|(I - G_{\perp, S})\ket{\phi}\|$. Since the projectors $\{G_{\mathrm{wit}}^{(i)}\}_{i \notin S}$ commute,
\[
  I - G_{\perp, S} = I - \prod_{i \notin S}(I - G_{\mathrm{wit}}^{(i)}) \preceq \sum_{i \notin S} G_{\mathrm{wit}}^{(i)}.
\]
Thus $\|(I - G_{\perp, S})\ket{\phi}\|^2 \le \sum_{i \notin S}\|G_{\mathrm{wit}}^{(i)}\ket{\phi}\|^2$, which gives~\eqref{eq:cutoff-vec}. By adjoints, $\|Q G_{\perp, S} \Pi_{\mathrm{cut}}\| = \|\Pi_{\mathrm{cut}} G_{\perp, S} Q\| \le \epsilon_*$, so the same argument gives~\eqref{eq:cutoff-vec-dual}. Finally, $X^{k_{\mathrm{mask}}}$ commutes with the Hadamard-diagonal projector $\Pi_{\mathrm{cut}}$ and preserves operator norms.
\end{proof}
\par

\section{Classical Verification of \texorpdfstring{$\BQP$}{BQP}}\label{sec:raw}

We now combine the energy test of Section~\ref{sec:threebit} with the random oracle $\cO$ to obtain our publicly verifiable $\BQP$ protocol (Protocol~\ref{proto:raw}, Theorem~\ref{thm:bqp-formal}). Section~\ref{sec:interface} specifies the interface of our list-recoverable code and quantum codeword sampler (built in Section~\ref{sec:codesampler}), treated as a black box throughout this section. To prove adaptive soundness despite exponentially many queries and the existence of accepting proofs on no-instances, we commute a weight-cutoff projector through the prover's queries and move the classical test backward past all later queries so that it acts right after each query at which a candidate's weight crosses the cutoff (Lemma~\ref{lem:raw}). We present Protocol~\ref{proto:raw} in Section~\ref{sec:raw-proto}, prove adaptive soundness in Section~\ref{sec:boundary}, establish a classical query lower bound and proof of quantumness in Section~\ref{sec:classical}, and note a $\QMA$ verification corollary without zero knowledge in Section~\ref{sec:leak}.
\par

\subsection{Code and Sampler Interface}\label{sec:interface}

Our code maps a message $M$ (using auxiliary hash functions $\{r_\tau\}$ from $\cO$) to $\nu$ inputs for independent \emph{coordinate oracles} $H_1, \dots, H_\nu$, whose outputs form $z(M) \in \bits^\nu$. For soundness, it provides list recovery~\cite{GR,YZ} under sum-rank weight. Against any lists of at most $J \le 2^\lambda$ candidate inputs for each coordinate oracle, at most $L_J = (nJ)^{O(1)}$ messages agree with the lists on coordinates of high sum-rank weight (Theorem~\ref{thm:code-sampler}(2)).

\subsubsection{Query Patterns}\label{code:shapes}

In the trine encoding, each block $i \in [n]$ holds one symbol pair $(y_{i,1}, y_{i,2})$, and its four coordinate oracles are evaluated at $y_{i,1}$, $y_{i,1}$, $y_{i,2}$, and $y_{i,1} + y_{i,2}$. Our $12$-qubit encoding (Section~\ref{sec:exact}) partitions each block into five symbol groups (\emph{cells}) and evaluates each coordinate oracle on a tuple of linear combinations of symbols from several cells, motivating the following abstraction.

\begin{definition}[Query Pattern]\label{def:shape}
A \emph{query pattern} on $n$ blocks specifies positive integers $c$, $m_0 \in \{2, 3\}$, and $\nu$ such that each block contains $c$ cells, each cell contains $m_0$ symbols, and there are $\nu$ coordinates (one \emph{oracle bit} each). Each coordinate $\alpha \in [\nu]$ has an associated coordinate oracle $H_\alpha$ and a \emph{tuple} of $\ell_\alpha \ge 1$ entries $(i, c', e)$, where $i \in [n]$ is a block index, $c' \in [c]$ is a cell index within block $i$, and $e \in \Ftwo^{m_0} \setminus \{0\}$ is a nonzero vector. Entries sharing a cell $(i, c')$ within one tuple must have $\Ftwo$-linearly independent vectors. We set
\[
  \ell_{\max} = \max_{\alpha} \ell_\alpha, \qquad \ell_{\mathrm{tot}} = \sum_{\alpha} \ell_\alpha .
\]
For $s \in \bits^\nu$ and a cell $(i, c')$, let $V_{i,c'}(s) \subseteq \Ftwo^{m_0}$ be the $\Ftwo$-span of all vectors $e$ appearing in entries $(i, c', e)$ of the tuple for any coordinate $\alpha$ with $s_\alpha = 1$. The sum-rank weight (or \emph{weight}) of $s$ is
\[
  w(s) = \sum_{i=1}^n \sum_{c'=1}^c \dim V_{i,c'}(s).
\]
A pattern is \emph{local} with $\nu_{\mathrm{b}}$ coordinates on each block if $\nu = \nu_{\mathrm{b}} n$ and its coordinates can be indexed as $\alpha = (i, t)$ ($i \in [n]$, $t \in [\nu_{\mathrm{b}}]$) such that every entry in the tuple for $(i, t)$ has block index $i$.
\end{definition}

Flipping a single bit $s_\alpha$ alters $V_{i,c'}(s)$ only in cells appearing in the tuple for $\alpha$, so
\begin{equation}\label{code:jump}
  |w(s) - w(s')| \le \ell_\alpha \le \ell_{\max} \qquad \text{whenever } s \text{ and } s' \text{ differ only at } \alpha .
\end{equation}

\paragraph{The trine query pattern.}
For the trine encoding, we set $c = 1$, $m_0 = 2$, and $\nu = 4n$, indexing the coordinates as $\alpha = (i, t)$ ($i \in [n]$, $t \in [4]$), where coordinate $(i, t)$ has the single-entry tuple $(i, 1, e_t)$ with $e_1 = e_2 = (1, 0)$, $e_3 = (0, 1)$, and $e_4 = (1, 1)$. This gives a local query pattern with $\nu_{\mathrm{b}} = 4$, $\ell_{\max} = 1$, and $\ell_{\mathrm{tot}} = 4n$ whose sum-rank weight $w(s)$ agrees with that of Section~\ref{sec:encoding}. Protocol~\ref{proto:raw} uses only this pattern. However, we state our code properties once for all three patterns in the paper: the trine pattern, the five-cell $12$-qubit pattern (Section~\ref{sec:exact}), and the extended trine pattern (Section~\ref{sec:strict}), summarized in Section~\ref{sec:code}. All three satisfy
\begin{equation}\label{code:budget}
  c \le 5, \qquad c\, m_0 \le 15, \qquad \nu \le 13n, \qquad \ell_{\mathrm{tot}} \le 45n .
\end{equation}

\subsubsection{Properties of the Code and the Sampler}\label{sec5:interface-thm}

Fix the security parameter $\lambda$, a query pattern on $n = \poly(\lambda)$ blocks, an integer weight threshold $K$, and a positive rational gap $\rho$ of bit length $\poly(n)$ in the regime
\begin{equation}\label{code:regime}
  0 < \rho \le c_{\mathrm{reg}}, \qquad n < K < 15n, \qquad \rho n \ge C_{\mathrm{reg}} \lambda^2,
\end{equation}
for small enough universal $c_{\mathrm{reg}} > 0$ and large enough universal $C_{\mathrm{reg}} > 0$ (Appendix~\ref{app:code-params} and Remark~\ref{rem:concrete-constants}). Section~\ref{sec:code} explicitly constructs the finite message space $\cM$ and symbol alphabet $\cB$ (a vector space over a characteristic-two field).

From disjoint domains of $\cO$, we derive auxiliary hash functions $\{r_\tau\}$ domain-separated by $(x, \salt)$ and $\nu$ independent coordinate oracles $H_\alpha \colon \cB^{\ell_\alpha} \to \bits$ domain-separated by $(x, \salt, \mathsf{cm})$, where $\salt \in \bits^\lambda \cup \{\varnothing\}$ is a public salt and $\mathsf{cm} \in \bits^*$ is a commitment prefix of length $\poly(n)$. Throughout Section~\ref{sec:raw}, we set $\salt = \mathsf{cm} = \varnothing$, reserving nonempty prefixes for Section~\ref{sec:qma}.

Using classical queries to $\{r_\tau\}$, each message $M \in \cM$ defines a codeword $y(M) \in \cB^{c\,m_0 n}$ with symbols $y^{(i,c',r)} \in \cB$ ($i \in [n]$, $c' \in [c]$, $r \in [m_0]$; Figure~\ref{fig:codeword}, where $y^{(i,1,r)} = y_{i,r}$ in the trine pattern). For $y \in \cB^{c\,m_0 n}$ and $\alpha \in [\nu]$, its \emph{oracle input} $\mathsf{in}_\alpha(y) \in \cB^{\ell_\alpha}$ is the tuple of $\Ftwo$-linear combinations given by the entries $(i, c', e)$ of $\alpha$ ($e = (e^{(1)}, \dots, e^{(m_0)}) \in \Ftwo^{m_0}$). Querying each $H_\alpha$ produces the $\nu$ oracle bits $z(y) \in \bits^\nu$, and we write $z(M) = z(y(M))$:
\[
  \mathsf{in}_\alpha(y) = \biggl(\sum_{r=1}^{m_0} e^{(r)}\, y^{(i,c',r)}\biggr)_{(i,c',e)\text{ in tuple }\alpha},
  \qquad
  z(y)_\alpha = H_\alpha\bigl(\mathsf{in}_\alpha(y)\bigr).
\]

To state the sampler guarantee, we allow an external reference $\cR$ and a mask $k_{\mathrm{mask}} \in \bits^\nu$ (needed in Sections~\ref{sec:sampling} and~\ref{sec:qma}, while Protocol~\ref{proto:raw} takes $\cR$ trivial and $k_{\mathrm{mask}} = 0^\nu$). For a state $\omega$ on $\nu$ qubits and $\cR$ (independent of $\{r_\tau\}$ and $\{H_\alpha\}$), its \emph{tail probability} above the decoding radius $K - 2\rho n$ is
\[
  \epsilon_{\mathrm{tail}} = \sum_{w(s) > K - 2\rho n} \Tr\bigl((\proj{s}_X \otimes I_{\cR})\,\omega\bigr).
\]
The \emph{ideal sampling experiment}~\eqref{code:coordinate} draws $M \in \cM$ uniformly and independently of $\{r_\tau\}$ and $\omega$, measures the $\nu$-qubit register of $\omega$ in the computational basis to obtain $u \in \bits^\nu$ (keeping the post-measurement state on $\cR$), sets $H_\alpha(\mathsf{in}_\alpha(y(M))) = (u \oplus k_{\mathrm{mask}})_\alpha$ for all $\alpha \in [\nu]$ (so $z(M) = u \oplus k_{\mathrm{mask}}$), and samples all other entries of $\{H_\alpha\}$ uniformly and independently. A polynomial-time \emph{phase-state preparation circuit} is valid if it approximates $\ket{s} \mapsto \ket{0}\ket{g_s}$ to root-mean-square error $2^{-\Omega(\lambda^2)}$ over $\{H_\alpha\}$ as in~\eqref{code:prep-error}, where $\ket{g_s}$ (Section~\ref{code:algorithm}) is the uniform superposition over $y \in \cB^{c\,m_0 n}$ with phases $(-1)^{s \cdot (z(y) \oplus k_{\mathrm{mask}})}$.

\begin{theorem}[List-Recoverable Code and Quantum Codeword Sampler]\label{thm:code-sampler}
Let a query pattern on $n = \poly(\lambda)$ blocks satisfy~\eqref{code:budget}, and let $(\rho, K)$ satisfy~\eqref{code:regime} and $K + \rho n \le c\,m_0 n$. For each fixed $(x, \salt, \mathsf{cm})$, the code and Algorithm~\ref{alg:coherent} of Section~\ref{sec:codesampler} satisfy:
\begin{enumerate}
  \item \emph{Publicly computable oracle inputs.} From $M \in \cM$, the $\nu$ oracle inputs $\mathsf{in}_\alpha(y(M)) \in \cB^{\ell_\alpha}$ are deterministically computable in time $\poly(n)$ using $\poly(n)$ classical queries to $\{r_\tau\}$ and no queries to $\{H_\alpha\}$.
  \item \emph{List recovery.} For lists $S = (S_1, \dots, S_\nu)$ with $S_\alpha \subseteq \cB^{\ell_\alpha}$, define the sum-rank agreement $w_M(S) = w(s)$, where $s_\alpha = \ind\{\mathsf{in}_\alpha(y(M)) \in S_\alpha\}$. With probability at least $1 - \epsilon_{\mathrm{code}}$ over $\{r_\tau\}$, where $\epsilon_{\mathrm{code}} = e^{-n^9}$, simultaneously for all $1 \le J \le 2^\lambda$ and all collections $S = (S_1, \dots, S_\nu)$ with $|S_\alpha| \le J$ for every $\alpha \in [\nu]$, at most $L_J = (nJ)^{O(1)}$ messages $M \in \cM$ satisfy $w_M(S) \ge K + \rho n$.
  \item \emph{Quantum sampling.} Fix $k_{\mathrm{mask}} \in \bits^\nu$ and a (possibly mixed) state $\omega$ on $\nu$ qubits and an external reference $\cR$, independent of $\{r_\tau\}$ and $\{H_\alpha\}$, with tail probability $\epsilon_{\mathrm{tail}}$. Given a valid phase-state preparation circuit (available for every pattern in Section~\ref{sec:code}), Algorithm~\ref{alg:coherent} runs in time $\poly(\lambda, n)$ and outputs $M \in \cM$ such that the joint state of $(M, \cO, \cR)$ is within trace distance $2\sqrt{\epsilon_{\mathrm{tail}}} + 2^{-\Omega(\lambda^2)}$ of that of the ideal sampling experiment with mask $k_{\mathrm{mask}}$.
  \item \emph{Message length.} Each message $M \in \cM$ has $\Theta(n\lambda^2\rho^{-2}\log n)$ bits.
\end{enumerate}
\end{theorem}

We prove items~(1)--(3) in Section~\ref{sec:codesampler} and verify item~(4) and the asymptotic error bounds in Appendix~\ref{app:code}.

\begin{lemma}[Completeness from the Codeword Sampler]\label{lem:honest-proof}
Under the hypotheses of Theorem~\ref{thm:code-sampler} (with a valid phase-state preparation circuit), let $\omega$ be a (possibly mixed) state on $\nu$ qubits and an external reference $\cR$, independent of $\{r_\tau\}$ and $\{H_\alpha\}$, with tail probability at most $\epsilon_{\mathrm{tail}}$. Let $A \colon \bits^\nu \to \bits$ be a classical predicate such that measuring the $\nu$-qubit register of $\omega$ in the computational basis gives $u \in \bits^\nu$ with $\Pr[A(u) = 0] \le \epsilon_A$. Then for any fixed mask $k_{\mathrm{mask}} \in \bits^\nu$, running Algorithm~\ref{alg:coherent} on $\omega$ with mask $k_{\mathrm{mask}}$ outputs $M \in \cM$ satisfying
\[
  \Pr\bigl[A\bigl(z(M) \oplus k_{\mathrm{mask}}\bigr) = 1\bigr] \ge 1 - \epsilon_A - 2\sqrt{\epsilon_{\mathrm{tail}}} - 2^{-\Omega(\lambda^2)}.
\]
\end{lemma}
This follows from Theorem~\ref{thm:code-sampler}(3), since in the ideal sampling experiment $z(M) \oplus k_{\mathrm{mask}}$ is distributed as a computational-basis measurement of $\omega$'s $\nu$-qubit register.
\par

\subsection{The \texorpdfstring{$\BQP$}{BQP} Verification Protocol}\label{sec:raw-proto}

We now instantiate Theorem~\ref{thm:code-sampler} with the trine query pattern ($c = 1$, $m_0 = 2$) and the parameters $(\rho, N, n, K)$ of Section~\ref{sec:overlap}, which satisfy~\eqref{code:regime} and $K + \rho n < 2n = c\,m_0 n$. This gives Protocol~\ref{proto:raw} and Theorem~\ref{thm:bqp-formal} (formalizing Theorem~\ref{thm:cvqc}).

\Needspace{12\baselineskip}
\begin{protocol}{Non-Interactive Classical Verification of $\BQP$}{proto:raw}
\protoinput{Common input}{The security parameter $1^\lambda$ and an instance $x \in \bits^{\le \lambda}$, which specifies the verification circuit $V_x$.}
\protoinput{Oracle}{The random oracle $\cO$, defining the auxiliary hash functions $\{r_\tau\}$ and coordinate oracles $\{H_{i,t}\}$ of Theorem~\ref{thm:code-sampler} with $\salt = \mathsf{cm} = \varnothing$.}
\protoparty{Prover $P^{\cO}(1^\lambda, x)$}
\begin{enumerate}
  \item \emph{History states.} Prepare $N$ copies of the history state $\sigma_{\mathrm{hist}}$ of $C_x$ (Lemma~\ref{lem:ham}(4); when the original verifier uses complex gates, initialize each conjugation qubit to $\ket{0}$ as in Section~\ref{sec:real-circuits}) and apply the trine encoding $U_m = U^{\otimes m}$ (Section~\ref{sec:test-single}) to each copy to obtain a $4n$-qubit state $\omega$.
  \item \emph{Codeword sampling.} Run Algorithm~\ref{alg:coherent} on $\omega$ with the phase-state preparation circuit of Lemma~\ref{code:prepare} and mask $k_{\mathrm{mask}} = 0^{4n}$, and output the resulting message $M \in \cM$.
\end{enumerate}
\protoparty{Verifier $V^{\cO}(1^\lambda, x, M)$}
\begin{enumerate}
  \item \emph{Format check.} Reject if $M \notin \cM$.
  \item \emph{Oracle bits.} Compute the $4n$ oracle inputs $\mathsf{in}_{i,t}(y(M))$ (Theorem~\ref{thm:code-sampler}(1)) and query the coordinate oracles at those inputs to obtain $z(M) \in \bits^{4n}$.
  \item \emph{Decision.} Accept if and only if $A_K(z(M)) = 1$ (Section~\ref{sec:overlap}).
\end{enumerate}
\end{protocol}

\begin{theorem}[Classical Verification of $\BQP$]\label{thm:bqp-formal}
For every promise problem in $\BQP$, Protocol~\ref{proto:raw} is a publicly verifiable non-interactive classical argument in the $\QROM$ (Definition~\ref{def:arg}) with completeness error $2^{-\Omega(\lambda^2)}$ and adaptive $J$-query soundness error $2^{-\Omega(\lambda^2)}$ for all $J \le 2^\lambda$, using $N = O(\lambda^2 (T + 1)^8 m^5)$ history-state copies.
\end{theorem}

Here $T$ and $m$ are the gate count and history-state qubit count of $C_x$ (Section~\ref{sec:clock}), and $N = \Theta(\lambda^2/(m\rho^2))$ gives $n = mN = \Theta(\lambda^2/\rho^2)$, so Theorem~\ref{thm:code-sampler}(4) gives proof length $\Theta(n^2 \log n)$ bits (Section~\ref{sec:exact} later lowers $N$ to quadratic in $T$). The honest prover runs in $\QPT$ by Lemma~\ref{lem:ham}(4) and Theorem~\ref{thm:code-sampler}(3), and the verifier runs in deterministic polynomial time by Theorem~\ref{thm:code-sampler}(1). We prove Theorem~\ref{thm:bqp-formal} at the end of Section~\ref{sec:boundary}.

\subsection{Soundness against Adaptive Quantum Queries}\label{sec:boundary}

Following Section~\ref{sec:ov-soundness}, we convert any single-codeword low-weight overlap bound into adaptive quantum soundness for a general test (Lemma~\ref{lem:raw} and Corollary~\ref{cor:cutoff-sound}), reused in Sections~\ref{sec:exact} and~\ref{sec:sampling}. Note that a query bound is necessary, since accepting proofs exist on every no-instance for almost all oracles (Proposition~\ref{prop:exist}).

\paragraph{Weight cutoff and projectors.}
Fix a query pattern (Definition~\ref{def:shape}) satisfying~\eqref{code:budget} and code parameters satisfying the hypotheses of Theorem~\ref{thm:code-sampler} and $\rho n \ge 2\ell_{\max}$ (verified in Section~\ref{sec:code}). For a fixed instance $x$, we condition on the event that $\{r_\tau\}$ satisfies Theorem~\ref{thm:code-sampler}(2) and fix the values of $\cO$ on all domains outside $\{H_\alpha\}$. In the compressed phase (Fourier) oracle representation of $\{H_\alpha\}$ (Section~\ref{sec:qrom}), every database $D$ in the support of the state after $J$ queries has size $|D| \le J$.

\begin{figure}[t]
\centering
\begin{tikzpicture}[x=1cm, y=1cm, font=\footnotesize]
  \draw[line width=0.6pt] (0.3,0) -- (15.3,0);
  \foreach \x/\l in {0.3/$0$, 4.1/$K - 2\rho n$, 7.8/$K + \rho n$, 13.0/$K + 2\rho n$, 15.3/$c\,m_0 n$} {
    \draw[line width=0.6pt] (\x,-0.1) -- (\x,0.1);
    \node[below=3pt] at (\x,0) {\l};
  }
  \draw[hlink, line width=1.6pt] (9.1,0) -- (11.7,0);
  \foreach \x in {9.1, 11.7} {
    \draw[hlink, line width=0.9pt] (\x,-0.11) -- (\x,0.11);
  }
  \draw[hlink, line width=1.0pt] (10.4,-0.14) -- (10.4,0.14);
  \node[below=3pt, text=hlink] at (10.4,0) {$w_*$};
  \node[above=2pt, text=hlink] at (10.4,0) {boundary interval $[w_* + 1 - \ell_{\max},\; w_* + \ell_{\max}]$};
  \draw[decorate, decoration={brace, amplitude=4pt}] (0.3,0.68) -- (4.1,0.68)
    node[midway, above=5pt] {honest weight (up to $\epsilon_{\mathrm{tail}}$)};
  \draw[decorate, decoration={brace, amplitude=4pt}] (7.8,0.68) -- (15.3,0.68)
    node[midway, above=5pt] {list recovery ($\le L_J$ messages)};
  \draw[decorate, decoration={brace, amplitude=4pt, mirror}] (0.3,-0.68) -- (13.0,-0.68)
    node[midway, below=5pt] {range of the low-weight overlap bound};
\end{tikzpicture}
\caption{Sum-rank weight regimes in the soundness proof (not to scale; for the trine encoding, $\ell_{\max} = 1$ and $c\,m_0 = 2$). Any single query crossing the cutoff $w_*$ keeps both pre- and post-query weights in the boundary interval~\eqref{eq:raw-window}, where both list recovery and the low-weight overlap bound apply.}\label{fig:weights}
\end{figure}
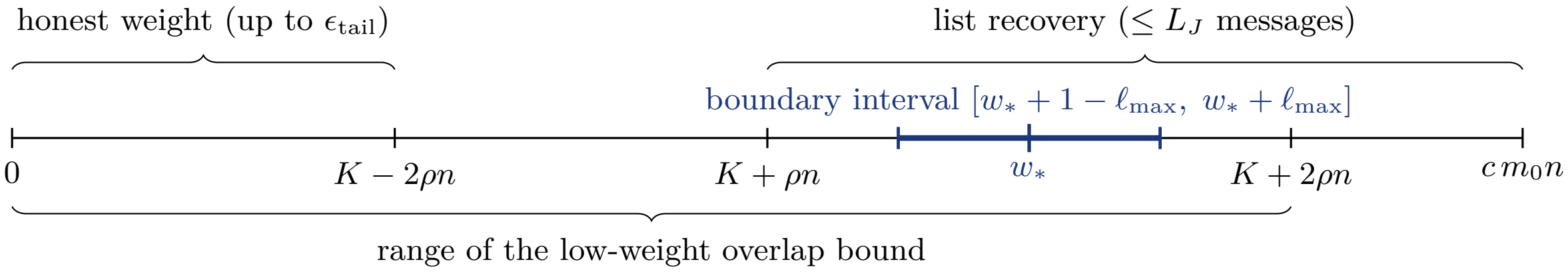

Writing $D_\alpha \subseteq \cB^{\ell_\alpha}$ for the inputs to $H_\alpha$ present in $D$, we define the database weight on $M \in \cM$ by
\[
  w_M(D) = w(s), \qquad s_\alpha = \ind\bigl\{\mathsf{in}_\alpha(y(M)) \in D_\alpha\bigr\}.
\]
Thus $w_M(D)$ equals both the sum-rank weight of the Hadamard-basis string on $M$'s $\nu$ oracle qubits and the sum-rank agreement $w_M(S)$ in Theorem~\ref{thm:code-sampler}(2) for $S = (D_1, \dots, D_\nu)$. By~\eqref{code:jump}, inserting or removing one entry of $D$ changes $w_M(D)$ by at most $\ell_{\max}$. We define the \emph{weight cutoff} $w_*$ and Hadamard-diagonal projectors
\[
  w_* = \lceil K + \rho n \rceil + \ell_{\max} - 1, \qquad
  \Pi_M = \sum_{D :\, w_M(D) \le w_*} \proj{D}_X, \qquad
  \Pi_M^+ = \sum_{D :\, w_M(D) \le w_* + \ell_{\max}} \proj{D}_X .
\]
Whenever a single query changes $w_M(D)$ across the cutoff $w_*$, the pre- and post-query weights differ by at most $\ell_{\max}$ and therefore both lie in the \emph{boundary interval} (Figure~\ref{fig:weights})
\begin{equation}\label{eq:raw-window}
  [\,w_* + 1 - \ell_{\max},\; w_* + \ell_{\max}\,] \subseteq [\,K + \rho n,\; K + 2\rho n\,] .
\end{equation}
Here $\rho n \ge 2\ell_{\max}$ gives the inclusion, so both weights lie in the range of list recovery (above $K + \rho n$) and the low-weight overlap bound (up to $K + 2\rho n$).

Now let $Q = \sum_{z \in \bits^\nu} \proj{z} \otimes Q_z$ be a test on $\nu$ qubits and an external reference $\cR$ (Definition~\ref{def:cutoff}), independent of $\{H_\alpha\}$. Set $\Pi_{\le w_0} = \sum_{w(s) \le w_0} \proj{s}_X$ and $\Pi_{\mathrm{cut}} = \Pi_{\le K + 2\rho n}$ (the upper endpoint of~\eqref{eq:raw-window}, distinct from the cutoff $w_*$ of $\Pi_M$). Since the $\nu$ oracle inputs of $M$ belong to distinct coordinate oracles, they index $\nu$ distinct oracle qubits. Let $(Q)_M$ act as $Q$ on these $\nu$ qubits and $\cR$. On these same qubits, $\Pi_M^+$ acts as $\Pi_{\le w_* + \ell_{\max}}$ and as the identity elsewhere. From $\Pi_M = \Pi_M^+ \Pi_M$, $\|A\| = \|A^\dagger\|$, and $w_* + \ell_{\max} \le K + 2\rho n$, we obtain
\begin{equation}\label{eq:rawfixed}
  \|(Q)_M \Pi_M\| \le \|(Q)_M \Pi_M^+\| = \|\Pi_M^+ (Q)_M\| \le \bigl\|(\Pi_{\mathrm{cut}} \otimes I_{\cR})\, Q\bigr\| .
\end{equation}

\begin{lemma}[Adaptive Soundness for a Fixed Test]\label{lem:raw}
Fix a query pattern, code parameters with $\rho n \ge 2\ell_{\max}$, and $\Pi_{\mathrm{cut}}$ as above, and condition on the event that $\{r_\tau\}$ satisfies Theorem~\ref{thm:code-sampler}(2). Let $Q$ be a test with $\|(\Pi_{\mathrm{cut}} \otimes I_{\cR})\, Q\| \le \epsilon_Q$. Consider a quantum prover (possibly computationally unbounded between queries) making $J$ queries ($1 \le J \le 2^\lambda$), which never acts on $\cR$ and whose initial state is independent of $\{H_\alpha\}$ (though possibly entangled with $\cR$). Let $\ket{\psi_f}$ be the joint final state of the prover, the purified oracle register for $\{H_\alpha\}$, and $\cR$, and let $\{P_{\mathrm{out}, M}\}_{M \in \cM}$ be pairwise orthogonal projectors on the prover's output register corresponding to outputting $M$. Then
\[
  \sum_{M \in \cM} \bigl\|(Q)_M P_{\mathrm{out}, M} \ket{\psi_f}\bigr\|^2 \le \bigl(1 + J\sqrt{L_J}\bigr)^2 \epsilon_Q^2,
\]
where the left-hand side is the probability that the prover outputs some $M \in \cM$ for which the test $Q$ accepts on $(z(M), \cR)$.
\end{lemma}

To prove Lemma~\ref{lem:raw}, purify the prover into a unitary $J$-query circuit on $\ket{\psi_0}$ with final state $\ket{\psi_f} = U_J O_J \cdots U_1 O_1 U_0 \ket{\psi_0}$, where $O_a$ is the $a$-th query unitary, $U_0, \dots, U_J$ are inter-query unitaries, $\ket{\psi_{a-}} = U_{a-1} O_{a-1} \cdots U_0 \ket{\psi_0}$, and $U_{>a} = U_J O_J \cdots O_{a+1} U_a$ ($U_{>J} = U_J$). We first commute a projector through the queries (Claim~\ref{cl:raw-expansion}) and bound the total squared commutator norm at one query by list recovery (Claim~\ref{cl:raw-count}). The main step of the proof of Lemma~\ref{lem:raw} then commutes $(Q)_M$ backward past the remaining evolution $U_{>a}$.

\begin{claim}[Commutator Expansion]\label{cl:raw-expansion}
Let $P$ be a projector on the oracle register with $P\ket{\psi_0} = \ket{\psi_0}$. Then
\[
  \ket{\psi_f} = P \ket{\psi_f} + \sum_{a=1}^J U_{>a}\, [O_a, P]\, \ket{\psi_{a-}}.
\]
\end{claim}

\begin{proof}
Since $P$ commutes with every inter-query unitary $U_a$ and fixes $\ket{\psi_0}$, we have $U_{>a} P O_a \ket{\psi_{a-}} = U_{>a+1} O_{a+1} P \ket{\psi_{(a+1)-}}$ for $a < J$ (and equals $P\ket{\psi_f}$ for $a = J$), while $U_{>1} O_1 P\ket{\psi_{1-}} = \ket{\psi_f}$. Telescoping over $a = 1, \dots, J$ gives the identity.
\end{proof}

Next we use list recovery to bound the total squared commutator norm at one query, in a multi-prefix form reused in Section~\ref{sec:qma} when the prover chooses a commitment prefix adaptively.

\begin{claim}[List-Recovery Bound on Query Commutators]\label{cl:raw-count}
Let $1 \le J \le 2^\lambda$, let $O$ be a query unitary, and let $\ket{\xi}$ be supported on databases with $|D| \le J$. Suppose each candidate $\gamma \in \Gamma$ specifies a domain prefix $\mathsf{pref}(\gamma)$ and a message $M(\gamma) \in \cM$, such that the list-recovery property of Theorem~\ref{thm:code-sampler}(2) holds simultaneously for every prefix $\mathsf{pref}(\gamma)$. Assume that distinct prefixes occupy disjoint coordinate-oracle domains and that at most $m_{\mathrm{pref}}$ candidates $\gamma \in \Gamma$ share any given pair $(\mathsf{pref}, M)$. Let $w_\gamma(D)$ be the database weight of $M(\gamma)$ computed on the coordinate-oracle entries of $D$ under prefix $\mathsf{pref}(\gamma)$, and define $\Pi_\gamma = \sum_{D :\, w_\gamma(D) \le w_*} \proj{D}_X$ and $\Pi_\gamma^+ = \sum_{D :\, w_\gamma(D) \le w_* + \ell_{\max}} \proj{D}_X$. Then every $\gamma \in \Gamma$ satisfies
\[
  \Pi_\gamma^+ [O, \Pi_\gamma]\ket{\xi} = [O, \Pi_\gamma]\ket{\xi},
\]
and summing over all candidates gives
\[
  \sum_{\gamma \in \Gamma} \bigl\|[O, \Pi_\gamma]\ket{\xi}\bigr\|^2 \le m_{\mathrm{pref}}\, L_J \bigl\|\ket{\xi}\bigr\|^2 .
\]
For a single fixed prefix ($\Gamma = \cM$, $m_{\mathrm{pref}} = 1$), this specializes to $\Pi_M^+ [O, \Pi_M]\ket{\xi} = [O, \Pi_M]\ket{\xi}$ and $\sum_{M \in \cM} \|[O, \Pi_M]\ket{\xi}\|^2 \le L_J \|\ket{\xi}\|^2$.
\end{claim}

\begin{proof}
Expand $\ket{\xi} = \sum_u \xi_u \ket{u}$ with the query input in the computational basis and the answer qubit and purified coordinate-oracle register in the Hadamard basis, and write $D(u)$ for the database of $\ket{u}$. By Section~\ref{sec:qrom}, $O\ket{u} = \pm\ket{\varphi(u)}$ for an involution $\varphi$ that either fixes $D(u)$ (with a possible minus sign on queries to fixed domains outside the coordinate oracles) or inserts or removes the query input in $D(u)$ (with sign $+1$). Set $\chi_\gamma(D) = \ind\{w_\gamma(D) \le w_*\}$. Terms with $\varphi(u) = u$ cancel in $[O, \Pi_\gamma]\ket{u}$, so
\[
  [O, \Pi_\gamma]\ket{\xi} = \sum_u \xi_u\, \bigl(\chi_\gamma(D(u)) - \chi_\gamma(D(\varphi(u)))\bigr)\ket{\varphi(u)}.
\]
A summand is nonzero only when $w_\gamma(D(u))$ and $w_\gamma(D(\varphi(u)))$ lie on opposite sides of $w_*$, which places both inside~\eqref{eq:raw-window}. Hence $w_\gamma(D(\varphi(u))) \le w_* + \ell_{\max}$ (so $\Pi_\gamma^+ [O, \Pi_\gamma]\ket{\xi} = [O, \Pi_\gamma]\ket{\xi}$) and $w_\gamma(D(u)) \ge K + \rho n$.

Since $\varphi$ is a bijection and $|\chi_\gamma(D(u)) - \chi_\gamma(D(\varphi(u)))| \in \bits$,
\[
  \sum_{\gamma \in \Gamma} \bigl\|[O, \Pi_\gamma]\ket{\xi}\bigr\|^2
  = \sum_u |\xi_u|^2 \cdot \bigl|\bigl\{\gamma \in \Gamma : \chi_\gamma(D(u)) \ne \chi_\gamma(D(\varphi(u)))\bigr\}\bigr|.
\]
For each $\ket{u}$ in the support of $\ket{\xi}$, every contributing $\gamma$ must have the query input of $u$ in the coordinate-oracle domain of $\mathsf{pref}(\gamma)$, which uniquely fixes $\mathsf{pref}(\gamma)$ by disjointness. At that prefix, every contributing $\gamma$ has sum-rank agreement $w_\gamma(D(u)) \ge K + \rho n$ against lists of size at most $|D(u)| \le J$, so Theorem~\ref{thm:code-sampler}(2) bounds the count by $m_{\mathrm{pref}} L_J$.
\end{proof}

\begin{proof}[Proof of Lemma~\ref{lem:raw}]
Since $\Pi_M\ket{\psi_0} = \ket{\psi_0}$ for every $M \in \cM$, we apply Claim~\ref{cl:raw-expansion} with $P = \Pi_M$ and set $\ket{\phi_{a,M}} = [O_a, \Pi_M]\ket{\psi_{a-}}$. Multiplying on the left by $(Q)_M P_{\mathrm{out}, M}$ and applying Minkowski's inequality over $M \in \cM$ give
\begin{align}
  \biggl(\sum_{M} \bigl\|(Q)_M P_{\mathrm{out}, M} \ket{\psi_f}\bigr\|^2\biggr)^{1/2}
  &\le \biggl(\sum_{M} \bigl\|(Q)_M P_{\mathrm{out}, M} \Pi_M \ket{\psi_f}\bigr\|^2\biggr)^{1/2} \notag\\
  &\quad + \sum_{a=1}^J \biggl(\sum_{M} \bigl\|(Q)_M P_{\mathrm{out}, M} U_{>a} \ket{\phi_{a,M}}\bigr\|^2\biggr)^{1/2}. \label{eq:raw-split}
\end{align}
The key step is that since $(Q)_M$ is block-diagonal in the computational basis of the oracle register and otherwise acts only on $\cR$, it commutes with $P_{\mathrm{out}, M}$ and with every query and inter-query unitary in $U_{>a}$. Commuting $(Q)_M$ past $P_{\mathrm{out}, M} U_{>a}$ and using $\Pi_M^+\ket{\phi_{a,M}} = \ket{\phi_{a,M}}$ (Claim~\ref{cl:raw-count}) together with~\eqref{eq:rawfixed} give
\[
  \bigl\|(Q)_M P_{\mathrm{out}, M} U_{>a}\ket{\phi_{a,M}}\bigr\|
  = \bigl\|P_{\mathrm{out}, M} U_{>a}\, (Q)_M \Pi_M^+ \ket{\phi_{a,M}}\bigr\|
  \le \epsilon_Q \bigl\|\ket{\phi_{a,M}}\bigr\|
\]
for every $a \in [J]$. Similarly, since $P_{\mathrm{out}, M}$ and $\Pi_M$ commute,~\eqref{eq:rawfixed} and pairwise orthogonality of $\{P_{\mathrm{out}, M}\}$ bound the first term of~\eqref{eq:raw-split} by $\epsilon_Q (\sum_M \|P_{\mathrm{out}, M}\ket{\psi_f}\|^2)^{1/2} \le \epsilon_Q$. Substituting both bounds into~\eqref{eq:raw-split} and using $\sum_M \|\ket{\phi_{a,M}}\|^2 \le L_J$ (Claim~\ref{cl:raw-count}) bound the left-hand side by $(1 + J\sqrt{L_J})\epsilon_Q$. Squaring completes the proof.
\end{proof}

\begin{corollary}[Soundness from a Low-Weight Overlap Bound]\label{cor:cutoff-sound}
Fix a family of query patterns and parameters $(n, \rho, K)$ (possibly depending on $x$, with $n = \poly(\lambda)$ uniformly over $|x| \le \lambda$) satisfying the hypotheses of Theorem~\ref{thm:code-sampler} and $\rho n \ge 2\ell_{\max}$. Let $\{Q^{(x)}\}$ be a family of computational-basis tests (with trivial reference $\cR$) satisfying $\|\Pi_{\mathrm{cut}} Q^{(x)}\| \le \epsilon_* = 2^{-\Omega(\lambda^2)}$ uniformly over all no-instances $x \in \mathsf{L}_{\mathrm{no}}$ with $|x| \le \lambda$. Then the protocol whose verifier accepts $(x, M)$ if and only if $M \in \cM$ and $Q^{(x)}$ accepts $z(M)$ has adaptive soundness error $2^{-\Omega(\lambda^2)}$ against computationally unbounded quantum provers making at most $2^\lambda$ queries.
\end{corollary}

\begin{proof}
Pad any zero-query prover with one unused query so $1 \le J \le 2^\lambda$. On each no-instance $x \in \mathsf{L}_{\mathrm{no}}$ with $|x| \le \lambda$, restricting $P_{\mathrm{out}, M}$ in Lemma~\ref{lem:raw} to outputs $(x, M)$ and adding $\epsilon_{\mathrm{code}} = e^{-n^9}$ bound the probability of outputting $x$ together with an accepting proof $M$ by $\epsilon_{\mathrm{code}} + (1 + J\sqrt{L_J})^2 \epsilon_*^2 = 2^{-\Omega(\lambda^2)}$ uniformly over $|x| \le \lambda$. A union bound over at most $2^{\lambda + 1}$ no-instances preserves this bound.
\end{proof}

\begin{proof}[Proof of Theorem~\ref{thm:bqp-formal}]
For completeness on a yes-instance $x$ ($|x| \le \lambda$), Theorem~\ref{thm:energy-test}(1)--(2) give $\epsilon_{\mathrm{tail}}, \epsilon_A = 2^{-\Omega(\lambda^2)}$ for the encoded $N$-copy history state, so Lemma~\ref{lem:honest-proof} with $k_{\mathrm{mask}} = 0^{4n}$ gives completeness error $2^{-\Omega(\lambda^2)}$. For adaptive soundness, $G_{\mathrm{wit}} = 0$ on no-instances (Lemma~\ref{lem:ham}(2)), so Theorem~\ref{thm:energy-test}(3) gives $\|\Pi_{\mathrm{cut}} Q_K\| = 2^{-\Omega(\lambda^2)}$ uniformly over $|x| \le \lambda$, and adaptive soundness follows from Corollary~\ref{cor:cutoff-sound}.
\end{proof}

\subsection{Classical Query Lower Bound and Proof of Quantumness}\label{sec:classical}

We next prove a classical query lower bound (Lemma~\ref{lem:classical-provers}), stated for a general local pattern so Sections~\ref{sec:bqp-exact} and~\ref{sec:nizk-classical} can reuse it, and recover a publicly verifiable proof of quantumness~\cite{YZ} (Corollary~\ref{cor:poq}).

\begin{lemma}[General Classical Query Lower Bound]\label{lem:classical-provers}
Fix a local query pattern with $\nu_{\mathrm{b}}$ coordinates on each block and parameters satisfying the hypotheses of Theorem~\ref{thm:code-sampler}. Set $w_* = \lceil K + \rho n \rceil + \ell_{\max} - 1$, and let $R \subseteq \bits^{\nu_{\mathrm{b}}}$. Suppose for some $w_{\mathrm{blk}} > 0$ and $0 < p < 1$, every block $i \in [n]$ and subset $S \subseteq [\nu_{\mathrm{b}}]$ satisfy either:
\begin{enumerate}[label=(\alph*)]
  \item the indicator vector of $S$ in block $i$ has sum-rank weight at least $w_{\mathrm{blk}}$, or
  \item for every fixing of $z_i|_S$, a uniform $z_i \in \bits^{\nu_{\mathrm{b}}}$ satisfies $\Pr[z_i \in R \mid z_i|_S] \le p$ (which automatically holds for every translate $R \oplus k_{\mathrm{mask}, i}$).
\end{enumerate}
Consider any verifier that accepts $M \in \cM$ only if $z(M) \oplus k_{\mathrm{mask}} \in R^n$, where $k_{\mathrm{mask}} \in \bits^{\nu_{\mathrm{b}} n}$ is determined by $M$ independently of $\{H_\alpha\}$. Then any computationally unbounded classical prover making $J$ adaptive queries ($1 \le J \le 2^\lambda$) is accepted with probability at most
\[
  \epsilon_{\mathrm{code}} + (1 + J L_J)\, p^{\,n - \lfloor w_*/w_{\mathrm{blk}} \rfloor}.
\]
\end{lemma}

\begin{proof}
Condition on the event that $\{r_\tau\}$ satisfies Theorem~\ref{thm:code-sampler}(2), fix the values of $\cO$ on all domains outside $\{H_\alpha\}$, and fix the prover's random coins so that it is deterministic. Following the query-by-query argument of Yamakawa and Zhandry~\cite[Lemma~6.9]{YZ}, let $w_a(M)$ be the sum-rank agreement of $M$ with the sets of coordinate-oracle inputs queried in the first $a$ steps. By~\eqref{code:jump}, $w_a(M)$ increases by at most $\ell_{\max}$ at each query. Any $M$ with $w_J(M) \ge \lceil K + \rho n \rceil$ satisfies $w_{a-1}(M) < \lceil K + \rho n \rceil \le w_a(M) \le w_*$ at a unique query $a \in [J]$. Conditioned on the $a$-query transcript $\mathcal{T}_a$, Theorem~\ref{thm:code-sampler}(2) bounds the set $\cL(\mathcal{T}_a)$ of messages first crossing $\lceil K + \rho n \rceil$ at step $a$ by $|\cL(\mathcal{T}_a)| \le L_J$, while all unqueried bits of $\{H_\alpha\}$ remain uniform and independent. Every $M \in \cL(\mathcal{T}_a)$ (and any output $M_{\mathrm{out}}$ with $w_J(M_{\mathrm{out}}) < \lceil K + \rho n \rceil \le w_*$) has at least $n - \lfloor w_*/w_{\mathrm{blk}} \rfloor$ blocks of weight strictly below $w_{\mathrm{blk}}$. On each such block~$i$, the oracle substring $z(M)_i$ lies in $R \oplus k_{\mathrm{mask}, i}$ independently with probability at most $p$. Taking a union bound over $M_{\mathrm{out}}$ and all $M \in \bigcup_{a=1}^J \cL(\mathcal{T}_a)$ and adding $\epsilon_{\mathrm{code}}$ gives the claimed inequality.
\end{proof}

\needspace{7\baselineskip}
\begin{proposition}[Classical Query Lower Bound for Protocol~\ref{proto:raw}]\label{prop:classical}
For any fixed instance $x$ (including any yes-instance), any computationally unbounded classical prover making $J$ adaptive queries ($1 \le J \le 2^\lambda$) is accepted by the verifier of Protocol~\ref{proto:raw} with probability at most
\[
  \epsilon_{\mathrm{code}} + (1 + J L_J)\, 4^{-(n - \lfloor w_*/2 \rfloor)},
\]
where $w_* = \lceil K + \rho n \rceil$ is the weight cutoff for the trine query pattern.
\end{proposition}

\begin{proof}
We apply Lemma~\ref{lem:classical-provers} with $k_{\mathrm{mask}} = 0^{4n}$, $w_{\mathrm{blk}} = 2$, and $p = 1/4$. A trine block has weight~$2$ whenever the subset $S \subseteq [4]$ intersects at least two of the three coordinate classes $\{1, 2\}$, $\{3\}$, and $\{4\}$. Any subset $S$ of weight at most~$1$ is therefore empty, a singleton, or $\{1, 2\}$. In $R = \{0000, 1010, 0101\}$, at most two strings share any fixed bit value in a single coordinate, and all three have distinct prefixes $00$, $10$, and $01$ on $\{1, 2\}$. Conditioned on any fixing of $z_i|_S$, the full block string $z_i$ lies in $R$ with probability at most $3/16$, $2/8 = 1/4$, or $1/4$, respectively.
\end{proof}

\begin{corollary}[Publicly Verifiable Proof of Quantumness]\label{cor:poq}
Protocol~\ref{proto:raw} satisfies classical soundness (Definition~\ref{def:arg}). Specifically, on every fixed instance $x$, any computationally unbounded classical prover making $J \le 2^\lambda$ adaptive queries is accepted with probability at most $2^{-\Omega(\lambda^2)}$. Instantiating Protocol~\ref{proto:raw} with an always-accepting circuit thus gives a publicly verifiable non-interactive proof of quantumness in the $\QROM$ with completeness error $2^{-\Omega(\lambda^2)}$ and soundness error $2^{-\Omega(\lambda^2)}$ against computationally unbounded $2^\lambda$-query classical provers.
\end{corollary}

\begin{proof}
Since $w_* = \lceil K + \rho n \rceil \le (3/2 + 5\rho)n + 2$, in the regime~\eqref{code:regime} we have $n - \lfloor w_*/2 \rfloor \ge n/5$. Padding a zero-query prover by one query and applying Proposition~\ref{prop:classical} bound any classical prover's acceptance probability by $\epsilon_{\mathrm{code}} + (1 + J L_J)\, 4^{-n/5} = 2^{-\Omega(\lambda^2)}$ for all $J \le 2^\lambda$, since $\epsilon_{\mathrm{code}} = e^{-n^9}$ and $\log(J L_J) = O(\log n + \lambda)$. For an always-accepting circuit $V_x$, Theorem~\ref{thm:bqp-formal} gives completeness error $2^{-\Omega(\lambda^2)}$.
\end{proof}

\subsection{Verifying \texorpdfstring{$\QMA$}{QMA} without Zero Knowledge}\label{sec:leak}

Since Protocol~\ref{proto:raw} uses Lemma~\ref{lem:ham}, it also verifies $\QMA$, though without zero knowledge.

\begin{corollary}[Verification of $\QMA$ without Zero Knowledge]\label{cor:rawqma}
Fix a promise problem in $\QMA$, and let $N$ be the number of copies in Theorem~\ref{thm:energy-test}. Suppose the honest prover receives $N\ell_0$ independent copies of a witness $\sigma$ satisfying $\Tr(E_x \sigma) \ge 2/3$ (when the original verifier uses complex gates, the prover first appends $\ket{-Y}$ to each witness copy as in Section~\ref{sec:real-circuits}). Then Protocol~\ref{proto:raw} (with Step~1 preparing the $N$ history states from these witness copies) achieves completeness error $2^{-\Omega(\lambda^2)}$ and adaptive $J$-query soundness error $2^{-\Omega(\lambda^2)}$ for all $J \le 2^\lambda$.
\end{corollary}

\begin{proof}
From the $N\ell_0$ witness copies, the prover prepares $N$ history states (Lemma~\ref{lem:ham}(4)) and applies $U_m$ to each to obtain a product state $\omega = \omega_1 \otimes \cdots \otimes \omega_N$ supported on $\im(U_m^{\otimes N})$ with $\Tr(\widehat{H} \omega_i) \le \eta a$. Since Theorem~\ref{thm:energy-test}(1)--(2) and Lemma~\ref{lem:honest-proof} apply to mixed states $\omega$, completeness follows as in the proof of Theorem~\ref{thm:bqp-formal}, even when $\sigma$ is mixed. Soundness carries over unchanged, since Lemma~\ref{lem:ham}(2) still gives $G_{\mathrm{wit}} = 0$ on no-instances.
\end{proof}

\paragraph{Witness leakage in Protocol~\ref{proto:raw}.}
Protocol~\ref{proto:raw} leaks witness information for $\QMA$, since anyone holding $M$ can query $\cO$ to read $z(M)$. Suppose $V_x$ always accepts while ignoring a designated witness qubit initialized to $\ket{\beta}$ ($\beta \in \bits$) in every witness copy, so that wire stays in $\ket{\beta}$ at every clock step. By~\eqref{eq:enc-zero} and Theorem~\ref{thm:code-sampler}(3), up to sampler error, the corresponding four-bit block of $z(M)$ equals $0000$ with probability $2/3$ when $\beta = 0$ and probability $0$ when $\beta = 1$. Thus an observer holding $M$ can recover $\beta$ by checking whether $0000$ appears in that block on any of the $N$ copies, with failure probability at most $3^{-N} + \negl(\lambda)$. We remove this leakage in Section~\ref{sec:qma}.
\par

\section{List-Recoverable Codes and Quantum Codeword Sampling}\label{sec:codesampler}

We now construct the code and coherent codeword sampler of Theorem~\ref{thm:code-sampler}, balancing linear structure for efficient syndrome decoding up to the decoding radius $K - 2\rho n$ against polynomial combinatorial list recovery above $K + \rho n$ (where purely linear codes can admit $J^{\Omega(n)}$ candidates). We start from an interleaved linearized Reed--Solomon (LRS) code~\cite{Mar17,BP25} over $\Fq = \mathbb{F}_{q_0^3}$, whose generator columns in each sum-rank block are closed under $\Ftwo$-addition (as sum queries require), and append hashed redundancy rows summing sparse random functions of folded Reed--Solomon evaluations~\cite{GR}. These rows cut the list size to $L_J = \poly(n, J)$ while adding only a sparse sum of rank-one perturbations to the Fourier-basis syndrome, which our decoder handles uniformly. We build the code and prove list recovery in Section~\ref{sec:code}, analyze the sampler in Section~\ref{sec:honest}, and defer parameter verification and phase-state preparation to Appendix~\ref{app:code}.
\par

\subsection{Code Construction and Polynomial List Recovery}\label{sec:code}

We instantiate the code for three query patterns satisfying~\eqref{code:budget}, each grouping $n = mN$ blocks into $N$ copies and setting $K = \lceil (\kappa_0 + 4\rho)n \rceil$, where an encoded block has expected sum-rank weight $\kappa_0$:
\begin{itemize}
  \item \emph{Trine} (Section~\ref{sec:encoding}): $(c, m_0) = (1, 2)$, $\nu = 4n$, $\ell_{\max} = 1$, $\ell_{\mathrm{tot}} = 4n$, $\kappa_0 = 3/2$.
  \item \emph{$12$-qubit} (Section~\ref{sec:exact}): $(c, m_0) = (5, 3)$, $\nu = 12n$, $\ell_{\max} = 4$, $\ell_{\mathrm{tot}} = 30n$, $\kappa_0 = 11$.
  \item \emph{Extended trine} (Appendix~\ref{app:strict}): $(c, m_0) = (1, 2)$, $\nu = 4n + N$, $\ell_{\max} = 2m$, $\ell_{\mathrm{tot}} = 6n$, $\kappa_0 = 7/4$.
\end{itemize}
The margin condition $\rho n \ge 2\ell_{\max}$ of Lemma~\ref{lem:raw} holds automatically in the regime~\eqref{code:regime} for the two local patterns, and the corresponding margin for the extended trine pattern is verified in Appendix~\ref{app:strict}. The phase-state preparation lemma is stated in Section~\ref{code:local} (and proved in Appendix~\ref{app:prepare}) for local patterns, and in Lemma~\ref{se-b:prep} for the extended trine pattern.

\subsubsection{Code Construction}\label{code:definition}

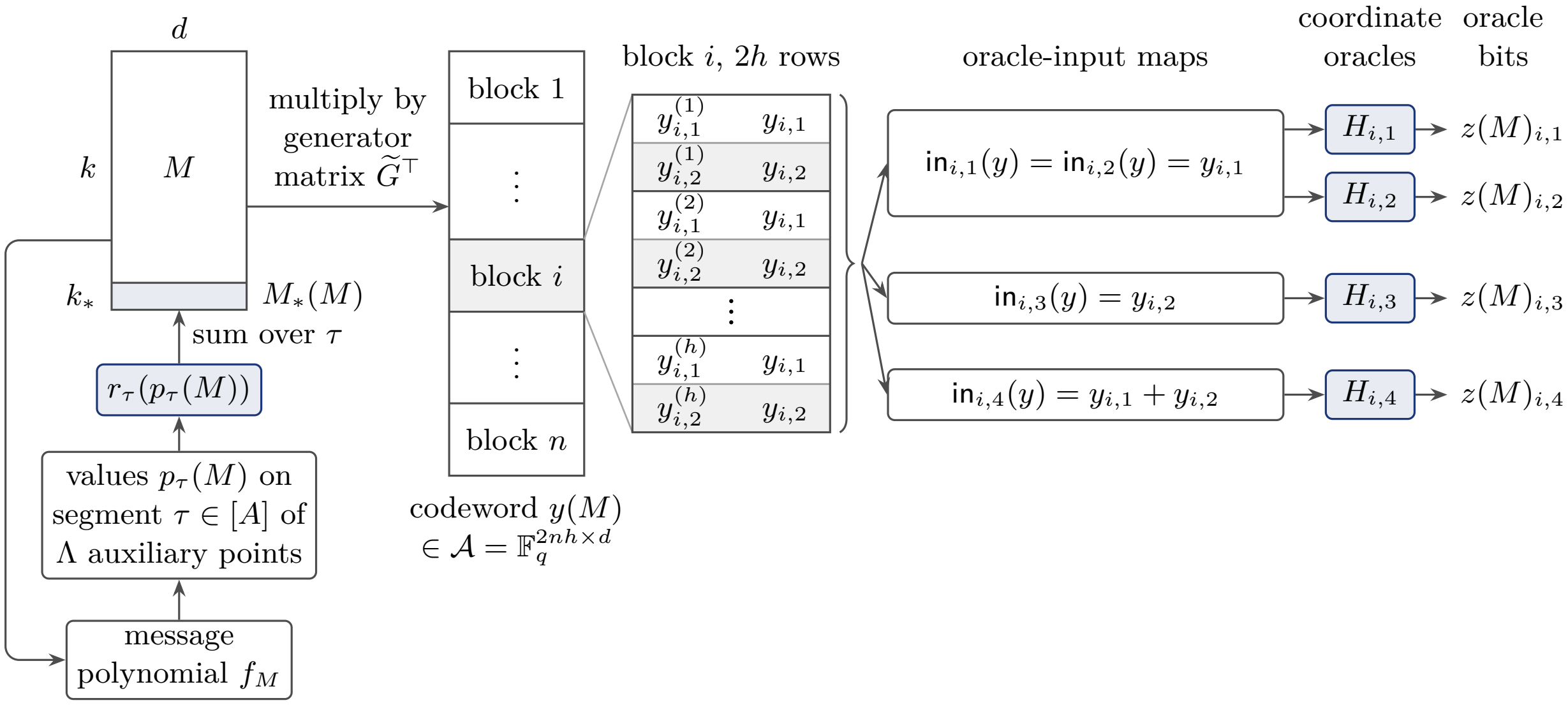
\begin{figure}[t]
\centering
\begin{tikzpicture}[
    every node/.style={font=\footnotesize},
    line/.style={black!70, line width=0.6pt},
    zoom/.style={black!35, line width=0.5pt},
    arr/.style={black!70, line width=0.6pt, -{Stealth[length=5pt]}},
    box/.style={draw=black!70, line width=0.6pt, rounded corners=2pt, inner sep=3pt, align=center},
    acc/.style={draw=hlink, line width=0.6pt, fill=hlink!10, rounded corners=2pt, inner sep=3pt, align=center},
    head/.style={font=\footnotesize, align=center, anchor=south, inner sep=1pt},
  ]
  \fill[hlink!10] (0.4,4.48) rectangle (1.8,4.76);
  \draw[line] (0.4,4.48) rectangle (1.8,7.16);
  \draw[line] (0.4,4.76) -- (1.8,4.76);
  \node at (1.1,5.96) {$M$};
  \node[anchor=east] at (0.38,5.96) {$k$};
  \node[anchor=east] at (0.38,4.62) {$k_*$};
  \node[anchor=south] at (1.1,7.16) {$d$};
  \node[anchor=west] at (1.82,4.62) {$M_*(M)$};
  \node[box] (fM) at (1.1,0.85) {message\\polynomial $f_M$};
  \node[box] (pM) at (1.1,2.35) {values $p_\tau(M)$ on\\segment $\tau \in [A]$ of\\$\Lambda$ auxiliary points};
  \node[acc] (rM) at (1.1,3.65) {$r_\tau(p_\tau(M))$};
  \draw[arr] (fM) -- (pM);
  \draw[arr] (pM) -- (rM);
  \draw[arr] (rM) -- (1.1,4.48) node[midway, right, text=black] {sum over $\tau$};
  \draw[arr, rounded corners=4pt] (0.4,5.2) -- (-0.70,5.2) |- (fM.west);
  \draw[arr] (1.8,5.55) -- (3.9,5.55);
  \node[align=center, anchor=south] at (2.85,5.63) {multiply by\\generator\\matrix $\widetilde{G}^{\top}$};
  \fill[black!6] (3.9,4.46) rectangle (5.3,5.21);
  \draw[line] (3.9,2.76) rectangle (5.3,7.16);
  \foreach \y in {3.51,4.46,5.21,6.41} \draw[line] (3.9,\y) -- (5.3,\y);
  \node at (4.6,6.785) {block $1$};
  \node at (4.6,5.86) {$\vdots$};
  \node at (4.6,4.835) {block $i$};
  \node at (4.6,4.03) {$\vdots$};
  \node at (4.6,3.135) {block $n$};
  \node[align=center, anchor=north] at (4.6,2.7) {codeword $y(M)$\\$\in \cA = \Fq^{2nh \times d}$};
  \draw[zoom] (5.3,5.21) -- (5.8,6.71);
  \draw[zoom] (5.3,4.46) -- (5.8,3.21);
  \foreach \k/\lab/\sym/\shade in {0/{y_{i,1}^{(1)}}/{y_{i,1}}/white, 1/{y_{i,2}^{(1)}}/{y_{i,2}}/black!6,
      2/{y_{i,1}^{(2)}}/{y_{i,1}}/white, 3/{y_{i,2}^{(2)}}/{y_{i,2}}/black!6,
      5/{y_{i,1}^{(h)}}/{y_{i,1}}/white, 6/{y_{i,2}^{(h)}}/{y_{i,2}}/black!6}{
    \fill[\shade] (5.8,6.71-0.5*\k-0.5) rectangle (7.85,6.71-0.5*\k);
    \node[anchor=base west] at (5.92,6.71-0.5*\k-0.34) {$\lab$};
    \node[anchor=base east] at (7.76,6.71-0.5*\k-0.34) {$\sym$};
  }
  \foreach \y in {6.21,5.21,3.71} \draw[black!40, line width=0.5pt] (5.8,\y) -- (7.85,\y);
  \foreach \y in {5.71,4.71,4.21} \draw[line] (5.8,\y) -- (7.85,\y);
  \draw[line] (5.8,3.21) rectangle (7.85,6.71);
  \foreach \dy in {-0.11,0,0.11} \fill (6.825,4.46+\dy) circle (0.6pt);
  \draw[line, decorate, decoration={brace, amplitude=4pt}] (7.95,6.71) -- (7.95,3.21);
  \node[box, minimum width=4.10cm, minimum height=1.1cm] (P12) at (10.50,6.0) {$\mathsf{in}_{i,1}(y) = \mathsf{in}_{i,2}(y) = y_{i,1}$};
  \node[box, minimum width=4.10cm] (P3) at (10.50,4.6) {$\mathsf{in}_{i,3}(y) = y_{i,2}$};
  \node[box, minimum width=4.10cm] (P4) at (10.50,3.6) {$\mathsf{in}_{i,4}(y) = y_{i,1} + y_{i,2}$};
  \foreach \p in {P12,P3,P4} \draw[arr] (8.18,4.96) -- (\p.west);
  \foreach \t/\y in {1/6.35,2/5.65,3/4.6,4/3.6}{
    \node[acc, minimum width=0.92cm] (H\t) at (13.45,\y) {$H_{i,\t}$};
    \node[anchor=west] (Z\t) at (14.25,\y) {$z(M)_{i,\t}$};
    \draw[arr] (H\t) -- (Z\t);
  }
  \draw[arr] (P12.east |- H1) -- (H1);
  \draw[arr] (P12.east |- H2) -- (H2);
  \draw[arr] (P3) -- (H3);
  \draw[arr] (P4) -- (H4);
  \node[head] at (6.825,6.85) {block $i$, $2h$ rows\strut};
  \node[head] at (10.50,6.85) {oracle-input maps\strut};
  \node[head] at (13.45,6.85) {coordinate\strut\\oracles\strut};
  \node[head] at (14.83,6.85) {oracle\strut\\bits\strut};
\end{tikzpicture}
\caption{Codeword structure $y(M)$ (Section~\ref{code:definition}) and oracle-input maps of one block for the trine pattern (not to scale). The $k_*$ hashed redundancy rows $M_*(M) = \sum_{\tau=1}^A r_\tau(p_\tau(M))$ sum over $A$ segments of auxiliary points of $f_M$ (shaded elements depend on $\cO$). Within block~$i$, the rows of $y_{i,1}, y_{i,2} \in \cB = \Fq^{h \times d}$ (indicated at right) alternate across $h$ row groups (here row pairs), where $y_{i,r}^{(j)}$ denotes row~$j \in [h]$ of $y_{i,r}$.}\label{fig:codeword}
\end{figure}

\paragraph{Regime and matrix spaces.}
Fix an $n$-block query pattern satisfying~\eqref{code:budget}, a public prefix $(x, \salt, \mathsf{cm})$, and $(\rho, K)$ in the regime~\eqref{code:regime} with $K + \rho n \le c\,m_0 n$ (verified for all three patterns above in Appendices~\ref{app:code-params}, \ref{ex6:code}, and~\ref{app:strict}). As in Figure~\ref{fig:codeword}, we append $k_*$ hashed redundancy rows $M_*(M)$ below a $k \times d$ message matrix $M$ and left-multiply by the transpose $\widetilde{G}^{\top}$ of a deterministic linearized Reed--Solomon (LRS) generator matrix $\widetilde{G}$. Recall from Section~\ref{sec5:interface-thm} that the domain-separation prefix of $\{r_\tau\}$ omits $\mathsf{cm}$, whereas that of $\{H_\alpha\}$ includes it.

The code uses $\Fq = \mathbb{F}_{q_0^3}$ ($q_0 = 2^{e_0}$, $q = n^{\Theta(1)}$), folding parameter $\Lambda = \lambda + O(1)$, and four dimensions fixed in~\eqref{eq:code-params}: interleaving order $d = \Theta(1/\rho)$, symbol height $h = \Theta(\Lambda^2/\rho)$, message height $k = Kh$ (so the weight threshold $K = k/h$ is the normalized constituent code dimension), and redundancy height $k_* = \Theta(\rho nh)$. The message space, ambient space, and symbol alphabet are
\[
  \cM = \Fq^{k \times d}, \qquad \cA = \Fq^{c\, m_0 nh \times d}, \qquad \cB = \Fq^{h \times d},
\]
so that $\cA \cong \cB^{c\,m_0 n}$. On any matrix space $\cV$ over $\Fq$, we write $\langle E, y \rangle_{\mathrm{F}} = \Tr(E^{\top} y)$ for the $\Fq$-bilinear Frobenius inner product. Index the rows of $y \in \cA$ lexicographically by $(i, j, c', r) \in [n] \times [h] \times [c] \times [m_0]$ (block, row index, cell, and intra-cell symbol). The $m_0$ rows with fixed $(i, j, c')$ form \emph{row group} $(i, j, c')$ (one length-$m_0$ LRS sum-rank block, or \emph{shot}), while the $h$ rows with fixed $(i, c', r)$ form the symbol $y^{(i,c',r)} \in \cB$ ($y_{i,r} = y^{(i,1,r)}$ for the $c = 1$ trine pattern).

\paragraph{Fields and code locators.}
We take $q_0 = 2^{e_0}$ with the odd exponent $e_0$ from~\eqref{eq:code-params} and set $\Fq = \mathbb{F}_{q_0^3}$. The Frobenius automorphism $\sigma_{\mathrm{F}}(b) = b^{q_0}$ has order three with fixed field $\mathbb{F}_{q_0}$. Fixing any $\beta \in \Fq \setminus \mathbb{F}_{q_0}$ gives an $\mathbb{F}_{q_0}$-basis $\{1, \beta, \beta^2\}$ of $\Fq$. The $\mathbb{F}_{q_0}$-linear injection $\iota \colon \mathbb{F}_{q_0}^{m_0} \to \Fq$ maps $e = (e^{(1)}, \dots, e^{(m_0)})$ to $\iota(e) = \sum_{r=1}^{m_0} e^{(r)}\, \beta^{r-1} \in \Fq$ (a code locator in $\widetilde{G}$ below).

Fix a primitive element $\gamma \in \mathbb{F}_{q_0}^\times$. Both fields and $\gamma$ can be constructed deterministically in time $\poly(q_0) = \poly(n)$. Grouping consecutive powers of $\gamma$ into $A$ \emph{segments} of length $\Lambda$, we define the set $\cX \subseteq \mathbb{F}_{q_0}^\times$ of \emph{auxiliary points} by
\[
  x_{\tau, t} = \gamma^{(\tau - 1)\Lambda + t - 1} = \gamma^{t-1} x_{\tau, 1}, \qquad 1 \le \tau \le A,\quad 1 \le t \le \Lambda.
\]
We deterministically assign $cnh$ distinct elements of $\mathbb{F}_{q_0}^\times \setminus \cX$ to the $cnh$ row groups as their \emph{conjugacy-class representatives} (or \emph{block representatives}; feasible since $cnh + A\Lambda < q_0 - 1$, Appendix~\ref{app:code-params}). Since $e_0$ is odd, $\gcd(3, q_0 - 1) = 1$, so cubing is a bijection on $\mathbb{F}_{q_0}^\times$ and all block representatives and auxiliary points have distinct cubes.

\paragraph{The structured generator matrix.}
Querying a sum such as $y_{i,1} + y_{i,2}$ adds their generator columns. Since standard Reed--Solomon columns $(1, x, x^2, \dots)^{\top}$ are not closed under addition, we use an interleaved LRS code~\cite{Mar17,BP25} over $\Fq$. For $k' \ge 1$, block representative $a \in \mathbb{F}_{q_0}$, and code locator $b \in \Fq$, set
\[
  g_{k'}(a, b) = \bigl(a^t\, \sigma_{\mathrm{F}}^t(b)\bigr)_{0 \le t < k'}^{\top}, \qquad
  u_{k'}(x) = g_{k'}(x, 1) = (1, x, \dots, x^{k'-1})^{\top}.
\]
Since $\sigma_{\mathrm{F}}^3 = \mathrm{id}$ and $\sigma_{\mathrm{F}}^t$ is $\mathbb{F}_{q_0}$-linear, $\sigma_{\mathrm{F}}^t(b)$ depends only on $t \bmod 3$ and $g_{k'}(a, b)$ is $\mathbb{F}_{q_0}$-linear in $b$. The \emph{generator matrix} $\widetilde{G} \in \Fq^{(k + k_*) \times c\,m_0 nh}$ has column $g_{k+k_*}(a, \beta^{r-1})$ at $(i, j, c', r)$, where $a$ is the block representative of row group $(i, j, c')$. Combining a row group's $m_0$ columns with coefficients $e \in \Ftwo^{m_0}$ thus gives $g_{k+k_*}(a, \iota(e))$. Write $G \in \Fq^{k \times c\,m_0 nh}$ and $G_* \in \Fq^{k_* \times c\,m_0 nh}$ for the first $k$ and last $k_*$ rows of $\widetilde{G}$; then $G$ generates the constituent LRS code $C$ and is the parity-check matrix of the dual code $C^\perp = \ker(G)$~\cite{CD21}.

\paragraph{Message polynomial and hashed rows.}
We set $u(X) = u_k(X) = (1, X, \dots, X^{k-1})^{\top}$ and $v(X) = (1, X^k, \dots, X^{(d-1)k})^{\top}$. To each message matrix $M \in \cM$, we associate the \emph{message polynomial} $f_M$ and its folded evaluation tuples $p_\tau(M)$ ($\tau \in [A]$) by
\[
  f_M(X) = u(X)^{\top} M v(X), \qquad
  p_\tau(M) = \bigl(f_M(x_{\tau, t})\bigr)_{t=1}^{\Lambda} \in \Fq^{\Lambda}.
\]
The coefficients of $f_M$ are precisely the $kd$ entries of $M$ (so $\deg f_M < kd$), and $f_M(x) = \langle u(x)v(x)^{\top}, M \rangle_{\mathrm{F}}$.

From $\cO$, we derive $A$ independent random functions $r_1, \dots, r_A \colon \Fq^{\Lambda} \to \Fq^{k_* \times d}$. Each pair $(\tau, \zeta) \in [A] \times \Fq^{\Lambda}$ is independently marked \emph{active} with exact probability $p_{\mathrm{act}}$ from~\eqref{eq:code-params} (since $A$ is a power of two and $A p_{\mathrm{act}} \in \mathbb{Z}$, we test whether a $(\log_2 A)$-bit integer derived from $\cO$ is less than $A p_{\mathrm{act}}$). If $(\tau, \zeta)$ is active, $r_\tau(\zeta) \in \Fq^{k_* \times d}$ is uniform; otherwise $r_\tau(\zeta) = 0$. Each message $M$ thus activates $Ap_{\mathrm{act}} = \Theta(n\Lambda)$ terms in expectation. We define the \emph{hashed redundancy rows} $M_*(M)$ and \emph{codeword} $y(M)$ by
\[
  M_*(M) = \sum_{\tau=1}^A r_\tau\bigl(p_\tau(M)\bigr), \qquad
  y(M) = G^{\top} M + G_*^{\top} M_*(M) = \widetilde{G}^{\top} \begin{bmatrix} M \\ M_*(M) \end{bmatrix}.
\]

\paragraph{Oracle inputs, coordinate oracles, and parameters.}
Recall the oracle-input maps $\mathsf{in}_\alpha \colon \cA \to \cB^{\ell_\alpha}$ and oracle bits $z(y)_\alpha = H_\alpha(\mathsf{in}_\alpha(y))$, $z(M) = z(y(M))$ from Section~\ref{sec5:interface-thm}. Each $\mathsf{in}_\alpha$ is $\Fq$-linear and surjective, and computing the oracle inputs of $M$ makes one query to each of the $A = \poly(n)$ functions $\{r_\tau\}$ and none to $\{H_\alpha\}$. This proves Theorem~\ref{thm:code-sampler}(1).

We set
\begin{equation}\label{eq:code-params}
\begin{aligned}
  h &= \Theta(\Lambda^2/\rho), &\quad
  d &= \Theta(1/\rho), &\quad
  k &= Kh, &\quad
  k_* &= \lfloor \rho nh / 2 \rfloor, \\
  A &= \Theta(n^6), &\quad
  p_{\mathrm{act}} &= \Theta(n\Lambda / A), &\quad
  t_{\max} &= \Theta(n\Lambda^2), &\quad
  q &= q_0^3,
\end{aligned}
\end{equation}
with $A$ a power of two and $q_0 = 2^{e_0} = \Theta(n^{12})$ ($e_0$ odd), where $t_{\max}$ is the perturbation sparsity bound of Section~\ref{code:decoder} and the exponents of $n$ are convenient, unoptimized choices. Choosing the hidden constants in order (Appendix~\ref{app:code-params}, Remark~\ref{rem:concrete-constants}) ensures $A p_{\mathrm{act}} = C_{\mathrm{act}} n\Lambda$, $t_{\max} = C_{\mathrm{sp}} n\Lambda^2$ with $C_{\mathrm{sp}}\log 2 > 2 C_{\mathrm{act}}$, $\rho nh \ge 4 t_{\max}$, $d \ge 9c\,m_0/\rho$ (so $k_* d > 6nh$), and $cnh + A\Lambda < q_0 - 1$.

\subsubsection{Rank Properties}\label{code:ranks}

For any family of subspaces $V_{i,c'} \subseteq \Ftwo^{m_0}$ of total dimension $w = \sum_{i,c'} \dim V_{i,c'}$, fix a canonical $\Ftwo$-basis (for example, in reduced row-echelon form) of each $V_{i,c'}$. The associated \emph{basis matrix} $B \in \Fq^{c\,m_0 nh \times hw}$ has, for each cell $(i, c')$, basis vector $e$, and row index $j \in [h]$, a column equal to $e$ on row group $(i, j, c')$ and $0$ elsewhere (written $B_s$ when $V_{i,c'} = V_{i,c'}(s)$). Clearly $B$ has full column rank $hw$, and since $\iota$ is $\mathbb{F}_{q_0}$-linear and injective, the images $\iota(e)$ of the basis vectors of $V_{i,c'}$, together with $\iota(e')$ for any $e' \in \Ftwo^{m_0} \setminus V_{i,c'}$, are $\mathbb{F}_{q_0}$-linearly independent.

Writing $T_a(b) = \sigma_{\mathrm{F}}(b)a$ gives $g_{k'}(a, b) = (T_a^t(b))_{0 \le t < k'}^{\top}$, and distinct elements $a \ne a'$ of $\mathbb{F}_{q_0}^\times$ lie in distinct $\sigma_{\mathrm{F}}$-conjugacy classes, since $\operatorname{N}_{\Fq/\mathbb{F}_{q_0}}(a'/a) = (a'/a)^3 \ne 1$. Any matrix with columns $g_{k'}(a_j, b_{j,r})$ ($1 \le r \le n_j$) at distinct conjugacy-class representatives $a_j \in \mathbb{F}_{q_0}^\times$ whose code locators $\{b_{j,r}\}_{r=1}^{n_j}$ are $\mathbb{F}_{q_0}$-linearly independent for each $j$ is therefore a generalized Moore matrix of full rank $\min\bigl(k', \sum_j n_j\bigr)$ (Theorem~4.5 of~\cite{LL88}, Theorem~2 of~\cite{Mar17}, Proposition~2 of~\cite{BP25}). Comparing row and column counts immediately gives Lemma~\ref{code:rank}.

\begin{lemma}[Full Rank of Subspace-Projected Generator Matrices]\label{code:rank}
For any family of subspaces $V_{i,c'} \subseteq \Ftwo^{m_0}$ of total dimension $w$ and its basis matrix $B$ (in particular $B = B_s$ with $w = w(s)$):
\begin{enumerate}
  \item If $w \ge K + \rho n$, then $\widetilde{G} B$ has full row rank $k + k_*$.
  \item If $w \le K - \rho n$ and $S \subseteq \cX$ satisfies $|S| \le t_{\max} + 1$, then the columns of $GB$ together with $\{u(x) : x \in S\}$ are linearly independent.
  \item For any $S \subseteq \cX$ and any integer $k'$ with $hw + |S| + 1 \le k' \le k$, the restrictions of the columns of $GB$ and $\{u(x) : x \in S\}$ to their first $k'$ rows remain linearly independent after adjoining either one column $g_{k'}(a, \iota(e))$ at a block representative $a$ of cell $(i, c')$ with $e \in \Ftwo^{m_0} \setminus V_{i,c'}$, or one column $u_{k'}(x)$ with $x \in \cX \setminus S$.
\end{enumerate}
\end{lemma}

\begin{proof}
Each matrix is a generalized Moore matrix with $\mathbb{F}_{q_0}$-linearly independent code locators at distinct block representatives and auxiliary points, and hence has full rank by~\cite{LL88,Mar17,BP25}. Comparing dimensions gives: (1) $hw \ge k + \rho nh \ge k + k_*$ columns and $k + k_*$ rows; (2) $hw + |S| \le k - \rho nh + t_{\max} + 1 \le k$ columns (since $\rho nh \ge 4t_{\max}$, Appendix~\ref{app:code-params}) and $k$ rows; (3) $hw + |S| + 1 \le k'$ columns and $k'$ rows.
\end{proof}

In particular, taking $B = I$ in item~(1) (since $K + \rho n \le c\,m_0 n$) shows that $\widetilde{G}$ has full row rank $k + k_*$ and $M \mapsto G^{\top} M$ is injective.

\subsubsection{Polynomial List Recovery}\label{code:recovery}

We now prove combinatorial list-recoverability (Theorem~\ref{thm:code-sampler}(2), Lemma~\ref{lem:lists}), cutting the list size from up to $(J + 1)^\nu$ ($J^{\Omega(n)}$ for $J \ge 2$) for linear rank alone to $L_J = \poly(n, J)$ by extracting a sequence of messages with fresh segments so independent randomness from $\{r_\tau\}$ applies at each step. We first bound the number of messages matching folded evaluation lists using multiplicity-one interpolation~\cite[Lemma~4.1 and Section~5.1]{GR}.

\begin{claim}[Folded Reed--Solomon List Recovery]\label{cl:folded}
Fix an integer $1 \le J \le 2^\lambda$ and set $N_{\mathrm{seq}} = n^8 J$. For any lists $\mathcal{U}_1, \dots, \mathcal{U}_A \subseteq \Fq^{\Lambda}$, each of size at most $N_{\mathrm{seq}}$, at most $L_J = (nJ)^{O(1)}$ matrices $M \in \cM$ satisfy $p_\tau(M) \in \mathcal{U}_\tau$ for at least $A/2$ segments $\tau \in [A]$.
\end{claim}

\begin{proof}
Projecting $\Fq \to \mathbb{F}_{q_0}$ in the basis $\{1, \beta, \beta^2\}$ gives three coordinate matrices $M_\theta \in \mathbb{F}_{q_0}^{k \times d}$ ($\theta \in \{0, 1, 2\}$). Since all $x_{\tau, t}$ lie in $\mathbb{F}_{q_0}$, each projection commutes with evaluation, so bounding the number of agreeing matrices $M_\theta \in \mathbb{F}_{q_0}^{k \times d}$ for each $\theta$ by $L_0 = (nJ)^{O(1)}$ gives $L_J = L_0^3 = (nJ)^{O(1)}$.

Set $m_{\mathrm{var}} = 2\lceil \log_n(A N_{\mathrm{seq}})\rceil + 2$. By Appendix~\ref{app:code-params}, $m_{\mathrm{var}} \le \Lambda$, $\binom{n + m_{\mathrm{var}}}{m_{\mathrm{var}}} > A N_{\mathrm{seq}}$, $nkd < A/2$, and $n, kd < q_0 - 1$. There therefore exists a nonzero polynomial $Q(Y_0, \dots, Y_{m_{\mathrm{var}} - 1})$ over $\mathbb{F}_{q_0}$ of total degree at most $n$ that vanishes on the first $m_{\mathrm{var}}$ coordinates of every projected list entry. For any agreeing $M' \in \mathbb{F}_{q_0}^{k \times d}$, the univariate polynomial $Q(f_{M'}(X), f_{M'}(\gamma X), \dots, f_{M'}(\gamma^{m_{\mathrm{var}} - 1} X))$ has degree strictly less than $nkd < A/2$ and vanishes on at least $A/2$ distinct points $x_{\tau, 1}$, and hence vanishes identically. By the root-finding reduction of~\cite[Lemma~4.1 and Section~5.1]{GR} modulo the irreducible binomial $X^{q_0 - 1} - \gamma$ (valid since $Q$ has degree at most $n < q_0$ in each variable and $\deg f_{M'} < kd < q_0 - 1$), $f_{M'}(X) \bmod (X^{q_0 - 1} - \gamma)$ is a root of the nonzero univariate polynomial $Q(Y, Y^{q_0}, \dots, Y^{q_0^{m_{\mathrm{var}} - 1}})$ of degree at most $L_0 = n q_0^{m_{\mathrm{var}} - 1} = (nJ)^{O(1)}$. Since $\deg f_{M'} < q_0 - 1$ and $M' \mapsto f_{M'}$ is injective, at most $L_0$ matrices $M'$ agree.
\end{proof}

Note that we use multiplicity-one interpolation~\cite{GR} rather than linear-algebraic list-recovery bounds~\cite{KRSW}, since the input list size $N_{\mathrm{seq}} = n^8 J$ exceeds the folding parameter $\Lambda$.

\begin{lemma}[Simultaneous Polynomial List Recovery]\label{lem:lists}
With probability at least $1 - \epsilon_{\mathrm{code}}$ over $\{r_\tau\}$, where $\epsilon_{\mathrm{code}} = e^{-n^9}$, the following holds simultaneously for every integer $1 \le J \le 2^{\lambda}$ and every collection $S = (S_\alpha)_{\alpha \in [\nu]}$ of input lists $S_\alpha \subseteq \cB^{\ell_\alpha}$ with $|S_\alpha| \le J$: at most $L_J = (nJ)^{O(1)}$ messages $M \in \cM$ have sum-rank agreement $w_M(S) \ge K + \rho n$.
\end{lemma}

\begin{proof}
Fix $1 \le J \le 2^\lambda$, set $N_{\mathrm{seq}} = n^8 J$, and fix one collection $S = (S_\alpha)_{\alpha \in [\nu]}$ with $|S_\alpha| \le J$.

\proofstep{Step 1: counting candidate pairs.}
We consider all \emph{candidate pairs} $(M, Y_*) \in \cM \times \Fq^{k_* \times d}$ whose word $G^{\top} M + G_*^{\top} Y_*$ has sum-rank agreement at least $K + \rho n$ against $S$. This candidate-pair set depends only on $G, G_*$, and $S$, independently of $\{r_\tau\}$. For each such pair and each $\alpha \in [\nu]$, we record $\mathsf{in}_\alpha(G^{\top} M + G_*^{\top} Y_*)$ if it lies in $S_\alpha$, and $\bot$ otherwise. Since at most $(J + 1)^{\nu}$ records exist, it suffices to show that each record uniquely determines $(M, Y_*)$. The non-$\bot$ positions fix the indicator $s \in \bits^{\nu}$ of weight $w(s) \ge K + \rho n$ and its basis matrix $B = B_s$. Since the matched query vectors in each cell span the cell subspace $V_{i,c'}(s)$, the recorded oracle inputs determine
\[
  B^{\top}\bigl(G^{\top} M + G_*^{\top} Y_*\bigr) = (\widetilde{G} B)^{\top} \begin{bmatrix} M \\ Y_* \end{bmatrix}.
\]
By Lemma~\ref{code:rank}(1), $(\widetilde{G} B)^{\top}$ is injective, so at most $(J + 1)^{\nu}$ candidate pairs exist.

\proofstep{Step 2: extracting fresh segments.}
Every solution $M$ with $w_M(S) \ge K + \rho n$ gives a candidate pair $(M, Y_*)$ satisfying $Y_* = M_*(M)$. Along a sequence $M_1, M_2, \dots$, we call segment $\tau \in [A]$ \emph{fresh} for $M_j$ if $p_\tau(M_j) \notin \{p_\tau(M_1), \dots, p_\tau(M_{j-1})\}$.

Suppose more than $L_J$ candidate pairs satisfy $Y_* = M_*(M)$ (necessarily with distinct $M$). We greedily select $N_{\mathrm{seq}}$ pairs $(M_1, Y_{*,1}), \dots, (M_{N_{\mathrm{seq}}}, Y_{*,N_{\mathrm{seq}}})$ so each $M_j$ has more than $A/2$ fresh segments. Given the first $j - 1 < N_{\mathrm{seq}}$ pairs, each list $\mathcal{U}_\tau = \{p_\tau(M_1), \dots, p_\tau(M_{j-1})\}$ has size at most $j - 1 < N_{\mathrm{seq}}$ and already contains $p_\tau(M_r)$ for all $r < j$. By Claim~\ref{cl:folded}, at most $L_J$ matrices (including $M_1, \dots, M_{j-1}$) agree on at least $A/2$ segments, so some remaining pair $(M_j, Y_{*,j})$ has more than $A/2$ fresh segments.

\proofstep{Step 3: deferred sampling and union bound.}
Fix any fresh sequence $((M_1, Y_{*,1}), \dots, (M_{N_{\mathrm{seq}}}, Y_{*,N_{\mathrm{seq}}}))$ (determined by $M_1, \dots, M_{N_{\mathrm{seq}}}$, independently of $\{r_\tau\}$), and reveal $r_\tau(p_\tau(M_j))$ and its activity indicator sequentially for $j = 1, \dots, N_{\mathrm{seq}}$.

At step~$j$, the activity indicators of the fresh segments of $M_j$ (of which there are more than $A/2$) are independent of steps $1, \dots, j - 1$, so the probability that none of them is active is at most $(1 - p_{\mathrm{act}})^{A/2} \le e^{-(C_{\mathrm{act}}/2)n\Lambda}$. Conditioned on at least one active fresh segment, $M_*(M_j)$ is uniform over $\Fq^{k_* \times d}$ and matches $Y_{*,j}$ with probability $q^{-k_* d}$. Multiplying over $j \in [N_{\mathrm{seq}}]$ gives
\[
  \Pr\bigl[\forall\, j \in [N_{\mathrm{seq}}],\; Y_{*,j} = M_*(M_j)\bigr]
  \le \bigl(e^{-(C_{\mathrm{act}}/2)n\Lambda} + q^{-k_* d}\bigr)^{N_{\mathrm{seq}}}.
\]
There are at most $\prod_{\alpha=1}^\nu (q^{\ell_\alpha hd} + 1)^J \le (q^{hd} + 1)^{\ell_{\mathrm{tot}} J}$ collections $S$ and at most $(J + 1)^{\nu N_{\mathrm{seq}}}$ sequences of $N_{\mathrm{seq}}$ candidate pairs for each $S$. For sufficiently large $C_{\mathrm{act}}$ (Appendix~\ref{app:code-params}), we have $(J + 1)^{\nu}(e^{-(C_{\mathrm{act}}/2)n\Lambda} + q^{-k_* d}) \le e^{-2n\Lambda}$ and $(q^{hd} + 1)^{\ell_{\mathrm{tot}} J} \le e^{n\Lambda N_{\mathrm{seq}}}$. A union bound over collections and sequences bounds the failure probability by $e^{-n\Lambda N_{\mathrm{seq}}} \le \frac{1}{2} e^{-n^9 J}$, and summing over $1 \le J \le 2^\lambda$ gives total error at most $e^{-n^9}$.
\end{proof}

Lemma~\ref{lem:lists} proves Theorem~\ref{thm:code-sampler}(2).
\par

\subsection{Coherent Decoding and Codeword Sampling}\label{sec:honest}

We now construct the quantum codeword sampler of Theorem~\ref{thm:code-sampler}(3), following~\cite{YZ} and decoded quantum interferometry~\cite{DQI} (see also~\cite{KKRR26,RS26} for quantum decoding beyond Hamming space and single-coordinate constraints). Unlike the linear case, the hashed redundancy rows require a second decoder call on a perturbed syndrome (Section~\ref{code:algorithm}) and simultaneous decoding over all sparse perturbations (the main technical step, Section~\ref{code:decoder}). The correlated queries of our patterns in turn require coherent phase-state preparation (Section~\ref{code:local}).

\subsubsection{The Codeword-Sampling Algorithm}\label{code:algorithm}

On any matrix space $\cV$ over $\Fq$, define the additive character $\chi_E(y) = (-1)^{\operatorname{tr}_{\Fq/\Ftwo}\langle E, y \rangle_{\mathrm{F}}}$ and self-inverse Fourier transform $\QFT_{\cV}$ with entries $\bra{E}\QFT_{\cV}\ket{y} = \chi_E(y)/\sqrt{|\cV|}$ (implemented by bitwise Hadamards in a self-dual $\Ftwo$-basis of $\Fq$). We write $\mathbf{r} = \{r_\tau\}_{\tau \in [A]}$ and $\mathbf{H} = \{H_\alpha\}_{\alpha \in [\nu]}$ for the auxiliary hash functions and coordinate oracles. For a fixed mask $k_{\mathrm{mask}} \in \bits^{\nu}$, set $\widetilde{z}(y) = z(y) \oplus k_{\mathrm{mask}}$ and define the \emph{phase states} $\ket{g_s} = |\cA|^{-1/2} \sum_{y \in \cA} (-1)^{s \cdot \widetilde{z}(y)}\ket{y}$ ($s \in \bits^{\nu}$) and their Fourier amplitudes $\widehat{g}_s(E) = \bra{E}\QFT_{\cA}\ket{g_s}$.

For a linear code~\cite{YZ,DQI}, a Fourier transform of $\ket{GE}$ already supplies the phases $\chi_E(y(M))$. Here, the hashed redundancy rows $M_*(M)$ require an extra phase $\chi_{G_* E}(M_*(M))$ in the message basis without entangling the output with $E$. Algorithm~\ref{alg:coherent} therefore stores $Z_* = G_* E$ in an auxiliary-syndrome register $\mathsf{R}$, applies the phase in the message basis, and returns to the syndrome basis to uncompute $\mathsf{R}$ with a second call to the deterministic decoder $\Dec$ (Lemma~\ref{code:decode}). Given a phase-state preparation circuit $C_{\mathrm{prep}}$ (Section~\ref{code:local}), write $\ket{0_{\mathrm{aux}}}$ for the all-zero state of all auxiliary registers ($\mathsf{S}, \mathsf{A}, \mathsf{R}$, and scratch ancillas), and $\ket{0_{\mathrm{prep}}}$ for that of $\mathsf{S}$ and $C_{\mathrm{prep}}$'s ancillas.

\begin{qalgorithm}{Quantum Codeword Sampler}{alg:coherent}
\protoinput{Input and oracle}{A pure state $\ket{\psi} = \sum_{s} \ket{s}_X \ket{\phi_s}$ on $(\mathsf{S}, \cR)$, public parameters $(\lambda, \salt, x, \mathsf{cm})$, a mask $k_{\mathrm{mask}} \in \bits^{\nu}$, a phase-state preparation circuit $C_{\mathrm{prep}}$, and coherent access to $\mathbf{r}$ and $\mathbf{H}$.}
\protoinput{Registers}{Input register $\mathsf{S}$ ($\bits^{\nu}$), plus zero-initialized ambient register $\mathsf{A}$ ($\cA$), message register $\mathsf{M}$ ($\cM$), auxiliary-syndrome register $\mathsf{R}$ ($\Fq^{k_* \times d}$), and scratch ancillas.}
\begin{enumerate}
  \item \textit{Phase states.} Apply $\mathsf{H}^{\otimes \nu}$ to $\mathsf{S}$, run $C_{\mathrm{prep}}$ on $(\mathsf{S}, \mathsf{A})$ using $\widetilde{z}(y) = z(y) \oplus k_{\mathrm{mask}}$ to prepare $\ket{g_s}$ in $\mathsf{A}$ while uncomputing $\mathsf{S}$ and $C_{\mathrm{prep}}$'s ancillas to $\ket{0_{\mathrm{prep}}}$, and apply $\QFT_{\cA}$ to $\mathsf{A}$ (labeling its basis states $\ket{E}_{\mathsf{A}}$).
  \item \textit{Uncomputing the error matrix.} Reversibly write $GE$ into $\mathsf{M}$ and $G_* E$ into $\mathsf{R}$, then subtract $\Dec(GE)$ from $\mathsf{A}$.
  \item \textit{Hashed-row phase.} Apply $\QFT_{\cM}$ to $\mathsf{M}$ (labeling its basis states $\ket{M}_{\mathsf{M}}$), and apply the phase $\ket{M}_{\mathsf{M}}\ket{Z_*}_{\mathsf{R}} \mapsto \chi_{Z_*}(M_*(M))\ket{M}_{\mathsf{M}}\ket{Z_*}_{\mathsf{R}}$ (reversibly computing and uncomputing $M_*(M)$ in scratch ancillas using $\mathbf{r}$).
  \item \textit{Uncomputing the auxiliary syndrome.} Apply $\QFT_{\cM}$ to $\mathsf{M}$ (labeling its basis states $\ket{Z}_{\mathsf{M}}$), subtract $G_*\Dec(Z)$ from $\mathsf{R}$, and apply $\QFT_{\cM}$ to $\mathsf{M}$.
\end{enumerate}
\protoinput{Output}{Pre-measurement state $\ket{\mathrm{out}}$ on $(\mathsf{M}, \mathrm{aux}, \cR)$; measuring $\mathsf{M}$ outputs $M \in \cM$.}
\end{qalgorithm}

Set $\ket{a_E} = \sum_s \widehat{g}_s(E)\ket{\phi_s}$. Suppressing $\mathsf{S}$, zero ancillas, and small errors, Steps~1--4 evolve $(\mathsf{A}, \mathsf{M}, \mathsf{R})$ and $\cR$ as
\begin{align*}
  \text{Step~1:} &\quad \sum_{E \in \cA} \ket{E}_{\mathsf{A}} \ket{0}_{\mathsf{M}} \ket{0}_{\mathsf{R}} \ket{a_E}
    \why{phase states and $\QFT_{\cA}$} \\
  \text{Step~2:} &\quad \sum_{E \in \cA} \ket{0}_{\mathsf{A}} \ket{GE}_{\mathsf{M}} \ket{G_* E}_{\mathsf{R}} \ket{a_E}
    \why{uncomputing $\mathsf{A}$ with $\Dec(GE)$} \\
  \text{Step~3:} &\quad \frac{1}{\sqrt{|\cM|}} \sum_{E, M} \chi_E\bigl(y(M)\bigr) \ket{0}_{\mathsf{A}} \ket{M}_{\mathsf{M}} \ket{G_* E}_{\mathsf{R}} \ket{a_E}
    \why{$\chi_{GE}(M)\chi_{G_*E}(M_*(M)) = \chi_E(y(M))$} \\
  \text{Step~4:} &\quad \frac{1}{\sqrt{|\cM|}} \sum_{E, M} \chi_E\bigl(y(M)\bigr) \ket{0}_{\mathsf{A}} \ket{M}_{\mathsf{M}} \ket{0}_{\mathsf{R}} \ket{a_E}.
    \why{uncomputing $\mathsf{R}$ with $\Dec(GE+\delta)$}
\end{align*}
Multiplying by the Step~3 phase in the message basis acts by convolution in the syndrome basis, so after the first $\QFT_{\cM}$ of Step~4, register $\mathsf{M}$ holds a superposition of perturbed syndromes $\ket{GE + \delta}_{\mathsf{M}}$. Lemma~\ref{code:phase} shows that $\delta$ concentrates on the set $\mathcal{T}_*$ of sparse sums of rank-one perturbations defined next, and Lemma~\ref{code:decode} shows that $\Dec$ recovers $E$ uniformly over all $\delta \in \mathcal{T}_*$.

\subsubsection{Syndrome Decoding}\label{code:decoder}

For any $s \in \bits^{\nu}$ with basis matrix $B_s \in \Fq^{c\,m_0 nh \times k_s}$ ($k_s = h\,w(s)$, Section~\ref{code:ranks}), we define the error subspace $\cL_s \subseteq \cA$ and the set $\mathcal{T}_* \subseteq \cM$ of sparse sums of rank-one perturbations supported on at most $t_{\max}$ auxiliary points (with $t_{\max}$ from~\eqref{eq:code-params}) by
\begin{align*}
  \cL_s &= \bigl\{B_s U : U \in \Fq^{k_s \times d}\bigr\}, \\*
  \mathcal{T}_* &= \Bigl\{\sum_{x \in S} \eta_x\, u(x) v(x)^{\top} : S \subseteq \cX,\; |S| \le t_{\max},\; \eta_x \in \Fq\Bigr\}.
\end{align*}
Since $B_s$ has entries in $\Ftwo \subseteq \mathbb{F}_{q_0}$, every $E \in \cL_s$ has LRS sum-rank weight at most $k_s = h\,w(s)$ across the $cnh$ shots; Lemma~\ref{code:covariance} shows that the Fourier amplitudes of $\ket{g_s}$ are supported on $\cL_s$.

Our decoder builds on the Metzner--Kapturowski support-recovery strategy~\cite{MK90,JHB23} for the parity-check matrix $G$ of the dual code $C^\perp = \ker(G)$~\cite{CD21}. When a syndrome factors as $Z = CR$ with $R$ full row rank, $\operatorname{col}(Z) = \operatorname{col}(C)$ and Gaussian elimination recovers the support columns. Here, however, our interleaving order $d = \Theta(1/\rho)$ is far below the sum-rank error weight $k_s \approx k$. We overcome this by \emph{virtual interleaving} exploiting $\sigma_{\mathrm{F}}^3 = \mathrm{id}$: advancing the row index by $3t$ multiplies each column at block representative $a$ by $a^{3t}$, so horizontally concatenating $n_{\mathrm{w}} = \Omega(\rho nh)$ shifted syndrome blocks gives a block-Hankel syndrome matrix of effective interleaving order $n_{\mathrm{w}} d$.

The main difficulty is the perturbation from $M_*(M)$. Unlike the decoders of~\cite{MK90,BP25,JHB23}, ours receives a perturbed syndrome $GE + \delta$, where $\delta \in \mathcal{T}_*$ is a sum of up to $t_{\max} \gg d$ rank-one terms at auxiliary points (violating the full-row-rank assumption of~\cite{JHB23}). Since $\delta$ appears in superposition with amplitudes depending on $E$ through $G_* E$, decoding must succeed for a random $E \leftarrow \cL_s$ uniformly over all $\delta \in \mathcal{T}_*$.

\paragraph{The decoder $\Dec$.}
We index the rows of $Z \in \cM$ by $r \in \{0, \dots, k - 1\}$ and its columns by $j \in \{0, \dots, d - 1\}$, and we set
\[
  k_{\mathrm{w}} = \lfloor k - 2\rho nh \rfloor + t_{\max}, \qquad
  k' = k_{\mathrm{w}} + 1, \qquad
  n_{\mathrm{w}} = \Bigl\lceil \frac{k - k_{\mathrm{w}}}{3} \Bigr\rceil.
\]
Thus $k_{\mathrm{w}}$ bounds the sum-rank error weight plus the perturbation support size whenever $w(s) \le K - 2\rho n$, and $k_{\mathrm{w}} + 3(n_{\mathrm{w}} - 1) < k$, so every row index $r + 3t$ below lies in $\{0, \dots, k - 1\}$. On input $Z \in \cM$, our deterministic decoder $\Dec(Z)$ runs four steps:
\begin{itemize}
  \item \emph{Block-Hankel (shifted) syndrome matrix.} Form the $k' \times n_{\mathrm{w}} d$ matrix $Z_{\mathrm{w}}$ with entries $(Z_{\mathrm{w}})_{r,(t,j)} = Z_{r + 3t,\, j}$ ($0 \le r < k'$, $0 \le t < n_{\mathrm{w}}$, $0 \le j < d$), and compute a basis of $\operatorname{col}(Z_{\mathrm{w}})$ by Gaussian elimination.
  \item \emph{Support and cell-subspace recovery.} Set $S = \{x \in \cX : u_{k'}(x) \in \operatorname{col}(Z_{\mathrm{w}})\}$. In each cell $(i, c') \in [n] \times [c]$, include $e \in \Ftwo^{m_0} \setminus \{0\}$ in $V_{i,c'}$ if $g_{k'}(a, \iota(e)) \in \operatorname{col}(Z_{\mathrm{w}})$ at the block representative $a$ of some row group $(i, j, c')$ ($j \in [h]$), and also include $0 \in V_{i,c'}$.
  \item \emph{Linear system.} Abort if $|S| > t_{\max}$, if any $V_{i,c'}$ is not an $\Ftwo$-subspace of $\Ftwo^{m_0}$, or if $w = \sum_{i,c'} \dim V_{i,c'} > K - 2\rho n$. Otherwise form the canonical basis matrix $B$ for $\{V_{i,c'}\}$ (Section~\ref{code:ranks}) and solve
  \[
    Z = \bigl[\, GB \;\big|\; (u(x))_{x \in S} \,\bigr] \begin{bmatrix} U \\ U_S \end{bmatrix}
  \]
  for $U \in \Fq^{hw \times d}$ and $U_S \in \Fq^{|S| \times d}$.
  \item \emph{Output.} Output $E = BU \in \cA$ if the solution $(U, U_S)$ is unique, and otherwise abort and output $0 \in \cA$.
\end{itemize}
Testing $|\cX| = A\Lambda$ auxiliary points and at most $7cnh$ candidate columns $g_{k'}(a, \iota(e))$ (since $|\Ftwo^{m_0} \setminus \{0\}| \le 7$) by linear algebra over $\Fq$ runs in deterministic time $\poly(n)$.

\begin{lemma}[Syndrome Decoding under Sparse Perturbations]\label{code:decode}
For the deterministic polynomial-time decoder $\Dec \colon \cM \to \cA$ defined above, every Hadamard-basis string $s \in \bits^{\nu}$ of weight $w(s) \le K - 2\rho n$ satisfies
\[
  \Pr_{E \leftarrow \cL_s}\Bigl[\exists\, \delta \in \mathcal{T}_* : \Dec(GE + \delta) \ne E\Bigr] \le \epsilon_{\mathrm{dec}}, \qquad
  \epsilon_{\mathrm{dec}} = c\,n\, q^{-h(d - m_0)} + q^{-c\,m_0 nh} = O\bigl(n\, q^{-hd/2}\bigr).
\]
\end{lemma}

\begin{proof}
Step~1 factors the block-Hankel syndrome matrix as $Z_{\mathrm{w}} = C_{\mathrm{w}} R_{\mathrm{w}}$. Step~2 rules out cross-shot dependencies in $\ker(R_{\mathrm{w}}^{\top})$ uniformly over all $\delta \in \mathcal{T}_*$ by passing to a quotient annihilating all unknown perturbation scalars before taking a union bound. Step~3 recovers $S$, $\{V_{i,c'}(s)\}$, and $E$.

\proofstep{Step 1: block-Hankel syndrome factorization.}
Since $k_s = h\,w(s) \le k - 2\rho nh$, $\rho nh \ge 4t_{\max}$ (Appendix~\ref{app:code-params}), and $d \ge 9c\,m_0/\rho$ by~\eqref{eq:code-params}, every perturbation support $S \subseteq \cX$ with $|S| \le t_{\max}$ satisfies
\[
  k_s + |S| \le k_{\mathrm{w}} < k' \le k, \qquad
  n_{\mathrm{w}} - |S| \ge \frac{\rho nh}{3}, \qquad
  d(n_{\mathrm{w}} - |S|) \ge 3c\,m_0 nh .
\]

We sample $E = B_s U$ uniformly from $\cL_s$, so $U \in \Fq^{k_s \times d}$ is uniform. At each block representative $a$ in cell $(i, c')$, let $L_a = \{\iota(e)\}$ be the set of code locators for the canonical basis of $V_{i,c'}(s)$ ($|L_a| \le m_0$). Call $a$ a \emph{support representative} if $L_a \ne \varnothing$, let $U_a \in \Fq^{|L_a| \times d}$ hold the rows of $U$ for $a$, and set $v_{\mathrm{w}}(z) = (z^{3t})_{0 \le t < n_{\mathrm{w}}}^{\top} \in \Fq^{n_{\mathrm{w}}}$ for $z \in \mathbb{F}_{q_0}$.

Now fix an arbitrary perturbed syndrome $Z = GE + \sum_{x \in S} \eta_x\, u(x) v(x)^{\top}$ with $S \subseteq \cX$, $|S| \le t_{\max}$, and $\eta_x \ne 0$, and let $C_a$ be the $k' \times |L_a|$ matrix with columns $g_{k'}(a, \zeta)$ ($\zeta \in L_a$). Since $\sigma_{\mathrm{F}}^3 = \mathrm{id}$, advancing the row index by $3t$ multiplies every column at block representative $a$ by $a^{3t}$ (as $a^{r + 3t}\sigma_{\mathrm{F}}^{r + 3t}(\zeta) = a^r \sigma_{\mathrm{F}}^r(\zeta)\, a^{3t}$). Shifted block $t$ of $Z$ (columns $(t, j)$ of $Z_{\mathrm{w}}$) therefore takes the form
\[
  \sum_a a^{3t}\, C_a U_a + \sum_{x \in S} x^{3t}\, \eta_x\, u_{k'}(x) v(x)^{\top}.
\]
Ordering columns lexicographically by $(t, j)$ gives the factorization
\[
  Z_{\mathrm{w}} = C_{\mathrm{w}} R_{\mathrm{w}}, \qquad
  C_{\mathrm{w}} = \bigl[\, (C_a)_a \;\big|\; (u_{k'}(x))_{x \in S} \,\bigr], \qquad
  R_{\mathrm{w}} = \begin{bmatrix} \bigl(v_{\mathrm{w}}(a)^{\top} \otimes U_a\bigr)_a \\[2pt] \bigl(\eta_x\, v_{\mathrm{w}}(x)^{\top} \otimes v(x)^{\top}\bigr)_{x \in S} \end{bmatrix},
\]
where $a$ runs over support representatives, with each upper block $v_{\mathrm{w}}(a)^{\top} \otimes U_a \in \Fq^{|L_a| \times n_{\mathrm{w}} d}$ and each lower row $\eta_x\, v_{\mathrm{w}}(x)^{\top} \otimes v(x)^{\top} \in \Fq^{1 \times n_{\mathrm{w}} d}$. Since $C_{\mathrm{w}}$ has $k_s + |S| < k' \le k$ columns, Lemma~\ref{code:rank}(3) implies that $C_{\mathrm{w}}$ has full column rank and retains it upon adjoining one column $u_{k'}(x)$ ($x \in \cX \setminus S$) or $g_{k'}(a, \iota(e))$ at a block representative $a$ of cell $(i, c')$ with $e \in \Ftwo^{m_0} \setminus V_{i,c'}(s)$.

\proofstep{Step 2: ruling out cross-shot linear dependencies in $R_{\mathrm{w}}$.}
Since all block representatives and auxiliary points have distinct cubes, any $n_{\mathrm{w}}$ or fewer vectors from $\{v_{\mathrm{w}}(a)\} \cup \{v_{\mathrm{w}}(x) : x \in \cX\}$ are linearly independent (Vandermonde). Fix $S \subseteq \cX$ ($|S| \le t_{\max}$) and coefficient vectors $\theta_a \in \Fq^{|L_a|}$, and set $n_\theta = |\{a : \theta_a \ne 0\}|$. Writing $v_j(x) = x^{kj}$, we see that a vector with coefficient blocks $(\theta_a)_a$ and perturbation scalars $(\mu_x)_{x \in S}$ lies in $\ker(R_{\mathrm{w}}^{\top})$ if and only if, for every column $0 \le j < d$,
\[
  \sum_{a : \theta_a \ne 0} v_{\mathrm{w}}(a)\,\bigl(\theta_a^{\top} U_a\bigr)_j + \sum_{x \in S} v_{\mathrm{w}}(x)\, \mu_x \eta_x v_j(x) = 0 .
\]

\proofstep{Case~1 ($n_\theta + |S| \le n_{\mathrm{w}}$).}
The linear independence of these $n_\theta + |S| \le n_{\mathrm{w}}$ Vandermonde vectors forces $(\theta_a^{\top} U_a)_j = 0$ and $\mu_x \eta_x v_j(x) = 0$ for all support representatives $a$, $x \in S$, and $0 \le j < d$. Hence $\theta_a^{\top} U_a = 0$. Setting $j = 0$ (where $v_0(x) = 1$ and $\eta_x \ne 0$) forces $\mu_x = 0$ for all $x \in S$. Conversely, every tuple with $\theta_a^{\top} U_a = 0$ for all $a$ and $\mu_x = 0$ for all $x \in S$ lies in $\ker(R_{\mathrm{w}}^{\top})$.

\proofstep{Case~2 ($n_\theta + |S| > n_{\mathrm{w}}$).}
Set $W_S = \operatorname{span}\{v_{\mathrm{w}}(x) : x \in S\}$ and let $\pi_S \colon \Fq^{n_{\mathrm{w}}} \to \Fq^{n_{\mathrm{w}}} / W_S$ be the quotient map. Since $|S| \le t_{\max} < n_{\mathrm{w}}$ (Step~1), $\dim W_S = |S|$ and $\dim(\Fq^{n_{\mathrm{w}}} / W_S) = n_{\mathrm{w}} - |S|$. Projecting modulo $W_S$ annihilates the perturbation sum (and all unknown scalars $\mu_x, \eta_x$), so we obtain the necessary condition
\[
  \sum_{a : \theta_a \ne 0} \pi_S\bigl(v_{\mathrm{w}}(a)\bigr)\, \bigl(\theta_a^{\top} U_a\bigr)_j = 0
  \qquad \text{for every } 0 \le j < d .
\]
Since any $n_{\mathrm{w}}$ vectors from $\{v_{\mathrm{w}}(a) : \theta_a \ne 0\} \cup \{v_{\mathrm{w}}(x) : x \in S\}$ span $\Fq^{n_{\mathrm{w}}}$, the images $\{\pi_S(v_{\mathrm{w}}(a)) : \theta_a \ne 0\}$ span $\Fq^{n_{\mathrm{w}}} / W_S$. For each $j$, the linear map from $\bigl((\theta_a^{\top} U_a)_j\bigr)_{a : \theta_a \ne 0}$ to this sum is thus surjective onto $\Fq^{n_{\mathrm{w}}} / W_S$.

Since the blocks $U_a$ occupy disjoint rows of $U$ and each $\theta_a \ne 0$, the scalars $(\theta_a^{\top} U_a)_j$ are independent and uniform over $\Fq$ across support representatives $a$ and $0 \le j < d$. All $d$ columns thus vanish simultaneously with probability $q^{-d(n_{\mathrm{w}} - |S|)}$.

This necessary condition depends only on $S$ and $(\theta_a)_a$ (not on $(\eta_x)$ or $(\mu_x)$), so ruling out Case~2 for all $\delta \in \mathcal{T}_*$ simultaneously reduces to a union bound over $S$ and $(\theta_a)_a$. There are at most $q^{k_s} \le q^{c\,m_0 nh}$ choices of $(\theta_a)_a$ and at most $(A\Lambda + 1)^{t_{\max}} \le q^{t_{\max}}$ sets $S$ (Appendix~\ref{app:code-params}). Using $d(n_{\mathrm{w}} - |S|) \ge 3c\,m_0 nh$ (Step~1) and $t_{\max} \le \rho nh/4 \le c\,m_0 nh$, we bound the failure probability by
\[
  q^{c\,m_0 nh + t_{\max} - 3c\,m_0 nh} \le q^{-c\,m_0 nh}.
\]
Outside this failure event, simultaneously for all $\delta \in \mathcal{T}_*$, we have $\ker(R_{\mathrm{w}}^{\top}) = \bigl(\bigoplus_a \ker(U_a^{\top})\bigr) \oplus \{0\}^S$. Applying the duality identity $\operatorname{col}(X) = (\ker X^{\top})^{\perp}$ to $R_{\mathrm{w}}$ and each $U_a$, we deduce that
\begin{align*}
  \operatorname{col}(R_{\mathrm{w}}) &= \Bigl(\bigoplus_a \operatorname{col}(U_a)\Bigr) \oplus \Fq^S, \\
  \operatorname{col}(Z_{\mathrm{w}}) &= C_{\mathrm{w}}\operatorname{col}(R_{\mathrm{w}}) = \sum_a C_a \operatorname{col}(U_a) + \operatorname{span}\{u_{k'}(x) : x \in S\},
\end{align*}
even at block representatives where $U_a$ is rank-deficient.

\proofstep{Step 3: support recovery and unique reconstruction of $E$.}
At each support representative $a$, $\Pr[\rank(U_a) < |L_a|] \le q^{m_0 - d}$. By independence across each cell's $h$ block representatives and a union bound over all $cn$ cells, every cell $(i, c')$ with $V_{i,c'}(s) \ne \{0\}$ has a block representative $a$ whose block $U_a$ has full row rank except with probability at most $c\,n\,q^{-h(d - m_0)}$.

Condition on both good events (probability at least $1 - \epsilon_{\mathrm{dec}}$), and fix any $\delta = \sum_{x \in S} \eta_x\, u(x) v(x)^{\top} \in \mathcal{T}_*$ ($|S| \le t_{\max}$, $\eta_x \ne 0$). By Step~2, $u_{k'}(x) \in \operatorname{col}(Z_{\mathrm{w}})$ for all $x \in S$, and in each cell $(i, c')$ with $V_{i,c'}(s) \ne \{0\}$, every nonzero $e \in V_{i,c'}(s)$ satisfies $g_{k'}(a, \iota(e)) \in \operatorname{col}(Z_{\mathrm{w}})$ at any full-row-rank representative $a$ (where $C_a \operatorname{col}(U_a) = \operatorname{col}(C_a)$). Conversely, every $x \in \cX \setminus S$ and $e \in \Ftwo^{m_0} \setminus V_{i,c'}(s)$ is excluded, since $\operatorname{col}(Z_{\mathrm{w}}) \subseteq \operatorname{col}(C_{\mathrm{w}})$ and adjoining any such column preserves full column rank (Step~1). Thus $\Dec(Z)$ identifies $S$ and $\{V_{i,c'}(s)\}$ exactly, forms $B = B_s$, and uniquely solves for $(U, U_S)$ (and hence $E = B_s U$) by Lemma~\ref{code:rank}(2). Finally, $d \ge 2m_0$ and $d/2 \le c\,m_0 n$ (Appendix~\ref{app:code-params}) give $\epsilon_{\mathrm{dec}} = O(n\, q^{-hd/2})$.
\end{proof}

\subsubsection{Phase Spectrum of the Hashed Redundancy Rows}\label{code:spectrum}

We next show that the Fourier transform of the Step~3 phase $\chi_{Z_*}(M_*(M))$ ($Z_* = G_* E$) concentrates almost entirely on the sparse perturbation set $\mathcal{T}_*$.

\begin{lemma}[Fourier Spectrum of the Hashed-Row Phase]\label{code:phase}
Fix a matrix $Z_* \in \Fq^{k_* \times d}$ independently of $\mathbf{r}$, and define
\[
  \ket{\varphi_{Z_*}} = |\cM|^{-1/2} \sum_{M \in \cM} \chi_{Z_*}\bigl(M_*(M)\bigr) \ket{M}.
\]
Writing $\widehat{\varphi}_{Z_*}(\delta) = \bra{\delta}\QFT_{\cM}\ket{\varphi_{Z_*}}$ for its Fourier amplitude at $\delta \in \cM$, we have
\[
  \E_{\mathbf{r}}\biggl[\sum_{\delta \notin \mathcal{T}_*} \bigl|\widehat{\varphi}_{Z_*}(\delta)\bigr|^2\biggr] \le \epsilon_{\mathrm{ph}}, \qquad \epsilon_{\mathrm{ph}} = e^{-\Omega(n\Lambda)}.
\]
\end{lemma}

\begin{proof}
We compute the expected correlation of $\chi_{Z_*}(M_*(M))$ across offsets $V \in \cM$ to express $\E_{\mathbf{r}}[|\widehat{\varphi}_{Z_*}(\delta)|^2]$ as a mixture of uniform distributions over random dual subspaces inside $\mathcal{T}_*$ with overwhelming probability. When $Z_* = 0$, $\widehat{\varphi}_0(0) = 1$ and $0 \in \mathcal{T}_*$, so assume $Z_* \ne 0$. Since $\E_{r_\tau}[\chi_{Z_*}(r_\tau(\zeta))] = 1 - p_{\mathrm{act}}$ and $p_\tau(M + V) = p_\tau(M) \iff p_\tau(V) = 0$, the $A$ independent segments give, for any $M \in \cM$,
\begin{align*}
  C(V) &= \E_{\mathbf{r}}\Bigl[\chi_{Z_*}\bigl(M_*(M)\bigr)\,\chi_{Z_*}\bigl(M_*(M + V)\bigr)\Bigr] \\
  &= \prod_{\tau=1}^A \Bigl[(1 - p_{\mathrm{act}})^2 + (2p_{\mathrm{act}} - p_{\mathrm{act}}^2)\,\ind\{p_\tau(V) = 0\}\Bigr]
  = \E_{I_{\mathrm{seg}}}\bigl[\ind\{V \in W_{I_{\mathrm{seg}}}\}\bigr],
\end{align*}
where $I_{\mathrm{seg}} \subseteq [A]$ includes each $\tau$ independently with probability $2p_{\mathrm{act}} - p_{\mathrm{act}}^2$ and $W_{I_{\mathrm{seg}}} = \bigcap_{\tau \in I_{\mathrm{seg}}} \ker p_\tau$. Expanding $|\widehat{\varphi}_{Z_*}(\delta)|^2$ using $\chi_\delta(M)\chi_\delta(M + V) = \chi_\delta(V)$ and character orthogonality gives
\[
  \E_{\mathbf{r}}\bigl[\bigl|\widehat{\varphi}_{Z_*}(\delta)\bigr|^2\bigr] = \frac{1}{|\cM|} \sum_{V \in \cM} \chi_\delta(V)\, C(V) = \E_{I_{\mathrm{seg}}}\biggl[\frac{\ind\{\delta \in W_{I_{\mathrm{seg}}}^\perp\}}{|W_{I_{\mathrm{seg}}}^\perp|}\biggr],
\]
where $W_{I_{\mathrm{seg}}}^\perp$ is the annihilator of $W_{I_{\mathrm{seg}}}$ under $\langle \cdot, \cdot \rangle_{\mathrm{F}}$. Since $p_\tau(V)_t = \langle u(x_{\tau, t}) v(x_{\tau, t})^{\top}, V \rangle_{\mathrm{F}}$, the dual subspace $W_{I_{\mathrm{seg}}}^\perp$ is spanned by at most $|I_{\mathrm{seg}}|\Lambda$ rank-one terms $u(x_{\tau, t}) v(x_{\tau, t})^{\top}$ and hence lies in $\mathcal{T}_*$ whenever $|I_{\mathrm{seg}}| \le C_{\mathrm{sp}} n\Lambda$ (since $t_{\max} = C_{\mathrm{sp}} n\Lambda^2$). Since $\E[|I_{\mathrm{seg}}|] \le 2A p_{\mathrm{act}} = 2C_{\mathrm{act}} n\Lambda$ and $C_{\mathrm{sp}}\log 2 > 2C_{\mathrm{act}}$ (Appendix~\ref{app:code-params}), a multiplicative Chernoff bound gives $\Pr[|I_{\mathrm{seg}}| > C_{\mathrm{sp}} n\Lambda] = e^{-\Omega(n\Lambda)}$.
\end{proof}

\subsubsection{Phase-State Preparation}\label{code:local}

Write $\E_{\mathbf{H}}$ for expectation over $\mathbf{H}$, and view a quantum circuit $C_{\mathrm{prep}}$ (with $\mathsf{A}$ and its ancillas initialized to $\ket{0}$) as an isometry from $\mathsf{S}$ to $(\mathsf{S}, \mathsf{A}, \text{ancillas})$. We say that $C_{\mathrm{prep}}$ \emph{prepares the phase states with error} $\epsilon_{\mathrm{prep}}$ if, for every pure state $\sum_s \ket{s}\ket{\phi_s}$ on $(\mathsf{S}, \cR)$ independent of $\mathbf{H}$ ($\sum_s \|\ket{\phi_s}\|^2 = 1$),
\begin{equation}\label{code:prep-error}
  \Biggl(\E_{\mathbf{H}}\biggl[\Bigl\|(C_{\mathrm{prep}} \otimes I_{\cR})\sum_s \ket{s}\ket{\phi_s} - \sum_s \ket{0_{\mathrm{prep}}}\ket{g_s}\ket{\phi_s}\Bigr\|^2\biggr]\Biggr)^{1/2} \le \epsilon_{\mathrm{prep}},
\end{equation}
where $\ket{g_s}$ resides in $\mathsf{A}$ and $\ket{0_{\mathrm{prep}}}$ is the all-zero state of $\mathsf{S}$ and the ancillas of $C_{\mathrm{prep}}$. Since the target map $\ket{s} \mapsto \ket{0_{\mathrm{prep}}}\ket{g_s}$ is isometric only in expectation over $\mathbf{H}$, we measure the approximation error in root mean square.

\begin{lemma}[Coherent Phase-State Preparation]\label{code:prepare}
For any local query pattern satisfying~\eqref{code:budget}, with $\nu_{\mathrm{b}} \le 13$ coordinates on each block, set $N_{\mathrm{b}} = 2^{\nu_{\mathrm{b}}}$. There is a polynomial-time quantum circuit $C_{\mathrm{prep}}$ that prepares the phase states with error
\[
  \epsilon_{\mathrm{prep}} = 2\sqrt{N_{\mathrm{b}}}\,(N_{\mathrm{b}} - 1)\, n\, |\cB|^{-1/2}.
\]
\end{lemma}

In Appendix~\ref{app:prepare}, we prove Lemma~\ref{code:prepare} by sequentially uncomputing each block's $\nu_{\mathrm{b}}$-bit string using the near-orthogonality of the $2^{\nu_{\mathrm{b}}}$ block phase states, while Lemma~\ref{se-b:prep} handles the extended trine pattern.

We also need the second moments of the phase-state Fourier amplitudes (Lemma~\ref{code:covariance}). Over $\mathbf{H}$, $\widehat{g}_s(E)$ is supported on $\cL_s$ and uncorrelated across distinct $(s, E)$, which reduces decoding to a uniform error $E \leftarrow \cL_s$.

\begin{lemma}[Fourier Covariance of Phase States]\label{code:covariance}
For all Hadamard-basis strings $s, s' \in \bits^{\nu}$ and matrices $E, E' \in \cA$,
\[
  \E_{\mathbf{H}}\bigl[\widehat{g}_s(E)\,\overline{\widehat{g}_{s'}(E')}\bigr] = \ind\{s = s'\}\,\ind\{E = E'\}\,\frac{\ind\{E \in \cL_s\}}{|\cL_s|}.
\]
In particular, setting $\ket{a_E} = \sum_s \widehat{g}_s(E)\ket{\phi_s}$ for fixed reference vectors $\ket{\phi_s}$,
\[
  \E_{\mathbf{H}}\bigl[\ketbra{a_E}{a_{E'}}\bigr] = \ind\{E = E'\} \sum_s \frac{\ind\{E \in \cL_s\}}{|\cL_s|} \proj{\phi_s}.
\]
\end{lemma}

\begin{proof}
We expand $\widehat{g}_s(E)\,\overline{\widehat{g}_{s'}(E')}$ over $y, y' \in \cA$ and move $\E_{\mathbf{H}}$ inside. If $s \ne s'$, some coordinate oracle $H_\alpha$ appears in only one of the two factors. Since $(-1)^{H_\alpha(\cdot)}$ has mean zero independently of the remaining oracles, the expectation vanishes.

When $s = s'$, the mask cancels. Define the linear map $\mathsf{in}_s(y) = (\mathsf{in}_\alpha(y))_{\alpha : s_\alpha = 1}$. By independence and uniformity of $\mathbf{H}$, we have
\[
  \E_{\mathbf{H}}\bigl[(-1)^{s \cdot (\widetilde{z}(y) \oplus \widetilde{z}(y'))}\bigr] = \ind\bigl\{\mathsf{in}_s(y) = \mathsf{in}_s(y')\bigr\}.
\]
Now $y \in \ker \mathsf{in}_s$ if and only if $B_s^{\top} y = 0$ (since the query vectors selected by $s$ span the cell subspaces $V_{i,c'}(s)$ defining $B_s$), so $(\ker \mathsf{in}_s)^\perp = \cL_s$. Substituting $y' = y + v$ ($v \in \ker \mathsf{in}_s$), we obtain
\begin{align*}
  \E_{\mathbf{H}}\bigl[\widehat{g}_s(E)\,\overline{\widehat{g}_s(E')}\bigr]
  &= \frac{1}{|\cA|^2} \sum_{y \in \cA} \chi_{E - E'}(y) \sum_{v \in \ker \mathsf{in}_s} \chi_{E'}(v) \\
  &= \ind\{E = E'\}\,\frac{\ind\{E \in \cL_s\}}{|\cL_s|}.
    \why{by character orthogonality}
\end{align*}
Expanding $\ketbra{a_E}{a_{E'}}$ over $s, s'$ gives the second identity.
\end{proof}

\subsubsection{Error Analysis of the Sampler}\label{code:analysis}

We now bound the root-mean-square error of Algorithm~\ref{alg:coherent} and deduce Theorem~\ref{thm:code-sampler}(3).

\begin{lemma}[Output State of the Sampler]\label{lem:ideal}
Run Algorithm~\ref{alg:coherent} for fixed $(\lambda, \salt, x, \mathsf{cm}, k_{\mathrm{mask}})$ with a circuit $C_{\mathrm{prep}}$ preparing the phase states with error $\epsilon_{\mathrm{prep}}$ in~\eqref{code:prep-error}, on a pure state $\ket{\psi} = \sum_s \ket{s}_X \ket{\phi_s}$ on $(\mathsf{S}, \cR)$ independent of $\mathbf{r}, \mathbf{H}$ with tail probability $\epsilon_{\mathrm{tail}}$ above $K - 2\rho n$. Define $\ket{\mathrm{ideal}}$ by
\begin{equation}\label{code:coordinate}
  (\bra{M} \otimes I)\ket{\mathrm{ideal}} = \sqrt{\frac{2^{\nu}}{|\cM|}}\,\ket{0_{\mathrm{aux}}} \otimes \bigl(\bra{z(M) \oplus k_{\mathrm{mask}}} \otimes I_{\cR}\bigr)\ket{\psi}
  \qquad (M \in \cM).
\end{equation}
Then $\ket{\mathrm{out}}$ satisfies
\[
  \Bigl(\E\bigl[\bigl\|\,\ket{\mathrm{out}} - \ket{\mathrm{ideal}}\bigr\|^2\bigr]\Bigr)^{1/2} \le \epsilon_{\mathrm{prep}} + \sqrt{4(\epsilon_{\mathrm{tail}} + \epsilon_{\mathrm{dec}}) + 2\epsilon_{\mathrm{ph}}},
\]
with $\epsilon_{\mathrm{dec}}$ and $\epsilon_{\mathrm{ph}}$ from Lemma~\ref{code:decode} and Lemma~\ref{code:phase}.
\end{lemma}

\begin{proof}
The proof follows Lemma~5.1 of~\cite{YZ}. The new ingredient is analyzing the second call to $\Dec$ in Step~4 under the hashed-row phase. Replacing $C_{\mathrm{prep}}$ in Step~1 by the exact map $\ket{s} \mapsto \ket{0_{\mathrm{prep}}}\ket{g_s}$ gives $\sum_E \ket{c_E}\ket{a_E}$, where $\ket{c_E}$ is the output of Steps~2--4 on $\ket{0_{\mathrm{prep}}}\ket{E}_{\mathsf{A}}\ket{0}_{\mathsf{M}}\ket{0}_{\mathsf{R}}$, and we compare with
\[
  \ket{t_E} = \frac{1}{\sqrt{|\cM|}} \sum_{M \in \cM} \chi_{GE}(M)\, \chi_{G_* E}\bigl(M_*(M)\bigr) \ket{M}_{\mathsf{M}} \ket{0_{\mathrm{aux}}}.
\]
Both $\ket{c_E}$ and $\ket{t_E}$ depend only on $\mathbf{r}$ and are independent of $\mathbf{H}$.

Call $E \in \cA$ \emph{decodable} if $\Dec(GE + \delta) = E$ for every $\delta \in \mathcal{T}_*$. For decodable $E$, Step~2 uncomputes $\mathsf{A}$ to $\ket{0}$ (since $0 \in \mathcal{T}_*$), and Step~3 together with the first $\QFT_{\cM}$ of Step~4 maps $(\mathsf{M}, \mathsf{R})$ to $\sum_{\delta \in \cM} \widehat{\varphi}_{G_* E}(\delta)\ket{GE + \delta}_{\mathsf{M}}\ket{G_* E}_{\mathsf{R}}$. On every branch with $\delta \in \mathcal{T}_*$, Step~4 uncomputes $\mathsf{R}$ to $\ket{0}$, matching $\QFT_{\cM}\ket{t_E}$ before the final $\QFT_{\cM}$. Every remaining branch ($\delta \notin \mathcal{T}_*$) either also matches or leaves $\mathsf{R}$ orthogonal to $\ket{0}$, and therefore contributes at most $2|\widehat{\varphi}_{G_* E}(\delta)|^2$ to $\|\ket{c_E} - \ket{t_E}\|^2$. By Lemma~\ref{code:phase} and unitarity of $\QFT_{\cM}$, $\E_{\mathbf{r}}[\|\ket{c_E} - \ket{t_E}\|^2] \le 2\epsilon_{\mathrm{ph}}$ for every decodable $E$, while $\|\ket{c_E} - \ket{t_E}\|^2 \le 4$ for non-decodable $E$ (at most an $\epsilon_{\mathrm{dec}}$-fraction of $\cL_s$ when $w(s) \le K - 2\rho n$, by Lemma~\ref{code:decode}).

Taking $\E_{\mathbf{H}}$ first using Lemma~\ref{code:covariance} eliminates cross terms $E \ne E'$ and averages uniformly over $E \in \cL_s$:
\[
  \E_{\mathbf{r}, \mathbf{H}}\biggl[\Bigl\|\sum_E \bigl(\ket{c_E} - \ket{t_E}\bigr) \otimes \ket{a_E}\Bigr\|^2\biggr]
  = \sum_s \frac{\|\ket{\phi_s}\|^2}{|\cL_s|} \sum_{E \in \cL_s} \E_{\mathbf{r}}\bigl[\bigl\|\ket{c_E} - \ket{t_E}\bigr\|^2\bigr]
  \le 4(\epsilon_{\mathrm{tail}} + \epsilon_{\mathrm{dec}}) + 2\epsilon_{\mathrm{ph}}.
\]
By~\eqref{code:prep-error} and the triangle inequality (since Steps~2--4 are unitary), replacing the exact preparation map by $C_{\mathrm{prep}}$ increases the root-mean-square error by at most $\epsilon_{\mathrm{prep}}$. Since $\chi_{GE}(M)\,\chi_{G_* E}(M_*(M)) = \chi_E(y(M))$, Fourier inversion on $\cA$ (as in~\cite{YZ}, Lemma~5.1) shows that $\sum_E \ket{t_E}\ket{a_E} = \ket{\mathrm{ideal}}$ as defined in~\eqref{code:coordinate}.
\end{proof}

\begin{proof}[Proof of Theorem~\ref{thm:code-sampler}(3)]
For fixed $\mathbf{r}$, the $\nu$ oracle inputs of each $M \in \cM$ belong to distinct coordinate oracles, so $z(M)$ is uniform over $\bits^\nu$. Hence~\eqref{code:coordinate} satisfies $\E_{\mathbf{H}}[\|\ket{\mathrm{ideal}}\|^2] = 1$, and measuring $\mathsf{M}$ and $\mathbf{H}$ on $\ket{\mathrm{ideal}}$ (averaged over $\cO$) realizes the ideal sampling experiment. Purifying $\cO$ and $\omega$, the trace distance between output and ideal states is at most their Euclidean distance $\bigl(\E[\|\ket{\mathrm{out}} - \ket{\mathrm{ideal}}\|^2]\bigr)^{1/2}$ (Lemma~\ref{lem:ideal}). Dephasing $\cO$, measuring $\mathsf{M}$, and tracing out auxiliary registers cannot increase trace distance. Since $\epsilon_{\mathrm{prep}}, \epsilon_{\mathrm{dec}}, \epsilon_{\mathrm{ph}} = 2^{-\Omega(\lambda^2)}$ (Appendix~\ref{app:code-params}), this trace distance is at most $2\sqrt{\epsilon_{\mathrm{tail}}} + 2^{-\Omega(\lambda^2)}$. Polynomial runtime follows from Lemma~\ref{code:decode}, $C_{\mathrm{prep}}$, and the quantum Fourier transforms and reversible arithmetic in Algorithm~\ref{alg:coherent}.
\end{proof}

\begin{remark}[Public Seeds for Average-Case Completeness]\label{rem:public-seeds}
Every expectation in our completeness analysis (Appendix~\ref{app:prepare}, Lemma~\ref{code:covariance}, and Lemma~\ref{code:phase}) depends only on the pairwise marginals of each oracle function (with mutual independence across functions), while $\Dec$ is deterministic. For average-case completeness in Protocol~\ref{proto:raw} (or any local-pattern instantiation), one could therefore set $M_* = 0$ (or use pairwise-independent sparse hash functions for $\{r_\tau\}$) and take $\{H_\alpha\}$ to be random $\Ftwo$-affine maps, drawn from independent public seeds of total length $\poly(n)$. Soundness, however, fails completely. When $M_* = 0$ and the coordinate oracles are public $\Ftwo$-affine maps, $M \mapsto z(M)$ is $\Ftwo$-affine and surjective with overwhelming probability, so a classical prover can use Gaussian elimination to find $M \in \cM$ with $z(M) = z^*$ for the accepting string $z^*$ of Proposition~\ref{prop:exist} (such as $(0000)^n$ in Protocol~\ref{proto:raw}) even on a no-instance. Our $\QROM$ soundness proof relies essentially on both $M_*(M)$ and bounded compressed-oracle database size.
\end{remark}

\par

\section{The 12-Qubit Encoding and the Local-Term Test}\label{sec:exact}

Protocol~\ref{proto:raw} uses $O(\lambda^2(T_0 + 1)^8 m^5)$ history-state copies ($T_0$ is the gate count of $C_x$) for two reasons: the trine encoding's sum-rank weight has nonzero variance around $3/2$, and its averaged energy estimator needs a small scaling factor $\eta$ so that the energy a non-encoded component can save is outweighed by the sum-rank weight it adds. Here we remove both obstacles and reduce the number of copies to $\Theta(\lambda^2(T + 1)^2)$, linear in the inverse Kitaev spectral gap. Throughout, $T = \Theta(T_0)$ denotes the gate count of the padded compiled circuit $C'_x$ (Section~\ref{sec:compile}).

First, we build a $12$-qubit encoding with exact sum-rank weight~$11$, constant spectral gap, and uniform random-basis $X/Z$ measurements (Section~\ref{sec:exact-block}). Next, we compile $C_x$ to real $\{X, Z\}$-diagonal gates (Section~\ref{sec:compile}) and test on each copy every local term matching the decoded bases, without the $1/T$ loss of testing one random term (Section~\ref{sec:violation}). Since the code, sampler, and adaptive soundness proof of Section~\ref{sec:raw} stay unchanged, we assemble Protocol~\ref{proto:raw-exact} in Section~\ref{sec:bqp-exact}.
\par

\subsection{Encoding Uniform Random-Basis \texorpdfstring{$X/Z$}{X/Z} Measurements}\label{sec:exact-block}

We now construct the $12$-qubit encoding of Theorem~\ref{thm:exact}, deferring details to Appendix~\ref{ex6:enc}.

\paragraph{Pauli basis-outcome pairs.}
A \emph{Pauli basis-outcome pair} is $(P, \zeta) \in \{X, Z\} \times \{+1, -1\}$. We want a deterministic decoding map from allowed computational-basis outcomes of a block to pairs $(P, \zeta)$ inducing the POVM $\{(I + \zeta P)/4\}$ on an encoded qubit (a uniformly random projective $X$ or $Z$ measurement). As in~\cite{MF16}, any $k$-local term $(I - P_1 \otimes \cdots \otimes P_k)/2$ with $P_1, \dots, P_k \in \{X, Z\}$ is then tested whenever all $k$ blocks decode to those bases (rejecting if the decoded signs multiply to $-1$). Its rejection POVM element is $2^{-k}(I - P_1 \otimes \cdots \otimes P_k)/2$.

\paragraph{Encoding parity as linear rank on $K_4$.}
For exact sum-rank weight, we want a cell whose $\Ftwo$-rank detects a three-bit parity. Two symbols ($m_0 = 2$) fail, since any two distinct nonzero vectors span $\Ftwo^2$. At $m_0 = 3$, however, deleting row~$0$ from the $\Ftwo$-incidence matrix of $K_4$ identifies its six edges with $\Ftwo^3 \setminus \{000, 111\}$, and opposite edges form three pairs summing to $111$ (Figure~\ref{fig:exactblock}(a)):
\[
  A\colon (001, 110), \qquad B\colon (010, 101), \qquad C\colon (011, 100).
\]
Indexing each pair by $0, 1$, choice bits $(c_A, c_B, c_C) \in \bits^3$ select the triangle $(001, 010, 011)$ at $(0, 0, 0)$ and replace an edge by its opposite (adding $111$) whenever a choice bit is~$1$. The three chosen vectors sum to $(c_A \oplus c_B \oplus c_C)\cdot 111$: a rank-$2$ triangle for even parity and a rank-$3$ spanning tree for odd parity. Reversing the $C$-pair to $(100, 011)$ negates the parity. Identifying $\Ftwo$ with $\{0, 1\} \subset \mathbb{Z}$, the $\Ftwo$-rank is $2 + (c_A \oplus c_B \oplus c_C)$ in an \emph{even} cell and $2 + (c_A \oplus c_B \oplus c_C \oplus 1)$ in an \emph{odd} cell. We call a cell \emph{unsatisfied} when its rank is~$3$.

\paragraph{The five-cell $12$-qubit block.}
To define a query pattern (Definition~\ref{def:shape}), we assemble five three-symbol cells ($m_0 = 3$, $15$ symbols) on twelve qubits in six pairs $A_0, A_1, B_0, B_1, C_0, C_1$. Four cells lie on $(A_i, B_j, C_0)$ ($i, j \in \bits$) as corners $ij$ of a $2 \times 2$ grid (Figure~\ref{fig:exactblock}(b)), with corner~$11$ the unique odd cell, and an even fifth cell lies on $(A_0, B_0, C_1)$. Each pair $p$'s two coordinates correspond to the two vectors of its $K_4$ edge pair, and each coordinate's query tuple places that vector in every cell containing $p$ (with the two vectors of $C_0$ exchanged in the odd cell). This defines a local query pattern with $\nu_{\mathrm{b}} = 12$ oracle bits in each block, maximum tuple length $\ell_{\max} = 4$, and total tuple length $\ell_{\mathrm{tot}} = 30n$ (Section~\ref{sec:code}, Appendix~\ref{ex6:code}).

In a Hadamard-basis string $s \in \Ftwo^{12}$, we call a pair \emph{empty} if its two bits are $00$, \emph{full} if they are $11$, and a \emph{singleton} otherwise. For a singleton, we assign \emph{choice bit}~$0$ to $10$ and~$1$ to $01$. Since each of the five cells has rank at most~$3$, the block sum-rank weight operator $f = \sum_{s \in \Ftwo^{12}} w(s)\proj{s}_X$ satisfies $0 \preceq f \preceq 15\, I$.

\begin{theorem}[The $12$-Qubit Encoding]\label{thm:exact}
There exist a subset $R \subseteq \Ftwo^{12}$ of size $3 \cdot 2^8$ and an isometry $U \colon \C^2 \to (\C^2)^{\otimes 12}$ for the block above satisfying $0 \preceq f \preceq 15\, I$ and, with $\Pi_R = \sum_{r \in R} \proj{r}$ and $\Pi_U = U U^\dagger$,
\begin{align}
  \Pi_R U &= U, \qquad f U = 11\, U, \label{ex6:full} \\
  \Pi_R (f - 11 I) \Pi_R &\succeq \tfrac{1}{4}\, (\Pi_R - \Pi_U). \label{ex6:gap}
\end{align}
The constant $1/4$ in~\eqref{ex6:gap} is tight (Appendix~\ref{ex6:enc}). Moreover, there is a deterministic decoding map from $R$ to $\{X, Z\} \times \{+1, -1\}$ such that, for every Pauli basis-outcome pair $(P, \zeta)$, summing $U^\dagger \proj{r} U$ over strings $r \in R$ that \emph{decode to} $(P, \zeta)$ gives the POVM element $(I + \zeta P)/4$. Both $U$ and its inverse on $\im(U)$ admit constant-size exact quantum circuits (Appendix~\ref{ex6:enc}).
\end{theorem}

Later sections treat the block as a black box through Theorem~\ref{thm:exact}, aside from two structural properties: $R \subset \mathcal{K}^\perp$ (for the subgroup $\mathcal{K}$ below) with $w(1^{12}) = 15$ for the classical lower bound (Proposition~\ref{prop:classical-exact}), and the existence of a string in $R$ decoding to $(X, +1)$ for exhibiting accepting proofs on no-instances (Proposition~\ref{prop:exist}). Readers accepting Theorem~\ref{thm:exact} may skip to Section~\ref{sec:compile}.

\paragraph{Penalizing non-singletons and breaking ties.}
Empty pairs select fewer vectors and can lower cell rank below~$2$. To penalize empty and full pairs, let $\mathcal{K} = \{k(\alpha, \beta) : \alpha, \beta \in \Ftwo\} \subset \Ftwo^{12}$, where $k(\alpha, \beta)$ is $(\alpha, \alpha)$ on $A$-pairs, $(\beta, \beta)$ on $B$-pairs, and $(\alpha \oplus \beta, \alpha \oplus \beta)$ on $C$-pairs. Restricting outcomes to $\mathcal{K}^\perp$ averages weights over $s \oplus \mathcal{K}$ (verified below). Define a cell's \emph{rank excess} as its $\mathcal{K}$-averaged rank minus~$2$. Shifting by $k(\alpha, \beta)$ preserves $c_A \oplus c_B \oplus c_C$ on singletons (so an all-singleton cell has rank excess $0$ if satisfied and $1$ otherwise) and swaps $00$ with $11$ on non-singletons. Thus a cell with one or two non-singletons has rank excess $1/2$, and one with three has $1/4$ (Step~1 of Appendix~\ref{ex6:enc}).

\begin{figure}[t]
\centering
\begin{tikzpicture}[
    every node/.style={font=\small},
    sqcell/.style={draw=black!65, line width=0.6pt, fill=black!2, rounded corners=2pt,
      minimum width=2.05cm, minimum height=0.94cm, inner sep=3pt, font=\footnotesize, align=center},
    oddcell/.style={draw=hlink, line width=0.9pt, fill=hlink!14, rounded corners=2pt,
      minimum width=2.05cm, minimum height=0.94cm, inner sep=3pt, font=\footnotesize, align=center},
    extracell/.style={draw=black!65, line width=0.6pt, fill=black!2, rounded corners=2pt,
      minimum width=4.60cm, minimum height=0.94cm, inner sep=3pt, font=\footnotesize, align=center},
    head/.style={font=\footnotesize, align=center, inner sep=1pt}
  ]
  \coordinate (v0) at (1.85, 1.52);
  \coordinate (v3) at (1.85, 3.25);
  \coordinate (v1) at (0.10, 0.45);
  \coordinate (v2) at (3.60, 0.45);

  \draw[black!60, line width=0.85pt, densely dashed] (v1) -- (v2)
    node[midway, below=2.5pt, font=\footnotesize] {$110$};
  \draw[black!60, line width=0.85pt, densely dashed] (v1) -- (v3)
    node[midway, above left=2pt, font=\footnotesize] {$101$};
  \draw[black!60, line width=0.85pt, densely dashed] (v0) -- (v1)
    node[pos=0.58, below right=1pt, font=\footnotesize] {$100$};

  \draw[hlink, line width=1.25pt] (v0) -- (v3)
    node[pos=0.42, fill=white, inner sep=1pt, font=\footnotesize, text=hlink] {$001$};
  \draw[hlink, line width=1.25pt] (v0) -- (v2)
    node[pos=0.58, below left=1pt, font=\footnotesize, text=hlink] {$010$};
  \draw[hlink, line width=1.25pt] (v2) -- (v3)
    node[midway, above right=2pt, font=\footnotesize, text=hlink] {$011$};

  \foreach \v in {v0, v1, v2, v3} {
    \fill[black] (\v) circle (2.2pt);
  }
  \node[font=\footnotesize, below left=1pt] at (v1) {$1$};
  \node[font=\footnotesize, below right=1pt] at (v2) {$2$};
  \node[font=\footnotesize, above=2pt] at (v3) {$3$};
  \node[font=\footnotesize, below=2.5pt] at (v0) {$0$};

  \node[head] at (1.85, -0.92)
    {{\scriptsize $A\colon(001,110),\, B\colon(010,101),\, C\colon(011,100)$}\\[2pt]
     $\Ftwo\text{-rank} = 2 + (c_A \oplus c_B \oplus c_C)$};

  \node at (1.85, 3.92) {(a) $K_4$ edges in $\Ftwo^3 \setminus \{000, 111\}$};

  \draw[black!22, line width=0.5pt] (4.35, -0.25) -- (4.35, 3.55);

  \node[font=\footnotesize] at (6.12, 3.16) {$B_0$};
  \node[font=\footnotesize] at (8.28, 3.16) {$B_1$};
  \node[font=\footnotesize] at (4.78, 2.40) {$A_0$};
  \node[font=\footnotesize] at (4.78, 1.28) {$A_1$};

  \node[sqcell] (c00) at (6.12, 2.40) {$A_0, B_0, C_0$\\[-1pt]{\scriptsize even ($00$)}};
  \node[sqcell] (c01) at (8.28, 2.40) {$A_0, B_1, C_0$\\[-1pt]{\scriptsize even ($01$)}};
  \node[sqcell] (c10) at (6.12, 1.28) {$A_1, B_0, C_0$\\[-1pt]{\scriptsize even ($10$)}};
  \node[oddcell] (c11) at (8.28, 1.28) {$A_1, B_1, C_0$\\[-1pt]{\scriptsize\bfseries odd ($11$)}};

  \node[font=\scriptsize, align=center] at (7.20, 0.40)
    {grid parities sum to $1 \pmod 2$};

  \node[extracell] (c5) at (12.50, 2.40)
    {\textbf{Fifth cell} (even): $A_0, B_0, C_1$\\[1pt]
     {\scriptsize raises rank excess with no singletons to $5/4$}};

  \node[inner sep=0pt, font=\footnotesize] at (12.50, 0.88) {%
    \renewcommand{\arraystretch}{1.15}%
    \setlength{\tabcolsep}{5pt}%
    \begin{tabular}{@{}lcc@{}}
    \toprule
    logical state &rank-$3$ corners &signs \\
    \midrule
    $U\ket{0}$ &$11,\; 00$ &$+,\; -$ \\
    $U\ket{1}$ &$10,\; 01$ &$+,\; -$ \\
    \bottomrule
    \end{tabular}};

  \node[head] at (9.85, -0.82)
    {exact weight $5 \cdot 2 + 1 = 11$ on $\im(U)$, exact spectral gap $1/4$};

  \node at (9.85, 3.92) {(b) Six pairs ($12$ qubits) across five three-symbol cells};
\end{tikzpicture}
\caption{The $12$-qubit block of Theorem~\ref{thm:exact}. \textbf{(a)}~The six edges of $K_4$ partition $\Ftwo^3 \setminus \{000, 111\}$ into three pairs of opposite edges, encoding the parity of the choice bits as $\Ftwo$-rank $2 + (c_A \oplus c_B \oplus c_C)$ (solid edges for choice bit $0$, dashed for choice bit $1$). \textbf{(b)}~Six qubit pairs arranged across five cells: a $2 \times 2$ grid with one odd corner ($11$) and an even fifth cell. The encoding $U$ combines the four weight-$11$ coset states (each with one rank-$3$ corner) in pairs to form $U\ket{0}$ and $U\ket{1}$.}\label{fig:exactblock}
\end{figure}

On the four grid cells $(A_i, B_j, C_0)$ alone, every pair appears an even number of times and corner~$11$ is odd, so the four parities sum to $1 \pmod 2$ and every all-singleton string leaves at least one corner unsatisfied (rank excess~$1$). Since strings without singletons would tie at $4 \cdot \frac{1}{4} = 1$, adjoining $C_1$ and the even fifth cell $(A_0, B_0, C_1)$ raises their rank excess to $5/4$ while letting all-singleton strings with one unsatisfied corner satisfy the fifth cell (rank excess~$0$).

Starting from $s_0 = (10)^6 \in \Ftwo^{12}$ (choice bit~$0$ on all six pairs, where only corner~$11$ is unsatisfied and $w(s_0) = 11$), let $e_p \in \Ftwo^{12}$ be the vector equal to $11$ on pair $p$ and $00$ elsewhere, and set
\[
  u = e_{A_1} \oplus e_{B_1} \oplus e_{C_0}, \qquad
  v = e_{A_1} \oplus e_{B_1}, \qquad
  \ell = e_{A_1}.
\]
None of $u, v, \ell$ is supported on $(A_0, B_0, C_1)$. Adding $u$ flips corners $11$ and $00$, adding $v$ flips corners $10$ and $01$, and adding $\ell$ flips corners $10$ and $11$. This gives four all-singleton strings with a single unsatisfied corner whose $\mathcal{K}$-cosets have constant weight~$11$: $s_0$ (unsatisfied at $11$), $s_0 \oplus u$ (at $00$), $s_0 \oplus \ell$ (at $10$), and $s_0 \oplus \ell \oplus v$ (at $01$).

\paragraph{Hadamard-basis coset states and $X/Z$ measurement outcomes.}
We set $\Pi_S = \sum_{r \in S} \proj{r}$ for $S \subseteq \Ftwo^{12}$ and $R_0 = \mathcal{K}^\perp$ ($|R_0| = 2^{10}$). Then $\im(\Pi_{R_0})$ has an orthonormal basis of \emph{Hadamard-basis coset states} (\emph{coset states}) indexed by $s \oplus \mathcal{K}$:
\[
  \ket{\theta_s} = |R_0|^{-1/2} \sum_{r \in R_0} (-1)^{s \cdot r} \ket{r} = \frac{1}{2} \sum_{k \in \mathcal{K}} \ket{s \oplus k}_X .
\]
Distinct cosets have disjoint Hadamard-basis supports, so $\Pi_{R_0} f \Pi_{R_0}\ket{\theta_s} = \overline{w}(s)\ket{\theta_s}$, where $\overline{w}(s) = \frac{1}{4}\sum_{k \in \mathcal{K}} w(s \oplus k)$. Pairing opposite corners defines our encoding isometry $U \colon \C^2 \to (\C^2)^{\otimes 12}$:
\[
  U\ket{0} = \frac{\ket{\theta_{s_0}} - \ket{\theta_{s_0 \oplus u}}}{\sqrt{2}}, \qquad
  U\ket{1} = \frac{\ket{\theta_{s_0 \oplus \ell}} - \ket{\theta_{s_0 \oplus \ell \oplus v}}}{\sqrt{2}}.
\]
Since $u, v, \ell$ vanish on $(A_0, B_0)$ (where every nonzero $k(\alpha, \beta)$ is nonzero) and have triangular support on $(C_0, B_1, A_1)$, they are linearly independent modulo $\mathcal{K}$, so the four cosets are disjoint, $U$ is an isometry, and $f U = 11\, U$.

For $r \in R_0$, set $a_0 = u \cdot r$, $a_1 = v \cdot r$, and $b = \ell \cdot r$; as $r$ varies uniformly over $R_0$, $(a_0, a_1, b)$ is uniform over $\bits^3$ (since $u, v, \ell$ are linearly independent modulo $\mathcal{K}$). Using $1 - (-1)^a = 2a$ gives
\[
  U^\dagger \ket{r} = (-1)^{s_0 \cdot r}\sqrt{\frac{2}{|R_0|}}\,\bigl(a_0\ket{0} + (-1)^b a_1\ket{1}\bigr).
\]
Removing the strings $r \in R_0$ with $U^\dagger \ket{r} = 0$ (namely $R_0 \setminus R = (\mathcal{K} \oplus \operatorname{span}\{u, v\})^\perp$, where $(a_0, a_1) = (0, 0)$) leaves $R$ of size $|R| = 3 \cdot 2^8 = 768$ with $\im(U) \subseteq \im(\Pi_R)$. Summing $U^\dagger \proj{r} U$ over each decoding class gives the deterministic decoding map $r \mapsto (P, \zeta)$ with POVM elements $(I + \zeta P)/4$: $(a_0, a_1) = (1, 0)$ decodes to $(Z, +1)$, $(0, 1)$ decodes to $(Z, -1)$, and $(1, 1)$ decodes to $(X, (-1)^b)$.

To analyze the spectral gap~\eqref{ex6:gap}, partition the coset basis into four-coset subspaces spanned by $\{\ket{\theta_{s \oplus t}} : t \in \mathcal{J}\}$, where $\mathcal{J} = \{0, u, v, u \oplus v\}$. On any $r \in R_0$,
\[
  \ind\{r \in R_0 \setminus R\} = \frac{1 + (-1)^{u \cdot r}}{2} \cdot \frac{1 + (-1)^{v \cdot r}}{2} = \frac{1}{4}\sum_{t \in \mathcal{J}} (-1)^{t \cdot r},
\]
so $\Pi_{R_0} - \Pi_R$ preserves each four-coset subspace and acts on it as the rank-one projector onto $\frac{1}{2}\sum_{t \in \mathcal{J}} \ket{\theta_{s \oplus t}}$; a vector $\sum_{t \in \mathcal{J}} c_{s \oplus t}\ket{\theta_{s \oplus t}}$ thus lies in $\im(\Pi_R)$ if and only if $\sum_{t \in \mathcal{J}} c_{s \oplus t} = 0$. Appendix~\ref{ex6:enc} shows that this zero-sum constraint removes the two symmetric weight-$11$ combinations orthogonal to $\im(U)$ and ensures that $\Pi_R f \Pi_R$ has minimum eigenvalue at least $11 + 1/4$ on every remaining four-coset subspace. Equality is attained on the subspace of $0^{12}$, where all four cosets have average weight $5 \cdot 9/4 = 11 + 1/4$.
\par

\subsection{Circuit Compilation to Real \texorpdfstring{$\{X, Z\}$}{\{X, Z\}}-Diagonal Gates}\label{sec:compile}

To check each propagation term $\frac{1}{2} B_t (I - X_{\mathrm{clk}, t} \otimes U_t)$ ($B_t = \proj{1}_{\mathrm{clk}, t-1} \otimes \proj{0}_{\mathrm{clk}, t+1}$; Appendix~\ref{app:hist}) from decoded basis-outcome pairs, every gate $U_t$ must act on at most three qubits and be \emph{real $\{X, Z\}$-diagonal}: a real unitary diagonal in a product of single-qubit $X$ and $Z$ bases (automatically a Hermitian involution with eigenvalues $\pm 1$). Of the real gates in Section~\ref{sec:real-circuits}, $I$, $\mathsf{CZ}$, $\mathsf{CNOT}$, and Toffoli satisfy this, whereas $\mathsf{H}$ and controlled-$\mathsf{H}$ do not. Lemma~\ref{lem:compile} replaces both at the cost of extra $\ket{0}$-initialized ancillas and a small input-independent error $\delta_{\mathrm{maj}}$.

\begin{lemma}[Compilation to Real $\{X, Z\}$-Diagonal Gates]\label{lem:compile}
Let $C$ be a $T_0$-gate circuit over $I$, $\mathsf{H}$, $\mathsf{CNOT}$, $\mathsf{CZ}$, controlled-$\mathsf{H}$, and Toffoli, acting on an input register and $\ket{0}$-initialized ancillas (with initialization isometry $J_C$ and acceptance POVM element $E_C$). For every odd $L_{\mathrm{maj}} \ge 3$, there exists a circuit $C'$ computable in time $\poly(T_0, L_{\mathrm{maj}})$ such that:
\begin{enumerate}
  \item $C'$ uses $T'$ real $\{X, Z\}$-diagonal gates on at most three qubits, with $T_0 \le T' = O(T_0 + L_{\mathrm{maj}})$.
  \item $C'$ acts on $C$'s input register and $\ket{0}$-initialized ancillas (including those of $C$), with the same output qubit.
  \item For an input-independent error $\delta_{\mathrm{maj}} \in [0, 2^{-L_{\mathrm{maj}}/2}]$ and a unitary circuit $C_-$ on $C$'s input and ancilla registers, running $C'$ on any state $\omega$ (possibly entangled with a reference register) leaves the reduced state on $C$'s input and ancilla registers and the reference equal to
  \begin{equation}\label{ex6:compile-channel}
    (1 - \delta_{\mathrm{maj}})\, C J_C \omega J_C^\dagger C^\dagger + \delta_{\mathrm{maj}}\, C_- J_C \omega J_C^\dagger C_-^\dagger .
  \end{equation}
  In particular, $C'$ has acceptance POVM element $E_{C'} = (1 - \delta_{\mathrm{maj}}) E_C + \delta_{\mathrm{maj}} E_-$ for some operator $0 \preceq E_- \preceq I$.
\end{enumerate}
\end{lemma}

Appendix~\ref{ex6:compile} proves Lemma~\ref{lem:compile} using Ma and Natarajan's six-gate real $\{X, Z\}$-diagonal decomposition of $\mathsf{H} \otimes \mathsf{H}$~\cite{MN25}. Each $\mathsf{H}$ is implemented by applying $\mathsf{H} \otimes \mathsf{H}$ to the target and a fresh $\ket{0}$ ancilla, and each controlled-$\mathsf{H}$ by applying controlled-$(\mathsf{H} \otimes \mathsf{H})$ to the target and a reusable $+1$ eigenstate $\ket{h_+}$ of $\mathsf{H}$. A reversible majority circuit prepares $\ket{h_+}$ from $L_{\mathrm{maj}}$ fresh $\ket{0}$ ancillas (each with squared overlap $\cos^2(\pi/8) > 1/2$ with $\ket{h_+}$) and fails with probability $\delta_{\mathrm{maj}} \le 2^{-L_{\mathrm{maj}}/2}$.

\paragraph{The compiled history Hamiltonian.}
Let $C'_x$ be the real $\{X, Z\}$-diagonal compilation (for odd $L_{\mathrm{maj}} \ge 3$) of the $\ell_0$-copy amplified verifier $C_x$ from~\eqref{eq:ell0}, padded with identity gates to $T$ gates so that $T + 1$ is a power of two (Remark~\ref{rem:impl}), with gates $U_1, \dots, U_T$, ancilla-initialization isometry $J_0$, and acceptance projector $P_{\mathrm{acc}}$ ($P_{\mathrm{rej}} = I - P_{\mathrm{acc}}$). Define $H_{\mathrm{hist}} = H_{\mathrm{clk}} + H_{\mathrm{prop}} + H'_{\mathrm{in}} + H_{\mathrm{out}}$ using $H_{\mathrm{clk}}, H_{\mathrm{prop}}$ from Appendix~\ref{app:hist} and
\[
  H'_{\mathrm{in}} = \proj{0}_{\mathrm{clk}, 1} \otimes \bigl(I - J_0 J_0^\dagger\bigr),
  \qquad
  H_{\mathrm{out}} = \proj{1}_{\mathrm{clk}, T} \otimes P_{\mathrm{rej}}.
\]
Unlike Section~\ref{sec:clock}, $H_{\mathrm{hist}}$ needs no rounding and replaces the ancilla-penalty sum by the single $Z$-diagonal projector $H'_{\mathrm{in}}$. Comparing clock block~$1$ with every ancilla block in $Z$ still rejects $\im(H'_{\mathrm{in}})$ with constant probability. Let $\Pi_{\ge 1/2} = \Pi_{\ge 1/2}(E_{C_x})$ and $G_0 = \proj{0^T} \otimes J_0 \Pi_{\ge 1/2} J_0^\dagger$.

\begin{corollary}[Spectral Gap of the Compiled History Hamiltonian]\label{cor:compiled-gap}
With $C'_x$, $H_{\mathrm{hist}}$, $\Pi_{\ge 1/2}$, and $G_0$ as above and $L_{\mathrm{maj}} \ge 3$ odd:
\begin{equation}\label{sec6:compiled-gap}
  (I - G_0) H_{\mathrm{hist}} (I - G_0) \succeq b_0 (I - G_0), \qquad b_0 = \frac{1}{100(T+1)^2}.
\end{equation}
For any witness $\sigma$ with $\Tr(E_x \sigma) \ge 2/3$, $C'_x$ rejects $\sigma^{\otimes \ell_0}$ with probability at most $e^{-2\ell_0/225} + \delta_{\mathrm{maj}}$. On a no-instance, $\Pi_{\ge 1/2} = 0$ and $G_0 = 0$.
\end{corollary}

\begin{proof}
By Lemma~\ref{lem:compile}(3),
\[
  (1 - \delta_{\mathrm{maj}})(I - E_{C_x}) \preceq I - E_{C'_x} \preceq (I - E_{C_x}) + \delta_{\mathrm{maj}} I.
\]
On $\ker \Pi_{\ge 1/2}$, we have $I - E_{C_x} \succeq \frac{1}{2} I$ and $\delta_{\mathrm{maj}} \le 2^{-3/2} < 1/2$, so $C'_x$ rejects every unit vector in $\ker \Pi_{\ge 1/2}$ with probability greater than $1/4$, and Lemma~\ref{lem:hist-witness} gives~\eqref{sec6:compiled-gap}. The honest rejection bound and no-instance claim follow from the upper inequality, Appendix~\ref{app:ham}, and Lemma~\ref{lem:ham}(2).
\end{proof}
\par

\subsection{The Local-Term Test and Low-Weight Overlap Bound}\label{sec:violation}

This subsection is the $12$-qubit analogue of Section~\ref{sec:threebit}. We define the local-term test (Definition~\ref{def:violation}) and prove its completeness and low-weight overlap bound (Theorem~\ref{thm:violation}), reusing Lemmas~\ref{lem:factor} and~\ref{lem:chord}. Two ideas replace the averaged energy estimator. First, on each copy we test every local term whose Pauli bases match the measured ones. Since non-consecutive propagation terms act on orthogonal legal clock subspaces, this avoids the $1/T$ loss of testing one random term (Lemma~\ref{lem:visible}). Second, since honest copies can fail with small probability, the test allows a small failing fraction and the soundness proof weights each failing copy by $e^{-t_0}$.

\paragraph{Compiled history state and local checks.}
Fix $\ell_0$ and $T_0 = T(\ell_0)$ as in~\eqref{eq:ell0}, write $T$ and $n_{\mathrm{work}}$ for the gate count and work-qubit count of the padded compiled circuit $C'_x$ (Section~\ref{sec:compile}), set $m = T + n_{\mathrm{work}}$, and keep $U_1, \dots, U_T$, $J_0$, $H_{\mathrm{hist}}$, and $G_0$ as in Section~\ref{sec:compile}. Encoding all $m$ qubits with the block of Theorem~\ref{thm:exact} gives $F = \sum_{j=1}^m f_j$, $\Pi = \Pi_R^{\otimes m}$, $U_m = U^{\otimes m}$, $\Pi_{\mathrm{enc}} = U_m U_m^\dagger$, and $G_{\mathrm{wit}} = U_m G_0 U_m^\dagger \preceq \Pi_{\mathrm{enc}} \preceq \Pi$. Across $N$ copies, set $n = mN$ and $F_N = \sum_{i=1}^N F^{(i)}$, and define $\gamma_{\mathrm{pass}} = b_0/256$ (where $b_0 = 1/(100(T + 1)^2)$ from Corollary~\ref{cor:compiled-gap}).

\begin{definition}[Local-Term Test]\label{def:violation}
Encode each qubit of a history-state copy of $C'_x$ with the $12$-qubit block of Theorem~\ref{thm:exact}, reading each decoded $Z$-eigenvalue $(-1)^a$ as bit $a \in \bits$. We define four local checks on the decoded basis-outcome pairs of a single-copy string in $R^m$, where a check fails if:
\begin{enumerate}
  \item[(a)] For some $t \in [T - 1]$, clock blocks $t$ and $t + 1$ decode to bits $0$ and $1$ in basis $Z$, respectively.
  \item[(b)] Clock block~$1$ decodes to bit~$0$ in $Z$, and some ancilla block initialized to $\ket{0}$ by $J_0$ decodes to bit~$1$ in $Z$.
  \item[(c)] For some $t \in [T]$, clock block~$t$ decodes to basis $X$, clock block $t - 1$ (if present) to bit~$1$ in $Z$, and clock block $t + 1$ (if present) to bit~$0$ in $Z$. Moreover, every block in the support of $U_t$ decodes to the $X$ or $Z$ basis in which $U_t$ is diagonal on that qubit, and the product of the $X_{\mathrm{clk}, t}$ outcome with the corresponding eigenvalue of $U_t$ equals $-1$.
  \item[(d)] Clock block~$T$ decodes to bit~$1$ in $Z$, and the output block decodes to bit~$0$ in $Z$.
\end{enumerate}
A string in $R^m$ \emph{fails} if any check~(a)--(d) fails and is \emph{passing} otherwise. Let $Q_{\mathrm{pass}}$ project onto passing strings in $R^m$, and set $Q_{\mathrm{fail}} = \Pi - Q_{\mathrm{pass}}$. Across $N$ copies, the \emph{local-term test} $A_{\mathrm{loc}}$ (projector $Q_{\mathrm{loc}}$) accepts $z = (z_1, \dots, z_N) \in \bits^{12n}$ if and only if $z \in R^n$ and at most $\lfloor \gamma_{\mathrm{pass}} N/64 \rfloor$ copies fail.
\end{definition}

Below we pick $L_{\mathrm{maj}}$ so an honest copy fails with probability at most $\gamma_{\mathrm{pass}}/128$ (half our threshold $\gamma_{\mathrm{pass}}/64$). Each check in~(a)--(d) inspects at most six blocks, $Q_{\mathrm{loc}}$ is a test (Definition~\ref{def:cutoff}), and Section~\ref{sec:samp-exact} reuses checks~(a)--(c) for sampling. Since a time-zero state can fail check~(c) at $t = 1$, $G_{\mathrm{wit}}$ and $Q_{\mathrm{pass}}$ need not commute. Lemma~\ref{lem:visible}(2) instead bounds $\|(\Pi_{\mathrm{enc}} - G_{\mathrm{wit}})Q_{\mathrm{pass}}\|$.

\begin{lemma}[Soundness of the Local-Term Test on One Copy]\label{lem:visible}
Let $\Pi_{\mathrm{legal}}$ project onto legal clock states (spanned by unary clock states $\ket{1^t 0^{T-t}}$ for $0 \le t \le T$ tensored with arbitrary work-register states), and recall $\gamma_{\mathrm{pass}} = b_0/256$.
\begin{enumerate}
  \item On one encoded copy,
  \[
    U_m^\dagger (I - Q_{\mathrm{pass}}) U_m \succeq 2^{-8}\, \Pi_{\mathrm{legal}} H_{\mathrm{hist}} \Pi_{\mathrm{legal}} + 2^{-4} (I - \Pi_{\mathrm{legal}}).
  \]
  \item The passing projector $Q_{\mathrm{pass}}$ satisfies
  \begin{equation}\label{sec6:visible}
    \bigl\| (\Pi_{\mathrm{enc}} - G_{\mathrm{wit}})\, Q_{\mathrm{pass}} \bigr\|^2 \le 1 - \gamma_{\mathrm{pass}} .
  \end{equation}
  \item For any witness $\sigma$ with $\Tr(E_x \sigma) \ge 2/3$, one encoded copy of the history state of $C'_x$ on $\sigma^{\otimes \ell_0}$ fails with probability at most
  \[
    p_{\mathrm{hon}} = \frac{e^{-2\ell_0/225} + \delta_{\mathrm{maj}}}{T + 1}.
  \]
\end{enumerate}
\end{lemma}

\begin{proof}
For item~(1), consecutive propagation terms cannot both be tested under the same measured bases, while non-consecutive ones act on orthogonal legal clock subspaces; this avoids a $1/T$ loss. By Lemma~\ref{ex6:local-avg} (Appendix~\ref{ex6:visible-sec}), each propagation term involves at most six blocks (tested with probability at least $2^{-6}$), and combining checks~(a)--(d) loses a factor of $1/4$.

For item~(2), $[\Pi_{\mathrm{legal}}, H_{\mathrm{hist}}] = 0$ (by Lemma~\ref{lem:hist-gap}(1)) and $\im(G_0) \subseteq \im(\Pi_{\mathrm{legal}})$. Conjugating item~(1) by $I - G_0$ and applying~\eqref{sec6:compiled-gap} gives $(I - G_0)U_m^\dagger (I - Q_{\mathrm{pass}}) U_m (I - G_0) \succeq \gamma_{\mathrm{pass}}(I - G_0)$ (since $\gamma_{\mathrm{pass}} = 2^{-8} b_0 < 2^{-4}$). Subtracting from $I - G_0$ and taking adjoints give
\[
  \|(\Pi_{\mathrm{enc}} - G_{\mathrm{wit}})Q_{\mathrm{pass}}\|^2 = \|Q_{\mathrm{pass}} U_m (I - G_0)\|^2 \le 1 - \gamma_{\mathrm{pass}}.
\]

For item~(3), the unencoded history state $\sigma_{\mathrm{hist}}$ of $C'_x$ on $\sigma^{\otimes \ell_0}$ is annihilated by $H_{\mathrm{clk}}$, $H'_{\mathrm{in}}$, and $H_{\mathrm{prop}}$, so measuring $U_m \sigma_{\mathrm{hist}} U_m^\dagger$ never fails checks~(a)--(c); check~(d) rejects with probability $\frac{1}{4}\Tr(H_{\mathrm{out}}\sigma_{\mathrm{hist}}) \le p_{\mathrm{hon}}$ by Corollary~\ref{cor:compiled-gap}.
\end{proof}

The next lemma replaces~\eqref{sec4:copy-moment}. Since every encoded state is an eigenvector of $F$, there is no second-order term in $t$ on $\im(\Pi_{\mathrm{enc}})$.

\begin{lemma}[Exponential Moment of the $12$-Qubit Encoding]\label{ex6:moment-lem}
There is a universal constant $t_0 \in (0, 1/2]$ such that for every $0 < t \le t_0$, the $12$-qubit encoding of Theorem~\ref{thm:exact} satisfies
\begin{equation}\label{ex6:moment-copy}
  \Pi\, e^{-t(F - 11m I)}\, \Pi \preceq \Pi - \frac{t}{6}(\Pi - \Pi_{\mathrm{enc}}).
\end{equation}
\end{lemma}

\begin{proof}
Since $f\Pi_U = 11\Pi_U$ by~\eqref{ex6:full}, the projected exponential splits with zero cross terms as $\Pi_R e^{-t(f - 11I)}\Pi_R = \Pi_U + \Pi_\Delta e^{-t(f - 11I)}\Pi_\Delta$, where $\Pi_\Delta = \Pi_R - \Pi_U$. Apply Lemma~\ref{lem:chord} on $\im(\Pi_\Delta)$ ($\Pi_\Delta$ in place of $\Pi_R$, $L = 15$, $k = 11$, $u = -t$). By~\eqref{ex6:gap}, $\Delta = \Pi_\Delta(f - 11I)\Pi_\Delta \succeq \frac{1}{4}\Pi_\Delta$, so
\[
  \Pi_\Delta e^{-t(f - 11I)}\Pi_\Delta \preceq e^{-t/4 + 225t^2/8}\Pi_\Delta \preceq (1 - t/6)\Pi_\Delta
\]
for $0 < t \le t_0$ (for example, $t_0 = 1/450$, since $e^{-t/4 + 225t^2/8} \le 1 - t/6$ on $(0, 1/450]$). Tensoring over $m$ blocks gives~\eqref{ex6:moment-copy}, as every term with $r \ge 1$ factors of $\Pi_\Delta$ has coefficient $(1 - t/6)^r \le 1 - t/6$.
\end{proof}

\paragraph{Parameter choices.}
Choose odd $L_{\mathrm{maj}} = \Theta(\log(T_0 + 1))$ so that $T = \Theta(T_0)$ and $p_{\mathrm{hon}} \le \gamma_{\mathrm{pass}}/128$ (Remark~\ref{ex6:variants}). Let the number of copies $N$ be the least power of two with $\gamma_{\mathrm{pass}} N \ge C\lambda^2$ for a sufficiently large universal constant $C$, so $N = \Theta(\lambda^2/\gamma_{\mathrm{pass}}) = \Theta(\lambda^2(T + 1)^2)$, and set
\begin{equation}\label{eq:viol-params}
  \rho = \frac{\gamma_{\mathrm{pass}}}{192m}, \qquad
  n = mN, \qquad
  K = \bigl\lceil (11 + 4\rho)n \bigr\rceil, \qquad
  \Pi_{\mathrm{cut}} = \Pi_{\le K + 2\rho n},
\end{equation}
which places $(\rho, n, K)$ in regime~\eqref{code:regime} (Remark~\ref{ex6:variants} and Appendix~\ref{app:code-params}).

\begin{theorem}[Completeness and Low-Weight Overlap Bound of the Local-Term Test]\label{thm:violation}
With the parameters~\eqref{eq:viol-params}, the following hold with hidden constants independent of $x$:
\begin{enumerate}
  \item \emph{Exact weight on encoded states.} Every state $\omega$ supported on $\im(U_m^{\otimes N})$ (possibly mixed or entangled across copies) has sum-rank weight exactly $11n \le K - 2\rho n$, so $\Tr\bigl((I - \Pi_{\le K - 2\rho n})\omega\bigr) = 0$.
  \item \emph{Completeness.} For any witness $\sigma$ with $\Tr(E_x \sigma) \ge 2/3$, $N$ independent encoded history states of $C'_x$ on $\sigma^{\otimes \ell_0}$ produce a string rejected by $A_{\mathrm{loc}}$ upon computational-basis measurement with probability at most $e^{-\Omega(\gamma_{\mathrm{pass}} N)} = 2^{-\Omega(\lambda^2)}$.
  \item \emph{Low-weight overlap bound.} The test $Q_{\mathrm{loc}}$ has low-weight overlap bound $\epsilon_* = 2^{-\Omega(\lambda^2)}$.
\end{enumerate}
\end{theorem}

\begin{proof}
Item~(1) is immediate from~\eqref{ex6:full}, since $11n \le K - 2\rho n$. For item~(2), each copy fails independently with probability at most $p_{\mathrm{hon}} \le \gamma_{\mathrm{pass}}/128$ (Lemma~\ref{lem:visible}(3)), so by a multiplicative Chernoff bound, the probability that more than $\gamma_{\mathrm{pass}} N/64$ copies fail is at most $e^{-\Omega(\gamma_{\mathrm{pass}} N)} = 2^{-\Omega(\lambda^2)}$.

\proofstep{Item (3), Step 1: exponentially weighted contraction on one copy.}
Set $\Gamma = Q_{\mathrm{pass}} + e^{-t_0} Q_{\mathrm{fail}}$, $M_F = e^{-t_0(F - 11m I)/2}$, and $\overline{\Pi} = \Pi - (\Pi_{\mathrm{enc}} - G_{\mathrm{wit}})$. Note that $\Gamma$ is strictly positive on $\im(\Pi)$ (for Lemma~\ref{lem:factor}) and weights failing strings by $e^{-t_0}$ so superpositions of passing and failing strings still contract. For any $\ket{\eta} \in \im(\Pi)$, applying~\eqref{ex6:moment-copy} at $t = t_0$ to $(I - G_{\mathrm{wit}})\ket{\eta} \in \im(\Pi)$ (noting that $\overline{\Pi} = (\Pi - \Pi_{\mathrm{enc}}) + G_{\mathrm{wit}}$ is an orthogonal sum and $t_0/6 \le 1$) gives
\[
  \bigl\| M_F (I - G_{\mathrm{wit}})\ket{\eta} \bigr\|^2
  \le \|\ket{\eta}\|^2 - \frac{t_0}{6}\|\overline{\Pi}\ket{\eta}\|^2.
\]
For any $\ket{\xi} \in \im(\Pi)$, set $\ket{\xi_{\mathrm{pass}}} = Q_{\mathrm{pass}}\ket{\xi}$, $\ket{\xi_{\mathrm{fail}}} = Q_{\mathrm{fail}}\ket{\xi}$, and $\ket{\eta} = \Gamma\ket{\xi} = \ket{\xi_{\mathrm{pass}}} + e^{-t_0}\ket{\xi_{\mathrm{fail}}}$. By Lemma~\ref{lem:visible}(2),
\[
  \|\overline{\Pi}\ket{\xi_{\mathrm{pass}}}\|^2 \ge \gamma_{\mathrm{pass}}\|\ket{\xi_{\mathrm{pass}}}\|^2.
\]
Applying $\|\ket{v_1} - \ket{v_2}\|^2 \le 2\|\ket{v_1}\|^2 + 2\|\ket{v_2}\|^2$ to $\overline{\Pi}\ket{\xi_{\mathrm{pass}}} = \overline{\Pi}\ket{\eta} - e^{-t_0}\overline{\Pi}\ket{\xi_{\mathrm{fail}}}$ gives
\[
  \|\overline{\Pi}\ket{\eta}\|^2 \ge \frac{\gamma_{\mathrm{pass}}}{2}\|\ket{\xi_{\mathrm{pass}}}\|^2 - \|\ket{\xi_{\mathrm{fail}}}\|^2.
\]
Substituting this bound into the first display of Step~1 and using $e^{-2t_0} + t_0/6 \le 1 - t_0\gamma_{\mathrm{pass}}/12$ (for $t_0 \in (0, 1/2]$, $\gamma_{\mathrm{pass}} \le 1$) give
\[
  \bigl\| M_F (I - G_{\mathrm{wit}})\, \Gamma\ket{\xi} \bigr\|^2
  \le \Bigl(1 - \frac{t_0\gamma_{\mathrm{pass}}}{12}\Bigr)\|\ket{\xi_{\mathrm{pass}}}\|^2
     + \Bigl(e^{-2t_0} + \frac{t_0}{6}\Bigr)\|\ket{\xi_{\mathrm{fail}}}\|^2
  \le \Bigl(1 - \frac{t_0\gamma_{\mathrm{pass}}}{12}\Bigr)\|\ket{\xi}\|^2.
\]

\proofstep{Item (3), Step 2: factorization across $N$ copies.}
For any $S \subseteq [N]$ with $|S| \le 1$, Step~1 gives $\|M_F (I - G_{\mathrm{wit}})\Pi\Gamma\|^2 \le 1 - t_0\gamma_{\mathrm{pass}}/12$ for each copy $i \notin S$, while~\eqref{ex6:moment-copy} and $0 \preceq \Gamma \preceq \Pi$ give $\|M_F \Pi\Gamma\|^2 \le 1$ for any excluded copy $i \in S$. Applying Lemma~\ref{lem:factor} with $t = t_0/2$, $\kappa = 11m$, $w_0 = K + 2\rho n$ (where $K + 2\rho n - 11n \le \gamma_{\mathrm{pass}} N/32 + 1$), and $\Gamma$ as above (so $\prod_i \Gamma(z_i)^{-1} \le e^{t_0\gamma_{\mathrm{pass}} N/64}$ on accepted strings) gives
\[
  \bigl\| \Pi_{\mathrm{cut}}\, G_{\perp, S}\, Q_{\mathrm{loc}} \bigr\|^2
  \le \exp\Bigl( t_0 + \frac{t_0 \gamma_{\mathrm{pass}} N}{16} - \frac{t_0 \gamma_{\mathrm{pass}} (N - |S|)}{12} \Bigr)
  = \exp\bigl( O(1) - \Omega(t_0\gamma_{\mathrm{pass}} N) \bigr) = 2^{-\Omega(\lambda^2)}. \qedhere
\]
\end{proof}
\par

\subsection{Verification of \texorpdfstring{$\BQP$}{BQP} with the 12-Qubit Encoding}\label{sec:bqp-exact}

We now instantiate Protocol~\ref{proto:raw} with the $12$-qubit encoding (Theorem~\ref{thm:exact}), the compiled circuit $C'_x$ (Corollary~\ref{cor:compiled-gap}), and the local-term test $A_{\mathrm{loc}}$ (Theorem~\ref{thm:violation}).

\begin{protocol}{Non-Interactive Classical Verification of $\BQP$ with the $12$-Qubit Encoding}{proto:raw-exact}
\protoinput{Common input and oracle}{As in Protocol~\ref{proto:raw}, instantiating the code of Section~\ref{sec:code} with the $12$-qubit query pattern (Appendix~\ref{ex6:code}) and the parameters $N$, $n$, $\rho$, and $K$ of~\eqref{eq:viol-params}.}
\protoparty{Prover $P^{\cO}(1^\lambda, x)$ and verifier $V^{\cO}(1^\lambda, x, M)$}
As in Protocol~\ref{proto:raw}, except that:
\begin{enumerate}
  \item The prover prepares $N$ copies of the history state of $C'_x$ and applies $U_m$ to each copy to obtain a $12n$-qubit state $\omega$.
  \item The prover runs Algorithm~\ref{alg:coherent} on $\omega$ with the phase-state preparation circuit of Lemma~\ref{code:prepare} and mask $k_{\mathrm{mask}} = 0^{12n}$ to output $M \in \cM$.
  \item The verifier rejects if $M \notin \cM$; otherwise it computes the $12n$ oracle inputs $\mathsf{in}_\alpha(y(M))$ (Theorem~\ref{thm:code-sampler}(1)), queries $\{H_\alpha\}$ at those inputs to obtain $z(M) \in \bits^{12n}$, and accepts if and only if $A_{\mathrm{loc}}(z(M)) = 1$.
\end{enumerate}
\end{protocol}

Each proof $M \in \cM$ has length $\Theta(n\lambda^2\rho^{-2}\log n) = \poly(\lambda)$ bits (Theorem~\ref{thm:code-sampler}(4)).

\begin{theorem}[Classical Verification of $\BQP$ with the $12$-Qubit Encoding]\label{thm:bqp-exact}
For every promise problem in $\BQP$, Protocol~\ref{proto:raw-exact} is a publicly verifiable non-interactive classical argument in the $\QROM$ (Definition~\ref{def:arg}) using $N = \Theta(\lambda^2(T + 1)^2)$ history-state copies, with completeness error $2^{-\Omega(\lambda^2)}$ and adaptive $J$-query soundness error $2^{-\Omega(\lambda^2)}$ for all $J \le 2^\lambda$. For every promise problem in $\QMA$, the same holds when the honest prover receives $N\ell_0$ independent copies of a witness $\sigma$ with $\Tr(E_x \sigma) \ge 2/3$ (appending $\ket{-Y}$ to each witness copy when the original verifier uses complex gates as in Section~\ref{sec:real-circuits}).
\end{theorem}

\begin{proof}
For completeness, Theorem~\ref{thm:violation}(1)--(2) give $\epsilon_{\mathrm{tail}} = 0$ and $\epsilon_A = 2^{-\Omega(\lambda^2)}$ on the $N$-copy encoded history state, so Lemma~\ref{lem:honest-proof} bounds the completeness error by $2^{-\Omega(\lambda^2)}$. For adaptive soundness, $T$, $m$, $N = \Theta(\lambda^2(T + 1)^2)$, and $n = mN$ are uniformly polynomial in $\lambda$ across $|x| \le \lambda$, and the parameters in~\eqref{eq:viol-params} satisfy the hypotheses of Theorem~\ref{thm:code-sampler} together with $\rho n \ge 2\ell_{\max}$ (Remark~\ref{ex6:variants}, Appendix~\ref{ex6:code}). On every no-instance $x$, Corollary~\ref{cor:compiled-gap} gives $G_0 = 0$ and $G_{\mathrm{wit}} = 0$, so Theorem~\ref{thm:violation}(3) gives $\|\Pi_{\mathrm{cut}} Q_{\mathrm{loc}}\| \le 2^{-\Omega(\lambda^2)}$ uniformly in $x$, and Corollary~\ref{cor:cutoff-sound} proves adaptive $2^\lambda$-query soundness. The $\QMA$ case follows identically, since Theorem~\ref{thm:violation}(1)--(2) apply to $\sigma^{\otimes \ell_0}$.

Both parties run in polynomial time: the $\QPT$ prover compiles $C_x$ into $C'_x$ (Lemma~\ref{lem:compile}), prepares and encodes $N$ history states (Remark~\ref{rem:impl}, Theorem~\ref{thm:exact}), and runs Algorithm~\ref{alg:coherent} (Theorem~\ref{thm:code-sampler}(3)). The deterministic verifier computes the $12n$ oracle inputs (Theorem~\ref{thm:code-sampler}(1)) and runs the checks of Definition~\ref{def:violation} in time $\poly(m)$ on each copy.
\end{proof}

As in Protocol~\ref{proto:raw}, any $2^\lambda$-query classical prover is accepted with probability at most $2^{-\Omega(n)}$, even on yes-instances.

\begin{proposition}[Classical Query Lower Bound for Protocol~\ref{proto:raw-exact}]\label{prop:classical-exact}
For every fixed instance $x$, every computationally unbounded classical prover making $J$ adaptive queries ($1 \le J \le 2^\lambda$) is accepted by Protocol~\ref{proto:raw-exact} with probability at most
\[
  \epsilon_{\mathrm{code}} + (1 + J L_J)\, 2^{-(n - \lfloor w_*/15 \rfloor)}, \qquad w_* = \lceil K + \rho n \rceil + 3 .
\]
Moreover, $n - \lfloor w_*/15 \rfloor \ge n/5$.
\end{proposition}

\begin{proof}
Apply Lemma~\ref{lem:classical-provers} with $w_{\mathrm{blk}} = 15$, $p = 1/2$, $\ell_{\max} = 4$, and $k_{\mathrm{mask}} = 0^{12n}$, so the weight cutoff is $w_* = \lceil K + \rho n \rceil + 3$. A completely queried block selects all six $K_4$ edges in all five cells and has weight $15$. On any block $i$ with at least one unqueried coordinate $j$, some $k \in \mathcal{K}$ has $k_j = 1$ ($k(1, 0)$ on $A$- and $C$-pairs, $k(0, 1)$ on $B$-pairs). Since $R \subset \mathcal{K}^\perp$, conditioning on the other $11$ bits uniquely determines the value of $(z_i)_j$ required by $k \cdot (z_i \oplus k_{\mathrm{mask}, i}) = 0$, so the uniform unqueried bit $(z_i)_j$ satisfies $z_i \in R \oplus k_{\mathrm{mask}, i}$ with conditional probability at most $1/2$ for every mask $k_{\mathrm{mask}, i}$. Finally, $w_* \le (11 + 5\rho)n + 5$ gives $n - \lfloor w_*/15 \rfloor \ge n/5$ (Appendix~\ref{ex6:code}).
\end{proof}

As in Section~\ref{sec:classical}, we obtain a publicly verifiable non-interactive proof of quantumness in the $\QROM$ by running the protocol on an always-accepting circuit. Moreover, Protocol~\ref{proto:raw-exact} is not zero knowledge for $\QMA$ (Section~\ref{sec:leak}). If $V_x$ ignores a witness qubit in $\ket{\beta}$ ($\beta \in \bits$), then by Theorem~\ref{thm:code-sampler}(3) its block in each of the $N$ copies decodes to basis $Z$ independently with probability $1/2$ and reveals $\beta$ except with probability $2^{-N} + \negl(\lambda)$. It remains open whether we can reduce the $\Theta(\lambda^2(T + 1)^2)$ number of copies (quadratic in $T$) in Theorem~\ref{thm:bqp-exact} for general circuits.
\par

\section{Classical Verification of \texorpdfstring{$\SampBQP$}{SampBQP}}\label{sec:sampling}

A single verified output string cannot suffice for sampling, since a cheating prover could selectively abort on unfavorable outcomes. Instead, we adapt Protocol~\ref{proto:raw} to certify a list of outputs (from \emph{heralded} copies announcing the final clock step and a valid output) and select one with fresh public coins. This gives one-message classical arguments for $\SampBQP$ (Definition~\ref{def:sampling}) under both the trine and $12$-qubit encodings (Theorems~\ref{thm:sampling} and~\ref{thm:samp-exact}), with soundness holding jointly with any external quantum reference $\cR$. One accepted proof also simultaneously certifies the expectations of up to $2^\lambda$ bounded functions (Corollary~\ref{cor:samp-many}), and $2\log_2(\lambda/\varepsilon) \pm O(1)$ fresh public coins are necessary and sufficient for output selection (Theorem~\ref{thm:coins}).

It suffices to verify the exact output distribution $\cD_C$ of a fixed circuit: for any $\{\cD_x\} \in \SampBQP$ (Definition~\ref{def:sampbqp}), we run the protocol on $C_{x, \varepsilon/2}$ at accuracy $\varepsilon/2$. This replaces $\cD_{C_{x, \varepsilon/2}}$ by $\cD_x$ and increases the trace distance in~\eqref{eq:samp-goal} by at most $(\varepsilon/2)\Tr(\omega_{\cR}) = \varepsilon p / 2$.

\subsection{The History State of a Sampling Circuit}\label{sec:samp-history}

Let $C$ be a sampling circuit with $n_{\mathrm{out}}$ output qubits and output distribution $\cD_C$, and let $\varepsilon \in (0, 1/2]$ be the rational accuracy parameter (Section~\ref{sec:qma-prelim}). Following~\cite{HKSE17} for final-time readout and~\cite{BC18,CLN18} for clock weighting, we modify $C$ and its Feynman--Kitaev history state so that measuring a single trine-encoded copy identifies the final clock step and reveals an exact sample from $\cD_C$ with constant probability.

\begin{figure}[t]
\centering
\begin{tikzpicture}[
    every node/.style={font=\footnotesize},
    box/.style={draw=black!70, line width=0.6pt, rounded corners=2pt, fill=white,
      align=center, inner sep=3pt},
    cell/.style={draw=black!70, line width=0.6pt, fill=white, minimum width=1.34cm,
      minimum height=0.58cm, inner sep=0pt},
    sel/.style={cell, draw=hlink, fill=hlink!10},
    blk/.style={draw=black!70, line width=0.5pt, fill=white, minimum width=0.78cm,
      minimum height=0.44cm, inner sep=0pt},
    arr/.style={-{Stealth[length=5pt]}, black!70, line width=0.6pt},
    lab/.style={text=black, inner sep=2pt, align=center},
  ]
  \fill[rowshade, rounded corners=3pt] (3.25,-2.65) rectangle (15.65,0.88);
  \node[lab, anchor=south] at (10.70,-2.60) {public, determined by $M$ and $\cO$};
  \node[box, minimum width=1.24cm, minimum height=0.58cm] (M) at (0.62,0) {proof $M$};
  \foreach \k/\t in {0/{z_1}, 1/{z_2}, 2/{\cdots}, 4/{\cdots}, 5/{z_N}}
    \node[cell] (z\k) at (4.00+1.34*\k,0) {$\t$};
  \node[sel] (z3) at (4.00+1.34*3,0) {$z_{i_{j_*}}$};
  \draw[arr] (M) -- node[lab, above] {query $\cO$ on\\ $4n$ inputs} (z0);
  \node[lab, anchor=south] at (7.35,0.32) {$z(M) \in \bits^{4n}$};
  \draw[black!70, line width=0.5pt, decorate, decoration={brace, amplitude=3pt}]
    (3.37,0.34) -- node[lab, above=2pt] {$4m$ bits} (4.63,0.34);
  \node[box, text width=3.2cm] (chk) at (13.85,0)
    {public check~\eqref{eq:samp-test}\\ $A_{\mathrm{samp}}(z(M)) = 1$};
  \draw[arr] (z5) -- (chk);
  \node[lab] (rej) at (13.85,1.35) {reject};
  \draw[arr] (chk) -- node[lab, right] {no} (rej);
  \foreach \k/\t in {0/{\operatorname{out}(z_1)}, 2/{\cdots}, 4/{\cdots}}
    \node[cell] (o\k) at (4.00+1.34*\k,-1.82) {$\t$};
  \foreach \k in {1,5}
    \node[cell, text=black!45] (o\k) at (4.00+1.34*\k,-1.82) {$-$};
  \node[sel] (o3) at (4.00+1.34*3,-1.82) {$\operatorname{out}(z_{i_{j_*}})$};
  \foreach \k in {0,1,3,5} \draw[arr] (z\k) -- (o\k);
  \node[lab, anchor=east] at (3.15,-0.92) {heralding check \& readout};
  \node[lab, font=\scriptsize, inner sep=1.5pt, align=center] at (12.50,-1.58) {first $L_{\mathrm{out}}$\\ heralded\\ readouts};
  \node[box, text width=3.45cm] (idx) at (13.85,-3.65)
    {uniform $j_* \in [L_{\mathrm{out}}]$\\ from $\log_2 L_{\mathrm{out}}$\\ fresh public coins};
  \draw[arr] (chk) -- node[lab, right, pos=0.15] {yes} (idx);
  \node[box, draw=hlink, line width=0.8pt] (Y) at (8.02,-3.65) {output $Y = \operatorname{out}(z_{i_{j_*}})$};
  \draw[arr] (o3) -- (Y);
  \draw[arr] (idx) -- node[lab, above] {$j_*$} (Y);
  \draw[black!35, line width=0.5pt, rounded corners=2pt] (0,-2.9) rectangle (6.45,-6.05);
  \node[lab, anchor=north west] at (0.1,-2.96) {heralded copy $z_i$ ($r_{\mathrm{out}} = 3$):};
  \node[lab, anchor=west] at (0.1,-3.72) {final clock qubit ($UX$)};
  \node[blk, draw=hlink, fill=hlink!10] at (4.05,-3.72) {$0000$};
  \node[lab, anchor=west] at (0.1,-4.35) {bit $j$, $0$-replicas ($U$)};
  \foreach \k/\b in {0/{1010}, 2/{0101}} \node[blk] at (4.05+0.78*\k,-4.35) {$\b$};
  \node[blk, draw=hlink, fill=hlink!10] at (4.83,-4.35) {$0000$};
  \node[lab, anchor=west] at (0.1,-4.98) {bit $j$, $1$-replicas ($UX$)};
  \foreach \k/\b in {0/{0101}, 1/{1010}, 2/{1010}} \node[blk] at (4.05+0.78*\k,-4.98) {$\b$};
  \node[lab, anchor=west] at (0.1,-5.62) {readout: $\operatorname{out}(z_i)_j = 0$};
\end{tikzpicture}
\caption{Verification and public-coin output selection in Protocol~\ref{proto:sampling}. The verifier checks $A_{\mathrm{samp}}(z(M)) = 1$, collects the first $L_{\mathrm{out}}$ heralded readouts (non-heralded copies shown as~$-$), and draws $j_* \in [L_{\mathrm{out}}]$ with fresh public coins to output $Y = \operatorname{out}(z_{i_{j_*}})$. Inset: a heralded copy ($r_{\mathrm{out}} = 3$) where $0000$ (highlighted) appears in the final clock block and the $0$-replica group of output bit $j$ (not its $1$-replica group), so $\operatorname{out}(z_i)_j = 0$.}\label{fig:sampling}
\end{figure}
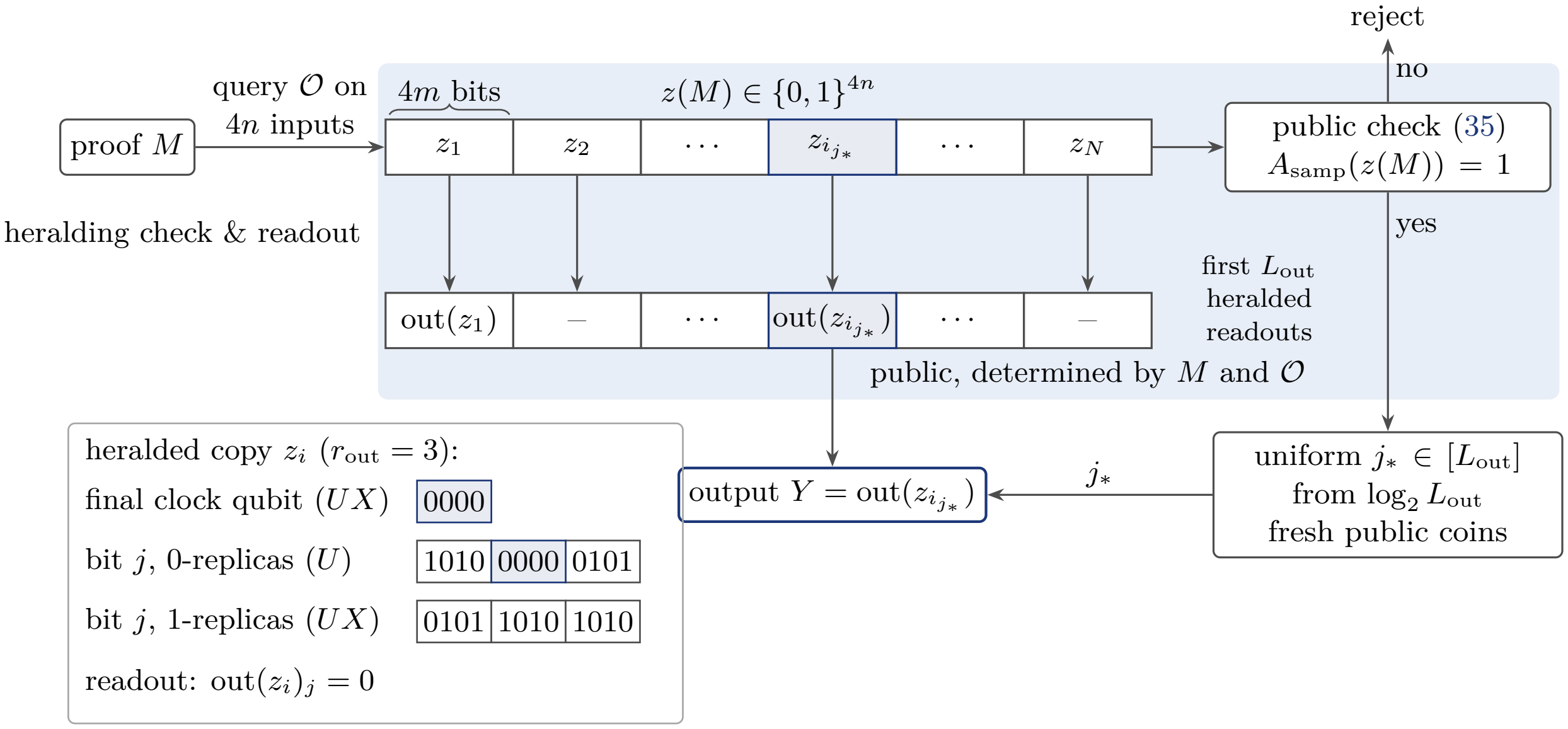

\paragraph{Output replication and real-valued gate compilation.}
By~\eqref{eq:enc-zero}, $(UX^v)^\dagger \proj{0000} (UX^v) = \frac{2}{3}\proj{v}$ for $v \in \bits$, so observing $0000$ on a $UX^v$-encoded block corresponds to the POVM element $\frac{2}{3}\proj{v}$ on the encoded qubit. To read an output bit from one copy, we replicate it into a $0$-replica group (encoded by $U$) and a $1$-replica group (encoded by $UX$), so $0000$ in the $v$-replica group certifies bit~$v$. We transform $C$ in two steps:

\begin{enumerate}
  \item \emph{Output replication.} Set $r_{\mathrm{out}} = \lceil \log_3(4 n_{\mathrm{out}}) \rceil$, so that $n_{\mathrm{out}}\, 3^{-r_{\mathrm{out}}} \le 1/4$. After the final gate of $C$, append for each output qubit a \emph{$0$-replica group} and a \emph{$1$-replica group}, each of $r_{\mathrm{out}}$ qubits initialized to $\ket{0}$ (Figure~\ref{fig:sampling}), and apply a $\mathsf{CNOT}$ controlled on that output qubit targeting each of its $2 r_{\mathrm{out}}$ replica qubits.

  \item \emph{Real-valued symmetric gates.} Replace every $\mathsf{T}$ gate as in Section~\ref{sec:real-circuits} using one auxiliary conjugation qubit initialized to $\ket{0}$, which preserves the output distribution.
\end{enumerate}

Pad with trailing identity gates so $T$ is a power of four (Remark~\ref{rem:impl}) and $\mu = \sqrt{T} \in \N$. Write the circuit as $U_T \cdots U_1$ on $n_{\mathrm{work}}$ $\ket{0}$-initialized work qubits ($T, n_{\mathrm{work}}$ independent of $\varepsilon$). In $U_T \cdots U_1 \ket{0^{n_{\mathrm{work}}}}$, every basis string in the support has all $2 r_{\mathrm{out}}$ replicas of each output bit $j$ equal to output qubit $j$, and measuring the $n_{\mathrm{out}}$ output qubits produces a sample from $\cD_C$.

\paragraph{The weighted history state and Hamiltonian.}
Weighting the final clock step by $\mu = \sqrt{T}$ gives it half the squared norm of the history state (so it is observed with constant probability) and makes $T + \mu^2 = 2T$ a power of two. Let $H_C = H^{(\mu)}$ be the weighted history Hamiltonian of Appendix~\ref{app:hist} on $m = T + n_{\mathrm{work}}$ qubits with initial-state penalty $\sum_{j=1}^{n_{\mathrm{work}}} \proj{1}_j$ at clock step~$0$. Its ground state is
\[
  \ket{\Psi_C} = (2T)^{-1/2} \sum_{s=0}^{T} \mu_s\, \ket{s}_{\mathrm{clk}} \otimes U_s \cdots U_1 \ket{0^{n_{\mathrm{work}}}}
  \qquad (\mu_s = 1 \text{ for } s < T,\; \mu_T = \mu),
\]
where $\ket{s}_{\mathrm{clk}} = \ket{1^s 0^{T-s}}$. Thus step $s = T$ has probability weight $\mu^2/(2T) = 1/2$, and $\ket{\Psi_C}$ is preparable without postselection (Remark~\ref{rem:impl}). With no $H_{\mathrm{out}}$ term and $\mu \in \N$, $H_C$ expands over $\{I, X, Z\}^{\otimes m}$ with locality at most $5 \le k_0$ and exact $\Q(\sqrt{2})$ coefficients.

\begin{lemma}[History Hamiltonian of a Sampling Circuit]\label{lem:samp-ham}
The Hamiltonian $H_C$ satisfies $H_C \succeq 0$, $H_C \ket{\Psi_C} = 0$, and $H_C \succeq \gamma_T (I - \proj{\Psi_C})$ for $\gamma_T = 1/(16(T + 1)^2)$.
\end{lemma}
This follows from Lemma~\ref{lem:hist-gap}(3) since $T^2 + (2T + 1)\mu^2 = 3T^2 + T < 16(T + 1)^2$.

\paragraph{Trine encoding of the two replica groups.}
We encode each output qubit's $0$-replica group by the trine encoding $U$ (Section~\ref{sec:encoding}, allowed set $R = \{0000, 1010, 0101\}$), its $1$-replica group and the final clock qubit by $UX$, and every remaining qubit by $U$. We write $U'_m$ for this $m$-qubit product isometry and $\ket{\phi_C} = U'_m \ket{\Psi_C}$ for the $4m$-qubit \emph{encoded history state}, which is supported on $R^m$.

On each $UX$-encoded block, the verifier replaces the $Z$-estimator $d_Z \colon R \to \R$ of Section~\ref{sec:encoding} by $-d_Z$, since $XZX = -Z$ while conjugation by $X$ fixes $I$ and $X$. This preserves~\eqref{eq:enc-pauli},~\eqref{eq:enc-weight}, and $\im(U)$ on every block, so we may apply Lemma~\ref{lem:single-gap} and~\eqref{sec4:copy-moment} verbatim to $U'_m$.

\paragraph{Heralded copies and exact readout.}
We call a string $z \in R^m$ \emph{heralded}, written $\operatorname{herald}(z) = 1$, if its final clock block is $0000$ and, for every output bit $j \in [n_{\mathrm{out}}]$, $0000$ appears in at least one block of its $0$-replica group or its $1$-replica group, but not both. On a heralded string $z$, we define the \emph{readout} $\operatorname{out}(z) \in \bits^{n_{\mathrm{out}}}$ by setting $\operatorname{out}(z)_j = v$ if $0000$ appears in the $v$-replica group ($v \in \bits$), and arbitrarily when $\operatorname{herald}(z) = 0$.

\begin{lemma}[Readout of a Heralded Copy]\label{lem:samp-read}
Let $z$ be the outcome of a computational-basis measurement of $\ket{\phi_C}$. For every $y \in \bits^{n_{\mathrm{out}}}$,
\begin{equation}\label{eq:samp-read}
\begin{gathered}
  \Pr\bigl[ \operatorname{herald}(z) = 1,\, \operatorname{out}(z) = y \bigr] = p_{\mathrm{herald}}\, \cD_C(y), \\
  p_{\mathrm{herald}} = \frac{2\mu^2}{3(T + \mu^2)} \bigl( 1 - 3^{-r_{\mathrm{out}}} \bigr)^{n_{\mathrm{out}}} = \frac{1}{3} \bigl( 1 - 3^{-r_{\mathrm{out}}} \bigr)^{n_{\mathrm{out}}} \ge \frac{1}{4}.
\end{gathered}
\end{equation}
\end{lemma}

\begin{proof}
The remaining blocks contribute $U^\dagger \Pi_R U = (UX)^\dagger \Pi_R UX = I$, where $\Pi_R = \sum_{z' \in R} \proj{z'}$. On the $UX$-encoded final clock block, outcome $0000$ corresponds to the POVM element $(2/3)\proj{1}$. This isolates step $s = T$ with factor $(2/3)\mu^2/(2T) = 1/3$ and leaves the work register in $U_T \cdots U_1 \ket{0^{n_{\mathrm{work}}}}$.

Consider any computational-basis string in the support of $U_T \cdots U_1 \ket{0^{n_{\mathrm{work}}}}$ with output $y$. For each bit $j$ with value $v = y_j$ and every block of its $(1 - v)$-replica group, outcome $0000$ has POVM element $(2/3)\proj{1 - v}$, which annihilates $\ket{v}$ (so $0000$ never occurs there). By contrast, each of the $r_{\mathrm{out}}$ blocks of the $v$-replica group independently equals $0000$ with probability $2/3$, so at least one equals $0000$ with probability $1 - 3^{-r_{\mathrm{out}}}$. Since all these POVM elements are diagonal, linearity and Bernoulli's inequality (with $n_{\mathrm{out}}\, 3^{-r_{\mathrm{out}}} \le 1/4$) give~\eqref{eq:samp-read}, as $p_{\mathrm{herald}} \ge \frac{1}{3}(1 - n_{\mathrm{out}}\, 3^{-r_{\mathrm{out}}}) \ge \frac{1}{4}$.
\end{proof}

\subsection{The Sampling Verification Protocol}\label{sec:samp-proto}

Compared with Protocol~\ref{proto:raw}, Protocol~\ref{proto:sampling} adds a count of heralded copies to the acceptance predicate (giving $A_{\mathrm{samp}}$ in~\eqref{eq:samp-test}) and finishes with public-coin output selection. We first scale $H_C$ and set parameters.

\paragraph{Energy scale and number of copies for sampling.}
As in Section~\ref{sec:test-single}, define $F$, $\Pi = \Pi_R^{\otimes m}$, $\Pi_{\mathrm{enc}} = U'_m (U'_m)^\dagger$, $\kappa = 3m/2$, and $\widetilde{H}$ (with negated $Z$-estimators on $UX$-encoded blocks), with $B_H = \lceil \max\{1,\, 2^{k_0}\sum_\ell |h_\ell|\} \rceil = O(m)$ (since $H_C$ has $O(m)$ terms with bounded coefficients; Appendix~\ref{app:hist}). For sufficiently small rational constants $c_\eta, c_\rho > 0$, we set
\[
  \delta = \frac{\varepsilon}{8}, \quad
  \alpha = \frac{\delta^2}{128}, \quad
  \eta = \frac{c_\eta g\gamma_T\alpha}{B_H^2}, \quad
  \gamma_C = \eta\gamma_T, \quad
  \rho = \frac{c_\rho \gamma_C\alpha}{m}, \quad
  \widehat{H} = \eta\widetilde{H},
\]
let $N = \Theta(\lambda^2/(m\rho^2))$ be the least power of two with $n\rho^2 \ge C_0\lambda^2$ ($n = mN$, $C_0$ a sufficiently large universal constant), $K = \lceil N(\kappa + 4\rho m) \rceil$, and $L_{\mathrm{out}} = N/8$. Note that these choices follow Sections~\ref{sec:test-single} and~\ref{sec:overlap} with $\gamma_T\alpha$ in place of $b - a$ (and $a = 0$), up to the constants $c_\eta, c_\rho$. Here $\alpha N$ is the number of corrupted copies allowed in Section~\ref{sec:samp-sound}, and $\delta$ gives list accuracy $N\delta/L_{\mathrm{out}} = \varepsilon$.

\paragraph{The sampling predicate.}
Partitioning $z = (z_1, \dots, z_N) \in \bits^{4n}$ into $z_i \in \bits^{4m}$, we define
\begin{equation}\label{eq:samp-test}
\begin{aligned}
  A_{\mathrm{samp}}(z) = 1 \quad\Longleftrightarrow\quad
  &z \in R^n, \qquad \widehat{H}_N(z) \le N(\kappa + 8\rho m) - K, \\
  &\text{and}\quad \bigl|\{ i \in [N] : \operatorname{herald}(z_i) = 1 \}\bigr| \ge L_{\mathrm{out}},
\end{aligned}
\end{equation}
and let $Q_{\mathrm{samp}}$ be its computational-basis diagonal projector; since $\widehat{H}(z_i) \in \Q(\sqrt{2}, \sqrt{3})$, $A_{\mathrm{samp}}$ is decidable exactly. Writing $i_1 < \dots < i_{L_{\mathrm{out}}}$ for the indices of the first $L_{\mathrm{out}}$ heralded copies, we call $(y_1, \dots, y_{L_{\mathrm{out}}})$ with $y_k = \operatorname{out}(z_{i_k})$ the \emph{output list} of $z$.

\begin{protocol}{One-Message Classical Verification of $\SampBQP$}{proto:sampling}
\protoinput{Common input and oracle}{Common input $(1^\lambda, C, \varepsilon)$ and random oracle $\cO$ instantiating the code of Section~\ref{sec:code} for the trine query pattern with parameters $(n, \rho, K)$, domain-separated by $(\lambda, C, \varepsilon)$ ($\salt = \mathsf{cm} = \varnothing$).}
\protoparty{Prover $P^{\cO}(1^\lambda, C, \varepsilon)$}
Prepare $\ket{\psi} = \ket{\phi_C}^{\otimes N}$ (Section~\ref{sec:samp-history}) and run Algorithm~\ref{alg:coherent} with the phase-state preparation circuit $C_{\mathrm{prep}}$ of Lemma~\ref{code:prepare} and mask $0^{4n}$ to output $M \in \cM$.
\protoparty{Verifier $V^{\cO}(1^\lambda, C, \varepsilon, M)$}
\begin{enumerate}
  \item \emph{Public check.} Reject if $M \notin \cM$; otherwise compute $z(M) = (z_1, \dots, z_N) \in \bits^{4n}$ using Theorem~\ref{thm:code-sampler}(1) and reject unless $A_{\mathrm{samp}}(z(M)) = 1$.
  \item \emph{Output selection.} Draw a uniformly random $j_* \in [L_{\mathrm{out}}]$ using $\log_2 L_{\mathrm{out}}$ fresh public coins and output $Y = y_{j_*}$ from the output list of $z(M)$.
\end{enumerate}
\end{protocol}

\begin{theorem}[Classical Verification of $\SampBQP$]\label{thm:sampling}
Let $C$ be a sampling circuit and let $\varepsilon \in (0, 1/2]$ be a rational accuracy parameter with $|C|$, $1/\varepsilon$, and the bit length of $\varepsilon$ polynomial in $\lambda$. Then Protocol~\ref{proto:sampling} is a one-message classical argument for sampling in the $\QROM$ (Definition~\ref{def:sampling}) with accuracy $\varepsilon$, completeness error $2^{-\Omega(\lambda^2)}$, soundness error $2^{-\Omega(\lambda^2)}$ against computationally unbounded $2^\lambda$-query provers, using $N = O(\lambda^2(T + 1)^8 m^5 \varepsilon^{-8}) = \poly(\lambda, |C|, 1/\varepsilon)$ history-state copies, and honest prover and verifier running in time $\poly(\lambda, |C|, 1/\varepsilon)$.
\end{theorem}

Whenever $p > 0$, dividing~\eqref{eq:samp-goal} by $p$ places $\omega_{Y\cR}/p$ within trace distance $\varepsilon + 2^{-\Omega(\lambda^2)}/p$ of $\cD_C \otimes (\omega_{\cR}/p)$ jointly with any external reference $\cR$ (not a register containing $M$, which determines the output list).

\begin{proof}[Proof of completeness and efficiency in Theorem~\ref{thm:sampling}]
By~\eqref{eq:enc-weight} and Lemma~\ref{lem:samp-ham}, $(UX)^\dagger f (UX) = \frac{3}{2}I$ and $\bra{\Psi_C}H_C\ket{\Psi_C} = 0$, so the proof of Theorem~\ref{thm:energy-test}(1)--(2) applies verbatim (using $\|\widehat{H}\| \le 1$, $a = 0$, $\tau_{\mathrm{E}} = \kappa + 8\rho m$, and $n\rho^2 = \Omega(\lambda^2)$) to bound $\epsilon_{\mathrm{tail}}$ and the energy-test rejection probability by $2^{-\Omega(\lambda^2)}$. By Lemma~\ref{lem:samp-read} and Hoeffding's inequality~\cite{Hoe}, fewer than $L_{\mathrm{out}} = N/8$ copies are heralded with probability at most $e^{-N/32} = 2^{-\Omega(\lambda^2)}$. By a union bound, $\epsilon_A = 2^{-\Omega(\lambda^2)}$, so Lemma~\ref{lem:honest-proof} gives completeness error $2^{-\Omega(\lambda^2)}$. Since $m, B_H = \poly(|C|)$, our choice of $\rho = \Theta(\gamma_T^2 \alpha^2 / (B_H^2 m))$ gives $N = O(\lambda^2(T + 1)^8 m^5 \varepsilon^{-8})$ copies and polynomial running time for both parties (Theorem~\ref{thm:code-sampler}).
\end{proof}

\subsection{Adaptive Soundness for Sampling}\label{sec:samp-sound}

As in Section~\ref{sec:boundary}, we apply Lemma~\ref{lem:raw} to deviation projectors $B_j$ (defined below) capturing an accepted proof with a biased output list. We bound $\|\Pi_{\mathrm{cut}} B_j\|$ by reducing to few corrupted copies (Lemma~\ref{lem:samp-tensor}) and bounding $B_j$ there by an operator moment argument (Lemma~\ref{lem:samp-moment}). We work in a general heralded-copy sampling framework (reused in Section~\ref{sec:samp-exact}), which consists of a $\nu_{\mathrm{b}}$-bit local query pattern on $n = mN$ blocks ($\nu = \nu_{\mathrm{b}} n$, $z(M) = (z_1, \dots, z_N)$) with single-copy allowed set $R_{\mathrm{copy}} \subseteq \bits^{\nu_{\mathrm{b}} m}$ (projector $\Pi$), maps $\operatorname{herald} \colon R_{\mathrm{copy}} \to \bits$ and $\operatorname{out} \colon R_{\mathrm{copy}} \to \bits^{n_{\mathrm{out}}}$, and list size $L_{\mathrm{out}} \ge 1$. The predicate $A_{\mathrm{samp}}$ (projector $Q_{\mathrm{samp}}$) accepts only strings in $R_{\mathrm{copy}}^N$ with at least $L_{\mathrm{out}}$ heralded copies, and the verifier outputs $y_{j_*}$ for uniform $j_* \in [L_{\mathrm{out}}]$.

Fix a unit vector $\ket{\phi_C} \in \im(\Pi)$, set $\Pi_{\mathrm{hist}} = \proj{\phi_C}$ and $\Pi_\perp = \Pi - \Pi_{\mathrm{hist}}$, and for each $S \subseteq [N]$ let $P_S$ act as $\Pi_\perp$ on copies $i \in S$ (\emph{corrupted} copies) and as $\Pi_{\mathrm{hist}}$ on copies $i \notin S$, with $P_{\le r} = \sum_{|S| \le r} P_S$. Let $F$, $F_N$, $\Pi_{\le w_0}$, and $\Pi_{\mathrm{cut}} = \Pi_{\le K + 2\rho n}$ be as before.

\needspace{6\baselineskip}
\begin{lemma}[Low-Weight Bound for Corrupted Copies]\label{lem:samp-tensor}
Let $Q$ be a projector on one copy satisfying $\Pi_{\mathrm{hist}} \preceq Q \preceq \Pi$, let $\widehat{H}$ be a Hermitian operator on one copy with $\widehat{H}_N = \sum_{i=1}^N \widehat{H}^{(i)}$, and suppose that $t > 0$, $\kappa, a \in \R$, and $0 \le \zeta \le 1$ satisfy
\begin{equation}\label{eq:samp-hyp}
  Q\, e^{-t\widehat{H}} e^{-2t(F - \kappa I)} e^{-t\widehat{H}}\, Q \preceq e^{a} \bigl( \Pi_{\mathrm{hist}} + \zeta\, (Q - \Pi_{\mathrm{hist}}) \bigr).
\end{equation}
For any integer $r \ge 0$ and $w_0, \theta \in \R$, every projector $B$ on the $\nu$ oracle qubits and $\cR$ satisfying $B \preceq Q^{\otimes N}$, $B \preceq \Pi_{\le \theta}(\widehat{H}_N)$, and $[B, \widehat{H}_N] = 0$ obeys
\[
  \|\Pi_{\le w_0} B\|^2 \le e^{2t(w_0 - N\kappa + \theta) + Na} \Bigl( \|P_{\le r} B\|^2 + \zeta^{r+1} \Bigr).
\]
\end{lemma}

\begin{proof}
Set $\Sigma = Q e^{-t\widehat{H}} e^{-2t(F - \kappa I)} e^{-t\widehat{H}} Q$. Tensoring~\eqref{eq:samp-hyp} across $N$ copies (using orthogonality of $\Pi_{\mathrm{hist}}$ and $Q - \Pi_{\mathrm{hist}} = \Pi_\perp Q = Q\Pi_\perp$) gives
\[
  \Sigma^{\otimes N} \preceq e^{Na} Q^{\otimes N}\Bigl(\sum_S \zeta^{|S|} P_S\Bigr)Q^{\otimes N} \preceq e^{Na} Q^{\otimes N}(P_{\le r} + \zeta^{r+1} I)Q^{\otimes N}.
\]
Writing
\[
  \Pi_{\le w_0} B = \bigl(\Pi_{\le w_0} e^{t(F_N - N\kappa I)}\bigr)\bigl(e^{-t(F_N - N\kappa I)} e^{-t\widehat{H}_N} Q^{\otimes N} B\bigr)\bigl(e^{t\widehat{H}_N} B\bigr)
\]
as in Lemma~\ref{lem:factor}, we see that the outer factors have norms at most $e^{t(w_0 - N\kappa)}$ and $e^{t\theta}$, while the middle factor has squared norm $\|B \Sigma^{\otimes N} B\| \le e^{Na}(\|P_{\le r} B\|^2 + \zeta^{r+1})$.
\end{proof}

We instantiate Lemma~\ref{lem:samp-tensor} with $(Q, \widehat{H}) = (\Pi, \eta\widetilde{H})$ for the trine encoding below, and with $(Q, \widehat{H}) = (Q_{\mathrm{pass}}, 0)$ in Section~\ref{sec:samp-exact}.

\paragraph{Centered readout and deviation projectors.}
Suppose measuring $\ket{\phi_C}$ in the computational basis produces $z \in R_{\mathrm{copy}}$ satisfying
\begin{equation}\label{eq:samp-readhyp}
  \Pr\bigl[ \operatorname{herald}(z) = 1,\, \operatorname{out}(z) = y \bigr] = p_{\mathrm{herald}}\, \cD'(y) \qquad \bigl(y \in \bits^{n_{\mathrm{out}}}\bigr)
\end{equation}
for some distribution $\cD'$ and $p_{\mathrm{herald}} \ge 0$. To bound the trace distance in~\eqref{eq:samp-goal} by Lemma~\ref{lem:block-td}, we fix oracle-independent measurement operators (effects) $0 \preceq \Gamma_y \preceq I$ on $\cR$ ($y \in \bits^{n_{\mathrm{out}}}$, forming a binary POVM element $\Gamma = \sum_y \proj{y} \otimes \Gamma_y$), and for $i, j \in [N]$ define
\[
  \bar\Gamma = \sum_y \cD'(y)\, \Gamma_y, \qquad
  \Delta_i = \sum_{z \in R_{\mathrm{copy}}} \proj{z}_i \otimes \operatorname{herald}(z) \bigl( \Gamma_{\operatorname{out}(z)} - \bar\Gamma \bigr), \qquad
  \Delta_{\le j} = \frac{1}{N} \sum_{i=1}^j \Delta_i .
\]
Each $\Delta_i$ is Hermitian, block-diagonal in the computational basis of the $\nu$ oracle qubits, commutes with $\Pi^{(i)}$, and satisfies $\|\Delta_i\| \le 1$. Soundness rests on the single-copy cancellation $\Pi_{\mathrm{hist}}^{(i)} \Delta_i \Pi_{\mathrm{hist}}^{(i)} = 0$, which holds since~\eqref{eq:samp-readhyp} gives
\[
  (\bra{\phi_C}_i \otimes I_{\cR}) \Delta_i (\ket{\phi_C}_i \otimes I_{\cR}) = p_{\mathrm{herald}} \sum_y \cD'(y)(\Gamma_y - \bar\Gamma) = 0.
\]

Let $Q_{\mathrm{samp},j}$ project onto accepted strings $z$ whose $L_{\mathrm{out}}$-th heralded copy is $j$ (so $i_{L_{\mathrm{out}}} = j$), set $P_{\delta, j} = \Pi_{\ge \delta}(\Delta_{\le j})$ for $\delta > 0$, and define the \emph{deviation projectors} $B_j = Q_{\mathrm{samp},j}\, P_{\delta, j}$ ($j \in [N]$). Each $B_j \preceq Q_{\mathrm{samp}, j} \preceq Q_{\mathrm{samp}}$ is a product of commuting block-diagonal projectors. On any $z$ with $Q_{\mathrm{samp}, j} \ket{z} = \ket{z}$, the heralded copies in $\{1, \dots, j\}$ are the output-list positions $i_1, \dots, i_{L_{\mathrm{out}}}$; writing $y_k = \operatorname{out}(z_{i_k})$ gives
\begin{equation}\label{eq:samp-list-avg}
  \frac{1}{L_{\mathrm{out}}} \sum_{k=1}^{L_{\mathrm{out}}} \bigl( \Gamma_{y_k} - \bar\Gamma \bigr) = \frac{1}{L_{\mathrm{out}}} \sum_{i=1}^{j} \operatorname{herald}(z_i) \bigl( \Gamma_{\operatorname{out}(z_i)} - \bar\Gamma \bigr) = (\bra{z} \otimes I_{\cR})\,\frac{N}{L_{\mathrm{out}}}\, \Delta_{\le j}\,(\ket{z} \otimes I_{\cR}) .
\end{equation}

Standard concentration bounds such as Hoeffding's inequality fail here: the operators $\Delta_i$ need not commute on $\cR$, and our bound cannot depend on $\dim(\cR)$. Instead, we apply the single-copy cancellation $\Pi_{\mathrm{hist}}^{(i)} \Delta_i \Pi_{\mathrm{hist}}^{(i)} = 0$ to high powers of $\Delta_{\le j}$.

\begin{lemma}[Prefix-Sum Deviation on Few Corrupted Copies]\label{lem:samp-moment}
Let $\delta > 0$, $\alpha = \delta^2/128$, and let $r$ be an integer with $0 \le r \le \alpha N$. For every $j \in [N]$, the deviation projector satisfies $\|P_{\le r}\, B_j\| \le 4^{-r}$.
\end{lemma}

\begin{proof}
Fix $j \in [N]$ and restrict to $\im(\Pi^{\otimes N}) \otimes \cR$, writing $\Pi_i = \Pi_{\mathrm{hist}}^{(i)}$, $\Pi_i^{\perp} = \Pi_\perp^{(i)}$, and $\cV_k = \im(P_{\le k} \otimes I_{\cR})$.

\proofstep{Step 1: one application of $\Delta_{\le j}$.}
We show that every $\ket{v} \in \cV_k$ satisfies $\Delta_{\le j}\ket{v} \in \cV_{k+1}$ and $\|\Delta_{\le j}\ket{v}\| \le 2\sqrt{(k+1)/N}\,\|\ket{v}\|$. Inserting $\Pi_i + \Pi_i^{\perp} = I$ on both sides of $\Delta_i$ cancels $\Pi_i \Delta_i \Pi_i = 0$ and leaves
\[
  \Delta_i \ket{v} = \Delta_i \Pi_i^{\perp}\ket{v} + \Pi_i^{\perp} \Delta_i \Pi_i\ket{v} .
\]
Since $\Delta_i$ acts only on copy $i$ and $\cR$ while preserving $\im(\Pi)$ on copy $i$, it maps $\im(P_S \otimes I_{\cR})$ into $\im(P_{S \setminus \{i\}} \otimes I_{\cR}) + \im(P_{S \cup \{i\}} \otimes I_{\cR})$. For $\ket{v} \in \cV_k$, $\Pi_i^{\perp}\ket{v}$ is supported on $S \ni i$ with $|S| \le k$, so $\Delta_i \Pi_i^{\perp}\ket{v} \in \cV_k$. Likewise, $\Pi_i\ket{v}$ is supported on $S \not\ni i$ with $|S| \le k$, so $\Pi_i^{\perp} \Delta_i \Pi_i\ket{v} \in \cV_{k+1}$.

Since $\sum_{i=1}^N \Pi_i^{\perp} = \sum_S |S|\, P_S$ counts corrupted copies, every $\ket{v} \in \cV_k$ satisfies $\sum_{i=1}^N \|\Pi_i^{\perp}\ket{v}\|^2 \le k \|\ket{v}\|^2$. With $\|\Delta_i\| \le 1$, Cauchy--Schwarz bounds the first sum by
\[
  \biggl\| \sum_{i=1}^j \Delta_i \Pi_i^{\perp}\ket{v} \biggr\| \le \sum_{i=1}^j \|\Pi_i^{\perp}\ket{v}\| \le \sqrt{N k}\,\|\ket{v}\| .
\]
Testing the second sum (in $\cV_{k+1}$) against any unit vector $\ket{u} \in \cV_{k+1}$ (so $\sum_{i=1}^N \|\Pi_i^{\perp}\ket{u}\|^2 \le k + 1$) gives
\[
  \biggl| \sum_{i=1}^j \bra{u} \Pi_i^{\perp} \Delta_i \Pi_i \ket{v} \biggr| \le \biggl( \sum_{i=1}^N \|\Pi_i^{\perp}\ket{u}\|^2 \biggr)^{1/2} \biggl( \sum_{i=1}^N \|\Pi_i\ket{v}\|^2 \biggr)^{1/2} \le \sqrt{(k+1) N}\,\|\ket{v}\| .
\]
Summing both bounds and dividing by $N$ gives the one-step bound.

\proofstep{Step 2: the $r$-th power and spectral projector.}
Iterating Step~1 from $\ket{v} \in \cV_r$ keeps $\Delta_{\le j}^{k-1}\ket{v} \in \cV_{r+k-1}$, so each $k$-th step multiplies the norm by at most $2\sqrt{(r+k)/N} \le 2\sqrt{2\alpha}$ ($1 \le k \le r \le \alpha N$); hence $\|\Delta_{\le j}^r (P_{\le r} \otimes I_{\cR})\| \le (2\sqrt{2\alpha})^r$.

By spectral calculus, $P_{\delta, j} \preceq \Delta_{\le j}^{2r} / \delta^{2r}$. Since $2\sqrt{2\alpha} = \delta/4$,
\[
  \bigl\| P_{\delta, j}\, (P_{\le r} \otimes I_{\cR}) \bigr\|
  \le \delta^{-r}\, \bigl\| \Delta_{\le j}^r\, (P_{\le r} \otimes I_{\cR}) \bigr\|
  \le \Bigl( \frac{2\sqrt{2\alpha}}{\delta} \Bigr)^r = 4^{-r}.
\]
Since $B_j = Q_{\mathrm{samp}, j} P_{\delta, j}$ and $\|Q_{\mathrm{samp}, j}\| \le 1$, taking adjoints gives $\|P_{\le r} B_j\| = \|B_j P_{\le r}\| \le \|P_{\delta, j} P_{\le r}\| \le 4^{-r}$.
\end{proof}

We now combine Lemmas~\ref{lem:samp-tensor} and~\ref{lem:samp-moment} with Lemma~\ref{lem:raw} and $\epsilon_{\mathrm{code}}$ from Lemma~\ref{lem:lists}. As in Lemma~\ref{lem:raw}, let $\ket{\psi_f}$ denote the full purified final state (here including $\{r_\tau\}$), $\{P_{\mathrm{out}, M}\}_{M \in \cM}$ the prover's pairwise orthogonal output projectors, and $(Q)_M$ the operator $Q$ acting on $\cR$ and the $\nu$ oracle qubits queried by $M$.

\begin{lemma}[Sampling Soundness from Deviation-Projector Bounds]\label{lem:samp-prefix}
Consider a protocol in the heralded-copy sampling framework of this subsection on $n = mN$ blocks with code parameters $(K, \rho)$ satisfying $\rho > 0$ and $\rho n \ge 2\ell_{\max}$. Let $\delta > 0$, $\alpha = \delta^2/128$, and $r = \lfloor \alpha N \rfloor$. Suppose that:
\begin{enumerate}
  \item the readout satisfies~\eqref{eq:samp-readhyp} for a distribution $\cD'$;
  \item $(Q, \widehat{H}, t, \kappa, a, \zeta)$ satisfy the hypotheses of Lemma~\ref{lem:samp-tensor}, with $\widehat{H}$ diagonal in the computational basis, $Q_{\mathrm{samp}} \preceq Q^{\otimes N}$, and $Q_{\mathrm{samp}} \preceq \Pi_{\le \theta}(\widehat{H}_N)$ for some $\theta \in \R$;
  \item the protocol's query pattern and parameters $(n, K, \rho)$ satisfy the hypotheses of Theorem~\ref{thm:code-sampler} (so Lemmas~\ref{lem:lists} and~\ref{lem:raw} apply).
\end{enumerate}
Set
\[
  \epsilon_{\mathrm{dev}} = \epsilon_{\mathrm{code}} + N \bigl( 1 + J\sqrt{L_J} \bigr)^2 e^{2t(K + 2\rho n - N\kappa + \theta) + Na} \bigl( 16^{-r} + \zeta^{r+1} \bigr).
\]
Then every $J$-query prover ($1 \le J \le 2^\lambda$) as in Definition~\ref{def:sampling} satisfies
\begin{equation}\label{eq:samp-prefix}
  \frac{1}{2} \bigl\| \omega_{Y\cR} - \cD' \otimes \omega_{\cR} \bigr\|_1 \le \frac{N\delta}{L_{\mathrm{out}}}\, p + \epsilon_{\mathrm{dev}},
\end{equation}
where $p = \Tr(\omega_{Y\cR})$. Moreover, for every oracle-independent family of measurement operators (effects) $0 \preceq \Gamma_y \preceq I$,
\[
  \sum_{j=1}^N \sum_{M \in \cM} \bigl\| (B_j)_M\, P_{\mathrm{out}, M} \ket{\psi_f} \bigr\|^2 \le \epsilon_{\mathrm{dev}} .
\]
\end{lemma}

\begin{proof}
\proofstep{Step 1: the deviation projectors.}
Since $[B_j, \widehat{H}_N] = 0$, $B_j \preceq Q^{\otimes N}$, and $B_j \preceq \Pi_{\le \theta}(\widehat{H}_N)$, Lemmas~\ref{lem:samp-tensor} and~\ref{lem:samp-moment} give $\|\Pi_{\mathrm{cut}} B_j\|^2 \le \epsilon_Q^2$, where $\epsilon_Q^2 = e^{2t(K + 2\rho n - N\kappa + \theta) + Na}(16^{-r} + \zeta^{r+1})$, for each $j \in [N]$. Conditioned on $\{r_\tau\}$ satisfying Lemma~\ref{lem:lists}, Lemma~\ref{lem:raw} summed over $j \in [N]$ gives
\[
  \sum_{j, M} \|(B_j)_M P_{\mathrm{out}, M}\ket{\psi_f}\|^2 \le N(1 + J\sqrt{L_J})^2 \epsilon_Q^2 = \epsilon_{\mathrm{dev}} - \epsilon_{\mathrm{code}}.
\]
Averaging over $\{r_\tau\}$ (the sum is at most~$1$ by orthogonality of the $B_j$) adds $\epsilon_{\mathrm{code}}$ and proves the second inequality.

\proofstep{Step 2: the trace distance.}
Fix any oracle-independent family $\{\Gamma_y\}$, and define the list-averaged operator
\[
  \Delta_{\mathrm{list}} = \sum_{j=1}^N \frac{N}{L_{\mathrm{out}}}\, Q_{\mathrm{samp},j}\, \Delta_{\le j}\, Q_{\mathrm{samp},j}.
\]
Since the verifier selects uniformly among the $L_{\mathrm{out}}$ output-list positions using fresh public coins,~\eqref{eq:samp-list-avg} and $\sum_j Q_{\mathrm{samp}, j} = Q_{\mathrm{samp}}$ give
\[
  \sum_y \Tr\bigl( (\proj{y} \otimes \Gamma_y)\, \omega_{Y\cR} \bigr) - \sum_y \cD'(y)\, \Tr(\Gamma_y\, \omega_{\cR})
  = \sum_{M \in \cM} \bra{\psi_f} P_{\mathrm{out}, M} (\Delta_{\mathrm{list}})_M P_{\mathrm{out}, M} \ket{\psi_f} .
\]
On $\im(Q_{\mathrm{samp},j})$, $(N/L_{\mathrm{out}})\Delta_{\le j}$ commutes with $P_{\delta, j}$, is at most $I$ (by~\eqref{eq:samp-list-avg}), and is at most $(N\delta/L_{\mathrm{out}})I$ on $\im(I - P_{\delta, j})$. Summing over $j$ gives $\Delta_{\mathrm{list}} \preceq (N\delta/L_{\mathrm{out}}) Q_{\mathrm{samp}} + \sum_{j=1}^N B_j$. Substituting $p = \sum_M \|(Q_{\mathrm{samp}})_M P_{\mathrm{out}, M}\ket{\psi_f}\|^2$ and Step~1 bounds the left-hand side above by $(N\delta/L_{\mathrm{out}}) p + \epsilon_{\mathrm{dev}}$; maximizing over $\{\Gamma_y\}$ (Lemma~\ref{lem:block-td}) gives~\eqref{eq:samp-prefix}.
\end{proof}

\begin{proof}[Proof of soundness in Theorem~\ref{thm:sampling}]
Pad a zero-query prover with one unused query so $1 \le J \le 2^\lambda$, set $t = \rho/8 \in (0, 1]$, and choose sufficiently small universal constants $c_\eta, c_\rho > 0$. By Lemmas~\ref{lem:samp-ham} and~\ref{lem:single-gap}(ii) (at $c = \gamma_T$, $G = \proj{\Psi_C}$, $\gamma_C = \eta\gamma_T$), $\Delta_{\mathrm{enc}} + \widehat{H} \succeq \gamma_C \Pi_\perp - 2c_\eta \gamma_C\alpha \Pi$. Conjugating~\eqref{sec4:copy-moment} by $\Pi e^{-t\widehat{H}}$ and applying Claim~\ref{cl:exp-taylor} with $(A, B) = (\widehat{H}, \Delta_{\mathrm{enc}})$ exactly as in Theorem~\ref{thm:energy-test}(3) (using $1 + z \le e^z$ separately on $\im(\Pi_{\mathrm{hist}})$ and $\im(\Pi_\perp)$) gives~\eqref{eq:samp-hyp} for $Q = \Pi$:
\[
  \Pi\, e^{-t\widehat{H}} e^{-2t(F - \kappa I)} e^{-t\widehat{H}}\, \Pi
  \preceq e^{4mt^2 + 4c_\eta t \gamma_C \alpha}\bigl( \Pi_{\mathrm{hist}} + e^{-2t \gamma_C}\, \Pi_\perp \bigr).
\]
We instantiate Lemma~\ref{lem:samp-prefix} with $\delta = \varepsilon/8$, $\alpha = \delta^2/128$, $r = \lfloor \alpha N \rfloor$, $\cD' = \cD_C$ (Lemma~\ref{lem:samp-read}), $Q = \Pi$, $\theta = N(\kappa + 8\rho m) - K$, $a = 4mt^2 + 4c_\eta t \gamma_C \alpha$, and $\zeta = e^{-2t \gamma_C}$. The weight threshold $K$ cancels, so $2t(K + 2\rho n - N\kappa + \theta) + Na = (\frac{41}{16} + \frac{c_\eta}{2c_\rho}) n\rho^2$, while both $16^{-r}$ and $\zeta^{r+1}$ are at most $e^{-\frac{1}{4c_\rho} n\rho^2}$ (since $r \ge \alpha N/2$, $2t\gamma_C \le 1$, and $2t \gamma_C \alpha N = \frac{1}{4c_\rho} n\rho^2$). Taking $c_\eta, c_\rho$ small enough that $\frac{1}{4c_\rho} > \frac{41}{16} + \frac{c_\eta}{2c_\rho}$ (for example, $c_\rho = 1/32$, $c_\eta = 1/8$) gives $\epsilon_{\mathrm{dev}} = 2^{-\Omega(\lambda^2)}$ for all $J \le 2^\lambda$, and since $N\delta/L_{\mathrm{out}} = 8\delta = \varepsilon$,~\eqref{eq:samp-prefix} completes the proof.
\end{proof}

\par

\subsection{Verification of \texorpdfstring{$\SampBQP$}{SampBQP} with the 12-Qubit Encoding}\label{sec:samp-exact}

We remove both causes of the eighth-power overhead in Theorem~\ref{thm:sampling} (the small energy-scaling factor $\eta$ and the trine encoding's sum-rank weight variance) by replacing the trine encoding with the $12$-qubit encoding of Section~\ref{sec:exact}. Local-term checks replace the scaled energy estimator, and exact sum-rank weight~$11$ lets us work in the regime $\rho n = \Omega(\lambda^2)$ instead of $\rho^2 n = \Omega(\lambda^2)$. This reduces the number of copies from $O(\lambda^2 (T+1)^8 m^5 \varepsilon^{-8})$ to $O(\lambda^2 (T+1)^2 \varepsilon^{-2})$ (Theorem~\ref{thm:samp-exact}).

Given a sampling circuit $C$, we first make it real-valued (Section~\ref{sec:real-circuits}), initializing the conjugation qubit to $\ket{0}$ so that the output distribution remains $\cD_C$. We then compile it to real $\{X, Z\}$-diagonal gates using Lemma~\ref{lem:compile} with odd $L_{\mathrm{maj}} = O(\log(1/\varepsilon))$ so that $2^{-L_{\mathrm{maj}}/2} \le \varepsilon/2$. By Lemma~\ref{lem:compile}(3), the compiled circuit's reduced final state on the original qubits agrees with that of the real-valued circuit up to trace distance $\delta_{\mathrm{maj}} \le 2^{-L_{\mathrm{maj}}/2} \le \varepsilon/2$, so its $n_{\mathrm{out}}$-qubit output distribution $\cD'$ satisfies $d_{\mathrm{TV}}(\cD', \cD_C) \le \varepsilon/2$.

Next, we copy each output qubit using $\mathsf{CNOT}$ gates into a \emph{replica group} of $r_{\mathrm{out}} = \lceil \log_2(4 n_{\mathrm{out}}) \rceil$ ancillas initialized to $\ket{0}$. One replica group suffices since each $12$-qubit block performs a projective $Z$-basis measurement with probability $1/2$ and reveals both $0$ and $1$ outcomes. After the final replication step $t_{\mathrm{out}}$, we pad with trailing identity gates so that $T + 1$ is the least power of two with $T \ge 2 t_{\mathrm{out}}$. Steps $s \ge t_{\mathrm{out}}$ then account for at least half the probability weight of the uniform-clock history state, which removes the need for the weighted clock of Section~\ref{sec:samp-history}. In this subsection we write $\ket{\Psi_C}$ for this uniform-clock history state and $\ket{\phi_C} = U_m\ket{\Psi_C}$ for its $12$-qubit encoding.

We call a copy $z_i \in R^m$ \emph{heralded} if clock block $t_{\mathrm{out}}$ decodes to $(Z, -1)$ (bit~$1$ in $Z$) and each replica group contains at least one $Z$-measured block; its readout $\operatorname{out}(z_i)$ is the decoded bit of the first $Z$-measured block in each replica group. In this subsection, $Q_{\mathrm{pass}}$ denotes the projector onto strings in $R^m$ passing local checks~(a)--(c) of Definition~\ref{def:violation} (output check~(d) of that definition is omitted). By Lemma~\ref{ex6:readout} (Appendix~\ref{ex6:visible-sec}), an honest copy passes with certainty and is heralded with constant probability with conditional readout distribution $\cD'$, while any unit vector in $\im(Q_{\mathrm{pass}})$ orthogonal to $\ket{\phi_C}$ has squared norm $\Omega((T+1)^{-2})$ outside $\im(U_m)$. Instantiating Lemma~\ref{lem:samp-prefix} with $Q = Q_{\mathrm{pass}}$ and $\widehat{H} = 0$ and splitting the accuracy budget $\varepsilon$ evenly between compilation error and output-list deviation gives $N = O(\lambda^2(T+1)^2\varepsilon^{-2})$.

\begin{protocol}{One-Message Classical Verification of $\SampBQP$ with the $12$-Qubit Encoding}{ex6:proto}
\protoinput{Common input and oracle}{As in Protocol~\ref{proto:sampling}, instantiated with the $12$-qubit query pattern (Appendix~\ref{ex6:code}) and the parameters $(n, \rho, K)$ of Appendix~\ref{ex6:samp}.}
\protoparty{Prover $P^{\cO}(1^\lambda, C, \varepsilon)$ and verifier $V^{\cO}(1^\lambda, C, \varepsilon, M)$}
Identical to Protocol~\ref{proto:sampling}, except that:
\begin{enumerate}
  \item The prover encodes $N$ copies of the uniform-clock history state $\ket{\Psi_C}$ of the compiled circuit using $U_m = U^{\otimes m}$ and runs Algorithm~\ref{alg:coherent} with the phase-state preparation circuit $C_{\mathrm{prep}}$ of Lemma~\ref{code:prepare} and mask $0^{12n}$.
  \item The verifier queries the coordinate oracles at all $\nu = 12n$ oracle inputs, requires every copy $z_i \in R^m$ to pass local checks~(a)--(c) of Definition~\ref{def:violation} and at least $L_{\mathrm{out}} = N/8$ copies to be heralded (clock block $t_{\mathrm{out}}$ decoding to $(Z, -1)$ and each replica group containing a $Z$-basis outcome), and reads $\operatorname{out}(z_i)$ from the decoded bit of the first $Z$-measured block in each replica group.
\end{enumerate}
\end{protocol}

\begin{theorem}[Classical Verification of $\SampBQP$ with the $12$-Qubit Encoding]\label{thm:samp-exact}
The conclusions of Theorem~\ref{thm:sampling} hold for Protocol~\ref{ex6:proto}, whose deterministic public check consists of local-term checks and a count of heralded copies, with
\[
  N = O\bigl( \lambda^2 (T + 1)^2 \varepsilon^{-2} \bigr)
\]
copies of the encoded history state of a compiled circuit with $T = O(|C| + \log(1/\varepsilon) + n_{\mathrm{out}} \log(2 n_{\mathrm{out}}))$ gates.
\end{theorem}

We specify the parameters of Protocol~\ref{ex6:proto} and prove Theorem~\ref{thm:samp-exact} in Appendix~\ref{ex6:samp}.
\par

\subsection{Simultaneous Estimates from One Proof}\label{sec:samp-cons}

Lemma~\ref{lem:samp-prefix} bounds by $2^{-\Omega(\lambda^2)}$ the probability that the sample average of any fixed bounded function $h \colon \bits^{n_{\mathrm{out}}} \to [0, 1]$ on an accepted output list deviates from its expectation by more than $\varepsilon$. By a union bound, a single proof simultaneously certifies the expectations of up to $2^\lambda$ such functions.

\begin{corollary}[Simultaneous Expectation Estimates]\label{cor:samp-many}
Fix, independently of $\cO$, a family of at most $2^\lambda$ functions $h \colon \bits^{n_{\mathrm{out}}} \to [0, 1]$. Write $(y_1, \dots, y_{L_{\mathrm{out}}})$ for the output list of an accepted proof $M$ in Protocol~\ref{proto:sampling}. For every prover making at most $2^\lambda$ queries, the probability that the proof is accepted and that some $h$ in the family satisfies
\[
  \biggl| \frac{1}{L_{\mathrm{out}}} \sum_{k=1}^{L_{\mathrm{out}}} h(y_k) - \E_{y \sim \cD_C}[h(y)] \biggr| \;>\; \varepsilon
\]
is at most $2^{-\Omega(\lambda^2)}$.
\end{corollary}

\begin{proof}
For each $h$ in the family, we apply the second inequality of Lemma~\ref{lem:samp-prefix} with a trivial reference $\cR$, $\Gamma_y = h(y)$, and $\delta = \varepsilon/8$, and apply the same bound to $1 - h$. By~\eqref{eq:samp-list-avg}, a positive deviation exceeding $\varepsilon = 8\delta$ implies $B_j\ket{z} = \ket{z}$ for some $j \in [N]$, so each function in the doubled family (each $h$ and $1 - h$) has a positive deviation exceeding $\varepsilon$ with probability at most $\epsilon_{\mathrm{dev}}$. Taking a union bound over the at most $2^{\lambda + 1}$ functions bounds the total failure probability by $2^{\lambda + 1}\epsilon_{\mathrm{dev}} = 2^{-\Omega(\lambda^2)}$, since $\epsilon_{\mathrm{dev}} = 2^{-\Omega(\lambda^2)}$ in the proof of Theorem~\ref{thm:sampling}.
\end{proof}

Since Corollary~\ref{cor:samp-many} holds simultaneously across the entire family, the verifier can choose adaptively after seeing the proof which functions $h$ to evaluate. Protocol~\ref{ex6:proto} satisfies the same bound at accuracy $\varepsilon$ by splitting $\varepsilon$ evenly between output-list deviation and gate compilation.

\begin{remark}[Certifying Local Pauli Expectations]\label{rem:samp-pauli}
We can augment a $b$-qubit state-preparation circuit $C$ to choose a Pauli measurement basis $X, Y, Z$ on each qubit with probabilities $1/4, 1/4, 1/2$, measure in that basis, and output all bases and outcomes. For any Pauli $P$ of weight at most $k$, the locally biased classical-shadow estimator~\cite{HKP20,HBRM22} is unbiased and takes values in $[-4^k, 4^k]$. We rescale this estimator to $[0, 1]$ and apply Corollary~\ref{cor:samp-many} at $\varepsilon = \xi/(2 \cdot 4^k)$ for rational $\xi \in (0, 1]$. Whenever $\sum_{j \le k} \binom{b}{j} 3^j \le 2^\lambda$, a single proof certifies all Pauli expectations of weight at most $k$ to additive accuracy $\xi$, except with probability $2^{-\Omega(\lambda^2)}$. For $k = O(\log b)$ and $\xi \ge 1/\poly(b)$, the prover and verifier (as well as the evaluation of any single Pauli estimate) run in time $\poly(\lambda, |C|, b)$. At $k = \Theta(\log b)$, the number of simultaneously certified Pauli expectations reaches $b^{\Theta(\log b)}$.
\end{remark}

\paragraph{Multiple independent samples.}
To certify $k_{\mathrm{samp}} = \poly(\lambda)$ independent samples from the product distribution $\cD_C^{\otimes k_{\mathrm{samp}}}$, we run the protocol on $k_{\mathrm{samp}}$ parallel copies of the circuit. Drawing multiple entries from one output list is not covered by Theorem~\ref{thm:sampling}, which only constrains the marginal distribution of a single uniformly chosen entry.
\par

\subsection{Tight Bounds on Fresh Public Coins}\label{sec:samp-coins}

We call a protocol a \emph{publicly verifiable one-message sampling protocol} if: (i) acceptance is decided by a deterministic public check on the prover's message with access to $\cO$ (and the prover can always force rejection, for example, by outputting $\bot$); and (ii) given an accepted message, access to $\cO$, and $r_0$ fresh public coins, a deterministic public algorithm computes the output. Both Protocols~\ref{proto:sampling} and~\ref{ex6:proto} have this form with $r_0 = \log_2 L_{\mathrm{out}} = O(\log(\lambda |C|/\varepsilon))$. We show next that the optimal number of fresh public coins needed is independent of $|C|$ up to an additive constant.

\begin{theorem}[Tight Bounds on Fresh Public Coins for $\SampBQP$]\label{thm:coins}
Let $\varepsilon \in (0, 1/2]$ be a rational accuracy parameter with $1/\varepsilon$ and its bit length polynomial in $\lambda$, and let $C$ range over sampling circuits of size $|C| = \poly(\lambda)$. Consider publicly verifiable one-message sampling protocols that use $r_0$ fresh public coins, have polynomial-time honest prover, verifier, and output-selection algorithms with honest acceptance probability $p_0 \ge 1/\poly(\lambda)$, and achieve soundness with accuracy $\varepsilon$ and error $\epsilon_{\mathrm{snd}} = 2^{-\Omega(\lambda^2)}$ against $2^\lambda$ queries (Definition~\ref{def:sampling}). The least $r_0$ for which every sampling circuit $C$ has such a protocol is
\[
  r_0 = 2 \log_2(\lambda/\varepsilon) \pm O(1).
\]
The lower bound already holds for the uniform distribution on $d \ge 4K_0$ outcomes, where $K_0 = 2^{r_0}$.
\end{theorem}

We prove Theorem~\ref{thm:coins} in Appendix~\ref{app:coins}. For the lower bound (Proposition~\ref{rc:abort}), any accepted message induces at most $K_0 = 2^{r_0}$ reachable outputs. A selective-abort prover~\cite{Cle86} shares with the external reference $\cR$ a random $(K_0 + 1)$-wise independent subset of the output domain of density~$1/4$. It generates an honest proof, evaluates the public output-selection algorithm on all $K_0$ coin strings, and aborts unless the subset's fraction among those outputs exceeds $1/4$ by enough to bias the output distribution by more than $\varepsilon$. This forces $\epsilon_{\mathrm{snd}} \ge p_0\, e^{-O(K_0\varepsilon^2)}/\poly(K_0)$. For the upper bound (Proposition~\ref{rc:upper}), an independent domain-separated sub-oracle of $\cO$ maps each proof to a tuple of $K_0 = \Theta(\lambda^2/\varepsilon^2)$ indices into the output list of Protocol~\ref{proto:sampling} (run at accuracy $\varepsilon/2$), and $r_0 = \log_2 K_0$ fresh public coins select uniformly among them. A dimension-free moment bound (Lemma~\ref{rc:moment}) bounds the error of any fixed proof, and the measure-and-reprogram theorem~\cite{DFM20} extends this to adaptive $J$-query provers.

By averaging over the random subset, the same lower bound holds with a fixed $(K_0 + 1)$-wise independent hash seed (even with a trivial reference $\cR$); this prover stores that seed and its abort threshold in its initial state (permitted by Definition~\ref{def:sampling}) and evaluates the public output-selection algorithm before sending its proof. Our lower bound therefore does not apply to interactive or designated-verifier protocols with private coins or trapdoors~\cite{CLLW,KKRb,KMSW}. We leave open whether $\QROM$ sampling verification can achieve negligible $\varepsilon$ alongside negligible additive error using interaction or private coins, and whether it can be made zero knowledge.
\par

\section{\texorpdfstring{$\NIZK$}{NIZK} Arguments of Quantum Knowledge for \texorpdfstring{$\QMA$}{QMA}}\label{sec:qma}

Our earlier verification protocols (Protocols~\ref{proto:raw} and~\ref{proto:raw-exact}) are sound, but their public oracle bits $z(M)$ reveal a measurement of the encoded witness and they provide no witness extractor. Here we add zero knowledge and witness extraction to construct publicly verifiable $\NIZK$ arguments of quantum knowledge for $\QMA$ in the $\QROM$ (Protocol~\ref{proto:nizk}, Theorem~\ref{thm:main}). After recalling witness-preserving $\QMA$ amplification~\cite{MW} (Section~\ref{sec:filter}), we hide the measurement outcome under a committed random mask, prove by MPC-in-the-head that the unmasked string passes the verification predicate, and establish zero knowledge (Section~\ref{sec:nizk}). In Section~\ref{sec:extraction}, we dualize our query-by-query soundness argument to prove adaptive soundness and construct an expected polynomial-time witness extractor using a single copy of the prover's initial state. Finally, Section~\ref{sec:strict} adds one full-copy oracle bit for each encoded copy to achieve strict polynomial-time extraction for fixed statements, and Section~\ref{sec:applications} derives simulation extractability, signatures of quantum knowledge, and a witness-copy lower bound.
\par

\subsection{Witness-Preserving \texorpdfstring{$\QMA$}{QMA} Amplification}\label{sec:filter}

Recall that the real-valued verification circuit $V_x$ (Section~\ref{sec:real-circuits}) has ancilla-initialization isometry $J_x$, acceptance projector $P_{\mathrm{acc}} = \proj{1}_{\mathrm{out}} \otimes I$, and acceptance POVM element $E_x = J_x^\dagger V_x^\dagger P_{\mathrm{acc}} V_x J_x$. From $V_x$, Marriott--Watrous witness-preserving amplification~\cite{MW} gives two ingredients needed by our extractor in Section~\ref{sec:extraction}: an amplified verifier $R_x$ and a coherent witness filter $K_{\mathrm{fil}}$. Set $P_0 = J_x J_x^\dagger$ and $Q_0 = V_x^\dagger P_{\mathrm{acc}} V_x$. After applying $J_x$ to initialize the ancillas (placing the state in $\im(P_0)$ with initial outcome~$1$), we perform an even number $r_{\mathrm{fil}} = \Theta(\lambda^2)$ of alternating binary projective measurements for $Q_0$ and $P_0$, and compute the fraction of the $r_{\mathrm{fil}}$ consecutive outcome pairs that agree. The thresholds $1/3 < 25/48 < 13/24 < 9/16 < 7/12 < 2/3$ are separated by gaps of at least $1/48$. The verifier $R_x$ accepts if the agreement fraction is at least $25/48$, while $K_{\mathrm{fil}}$ coherently records all $r_{\mathrm{fil}}$ outcomes in ancillas and projects onto agreement fraction at least $9/16$ and a final $P_0$-outcome of~$1$ (which restores $V_x$'s ancillas to $\ket{0 \cdots 0}$). Set $\Pi_{\le 13/24} = \Pi_{\le 13/24}(E_x)$.

\begin{lemma}[Witness-Preserving Amplification and Filtering~\cite{MW}]\label{lem:filter}
For an appropriate even integer $r_{\mathrm{fil}} = \Theta(\lambda^2)$, there is an error parameter $\zeta = e^{-\Omega(\lambda^2)}$ such that:
\begin{enumerate}
  \item The acceptance POVM element of $R_x$ is a function of $E_x$ that takes values at least $1 - \zeta^2$ on eigenvalues $t > 13/24$ and at most $\zeta^2$ on eigenvalues $t \le 1/3$. On a no-instance ($\|E_x\| \le 1/3$), $R_x$ accepts any state with probability at most $\zeta^2$.
  \item The filter success POVM element $K_{\mathrm{fil}}^\dagger K_{\mathrm{fil}}$ is a function of $E_x$ that takes values at least $1/3$ on eigenvalues $t \ge 7/12$ and at most $\zeta^2$ on eigenvalues $t \le 13/24$. In particular, $K_{\mathrm{fil}}^\dagger K_{\mathrm{fil}} \succeq \tfrac{1}{3}\, \Pi_{\ge 7/12}(E_x)$.
  \item The coherent witness filter satisfies $\|(\Pi_{\le 13/24} \otimes I)\, K_{\mathrm{fil}}\| \le \zeta$.
  \item Every subnormalized state $\sigma$ on the witness register (possibly entangled with an external reference) satisfies
  \[
    \Pr[R_x \text{ accepts } \sigma] \ge \Tr(\sigma) - \Tr(\Pi_{\le 13/24}\,\sigma) - \zeta^2, \qquad
    \Tr(E_x \sigma) \ge \frac{13}{24}\bigl(\Tr(\sigma) - \Tr(\Pi_{\le 13/24}\,\sigma)\bigr).
  \]
  The same bounds hold for any block-diagonal state $\sigma = \sum_u \proj{u} \otimes \sigma_u$, where $R_{x(u)}$, $E_{x(u)}$, and $\Pi_{\le 13/24}(E_{x(u)})$ act on each block $u$ according to its statement $x(u)$.
\end{enumerate}
\end{lemma}

\begin{proof}
Choose an even integer $r_{\mathrm{fil}} = \Theta(\lambda^2)$ so that $\zeta = e^{-r_{\mathrm{fil}}/48^2} = e^{-\Omega(\lambda^2)}$ satisfies $\zeta^2 < 1/6$. By Marriott and Watrous~\cite[Theorem~3.3]{MW}, on each eigenvector $\ket{v}$ of $E_x$ with eigenvalue $t$, the $r_{\mathrm{fil}}$ agreement indicators are independent $\operatorname{Bernoulli}(t)$ variables and a final $P_0$-outcome of~$1$ returns the state to $J_x\ket{v}$, so $K_{\mathrm{fil}}\ket{v} = \ket{v} \otimes \ket{r_v}$ for a subnormalized ancilla state $\ket{r_v}$. Both the acceptance POVM element of $R_x$ and $K_{\mathrm{fil}}^\dagger K_{\mathrm{fil}}$ are thus functions of $E_x$, and $(\Pi_{\le 13/24} \otimes I) K_{\mathrm{fil}} = K_{\mathrm{fil}} \Pi_{\le 13/24}$. Hoeffding's inequality~\cite{Hoe} on the margins of at least $1/48$ bounds each tail by $\zeta^2$, while for even $r_{\mathrm{fil}}$ and $t \ge 7/12$ the final $P_0$-outcome is~$1$ with probability $(1 + (2t - 1)^{r_{\mathrm{fil}}})/2 \ge 1/2$. By a union bound (since $1/2 - \zeta^2 > 1/3$), this proves items~(1)--(3). Item~(4) follows from item~(1) and $E_x \succeq (13/24)(I - \Pi_{\le 13/24})$. For block-diagonal $\sigma$, summing the blockwise error terms $-\zeta^2\Tr(\sigma_u)$ uses $\sum_u \Tr(\sigma_u) = \Tr(\sigma) \le 1$.
\end{proof}

Recall from Lemma~\ref{lem:ham}(2) that $\Pi_{\ge 1/2} = \Pi_{\ge 1/2}(E_{C_x})$ is the threshold projector of the $\ell_0$-fold parallel verifier $C_x$. Combining~\eqref{eq:slots} with Lemma~\ref{lem:filter}(2) gives the operator inequality
\begin{equation}\label{eq:slots-fil}
  \Pi_{\ge 1/2} \preceq \sum_{b=1}^{\ell_0} \Pi_{\ge 7/12}\bigl(E_x^{(b)}\bigr) \preceq 3 \sum_{b=1}^{\ell_0} \bigl(K_{\mathrm{fil}}^\dagger K_{\mathrm{fil}}\bigr)^{(b)},
\end{equation}
where the superscript $(b)$ indicates that the operator acts on witness register $b \in [\ell_0]$.
\par

\subsection{The \texorpdfstring{$\NIZK$}{NIZK} Protocol and Zero Knowledge}\label{sec:nizk}

\begin{figure}[t]
\centering
\begin{tikzpicture}[
  every node/.style={font=\footnotesize},
  box/.style={draw=black!70, line width=0.6pt, rounded corners=2pt, align=center,
    inner xsep=3pt, inner ysep=2pt, minimum height=1.22cm},
  obox/.style={box, draw=hlink, fill=hlink!10},
  arr/.style={-{Stealth[length=5pt]}, line width=0.6pt, draw=black!70},
  lab/.style={text=black, inner sep=1.5pt},
  part/.style={line width=0.5pt, draw=black!70, densely dotted},
  head/.style={align=left, anchor=south west, inner sep=0pt}]
  \node[head] at (0,5.15)     {\textit{Step 1}\\ Mask \& input commitments};
  \node[head] at (4.4,5.15)   {\textit{Step 2}\\ Masked codeword sampling};
  \node[head] at (9.65,5.15)  {\textit{Steps 3--4}\\ MPC-in-the-head proof of $\cC_z(k_{\mathrm{mask}}) = 1$};
  \node[box, minimum width=3.65cm] (pad) at (1.85,4.05)
    {$\salt$ and mask $k_{\mathrm{mask}}$,\\ three additive shares\\ in each repetition $j \in [r]$};
  \node[obox, minimum width=1.80cm] (cin) at (2.28,1.9) {input\\ commitments};
  \node[box, minimum width=2.15cm] (hist) at (5.65,3.55) {$N$ encoded\\ history states\\ from $\sigma^{\otimes N\ell_0}$};
  \node[obox, text width=3.05cm] (smp) at (5.65,1.9)
    {sampler (mask $k_{\mathrm{mask}}$);\\ $\mathsf{cm}$ in domain prefix\\ of every $H_\alpha$};
  \node[obox, minimum width=1.45cm] (zz) at (8.62,1.9) {$z = z(M)$};
  \node[box, minimum width=3.35cm] (mpc) at (11.38,4.05)
    {three-party evaluation\\ of $\cC_z$ on the shares,\\ $\cC_z(a) = A(z \oplus a)$};
  \node[obox, minimum width=1.80cm] (ch) at (14.55,4.05) {challenge\\ $e_{\FS} = \FS(\theta)$};
  \node[obox, minimum width=1.95cm] (cv) at (10.7,1.9) {view\\ commitments};
  \node[box, minimum width=1.22cm] (o) at (12.56,1.9) {output\\ shares};
  \node[box, minimum width=2.1cm] (op) at (14.62,1.9) {openings of\\ two parties\\ (each $j$)};
  \draw[arr] (pad.south -| cin) -- (cin.north);
  \draw[arr] (cin) -- (smp) node[midway, above=2pt, lab] {$\mathsf{cm}$};
  \draw[arr] (hist) -- (smp);
  \draw[arr] (smp) -- (zz) node[midway, above=2pt, lab] {$M$};
  \draw[arr] (pad.east |- 0,4.45) -- (mpc.west |- 0,4.45)
    node[pos=0.5, above, lab] {shares $a_{j0}, a_{j1}, a_{j2}$};
  \draw[arr] (zz.north) |- (mpc.west |- 0,3.75) node[pos=0.3, left, lab] {$z$};
  \draw[arr] (mpc.south -| cv) -- (cv.north);
  \draw[arr] (mpc.south -| o) -- (o.north);
  \draw[arr] (o.north east) -- (ch.south west) node[midway, above left=0pt, lab] {$\theta$};
  \draw[arr] (ch) -- (op);
  \draw[line width=0.6pt, draw=black!70, rounded corners=2pt] (0,0) rectangle (15.7,0.6);
  \foreach \x in {0.45,1.38,3.32,7.52,9.62,11.72,13.48}
    \draw[line width=0.5pt, draw=black!70] (\x,0) -- (\x,0.6);
  \node[font=\small] at (0.225,0.3) {$\pi$};
  \node[font=\small] at (0.915,0.3) {$\salt$};
  \node[font=\small] at (2.28,0.3) {$\mathsf{cm}$};
  \node[font=\small] at (5.65,0.3) {$M$};
  \node[font=\small] at (8.62,0.3) {$z$};
  \node[font=\small] at (10.7,0.3) {$\mathsf{cm}_{\mathrm{view}}$};
  \node[font=\small] at (12.56,0.3) {$o$};
  \node[font=\small] at (14.62,0.3) {$\mathsf{open}$};
  \draw[part] (0.915,0.6) -- (pad.south -| 0.915,0);
  \foreach \n in {cin,smp,zz,cv,o,op}
    \draw[part] (\n.south) -- (\n.south |- 0,0.6);
  \draw[line width=0.5pt, draw=black!70, decorate, decoration={brace, mirror, amplitude=4pt}]
    (0.48,-0.08) -- (13.45,-0.08) node[midway, below=4pt, lab]
    {transcript prefix $\theta$ (together with $\lambda, x$)};
\end{tikzpicture}
\caption{Honest proof generation in Protocol~\ref{proto:nizk} and the fields of the classical proof $\pi$ (omitting the abort check in Step~2). Shaded boxes query $\cO$, dotted lines link each step to its field in $\pi$, and Steps~3--4 prove the oracle-free predicate $\cC_z(k_{\mathrm{mask}}) = A(z \oplus k_{\mathrm{mask}}) = 1$ using MPC-in-the-head and Fiat--Shamir.}\label{fig:nizk}
\end{figure}
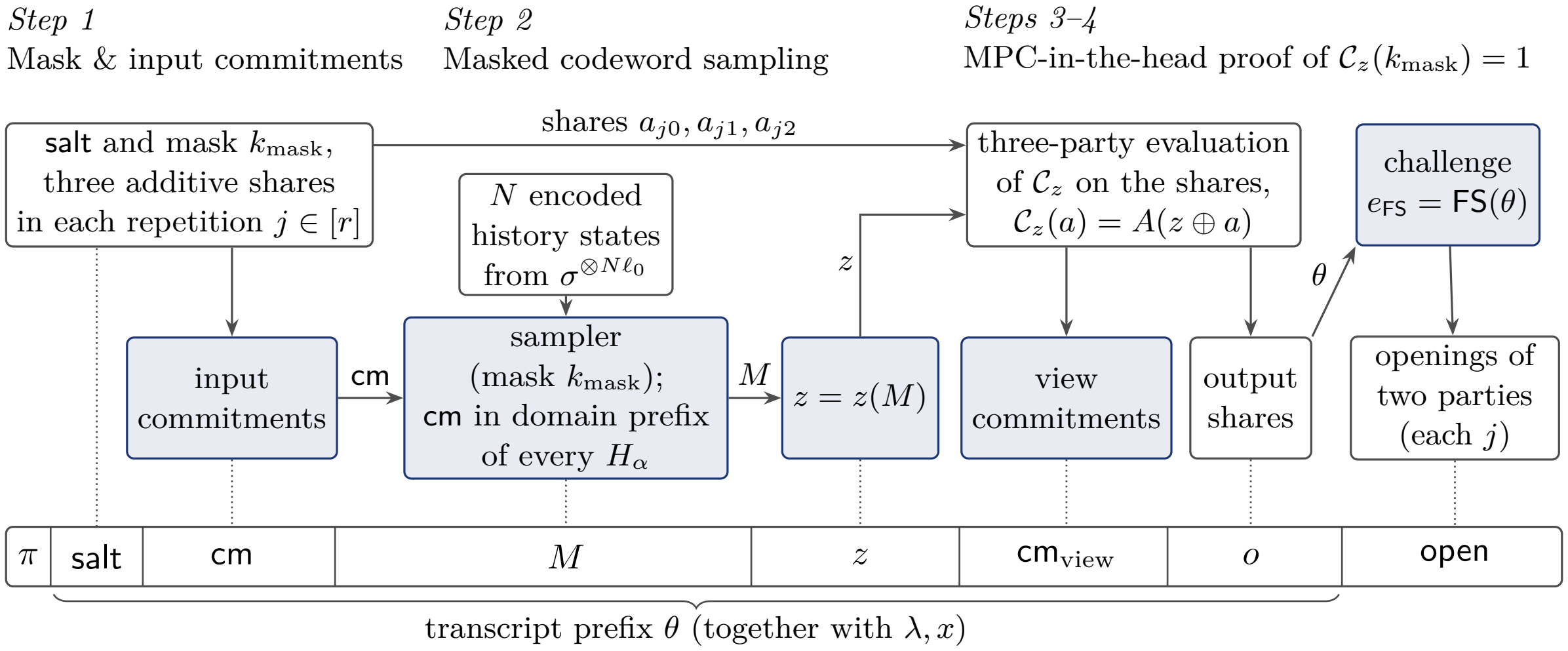

Protocols~\ref{proto:raw} and~\ref{proto:raw-exact} are not zero knowledge, since their public oracle bits $z(M)$ reveal a measurement of the encoded witness. To achieve zero knowledge while preserving verifiability, we hide the measurement outcome $u$ under a uniform one-time pad (random mask) $k_{\mathrm{mask}} \in \bits^{\nu}$ (so the public oracle bits are $z(M) = u \oplus k_{\mathrm{mask}}$), where $\nu = 4n$ for the energy-test predicate $A = A_K$ (Section~\ref{sec:overlap}) and $\nu = 12n$ for the local-term test predicate $A = A_{\mathrm{loc}}$ (Definition~\ref{def:violation}). In Protocol~\ref{proto:nizk}, the prover commits to additive shares of $k_{\mathrm{mask}}$ in a commitment vector $\mathsf{cm}$, included in every coordinate-oracle prefix. It then runs the codeword sampler with $k_{\mathrm{mask}}$ and attaches an MPC-in-the-head proof~\cite{IKOS07}, instantiated with ZKBoo~\cite{ZKBoo} and made non-interactive by the Fiat--Shamir transformation~\cite{FS86,DFMS22b}, showing that $\cC_z(k_{\mathrm{mask}}) = A(z \oplus k_{\mathrm{mask}}) = 1$ for $z = z(M)$ (Figure~\ref{fig:nizk}). Once this proof hides $k_{\mathrm{mask}}$, averaging over $k_{\mathrm{mask}}$ makes $M$ uniform on $\cM$, enabling witness-free simulation (Section~\ref{zk:section}).

\subsubsection{Commitments and MPC-in-the-Head}\label{sec:zk-blocks}

We first specify the domain separation, ZKBoo decomposition, commitments, and Fiat--Shamir challenge used in Protocol~\ref{proto:nizk}.

\paragraph{Salt and domain separation.}
The prover draws a uniform salt $\salt \leftarrow \bits^\lambda$, and we place all sub-oracles on pairwise disjoint domains of $\cO$ prefixed by $(\lambda, \salt, x)$ and a domain tag. The fresh salt lets the simulator reprogram those domains (Lemma~\ref{lem:zk}). Including $\mathsf{cm}$ in the prefix of every coordinate oracle $H_\alpha$ fixes the committed mask before $z(M)$ is determined. Otherwise, a cheating prover could choose $k_{\mathrm{mask}} = z(M) \oplus z^*$ for a fixed string $z^*$ that satisfies $A(z^*) = 1$ even on no-instances (Proposition~\ref{prop:exist}, Section~\ref{sec:preprocessing}). By contrast, we omit $\mathsf{cm}$ from the prefixes of the auxiliary hash functions $\{r_\tau\}$ so that list recovery needs no union bound over $\mathsf{cm}$ (Section~\ref{sec:ext-dual}).

\paragraph{Commitments, challenges, and ZKBoo three-party evaluation.}
We run $r = \lambda$ parallel repetitions of the ZKBoo $(2,3)$-decomposition~\cite{IKOS07,ZKBoo} on the Boolean circuit $\cC_z(k_{\mathrm{mask}}) = A(z \oplus k_{\mathrm{mask}})$ whose gate structure depends only on $(\lambda, x)$ (indexing parties by $i \in \{0, 1, 2\}$ with indices taken modulo~$3$). We use only its three standard black-box properties~\cite{ZKBoo}:
\begin{itemize}
  \item In repetition $j \in [r]$, additive input shares $a_{j0} \oplus a_{j1} \oplus a_{j2} = k_{\mathrm{mask}}$ produce fixed-length views $\mathrm{view}_{ji} \in \bits^{\ell_{\mathrm{view}}(\lambda, x)}$ containing $a_{ji}$ and output share $o_{ji}$.
  \item Honest views pass the pairwise consistency check for all $i \in \{0, 1, 2\}$ with $o_{j0} \oplus o_{j1} \oplus o_{j2} = \cC_z(k_{\mathrm{mask}})$ (correctness); conversely, if all three adjacent pairs $(\mathrm{view}_{ji}, \mathrm{view}_{j, i+1})$ pass, then $o_{j0} \oplus o_{j1} \oplus o_{j2} = \cC_z(a_{j0} \oplus a_{j1} \oplus a_{j2})$ ($3$-special soundness).
  \item For perfect $2$-privacy, a $\PPT$ ZKBoo view simulator takes $(z, i, a_{ji}, a_{j, i+1})$ and reproduces the exact honest distribution of $(\mathrm{view}_{ji}, \mathrm{view}_{j, i+1}, o_{j0}, o_{j1}, o_{j2})$ conditioned on $(a_{ji}, a_{j, i+1})$ for any $k_{\mathrm{mask}}$ with $\cC_z(k_{\mathrm{mask}}) = 1$.
\end{itemize}

The commitment functions are independent length-expanding sub-oracles of $\cO$,
\[
  \mathsf{Com}^{\mathrm{in}}_{ji}, \mathsf{Com}^{\mathrm{view}}_{ji} \colon \bits^{\ell_{\mathrm{msg}}} \times \bits^\lambda \longrightarrow \bits^{\ell_{\mathrm{com}}(\ell_{\mathrm{msg}})},
  \qquad \ell_{\mathrm{com}}(\ell_{\mathrm{msg}}) = 2(\ell_{\mathrm{msg}} + \lambda) + 8\lambda,
\]
indexed by $(\lambda, \salt, x, j, i)$, with $\ell_{\mathrm{msg}} = \nu$ for shares and $\ell_{\mathrm{msg}} = \ell_{\mathrm{view}}$ for views; the extra $8\lambda$ output bits ensure simultaneous injectivity ($\mathsf{Inj}$ below) and coherent preimage lookup (Lemma~\ref{lem:lookup}). We also use a Fiat--Shamir sub-oracle $\FS \colon \bits^* \to \bits^{2r}$ (evaluated by $2r$ single-bit queries to $\cO$) mapping the transcript prefix $\theta = (\lambda, \salt, x, \mathsf{cm}, M, z, \mathsf{cm}_{\mathrm{view}}, o)$ to a challenge $e_{\FS} = \FS(\theta)$. We decode the $r$ two-bit blocks of $e_{\FS}$ into indices $i_1, \dots, i_r \in \{0, 1, 2\}$ by mapping $00 \mapsto 0$, $01 \mapsto 1$, and $10, 11 \mapsto 2$ (so each index occurs with probability at least $1/4$). In repetition~$j$, the prover opens the two parties $k \in \{i_j, i_j + 1 \bmod 3\}$ by setting
\[
  \mathsf{open}_j = (a_{jk}, \mathsf{r}^{\mathrm{in}}_{jk}, \mathrm{view}_{jk}, \mathsf{r}^{\mathrm{view}}_{jk})_{k \in \{i_j,\, i_j + 1 \bmod 3\}},
\]
where $\mathsf{r}^{\mathrm{in}}_{jk}, \mathsf{r}^{\mathrm{view}}_{jk}$ are the commitment randomness.

\subsubsection{The \texorpdfstring{$\NIZK$}{NIZK} Protocol and Main \texorpdfstring{$\QMA$}{QMA} Theorem}\label{sec:zk-proto}

Protocol~\ref{proto:nizk} can be instantiated with either the trine energy test of Theorem~\ref{thm:energy-test} ($\nu = 4n$, $\ell_{\max} = 1$, $C_x$, $A = A_K$) or the $12$-qubit local-term test of Theorem~\ref{thm:violation} ($\nu = 12n$, $\ell_{\max} = 4$, $C'_x$, $A = A_{\mathrm{loc}}$), using $N\ell_0$ independent witness copies.

\begin{protocol}{Classically Verifiable $\NIZK$ Argument for $\QMA$}{proto:nizk}
\protoinput{Common input, private input, and oracle}{Common input $(1^\lambda, x)$, prover witness $\sigma^{\otimes N\ell_0}$ with $\Tr(E_x \sigma) \ge 2/3$, and oracle $\cO$ defining $\{r_\tau\}$, $\{H_\alpha\}$, $\{\mathsf{Com}^{\mathrm{in}}_{ji}\}$, $\{\mathsf{Com}^{\mathrm{view}}_{ji}\}$, and $\FS$, instantiated with either the trine or $12$-qubit test and repetition parameter $r = \lambda$.}
\protoparty{Prover $P^{\cO}(1^\lambda, x, \sigma^{\otimes N\ell_0})$}
\begin{enumerate}
  \item \emph{Mask and input commitments.} Sample $\salt \leftarrow \bits^\lambda$ and $k_{\mathrm{mask}} \leftarrow \bits^{\nu}$. For each $j \in [r]$, draw uniform additive shares $(a_{j0}, a_{j1}, a_{j2})$ of $k_{\mathrm{mask}}$, and for each $i \in \{0, 1, 2\}$, draw $\mathsf{r}^{\mathrm{in}}_{ji} \leftarrow \bits^\lambda$ and compute $c^{\mathrm{in}}_{ji} = \mathsf{Com}^{\mathrm{in}}_{ji}(a_{ji}, \mathsf{r}^{\mathrm{in}}_{ji})$ to form $\mathsf{cm} = (c^{\mathrm{in}}_{ji})_{j,i}$.
  \item \emph{Codeword sampling.}
  \begin{enumerate}[label=(\alph*), leftmargin=1.8em, topsep=2pt, itemsep=2pt]
    \item Prepare and encode $N$ history states of the test's verification circuit ($C_x$ or $C'_x$) to obtain the $\nu$-qubit state $\omega_{\mathrm{enc}}$.
    \item Run Algorithm~\ref{alg:coherent} on $\omega_{\mathrm{enc}}$ with prefix $(\lambda, \salt, x, \mathsf{cm})$ and mask $k_{\mathrm{mask}}$, and measure $M \in \cM$.
    \item Query $\cO$ using domain prefix $(\lambda, \salt, x, \mathsf{cm})$ to obtain $z = z(M) \in \bits^{\nu}$. If $A(z \oplus k_{\mathrm{mask}}) = 0$, output $\bot$.
  \end{enumerate}
  \item \emph{Three-party evaluation.} For each $j \in [r]$, run ZKBoo~\cite{ZKBoo} on $\cC_z$ with $(a_{j0}, a_{j1}, a_{j2})$ to obtain views $\mathrm{view}_{ji}$ and output shares $o_{ji}$, and for each $i \in \{0, 1, 2\}$, draw $\mathsf{r}^{\mathrm{view}}_{ji} \leftarrow \bits^\lambda$ and compute
  \[
    c^{\mathrm{view}}_{ji} = \mathsf{Com}^{\mathrm{view}}_{ji}(\mathrm{view}_{ji}, \mathsf{r}^{\mathrm{view}}_{ji})
  \]
  to form $\mathsf{cm}_{\mathrm{view}}$ and $o = (o_{ji})_{j,i}$.
  \item \emph{Challenge and openings.} Form $\theta = (\lambda, \salt, x, \mathsf{cm}, M, z, \mathsf{cm}_{\mathrm{view}}, o)$, query $e_{\FS} = \FS(\theta)$, decode $i_1, \dots, i_r$, form $\mathsf{open} = (\mathsf{open}_j)_{j \in [r]}$, and output $\pi = (\salt, \mathsf{cm}, M, z, \mathsf{cm}_{\mathrm{view}}, o, \mathsf{open})$.
\end{enumerate}
\protoparty{Verifier $V^{\cO}(1^\lambda, x, \pi)$}
\begin{enumerate}
  \item \emph{Recomputation.} Reject unless $\pi$ has the canonical fixed-length encoding for $(\lambda, x)$ and $M \in \cM$. Recompute $z(M)$ using domain prefix $(\lambda, \salt, x, \mathsf{cm})$, reject if $z(M) \ne z$, and decode $i_1, \dots, i_r$ from $e_{\FS} = \FS(\theta)$.
  \item \emph{Checks.} Accept if and only if, for every $j \in [r]$ with $i = i_j$, $o_{j0} \oplus o_{j1} \oplus o_{j2} = 1$, both openings in $\mathsf{open}_j$ are valid openings to the corresponding entries of $\mathsf{cm}$ and $\mathsf{cm}_{\mathrm{view}}$ (with each opened $\mathrm{view}_{jk}$ consistent with $a_{jk}$ and $o_{jk}$), and the two views $(\mathrm{view}_{ji}, \mathrm{view}_{j, i+1})$ pass the ZKBoo consistency check for $\cC_z$~\cite{ZKBoo}.
\end{enumerate}
\end{protocol}

\begin{theorem}[$\NIZK$ Argument of Quantum Knowledge for $\QMA$]\label{thm:main}
Let $\mathsf{L} = (\mathsf{L}_{\mathrm{yes}}, \mathsf{L}_{\mathrm{no}}) \in \QMA$ with real-valued verification circuits $\{V_x\}$ and amplified verifiers $\{R_x\}$ (Section~\ref{sec:filter}). Under either the trine energy test (Theorem~\ref{thm:energy-test}) or the $12$-qubit local-term test (Theorem~\ref{thm:violation}), Protocol~\ref{proto:nizk} is a publicly verifiable non-interactive classical argument for $\mathsf{L}$ in the $\QROM$ (Definition~\ref{def:arg}) satisfying:
\begin{enumerate}
  \item \textbf{Completeness.} For every $x \in \bits^{\le \lambda}$ and witness $\sigma$ with $\Tr(E_x \sigma) \ge 2/3$, the honest $\QPT$ prover given $\sigma^{\otimes N\ell_0}$ is accepted with probability $1 - \negl(\lambda)$.
  \item \textbf{Adaptive soundness.} Any computationally unbounded prover making polynomially many adaptive quantum queries from an oracle-independent initial state outputs a statement $x \in \mathsf{L}_{\mathrm{no}}$ with $|x| \le \lambda$ and an accepting proof with probability $\negl(\lambda)$.
  \item \textbf{Zero knowledge.} Protocol~\ref{proto:nizk} is adaptive multi-theorem zero knowledge in the programmable $\QROM$ (Definition~\ref{def:nizk}), with a $\PPT$ simulator that programs one $2\lambda$-bit challenge for each simulated proof.
  \item \textbf{Witness extraction.} There is a universal expected polynomial-time quantum extractor (Algorithm~\ref{alg:ext}, with the access of Definition~\ref{def:ext}) that, given any $x \in \bits^{\le \lambda}$, black-box access to any polynomial-size $J$-query prover $P^*$ with oracle-independent initial state accepted on $x$ with probability $p$, and one copy of $P^*$'s initial state, outputs a subnormalized state $\sigma_{\mathrm{ext}}$ (restricted to non-aborting runs) accepted by $R_x$ with probability at least $p - \negl(\lambda)$ and satisfying $\Tr\bigl(\Pi_{\le 13/24}(E_x)\,\sigma_{\mathrm{ext}}\bigr) = \negl(\lambda)$.
\end{enumerate}
\end{theorem}

We prove item~(1) below, item~(3) in Section~\ref{zk:section}, and items~(2) and~(4) in Section~\ref{sec:extraction}. By Lemma~\ref{lem:filter}(4), item~(4) implies that $V_x$ accepts $\sigma_{\mathrm{ext}}$ with probability at least $\frac{13}{24}\,p - \negl(\lambda)$, which Corollary~\ref{cor:slack} improves to $(2/3 - \Delta)p - \negl(\lambda)$ for any inverse-polynomial $\Delta > 0$ by adjusting the public parameters. For complex-gate verifiers, the extractor also outputs the conjugation bit (Section~\ref{sec:real-circuits}, Algorithm~\ref{alg:ext}).

\begin{proof}[Proof of Theorem~\ref{thm:main}(1)]
Since Step~1 queries only the commitment sub-oracles, conditioned on $(\salt, k_{\mathrm{mask}}, \mathsf{cm})$ the disjoint sub-oracles $\{r_\tau\}$ and $\{H_\alpha\}$ remain uniformly random and independent of the witness registers. By items~(1)--(2) of Theorem~\ref{thm:energy-test} or Theorem~\ref{thm:violation}, the encoded history state satisfies $\epsilon_{\mathrm{tail}}, \epsilon_A = 2^{-\Omega(\lambda^2)}$, so Lemma~\ref{lem:honest-proof} (together with Remark~\ref{rem:impl}) bounds the abort probability in Step~2(c) by
\begin{equation}\label{zk:complete}
  \epsilon_{\mathrm{comp}} = 2^{-\Omega(\lambda^2)}.
\end{equation}
Whenever the prover does not abort, ZKBoo correctness~\cite{ZKBoo} guarantees acceptance.
\end{proof}

\subsubsection{Validating the Committed Mask with MPC-in-the-Head}\label{sec:valid-pad}

We next show that, except with small probability, any accepting proof determines a valid committed mask (Lemma~\ref{lem:nopad}), by the standard $\QROM$ Fiat--Shamir analysis~\cite{DFM20}. Let $\mathsf{Inj}$ be the event that all input and view commitment functions at security parameter $\lambda$ are injective across all $\salt \in \bits^\lambda$ and $x \in \bits^{\le \lambda}$. On $\mathsf{Inj}$, whenever each $c^{\mathrm{in}}_{ji}$ ($i \in \{0, 1, 2\}$) in repetition $j \in [r]$ has a preimage under $\mathsf{Com}^{\mathrm{in}}_{ji}$, we define the \emph{committed mask} $k_j(\mathsf{cm}) \in \bits^{\nu}$ as the XOR of their unique message parts, and set $k_j(\mathsf{cm}) = \bot$ otherwise. We call $k_j(\mathsf{cm})$ a \emph{valid committed mask} for $(x, \salt, \mathsf{cm}, M)$ if $k_j(\mathsf{cm}) \ne \bot$ and
\begin{equation}\label{zk:pad}
  A\bigl(z(M) \oplus k_j(\mathsf{cm})\bigr) = 1.
\end{equation}
The maps $k_j$ depend only on $\{\mathsf{Com}^{\mathrm{in}}_{ji}\}$ and $(\lambda, \salt, x)$, independently of $\{H_\alpha\}$.

\begin{lemma}[Soundness of the MPC-in-the-Head Proof]\label{lem:nopad}
Consider any computationally unbounded quantum prover, with initial state independent of $\cO$, that makes at most $J$ adaptive quantum queries to $\cO$ and outputs $(x, \pi)$. The probability that $|x| \le \lambda$, $V^{\cO}(1^\lambda, x, \pi) = 1$, and either $\neg \mathsf{Inj}$ occurs or no repetition $j \in [r]$ defines a valid committed mask $k_j(\mathsf{cm})$ is at most
\[
  \epsilon_{\mathrm{mpc}}(J) = O\bigl(r\, 2^{-6\lambda}\bigr) + (2J + 1)^2 \Bigl(\frac{3}{4}\Bigr)^{r}.
\]
\end{lemma}

\begin{proof}
There are at most $6r \cdot 2^{2\lambda + 1}$ commitment functions across all $(\salt, x, j, i)$ with $|x| \le \lambda$, and each function maps a domain of size $2^{\ell_{\mathrm{msg}} + \lambda}$ into $\bits^{2(\ell_{\mathrm{msg}} + \lambda) + 8\lambda}$. A union bound over all pairs of distinct inputs to each commitment function therefore gives
\[
  \Pr[\neg \mathsf{Inj}] \le 6r\, 2^{2\lambda + 1}\, 2^{-8\lambda} = 12r\, 2^{-6\lambda}.
\]
Condition on all sub-oracles of $\cO$ other than $\FS$ and assume that $\mathsf{Inj}$ holds. We call a well-formed transcript prefix $\theta$ \emph{bad} if $|x| \le \lambda$, $z = z(M)$, and no $j \in [r]$ defines a valid committed mask~\eqref{zk:pad}. On $\mathsf{Inj}$, each commitment has at most one preimage. By $3$-special soundness of ZKBoo~\cite{ZKBoo}, every repetition of a bad $\theta$ has at least one challenge $i^* \in \{0, 1, 2\}$ (occurring with probability at least $1/4$) that admits no accepting opening. Hence the fixed set $S_\theta \subseteq \bits^{2r}$ of accepting challenges for a bad $\theta$ satisfies $|S_\theta|/2^{2r} \le (3/4)^r$, and we set $S_\theta = \varnothing$ for all other transcript prefixes $\theta$.

We view $\FS \colon \bits^* \to \bits^{2r}$ as a single random function (simulating each single-bit query to $\FS$ by placing $\ket{+}$ on the remaining $2r - 1$ answer qubits) and apply the single-input measure-and-reprogram theorem of Don, Fehr, and Majenz~\cite[Theorem~2]{DFM20} to the relation $\mathsf{Bad}(\theta, e_{\FS}) = \ind\{e_{\FS} \in S_\theta\}$. This bounds the probability of an accepting proof whose transcript prefix $\theta$ is bad by $(2J + 1)^2 (3/4)^r$. Adding $\Pr[\neg\mathsf{Inj}] \le 12r\, 2^{-6\lambda}$ gives $\epsilon_{\mathrm{mpc}}(J)$.
\end{proof}

\subsubsection{Zero Knowledge in the Programmable \texorpdfstring{$\QROM$}{QROM}}\label{zk:section}

By~\eqref{code:coordinate}, once the MPC-in-the-head transcript no longer depends on $k_{\mathrm{mask}}$, averaging over uniform $k_{\mathrm{mask}}$ makes the ideal sampler's output $M$ exactly uniform on $\cM$ and independent of the oracle. On input $(1^\lambda, x)$, our classical $\PPT$ simulator $\Sim^{\cO}(1^\lambda, x)$ proceeds as follows:
\begin{enumerate}
  \item Sample $\salt \leftarrow \bits^\lambda$ and $e_{\FS} \leftarrow \bits^{2r}$, and decode $e_{\FS}$ into $i_1, \dots, i_r \in \{0, 1, 2\}$.
  \item For each $j \in [r]$, draw the two opened shares $a_{jk} \leftarrow \bits^{\nu}$ and randomness $\mathsf{r}^{\mathrm{in}}_{jk} \leftarrow \bits^\lambda$ for $k \in \{i_j, i_j + 1 \bmod 3\}$, and set $c^{\mathrm{in}}_{jk} = \mathsf{Com}^{\mathrm{in}}_{jk}(a_{jk}, \mathsf{r}^{\mathrm{in}}_{jk})$. Sample the unopened commitment $c^{\mathrm{in}}_{j, i_j + 2} \leftarrow \bits^{\ell_{\mathrm{com}}(\nu)}$ (with indices modulo~$3$), and collect $\mathsf{cm} = (c^{\mathrm{in}}_{ji})_{j,i}$.
  \item Sample $M \leftarrow \cM$ uniformly, and query $\cO$ using domain prefix $(\lambda, \salt, x, \mathsf{cm})$ to obtain $z = z(M)$.
  \item For each $j \in [r]$, run the ZKBoo view simulator~\cite{ZKBoo} on $(z, i_j, a_{j, i_j}, a_{j, i_j + 1})$ to obtain $(\mathrm{view}_{j, i_j}, \mathrm{view}_{j, i_j + 1}, o_{j0}, o_{j1}, o_{j2})$ (with indices modulo~$3$). Commit to both opened views using $\mathsf{r}^{\mathrm{view}}_{jk} \leftarrow \bits^\lambda$, sample $c^{\mathrm{view}}_{j, i_j + 2} \leftarrow \bits^{\ell_{\mathrm{com}}(\ell_{\mathrm{view}})}$, and collect $\mathsf{cm}_{\mathrm{view}}$, $o$, and $\mathsf{open}$.
  \item Form $\theta$, program $\FS(\theta) := e_{\FS}$, and output $\pi = (\salt, \mathsf{cm}, M, z, \mathsf{cm}_{\mathrm{view}}, o, \mathsf{open})$.
\end{enumerate}

\begin{lemma}[Single-Proof Zero Knowledge with a Quantum Reference]\label{lem:zk}
The algorithm $\Sim$ runs in classical $\PPT$ and programs a single $2\lambda$-bit Fiat--Shamir challenge. Consider any quantum distinguisher $\sD$ with oracle-independent initial state that makes $J_{\mathrm{pre}}$ queries and outputs $x \in \bits^{\le \lambda}$ together with $N\ell_0$ witness registers, while retaining an entangled reference $\cR$. It then receives a proof generated either by $P^{\cO}$ on those registers or by $\Sim^{\cO}(1^\lambda, x)$ with those registers discarded, and makes $J_{\mathrm{post}}$ further queries before outputting a bit. For polynomial $J_{\mathrm{pre}}$ and $J_{\mathrm{post}}$, the distinguishing advantage of $\sD$ is at most $p_{\mathrm{abort}} + \negl(\lambda)$, where $p_{\mathrm{abort}}$ is the honest prover's abort probability on the input submitted by $\sD$.
\end{lemma}

\begin{proof}
We move from the real experiment $\mathsf{Hyb}_0$ to the simulated experiment in three hybrids.

\proofstep{Hybrids $\mathsf{Hyb}_1$ and $\mathsf{Hyb}_2$: reprogramming on the salt domain, hidden commitments, and simulated views.}
In $\mathsf{Hyb}_1$, we sample $\salt \leftarrow \bits^\lambda$ upfront and answer $\sD$'s $J_{\mathrm{pre}}$ pre-proof queries on the $(\lambda, \salt)$-domain using an independent oracle $\widetilde{\cO}$, shifting the final state (in trace distance) and $p_{\mathrm{abort}}$ by at most $2J_{\mathrm{pre}} 2^{-\lambda/2}$ (Lemma~\ref{lem:reprogram}). Since the $(\lambda, \salt, x)$ commitment and $\FS$ domains are now unqueried before proof generation, we may equivalently draw $e_{\FS} \leftarrow \bits^{2r}$ and the $2r$ unopened commitments uniformly at the outset, set each unopened share to $a_{j, i_j + 2} = k_{\mathrm{mask}} \oplus a_{j, i_j} \oplus a_{j, i_j + 1}$ (indices modulo~$3$), and program $\FS(\theta) := e_{\FS}$ together with the $2r$ unopened commitments.

In $\mathsf{Hyb}_2$, we omit the reprogramming of the $2r$ unopened commitments during $\sD$'s $J_{\mathrm{post}}$ post-proof queries. Since the $2r$ commitment domains are pairwise disjoint, each query falls in at most one of them and matches its uniform $\lambda$-bit randomness with expected query magnitude at most $2^{-\lambda}$, changing the final state by at most $2J_{\mathrm{post}} 2^{-\lambda/2}$ in trace distance (Lemma~\ref{lem:reprogram}). By perfect $2$-privacy of ZKBoo~\cite{ZKBoo}, replacing honest view generation with the ZKBoo view simulator and omitting the Step~2(c) abort check alters only the aborting branches, incurring trace distance at most $p_{\mathrm{abort}} + 2J_{\mathrm{pre}} 2^{-\lambda/2}$. Nothing outside Algorithm~\ref{alg:coherent} now depends on $k_{\mathrm{mask}}$.

\proofstep{Hybrid $\mathsf{Hyb}_3$: averaging the codeword sampler over the mask.}
Purify the $\nu$-qubit sampler input, prover ancillas, and $\cR$ into $\ket{\psi} = \sum_{u \in \bits^{\nu}} \ket{u}\ket{\phi_u}$ with combined reference $\cR'$ and marginal $\sigma_{\cR'} = \sum_u \proj{\phi_u}$ (suppressing $2^{-\Omega(\lambda^2)}$ gate-synthesis error by Remark~\ref{rem:impl}). Fix $(\salt, x, e_{\FS})$, the opened shares, and $\mathsf{cm}$. Even on arbitrarily entangled or invalid witness inputs, $\ket{\psi}$ lies in $\im(U_m^{\otimes N}) \otimes \cR'$ independently of $\{r_\tau\}, \{H_\alpha\}$, so Theorem~\ref{thm:energy-test}(1) or Theorem~\ref{thm:violation}(1) gives tail probability $\epsilon_{\mathrm{tail}} = 2^{-\Omega(\lambda^2)}$. By Lemma~\ref{lem:ideal} and Theorem~\ref{thm:code-sampler}(3), replacing the sampler output by $\ket{\mathrm{ideal}}$ in~\eqref{code:coordinate} incurs trace distance $2^{-\Omega(\lambda^2)}$ on the joint state of $(\cO, M, \cR')$. Averaging~\eqref{code:coordinate} over uniform $k_{\mathrm{mask}} \leftarrow \bits^{\nu}$ and discarding $\ket{0_{\mathrm{aux}}}$ gives
\[
  \frac{1}{2^{\nu}} \sum_{k_{\mathrm{mask}} \in \bits^{\nu}} \frac{2^{\nu}}{|\cM|}\, \proj{\phi_{z(M) \oplus k_{\mathrm{mask}}}} = \frac{\sigma_{\cR'}}{|\cM|},
\]
making $M$ uniform on $\cM$ and independent of $\cR'$ and the unprogrammed oracle tables. Finally, we trace out $\cR' \setminus \cR$ and restore $\cO$ on $\sD$'s pre-proof queries, adding $2J_{\mathrm{pre}} 2^{-\lambda/2}$ in trace distance (Lemma~\ref{lem:reprogram}). This produces the simulated experiment within trace distance
\[
  p_{\mathrm{abort}} + (6J_{\mathrm{pre}} + 2J_{\mathrm{post}})2^{-\lambda/2} + 2^{-\Omega(\lambda^2)} = p_{\mathrm{abort}} + \negl(\lambda). \qedhere
\]
\end{proof}

\begin{proof}[Proof of Theorem~\ref{thm:main}(3)]
Consider a distinguisher $\sD$ making $n_{\mathrm{req}} = \poly(\lambda)$ adaptive proof requests $(x_i, \mathsf{W}_i)$ (Definition~\ref{def:nizk}) interleaved with $\poly(\lambda)$ quantum queries. In the simulated experiment, we maintain a list of programmed $\FS$ pairs $(\theta_i, e_{\FS, i})$, where later entries override earlier ones, and we answer quantum queries coherently against this list.

We define hybrids $\mathsf{Hyb}_0, \dots, \mathsf{Hyb}_{n_{\mathrm{req}}}$ where $\mathsf{Hyb}_i$ answers the first $i$ requests honestly and the remaining requests using $\Sim$. Ordering the honest proofs first keeps $\cO$ unprogrammed at request $i$ between $\mathsf{Hyb}_{i-1}$ and $\mathsf{Hyb}_i$. We therefore absorb the first $i - 1$ honest proofs into the pre-proof stage of Lemma~\ref{lem:zk} and the remaining simulated proofs and $\FS$-programmings into the post-proof stage. By Lemma~\ref{lem:zk}, the distinguishing gap between $\mathsf{Hyb}_{i-1}$ and $\mathsf{Hyb}_i$ is at most $p_{\mathrm{abort}, i} + \negl(\lambda)$. Since requests $1, \dots, i$ are answered honestly in $\mathsf{Hyb}_i$, this abort probability equals $p_{\mathrm{abort}, i}$ in $\sD_{\mathrm{real}}$. Summing over $i \in [n_{\mathrm{req}}]$ establishes the bound of Definition~\ref{def:nizk}.

Finally, on valid product witnesses (and mixtures thereof), combining~\eqref{zk:complete} with Lemma~\ref{lem:reprogram} on the $(\lambda, \salt_i)$-domain gives
\[
  p_{\mathrm{abort}, i} \le \epsilon_{\mathrm{comp}} + 2J_{\mathrm{pre}} 2^{-\lambda/2} = \negl(\lambda)
\]
uniformly over $|x_i| \le \lambda$, where $J_{\mathrm{pre}} = \poly(\lambda)$ counts all queries before request~$i$ (by $\sD$ and preceding honest provers), so the total distinguishing advantage is $\negl(\lambda)$.
\end{proof}
\par

\subsection{Witness Extraction and Adaptive Soundness}\label{sec:extraction}

This subsection proves adaptive soundness and witness extraction for Protocol~\ref{proto:nizk} (items~(2) and~(4) of Theorem~\ref{thm:main}), extends extraction to adaptively chosen statements (Proposition~\ref{prop:adaptive}), and tightens the extracted witness threshold (Corollary~\ref{cor:slack}).

Conceptually, extraction runs the query-by-query soundness proof of Section~\ref{sec:boundary} in reverse. At the query where a candidate's weight crosses the cutoff, the state has low weight yet its unmasked string passes the test, so Lemma~\ref{lem:cutoff-vectors} guarantees overlap with an encoded witness on some copy. As shown in Figure~\ref{fig:extract}, the extractor first runs $P^*$ against a compressed oracle, coherently inverts the input commitments, and projects onto a valid committed mask to prepare $\ket{\widehat{\alpha}} \in \im(\sM)$ (Section~\ref{sec:ext-lookup}). It then alternates base extraction attempts $V_{\mathrm{ext}}$, which rewind $P^*$, unmask, and decode (Section~\ref{sec:ext-dual}), with inversions $V_{\mathrm{ext}}^\dagger$ and reflections $2\sM - I$ after failed attempts (Section~\ref{sec:amplify}).

The central obstacle in expected polynomial-time rewinding is avoiding a $1/p$ runtime factor when small eigenvalues of $\sB = \sM\sQ\sM$ dominate the acceptance probability $p$. Instead of bounding base-extraction success only on $\ket{\widehat{\alpha}}$, our main subspace inequality (Lemma~\ref{lem:dual}) bounds $|\braket{y}{\widehat{\alpha}}|$ by a polynomial multiple of the base-extraction success amplitude $\|\sQ\ket{y}\|$ for every $\ket{y} \in \im(\sM)$ (up to an exponentially small error). Applying it to a suitable vector $\ket{y}$ bounds the expected number of attempts independently of $p$.

\subsubsection{Coherent Commitment Inversion}\label{sec:ext-lookup}

To unmask a candidate proof, the extractor must invert the input commitments $\mathsf{cm}$. Below we define the idealized tagged purified-oracle state $\ket{\alpha}$, construct a polynomial-time compressed-oracle lookup circuit $\widehat{U}_{\mathrm{mask}}$ preparing an approximation $\ket{\widehat{\alpha}}$ (Lemma~\ref{lem:lookup}), and define the subspace projector $\sM$.

\paragraph{The purified execution.}
We fix $x \in \bits^{\le \lambda}$ and a prover $P^*$ making at most $J$ queries to $\cO$. We purify $P^*$ into a unitary circuit with a designated output register and an external purification of its initial state, padding shorter branches to $J$ queries with dummy queries whose answer qubit is initialized to $\ket{+}$ (which act as the identity). Since every truth-table bit of $\cO$ starts in $\ket{+}$, every database $D$ in the support after $J$ queries satisfies $|D| \le J$ (Section~\ref{sec:qrom}). Let $\ket{\psi_0}$ be the initial joint state, $\ket{\psi_f}$ the final joint state, and $\ket{\psi_{a-}}$ the state immediately before query $O_a$ ($1 \le a \le J$).

\paragraph{Candidates and the purified-oracle state.}
A \emph{candidate} $c = (\salt, \mathsf{cm}, M)$ consists of a salt, commitment vector, and message matrix of the prescribed lengths, and $P_{\mathrm{out}, c}$ projects onto prover outputs containing $c$ (so $\sum_c P_{\mathrm{out}, c} \preceq I$). Before rewinding, we copy $c$, its coordinate-oracle inputs, and its recovered masks into a dedicated tag register left unmodified during all calls and reflections, keeping distinct candidates orthogonal and preserving their oracle inputs and masks after $P^*$ is inverted.

Locally in this section, we index the coordinate oracles by $u \in [\nu]$ (reserving $\alpha$ for $\ket{\alpha}$ below), and call the remaining sub-oracles ($\{r_\tau\}$, the commitment functions, and $\FS$) the \emph{auxiliary sub-oracles}. Conditioned on a computational-basis truth table for them, each candidate $c$ determines:
\begin{itemize}
  \item the oracle-input tuple $d_c = \bigl((u, \mathsf{in}_u(y(M)))\bigr)_{u \in [\nu]}$ of $\nu$ pairwise distinct coordinate-oracle inputs at domain prefix $(\lambda, \salt, x, \mathsf{cm})$ (Theorem~\ref{thm:code-sampler}(1));
  \item the mask tuple $\mathbf{k}_c = (k_1(\mathsf{cm}), \dots, k_r(\mathsf{cm}))$ from the lexicographically first preimages of $\mathsf{cm}$ under $\{\mathsf{Com}^{\mathrm{in}}_{ji}\}$ (setting $k_j(\mathsf{cm}) = \bot$ if any commitment of repetition $j$ has no preimage);
  \item the computational-basis projector $Q_{cj}$ on $\{H_u\}_{u \in [\nu]}$ testing $A(z \oplus k_j(\mathsf{cm})) = 1$, where $z \in \bits^{\nu}$ is the vector of truth-table bits at $d_c$ (with $Q_{cj} = 0$ if $k_j(\mathsf{cm}) = \bot$).
\end{itemize}
Let $Q'_{cj} = Q_{cj} \prod_{i < j} (I - Q_{ci})$ for $j \in [r]$, and define the subnormalized tagged \emph{purified-oracle state}
\begin{equation}\label{eq:alpha}
  \ket{\alpha} = \sum_{c, j} \ket{c, j, d_c, \mathbf{k}_c} \otimes Q'_{cj} P_{\mathrm{out}, c} \ket{\psi_f}.
\end{equation}
Thus $\ket{\alpha}$ keeps all branches with a valid committed mask (without checking ZKBoo openings). If $P^*$ is accepted on $x$ with probability $p$, Lemma~\ref{lem:nopad} gives $\|\ket{\alpha}\|^2 \ge p - \epsilon_{\mathrm{mpc}}(J) = p - \negl(\lambda)$ for polynomial $J$.

\paragraph{Compressed simulation and commitment inversion.}
We simulate $\cO$ using Zhandry's fixed-capacity compressed oracle~\cite{Zha} (Section~\ref{sec:qrom}; see also~\cite{DFMS22a} for online preimage extraction from the compressed-oracle database). We group each $\ell_{\mathrm{com}}$-bit output of $\mathsf{Com}^{\mathrm{in}}_{ji}$ (input length $n_{\mathrm{in}} = \nu + \lambda$, $\ell_{\mathrm{com}} = 2n_{\mathrm{in}} + 8\lambda$) into one database entry. As in Section~\ref{sec:qrom}, $\cI_{\mathrm{db}}$ applies $\mathsf{StdDecomp}$ to every grouped commitment entry and $\mathsf{H}$ to every single-bit entry (phase representation). Let $U_{\mathrm{mask}}$ be the unitary on the full truth table that XORs $\mathbf{k}_c$ (computed from the lexicographically first preimages of $\mathsf{cm}$) into a fresh register. To prepare the subnormalized state $\ket{\widehat{\alpha}}$, we run $P^*$ against the compressed oracle, copy $c$, and reversibly compute $d_c$ (Theorem~\ref{thm:code-sampler}(1)) and $\mathbf{k}_c$ using the lookup circuit $\widehat{U}_{\mathrm{mask}}$ of Lemma~\ref{lem:lookup}. We then find the least $j \in [r]$ with $A(z \oplus k_j) = 1$ (decompressing the $\nu$ entries at $d_c$ to read $z$, and recompressing them), project onto the existence of such a $j$, and store $(c, j, d_c, \mathbf{k}_c)$ in the tag register.

\begin{lemma}[Coherent Commitment Inversion]\label{lem:lookup}
There is a polynomial-size reversible lookup circuit $\widehat{U}_{\mathrm{mask}}$ acting on the compressed oracle's sparse database and an error bound $\epsilon_{\mathrm{inv}} = O(r\, 2^{-4\lambda})$ such that, on every valid compressed-oracle state $\ket{\Phi}$ with zero-initialized ancillas,
\begin{equation}\label{eq:lookup}
  \bigl\|(\cI_{\mathrm{db}} \widehat{U}_{\mathrm{mask}} - U_{\mathrm{mask}} \cI_{\mathrm{db}})\ket{\Phi}\bigr\| \le \epsilon_{\mathrm{inv}} \|\ket{\Phi}\|.
\end{equation}
This holds uniformly over superpositions of salts, statements, and commitment vectors with arbitrary side information. The same bound holds if the circuit outputs only a single repetition's mask $k_j(\mathsf{cm})$ rather than the full tuple $\mathbf{k}_c$. Under the embedding $\cI_{\mathrm{db}}$,
\begin{equation}\label{eq:approx}
  \bigl\|\cI_{\mathrm{db}}\ket{\widehat{\alpha}} - \ket{\alpha}\bigr\| \le \epsilon_{\mathrm{inv}}, \qquad
  \bigl\|\ket{\widehat{\alpha}}\bigr\|^2 \ge p - \epsilon_{\mathrm{mpc}}(J) - 2\epsilon_{\mathrm{inv}},
\end{equation}
with $\epsilon_{\mathrm{mpc}}(J)$ from Lemma~\ref{lem:nopad}. For every polynomial $J$, $\|\ket{\widehat{\alpha}}\|^2 \ge p - \negl(\lambda)$.
\end{lemma}

\begin{proof}
For any commitment $h \in \bits^{\ell_{\mathrm{com}}}$, let $P_h = \proj{h}$ on the grouped entry space (vanishing on $\ket{\diamond}$). Since $\bra{h}\mathsf{StdDecomp}\ket{h} = 1 - 2^{-\ell_{\mathrm{com}}}$, we have
\[
  \|\mathsf{StdDecomp}\, P_h\, \mathsf{StdDecomp} - P_h\| = \sqrt{1 - |\bra{h}\mathsf{StdDecomp}\ket{h}|^2} \le \sqrt{2}\, 2^{-\ell_{\mathrm{com}}/2}.
\] Extending $U_{\mathrm{mask}}$ to treat $\ket{\diamond}$ as a mismatch, $\cI_{\mathrm{db}}^\dagger U_{\mathrm{mask}} \cI_{\mathrm{db}}$ tests all $3r \cdot 2^{n_{\mathrm{in}}}$ commitment inputs against their targets $h$ using $\mathsf{StdDecomp}\, P_h\, \mathsf{StdDecomp}$, records the lexicographically first preimage for each $(j, i)$, computes $\mathbf{k}_c$, and uncomputes scratch ancillas. Replacing every $\mathsf{StdDecomp}\, P_h\, \mathsf{StdDecomp}$ by $P_h$ incurs total operator-norm error $O(r\, 2^{n_{\mathrm{in}} - \ell_{\mathrm{com}}/2}) = O(r\, 2^{-4\lambda}) = \epsilon_{\mathrm{inv}}$.

Under $P_h$, every $\diamond$-entry is a mismatch, so searching only the recorded entries in the sparse database implements the resulting unitary in polynomial time. We take this unitary as $\widehat{U}_{\mathrm{mask}}$, which proves~\eqref{eq:lookup}. By contractivity of projections, $\|\cI_{\mathrm{db}}\ket{\widehat{\alpha}} - \ket{\alpha}\| \le \epsilon_{\mathrm{inv}}$. Combining $\|\ket{\alpha}\|^2 - \|\ket{\widehat{\alpha}}\|^2 \le 2\epsilon_{\mathrm{inv}}$ with Lemma~\ref{lem:nopad} gives~\eqref{eq:approx}.
\end{proof}

\paragraph{The projector $\sM$.}
Let $\sM$ be the efficiently implementable projector on the tag register $\mathsf{tag} = (c, j, d, \mathbf{k})$, prover registers, and compressed-oracle registers enforcing three commuting conditions:
\begin{enumerate}
  \item well-formed sparse databases, a well-formed tag $\mathsf{tag}$ (valid lengths, $j \in [r]$, and $\nu$ pairwise distinct coordinate-oracle inputs $d$ at prefix $(\lambda, \salt, x, \mathsf{cm})$), prover output in $\im(P_{\mathrm{out}, c})$, and zeroed scratch ancillas;
  \item decompressing the $\nu$ coordinate-oracle entries at $d$ produces a string $z \in \bits^{\nu}$ for which $j \in [r]$ is the smallest index with $k_j \ne \bot$ and $A(z \oplus k_j) = 1$;
  \item at most $B_{\mathrm{mem}}$ nonzero or recorded entries lie outside $d$, where $B_{\mathrm{mem}}$ equals $J + 1$ plus the number of oracle queries needed to compute $d_c$.
\end{enumerate}
Setting fixed capacity $B_{\mathrm{cap}} = B_{\mathrm{mem}} + 2\nu + J + 1$ prevents overflow during $P^*$, rewinding ($U_{>a}^\dagger$ below), and swapping the $\nu$ entries at $d$ in Algorithm~\ref{alg:vext} (Section~\ref{sec:qrom}). Hence $\sM$ and $2\sM - I$ run in polynomial time and $\sM\ket{\widehat{\alpha}} = \ket{\widehat{\alpha}}$. Here $\sM$ does not check $d = d_c$ or $\mathbf{k} = \mathbf{k}_c$ because $\widehat{U}_{\mathrm{mask}}$ is approximate; mismatched tags are discarded in Lemma~\ref{lem:dual}.

\subsubsection{Base Extraction}\label{sec:ext-dual}

The base extraction circuit follows the query-by-query soundness argument of Section~\ref{sec:boundary} in reverse. In coherent superposition, it rewinds $P^*$ to a uniform stopping point $a \in \{1, \dots, J + 1\}$, removes the mask, decodes a uniform copy $i \in [N]$, and applies the witness filter to a uniform witness register $b \in [\ell_0]$. For $a \in [J]$, let $U_{>a}$ be the portion of $P^*$ after query $O_a$, and set $U_{>J+1} = I$. We identify $\ket{y} \in \im(\sM)$ with $\cI_{\mathrm{db}}\ket{y}$ (Section~\ref{sec:qrom}), write $\ket{y_{\mathsf{tag}}}$ for its $\mathsf{tag}$-component, and set $\ket{y_{a,\mathsf{tag}}} = U_{>a}^\dagger\ket{y_{\mathsf{tag}}}$. Since every query in $U_{>a}^\dagger$ acts on the oracle register as a computational-basis control, $\ket{y_{a,\mathsf{tag}}}$ remains supported on $A(z \oplus k_j) = 1$ at $d$.

Partition $d$ into the $\nu_{\mathrm{b}} m$ coordinate-oracle inputs for each copy $i \in [N]$ (where $\nu_{\mathrm{b}} = 4$ or $12$), and let $k_{\mathsf{tag}}^{(i)}$ be the restriction of $k_j$ to copy~$i$. Recall $G_{\mathrm{wit}} = U_m(\proj{0^T} \otimes J_0 \Pi_{\ge 1/2} J_0^\dagger)U_m^\dagger$ from Section~\ref{sec:testing} or Section~\ref{sec:violation}, and set $W_{\mathsf{tag}, i} = X^{k_{\mathsf{tag}}^{(i)}} U_m(\ket{0^T} \otimes J_0)$ and
\[
  G_{\mathsf{tag}, i} = X^{k_{\mathsf{tag}}^{(i)}} G_{\mathrm{wit}} X^{k_{\mathsf{tag}}^{(i)}} = W_{\mathsf{tag}, i} \Pi_{\ge 1/2} W_{\mathsf{tag}, i}^\dagger.
\]
Let $\Pi_{\mathrm{cut}, d}$ act as the projector $\Pi_{\mathrm{cut}} = \Pi_{\le K + 2\rho n}$ of Definition~\ref{def:cutoff} on the $\nu$ oracle qubits indexed by $d$; Lemma~\ref{lem:cutoff-vectors} (with $S = \varnothing$) then gives
\begin{equation}\label{eq:rewind-overlap}
  \|\Pi_{\mathrm{cut}, d}\ket{y_{a,\mathsf{tag}}}\| \le \epsilon_* \|\ket{y_{a,\mathsf{tag}}}\| + \biggl(\sum_{i=1}^N \|G_{\mathsf{tag},i}\ket{y_{a,\mathsf{tag}}}\|^2\biggr)^{1/2},
\end{equation}
with $\epsilon_* = 2^{-\Omega(\lambda^2)}$ from Theorem~\ref{thm:energy-test} or Theorem~\ref{thm:violation}. Algorithm~\ref{alg:vext} specifies $V_{\mathrm{ext}}$.

\begin{qalgorithm}{Base Extraction Circuit $V_{\mathrm{ext}}$}{alg:vext}
\protoinput{Input and registers}{The tag register $\mathsf{tag} = (c, j, d, \mathbf{k})$, prover registers, compressed-oracle sparse databases, and zero-initialized ancillas.}
\begin{enumerate}
  \item \emph{Random choices.} Prepare uniform superpositions over $a, i, b$ by padding the ranges $[J + 1]$, $[N]$, and $[\ell_0]$ to powers of two $N_a, N_i, N_b$ (marking out-of-range indices as failure).
  \item \emph{Rewinding.} Controlled on $a$, apply $U_{>a}^\dagger$ against the compressed oracle.
  \item \emph{Decompressing and unmasking the oracle register.} Swap the $\nu$ Hadamard-basis entries at the inputs $d$ from the sparse database into a fresh $\nu$-qubit register, apply $\mathsf{H}^{\otimes \nu}$, and apply $X^{k_j}$ to remove the mask.
  \item \emph{Witness test.} On copy~$i$, apply the inverse encoding unitary to test membership in $\im(U_m)$ and decode the $m$-qubit register, check that the clock is $\ket{0^T}$ and the circuit ancillas lie in $\im(J_0)$, run the coherent witness filter $K_{\mathrm{fil}}$ (Section~\ref{sec:filter}) on witness register~$b$, and swap register~$b$ into the output register.
\end{enumerate}
\protoinput{Output}{The output witness register and a success qubit set to $\ket{1}$ if and only if all checks succeed.}
\end{qalgorithm}

We implement Algorithm~\ref{alg:vext} as a polynomial-time unitary $V_{\mathrm{ext}}$ on the fixed-capacity workspace with success projector $P_{\mathrm{succ}}$, and set $\sQ = V_{\mathrm{ext}}^\dagger P_{\mathrm{succ}} V_{\mathrm{ext}}$ and $S_{\mathrm{ext}} = P_{\mathrm{succ}} V_{\mathrm{ext}} \sM$. Thus $\|\sQ\ket{y}\|^2$ is the base-extraction success probability on a unit vector $\ket{y} \in \im(\sM)$. On $\im(\sM)$, the compressed database stays below capacity throughout $V_{\mathrm{ext}}$ (Section~\ref{sec:qrom}), so Lemma~\ref{lem:rewind} applies to this exact fixed-capacity unitary. Retaining $(\mathsf{tag}, a, i, b)$ keeps branches orthogonal, and the padded ranges satisfy $N_a N_i N_b \le 8\ell_0 N(J + 1)$. Conjugating~\eqref{eq:slots-fil} by $W_{\mathsf{tag}, i}$ and applying Lemma~\ref{lem:filter}(3) on each branch therefore give, for every $\ket{y} \in \im(\sM)$,
\begin{align}
  \|\sQ\ket{y}\|^2 &\ge \frac{\sum_{a, \mathsf{tag}, i} \|G_{\mathsf{tag},i}\ket{y_{a,\mathsf{tag}}}\|^2}{24 \ell_0 N (J + 1)}, \label{eq:hit}\\
  \|\Pi_{\le 13/24}\, S_{\mathrm{ext}}\| &\le \zeta. \label{eq:bad}
\end{align}

Let $J_+ = \max(1, J) \le 2^\lambda$. List recovery holds across all $2^\lambda$ salts except with probability $\epsilon_{\mathrm{lr}} = 2^\lambda \epsilon_{\mathrm{code}}$ (no union bound over $\mathsf{cm}$ is needed since the prefix of $\{r_\tau\}$ omits $\mathsf{cm}$), bounding the number of weight-crossing pairs $(c, j)$ at each query by $L_{\mathrm{cand}} = r L_{J_+}$ (Claim~\ref{cl:raw-count}). Define
\[
  C_* = \sqrt{24 \ell_0 N (J + 1)(r + J L_{\mathrm{cand}})}, \qquad
  \epsilon_{\mathrm{ext}} = \epsilon_{\mathrm{inv}} + \sqrt{\epsilon_{\mathrm{lr}}} + \sqrt{(J + 1)(r + J L_{\mathrm{cand}})}\,\epsilon_*.
\]
Uniformly over $|x| \le \lambda$, $C_* = \poly(\lambda, J)$ for polynomial $J$, and $\epsilon_{\mathrm{ext}} = 2^{-\Omega(\lambda)}$ for all $0 \le J \le 2^\lambda$ (since $\epsilon_{\mathrm{inv}} = O(r\, 2^{-4\lambda})$ and $\epsilon_{\mathrm{lr}}, \epsilon_*^2 = 2^{-\Omega(\lambda^2)}$).

\begin{lemma}[Subspace Extraction Inequality]\label{lem:dual}
For every $0 \le J \le 2^\lambda$ and every vector $\ket{y} \in \im(\sM)$,
\[
  \bigl|\braket{y}{\widehat{\alpha}}\bigr| \le C_* \|\sQ\ket{y}\| + \epsilon_{\mathrm{ext}} \|\ket{y}\|.
\]
\end{lemma}

\begin{proof}
We expand $P^*$'s final state by Claim~\ref{cl:raw-expansion} and move each suffix $U_{>a}$ onto the consistent-tag projection $\bra{y'_{J+1, \mathsf{tag}}}$ (Step~1) as $U_{>a}^\dagger$. This pairs each low-weight query commutator $[O_a, \Pi_c]\ket{\psi_{a-}}$ (Step~2) with the rewound state $\ket{y'_{a,\mathsf{tag}}}$ tested by $V_{\mathrm{ext}}$. Claim~\ref{cl:raw-count} bounds the summed squared commutator norms by $L_{\mathrm{cand}}\|\ket{\psi_{a-}}\|^2$, while the orthogonal tags $(c, j)$ of $\ket{y}$ avoid a union bound over candidates.

\proofstep{Step 1: reduction to consistent tags.}
We embed $\ket{y} \in \im(\sM)$ under $\cI_{\mathrm{db}}$ (which intertwines compressed-oracle $U_{>a}^\dagger$ with its purified-oracle counterpart, Section~\ref{sec:qrom}). Replacing $\ket{\widehat{\alpha}}$ by $\ket{\alpha}$ shifts $\braket{y}{\widehat{\alpha}}$ by at most $\epsilon_{\mathrm{inv}}\|\ket{y}\|$ by~\eqref{eq:approx}. Call a truth table of $\{r_\tau\}$ \emph{good} if Lemma~\ref{lem:lists} holds for every salt (which fails with probability at most $\epsilon_{\mathrm{lr}}$), and let $\ket{\alpha_{\mathrm{good}}}$ be the projection of $\ket{\alpha}$ onto good truth tables, so $\|\ket{\alpha} - \ket{\alpha_{\mathrm{good}}}\| \le \sqrt{\epsilon_{\mathrm{lr}}}$. Let $\ket{y'}$ be the projection of $\ket{y}$ onto the subspace where (i)~every grouped commitment register is orthogonal to $\ket{\diamond}$ and $\{r_\tau\}$ is good, and (ii)~$(d, \mathbf{k}) = (d_c, \mathbf{k}_c)$. Then $\braket{y}{\alpha_{\mathrm{good}}} = \braket{y'}{\alpha_{\mathrm{good}}}$, and since this projection commutes with $U_{>a}^\dagger, G_{\mathsf{tag},i}, Q'_{cj} P_{\mathrm{out}, c}$,
\begin{equation}\label{eq:contract}
  \sum_{a, \mathsf{tag}, i} \|G_{\mathsf{tag},i}\ket{y'_{a,\mathsf{tag}}}\|^2 \le \sum_{a, \mathsf{tag}, i} \|G_{\mathsf{tag},i}\ket{y_{a,\mathsf{tag}}}\|^2.
\end{equation}

\proofstep{Step 2: commutator expansion.}
Decompose all states orthogonally by the auxiliary sub-oracle truth table $h_{\mathrm{aux}}$, and fix $h_{\mathrm{aux}}$ satisfying~(i) (suppressed from ket notation until Step~3); this fixes $(d_c, \mathbf{k}_c)$ and restricts $\ket{y'}$ to consistent tags $\mathsf{tag} = (c, j, d_c, \mathbf{k}_c)$. Let $w_* = \lceil K + \rho n \rceil + \ell_{\max} - 1$ and let $\Pi_c$ project onto $w_c(D) \le w_*$ on the coordinate-oracle domain prefixed by $(\salt, \mathsf{cm})$ (so $\Pi_c\ket{\psi_0} = \ket{\psi_0}$ and $w_* + \ell_{\max} \le K + 2\rho n$). By Conditions~1--2 of $\sM$, we have $Q'_{cj} P_{\mathrm{out}, c}\ket{y'_{J+1, \mathsf{tag}}} = \ket{y'_{J+1, \mathsf{tag}}}$. We expand $\ket{\psi_f} = \Pi_c\ket{\psi_f} + \sum_{a=1}^J U_{>a}[O_a, \Pi_c]\ket{\psi_{a-}}$ (Claim~\ref{cl:raw-expansion}), move $Q'_{cj}$ to the left in every term, and absorb $P_{\mathrm{out}, c}$ and $U_{>a}$ into $\bra{y'_{J+1, \mathsf{tag}}}$ in the commutator terms to obtain
\begin{equation}\label{eq:tel}
  \braket{y'}{\alpha_{\mathrm{good}}}
  = \sum_{c, j} \bra{y'_{J+1, \mathsf{tag}}}\, \Pi_c P_{\mathrm{out}, c} \ket{\psi_f}
    + \sum_{a=1}^J \sum_{c, j} \bra{y'_{a, \mathsf{tag}}}\, [O_a, \Pi_c]\ket{\psi_{a-}},
\end{equation}
where every right-hand vector lies in $\im(\Pi_{\mathrm{cut}, d_c})$ (by definition of $\Pi_c$ for $a = J + 1$, and by Claim~\ref{cl:raw-count} for $a \in [J]$).

\proofstep{Step 3: list recovery and summing the terms.}
By orthogonality of $\{P_{\mathrm{out}, c}\}$, $\sum_{c,j} \|\Pi_c P_{\mathrm{out}, c}\ket{\psi_f}\|^2 \le r\|\ket{\psi_f}\|^2$; by Claim~\ref{cl:raw-count} with $\mathsf{pref}(c, j) = (\salt, \mathsf{cm})$ and $m_{\mathrm{pref}} = r$, $\sum_{c,j} \|[O_a, \Pi_c]\ket{\psi_{a-}}\|^2 \le L_{\mathrm{cand}}\|\ket{\psi_{a-}}\|^2$. We sum~\eqref{eq:tel} over all $h_{\mathrm{aux}}$ satisfying~(i) and insert $\Pi_{\mathrm{cut}, d_c}$ into each inner product (since every right-hand vector lies in $\im(\Pi_{\mathrm{cut}, d_c})$). Applying Cauchy--Schwarz with $\sum_{a, \mathsf{tag}} \|\ket{y'_{a,\mathsf{tag}}}\|^2 = (J + 1)\|\ket{y'}\|^2$ and substituting~\eqref{eq:rewind-overlap} give
\begin{equation}\label{eq:dual-yprime}
  \bigl|\braket{y'}{\alpha_{\mathrm{good}}}\bigr|
  \le \sqrt{r + J L_{\mathrm{cand}}}\, \biggl(\sqrt{J + 1}\,\epsilon_* \|\ket{y'}\| + \biggl(\sum_{a, \mathsf{tag}, i} \|G_{\mathsf{tag},i}\ket{y'_{a,\mathsf{tag}}}\|^2\biggr)^{1/2}\biggr).
\end{equation}
Applying $\|\ket{y'}\| \le \|\ket{y}\|$, \eqref{eq:contract}, \eqref{eq:hit}, and Step~1 completes the proof.
\end{proof}

\subsubsection{Adaptive Soundness and Exponential Query Bounds}\label{sec:adaptivesound}

Soundness is the case of Lemma~\ref{lem:dual} without a witness. On a no-instance, $G_{\mathrm{wit}} = 0$, so~\eqref{eq:dual-yprime} applied to $\ket{\alpha_{\mathrm{good}}}$ forces its norm to be exponentially small.

\begin{proof}[Proof of Theorem~\ref{thm:main}(2)]
Fix $x \in \mathsf{L}_{\mathrm{no}}$ with $|x| \le \lambda$, so $G_{\mathrm{wit}} = 0$ (Lemma~\ref{lem:ham}(2), Corollary~\ref{cor:compiled-gap}), and restrict $P_{\mathrm{out}, c}$ to outputs with statement $x$. Then $\ket{y'} = \ket{\alpha_{\mathrm{good}}}$ satisfies Conditions~(i)--(ii) and $Q'_{cj} P_{\mathrm{out}, c} \ket{y'_{J+1, \mathsf{tag}}} = \ket{y'_{J+1, \mathsf{tag}}}$ on each tag $\mathsf{tag} = (c, j, d_c, \mathbf{k}_c)$, so Steps~2--3 of the proof of Lemma~\ref{lem:dual} apply to $\ket{\alpha_{\mathrm{good}}}$. Since the witness terms $G_{\mathsf{tag},i}$ vanish,~\eqref{eq:dual-yprime} gives
\[
  \|\ket{\alpha_{\mathrm{good}}}\|^2 \le \sqrt{(J + 1)(r + J L_{\mathrm{cand}})}\,\epsilon_* \|\ket{\alpha_{\mathrm{good}}}\|,
\]
and hence $\|\ket{\alpha_{\mathrm{good}}}\| \le \sqrt{(J + 1)(r + J L_{\mathrm{cand}})}\,\epsilon_*$.

Since $\ket{\alpha_{\mathrm{good}}}$ is orthogonal to $\ket{\alpha} - \ket{\alpha_{\mathrm{good}}}$, combining $\|\ket{\alpha} - \ket{\alpha_{\mathrm{good}}}\|^2 \le \epsilon_{\mathrm{lr}}$ with Theorem~\ref{thm:energy-test}(3) or Theorem~\ref{thm:violation}(3) gives
\[
  \|\ket{\alpha}\|^2 \le \epsilon_{\mathrm{lr}} + (J + 1)(r + J L_{\mathrm{cand}})\,\epsilon_*^2 = 2^{-\Omega(\lambda^2)}.
\]
Summing over the at most $2^{\lambda + 1}$ no-instances $x \in \mathsf{L}_{\mathrm{no}}$ ($|x| \le \lambda$) and adding $\epsilon_{\mathrm{mpc}}(J)$ (Lemma~\ref{lem:nopad}) once proves Theorem~\ref{thm:main}(2).
\end{proof}

\begin{remark}[Exponential Query Bounds for Protocol~\ref{proto:nizk}]\label{cor:exp}
Adaptive soundness (Theorem~\ref{thm:main}(2)) and single-proof zero knowledge (Lemma~\ref{lem:zk}) extend to $2^{\lambda/8}$ queries ($J_{\mathrm{pre}}, J_{\mathrm{post}} \le 2^{\lambda/8}$ for zero knowledge) with error $2^{-\Omega(\lambda)}$ (plus $p_{\mathrm{abort}}$ for zero knowledge). At this query bound, all error terms from the code and codeword sampler remain $2^{-\Omega(\lambda^2)}$, while the Fiat--Shamir term of Lemma~\ref{lem:nopad} and the reprogramming error both remain $2^{-\Omega(\lambda)}$.
\end{remark}

\subsubsection{Quantum Rewinding}\label{sec:amplify}

Algorithm~\ref{alg:ext} specifies our witness extractor. On outcome $\sM$ of Step~1, the subnormalized state is $\ket{\widehat{\alpha}} \in \im(\sM)$. Each reflection $2\sM - I$ is implemented from $\sM$ without re-running $P^*$ or consuming further copies of $\sigma_{\mathrm{adv}}$.

\begin{qalgorithm}{Witness Extractor $\Ext$}{alg:ext}
\protoinput{Input}{A single copy of the initial state $\sigma_{\mathrm{adv}}$ of $P^*$, black-box access to its inter-query unitaries, their inverses, and their controlled versions, and an attempt bound $N_{\mathrm{att}} \ge 1$.}
\begin{enumerate}
  \item \emph{Preparation.} Run $P^*$ coherently against the compressed oracle, copy $c$, reversibly compute $d_c$ (Theorem~\ref{thm:code-sampler}(1)), $\mathbf{k}_c$ (Lemma~\ref{lem:lookup}), and the least valid repetition $j \in [r]$ (or $\bot$ if none exists), and measure $\{\sM, I - \sM\}$. On outcome $I - \sM$, output $\bot$ and halt.
  \item \emph{Extraction attempts.} For $t = 1, \dots, N_{\mathrm{att}}$, apply $V_{\mathrm{ext}}$ (Algorithm~\ref{alg:vext}) and measure $\{P_{\mathrm{succ}}, I - P_{\mathrm{succ}}\}$:
  \begin{itemize}
    \item On success ($P_{\mathrm{succ}}$), output the extracted witness register and halt (if the original $\QMA$ verifier uses complex gates, first measure the conjugation qubit in $\{\ket{-Y}, \ket{+Y}\}$ and output the conjugation bit as in Section~\ref{sec:real-circuits}).
    \item On failure ($I - P_{\mathrm{succ}}$) with $t < N_{\mathrm{att}}$, apply $V_{\mathrm{ext}}^\dagger$, apply $2\sM - I$, and proceed to attempt $t + 1$.
  \end{itemize}
  \item \emph{Failure.} If all $N_{\mathrm{att}}$ attempts fail, output $\bot$.
\end{enumerate}
\protoinput{Output}{The extracted witness register (with a conjugation bit when the original $\QMA$ verifier uses complex gates), or $\bot$.}
\end{qalgorithm}

Set $\sB = \sM\sQ\sM$. Although one attempt succeeds with probability $\|\sQ\ket{\widehat{\alpha}}\|^2 \ge p^2/C_*^2 - \negl(\lambda)$, this alone does not control the expected runtime. Without an attempt bound, a $\sB$-eigenstate of eigenvalue $0 < \mu < 1$ requires $1 + 1/(4\mu)$ attempts in expectation, so small weight on an exponentially small eigenvalue can make the expected runtime superpolynomial (compare~\cite{VZ,KKR}). However, Lemma~\ref{lem:dual} holds for every $\ket{y} \in \im(\sM)$, not just $\ket{\widehat{\alpha}}$. Evaluating it at $\ket{y} = h_{N_{\mathrm{att}}}(\sB)\ket{\widehat{\alpha}}$, where $h_{N_{\mathrm{att}}}(\mu)$ is the expected number of attempts on eigenvalue $\mu$ up to cap $N_{\mathrm{att}}$, makes $\braket{y}{\widehat{\alpha}}$ equal to the expected number of attempts $\bar{t}$ and bounds it by $O(C_*\sqrt{\bar{t}})$ plus a negligible error. Hence $\bar{t} = O(C_*^2)$ independently of $p$, and all $N_{\mathrm{att}}$ attempts fail with probability at most $\bar{t}/N_{\mathrm{att}}$.

Write $p_0 = \|\ket{\widehat{\alpha}}\|^2 \ge p - \negl(\lambda)$ (for polynomial $J$, by~\eqref{eq:approx}) with $C_* \ge 1$. All probabilities and expectations below are over the full run of Algorithm~\ref{alg:ext} (including the $1 - p_0$ branch where Step~1 outputs $I - \sM$ with zero attempts). By Lemma~\ref{lem:dual} and~\eqref{eq:bad}, the vector $\ket{\phi} = \ket{\widehat{\alpha}} \in \im(\sM)$ satisfies
\begin{equation}\label{amp:dual}
  \bigl|\braket{y}{\phi}\bigr| \le C_* \|\sQ\ket{y}\| + \epsilon_{\mathrm{ext}} \|\ket{y}\| \quad (\forall\, \ket{y} \in \im(\sM)), \qquad
  \|\Pi_{\le 13/24}\, S_{\mathrm{ext}}\| \le \zeta.
\end{equation}

\begin{lemma}[Quantum Rewinding from a Subspace Inequality]\label{lem:rewind}
If Step~1 of Algorithm~\ref{alg:ext} produces a subnormalized state $\ket{\phi} \in \im(\sM)$ with $\|\ket{\phi}\|^2 = p_0$ satisfying~\eqref{amp:dual}, then Step~2 with attempt bound $N_{\mathrm{att}} \ge 1$ satisfies:
\begin{align}
  \E[\text{number of attempts}] &\le \frac{5}{2} C_*^2 + 2 N_{\mathrm{att}} \epsilon_{\mathrm{ext}}^2, \label{amp:time}\\
  \Pr[\text{success within } N_{\mathrm{att}} \text{ attempts}] &\ge p_0 - \frac{5 C_*^2}{2 N_{\mathrm{att}}} - 2\epsilon_{\mathrm{ext}}^2, \label{amp:success}
\end{align}
and the subnormalized output state $\sigma_{\mathrm{ext}}$, summed over all successful attempts, has projected trace $\Tr(\Pi_{\le 13/24}\,\sigma_{\mathrm{ext}}) \le 4 N_{\mathrm{att}} \zeta^2$.
\end{lemma}

\begin{proof}
By Jordan's lemma for the alternating projectors $(\sM, \sQ)$~\cite{MW,Wat09,CMSZ}, on each eigenvector $\ket{v} \in \im(\sM)$ of $\sB = \sM\sQ\sM = S_{\mathrm{ext}}^\dagger S_{\mathrm{ext}}$ with eigenvalue $\mu \in [0, 1]$, the vector $(I - \sQ)\ket{v}$ is an eigenvector of $(I - \sQ)(2\sM - I)(I - \sQ)$ with eigenvalue $1 - 2\mu$, so first succeeding at attempt $t \ge 1$ produces the subnormalized state
\begin{equation}\label{amp:hit}
  S_{\mathrm{ext}}\, g_t(\sB)\ket{\phi}, \qquad g_1(\mu) = 1, \qquad g_t(\mu) = 2(1 - \mu)(1 - 2\mu)^{t-2} \quad (t \ge 2),
\end{equation}
with $|g_t(\mu)| \le 2$, and $t$ consecutive failures occur with probability $f_t(\mu) = (1 - \mu)(1 - 2\mu)^{2(t-1)}$ ($f_0(\mu) = 1$). Thus the expected number of attempts is $\bar{t} = \bra{\phi} h_{N_{\mathrm{att}}}(\sB)\ket{\phi}$ where $h_{N_{\mathrm{att}}}(\mu) = \sum_{t=0}^{N_{\mathrm{att}}-1} f_t(\mu) \le \min(N_{\mathrm{att}},\, 1 + 1/(4\mu))$ satisfies
\begin{equation}\label{amp:stats}
  h_{N_{\mathrm{att}}}(\mu) \le N_{\mathrm{att}}, \qquad \mu h_{N_{\mathrm{att}}}(\mu) \le \frac{5}{4}, \qquad N_{\mathrm{att}} f_{N_{\mathrm{att}}}(\mu) \le h_{N_{\mathrm{att}}}(\mu) \qquad (\forall\, \mu \in [0, 1]).
\end{equation}

Next, we evaluate~\eqref{amp:dual} at $\ket{y} = h_{N_{\mathrm{att}}}(\sB)\ket{\phi} \in \im(\sM)$. By~\eqref{amp:stats}, $\braket{y}{\phi} = \bar{t}$, $\|\sQ\ket{y}\|^2 = \bra{y}\sB\ket{y} \le \frac{5}{4}\bar{t}$, and $\|\ket{y}\|^2 \le N_{\mathrm{att}}\bar{t}$, so $\bar{t} \le C_*\sqrt{5\bar{t}/4} + \epsilon_{\mathrm{ext}}\sqrt{N_{\mathrm{att}}\bar{t}}$. Thus $\sqrt{\bar{t}} \le C_*\sqrt{5/4} + \epsilon_{\mathrm{ext}}\sqrt{N_{\mathrm{att}}}$, and squaring with $(s_1 + s_2)^2 \le 2s_1^2 + 2s_2^2$ gives~\eqref{amp:time}. By~\eqref{amp:stats}, the probability that Step~1 succeeds yet all $N_{\mathrm{att}}$ attempts fail is $\bra{\phi}f_{N_{\mathrm{att}}}(\sB)\ket{\phi} \le \bar{t}/N_{\mathrm{att}}$, proving~\eqref{amp:success}. Finally, by~\eqref{amp:dual} and~\eqref{amp:hit} ($|g_t| \le 2$), the projected trace on $\Pi_{\le 13/24}$ across all $N_{\mathrm{att}}$ attempts satisfies
\[
  \Tr(\Pi_{\le 13/24}\,\sigma_{\mathrm{ext}}) = \sum_{t=1}^{N_{\mathrm{att}}} \|\Pi_{\le 13/24} S_{\mathrm{ext}} g_t(\sB)\ket{\phi}\|^2 \le 4N_{\mathrm{att}}\zeta^2. \qedhere
\]
\end{proof}

\begin{proof}[Proof of Theorem~\ref{thm:main}(4)]
Set $N_{\mathrm{att}} = 2^{\lceil\sqrt{\lambda}\rceil}$ in Algorithm~\ref{alg:ext}; then $C_*^2/N_{\mathrm{att}}$, $N_{\mathrm{att}}\epsilon_{\mathrm{ext}}^2$, and $N_{\mathrm{att}}\zeta^2$ are all negligible, and since each gate is synthesized to accuracy $2^{-\lambda^2}$ (Remark~\ref{rem:impl}), gate-synthesis error across at most $N_{\mathrm{att}} = 2^{\lceil\sqrt{\lambda}\rceil}$ attempts remains negligible. Lemmas~\ref{lem:rewind} and~\ref{lem:filter}(4) then give expected polynomial time ($\le \frac{5}{2}C_*^2 + \negl(\lambda)$ attempts), acceptance probability at least $p - \negl(\lambda)$ under $R_x$, and $\Tr(\Pi_{\le 13/24}\,\sigma_{\mathrm{ext}}) = \negl(\lambda)$, completing Theorem~\ref{thm:main}.
\end{proof}

\begin{corollary}[One-Shot and Truncated Extraction]\label{cor:extract-regimes}
Under the hypotheses of Theorem~\ref{thm:main}(4), with $C_* = \poly(\lambda, J)$ from Lemma~\ref{lem:dual}, running Algorithm~\ref{alg:ext} with a smaller attempt bound $N_{\mathrm{att}}$ (producing subnormalized output state $\sigma_{\mathrm{ext}}$ on non-aborting runs) gives two strict-time regimes (strict polynomial time when $1/\delta = \poly(\lambda)$):
\begin{enumerate}
  \item \textbf{Truncated extraction.} For any $\delta \in (0, 1)$ with $\delta \ge 2^{-\lambda}$, setting $N_{\mathrm{att}} = O(C_*^2 / \delta)$ runs in strict time $\poly(\lambda, |P^*|, 1/\delta)$, achieves acceptance probability at least $p - \delta - \negl(\lambda)$ under $R_x$, and satisfies $\Tr(\Pi_{\le 13/24}\,\sigma_{\mathrm{ext}}) = \negl(\lambda)$.
  \item \textbf{One-shot extraction ($N_{\mathrm{att}} = 1$).} Setting $N_{\mathrm{att}} = 1$ runs in strict polynomial time, achieves acceptance probability at least $p^2/C_*^2 - \negl(\lambda)$ under $R_x$, and satisfies $\Tr(\Pi_{\le 13/24}\,\sigma_{\mathrm{ext}}) = \negl(\lambda)$.
\end{enumerate}
\end{corollary}

\begin{proof}
Item~(1) sets $N_{\mathrm{att}} = \lceil 5C_*^2/(2\delta) \rceil$ in Lemmas~\ref{lem:rewind} and~\ref{lem:filter}(4). For item~(2), evaluating Lemma~\ref{lem:dual} at $\ket{y} = \ket{\widehat{\alpha}}$ gives $\|\sQ\ket{\widehat{\alpha}}\| \ge \max(0,\, p_0 - \epsilon_{\mathrm{ext}}\sqrt{p_0})/C_*$; squaring and applying~\eqref{eq:approx}, \eqref{eq:bad}, Lemma~\ref{lem:filter}(4), and Remark~\ref{rem:impl} give both bounds (with $\Tr(\Pi_{\le 13/24}\,\sigma_{\mathrm{ext}}) \le \zeta^2 + \poly(\lambda)\, 2^{-\lambda^2} = \negl(\lambda)$).
\end{proof}

\subsubsection{Adaptive Statements and Witness Quality}\label{sec:adaptive}

For the applications in Section~\ref{sec:applications}, we next extend extraction to adaptively chosen statements (preserving an entangled reference) and tighten the witness threshold.

\begin{proposition}[Adaptive Statement Extraction]\label{prop:adaptive}
Let $P^*$ be a polynomial-size prover outputting $(x, \pi)$ with $|x| \le \lambda$, whose initial state and external reference $\cR$ are jointly independent of $\cO$. Write $\sigma_{\mathrm{acc}}$ for the subnormalized joint state of $c = (x, \salt, \mathsf{cm}, M)$ and $\cR$ on accepting branches. There exists an expected polynomial-time quantum extractor (with the access of Definition~\ref{def:ext}) using one copy of $P^*$'s initial state that outputs either $\bot$ or $c$ together with a witness register for $x$ such that:
\begin{enumerate}
  \item On successful runs, the subnormalized reduced state on $(c, \cR)$ lies within $\negl(\lambda)$ in trace norm of $\sigma_{\mathrm{acc}}$.
  \item The probability that the extractor succeeds and $R_x$ rejects the extracted witness is $\negl(\lambda)$.
\end{enumerate}
\end{proposition}

\begin{proof}
The proof follows Theorem~\ref{thm:main}(4) with three changes:
\begin{itemize}
  \item \emph{Appending public verification.} We coherently append $V^{\cO}$ to $P^*$ (absorbing its queries into $J$) and require the verification output bit to equal~$1$ in the definition of $P_{\mathrm{out}, c}$ for $c = (x, \salt, \mathsf{cm}, M)$. By Lemma~\ref{lem:nopad} and~\eqref{eq:approx}, the $(c, \cR)$-marginal of $\ket{\widehat{\alpha}}$ lies within $\negl(\lambda)$ in trace norm of $\sigma_{\mathrm{acc}}$.
  \item \emph{Uniform workspace and list recovery across $x$.} We pad grouped commitment entries to $\max_{|x|\le \lambda} \ell_{\mathrm{com}}(x)$ bits (Section~\ref{sec:qrom}) and take a union bound over all $(x, \salt)$. Since each query input lies in the coordinate-oracle domain of at most one prefix $(x, \salt, \mathsf{cm})$, Claim~\ref{cl:raw-count} holds with
  \[
    \epsilon_{\mathrm{lr}} = 2^{2\lambda + 1} \max_{|x| \le \lambda} \epsilon_{\mathrm{code}}(x), \qquad
    L_{\mathrm{cand}} = r \max_{|x| \le \lambda} L_{J_+}(x),
  \]
  giving Lemma~\ref{lem:dual} with polynomial $C_*$ and $\epsilon_{\mathrm{ext}} = 2^{-\Omega(\lambda)}$, so~\eqref{amp:time} bounds expected attempts.
  \item \emph{Marginal preservation and blockwise witness quality.} Once Step~1 prepares $\ket{\widehat{\alpha}} \in \im(\sM)$, Steps~2--3 read the classical candidate $c$ only in the computational basis and act trivially on $\cR$. Summing over all loop outcomes therefore preserves the $(c, \cR)$-marginal, and discarding the branch in which all $N_{\mathrm{att}}$ attempts fail changes the state by only $\negl(\lambda)$ in trace norm by~\eqref{amp:success} at $N_{\mathrm{att}} = 2^{\lceil\sqrt{\lambda}\rceil}$, proving item~(1). Since $V_{\mathrm{ext}}$, $\sM$, and $P_{\mathrm{succ}}$ are block-diagonal in $\mathsf{tag}$, \eqref{eq:bad} holds blockwise for
\[
  \widehat{\Pi} = \sum_{\mathsf{tag}} \proj{\mathsf{tag}} \otimes \Pi_{\le 13/24}(E_{x(\mathsf{tag})}),
\]
so Lemmas~\ref{lem:rewind} and~\ref{lem:filter}(4) give item~(2) (where measuring the conjugation qubit preserves the acceptance probability under $R_x$, as in Section~\ref{sec:real-circuits}). \qedhere
\end{itemize}
\end{proof}

\begin{corollary}[Tightening the Witness Threshold]\label{cor:slack}
Let $\Delta(\lambda) \in (0, 1/8]$ be any rational-valued function computable in time $\poly(\lambda)$ with $\Delta(\lambda) \ge 1/\poly(\lambda)$. There is a choice of public parameters preserving the $2/3$ honest witness threshold and all asymptotic guarantees of Theorem~\ref{thm:main}, under which the expected polynomial-time extractor outputs a subnormalized witness state $\sigma_{\mathrm{ext}}$ achieving
\[
  \Pr\bigl[V_x \text{ accepts the extracted register}\bigr] \ge \Bigl(\frac{2}{3} - \Delta\Bigr) p - \negl(\lambda),
\]
and satisfying $\Tr\bigl(\Pi_{\le 2/3 - \Delta}(E_x)\,\sigma_{\mathrm{ext}}\bigr) = \negl(\lambda)$.
\end{corollary}

\begin{proof}
We keep $c_0 = 2/3$ and replace the five thresholds $(3/5,\, 7/12,\, 9/16,\, 13/24,\, 25/48)$ of Sections~\ref{sec:clock} and~\ref{sec:filter} by
\[
  \Bigl(c_0 - \frac{\Delta}{4},\; c_0 - \frac{2\Delta}{4},\; c_0 - \frac{3\Delta}{4},\; c_0 - \Delta,\; c_0 - \frac{5\Delta}{4}\Bigr).
\]
Since $\Delta \le 1/8$, every adjacent threshold gap (including the gap above $1/3$) is at least $\Delta/4$. We rescale the filter repetitions to an even integer $r_{\mathrm{fil}} = \Theta(\lambda^2/\Delta^2)$ and the number of parallel repetitions of $V_x$ in $C_x = C_{x, \ell_0}$ to a power of two $\ell_0 = \Theta(\Delta^{-2}\log(|V_x|/\Delta))$, so that the updated Hoeffding tail bounds for Lemma~\ref{lem:filter}, \eqref{eq:ell0} (now $e^{-\Delta^2\ell_0/8} \le c_{\mathrm{amp}}/(T_0 + 1)^3$, where $T_0 = T(\ell_0)$ is the gate count of $C_x$), and~\eqref{eq:slots} continue to hold.

For the local-term test, $\Pi_{\ge 1/2} = \Pi_{\ge 1/2}(E_{C_x})$ uses the updated $C_x$ with the same threshold $1/2$, keeping $T = \Theta(T_0)$ and $p_{\mathrm{hon}} \le \gamma_{\mathrm{pass}}/128$ (Remark~\ref{ex6:variants}). All remaining proofs carry over unchanged, and $E_x \succeq (c_0 - \Delta)\bigl(I - \Pi_{\le c_0 - \Delta}(E_x)\bigr)$ gives the stated bound.
\end{proof}
\par

\subsection{Strict Polynomial-Time Extraction}\label{sec:strict}

Truncating the expected polynomial-time extractor of Theorem~\ref{thm:main}(4) incurs an inverse-polynomial knowledge error $\delta$ and $1/\delta$ runtime scaling (Corollary~\ref{cor:extract-regimes}), since one-shot extraction guarantees only quadratic success probability $p^2/C_*^2 - \negl(\lambda)$. We eliminate this error for fixed statements by adding one \emph{full-copy oracle bit} to each encoded copy (Protocol~\ref{proto:anchored}).

With these extra bits, we achieve strict polynomial-time extraction with negligible knowledge error (Theorem~\ref{thm:strict}) in two steps. First, a one-shot straight-line (non-rewinding) extraction pass has success POVM element $E_{\mathrm{succ}}$ satisfying the linear operator inequality $E_{\mathrm{acc}} \preceq C_{\mathrm{fw}}\, E_{\mathrm{succ}} + \negl(\lambda)\, I$ on $P^*$'s initial-state space $\mathcal{H}$, where $E_{\mathrm{acc}}$ is $P^*$'s public-verification acceptance POVM element (Theorem~\ref{thm:strict-forward}). Second, by coherent Marriott--Watrous value estimation~\cite{MW,Zha20,CMSZ}, we amplify this straight-line pass to success probability $p - \negl(\lambda)$ in $O(C_{\mathrm{fw}}\lambda)$ calls to the straight-line pass and its inverse and $\poly(C_{\mathrm{fw}}, \lambda)$ calls to $P^*$ (Theorem~\ref{thm:strict-amp}).

\paragraph{The full-copy oracle bit.}
In Protocol~\ref{proto:anchored}, we augment the four-qubit trine encoding and energy test (Sections~\ref{sec:encoding} and~\ref{sec:threebit}) by adding one \emph{full-copy oracle bit} for each encoded copy, queried on the ordered tuple of all $\ell_{\mathrm{full}} = 2m$ code symbols of that copy. The honest prover prepends an auxiliary $\ket{0}$ qubit to each copy, and the extended predicate $A'$ additionally checks that each copy's corresponding unmasked bit in $z(M) \oplus k_{\mathrm{mask}}$ equals~$0$. Whenever a copy's full-copy oracle bit has Hadamard-basis value~$1$ (which occurs with probability $1/2$ on $\ket{0}$), the copy receives full sum-rank weight $2m$ regardless of its $4m$ remaining coordinate bits, because the full-copy oracle input contains every symbol of the copy. Adding this bit gives the \emph{extended energy test} (Lemma~\ref{lem:strict-gap}). We adjust the number of copies from $N = \Theta(\lambda^2/(m\rho^2))$ to $N = \Theta(\lambda^2/(\rho')^2)$ with $\rho' = \rho/2$ (Remark~\ref{rem:strict-copy-count}).

\begin{protocol}{Classically Verifiable $\NIZK$ Argument for $\QMA$ with a Full-Copy Oracle Bit}{proto:anchored}
\protoinput{Common input, private input, and oracle}{As in Protocol~\ref{proto:nizk} for the trine energy test, with the extended domains and parameters ($\nu = 4n + N$, $\rho' = \rho/2$, predicate $A'$) of Appendices~\ref{app:strict-fourier} and~\ref{app:strict-protocol}.}
\protoparty{Prover $P^{\cO}(1^\lambda, x, \sigma^{\otimes N\ell_0})$ and verifier $V^{\cO}(1^\lambda, x, \pi)$}
Identical to Protocol~\ref{proto:nizk} (using strings in $\bits^\nu$ and predicate $A'$ in $\cC_z$), except that in Step~2 the prover prepends one auxiliary $\ket{0}$ qubit to each encoded copy, runs Algorithm~\ref{alg:coherent} for the extended trine query pattern (using the phase-state preparation of Lemma~\ref{se-b:prep}), and aborts if $A'(z(M) \oplus k_{\mathrm{mask}}) = 0$.
\end{protocol}

\begin{theorem}[Strict Polynomial-Time Extraction]\label{thm:strict}
Let $\mathsf{L} \in \QMA$. Protocol~\ref{proto:anchored} is a publicly verifiable non-interactive classical argument for $\mathsf{L}$ in the $\QROM$ (Definition~\ref{def:arg}) satisfying items~(1)--(3) of Theorem~\ref{thm:main}. Moreover, fix any $x \in \bits^{\le \lambda}$ and any polynomial-size prover $P^*$ with oracle-independent initial state accepted on $x$ with probability $p$ (averaged over $\cO$). There is a quantum extractor with the access of Definition~\ref{def:ext}, running in time bounded by a fixed polynomial in $\lambda$ and $|P^*|$, whose subnormalized output state $\sigma_{\mathrm{ext}}$ is accepted by $R_x$ with probability at least $p - \negl(\lambda)$ and satisfies $\Tr\bigl(\Pi_{\le 13/24}(E_x)\,\sigma_{\mathrm{ext}}\bigr) = \negl(\lambda)$. The extractor circuit and its error bounds are independent of $P^*$'s initial state and require no lower bound on $p$.
\end{theorem}

Completeness and zero knowledge carry over from Protocol~\ref{proto:nizk} (Appendix~\ref{app:strict-oracle}). Adaptive soundness is proved in Appendix~\ref{se-c:adaptive}, and extraction in Appendices~\ref{app:strict-forward} and~\ref{app:strict-amp}.

As before, $V_x$ accepts the extracted register with probability at least $\frac{13}{24}\,p - \negl(\lambda)$, and when the underlying $\QMA$ verifier uses complex gates, the extractor also outputs the conjugation bit (Section~\ref{sec:real-circuits}). Since this strict polynomial-time extractor is designed for a fixed statement $x$ (and does not preserve an entangled reference alongside an adaptively chosen statement), we use the expected polynomial-time extractor of Section~\ref{sec:extraction} for Proposition~\ref{prop:adaptive} and Section~\ref{sec:applications}.

We now state the two main theorems (proved in Appendix~\ref{app:strict}). On initial-state space $\mathcal{H}$, let $E_{\mathrm{acc}}$ be $P^*$'s acceptance POVM element for public verification on $x$ (Appendix~\ref{app:strict-oracle}), and let $V_{\mathrm{fw}}$ be the straight-line (non-rewinding) extraction circuit of Algorithm~\ref{se-c:alg-fw}, with ancilla-initialization isometry $J_{\mathrm{fw}}$ and success projector $P_{\mathrm{succ}}$; set $S_{\mathrm{fw}} = P_{\mathrm{succ}} V_{\mathrm{fw}} J_{\mathrm{fw}}$ and $E_{\mathrm{succ}} = S_{\mathrm{fw}}^\dagger S_{\mathrm{fw}}$. In one shot, we run $P^*$ up to a uniform stopping point $a \in \{1, \dots, J + 1\}$, select a uniform nonzero full-copy entry $e$ for $(\lambda, x)$ from the compressed-oracle database (Appendix~\ref{app:strict-forward}), recover a committed mask, and decode and filter copy $i(e)$ without knowing $M$. The full-copy oracle bit overcomes two obstacles:
\begin{enumerate}
  \item \textbf{Locating a copy without $M$.} Stopping $P^*$ at a random query $a$ leaves no matrix $M$ to decode, and running list recovery coherently would disturb the copy's $4m$ coordinate-oracle entries. The oracle input of a nonzero full-copy entry $e$ specifies $(\salt, \mathsf{cm})$, the copy index $i(e)$, and all $2m$ symbols of copy $i(e)$, which determine that copy's $4m$ coordinate-oracle inputs $d(e)$.
  \item \textbf{Decoupling the witness projector from the candidate.} Expanding $P^*$'s acceptance probability over the queries at which a candidate's sum-rank weight crosses the weight cutoff places each copy's witness projector to the left of a candidate-dependent query commutator (analogous to $[O_a, \Pi_c]$). To apply list recovery across candidates, the commutator must sit on the outside. By Lemma~\ref{lem:strict-saturation}, the two operators commute whenever the copy's full-copy entry is nonzero and untouched by that query, since a nonzero full-copy entry fixes the copy's weight at $2m$ independently of its $4m$ coordinate-oracle entries.
\end{enumerate}

\begin{theorem}[One-Shot Straight-Line Extraction]\label{thm:strict-forward}
Let $J$ be a polynomial query bound, let $x \in \bits^{\le \lambda}$, and let $P^*$ be a $J$-query quantum prover on input $x$ with arbitrary computation between queries and initial state independent of $\cO$. Let $\mathcal{H}$, $E_{\mathrm{acc}}$, $S_{\mathrm{fw}}$, and $E_{\mathrm{succ}}$ be as above. For all sufficiently large $\lambda$, there exist an efficiently computable parameter $C_{\mathrm{fw}} = \poly(\lambda, J)$ and $\epsilon_{\mathrm{lin}} = 2^{-\Omega(\lambda)}$ (given explicitly in Appendix~\ref{app:strict-forward}), depending only on $(\lambda, x, J)$ with asymptotic bounds uniform over $|x| \le \lambda$, such that:
\begin{enumerate}
  \item on the initial-state space $\mathcal{H}$,
  \begin{equation}\label{se-c:linear}
    E_{\mathrm{acc}} \preceq C_{\mathrm{fw}}\, E_{\mathrm{succ}} + \epsilon_{\mathrm{lin}}\, I;
  \end{equation}
  \item the extraction map satisfies $\|\Pi_{\le 13/24}\, S_{\mathrm{fw}}\| \le \zeta$ (with $\Pi_{\le 13/24}$ acting on the output witness register), where $\zeta = e^{-\Omega(\lambda^2)}$ is the filter error of Lemma~\ref{lem:filter}.
\end{enumerate}
\end{theorem}

\begin{theorem}[Strict-Time Quantum Amplification]\label{thm:strict-amp}
Let $V_{\mathrm{acc}}$ and $V_{\mathrm{fw}}$ be unitary circuits (with inverses available) acting on an initial-state space $\mathcal{H}$ together with ancillas initialized by isometries $J_{\mathrm{acc}}$ and $J_{\mathrm{fw}}$, with output projectors $\Pi_{\mathrm{acc}}$ and $P_{\mathrm{succ}}$, inducing
\[
  E_{\mathrm{acc}} = J_{\mathrm{acc}}^\dagger V_{\mathrm{acc}}^\dagger \Pi_{\mathrm{acc}} V_{\mathrm{acc}} J_{\mathrm{acc}}, \qquad
  S_{\mathrm{fw}} = P_{\mathrm{succ}} V_{\mathrm{fw}} J_{\mathrm{fw}}, \qquad
  E_{\mathrm{succ}} = S_{\mathrm{fw}}^\dagger S_{\mathrm{fw}}.
\]
Suppose an output projector $\Pi_{\mathrm{low}}$ and parameters $C_{\mathrm{fw}} \ge 1$ and $\epsilon_0, \zeta \ge 0$ satisfy
\begin{equation}\label{se-c:amp-hyp}
  E_{\mathrm{succ}} \succeq E_{\mathrm{acc}}/C_{\mathrm{fw}} - \epsilon_0 I, \qquad
  \|\Pi_{\mathrm{low}}\, S_{\mathrm{fw}}\| \le \zeta .
\end{equation}
For every $\lambda \ge 1$, there is a quantum circuit (depending on $V_{\mathrm{acc}}$ and $V_{\mathrm{fw}}$ only through black-box calls, and otherwise only on $C_{\mathrm{fw}}$ and $\lambda$) that takes a single copy of any initial state $\sigma$ on $\mathcal{H}$ and satisfies:
\begin{enumerate}
  \item \textbf{Number of calls.} The circuit makes $O(C_{\mathrm{fw}}^3 \lambda^4)$ calls to $V_{\mathrm{acc}}$ and $V_{\mathrm{acc}}^\dagger$, and $O(C_{\mathrm{fw}} \lambda)$ calls to $V_{\mathrm{fw}}$ and $V_{\mathrm{fw}}^\dagger$.
  \item \textbf{Success and output quality.} Letting $\sigma_{\mathrm{succ}}$ denote the subnormalized output state restricted to successful runs and $\epsilon_{\mathrm{amp}} = O(C_{\mathrm{fw}} \lambda \epsilon_0) + C_{\mathrm{fw}} \cdot 2^{-\Omega(\lambda)}$,
  \begin{align}
    \Pr[\text{success}] &\ge \Tr(E_{\mathrm{acc}}\sigma) - \epsilon_{\mathrm{amp}}, \label{se-c:amp-success}\\
    \Tr(\Pi_{\mathrm{low}}\, \sigma_{\mathrm{succ}}) &\le O(C_{\mathrm{fw}} \lambda \zeta^2). \label{se-c:amp-leak}
  \end{align}
\end{enumerate}
\end{theorem}

Combining Theorems~\ref{thm:strict-forward} and~\ref{thm:strict-amp} with $\Pi_{\mathrm{low}} = \Pi_{\le 13/24}$ and $\epsilon_0 = \epsilon_{\mathrm{lin}}/C_{\mathrm{fw}}$ gives Theorem~\ref{thm:strict} (Appendix~\ref{app:strict-finish}).

\paragraph{Strict-time amplification without commutativity.}
Ordinary alternating reflections for $E_{\mathrm{succ}}$ fail here because $E_{\mathrm{acc}}$ and $E_{\mathrm{succ}}$ need not commute: a reflection after a failed attempt can rotate high-acceptance states into eigenspaces where the eigenvalues of $E_{\mathrm{acc}}$ are very small and~\eqref{se-c:amp-hyp} becomes vacuous. Two ideas resolve this across $N_{\mathrm{att}} = O(C_{\mathrm{fw}}\lambda)$ outer amplification attempts rewinding $V_{\mathrm{fw}}$ and $V_{\mathrm{acc}}$ (Appendix~\ref{app:strict-amp}):
\begin{itemize}
  \item \emph{Coherent value estimation on the high-acceptance subspace ($E_{\mathrm{acc}} > 1/2$).} Each attempt first runs coherent Marriott--Watrous value estimation of $E_{\mathrm{acc}}$ at resolution $\delta = \Theta(1/N_{\mathrm{att}})$ (recording $O(N_{\mathrm{att}}^2\lambda)$ alternating measurement outcomes without thresholding on them), and then runs $V_{\mathrm{fw}}$. The attempt succeeds if the final measurement resets $V_{\mathrm{acc}}$'s ancillas to $\ket{0 \cdots 0}$ (the $P_0 = J_{\mathrm{acc}} J_{\mathrm{acc}}^\dagger$ check), $V_{\mathrm{fw}}$ succeeds ($P_{\mathrm{succ}}$), and an independent fair-coin qubit is~$1$ (keeping the single-attempt success operator at most $I/2$). Since eigenstates of $E_{\mathrm{acc}}$ whose eigenvalues differ by more than $2\delta$ produce nearly orthogonal outcome registers, tracing out those unmeasured outcome bits suppresses transitions across eigenvalue gaps larger than $2\delta$: each reflection after a failed attempt shifts the eigenvalue of $E_{\mathrm{acc}}$ by at most $2\delta$, up to negligible error. Starting in the subspace $E_{\mathrm{acc}} > 1/2$, setting $\delta = O(1/N_{\mathrm{att}})$ keeps the state inside the subspace $E_{\mathrm{acc}} \ge 1/4$ across all $N_{\mathrm{att}} - 1$ reflections (up to negligible error), where~\eqref{se-c:amp-hyp} guarantees that each attempt succeeds with probability at least $\Omega(1/C_{\mathrm{fw}}) - \epsilon_0/2$.
  \item \emph{Matrix-inversion bound on the low-acceptance subspace ($E_{\mathrm{acc}} \le 1/2$).} On the low-acceptance subspace, we do not need to track how the $E_{\mathrm{acc}}$-eigenvalue evolves across iterations. Writing $B_{\mathrm{att}}$ for the success POVM element of a single attempt, the POVM element for failing in all $N_{\mathrm{att}}$ attempts is at most $(I + \Omega(N_{\mathrm{att}})\, B_{\mathrm{att}})^{-1}$. Since matrix inversion reverses the Loewner order on positive definite operators,~\eqref{se-c:amp-hyp} implies
  \[
    \bigl(I + \Omega(N_{\mathrm{att}})\, B_{\mathrm{att}}\bigr)^{-1} \preceq (I + 2E_{\mathrm{acc}})^{-1} + O(N_{\mathrm{att}}\epsilon_0)\, I.
  \]
  On the subspace $E_{\mathrm{acc}} \le 1/2$, we have $(1 + 2\mu)^{-1} \le 1 - \mu$, which bounds the failure probability on any unit vector $\ket{v_-}$ in that subspace by $\bra{v_-}(I - E_{\mathrm{acc}})\ket{v_-} + O(N_{\mathrm{att}}\epsilon_0)$.
\end{itemize}
In Corollary~\ref{cor:boost} (Appendix~\ref{app:strict-boost}), we further reduce the number of calls to $V_{\mathrm{fw}}$ and $V_{\mathrm{fw}}^\dagger$ to $O(\sqrt{C_{\mathrm{fw}}}\,\lambda)$ and the number of calls to $V_{\mathrm{acc}}$ and $V_{\mathrm{acc}}^\dagger$ to $O(\lambda^4)$ (including controlled calls), while still using only one copy of the initial state.

\paragraph{Open questions.}
It remains open whether strict polynomial-time extraction with negligible knowledge error can be achieved for Protocol~\ref{proto:nizk} without the full-copy oracle bit, or for adaptively chosen statements while preserving the joint distribution with an external reference (as in Proposition~\ref{prop:adaptive}). In our proof, Lemma~\ref{lem:strict-saturation} relies on a nonzero full-copy entry fixing all $2m$ symbols of a copy, which the local coordinate-oracle queries of Protocol~\ref{proto:nizk} do not provide. Moreover, one cannot reduce strict extraction for Protocol~\ref{proto:nizk} to Protocol~\ref{proto:anchored} by appending fresh full-copy oracle bits to an existing candidate: any candidate and $r$ committed masks fixed independently of the fresh full-copy oracles pass all $N$ full-copy checks with probability at most $r\, 2^{-N}$.
\par

\subsection{Simulation Extractability, Signatures, and Witness-Copy Lower Bounds}\label{sec:applications}

Signature applications require extraction even after the prover sees simulated proofs. Since $\Sim$ programs only $\FS$ and leaves other sub-oracles unchanged, we fold $\Sim$ into $P^*$ to obtain a prover $\widetilde{P}$ against the unprogrammed oracle $\cO$. Under commitment injectivity, each programmed prefix fixes its proof, so the challenge of any fresh accepting proof is unprogrammed. Theorem~\ref{thm:main} and Proposition~\ref{prop:adaptive} on $\widetilde{P}$ give post-quantum simulation soundness and simulation extractability~\cite{Unr17} (Theorem~\ref{thm:simext}).

From Protocol~\ref{proto:nizk} (with either test), we obtain unique-witness preparation (Corollary~\ref{cor:isolated}), signatures of quantum knowledge~\cite{CL} and bounded-use digital signatures with classical verification keys and classical signatures (Proposition~\ref{prop:sign}), ring signatures~\cite{BKM} (Corollary~\ref{cor:ring}), and chosen-message unforgeable proofs of quantumness (Corollary~\ref{cor:fresh-poq}). Proposition~\ref{prop:copies} lower-bounds the number of witness copies needed for completeness on all valid witnesses.

\paragraph{The simulation-extractability game.}
Consider a prover $P^*$, with initial state and reference $\cR$ jointly independent of $\cO$, interleaving polynomially many quantum queries to the current oracle with polynomially many adaptive classical simulation requests $x_i$ ($|x_i| \le \lambda$, possibly no-instances). Each request runs $\Sim$ (Section~\ref{zk:section}), returning $\pi_i$ and programming $\FS(\theta_i) := e_{\FS, i}$ at the simulated prefix $\theta_i$ (later updates overriding earlier ones). Finally, $P^*$ outputs $(x, \pi)$ with $|x| \le \lambda$, called a \emph{replay} if $(x, \pi) = (x_i, \pi_i)$ for some $i$ and \emph{fresh} otherwise; it is \emph{accepting} if $V$ accepts $(x, \pi)$ under the final oracle $\cO_{\mathrm{fin}}$.

Write $\mathcal{T}_{\mathrm{sim}}$ for the set of programmed transcript prefixes $\theta_i$, and $\mathsf{Inj}$ for commitment injectivity ($\Pr[\neg\mathsf{Inj}] = \negl(\lambda)$, Section~\ref{sec:valid-pad}). As in Definition~\ref{def:ext}, the extractor has black-box access to $P^*$'s unitaries between oracle queries and simulation requests, interacting through designated request and response registers.

\begin{theorem}[Simulation Soundness and Simulation Extractability]\label{thm:simext}
In the simulation game above:
\begin{enumerate}
  \item Even if $P^*$ is computationally unbounded, its output is fresh and accepting with $x \in \mathsf{L}_{\mathrm{no}}$ only with probability $\negl(\lambda)$.
  \item Let $P^*$ have polynomial size, let $p$ be the probability that $P^*$ outputs a fresh accepting pair $(x, \pi)$, and let $\sigma_{\mathrm{fresh}}$ be the subnormalized joint state of $c = (x, \salt, \mathsf{cm}, M)$ and $\cR$ on this event. There exists an expected polynomial-time quantum extractor that, given access to $P^*$ as in Definition~\ref{def:ext}, runs $\Sim$ internally and outputs either $\bot$ or $c$ with a witness register such that:
  \begin{enumerate}[label=(\alph*)]
    \item On successful runs, the subnormalized joint state of $(c, \cR)$ lies within $\negl(\lambda)$ in trace norm of $\sigma_{\mathrm{fresh}}$.
    \item The probability that extraction outputs non-$\bot$ while $R_x$ rejects the witness is $\negl(\lambda)$, and the subnormalized witness states $\sigma_{\mathrm{ext}, x}$ for each output $x$ satisfy
    \[
      \sum_x \Tr\bigl(\Pi_{\le 13/24}(E_x)\,\sigma_{\mathrm{ext}, x}\bigr) = \negl(\lambda).
    \]
    \item Algorithm~\ref{alg:ext} with attempt bound $1$ is a strict polynomial-time one-shot extractor whose output is accepted by $R_x$ with probability at least $p^2/C_*^2 - \negl(\lambda)$ and has projected trace at most $\zeta^2 + \negl(\lambda)$ on $\sum_x \proj{x} \otimes \Pi_{\le 13/24}(E_x)$.
  \end{enumerate}
\end{enumerate}
\end{theorem}

Here $C_* = \poly(\lambda, J)$ is the polynomial of Lemma~\ref{lem:dual} with the parameters of Proposition~\ref{prop:adaptive}, $\zeta = e^{-\Omega(\lambda^2)}$ is the filter error of Lemma~\ref{lem:filter}, and $J$ bounds the total queries of $P^*$, $\Sim$, and the appended verifier $V^{\cO}$.

\begin{proof}
Define a combined prover $\widetilde{P}$ running $P^*$ against the unprogrammed oracle $\cO$ while tracking programmed pairs $(\theta_i, e_{\FS, i})$ for $\FS$. It answers programmed $\FS$ queries internally (latest entry overriding), forwards all other queries to $\cO$, and answers simulation requests with $\Sim^{\cO}$ (whose queries avoid $\FS$ and count toward $J$). Finally, $\widetilde{P}$ outputs $(x, \pi)$ if well-formed with prefix $\theta \notin \mathcal{T}_{\mathrm{sim}}$, and $(x, \bot)$ otherwise.

Let $\mathsf{Fresh}$ be the event that $P^*$'s output is fresh and accepted under $\cO_{\mathrm{fin}}$, and let $\mathsf{Acc}$ be the event that $V^{\cO}$ accepts $\widetilde{P}$'s output. When $\theta \notin \mathcal{T}_{\mathrm{sim}}$, the verifier $V$ queries $\FS$ only at $\theta$ and sees identical answers under $\cO$ and $\cO_{\mathrm{fin}}$. Since every replay satisfies $\theta \in \mathcal{T}_{\mathrm{sim}}$, we have $\mathsf{Acc} \subseteq \mathsf{Fresh}$.

Conversely, under $\mathsf{Inj}$, any accepting $(x, \pi)$ under $\cO_{\mathrm{fin}}$ with $\theta \in \mathcal{T}_{\mathrm{sim}}$ must equal the proof $\pi'$ from the last request that programmed $\theta$. By commitment injectivity, the openings $\mathsf{open}$ for the programmed challenge $e_{\FS} = \FS(\theta)$ must match $\pi'$, and all remaining fields lie in $\theta$, so $(x, \pi)$ is a replay.

Hence $\mathsf{Fresh} \setminus \mathsf{Acc} \subseteq \neg\mathsf{Inj}$. Since $\mathsf{Acc} \subseteq \mathsf{Fresh}$, we have $\sigma_{\mathrm{fresh}} \succeq \sigma_{\mathrm{acc}}$, so the accepting marginal $\sigma_{\mathrm{acc}}$ of $\widetilde{P}$ satisfies
\begin{equation}\label{eq:simfilter}
  \|\sigma_{\mathrm{fresh}} - \sigma_{\mathrm{acc}}\|_1 = \Pr[\mathsf{Fresh} \setminus \mathsf{Acc}] \le \Pr[\neg\mathsf{Inj}].
\end{equation}
Applying Theorem~\ref{thm:main}(2) to $\widetilde{P}$ and adding $\Pr[\neg\mathsf{Inj}]$ proves item~(1).

For item~(2), purifying $\widetilde{P}$ (putting $\Sim$'s coins in uniform superposition and storing requests and proofs privately) gives a polynomial-size unitary prover sharing $P^*$'s initial state and $\cR$. Proposition~\ref{prop:adaptive} and~\eqref{eq:simfilter} give parts~(a)--(b), with projected trace at most $4 N_{\mathrm{att}}\zeta^2 = \negl(\lambda)$ at $N_{\mathrm{att}} = 2^{\lceil\sqrt{\lambda}\rceil}$ on
\[
  \widehat{\Pi} = \sum_{\mathsf{tag}} \proj{\mathsf{tag}} \otimes \Pi_{\le 13/24}(E_{x(\mathsf{tag})}).
\]
For part~(c), $p_0 = \|\ket{\widehat{\alpha}}\|^2 \ge p - \Pr[\neg\mathsf{Inj}] - \negl(\lambda)$, so Corollary~\ref{cor:extract-regimes}(2) in the adaptive setting of Proposition~\ref{prop:adaptive} gives acceptance probability under $R_x$ at least $p^2/C_*^2 - \negl(\lambda)$ and projected trace at most $\zeta^2 + \negl(\lambda)$ on $\widehat{\Pi}$.
\end{proof}

\paragraph{Oracle-free reduction for classical inputs.}
Suppose a uniform $\QPT$ prover $P^*$ takes a classical input $a \leftarrow \cD_\lambda$ from an oracle-free $\QPT$-sampleable distribution and achieves fresh acceptance probability $p_a$. Running the extractor of Theorem~\ref{thm:simext}(2)(c) on $\sigma_{\mathrm{adv}} = \sum_a \cD_\lambda(a)\proj{a}$ while simulating $\cO$ and $\Sim$ internally gives our \emph{oracle-free one-shot extractor}, a $\QPT$ algorithm outputting $c = (x, \salt, \mathsf{cm}, M)$ and a witness register accepted by $R_x$ with probability at least $(\E_a[p_a])^2/C_*^2 - \negl(\lambda)$.

First, for statements with a unique witness, producing a fresh proof is as hard as witness preparation.

\begin{corollary}[Preparing Unique Witnesses]\label{cor:isolated}
Let $x$ have an oracle-free real-valued verification circuit $V_x$ (Section~\ref{sec:real-circuits}, so no conjugation qubit is added) with an isolated eigenstate $\ket{\Psi_x}$ such that $E_x\ket{\Psi_x} = t\ket{\Psi_x}$ ($t \ge 2/3$) and $(I - \proj{\Psi_x})E_x(I - \proj{\Psi_x}) \preceq \frac{1}{3}(I - \proj{\Psi_x})$. Suppose a uniform $\QPT$ algorithm given $(1^\lambda, x)$, with the oracle and simulator access of Theorem~\ref{thm:simext} (or after seeing polynomially many honest proofs for $x$), outputs a fresh accepting proof for $x$ with probability at least a polynomial-time computable inverse polynomial $p_{\min}(\lambda)$. Then there exists an oracle-free uniform $\QPT$ algorithm that, given $(1^\lambda, x)$, prepares a state within trace distance $\negl(\lambda)$ of $\ket{\Psi_x}$.
\end{corollary}

\begin{proof}
Replacing honest proofs with $\Sim$ (Theorem~\ref{thm:main}(3)) and rejecting statements other than $x$, we run the oracle-free one-shot extractor of Theorem~\ref{thm:simext}(2)(c). Since $\im(\Pi_{\le 13/24}(E_x)) = \ket{\Psi_x}^\perp$, each run succeeds with probability $p_1 \ge p_{\min}^2/\overline{C}_*^2 - \negl(\lambda)$ (for a fixed polynomial $\overline{C}_* \ge C_*$) and outputs a subnormalized state $\sigma_{\mathrm{ext}}$ with projected trace $\Tr(\Pi_{\le 13/24}(E_x)\,\sigma_{\mathrm{ext}}) \le \zeta^2 + \negl(\lambda) = \negl(\lambda)$. Repeating $O(\lambda \overline{C}_*^2 / p_{\min}^2)$ times and returning the first successful register achieves trace distance $\negl(\lambda)$ from $\ket{\Psi_x}$ by the Fuchs--van de Graaf inequality.
\end{proof}

\paragraph{Signatures of quantum knowledge and bounded-use signatures.}
Signing $\mathsf{msg}$ by running Protocol~\ref{proto:nizk} on $(\mathsf{sign}, x, \mathsf{msg})$ (scaling the security parameter to its length) gives \emph{signatures of quantum knowledge}~\cite{CL} by Theorems~\ref{thm:main}(3) and~\ref{thm:simext}. For a hard $\QMA$ relation with key generation $\mathsf{Gen}$, publishing $x$ and signing with independent witness copies gives bounded-use digital signatures with quantum signing keys and classical verification keys and signatures satisfying strong existential unforgeability under chosen-message attack (sEUF-CMA).

\begin{proposition}[Bounded-Use sEUF-CMA Digital Signatures]\label{prop:sign}
Suppose an oracle-free $\QPT$ generator $\mathsf{Gen}(1^\lambda)$ outputs a classical verification key $x$ together with enough independent valid witness copies ($\Tr(E_x \sigma) \ge 2/3$) to answer all signing queries, and no oracle-free $\QPT$ algorithm given $(1^\lambda, x)$ outputs a state accepted by $R_x$ with non-negligible probability averaged over the key distribution. Then any uniform $\QPT$ forger given $x \leftarrow \mathsf{Gen}(1^\lambda)$ and access to adaptive signing and quantum oracle queries outputs a fresh accepting $(\mathsf{msg}, \pi)$ with probability $\negl(\lambda)$.
\end{proposition}

\begin{proof}
Let $\epsilon$ be the forgery probability. Replacing signing responses with $\Sim$ shifts $\epsilon$ by at most $\negl(\lambda)$ (Theorem~\ref{thm:main}(3)), reducing to the simulation-extractability game on $x \leftarrow \mathsf{Gen}(1^\lambda)$. The oracle-free one-shot extractor of Theorem~\ref{thm:simext}(2)(c) then outputs a state accepted by $R_x$ with probability at least $\epsilon^2 / C_*^2 - \negl(\lambda)$. Since $C_*$ is polynomial, our hypothesis on $\mathsf{Gen}$ forces $\epsilon = \negl(\lambda)$, as in~\cite{CL}.
\end{proof}

Similarly, for a ring $\mathbf{x} = (x_1, \dots, x_k)$~\cite{BKM}, signing $(\mathsf{ring}, \mathbf{x}, \mathsf{msg})$ uses the OR-relation verifier with acceptance POVM element $E_{\mathbf{x}} = \sum_{i=1}^k \proj{i} \otimes E_{x_i}$ (padding witness registers to a common width), with signer $i$ supplying $\proj{i} \otimes \sigma$.

\begin{corollary}[Ring Signatures]\label{cor:ring}
For the ring signature scheme above:
\begin{enumerate}
  \item \textbf{Anonymity.} Any distinguisher (as in Lemma~\ref{lem:zk}) that chooses $(\mathsf{ring}, \mathbf{x}, \mathsf{msg})$ and prepares valid witness registers for two signers in $\mathbf{x}$ (each with negligible abort probability in Protocol~\ref{proto:nizk}) determines which signer produced the signature with only negligible advantage.
  \item \textbf{Unforgeability.} For $t_{\mathrm{ring}} = \poly(\lambda)$ public keys independently generated by $\mathsf{Gen}(1^\lambda)$ as in Proposition~\ref{prop:sign}, any uniform $\QPT$ forger with adaptive signing and quantum oracle queries outputs a fresh accepting $(\mathbf{x}, \mathsf{msg}, \pi)$ (where $\mathbf{x}$ consists of distinct keys among the $t_{\mathrm{ring}}$ generated public keys) with probability $\negl(\lambda)$.
\end{enumerate}
\end{corollary}

\begin{proof}
Anonymity follows from Lemma~\ref{lem:zk}: both honest executions are indistinguishable from $\Sim$, which ignores both witness registers and leaves the distinguisher's workspace unchanged. For unforgeability, let $\epsilon$ be the forgery probability. By the standard index-guessing reduction~\cite{BKM}, we replace signing responses with $\Sim$, plant a challenge key $x^* \leftarrow \mathsf{Gen}(1^\lambda)$ at a uniform index $j^* \in [t_{\mathrm{ring}}]$, run the oracle-free one-shot extractor of Theorem~\ref{thm:simext}(2)(c), and measure the extracted index $i$. Since $R_{\mathbf{x}}$ is block-diagonal in $i$ (Lemma~\ref{lem:filter}(1)), outputting the witness when $x_i$ is the $j^*$-th key succeeds with probability at least $\epsilon^2/(t_{\mathrm{ring}} C_*^2) - \negl(\lambda)$, so $\epsilon = \negl(\lambda)$.
\end{proof}

\begin{corollary}[Chosen-Message Unforgeable Proofs of Quantumness]\label{cor:fresh-poq}
Associate to every $\mathsf{msg} \in \bits^{\le \lambda}$ the trivial verifier that takes no witness and always accepts. Any computationally unbounded classical algorithm making polynomially many classical queries to $\cO$ and adaptive queries for proofs on messages $\mathsf{msg}_i$ (answered honestly by Protocol~\ref{proto:nizk}) outputs a fresh accepting $(\mathsf{msg}, \pi)$ with probability $\negl(\lambda)$, whereas the honest quantum prover succeeds with probability $1 - \negl(\lambda)$.
\end{corollary}

\begin{proof}
We replace all honest proof responses with calls to $\Sim$ using Theorem~\ref{thm:main}(3). The combined prover $\widetilde{P}$ from Theorem~\ref{thm:simext} is then classical, so Proposition~\ref{prop:nizkclass} (proved independently in Section~\ref{sec:nizk-classical}) bounds its acceptance probability by $\negl(\lambda)$. By~\eqref{eq:simfilter}, the same bound applies to the probability of outputting a fresh accepting $(\mathsf{msg}, \pi)$. Completeness follows from Theorem~\ref{thm:main}(1).
\end{proof}

\paragraph{Multi-copy witnesses.}
Each honest proof in Protocol~\ref{proto:nizk} uses $N\ell_0$ independent witness copies, whereas extraction uses only a single copy of the cheating prover's initial state (compare~\cite{JK,KKR}). Requiring completeness for every valid witness in Definition~\ref{def:arg} forces a lower bound on the number of witness copies.

\begin{proposition}[Lower Bound on Witness Copies]\label{prop:copies}
Consider a $\QMA$ promise problem with verifier $V_x$, set $\lambda = |x|$, and let $c > q > 0$ be fixed constants such that every yes-instance has a witness accepted by $V_x$ with probability at least $c$. Suppose a protocol with uniform polynomial-time honest prover and verifier (in the plain model or the $\QROM$, with no other setup) has rejection probability at most $\epsilon_{\mathrm{comp}}(\lambda)$ whenever the prover receives $K_w(\lambda)$ copies of any witness accepted by $V_x$ with probability at least $q$. On no-instances, suppose the verifier accepts with probability at most $1/3$ when the prover receives $\ket{0 \cdots 0}^{\otimes K_w}$. If
\[
  \epsilon_{\mathrm{comp}}(\lambda)\,(1 - q/c)^{-K_w(\lambda)} \le \frac{1}{3}
\]
for all sufficiently large $\lambda$, then the promise problem lies in $\BQP$. The same holds when completeness is required only for pure witnesses.
\end{proposition}

\begin{proof}
Let $E_{\mathrm{rej}} \succeq 0$ be the rejection POVM element on the $K_w$ input registers, and set $u = 1 - q/c \in (0, 1)$ and $\omega_0 = \proj{0 \cdots 0}$. We show that every yes-instance satisfies $\Tr(E_{\mathrm{rej}}\, \omega_0^{\otimes K_w}) \le \epsilon_{\mathrm{comp}} / u^{K_w} \le 1/3$. For mixed witnesses, pick $\sigma$ with $\Tr(E_x\sigma) \ge c$ and set $\omega = (1 - u)\sigma + u\omega_0$. Then $\Tr(E_x\omega) \ge q$ and $\omega^{\otimes K_w} \succeq u^{K_w}\omega_0^{\otimes K_w}$, so $\Tr(E_{\mathrm{rej}}\, \omega_0^{\otimes K_w}) \le \epsilon_{\mathrm{comp}} / u^{K_w}$.

For pure witnesses, let $\ket{\psi}$ be a unit eigenvector of $E_x$ with largest eigenvalue (at least $c$), and write $\ket{0 \cdots 0} = \alpha\ket{\psi} + \beta\ket{v}$ with $\ket{v} \perp \ket{\psi}$, $\alpha, \beta \ge 0$, and $\alpha^2 + \beta^2 = 1$. If $\beta^2 \le u$, then $\bra{0\cdots 0}E_x\ket{0\cdots 0} \ge \alpha^2 c \ge q$, so $\ket{0 \cdots 0}$ is already a valid witness with rejection probability at most $\epsilon_{\mathrm{comp}} \le \epsilon_{\mathrm{comp}}/u^{K_w}$. Otherwise $\beta^2 > u$. Set $r = \sqrt{u/(1 - u)}$ (so $1 + r^2 = c/q$ and $r^2/(1 + r^2) = u$) and $\ket{f(t)} = E_{\mathrm{rej}}^{1/2}(t\ket{\psi} + r\ket{v})^{\otimes K_w}$. On $|t| = 1$, $(t\ket{\psi} + r\ket{v})/\sqrt{1 + r^2}$ is accepted by $V_x$ with probability at least $q$, so $\|\ket{f(t)}\| \le \sqrt{\epsilon_{\mathrm{comp}}}\,(1 + r^2)^{K_w/2}$. Applying the maximum modulus principle to $\braket{\phi}{f(t)}$ for every unit vector $\ket{\phi}$ extends this bound to all $|t| \le 1$. Evaluating at $t_0 = r\alpha/\beta \in [0, 1)$, where $\ket{0 \cdots 0} = (\beta/r)(t_0\ket{\psi} + r\ket{v})$, gives
\[
  \bigl\|E_{\mathrm{rej}}^{1/2} \ket{0 \cdots 0}^{\otimes K_w}\bigr\|^2
  = \biggl(\frac{\beta}{r}\biggr)^{2K_w} \|\ket{f(t_0)}\|^2
  \le \epsilon_{\mathrm{comp}} \biggl(\frac{\beta^2}{u}\biggr)^{K_w}
  \le \frac{\epsilon_{\mathrm{comp}}}{u^{K_w}}.
\]
Simulating the honest prover and verifier on input $\omega_0^{\otimes K_w}$ (simulating $\QROM$ queries with Zhandry's compressed oracle~\cite{Zha}) therefore decides the problem in $\BQP$.
\end{proof}

Consider a verifier for a $\QMA$-complete problem amplified to $c \ge 5/6$ with $q = 2/3$, where $(1 - q/c)^{-K_w} \le 5^{K_w}$. Unless $\QMA = \BQP$, negligible completeness error rules out $K_w = O(\log\lambda)$, and error $2^{-\Omega(\lambda^2)}$ rules out $K_w = o(\lambda^2)$. (This is consistent with~\cite{KKR}, which achieves completeness $1/3 - \negl(\lambda)$ on arbitrary witnesses accepted by $V_x$ with probability $2/3$ and $1 - \negl(\lambda)$ when $V_x$ accepts with probability $1 - \negl(\lambda)$.) Two questions remain open: the optimal dependence of the number of witness copies on the verification circuit size, and whether a single copy of a witness accepted with probability $1 - \negl(\lambda)$ suffices non-interactively.
\par

\section{Commitments and Adversarial Preprocessing in the \texorpdfstring{$\QROM$}{QROM}}\label{sec:extensions}

In this final section, we establish two structural barriers for classical verification in the $\QROM$. Section~\ref{sec:commitments} shows that, in the $\QROM$, no classical commitment to a qubit in the syntax of~\cite{GKNV} with polynomial-query honest algorithms and vanishing correctness error is single-qubit binding against query-bounded committers (Theorem~\ref{thm:no-commit}), and that, even in the plain model, no commitment in this syntax with vanishing correctness error, polynomial-time $\mathsf{Commit}$ and $\mathsf{Open}$, and efficient public decoding is single-qubit binding against efficient committers (Corollary~\ref{cor:public-decoding}). Section~\ref{sec:preprocessing} extends our classical query lower bound to Protocol~\ref{proto:nizk} (Proposition~\ref{prop:nizkclass}), shows why our soundness theorems require query bounds and oracle-independent initial states since accepting proofs exist on every no-instance (Proposition~\ref{prop:exist}), and shows that prepending a uniform verifier salt restores soundness on every fixed no-instance against polynomial-size oracle-dependent quantum advice (Corollary~\ref{cor:salt}).
\par

\subsection{Impossibility of Binding Classical Commitments to a Qubit}\label{sec:commitments}

Unlike commit-and-measure verification~\cite{Mah,GKNV}, our protocols estimate $X$ and $Z$ from a single computational-basis measurement (Section~\ref{sec:approach}). We now show that classical commitments to a qubit in the syntax of Gunn, Kalai, Natarajan, and Vill\'anyi~\cite{GKNV} (with polynomial-query honest algorithms and vanishing correctness error) cannot satisfy single-qubit binding (Definition~\ref{def:two-open}) against query-bounded committers in the $\QROM$ (Theorem~\ref{thm:no-commit}). Remark~\ref{rem:syntax-scope} notes schemes outside this syntax.

The proof combines two ingredients. First, committing to $\ket{b}$ and opening in the $Z$ basis defines a public-key bit encryption scheme, so known $\QROM$ attacks~\cite{CKT,Coj} give a polynomial-query predictor for $b$. Second, we run this predictor coherently on an honest commitment to $\ket{+}$, apply $Z$ to the predicted bit, and uncompute (Lemma~\ref{lem:phase-flip}). Since this multiplies the $\ket{1}$ branch by $-1$, it maps the state close to an honest commitment to $\ket{-}$ with the same commitment string. A cheating committer can thus open one commitment in the $X$ basis honestly to $0$, or to $1$ after this phase flip, with vanishing rejection probability. This contradicts single-qubit binding.

\paragraph{Syntax and single-qubit binding.}
Following~\cite{GKNV}, we write $\beta \in \{Z, X\}$, $\ket{s}_Z = \ket{s}$, and $\ket{s}_X = \mathsf{H}\ket{s}$ for $s \in \bits$ (so $\ket{0}_X = \ket{+}$ and $\ket{1}_X = \ket{-}$).

\begin{definition}[Classical Commitment to a Qubit~\cite{GKNV}]\label{def:qcommit}
A \emph{classical commitment to a qubit} consists of five algorithms, each allowed quantum queries to $\cO$ in the $\QROM$:
\begin{itemize}
  \item $\mathsf{KeyGen}(1^\lambda) \to (\mathsf{pk}, \mathsf{sk})$, outputting classical keys;
  \item $\mathsf{Commit}(\mathsf{pk}, \sigma) \to (y, \rho_{\mathrm{res}})$, outputting a classical string $y$ and residual state $\rho_{\mathrm{res}}$;
  \item $\mathsf{Open}(\rho_{\mathrm{res}}, \beta) \to z$, outputting a classical opening $z$ for $\beta \in \{Z, X\}$ (discarding any residual state);
  \item a verification bit $\mathsf{Ver}(\mathsf{sk}, y, \beta, z) \in \bits$ and a decoded outcome $\mathsf{Out}(\mathsf{sk}, y, \beta, z) \in \bits$.
\end{itemize}
Let $\mathsf{Real}(\sigma, \beta)$ run $(\mathsf{pk}, \mathsf{sk}) \leftarrow \mathsf{KeyGen}(1^\lambda)$, $(y, \rho_{\mathrm{res}}) \leftarrow \mathsf{Commit}(\mathsf{pk}, \sigma)$, and $z \leftarrow \mathsf{Open}(\rho_{\mathrm{res}}, \beta)$, and output $\bot$ if $\mathsf{Ver}(\mathsf{sk}, y, \beta, z) = 0$ and $\mathsf{Out}(\mathsf{sk}, y, \beta, z)$ otherwise. The scheme is \emph{$\epsilon_{\mathrm{corr}}$-correct on basis states} if for all $s \in \bits$ and $\beta, \beta' \in \{Z, X\}$,
\[
  \Pr\bigl[\mathsf{Real}(\proj{s}_\beta, \beta') = \bot\bigr] \le \epsilon_{\mathrm{corr}}
  \qquad\text{and}\qquad
  \Pr\bigl[\mathsf{Real}(\proj{s}_\beta, \beta) \ne s\bigr] \le \epsilon_{\mathrm{corr}}.
\]
\end{definition}

\begin{definition}[Single-Qubit Binding~\cite{GKNV}]\label{def:two-open}
A cheating \emph{committer} $(\mathsf{Commit}^*, \allowbreak \mathsf{Open}^*_1, \allowbreak \mathsf{Open}^*_2)$ is \emph{efficient} if all three run in $\QPT$, and \emph{query-bounded} if they make polynomially many quantum queries (with possibly unbounded computation between queries). Let $\mathsf{Real}_i(\beta)$ run $(\mathsf{pk}, \mathsf{sk}) \leftarrow \mathsf{KeyGen}(1^\lambda)$, $(y, \rho_{\mathrm{res}}) \leftarrow \mathsf{Commit}^*(\mathsf{pk})$, and $z \leftarrow \mathsf{Open}^*_i(\rho_{\mathrm{res}}, \beta)$, and output $\bot$ if $\mathsf{Ver}(\mathsf{sk}, y, \beta, z) = 0$ and $(\mathsf{pk}, y, \beta, \mathsf{Out}(\mathsf{sk}, y, \beta, z))$ otherwise. The scheme is \emph{single-qubit binding with constant $c_{\mathrm{bind}} > 0$} against efficient (respectively, query-bounded) committers if, for every such committer, every $\beta \in \{Z, X\}$, and every polynomial-size (respectively, unbounded) distinguisher $\sD$,
\[
  \Bigl| \Pr\bigl[\sD(\mathsf{Real}_1(\beta)) = 1\bigr] - \Pr\bigl[\sD(\mathsf{Real}_2(\beta)) = 1\bigr] \Bigr| \le c_{\mathrm{bind}}\sqrt{\delta_{\mathrm{rej}}},
\]
where $\delta_{\mathrm{rej}} = \E\bigl[\max_{i \in \{1, 2\},\, \beta' \in \{Z, X\}} \Pr_{z \leftarrow \mathsf{Open}^*_i(\rho_{\mathrm{res}}, \beta')}[\mathsf{Ver}(\mathsf{sk}, y, \beta', z) = 0 \mid \mathsf{pk}, \mathsf{sk}, y, \rho_{\mathrm{res}}]\bigr]$, with the expectation taken over $\mathsf{KeyGen}$ and $\mathsf{Commit}^*$ (and also conditioned on $\cO$ in the $\QROM$).
\end{definition}

\begin{remark}[Relation to~\cite{GKNV}]\label{rem:syntax-scope}
Definition~\ref{def:two-open} isolates the single-qubit binding condition of~\cite[Definition~5.6, equations~(8)--(9)]{GKNV}. The attack below uses a distinguisher that reads only the decoded bit and achieves advantage approaching $1$ as $\delta_{\mathrm{rej}} \to 0$, so variants allowing an additive $\negl(\lambda)$ slack are ruled out as well. Schemes that pass $\beta$ to $\mathsf{KeyGen}$ or use extra interaction lie outside Definition~\ref{def:qcommit}.
\end{remark}

\paragraph{Incompatible openings from a $Z$-basis predictor.}
Given a (possibly unbounded quantum) predictor $\mathsf{Pred}(\mathsf{pk}, y, z) \in \bits$ for $b$ from a $Z$-basis opening $z$ of an honest commitment to $\ket{b}$, we define a unitary $U_{\mathrm{flip}}$ on the committer's residual register (augmented with classical copies of $\mathsf{pk}, y$) and a zero-initialized ancilla register $\mathsf{F}$ containing a qubit $\mathsf{P}$. It coherently runs $\mathsf{Open}(\cdot, Z)$, evaluates $\mathsf{Pred}(\mathsf{pk}, y, z)$ into $\mathsf{P}$, applies $Z_{\mathsf{P}}$, and uncomputes both steps.

\begin{lemma}[Phase Flip from a $Z$-Basis Predictor]\label{lem:phase-flip}
Fix $\cO$ (or work in the plain model). Suppose $\mathsf{Open}(\cdot, Z)$ makes $q_{\mathrm{open}}$ queries, and $\mathsf{Pred}(\mathsf{pk}, y, z) \in \bits$ makes $q_{\mathrm{pred}}$ queries and has error $\epsilon_b = \Pr[\mathsf{Pred}(\mathsf{pk}, y, z) \ne b]$ on honest commitments to $\proj{b}$ opened in the $Z$ basis ($b \in \bits$). Let $\omega_\pm$ be the joint state of $(\mathsf{pk}, \mathsf{sk}, y)$ and the committer's registers after running $\mathsf{KeyGen}$ and $\mathsf{Commit}(\mathsf{pk}, \proj{\pm})$. Then $U_{\mathrm{flip}}$ acts only on the committer's registers and $\mathsf{F}$ (using $\mathsf{pk}$ and $y$ only as controls), makes at most $2(q_{\mathrm{open}} + q_{\mathrm{pred}})$ queries (and is $\QPT$ if $\mathsf{Open}(\cdot, Z)$ and $\mathsf{Pred}$ are $\QPT$), and satisfies
\[
  \frac{1}{2}\bigl\| U_{\mathrm{flip}}\bigl(\omega_+ \otimes \proj{0}_{\mathsf{F}}\bigr)U_{\mathrm{flip}}^\dagger - \omega_- \otimes \proj{0}_{\mathsf{F}} \bigr\|_1 \le \sqrt{2(\epsilon_0 + \epsilon_1)} .
\]
\end{lemma}

\begin{proof}
Fix $(\mathsf{pk}, \mathsf{sk})$ with conditional error $\epsilon_b(\mathsf{pk}, \mathsf{sk})$. We purify $\mathsf{Commit}(\mathsf{pk}, \cdot)$ into an isometry $U_{\mathrm{com}}$ onto $(\mathsf{Y}, \mathsf{Res}, \mathsf{Aux})$ (holding $y$, the residual register with classical copies of $\mathsf{pk}, y$, and an environment register for deferred measurements), purify $\mathsf{Open}(\cdot, Z)$ and $\mathsf{Pred}$ into unitaries $U_{\mathrm{open}}, U_{\mathrm{pred}}$ on $(\mathsf{Res}, \mathsf{F})$, and set $U_{\mathrm{run}} = U_{\mathrm{pred}} U_{\mathrm{open}}$ and $U_{\mathrm{flip}} = U_{\mathrm{run}}^\dagger Z_{\mathsf{P}} U_{\mathrm{run}}$. Then $U_{\mathrm{flip}}$ acts trivially on $(\mathsf{Y}, \mathsf{Aux})$ and makes at most $2(q_{\mathrm{open}} + q_{\mathrm{pred}})$ queries.

Set $\ket{\psi_s} = U_{\mathrm{com}}\ket{s}$ ($s \in \{0, 1, +, -\}$) and decompose
\[
  U_{\mathrm{run}}(\ket{\psi_b} \otimes \ket{0}_{\mathsf{F}}) = \ket{v_{b,0}}\ket{0}_{\mathsf{P}} + \ket{v_{b,1}}\ket{1}_{\mathsf{P}},
\]
so $\|\ket{v_{b, 1-b}}\|^2 = \epsilon_b(\mathsf{pk}, \mathsf{sk})$. Applying $Z_{\mathsf{P}}$ multiplies the correct branch by $(-1)^b$ and the error branch by $-(-1)^b$, so
\[
  U_{\mathrm{flip}}(\ket{\psi_b}\ket{0}_{\mathsf{F}}) = (-1)^b\bigl(\ket{\psi_b}\ket{0}_{\mathsf{F}} - 2U_{\mathrm{run}}^\dagger(\ket{v_{b,1-b}}\ket{1-b}_{\mathsf{P}})\bigr).
\]
Summing over $b \in \bits$ with weight $1/\sqrt{2}$ gives
\[
  U_{\mathrm{flip}}\bigl(\ket{\psi_+} \otimes \ket{0}_{\mathsf{F}}\bigr) - \ket{\psi_-} \otimes \ket{0}_{\mathsf{F}} = \sqrt{2}\, U_{\mathrm{run}}^\dagger\bigl( \ket{v_{1,0}} \otimes \ket{0}_{\mathsf{P}} - \ket{v_{0,1}} \otimes \ket{1}_{\mathsf{P}} \bigr),
\]
which has squared norm $2(\epsilon_0(\mathsf{pk}, \mathsf{sk}) + \epsilon_1(\mathsf{pk}, \mathsf{sk}))$ by orthogonality on $\mathsf{P}$. Measuring $\mathsf{Y}$ and tracing out $\mathsf{Aux}$ commute with $U_{\mathrm{flip}}$, so bounding trace distance by Euclidean distance and averaging over $(\mathsf{pk}, \mathsf{sk})$ by Jensen's inequality gives $\sqrt{2(\epsilon_0 + \epsilon_1)}$.
\end{proof}

Given any predictor $\mathsf{Pred}$ with error $\epsilon_b$ on $\proj{b}$, we set $\epsilon_{\mathrm{flip}} = \sqrt{2(\epsilon_0 + \epsilon_1)}$ and define the \emph{phase-flip committer} so that $\mathsf{Commit}^*$ runs $\mathsf{Commit}(\mathsf{pk}, \proj{+})$, $\mathsf{Open}^*_1 = \mathsf{Open}$, and $\mathsf{Open}^*_2 = \mathsf{Open} \circ U_{\mathrm{flip}}$. By Lemma~\ref{lem:phase-flip}, the rejection or decoded-bit outcome of $\mathsf{Real}_1(\beta)$ has the same distribution as $\mathsf{Real}(\proj{+}, \beta)$, while that of $\mathsf{Real}_2(\beta)$ lies within total variation distance $\epsilon_{\mathrm{flip}}$ of $\mathsf{Real}(\proj{-}, \beta)$. Bounding the maximum in $\delta_{\mathrm{rej}}$ by the sum over $(i, \beta') \in \{1, 2\} \times \{Z, X\}$ gives $\delta_{\mathrm{rej}} \le 4\epsilon_{\mathrm{corr}} + 2\epsilon_{\mathrm{flip}}$. Checking whether the $X$-basis opening decodes to $0$ distinguishes $\mathsf{Real}_1(X)$ from $\mathsf{Real}_2(X)$ with advantage at least $1 - 2\epsilon_{\mathrm{corr}} - \epsilon_{\mathrm{flip}}$ (recovering the attack of~\cite{GKNV} on~\cite{Mah} at $\epsilon_0 = \epsilon_1 = 0$).

\paragraph{Impossibility in the $\QROM$ and under public decoding.}
We now instantiate the phase-flip committer in the $\QROM$ using the attacks of~\cite{CKT,Coj}.

\begin{theorem}[Impossibility of Binding Classical Commitments to a Qubit in the $\QROM$]\label{thm:no-commit}
Consider a classical commitment to a qubit in the $\QROM$ that is $\epsilon_{\mathrm{corr}}$-correct on basis states, where $\mathsf{Commit}$, $\mathsf{Open}$, and $\mathsf{Out}$ make polynomially many queries, and either the keys have polynomial length or $\mathsf{KeyGen}$ makes polynomially many queries. If $\epsilon_{\mathrm{corr}} \to 0$, the scheme is not single-qubit binding with any constant $c_{\mathrm{bind}} > 0$ against query-bounded committers. Specifically, instantiating the phase-flip committer with a computationally unbounded, polynomial-query predictor achieves rejection probability $\delta_{\mathrm{rej}} \to 0$ and distinguishing advantage approaching $1$ in the $X$ basis.
\end{theorem}

\begin{proof}
We define a public-key bit encryption scheme by $\mathsf{Encrypt}(\mathsf{pk}, b) = (y, z)$ (running $\mathsf{Commit}(\mathsf{pk}, \proj{b})$ and $\mathsf{Open}(\cdot, Z)$) and $\mathsf{Decrypt}(\mathsf{sk}, (y, z)) = \mathsf{Out}(\mathsf{sk}, y, Z, z)$ (padding keys and oracle inputs to fixed length), with decryption error at most $\epsilon_{\mathrm{corr}}$. Setting the additive error parameter to $1/\lambda$, Theorem~8.1 of~\cite{CKT} (for polynomial-length keys) or Corollary~4.3 of~\cite{Coj} (for polynomial-query $\mathsf{KeyGen}$) gives a polynomial-query predictor $\mathsf{Pred}(\mathsf{pk}, y, z)$ with $\epsilon_0 + \epsilon_1 \le 2(\epsilon_{\mathrm{corr}} + 1/\lambda)$. By Lemma~\ref{lem:phase-flip}, the phase-flip committer is query-bounded with $\epsilon_{\mathrm{flip}} \le 2\sqrt{\epsilon_{\mathrm{corr}} + 1/\lambda}$, $\delta_{\mathrm{rej}} \le 4\epsilon_{\mathrm{corr}} + 2\epsilon_{\mathrm{flip}} \to 0$, and $X$-basis distinguishing advantage at least $1 - 2\epsilon_{\mathrm{corr}} - \epsilon_{\mathrm{flip}} \to 1$. This violates Definition~\ref{def:two-open}.
\end{proof}

\begin{corollary}[Impossibility under Efficient Public Decoding]\label{cor:public-decoding}
Consider a classical commitment to a qubit (in the plain model or the $\QROM$) that is $\epsilon_{\mathrm{corr}}$-correct on basis states and has $\QPT$ algorithms $\mathsf{Commit}$ and $\mathsf{Open}$. If a $\QPT$ algorithm $\mathsf{Pred}(\mathsf{pk}, y, z)$ predicts $Z$-basis outcomes with errors $\epsilon_0, \epsilon_1 \le \epsilon_{\mathrm{pub}}$, then the phase-flip committer is efficient with $\epsilon_{\mathrm{flip}} \le 2\sqrt{\epsilon_{\mathrm{pub}}}$. Whenever $\epsilon_{\mathrm{corr}}, \epsilon_{\mathrm{pub}} \to 0$, the scheme is not single-qubit binding with any constant $c_{\mathrm{bind}} > 0$ against efficient committers. When $\epsilon_{\mathrm{corr}} = \epsilon_{\mathrm{pub}} = 0$, the committer achieves $\delta_{\mathrm{rej}} = 0$ and distinguishing advantage $1$.
\end{corollary}
Corollary~\ref{cor:public-decoding} follows from Lemma~\ref{lem:phase-flip} and the phase-flip committer bounds above.

In particular, whenever $\mathsf{Out}$ is efficient, $\epsilon_{\mathrm{corr}} \to 0$, and decoding is public (for instance, when $\mathsf{sk} = \mathsf{pk}$, where $\mathsf{Pred} = \mathsf{Out}(\mathsf{pk}, \cdot, Z, \cdot)$ gives $\epsilon_{\mathrm{pub}} = \epsilon_{\mathrm{corr}}$), single-qubit binding against efficient committers is impossible. This settles the open question of~\cite[Section~1.1]{GKNV} on publicly verifiable schemes (compare~\cite{GJMZ}).

\begin{remark}[Public Prediction and Correctness Error]\label{rem:secret-decoding}
The attacks of Theorem~\ref{thm:no-commit} and Corollary~\ref{cor:public-decoding} violate single-qubit binding (Definition~\ref{def:two-open}) whenever $\epsilon_{\mathrm{corr}}$ (and $\epsilon_{\mathrm{pub}}$ in Corollary~\ref{cor:public-decoding}) is sufficiently small relative to $c_{\mathrm{bind}}$, without requiring $\epsilon_{\mathrm{corr}} \to 0$. In particular, any efficient single-qubit binding scheme with small $\epsilon_{\mathrm{corr}}$ must use $\mathsf{sk}$ to decode $Z$-basis openings.

However, this impossibility does not extend to arbitrary constant correctness error. Consider the keyless plain-model scheme in which $\mathsf{Commit}$ measures the qubit in a uniform basis $\beta \in \{Z, X\}$ to obtain one bit, chooses a uniform bit for the other basis, and outputs both bits as $y$, while $\mathsf{Open}$ outputs the empty string, verification always accepts, and $\mathsf{Out}$ returns the requested bit of $y$. This scheme has $\epsilon_{\mathrm{corr}} = 1/4$, $\delta_{\mathrm{rej}} = 0$, and $\mathsf{Real}_1(\beta) = \mathsf{Real}_2(\beta)$ for every committer.
\end{remark}
\par

\subsection{Query Bounds and Adversarial Quantum Preprocessing}\label{sec:preprocessing}

Section~\ref{sec:nizk-classical} extends our classical query lower bound to Protocol~\ref{proto:nizk}. Section~\ref{sec:preproc-salt} shows that soundness requires query bounds and oracle-independent initial states, and that a uniform verifier salt restores soundness on every fixed no-instance against polynomial-size oracle-dependent quantum advice.

\subsubsection{Classical Query Lower Bound for the \texorpdfstring{$\NIZK$}{NIZK} Protocol}\label{sec:nizk-classical}

We first verify that Protocol~\ref{proto:nizk} preserves the classical query lower bounds of Propositions~\ref{prop:classical} and~\ref{prop:classical-exact}. The input commitments fix at most $r$ candidate masks $k_j(\mathsf{cm})$ independently of $\{H_\alpha\}$, so unqueried coordinate-oracle bits remain uniform even after XORing with $k_j(\mathsf{cm})$.

\begin{proposition}[Classical Query Lower Bound for Protocol~\ref{proto:nizk}]\label{prop:nizkclass}
Consider Protocol~\ref{proto:nizk} instantiated with either test. On every fixed statement $x$ (including yes-instances), any computationally unbounded classical prover making polynomially many queries to $\cO$ is accepted with negligible probability. The same holds when the prover chooses $x \in \bits^{\le \lambda}$ adaptively.
\end{proposition}

\begin{proof}
Let $J = \poly(\lambda)$ and $J_+ = \max(1, J)$. By Lemma~\ref{lem:nopad}, it suffices to bound the probability that the prover outputs a candidate $c = (x, \salt, \mathsf{cm}, M)$ with a valid committed mask $k_j(\mathsf{cm})$. Conditioning on $\cO \setminus \{H_\alpha\}$ fixes all maps $k_j$ independently of $\{H_\alpha\}$, and list recovery (Theorem~\ref{thm:code-sampler}(2)) holds across all $2^{2\lambda + 1}$ pairs $(x, \salt)$ except with probability $2^{2\lambda + 1}\max_{|x|\le \lambda}\epsilon_{\mathrm{code}}(x)$. Under both tests, the blockwise bound $\epsilon_{\mathrm{blk}}(x) = p^{n(x) - \lfloor w_*(x)/w_{\mathrm{blk}} \rfloor}$ of Lemma~\ref{lem:classical-provers} satisfies $\epsilon_{\mathrm{blk}}(x) \le 2^{-n(x)/5}$ (Propositions~\ref{prop:classical}, \ref{prop:classical-exact}, Corollary~\ref{cor:poq}). Moreover, each query accesses at most one prefix $(x, \salt, \mathsf{cm})$, so at most $L_{\max} = \max_{|x| \le \lambda} L_{J_+}(x)$ candidates first reach sum-rank weight at least $\lceil K(x) + \rho(x)n(x) \rceil$ at any step $a \in [J]$. A union bound over the error event of Lemma~\ref{lem:nopad}, list-recovery failure, all $1 + J L_{\max}$ candidate outputs, and all $r$ committed masks bounds the acceptance probability by
\[
  \epsilon_{\mathrm{mpc}}(J) + 2^{2\lambda+1}\max_x\epsilon_{\mathrm{code}}(x) + r(1 + JL_{\max})\max_x \epsilon_{\mathrm{blk}}(x) = \negl(\lambda). \qedhere
\]
\end{proof}

\subsubsection{Security against Adversarial Quantum Preprocessing}\label{sec:preproc-salt}

Soundness for Protocols~\ref{proto:raw}, \ref{proto:raw-exact}, and~\ref{proto:nizk} cannot hold in the non-uniform (auxiliary-input) $\QROM$. Indeed, accepting proofs exist on every no-instance for almost every oracle (Proposition~\ref{prop:exist}), so unbounded offline preprocessing can find one and pass it to the online prover as polynomial-size classical advice. However, prepending a uniform verifier salt restores soundness on every fixed no-instance against polynomial-size oracle-dependent quantum advice (Corollary~\ref{cor:salt}).

\begin{proposition}[Existence of Accepting Proofs on No-Instances]\label{prop:exist}
Let $z^* = (0000)^n$ for the energy test and $z^* = r_X^n$ for the local-term test (where $r_X \in R$ is any fixed string decoding to $(X, +1)$ in the $12$-qubit allowed set $R$ of Section~\ref{sec:exact-block}). For every fixed instance $x$ (including any no-instance), $A_K$ accepts $(0000)^n$ and $A_{\mathrm{loc}}$ accepts $r_X^n$. Moreover, for Protocols~\ref{proto:raw} and~\ref{proto:raw-exact}, and for Protocol~\ref{proto:nizk} with either test, an accepting classical proof for $x$ exists with probability at least $1 - 2^{-\lambda^2}$ over $\cO$.
\end{proposition}

We prove Proposition~\ref{prop:exist} in Appendix~\ref{app:exist}. Briefly, on $0000$ the trine estimators $(d_I, d_X, d_Z) = (1, 0, 2)$ give $\widetilde{H}((0000)^m) < 0$ (even after coefficient rounding), so $A_K$ accepts $(0000)^n$. On $r_X^n$, every block decodes to $X$, whereas every local check of Definition~\ref{def:violation} rejects only when a clock block decodes to $Z$, so $A_{\mathrm{loc}}$ accepts. A second-moment argument over $\{H_\alpha\}$ and $\{r_\tau\}$ using Lemma~\ref{code:rank}(2) then shows that some $M \in \cM$ satisfies $z(M) = z^*$ (or $z(M) = z^* \oplus k_{\mathrm{mask}}$ in Protocol~\ref{proto:nizk}) except with probability $2^{-\lambda^2}$.

\begin{corollary}[Two-Message Soundness against Adversarial Quantum Preprocessing]\label{cor:salt}
Modify Protocol~\ref{proto:raw}, \ref{proto:raw-exact}, or~\ref{proto:nizk} (with either test) so the verifier first sends a uniform verifier salt $\mathsf{ch} \leftarrow \bits^\lambda$ (distinct from the prover-chosen $\salt$ of Protocol~\ref{proto:nizk}) and instantiates all protocol sub-oracles under $\cO(\mathsf{ch}, \cdot)$, while the adversary may query all of $\cO$. On any fixed no-instance, the resulting two-message protocol has negligible soundness error in the non-uniform (auxiliary-input) $\QROM$ against any prover making polynomially many online quantum queries with polynomial-size oracle-dependent quantum advice prepared before $\mathsf{ch}$ is sent. The same holds if preprocessing and the online prover also share arbitrary oracle-independent entanglement, provided preprocessing passes at most $s_{\mathrm{adv}} = \poly(\lambda)$ advice qubits.
\end{corollary}

\begin{proof}
Let $J$, $s_{\mathrm{adv}}$, and $q_{\mathrm{ver}}$ be the numbers of online queries, advice qubits, and verifier queries, respectively, and let $\epsilon_{\mathrm{snd}}(J)$ be the non-interactive soundness error (Theorem~\ref{thm:bqp-formal}, Corollary~\ref{cor:rawqma}, Theorem~\ref{thm:bqp-exact}, or Theorem~\ref{thm:main}(2)). Without pre-shared entanglement, Liu's salting theorem~\cite[Theorem~7.5]{Liu} bounds the soundness error by
\[
  4\epsilon_{\mathrm{snd}}(J) + O(s_{\mathrm{adv}}(J + q_{\mathrm{ver}})2^{-\lambda}) = \negl(\lambda).
\]

To allow arbitrary oracle-independent pre-shared entanglement, write $\mathsf{A}_0 = \mathsf{M}_{\mathrm{adv}}\mathsf{E}$ for the $s_{\mathrm{adv}}$-qubit advice register $\mathsf{M}_{\mathrm{adv}}$ together with the online prover's half $\mathsf{E}$ of the pre-shared state, and denote the sub-oracle at prefix $i \in \bits^\lambda$ by $\cO_i = \cO(i, \cdot)$. We hide $\mathsf{ch}$ inside a uniform subset $\mathcal{T} \subseteq \bits^\lambda$ of size $t = \lfloor 2^{\lambda/2} \rfloor$ and, after preprocessing, reprogram $\cO_i$ for each $i \in \mathcal{T} \setminus \{\mathsf{ch}\}$ to a fresh independent random sub-oracle, which changes the acceptance probability by at most $2J\sqrt{t/2^\lambda}$ (Lemma~\ref{lem:reprogram}).

Equivalently, we sample $\mathcal{T}$ first and then draw $\mathsf{ch} \leftarrow \mathcal{T}$ uniformly. Write $\cO_{\mathcal{T}} = (\cO_i)_{i \in \mathcal{T}}$, let $\cO_{\setminus \mathcal{T}}$ denote the remaining sub-oracles, and let $I(\cdot : \cdot \mid \cdot)$ denote quantum conditional mutual information (in bits). Since preprocessing acts locally on its half without acting on $\mathsf{E}$, no-signaling gives $I(\cO_{\mathcal{T}} : \mathsf{E} \mid \cO_{\setminus \mathcal{T}}) = 0$, so independence of $\{\cO_i\}_{i \in \mathcal{T}}$ and the chain rule give
\[
  \E_{\mathsf{ch} \leftarrow \mathcal{T}}[I(\cO_{\mathsf{ch}} : \mathsf{A}_0 \mid \cO_{\setminus \mathcal{T}})] \le 2s_{\mathrm{adv}}/t.
\]
By quantum Pinsker's inequality, replacing $\cO_{\mathsf{ch}}$ with an independent random sub-oracle changes the acceptance probability by at most $\sqrt{s_{\mathrm{adv}}\log 2 / t}$. Non-interactive soundness then bounds the acceptance probability by $\epsilon_{\mathrm{snd}}(J)$, so the total error is $\epsilon_{\mathrm{snd}}(J) + O((J + \sqrt{s_{\mathrm{adv}}})\, 2^{-\lambda/4}) = \negl(\lambda)$.
\end{proof}
\par

\clearpage
\markboth{References}{References}
\begingroup
\small
\sloppy
\phantomsection
\endgroup

\clearpage
\appendix
\phantomsection
\pdfbookmark[1]{Appendices}{appendices}

\section{History Hamiltonians and the Four-Bit Lower Bound}\label{app:hamiltonian}

In Appendices~\ref{app:hist} and~\ref{app:ham}, we record the standard Feynman--Kitaev gap analysis for Sections~\ref{sec:history} and~\ref{sec:samp-history} and prove Lemma~\ref{lem:ham}. In Appendix~\ref{app:four-bits}, we prove the four-bit lower bound (Proposition~\ref{rem:four-bits}), whose main case bounds the second eigenvalue of a Gram matrix.

\subsection{Weighted History Hamiltonians}\label{app:hist}

Let $U_1, \dots, U_T$ be Hermitian unitaries on $n_{\mathrm{work}}$ work qubits for $T \ge 1$, and set $V_s = U_s \cdots U_1$ with $V_0 = I$. On $T$ unary clock qubits with legal states $\ket{s}_{\mathrm{clk}} = \ket{1^s 0^{T-s}}$, set step weights $\mu_0 = \cdots = \mu_{T-1} = 1$ and $\mu_T = \mu \ge 1$. Given a projector $P$ and a penalty operator $D \succeq I - P$ on the work qubits with $DP = 0$, the \emph{weighted history Hamiltonian}~\cite{KSV,CLN18} is
\[
  H^{(\mu)} = H_{\mathrm{clk}} + H_{\mathrm{prop}, \mu} + H_{\mathrm{in}}, \qquad
  H_{\mathrm{in}} = \proj{0}_{\mathrm{clk}, 1} \otimes D,
\]
where the unweighted clock and propagation terms are
\begin{equation}\label{eq:ham-terms}
  H_{\mathrm{clk}} = \sum_{t=1}^{T-1} \proj{01}_{\mathrm{clk},\, t, t+1}, \qquad
  H_{\mathrm{prop}} = \frac{1}{2} \sum_{t=1}^T B_t \bigl(I - X_{\mathrm{clk}, t} \otimes U_t\bigr),
\end{equation}
with $B_t = \proj{1}_{\mathrm{clk}, t-1} \otimes \proj{0}_{\mathrm{clk}, t+1}$ for $2 \le t \le T - 1$; for $T \ge 2$ we set $B_1 = \proj{0}_{\mathrm{clk}, 2}$ and $B_T = \proj{1}_{\mathrm{clk}, T-1}$, and for $T = 1$ we set $B_1 = I$. The weighted operator $H_{\mathrm{prop}, \mu}$ is obtained from $H_{\mathrm{prop}}$ by replacing its $t = T$ summand with
\[
  \frac{B_T}{1 + \mu^2} \Bigl[ \bigl( \mu^2 \proj{0} + \proj{1} \bigr)_{\mathrm{clk}, T} \otimes I - \mu\, X_{\mathrm{clk}, T} \otimes U_T \Bigr].
\]
We use $\mu = 1$ in Lemmas~\ref{lem:ham} and~\ref{ex6:readout}, and $\mu = \sqrt{T}$ in Lemma~\ref{lem:samp-ham}.

\begin{lemma}[Spectral Gap of the Weighted History Hamiltonian]\label{lem:hist-gap}
The weighted history Hamiltonian $H^{(\mu)}$ satisfies the following.
\begin{enumerate}
  \item Every term of $H^{(\mu)}$ is positive semidefinite. The legal clock subspace $\operatorname{span}\{\ket{s}_{\mathrm{clk}} \otimes \ket{x} : 0 \le s \le T\}$ is invariant under every term, and $H^{(\mu)} \succeq I$ on its orthogonal complement.
  \item Every vector $\ket{\xi} = \sum_{s=0}^T \mu_s \ket{s}_{\mathrm{clk}} \otimes V_s \ket{x_s}$ in the legal clock subspace has energy $e = \bra{\xi} H^{(\mu)} \ket{\xi}$ satisfying
  \begin{equation}\label{eq:hist-tele}
    \bigl\| \ket{x_s} - P \ket{x_0} \bigr\|^2 \le (1 + 2s)\, e \qquad \text{for all } 0 \le s \le T .
  \end{equation}
  \item If $P = \proj{0^{n_{\mathrm{work}}}}$, then $\ket{\Psi} = (T + \mu^2)^{-1/2} \sum_{s=0}^T \mu_s \ket{s}_{\mathrm{clk}} \otimes V_s \ket{0^{n_{\mathrm{work}}}}$ satisfies $H^{(\mu)} \ket{\Psi} = 0$ and
  \[
    H^{(\mu)} \succeq \frac{1}{T^2 + (2T + 1)\mu^2} \bigl( I - \proj{\Psi} \bigr).
  \]
\end{enumerate}
\end{lemma}

\begin{proof}
\proofstep{Item~(1).}
Invariance of the legal clock subspace and the lower bound $H_{\mathrm{clk}} \succeq I$ on its orthogonal complement are standard~\cite[Section~14.4]{KSV}. Since $U_T$ is a Hermitian unitary, the $t = T$ summand of $H_{\mathrm{prop}, \mu}$ factors as $\frac{B_T}{1 + \mu^2} M^\dagger M$ for $M = \mu\bra{0}_{\mathrm{clk}, T} \otimes I - \bra{1}_{\mathrm{clk}, T} \otimes U_T$, with $B_T$ commuting with $M^\dagger M$. Hence every term is positive semidefinite, and $H^{(\mu)} \succeq H_{\mathrm{clk}} \succeq I$ on the orthogonal complement of the legal clock subspace.

\proofstep{Item~(2).}
For $\ket{\xi} = \sum_{s=0}^T \mu_s \ket{s}_{\mathrm{clk}} \otimes V_s \ket{x_s}$, we have $H_{\mathrm{clk}}\ket{\xi} = 0$ and $\bra{x_0}D\ket{x_0} \ge \|\ket{x_0} - P\ket{x_0}\|^2$. Since $U_s V_s = V_{s-1}$ and $\mu \ge 1$, each propagation step $1 \le s < T$ contributes $\frac{1}{2}\|\ket{x_s} - \ket{x_{s-1}}\|^2$ and step~$T$ contributes $\frac{\mu^2}{1+\mu^2}\|\ket{x_T} - \ket{x_{T-1}}\|^2 \ge \frac{1}{2}\|\ket{x_T} - \ket{x_{T-1}}\|^2$. Thus $e \ge \|\ket{x_0} - P\ket{x_0}\|^2 + \frac{1}{2}\sum_{s=1}^T \|\ket{x_s} - \ket{x_{s-1}}\|^2$. We write $\ket{x_s} - P\ket{x_0} = (\ket{x_0} - P\ket{x_0}) + \sum_{r=1}^s (\ket{x_r} - \ket{x_{r-1}})$ and apply Cauchy--Schwarz with weights $(1, \sqrt{2}, \dots, \sqrt{2})$ to obtain~\eqref{eq:hist-tele}.

\proofstep{Item~(3).}
For $\ket{\Psi}$, each component is $\ket{x_s} = (T + \mu^2)^{-1/2}\ket{0^{n_{\mathrm{work}}}}$, so $H^{(\mu)}\ket{\Psi} = 0$. For any unit vector $\ket{\xi}$ in the legal clock subspace with $\ket{\xi} \perp \ket{\Psi}$, write $P\ket{x_0} = c\ket{0^{n_{\mathrm{work}}}}$, where $c = \braket{0^{n_{\mathrm{work}}}}{x_0}$. By orthogonality $\ket{\xi} \perp \ket{\Psi}$, unitarity of $V_s$, and~\eqref{eq:hist-tele},
\[
  1 \le \bigl\|\ket{\xi} - c\sqrt{T + \mu^2}\,\ket{\Psi}\bigr\|^2
  = \sum_{s=0}^T \mu_s^2 \bigl\|\ket{x_s} - c\ket{0^{n_{\mathrm{work}}}}\bigr\|^2
  \le \sum_{s=0}^T \mu_s^2 (1 + 2s)\, e
  = \bigl(T^2 + (2T + 1)\mu^2\bigr)\, e .
\]
Together with item~(1) on the orthogonal complement of the legal clock subspace, this proves item~(3).
\end{proof}

Next, let $V = U_T \cdots U_1$ ($T \ge 1$) be a circuit of Hermitian unitaries with ancilla-initialization isometry $J_0$, output projectors $P_{\mathrm{acc}}$ and $P_{\mathrm{rej}} = I - P_{\mathrm{acc}}$, and acceptance POVM element $E_V = J_0^\dagger V^\dagger P_{\mathrm{acc}} V J_0$.

\begin{lemma}[Witness Gap of a History Hamiltonian]\label{lem:hist-witness}
Let $\Pi_{\ge 1/2}$ be a projector on the input register such that $\bra{u}(I - E_V)\ket{u} \ge \frac{1}{4}\|\ket{u}\|^2$ whenever $\Pi_{\ge 1/2} \ket{u} = 0$. Let
\[
  H = H_{\mathrm{clk}} + H_{\mathrm{prop}} + \proj{0}_{\mathrm{clk}, 1} \otimes \bigl(I - J_0 J_0^\dagger\bigr) + \proj{1}_{\mathrm{clk}, T} \otimes P_{\mathrm{rej}},
\]
with $H_{\mathrm{clk}}, H_{\mathrm{prop}}$ from~\eqref{eq:ham-terms}, and set $G_0 = \proj{0^T} \otimes J_0 \Pi_{\ge 1/2} J_0^\dagger$. Then
\[
  (I - G_0) H (I - G_0) \succeq b_0 (I - G_0), \qquad b_0 = \frac{1}{100(T+1)^2} .
\]
\end{lemma}

\begin{proof}
Write $H = H^{(1)} + H_{\mathrm{out}}$, where $H^{(1)}$ is the $\mu = 1$ Hamiltonian of Lemma~\ref{lem:hist-gap} with $P = J_0 J_0^\dagger$ and $D = I - P$, and where $H_{\mathrm{out}} = \proj{1}_{\mathrm{clk}, T} \otimes P_{\mathrm{rej}} \succeq 0$. Both terms preserve the legal clock subspace, which contains $\im(G_0)$, and $H \succeq I \succeq b_0 I$ on its orthogonal complement by Lemma~\ref{lem:hist-gap}(1).

Take any vector $\ket{\xi} = \sum_{t=0}^T \ket{t}_{\mathrm{clk}} \otimes V_t \ket{v_t}$ in the legal clock subspace that is orthogonal to $\im(G_0)$, write $e = \bra{\xi} H \ket{\xi}$ for its energy, and set $\ket{u} = J_0^\dagger \ket{v_0}$ so that $P\ket{v_0} = J_0 \ket{u}$. Since $G_0\ket{\xi} = 0$, we have $\Pi_{\ge 1/2}\ket{u} = 0$, and hence $\|P_{\mathrm{rej}} V J_0 \ket{u}\| \ge \frac{1}{2}\|\ket{u}\|$. Meanwhile,~\eqref{eq:hist-tele} gives $\|\ket{v_t} - J_0 \ket{u}\| \le \sqrt{(1 + 2T)e}$ for all $0 \le t \le T$, and $H_{\mathrm{out}} \preceq H$ gives $\|P_{\mathrm{rej}} V \ket{v_T}\| \le \sqrt{e}$. By the triangle inequality,
\[
  \frac{1}{2}\|\ket{u}\| \le \bigl\|P_{\mathrm{rej}} V \ket{v_T}\bigr\| + \bigl\|P_{\mathrm{rej}} V(\ket{v_T} - J_0 \ket{u})\bigr\| \le \bigl(1 + \sqrt{1 + 2T}\bigr)\sqrt{e},
\]
so $\|\ket{v_t}\| \le \|\ket{u}\| + \|\ket{v_t} - J_0\ket{u}\| \le (2 + 3\sqrt{1 + 2T})\sqrt{e}$ for every $0 \le t \le T$. We square and sum over $t$, using $(2 + 3\sqrt{1 + 2T})^2 \le 100(T + 1)$ for $T \ge 1$, to get $\|\ket{\xi}\|^2 \le 100(T + 1)^2 e = e/b_0$.
\end{proof}

\subsection{The \texorpdfstring{$\{I, X, Z\}$}{\{I, X, Z\}} History Hamiltonian}\label{app:ham}

Let $C_x = U_T \cdots U_1$ be the amplified real-valued circuit of Section~\ref{sec:clock}, with ancilla index set $I_{\mathrm{anc}}$, ancilla-initialization isometry $J_0$, acceptance POVM element $E_{C_x}$, and real symmetric gates $U_t$ expanding over $\{I, X, Z\}$. Form the Feynman--Kitaev Hamiltonian $H_{\mathrm{FK}} = H_{\mathrm{clk}} + H_{\mathrm{prop}} + H_{\mathrm{in}} + H_{\mathrm{out}}$ using~\eqref{eq:ham-terms}, $H_{\mathrm{in}} = \proj{0}_{\mathrm{clk}, 1} \otimes \sum_{j \in I_{\mathrm{anc}}} \proj{1}_j$, and $H_{\mathrm{out}} = \proj{1}_{\mathrm{clk}, T} \otimes P_{\mathrm{rej}}$, with $b_0 = 1/(100(T + 1)^2)$, $a = b_0/4$, and $b = b_0/2$.

\begin{proof}[Proof of Lemma~\ref{lem:ham}]
\proofstep{Threshold projector and item~(2).}
Work in a product eigenbasis of $E_x$ across the $\ell_0$ witness registers. On a product eigenvector with $E_x$-eigenvalues $(t_1, \dots, t_{\ell_0})$, the eigenvalue of $E_{C_x}$ is the probability that independent $\operatorname{Bernoulli}(t_j)$ variables average at least $3/5$. Whenever every $t_j < 7/12 = 3/5 - 1/60$, Hoeffding's inequality~\cite{Hoe} bounds this probability by $e^{-2\ell_0/60^2} < 1/2$ (for $\ell_0 = \Theta(\log(T + 1))$ large enough), so $\Pi_{\ge 1/2} = \Pi_{\ge 1/2}(E_{C_x})$ annihilates that vector. Hence every product eigenvector in $\im(\Pi_{\ge 1/2})$ has $t_j \ge 7/12$ in some register, which gives~\eqref{eq:slots} and in particular $\Pi_{\ge 1/2} = 0$ on no-instances ($\|E_x\| \le 1/3$).

\proofstep{Honest energy, witness gap, and rounding.}
For $\sigma^{\otimes \ell_0}$ with $\Tr(E_x \sigma) \ge 2/3 = 3/5 + 1/15$, Hoeffding's inequality and~\eqref{eq:ell0} give $\Tr((I - E_{C_x})\sigma^{\otimes \ell_0}) \le e^{-2\ell_0/225} \le c_{\mathrm{amp}}/(T + 1)^3$. We map $\sigma^{\otimes \ell_0}$ by the history-state isometry $\ket{\psi} \mapsto (T + 1)^{-1/2} \sum_{t=0}^T \ket{t}_{\mathrm{clk}} \otimes U_t \cdots U_1 J_0 \ket{\psi}$ (efficient by Remark~\ref{rem:impl}) to obtain $\sigma_{\mathrm{hist}}$. Then $H_{\mathrm{clk}}$, $H_{\mathrm{prop}}$, and $H_{\mathrm{in}}$ annihilate $\sigma_{\mathrm{hist}}$, so
\[
  \Tr(H_{\mathrm{FK}}\sigma_{\mathrm{hist}}) = \frac{1}{T+1}\Tr((I - E_{C_x})\sigma^{\otimes \ell_0}) \le c_{\mathrm{amp}}/(T + 1)^4.
\]

On $\ker \Pi_{\ge 1/2}$ we have $I - E_{C_x} \succeq \frac{1}{2}I \succeq \frac{1}{4}I$, and $\sum_{j \in I_{\mathrm{anc}}} \proj{1}_j \succeq I - J_0 J_0^\dagger$, so Lemma~\ref{lem:hist-witness} gives $(I - G_0) H_{\mathrm{FK}} (I - G_0) \succeq b_0 (I - G_0)$. Each term of $H_{\mathrm{FK}}$ has locality at most $6$ (three clock qubits and at most three work qubits acted on by $U_t$). We round the $\{I, X, Z\}$ Pauli coefficients of $H_{\mathrm{FK}}$ to rationals of polynomial bit length with total $\ell_1$ error at most $b_0/10$. This preserves locality at most $k_0 = 6$ (item~(1)) and gives $\|H - H_{\mathrm{FK}}\| \le b_0/10$. For $c_{\mathrm{amp}} \le 1/1000$, we obtain
\[
  \Tr(H\sigma_{\mathrm{hist}}) \le \frac{b_0}{5} \le a, \qquad
  (I - G_0)H(I - G_0) \succeq \frac{9}{10} b_0 (I - G_0) \succeq b(I - G_0),
\]
which proves items~(3)--(4).
\end{proof}

\subsection{Necessity of Four Oracle Bits}\label{app:four-bits}

\begin{proof}[Proof of Proposition~\ref{rem:four-bits}]
In the setting of Proposition~\ref{rem:four-bits}, we set $w(s) = \dim\operatorname{span}\{e_t : s_t = 1\}$ for $s \in \bits^3$, write $f_R$ for the $|R| \times |R|$ matrix of $\Pi_R f \Pi_R$ in the basis $\{\ket{z} : z \in R\}$, and let $\mathcal{G} \subseteq \im(\Pi_R)$ be its ground space with projector $\Pi_{\mathcal{G}}$. Suppose $\dim \mathcal{G} = 2$. We show that $\mathcal{G}$ has an orthogonal basis of two vectors with disjoint supports in $R$, so every $\Pi_{\mathcal{G}}\,\diag(d)\,\Pi_{\mathcal{G}}$ is diagonal in that basis and all such operators commute. We split $(e_1, e_2, e_3)$ into two cases: triples whose distinct nonzero spans are linearly independent (Case~1, where $f$ has nonpositive off-diagonal entries) and pairwise independent triples spanning a two-dimensional space (Case~2).

\proofstep{Case 1: all off-diagonal entries of $f$ are nonpositive.}
This covers every triple outside Case~2: the distinct one-dimensional subspaces spanned by the nonzero vectors among $e_1, e_2, e_3$ are linearly independent and partition $\{t \in \{1, 2, 3\} : e_t \ne 0\}$ into disjoint subsets $S_1, \dots, S_k$. For each $s \in \bits^3$, $w(s)$ counts how many subsets $S_j$ have $s|_{S_j} \ne 0$, so
\[
  f = \sum_{j=1}^k \bigl(I - \proj{+\cdots+}\bigr)_{S_j}.
\]
Its $j$-th summand has nonpositive off-diagonal entries (each $0$ or $-2^{-|S_j|}$). Thus $f_R$ splits across the connected components of the graph on $R$ with edges $\{\{x, y\} \subseteq R : f_{xy} < 0\}$. On each component, we apply Perron--Frobenius to $cI - f_R$ for large $c$ to see that the minimum eigenvalue is simple. Any two-dimensional ground space $\mathcal{G}$ is therefore spanned by two eigenvectors with disjoint supports in $R$.

\proofstep{Case 2: $(e_1, e_2, e_3)$ are pairwise independent with $\dim\operatorname{span}\{e_1, e_2, e_3\} = 2$.}
Here every $t$-element subset of $\{e_1, e_2, e_3\}$ has rank $\min\{2, t\}$, so $w(s) = 2 - 2\ind\{s = 000\} - \ind\{\operatorname{wt}(s) = 1\}$. In the computational basis,
\begin{align*}
  8 f_{xy}
  &= \sum_{s \in \bits^3} \bigl(2 - 2\ind\{s = 000\} - \ind\{\operatorname{wt}(s) = 1\}\bigr)(-1)^{s \cdot (x \oplus y)} \\
  &= 16\,\ind\{x = y\} - 2 - \sum_{t=1}^3 (-1)^{x_t \oplus y_t}.
\end{align*}
With $\sigma_r = ((-1)^{r_1}, (-1)^{r_2}, (-1)^{r_3}) \in \{\pm 1\}^3$, we have $\sum_{t=1}^3 (-1)^{x_t \oplus y_t} = \sigma_x \cdot \sigma_y = 3 - 2\operatorname{wt}(x \oplus y)$, and thus
\begin{equation}\label{eq:fb-gram}
  8 f_{xy} = 16\, \ind\{x = y\} - G_{xy}, \qquad
  G_{xy} = 2 + \sigma_x \cdot \sigma_y = 5 - 2\operatorname{wt}(x \oplus y) .
\end{equation}
Let $G_R = (G_{xy})_{x, y \in R}$ have eigenvalues $\mu_1 \ge \mu_2 \ge \cdots$. Since $8f_R = 16I - G_R$, the assumption $\dim \mathcal{G} = 2$ means $\mu_1 = \mu_2$.

We first show $\mu_2 \le 8$. As the Gram matrix of $\{(\sqrt{2}, \sigma_r) \in \R^4 : r \in R\}$, $G_R$ is positive semidefinite with $\Tr(G_R) = 5|R|$. Define $\ket{\mathbf{1}_R} = \sum_{r \in R} \ket{r} \in \im(\Pi_R)$ and, on $(\C^2)^{\otimes 3}$, $\ket{c_t} = \sum_{r \in \bits^3} (-1)^{r_t} \ket{r}$ for $t \in \{1, 2, 3\}$. These three coordinate sign vectors are mutually orthogonal with $\|\ket{c_t}\|^2 = 8$, so Bessel's inequality gives
\[
  \bra{\psi} G_R \ket{\psi} = 2\bigl|\braket{\mathbf{1}_R}{\psi}\bigr|^2 + \sum_{t=1}^3 \bigl|\braket{c_t}{\psi}\bigr|^2 \le 8\|\ket{\psi}\|^2
\]
for every $\ket{\psi} \in \im(\Pi_R)$ with $\braket{\mathbf{1}_R}{\psi} = 0$. Every unit vector in the span of two orthonormal eigenvectors of $G_R$ with eigenvalues $\mu_1, \mu_2$ has Rayleigh quotient at least $\mu_2$. Since $|R| \ge 2$, this two-dimensional subspace intersects $\ket{\mathbf{1}_R}^\perp$ nontrivially, so $\mu_2 \le 8$.

Next, $R$ must contain an antipodal pair $\{r, r \oplus 111\}$. Otherwise every pair $x, y \in R$ has $\operatorname{wt}(x \oplus y) \le 2$, so $G_{xy} \ge 1$ on $R \times R$. By Perron--Frobenius, $\mu_1$ would then be simple, which contradicts $\mu_1 = \mu_2$. If $|R| = 2$, then $\mathcal{G} = \im(\Pi_R)$ and all projected diagonal operators $\Pi_{\mathcal{G}}\,\diag(d)\,\Pi_{\mathcal{G}}$ commute.

Assume now that $|R| \ge 3$. Any $z \in R \setminus \{r, r \oplus 111\}$ has Hamming distance~$1$ from $r$ or $r \oplus 111$, so $R$ contains adjacent strings $x, y$ with $\operatorname{wt}(x \oplus y) = 1$. Their sum $\ket{u} = \ket{x} + \ket{y}$ satisfies
\[
  \bra{u} G_R \ket{u} = 5 + 5 + 6 = 8\|\ket{u}\|^2.
\]
Combined with $\mu_1 = \mu_2 \le 8$, this forces $\mu_1 = \mu_2 = 8$ and $G_R \ket{u} = 8\ket{u}$.

Finally, for every $z \in R \setminus \{x, y\}$, since $G_R \ket{u} = 8\ket{u}$ and $\braket{z}{u} = 0$, we have
\[
  \bra{z} G_R \ket{u} = 10 - 2\bigl(\operatorname{wt}(z \oplus x) + \operatorname{wt}(z \oplus y)\bigr) = 0.
\]
Hence $\operatorname{wt}(z \oplus x) + \operatorname{wt}(z \oplus y) = 5$, which forces $z \in \{x \oplus 111, y \oplus 111\}$. Meanwhile, $5|R| = \Tr(G_R) \ge \mu_1 + \mu_2 = 16$ requires $|R| \ge 4$, so we must have $R = \{x, y, x \oplus 111, y \oplus 111\}$. The complementary vector $\ket{u'} = \ket{x \oplus 111} + \ket{y \oplus 111}$ also satisfies $G_R \ket{u'} = 8\ket{u'}$, while $\mu_3 \le \Tr(G_R) - (\mu_1 + \mu_2) = 4 < 8$. Thus $\mathcal{G} = \operatorname{span}\{\ket{u}, \ket{u'}\}$ has an orthogonal basis of vectors with disjoint supports, and all projected diagonal operators $\Pi_{\mathcal{G}}\,\diag(d)\,\Pi_{\mathcal{G}}$ commute.
\end{proof}
\par

\section{Code Parameters and Phase-State Preparation}\label{app:code}

Appendix~\ref{app:code-params} verifies the asymptotic inequalities for~\eqref{eq:code-params} and Theorem~\ref{thm:code-sampler}. Appendix~\ref{app:prepare} proves Lemma~\ref{code:prepare} for coherent phase-state preparation on local query patterns using a tensor-product hybrid bound (Claim~\ref{cl:product}), which we reuse in Lemma~\ref{se-b:prep}.

\subsection{Asymptotic Parameter Verification}\label{app:code-params}

For any query pattern of Definition~\ref{def:shape} ($2 \le c\,m_0 \le 15$) in regime~\eqref{code:regime}, set $\Lambda = \lambda + O(1)$ and fix the hidden constants of~\eqref{eq:code-params} in four steps:
\begin{enumerate}[label=(\roman*), leftmargin=2.4em]
  \item $C_{\mathrm{act}}$ large enough to make the list-recovery union bound below exponentially small;
  \item $C_{\mathrm{sp}}\log 2 > 2C_{\mathrm{act}}$ for the phase-spectrum bound (Lemma~\ref{code:phase});
  \item $h = \Theta(\Lambda^2/\rho)$ with $\rho nh \ge 4t_{\max}$, and $d = \Theta(1/\rho)$ with $d \ge 9c\,m_0/\rho$ (so $k_* d > 6nh$);
  \item $C_{\mathrm{reg}}$ in~\eqref{code:regime} large enough that $h, d \le n$ and $q^{-k_* d} \le e^{-(C_{\mathrm{act}}/2)n\Lambda}$, and $c_{\mathrm{reg}} \le 1/20$ small enough for the pattern-specific upper bounds on $K + \rho n$. In particular, for the trine pattern (Section~\ref{sec:overlap}), $\kappa_0 = 3/2$, $0 < \rho = O(1/m) \le c_{\mathrm{reg}}$, $\rho n = \Omega(\lambda^2/\rho) \ge C_{\mathrm{reg}}\lambda^2$, and $K = \lceil (\kappa_0 + 4\rho)n \rceil$ satisfy~\eqref{code:regime} with $n < K < 2n$ and $K + \rho n \le 2n$.
\end{enumerate}

With $A = \Theta(n^6)$ and $q_0 = 2^{e_0} = \Theta(n^{12})$ ($e_0$ odd, $q = q_0^3 = \Theta(n^{36})$), every inequality of Section~\ref{sec:codesampler} follows by comparing polynomial and exponential orders:
\begin{itemize}
  \item \emph{Dimensions and proof length.} Regime~\eqref{code:regime} gives $\Lambda \le \sqrt{n}$, $\Lambda \le h \le n$, $d \le n$, $kd = O(n^3)$, and proof length $kd\log_2 q = \Theta(n\lambda^2\rho^{-2}\log n)$, which simplifies to $\Theta(n^2\log n)$ when $n\rho^2 = \Theta(\lambda^2)$ and proves Theorem~\ref{thm:code-sampler}(4). Moreover, $p_{\mathrm{act}} \le 1$, $cnh + A\Lambda < q_0 - 1$, $n < kd < q_0 - 1$, and $A\Lambda + 1 \le q$. These suffice to assign distinct block representatives and auxiliary points in $\mathbb{F}_{q_0}^\times$, reduce modulo $X^{q_0 - 1} - \gamma$ in Claim~\ref{cl:folded}, and bound the number of perturbation supports $S$ in Lemma~\ref{code:decode}.
  \item \emph{Folded interpolation and list recovery.} For $1 \le J \le 2^\lambda$, $N_{\mathrm{seq}} = n^8 J$, and a suitable additive constant in $\Lambda = \lambda + O(1)$, we have
  \[
    m_{\mathrm{var}} = 2\lceil \log_n(AN_{\mathrm{seq}})\rceil + 2 \le 2\log_n J + O(1) \le \Lambda \le \sqrt{n}.
  \]
  Hence
  \[
    \binom{n + m_{\mathrm{var}}}{m_{\mathrm{var}}} \ge (n/m_{\mathrm{var}})^{m_{\mathrm{var}}} > AN_{\mathrm{seq}},
  \]
  $nkd < A/2$, and $L_0 = n q_0^{m_{\mathrm{var}} - 1} = (nJ)^{O(1)}$. In Lemma~\ref{lem:lists}, $(J + 1)^\nu = e^{O(n\Lambda)}$, $q^{-k_* d} \le e^{-(C_{\mathrm{act}}/2)n\Lambda}$, and $\ell_{\mathrm{tot}} J \log(q^{hd} + 1) = o(n\Lambda N_{\mathrm{seq}})$, so choosing $C_{\mathrm{act}}$ large enough gives
  \[
    (J + 1)^\nu \bigl(e^{-(C_{\mathrm{act}}/2)n\Lambda} + q^{-k_* d}\bigr) \le e^{-2n\Lambda}, \qquad
    \bigl(q^{hd} + 1\bigr)^{\ell_{\mathrm{tot}} J} \le e^{n\Lambda N_{\mathrm{seq}}}.
  \]
  This bounds the failure probability by $e^{-n\Lambda N_{\mathrm{seq}}} \le \tfrac{1}{2}e^{-n^9 J}$.
  \item \emph{Sampler errors.} Since $d \ge 2m_0$ and $c\,m_0 n \ge d/2$, Lemma~\ref{code:decode} gives $\epsilon_{\mathrm{dec}} = O(n\,q^{-hd/2})$. Using $|\cB| = q^{hd} = 2^{\Omega(\Lambda^2 \log n)}$, all four error terms in Theorem~\ref{thm:code-sampler}(2)--(3) ($\epsilon_{\mathrm{code}} = e^{-n^9}$, $\epsilon_{\mathrm{dec}} = O(n\,q^{-hd/2})$, $\epsilon_{\mathrm{ph}} = e^{-\Omega(n\Lambda)}$, $\epsilon_{\mathrm{prep}} = O(n|\cB|^{-1/2})$) are $2^{-\Omega(\lambda^2)}$, and the same holds for $\epsilon_{\mathrm{prep}}$ in~\eqref{se-b:eq-prep}.
\end{itemize}

\begin{remark}[Choosing Concrete Constants]\label{rem:concrete-constants}
We leave universal constants implicit in $O(\cdot)$ and $\Omega(\cdot)$, since their exact values play no conceptual role. First fix the hidden constants of steps~(i)--(iv) above (starting from $\Lambda = \lambda + O(1)$) in order, for $A, h, d, p_{\mathrm{act}}, t_{\max}$. For a given instance, set $\ell_0$, $L_{\mathrm{maj}}$, and $r_{\mathrm{fil}}$ as in Sections~\ref{sec:clock}, \ref{sec:violation}, \ref{sec:samp-exact}, and~\ref{sec:filter}, choose a power-of-two number of copies $N$ so that each protocol's concentration margin ($n\rho^2$, $\gamma_{\mathrm{pass}} N$, the sampling margins of Section~\ref{sec:sampling} and Appendix~\ref{ex6:samp}, and $(\rho')^2 N$ in Appendix~\ref{app:strict}) exceeds $\Lambda^2$ by a large enough constant factor, and set $q_0 = 2^{e_0}$ for the least odd $e_0 \ge 12\log_2 n$ (with $n = mN$).
\end{remark}

\subsection{Coherent Phase-State Preparation for Local Patterns}\label{app:prepare}

To prove Lemma~\ref{code:prepare} for a local query pattern, we prepare each block's phase state and uncompute its input register independently using the near-orthogonality of distinct block phase states over the random coordinate oracles. We begin with a hybrid bound for tensor products of independent random maps.

\begin{claim}[Tensor Product of Random Maps]\label{cl:product}
Let $(C_i, \widetilde{C}_i)_{i=1}^{n'}$ be mutually independent pairs of random linear maps on disjoint tensor factors, where each $C_i$ is an isometry, $\E[\widetilde{C}_i^\dagger \widetilde{C}_i] = I$, and $\E[(C_i - \widetilde{C}_i)^\dagger (C_i - \widetilde{C}_i)] \preceq \epsilon_i^2 I$. Then
\[
  \E\biggl[\Bigl(\bigotimes_i \widetilde{C}_i\Bigr)^\dagger\Bigl(\bigotimes_i \widetilde{C}_i\Bigr)\biggr] = I, \qquad
  \E\biggl[\Bigl(\bigotimes_i C_i - \bigotimes_i \widetilde{C}_i\Bigr)^\dagger\Bigl(\bigotimes_i C_i - \bigotimes_i \widetilde{C}_i\Bigr)\biggr] \preceq \biggl(\sum_i \epsilon_i\biggr)^2 I.
\]
\end{claim}

\begin{proof}
The identity holds by independence. Telescoping $\bigotimes_i C_i - \bigotimes_i \widetilde{C}_i = \sum_{i=1}^{n'} R_i$ with
\[
  R_i = \Bigl(\bigotimes_{j < i}\widetilde{C}_j\Bigr) \otimes (C_i - \widetilde{C}_i) \otimes \Bigl(\bigotimes_{j > i} C_j\Bigr),
\]
independence together with $C_j^\dagger C_j = I$ and $\E[\widetilde{C}_j^\dagger \widetilde{C}_j] = I$ gives $\E[R_i^\dagger R_i] \preceq \epsilon_i^2 I$. Applying the $L^2$ triangle inequality to $\sum_i R_i \ket{v}$ for any fixed unit vector $\ket{v}$ gives the operator inequality.
\end{proof}

\begin{proof}[Proof of Lemma~\ref{code:prepare}]
Write $\mathbf{H} = \{H_{i,t}\}_{i \in [n],\, t \in [\nu_{\mathrm{b}}]}$ for the family of coordinate oracles, and identify $\cA \cong \prod_{i=1}^n \cB^{c\,m_0}$. Fix a block~$i$. Each $\mathsf{in}_{i,t} \colon \cB^{c\,m_0} \to \cB^{\ell_{i,t}}$ is surjective and $\Fq$-linear (Section~\ref{code:definition}). Writing $\widetilde{z}_{i,t}(y) = H_{i,t}(\mathsf{in}_{i,t}(y)) \oplus (k_{\mathrm{mask}})_{i,t}$ and $\widetilde{z}_i(y) = (\widetilde{z}_{i,1}(y), \dots, \widetilde{z}_{i,\nu_{\mathrm{b}}}(y))$, define the \emph{block phase state}
\[
  \ket{g_u} = |\cB|^{-c\,m_0/2} \sum_{y \in \cB^{c\,m_0}} (-1)^{u \cdot \widetilde{z}_i(y)}\, \ket{y}
  \qquad (u \in \bits^{\nu_{\mathrm{b}}}),
\]
so $\ket{g_s} = \bigotimes_{i=1}^n \ket{g_{s_i}}$. A polynomial-size unitary $U_u$ prepares $\ket{g_u}$ from $\ket{0}$ by starting from the uniform superposition over $y \in \cB^{c\,m_0}$ and applying phase queries computing $(-1)^{u_t \widetilde{z}_{i,t}(y)}$ for each $t \in [\nu_{\mathrm{b}}]$. Applying these controlled phase queries coherently on the register $\ket{u}$ maps $\ket{u}\ket{0} \mapsto \ket{u}\ket{g_u}$.

For distinct $u, v \in \bits^{\nu_{\mathrm{b}}}$, choose $t$ with $u_t \ne v_t$. Uniformity and independence of $H_{i,t}$ give $\E_{\mathbf{H}}[\braket{g_v}{g_u}] = 0$ (as in Lemma~\ref{code:covariance}), and averaging $|\braket{g_v}{g_u}|^2$ over $\mathbf{H}$ cancels the mask signs and gives zero contribution from any pair $(y, y')$ with $\mathsf{in}_{i,t'}(y) \ne \mathsf{in}_{i,t'}(y')$ for some $t'$ satisfying $u_{t'} \ne v_{t'}$. Since $\mathsf{in}_{i,t}$ is surjective and $\ell_{i,t} \ge 1$, we obtain
\begin{equation}\label{eq:local-overlap}
  \E_{\mathbf{H}}\bigl[\bigl|\braket{g_v}{g_u}\bigr|^2\bigr]
  \le \Pr_{y, y'}\bigl[\mathsf{in}_{i,t}(y) = \mathsf{in}_{i,t}(y')\bigr] = |\cB|^{-\ell_{i,t}} \le |\cB|^{-1}.
\end{equation}

To uncompute $\ket{u}$ coherently, iterate over all $N_{\mathrm{b}} = 2^{\nu_{\mathrm{b}}}$ strings $v \in \bits^{\nu_{\mathrm{b}}}$ in a fixed order and apply $W_v = I + (X^v - I) \otimes \proj{g_v}$ (implemented by applying $U_v^\dagger$, applying $X^v$ to the first register controlled on the second register being $\ket{0}$, and applying $U_v$). Write $C_i$ for the resulting block isometry and $\widetilde{C}_i \colon \ket{u} \mapsto \ket{0}\ket{g_u}$ for the ideal block map. On input $\ket{u}$, the step $v = u$ uncomputes $\ket{u}$ to $\ket{0}$ exactly, while for every $v \ne u$ we have $\|(W_v - I)(\ket{w}\ket{g_u})\| \le 2|\braket{g_v}{g_u}|$ for both $w = u$ and $w = 0$ (since $\|X^v - I\| \le 2$), so unitarity gives $\|(C_i - \widetilde{C}_i)\ket{u}\| \le 2\sum_{v \ne u} |\braket{g_v}{g_u}|$. Applying Cauchy--Schwarz and~\eqref{eq:local-overlap},
\[
  \Tr\Bigl(\E_{\mathbf{H}}\bigl[(C_i - \widetilde{C}_i)^\dagger(C_i - \widetilde{C}_i)\bigr]\Bigr)
  \le 4(N_{\mathrm{b}} - 1) \sum_{u} \sum_{v \ne u} \E_{\mathbf{H}}\bigl[|\braket{g_v}{g_u}|^2\bigr]
  \le \frac{4N_{\mathrm{b}}(N_{\mathrm{b}} - 1)^2}{|\cB|} = \epsilon_i^2,
\]
where $\epsilon_i = 2\sqrt{N_{\mathrm{b}}}\,(N_{\mathrm{b}} - 1)|\cB|^{-1/2}$. Since $\E_{\mathbf{H}}[(C_i - \widetilde{C}_i)^\dagger(C_i - \widetilde{C}_i)]$ is positive semidefinite, its operator norm is at most its trace, so $\E_{\mathbf{H}}[(C_i - \widetilde{C}_i)^\dagger(C_i - \widetilde{C}_i)] \preceq \epsilon_i^2 I$, while $C_i^\dagger C_i = I$ and $\E_{\mathbf{H}}[\widetilde{C}_i^\dagger \widetilde{C}_i] = I$. Since distinct blocks use independent coordinate oracles, applying Claim~\ref{cl:product} to $C_{\mathrm{prep}} = \bigotimes_{i=1}^n C_i$ gives~\eqref{code:prep-error} with error $n\epsilon_i = \epsilon_{\mathrm{prep}}$. Under~\eqref{code:budget}, we have $\nu_{\mathrm{b}} \le 13$, so $N_{\mathrm{b}} = O(1)$ and $C_{\mathrm{prep}}$ has size $\poly(n)$.
\end{proof}
\par

\section{Analysis of the 12-Qubit Encoding and the Local-Term Test}\label{app:exact}

We collect deferred proofs from Sections~\ref{sec:exact} and~\ref{sec:samp-exact}: Theorem~\ref{thm:exact} (Appendix~\ref{ex6:enc}), code instantiation (Appendix~\ref{ex6:code}), real $\{X, Z\}$-diagonal compilation and random-basis checks (Lemmas~\ref{lem:compile},~\ref{ex6:local-avg}, and~\ref{ex6:readout} in Appendix~\ref{ex6:history}), and Theorem~\ref{thm:samp-exact} (Appendix~\ref{ex6:samp}).

\subsection{Spectral Gap and Pauli Measurements of the 12-Qubit Encoding}\label{ex6:enc}

\begin{proof}[Proof of Theorem~\ref{thm:exact}]
Keeping the notation of Section~\ref{sec:exact-block} (which constructed $R$, $U$, and the decoding map), we prove~\eqref{ex6:full}--\eqref{ex6:gap}, tightness of~$1/4$, and the circuits. Since $\Pi_{R_0} f \Pi_{R_0}$ is diagonal in the coset basis $\{\ket{\theta_s}\}$ while $\Pi_R$ preserves each four-coset subspace and imposes a zero-sum constraint,~\eqref{ex6:gap} reduces to four-dimensional problems. Step~1 computes the coset averages $\overline{w}(s)$, and Steps~2 and~3 bound the weight on each four-coset subspace (using the zero-sum constraint only on $V_{s_0}$, $V_{s_0 \oplus \ell}$, and subspaces with two affected cells).

\proofstep{Step 1: cell ranks and $\mathcal{K}$-coset averages.}
Each cell has rank in $[0, 3]$, so $0 \preceq f \preceq 15\, I$, and $\Pi_{R_0} f \Pi_{R_0}$ is diagonal in $\{\ket{\theta_s}\}$ with eigenvalues $\overline{w}(s) = \frac{1}{4}\sum_{k \in \mathcal{K}} w(s \oplus k)$. On a cell with three singletons, let $p \in \Ftwo$ be the parity of its three choice bits, with $p_{\mathrm{cell}} = 0$ for an even cell and $p_{\mathrm{cell}} = 1$ for corner~$11$.

Every $k \in \mathcal{K}$ acts identically on both bits of each pair, so it preserves singletons and swaps empty with full pairs. Thus the non-singleton set $\mathcal{N}$ is a coset invariant, and each cell's average rank depends only on its singleton count (and $p$ if all three are singletons):
\begin{itemize}
  \item \emph{Three singletons.} Rank $2 + \ind\{p \ne p_{\mathrm{cell}}\}$ (rank excess $\ind\{p \ne p_{\mathrm{cell}}\}$). Each $k(\alpha, \beta)$ flips an even number of the three choice bits since $\alpha \oplus \beta \oplus (\alpha \oplus \beta) = 0$, so $p$ is constant across $s \oplus \mathcal{K}$, and the $K_4$ rank formula (Section~\ref{sec:exact-block}) gives constant rank $2 + \ind\{p \ne p_{\mathrm{cell}}\}$ across the coset.
  \item \emph{One or two singletons.} Average rank $5/2$ (rank excess $1/2$). A full pair spans only its own query vectors and $111$ (rank~$2$), so adjoining any query vector from another pair gives rank~$3$. Thus a cell with two singletons takes ranks $(2, 2, 3, 3)$ across $s \oplus \mathcal{K}$, and a cell with one singleton takes $(1, 3, 3, 3)$, both averaging to~$5/2$.
  \item \emph{Zero singletons.} Average rank $9/4$ (rank excess $1/4$). Each $k(\alpha, \beta)$ preserves the parity of the full-pair count, so a cell with an even number of full pairs takes ranks $(0, 3, 3, 3)$ across the coset, and one with an odd number takes $(2, 2, 2, 3)$, both averaging to~$9/4$.
\end{itemize}
Thus $\overline{w}(s)$ is $10$ plus the total rank excess across the five cells.

\proofstep{Step 2: subspaces with $\mathcal{N} = \varnothing$ and~\eqref{ex6:full}.}
Write $V_s = \operatorname{span}\{\ket{\theta_{s \oplus t}} : t \in \mathcal{J}\}$ for $\mathcal{J} = \{0, u, v, u \oplus v\}$. Every $t \in \mathcal{J}$ is $00$ or $11$ on each pair, so all four cosets of $V_s$ share the same set $\mathcal{N}$. By Section~\ref{sec:exact-block}, $\Pi_R$ preserves $V_s$ and imposes $\sum_{t \in \mathcal{J}} \alpha_{s \oplus t} = 0$ on vectors $\sum_{t \in \mathcal{J}} \alpha_{s \oplus t}\ket{\theta_{s \oplus t}} \in \im(\Pi_R) \cap V_s$.

Suppose $\mathcal{N} = \varnothing$. Neither $u$ nor $v$ acts on $(A_0, B_0, C_1)$, so the fifth cell has constant parity across $V_s$, while the four grid-corner parities sum to $1 \pmod 2$ (Section~\ref{sec:exact-block}) so at least one corner is unsatisfied on every coset. If the fifth cell is unsatisfied, every basis state in $V_s$ has weight at least~$12$. Every coset with the fifth cell satisfied has a unique representative satisfying $c_{A_0} = c_{B_0} = c_{C_1} = 0$, so these $8$ cosets split into $V_{s_0}$ and $V_{s_0 \oplus \ell}$, each with ordered weights $(11, 11, 13, 13)$ (since adding $u$ flips the parities of corners $(11, 00)$ and adding $v$ flips $(10, 01)$). Both $U\ket{0} \in V_{s_0}$ and $U\ket{1} \in V_{s_0 \oplus \ell}$ satisfy the zero-sum constraint on cosets of exact weight~$11$, proving~\eqref{ex6:full}. In either subspace, any $\ket{\psi} \in \im(\Pi_R) \cap \im(U)^\perp$ has coordinates $(x, x, y, z)$ with $y + z = -2x$, so Cauchy--Schwarz gives $|y|^2 + |z|^2 \ge 2|x|^2$ and $\bra{\psi}(f - 11I)\ket{\psi} = 2(|y|^2 + |z|^2) \ge \|\ket{\psi}\|^2$.

\proofstep{Step 3: subspaces with $\mathcal{N} \ne \varnothing$,~\eqref{ex6:gap}, and exactness of~$1/4$.}
Call a cell \emph{affected} if it meets $\mathcal{N}$. We consider five cases by affected-cell count. In the first four, every coset in $V_s$ has rank excess at least $5/4$ (weight at least $11 + 1/4$), and only the last uses the zero-sum constraint:
\begin{itemize}
  \item \emph{$5$ affected cells.} Each contributes rank excess at least $1/4$, total at least $5/4$.
  \item \emph{$4$ affected cells.} At least $3$ affected cells each share a singleton with the unaffected cell (rank excess $1/2$ each), plus at least $1/4$ from the fourth, total at least $7/4$.
  \item \emph{$3$ affected cells.} No cell can lie wholly in $\mathcal{N}$ (otherwise it would affect at least $4$ cells), so all $3$ contribute $1/2$, total $3/2$.
  \item \emph{$1$ affected cell.} The pair incidences across $(A_0, A_1, B_0, B_1, C_0, C_1)$ are $(3, 2, 3, 2, 4, 1)$, so $\mathcal{N} = \{C_1\}$. The fifth cell contributes $1/2$ and the four unaffected grid corners contribute at least~$1$ by Step~2, total at least $3/2$.
  \item \emph{$2$ affected cells (the zero-sum case).} By the incidence counts, $\mathcal{N}$ is $\{A_1\}$ or $\{B_1\}$, so the two affected cells contribute rank excess~$1$. The two remaining grid corners are $(00, 01)$ or $(00, 10)$. Adding $u$ and $v$ flips their parities independently while leaving the fifth cell unchanged, so $V_s$ has weights $(11, 12, 12, 13)$ up to permutation, plus the rank excess of the fifth cell. Ordering the coset basis states of $V_s$ as $\ket{b_0}, \ket{b_1}, \ket{b_2}, \ket{b_3}$ by nondecreasing weight, any $\ket{\psi} = \sum_{j=0}^3 x_j \ket{b_j} \in \im(\Pi_R) \cap V_s$ has $x_0 = -(x_1 + x_2 + x_3)$, so Cauchy--Schwarz gives $|x_0|^2 \le 3(|x_1|^2 + |x_2|^2 + |x_3|^2)$, $\|\ket{\psi}\|^2 \le 4(|x_1|^2 + |x_2|^2 + |x_3|^2)$, and
  \[
    \bra{\psi}(f - 11I)\ket{\psi} \ge |x_1|^2 + |x_2|^2 + 2|x_3|^2 \ge \frac{1}{4}\|\ket{\psi}\|^2.
  \]
\end{itemize}
Summing over all orthogonal subspaces $V_s$ (using $(f - 11I)\Pi_U = 0$ to eliminate cross terms) proves~\eqref{ex6:gap}. On $V_{0^{12}}$, all six pairs lie in $\mathcal{N}$, so every state in $V_{0^{12}} \cap \im(\Pi_R)$ has weight $5 \cdot 9/4 = 11 + 1/4$. Thus the gap~$1/4$ is tight.

\proofstep{Step 4: measurement POVM and constant-size exact circuit.}
By Section~\ref{sec:exact-block}, the deterministic decoding map on $R$ gives the Pauli POVM elements $(I + \zeta P)/4$ on $\im(U)$. To encode $\ket{j}$ ($j \in \bits$), initialize $(\alpha, \beta)$ in $\ket{+}\ket{+}$, $t$ in $\ket{-}$, and an ancilla in $\ket{0}$, and apply a Fredkin gate controlled on $j$ between $t$ and the ancilla. This maps each basis state $\ket{\alpha, \beta, t, 0, j}$ to $\ket{\alpha, \beta, (1 \oplus j)t, jt, j}$. Next, extend the five linearly independent vectors $k(1, 0), k(0, 1), u, v, \ell$ to a basis of $\Ftwo^{12}$ and apply the invertible binary affine map sending $(\alpha, \beta, a, b, j, 0^7) \mapsto s_0 \oplus \alpha k(1, 0) \oplus \beta k(0, 1) \oplus a u \oplus b v \oplus j\ell$ (using $\mathsf{CNOT}$ and $X$ gates on these five qubits and seven $\ket{0}$ ancillas), followed by $\mathsf{H}^{\otimes 12}$. This maps $\ket{j}$ to $U\ket{j}$, and reversing it decodes $\im(U)$.
\end{proof}

\subsection{Code Instantiation for the 12-Qubit Pattern}\label{ex6:code}

In the $12$-qubit pattern of Section~\ref{sec:exact-block}, the six pairs $(A_0, A_1, B_0, B_1, C_0, C_1)$ lie in $(3, 2, 3, 2, 4, 1)$ of the $c = 5$ three-symbol cells ($m_0 = 3$). Thus $\nu_{\mathrm{b}} = 12$, $\ell_{\max} = 4$, $\ell_{\mathrm{tot}} = 30n$, and $c m_0 = 15$, matching Section~\ref{sec:code} and~\eqref{code:budget}. In regime~\eqref{code:regime} with $n = \poly(\lambda)$ and $K = \lceil (11 + 4\rho)n \rceil$, choosing $c_{\mathrm{reg}}$ sufficiently small and $C_{\mathrm{reg}}$ sufficiently large ensures $n < K < 12n$, $K + \rho n < 15n$, and $\rho n \ge 2\ell_{\max}$, so Theorem~\ref{thm:code-sampler}, Lemma~\ref{lem:raw}, and Lemma~\ref{code:prepare} apply with $\nu_{\mathrm{b}} = 12$ and $\epsilon_{\mathrm{prep}} = O(n|\cB|^{-1/2})$. By~\eqref{ex6:full}, every state in $\im(U_m^{\otimes N})$ has exact sum-rank weight $11n \le K - 2\rho n$, so $\epsilon_{\mathrm{tail}} = 0$.

\begin{remark}[Parameter Scaling for the Local-Term Test]\label{ex6:variants}
With $\gamma_{\mathrm{pass}} = \Theta((T + 1)^{-2})$ and $p_{\mathrm{hon}} = (e^{-2\ell_0/225} + \delta_{\mathrm{maj}})/(T + 1)$ (Section~\ref{sec:violation}), choosing odd $L_{\mathrm{maj}} = \Theta(\log(T_0 + 1))$ gives $T = \Theta(T_0)$ and $\delta_{\mathrm{maj}} = O((T_0 + 1)^{-8})$. Padding with identity gates if needed so $T_0$ exceeds a sufficiently large constant and choosing $N = \Theta(\lambda^2/\gamma_{\mathrm{pass}})$ sufficiently large with $\rho = \gamma_{\mathrm{pass}}/(192m)$ give $p_{\mathrm{hon}} \le \gamma_{\mathrm{pass}}/128$, $\rho n = \gamma_{\mathrm{pass}} N/192 = \Omega(\lambda^2)$, $6\rho n = \gamma_{\mathrm{pass}} N/32$, $n < K < 12n$, and $K + 2\rho n - 11n \le 6\rho n + 1$. Thus the protocol lies in regime~\eqref{code:regime} (Appendix~\ref{app:code-params}).
\end{remark}

\subsection{Real \texorpdfstring{$\{X, Z\}$}{\{X, Z\}}-Diagonal Compilation and Random-Basis Checks}\label{ex6:history}

\subsubsection{Compilation to Real \texorpdfstring{$\{X, Z\}$}{\{X, Z\}}-Diagonal Gates}\label{ex6:compile}

\begin{proof}[Proof of Lemma~\ref{lem:compile}]
By Ma and Natarajan~\cite[Section~3 and Lemma~4.1]{MN25}, $\mathsf{H} \otimes \mathsf{H} = D\,\mathsf{CZ}\,D\,\mathsf{SWAP}$, where $D = (\mathsf{H}\otimes\mathsf{H})\mathsf{CZ}(\mathsf{H}\otimes\mathsf{H})$ is diagonal in the $X \otimes X$ basis and hence real $\{X, Z\}$-diagonal. Writing $\mathsf{SWAP}$ as three $\mathsf{CNOT}$ gates expands $\mathsf{H} \otimes \mathsf{H}$ into six two-qubit real $\{X, Z\}$-diagonal gates with no global phase. Pairing each uncontrolled $\mathsf{H}$ with a fresh $\ket{0}$ ancilla implements $\mathsf{H}$ (leaving the ancilla in $\ket{+}$). Adjoining a common $Z$-control gives controlled-$(\mathsf{H} \otimes \mathsf{H})$ as six three-qubit real $\{X, Z\}$-diagonal gates.

Let $\ket{h_\pm}$ be orthonormal $\pm 1$ eigenstates of $\mathsf{H}$. Controlled-$(\mathsf{H} \otimes \mathsf{H})$ with control~$c$ and targets $q$ and ancilla~$1$ implements controlled-$\mathsf{H}$ on $(c, q)$ when ancilla~$1$ is in $\ket{h_+}$, and controlled-$(-\mathsf{H})$ when it is in $\ket{h_-}$, without disturbing ancilla~$1$.

To prepare ancilla~$1$ in $\ket{h_+}$ using real $\{X, Z\}$-diagonal gates, initialize $L_{\mathrm{maj}}$ trial ancillas in $\ket{0}^{\otimes L_{\mathrm{maj}}}$ and, for each $j = 2, \dots, L_{\mathrm{maj}}$, coherently compute the relative eigenvalue sign of ancillas~$1$ and~$j$ into a fresh comparison qubit using $\mathsf{H}$, controlled-$(\mathsf{H}\otimes\mathsf{H})$ (controlled on the comparison qubit), and $\mathsf{H}$. On any product eigenstate $\bigotimes_{j=1}^{L_{\mathrm{maj}}} \ket{h_{\eta_j}}$ ($\eta \in \{\pm 1\}^{L_{\mathrm{maj}}}$), the $j$-th comparison qubit becomes $\ket{r_j}$ with $r_j = \ind\{\eta_1 \ne \eta_j\}$ without disturbing the trial ancillas. Since $L_{\mathrm{maj}}$ is odd, a linear-size $\mathsf{CNOT}$/Toffoli majority circuit computes $\ind\{\sum_{j=2}^{L_{\mathrm{maj}}} r_j \ge (L_{\mathrm{maj}} + 1)/2\}$ into a majority qubit. Applying $\mathsf{CZ}$ followed by $\mathsf{CNOT}$ with this majority qubit as control and ancilla~$1$ as target implements controlled-$XZ$ on ancilla~$1$ (which swaps $\ket{h_\pm}$ up to phase since $XZ\mathsf{H} = -\mathsf{H}XZ$). This leaves ancilla~$1$ in $\ket{h_{\mathrm{maj}(\eta)}}$ up to phase, while the remaining trial, comparison, and majority-workspace ancillas are never accessed again.

Let $C'$ execute this preparation followed by the compiled gates of $C$. Then $C'$ uses $T_0 \le T' = O(T_0 + L_{\mathrm{maj}})$ gates, initializes all ancillas in $\ket{0}$, and keeps $C$'s output qubit in the same register (items~(1)--(2)). Up to phases, $\ket{0} = \sqrt{p_+}\,\ket{h_+} + \sqrt{p_-}\,\ket{h_-}$ with $p_- = (1 - 1/\sqrt{2})/2$ and $p_+ = 1 - p_-$. Since trial ancillas $2, \dots, L_{\mathrm{maj}}$ and $r_2, \dots, r_{L_{\mathrm{maj}}}$ determine $\eta$ uniquely, distinct $\eta$-branches are orthogonal on the unaccessed registers. Tracing them out gives an exact mixture over $\eta$ with weights $\prod_j p_{\eta_j}$, running $C$ on $+1$-majority branches and $C_-$ (each controlled-$\mathsf{H}$ replaced by controlled-$(-\mathsf{H})$) on $-1$-majority branches. With $\delta_{\mathrm{maj}} = \Pr_\eta[\mathrm{maj}(\eta) = -1]$, the reduced state on $C$'s registers and any reference equals~\eqref{ex6:compile-channel}, and the POVM identity holds with $E_- = J_C^\dagger C_-^\dagger P_{\mathrm{acc}} C_- J_C$. Finally, since $p_- < p_+$ and $4p_- p_+ = 1/2$, every $-1$-majority tuple has weight at most $(p_- p_+)^{L_{\mathrm{maj}}/2}$. Summing over at most $2^{L_{\mathrm{maj}}}$ tuples gives $\delta_{\mathrm{maj}} \le (2\sqrt{p_- p_+})^{L_{\mathrm{maj}}} = 2^{-L_{\mathrm{maj}}/2}$.
\end{proof}

\paragraph{Compiling the sampling circuit.}
For the compiled, replicated, and padded sampling circuit of Section~\ref{sec:samp-exact} (with $L_{\mathrm{maj}} = O(\log(1/\varepsilon))$ odd, $r_{\mathrm{out}} = \lceil \log_2(4n_{\mathrm{out}}) \rceil$, replication step $t_{\mathrm{out}}$, and $T + 1$ the least power of two with $T \ge 2t_{\mathrm{out}}$), we have $d_{\mathrm{TV}}(\cD', \cD_C) \le 2^{-L_{\mathrm{maj}}/2} \le \varepsilon/2$, $T, n_{\mathrm{work}}, m = O(|C| + \log(1/\varepsilon) + n_{\mathrm{out}}\log(2 n_{\mathrm{out}}))$, and $(T - t_{\mathrm{out}} + 1)/(T + 1) \ge 1/2$, with exact uniform-clock preparation (Remark~\ref{rem:impl}).

\subsubsection{Random-Basis Local-Term Checks and Sampling Readout}\label{ex6:visible-sec}

We prove the random-basis local-term bound used in Lemma~\ref{lem:visible}(1) for both sampling (checks~(a)--(c)) and decision (checks~(a)--(d)).

\begin{lemma}[Random-Basis Local-Term Checks]\label{ex6:local-avg}
Let $U_1, \dots, U_T$ be a circuit of real $\{X, Z\}$-diagonal gates (each on at most three qubits) on $n_{\mathrm{work}}$ work qubits with ancilla-initialization isometry $J_0$ (and optional single-qubit computational-basis rejection projector $P_{\mathrm{rej}}$), and let $m = T + n_{\mathrm{work}}$ and $U_m = U^{\otimes m}$. Let $\Pi_{\mathrm{legal}}$ be the legal clock projector of Lemma~\ref{lem:visible}, and let $H_{\mathrm{clk}}, H_{\mathrm{prop}}$ be as in~\eqref{eq:ham-terms}. Set $H'_{\mathrm{in}} = \proj{0}_{\mathrm{clk}, 1} \otimes (I - J_0 J_0^\dagger)$, $H_{\mathrm{out}} = \proj{1}_{\mathrm{clk}, T} \otimes P_{\mathrm{rej}}$, and let $H = H_{\mathrm{clk}} + H_{\mathrm{prop}} + H'_{\mathrm{in}}$ (or $H = H_{\mathrm{clk}} + H_{\mathrm{prop}} + H'_{\mathrm{in}} + H_{\mathrm{out}}$ when $P_{\mathrm{rej}}$ is present). Let $Q_{\mathrm{pass}}$ project onto strings in $R^m$ satisfying local checks~(a)--(c) (or~(a)--(d), respectively) of Definition~\ref{def:violation}. Then
\[
  U_m^\dagger \bigl(I - Q_{\mathrm{pass}}\bigr) U_m \succeq 2^{-8}\, \Pi_{\mathrm{legal}} H \Pi_{\mathrm{legal}} + 2^{-4}\bigl(I - \Pi_{\mathrm{legal}}\bigr).
\]
\end{lemma}

\begin{proof}
By Theorem~\ref{thm:exact}, measuring the $m$ encoded blocks induces a uniform basis string $\beta \in \{X, Z\}^m$ followed by a $\beta$-eigenbasis measurement on the $m$ logical qubits, so $U_m^\dagger (I - Q_{\mathrm{pass}}) U_m = \E_{\beta}[\Pi_{\mathrm{fail}}(\beta)]$, where $\Pi_{\mathrm{fail}}(\beta)$ projects onto $\beta$-eigenstates violating at least one local term checked at $\beta$.

Fix $\beta$. Each local check~(a)--(d) of Definition~\ref{def:violation} tests a collection of projectors: adjacent clock penalties $\proj{01}$ (check~(a)), ancilla penalties $\proj{0}_{\mathrm{clk}, 1} \otimes \proj{1}_j$ (check~(b)), propagation projectors $H_{\mathrm{prop}, t} = \frac{1}{2} B_t (I - X_{\mathrm{clk}, t} \otimes U_t)$ (check~(c)), and $H_{\mathrm{out}}$ when present (check~(d)). All terms checked at $\beta$ are diagonal in the $\beta$-eigenbasis and commute with $\Pi_{\mathrm{legal}}$ (by Lemma~\ref{lem:hist-gap}(1) for $H_{\mathrm{prop}, t}$). Let $\Pi_{\mathrm{clk}}(\beta)$, $\Pi_{\mathrm{in}}(\beta)$, $\Pi_{\mathrm{prop}}(\beta)$, and $\Pi_{\mathrm{out}}(\beta)$ project onto $\beta$-eigenstates violating at least one checked term of each type ($\Pi_{\mathrm{out}}(\beta) = 0$ without check~(d)); each commutes with $\Pi_{\mathrm{legal}}$ and is at most $\Pi_{\mathrm{fail}}(\beta)$, so
\[
  \Pi_{\mathrm{fail}}(\beta) \succeq \frac{1}{4}\Bigl(\Pi_{\mathrm{clk}}(\beta) + \Pi_{\mathrm{in}}(\beta) + \Pi_{\mathrm{prop}}(\beta) + \Pi_{\mathrm{out}}(\beta)\Bigr).
\]
We now average each type over $\beta$:
\begin{itemize}
  \item \emph{Clock, input, and output checks.} Every illegal clock string has a first adjacent $01$, every computational-basis state in $\im(H'_{\mathrm{in}})$ has clock bit~$1$ equal to~$0$ and a first nonzero ancilla bit, and $H_{\mathrm{out}}$ acts on two qubits. Each of these two-qubit checks is triggered whenever $\beta$ assigns basis~$Z$ to both qubits (probability~$1/4$); thus $\E_\beta[\Pi_{\mathrm{clk}}(\beta)] \succeq \frac{1}{4}(I - \Pi_{\mathrm{legal}})$, $\E_\beta[\Pi_{\mathrm{in}}(\beta)] \succeq \frac{1}{4}H'_{\mathrm{in}}$, and $\E_\beta[\Pi_{\mathrm{out}}(\beta)] = \frac{1}{4}H_{\mathrm{out}}$.
  \item \emph{Propagation checks.} Consecutive steps $t$ and $t + 1$ cannot both be checked at $\beta$, since step~$t$ needs $Z$ on clock block $t + 1$ while step~$t + 1$ needs $X$ there. On $\im(\Pi_{\mathrm{legal}})$, non-consecutive steps act on disjoint two-dimensional clock subspaces, so the checked operators $\Pi_{\mathrm{legal}} H_{\mathrm{prop}, t} \Pi_{\mathrm{legal}}$ are pairwise orthogonal and the projector onto their combined range equals their sum. Each propagation term acts on at most $6$ blocks (checked with probability at least $2^{-6}$), so
\[
  \E_\beta[\Pi_{\mathrm{legal}}\, \Pi_{\mathrm{prop}}(\beta)\, \Pi_{\mathrm{legal}}] \succeq 2^{-6}\, \Pi_{\mathrm{legal}} H_{\mathrm{prop}} \Pi_{\mathrm{legal}}.
\]
\end{itemize}
Since $\Pi_{\mathrm{fail}}(\beta)$ commutes with $\Pi_{\mathrm{legal}}$ and $\Pi_{\mathrm{legal}} H_{\mathrm{clk}} \Pi_{\mathrm{legal}} = 0$, combining these four bounds with the factor $1/4$ (and $1/16 > 2^{-8}$) proves the lemma.
\end{proof}

\paragraph{Sampling history state and readout.}
For the compiled sampling circuit of Appendix~\ref{ex6:compile} (with $J_0 \colon 1 \mapsto \ket{0^{n_{\mathrm{work}}}}$), set
\[
  \ket{\Psi_C} = (T + 1)^{-1/2}\sum_{t=0}^T \ket{1^t 0^{T - t}} \otimes U_t \cdots U_1 \ket{0^{n_{\mathrm{work}}}}
\]
and $\ket{\phi_C} = U_m \ket{\Psi_C}$. Below, $Q_{\mathrm{pass}}$ projects onto strings in $R^m$ passing checks~(a)--(c) of Definition~\ref{def:violation} (no output check~(d)), with $\operatorname{herald}(z)$ and $\operatorname{out}(z)$ as in Section~\ref{sec:samp-exact}.

\begin{lemma}[Sampling Soundness and Readout on One Copy]\label{ex6:readout}
Set $\gamma_{\mathrm{samp}} = 2^{-8}(T + 1)^{-2}$ and $\Pi_{\mathrm{hist}} = \proj{\phi_C}$. Then $Q_{\mathrm{pass}} \Pi_{\mathrm{hist}} = \Pi_{\mathrm{hist}}$,
\begin{align}
  U_m^\dagger \bigl( I - Q_{\mathrm{pass}} \bigr) U_m &\succeq \gamma_{\mathrm{samp}} \bigl( I - \proj{\Psi_C} \bigr), \label{ex6:visible}\\
  Q_{\mathrm{pass}} \bigl( I - \Pi_{\mathrm{enc}} \bigr) Q_{\mathrm{pass}} &\succeq \gamma_{\mathrm{samp}} \bigl( Q_{\mathrm{pass}} - \Pi_{\mathrm{hist}} \bigr), \label{ex6:allowed}
\end{align}
and measuring $\ket{\phi_C}$ in the computational basis satisfies $\Pr[\operatorname{herald}(z) = 1,\, \operatorname{out}(z) = u] = p_{\mathrm{herald}}\, \cD'(u)$ for all $u \in \bits^{n_{\mathrm{out}}}$, where
\[
  p_{\mathrm{herald}} = \frac{T - t_{\mathrm{out}} + 1}{2(T+1)} \bigl( 1 - 2^{-r_{\mathrm{out}}} \bigr)^{n_{\mathrm{out}}} \ge \frac{3}{16}, \qquad
  d_{\mathrm{TV}}(\cD', \cD_C) \le \frac{\varepsilon}{2}.
\]
\end{lemma}

\begin{proof}
Every local-term penalty projector in local checks~(a)--(c) annihilates $\ket{\Psi_C}$, so $U_m^\dagger (I - Q_{\mathrm{pass}}) U_m = \E_\beta[\Pi_{\mathrm{fail}}(\beta)]$ gives $Q_{\mathrm{pass}} \Pi_{\mathrm{hist}} = \Pi_{\mathrm{hist}}$. By Lemma~\ref{lem:hist-gap}(1) and~(3) at $\mu = 1$, $H_{\mathrm{samp}} = H_{\mathrm{clk}} + H'_{\mathrm{in}} + H_{\mathrm{prop}}$ satisfies $H_{\mathrm{samp}} \succeq (T + 1)^{-2}(I - \proj{\Psi_C})$ on $\im(\Pi_{\mathrm{legal}})$, so Lemma~\ref{ex6:local-avg} gives~\eqref{ex6:visible}.

For~\eqref{ex6:allowed}, set $V = (Q_{\mathrm{pass}} - \Pi_{\mathrm{hist}}) U_m$. By~\eqref{ex6:visible},
\[
  V^\dagger V = (I - \proj{\Psi_C}) - U_m^\dagger (I - Q_{\mathrm{pass}}) U_m \preceq (1 - \gamma_{\mathrm{samp}})(I - \proj{\Psi_C}),
\]
so $\|VV^\dagger\| = \|V^\dagger V\| \le 1 - \gamma_{\mathrm{samp}}$. Since $VV^\dagger = Q_{\mathrm{pass}} \Pi_{\mathrm{enc}} Q_{\mathrm{pass}} - \Pi_{\mathrm{hist}}$ is supported on $\im(Q_{\mathrm{pass}} - \Pi_{\mathrm{hist}})$, we get
\[
  Q_{\mathrm{pass}} \Pi_{\mathrm{enc}} Q_{\mathrm{pass}} - \Pi_{\mathrm{hist}} \preceq (1 - \gamma_{\mathrm{samp}})\bigl(Q_{\mathrm{pass}} - \Pi_{\mathrm{hist}}\bigr),
\]
and subtracting both sides from $Q_{\mathrm{pass}} - \Pi_{\mathrm{hist}}$ gives~\eqref{ex6:allowed}.

For the readout distribution, conditioning on any $\beta$ that assigns basis~$Z$ to clock block $t_{\mathrm{out}}$ and to at least one block in each replica group (probability $\frac{1}{2}(1 - 2^{-r_{\mathrm{out}}})^{n_{\mathrm{out}}}$) reduces to measuring clock qubit $t_{\mathrm{out}}$ and the first $Z$-measured output ancilla in each group on $\ket{\Psi_C}$. Clock bit $t_{\mathrm{out}}$ equals~$1$ on the $T - t_{\mathrm{out}} + 1$ steps $t \ge t_{\mathrm{out}}$ (each occurring with probability $(T + 1)^{-1}$); at every such step all $r_{\mathrm{out}}$ replicas in each group agree, so measuring one $Z$-basis qubit from each group samples from $\cD'$. Thus $\Pr[\operatorname{herald}(z) = 1,\, \operatorname{out}(z) = u] = p_{\mathrm{herald}}\,\cD'(u)$. Using $T \ge 2t_{\mathrm{out}}$, Bernoulli's inequality
\[
  (1 - 2^{-r_{\mathrm{out}}})^{n_{\mathrm{out}}} \ge 1 - n_{\mathrm{out}} 2^{-r_{\mathrm{out}}} \ge 3/4,
\]
and Appendix~\ref{ex6:compile}, we obtain $p_{\mathrm{herald}} \ge 3/16$ and $d_{\mathrm{TV}}(\cD', \cD_C) \le \varepsilon/2$.
\end{proof}

\subsection{Sampling Analysis with the 12-Qubit Encoding}\label{ex6:samp}

We prove Theorem~\ref{thm:samp-exact} from Lemmas~\ref{lem:samp-prefix} and~\ref{ex6:readout}. Take $T, m, t_{\mathrm{out}}$, and $\gamma_{\mathrm{samp}} = 2^{-8}(T + 1)^{-2}$ from Appendix~\ref{ex6:history}, and set
\[
  \delta = \frac{\varepsilon}{16}, \qquad
  \alpha = \frac{\delta^2}{128}, \qquad
  \rho = \frac{\gamma_{\mathrm{samp}}\alpha}{192m}, \qquad
  L_{\mathrm{out}} = \frac{N}{8}, \qquad
  r = \lfloor \alpha N \rfloor,
\]
where $N = \Theta(\lambda^2/(\gamma_{\mathrm{samp}}\alpha)) = O(\lambda^2(T + 1)^2\varepsilon^{-2})$ is a sufficiently large power of two, $n = mN$, and $K = \lceil (11 + 4\rho)n \rceil$. Then $n\rho = \gamma_{\mathrm{samp}}\alpha N/192 = \Omega(\lambda^2)$ and $K + 2\rho n - 11n \le \gamma_{\mathrm{samp}}\alpha N/32 + 1$, so Appendix~\ref{ex6:code} and~\eqref{code:regime} hold.

\begin{proof}[Proof of Theorem~\ref{thm:samp-exact}]
For completeness and efficiency, $\ket{\phi_C}^{\otimes N} \in \im(U_m^{\otimes N})$ has $\epsilon_{\mathrm{tail}} = 0$ (Appendix~\ref{ex6:code}) and zero local violations ($Q_{\mathrm{pass}} \Pi_{\mathrm{hist}} = \Pi_{\mathrm{hist}}$). Each copy is heralded independently with probability $p_{\mathrm{herald}} \ge 3/16 = L_{\mathrm{out}}/N + 1/16$, so Hoeffding's inequality bounds the probability of fewer than $L_{\mathrm{out}}$ heralded copies by $\epsilon_A \le e^{-N/128} = 2^{-\Omega(\lambda^2)}$, and Lemma~\ref{lem:honest-proof} gives completeness error $2^{-\Omega(\lambda^2)}$ in time $\poly(\lambda, |C|, 1/\varepsilon)$.

For soundness (padding $J = 0$ to $J = 1$), fix a sufficiently small constant $t_0 \in (0, 1/2]$ from Lemma~\ref{ex6:moment-lem}. Multiplying~\eqref{ex6:moment-copy} on both sides by $Q_{\mathrm{pass}}$ (using $Q_{\mathrm{pass}} \preceq \Pi$) and applying~\eqref{ex6:allowed} gives
\[
  Q_{\mathrm{pass}}\, e^{-t_0(F - 11m I)}\, Q_{\mathrm{pass}}
  \preceq Q_{\mathrm{pass}} - \frac{t_0}{6}\, Q_{\mathrm{pass}}\bigl(I - \Pi_{\mathrm{enc}}\bigr) Q_{\mathrm{pass}}
  \preceq \Pi_{\mathrm{hist}} + \zeta\bigl(Q_{\mathrm{pass}} - \Pi_{\mathrm{hist}}\bigr),
\]
where $\zeta = 1 - t_0\gamma_{\mathrm{samp}}/6$. This verifies~\eqref{eq:samp-hyp} with $(Q, \widehat{H}, t, \kappa, a, \theta) = (Q_{\mathrm{pass}}, 0, t_0/2, 11m, 0, 0)$, while hypotheses~(1) and~(3) of Lemma~\ref{lem:samp-prefix} hold by Lemma~\ref{ex6:readout} and Appendix~\ref{ex6:code}. Lemma~\ref{lem:samp-prefix} therefore gives~\eqref{eq:samp-prefix} with $\epsilon_{\mathrm{dev}} = \epsilon_{\mathrm{code}} + N(1 + J\sqrt{L_J})^2 \epsilon_Q^2$ and $\epsilon_Q^2 = e^{t_0(K + 2\rho n - 11n)}(16^{-r} + \zeta^{r+1})$. Since $r + 1 > \alpha N$, $r \ge \alpha N/2$, and $t_0\gamma_{\mathrm{samp}}/6 < \log 4$, both $16^{-r}$ and $\zeta^{r+1}$ are at most $e^{-t_0\gamma_{\mathrm{samp}}\alpha N/6}$, while $K + 2\rho n - 11n \le \gamma_{\mathrm{samp}}\alpha N/32 + 1$. Choosing the hidden constant in $N = \Theta(\lambda^2/(\gamma_{\mathrm{samp}}\alpha))$ sufficiently large gives $\epsilon_Q^2 = 2^{-\Omega(\lambda^2)}$, so $\epsilon_{\mathrm{dev}} = 2^{-\Omega(\lambda^2)}$ for all $J \le 2^\lambda$. Since $N\delta/L_{\mathrm{out}} = \varepsilon/2$ and $d_{\mathrm{TV}}(\cD', \cD_C) \le \varepsilon/2$, the triangle inequality concludes the proof.
\end{proof}
\par

\section{Tight Bounds on Fresh Public Coins}\label{app:coins}

Consider a publicly verifiable one-message sampling protocol (Section~\ref{sec:samp-coins}) over $\mathcal{Y} = \bits^{n_{\mathrm{out}}}$ with target $\cD_C$ and $K_0 = 2^{r_0}$ coin choices, where~\eqref{eq:samp-goal} reads
\[
  \frac{1}{2}\|\omega_{Y\cR} - \cD_C \otimes \omega_{\cR}\|_1 \le \varepsilon p + \epsilon_{\mathrm{snd}},
\]
with $p = \Tr(\omega_{Y\cR})$. Appendix~\ref{rc:lower} proves the lower bound of Theorem~\ref{thm:coins}, and Appendix~\ref{rc:shorten} proves the upper bound.

\subsection{Selective-Abort Lower Bound}\label{rc:lower}

For $K_0 \le |\mathcal{Y}|$, let $\mu_{\mathrm{tail}} = 1 - \max_{|S| = K_0} \cD_C(S) > 0$ be the mass of $\cD_C$ outside its $K_0$ heaviest outputs.

\begin{proposition}[Selective-Abort Lower Bound]\label{rc:abort}
Consider a publicly verifiable one-message sampling protocol for $\cD_C$ with $K_0 = 2^{r_0} \le |\mathcal{Y}|$, $\mu_{\mathrm{tail}} > 0$, honest acceptance probability $p_0$, and soundness~\eqref{eq:samp-goal} at accuracy $\varepsilon \ge 0$ and error $\epsilon_{\mathrm{snd}}$ against $J$ queries. Set $\beta = 1/4$ and $Z \sim \operatorname{Bin}(K_0, \beta)$. Whenever $J$ is at least the number of queries needed for one honest prover execution, one public check, and $K_0$ evaluations of the output-selection algorithm,
\begin{equation}\label{rc:positive}
  \epsilon_{\mathrm{snd}} \ge p_0\, \E\bigl[ \bigl( \mu_{\mathrm{tail}} (Z/K_0 - \beta) - \varepsilon \bigr)_+ \bigr],
\end{equation}
where $w_+ = \max\{w, 0\}$. The bound holds with $\mu_{\mathrm{tail}}$ replaced by any $\mu_0 \in (0, \mu_{\mathrm{tail}}]$.
\end{proposition}

\begin{proof}
Independently of $\cO$ and the honest prover's randomness, sample a seed $s$ specifying $(K_0 + 1)$-wise independent indicators $h_s(y) \in \bits$ with $\Pr[h_s(y) = 1] = \beta = 1/4$ across $y \in \mathcal{Y}$ (for instance, testing whether the first two bits of a random degree-$K_0$ polynomial over $\mathbb{F}_{2^\ell}$ with $\ell = \max\{n_{\mathrm{out}}, 2\}$ are $00$~\cite{WC81}), and place $s$ in both the prover's initial state and $\cR$.

The selective-abort prover runs the honest prover and public check (aborting on rejection) and evaluates output selection on all $K_0$ coin strings to obtain the conditional output distribution $q$ on $\mathcal{Y}$. It then pads $\operatorname{supp}(q)$ deterministically and independently of $s$ to a subset $S \subseteq \mathcal{Y}$ of size $K_0$, computes $Z = \sum_{y \in S} h_s(y)$, and transmits the proof if $Z/K_0 > \beta + \varepsilon/\mu_{\mathrm{tail}}$ and aborts otherwise.

Consider the distinguisher on $Y\cR$ that reads $s$ from $\cR$ and accepts when $h_s(Y) = 1$. On a transmitted proof, its distinguishing advantage is $\E_{Y \sim q}[h_s(Y)] - \E_{Y \sim \cD_C}[h_s(Y)]$. Fix any oracle $\cO$ and accepted honest proof $\pi$. By $(K_0 + 1)$-wise independence, $Z \sim \operatorname{Bin}(K_0, \beta)$; conditioned on $Z = b$, symmetry gives $\Pr_s[h_s(y) = 1 \mid Z = b] = b/K_0$ for $y \in S$, while $(K_0 + 1)$-wise independence gives $\Pr_s[h_s(y) = 1 \mid Z = b] = \beta$ for $y \notin S$. Since $\operatorname{supp}(q) \subseteq S$,
\[
  \E_s\bigl[ \E_{Y \sim q}[h_s(Y)] - \E_{Y \sim \cD_C}[h_s(Y)] \bigm| Z = b \bigr] = \bigl( 1 - \cD_C(S) \bigr) \bigl( b/K_0 - \beta \bigr),
\]
which is at least $\mu_{\mathrm{tail}}(b/K_0 - \beta)$ whenever the proof is transmitted. Since the verifier accepts with probability $p = p_0 \Pr[Z/K_0 > \beta + \varepsilon/\mu_{\mathrm{tail}}]$, subtracting $\varepsilon$ whenever the proof is transmitted and averaging over the honest execution gives
\[
  \frac{1}{2}\bigl\|\omega_{Y\cR} - \cD_C \otimes \omega_{\cR}\bigr\|_1 - \varepsilon p
  \ge p_0\, \E\bigl[\bigl(\mu_{\mathrm{tail}}(Z/K_0 - \beta) - \varepsilon\bigr)_+\bigr].
\]
This proves~\eqref{rc:positive}; by averaging, some fixed seed $s$ achieves the same bound for trivial $\cR$.
\end{proof}

\paragraph{Binomial tail and proof of the lower bound.}
For any integer $0 \le b \le K_0$, set $\hat\beta = b/K_0$. A standard change of measure from $\operatorname{Bin}(K_0, \hat\beta)$ (whose mode $b$ has probability mass at least $(K_0 + 1)^{-1}$), combined with the binary relative entropy bound $\operatorname{kl}(\hat\beta \,\|\, \beta) = \hat\beta\log(\hat\beta/\beta) + (1 - \hat\beta)\log((1 - \hat\beta)/(1 - \beta)) \le (\hat\beta - \beta)^2 / (\beta(1 - \beta))$, gives
\begin{equation}\label{eq:binom-mass}
  \Pr_{Z \sim \operatorname{Bin}(K_0, \beta)}[Z = b]
  \ge \frac{1}{K_0 + 1}\, \exp\Bigl( -\frac{K_0(\hat\beta - \beta)^2}{\beta(1 - \beta)} \Bigr).
\end{equation}
For $\cD_C$ uniform on $d \ge 4K_0$ strings and $\varepsilon \in (0, 1/2]$, we have $\mu_{\mathrm{tail}} \ge 3/4$ and $a = \beta + \varepsilon/\mu_{\mathrm{tail}} \le 11/12$. Lower-bounding the expectation in~\eqref{rc:positive} by the single outcome $Z = b$, where $b = \min\{K_0, \lceil K_0 a \rceil + 1\}$, gives $\hat\beta - a = \Omega(1/K_0)$ and $\hat\beta - \beta \le \varepsilon/\mu_{\mathrm{tail}} + 2/K_0$, so~\eqref{eq:binom-mass} gives
\begin{equation}\label{rc:uniform}
  \epsilon_{\mathrm{snd}} \ge p_0\, \mu_{\mathrm{tail}}(\hat\beta - a)\Pr[Z = b] \ge \frac{p_0\, \exp(-O(K_0 \varepsilon^2))}{\poly(K_0)}.
\end{equation}

To deduce the lower bound of Theorem~\ref{thm:coins}, assume $K_0 < \lambda^2/\varepsilon^2 = \poly(\lambda)$ (otherwise $r_0 \ge 2\log_2(\lambda/\varepsilon)$ holds immediately) and take $C = \mathsf{H}^{\otimes \lambda}$ on $\ket{0^\lambda}$, whose output distribution is uniform on $d = 2^\lambda \ge 4K_0$ strings. The selective-abort prover of Proposition~\ref{rc:abort} makes $\poly(\lambda) \le 2^\lambda$ queries. Since $p_0 \ge 1/\poly(\lambda)$, keeping $\epsilon_{\mathrm{snd}} \le 2^{-c\lambda^2}$ in~\eqref{rc:uniform} forces $K_0\varepsilon^2 = \Omega(\lambda^2)$, hence $r_0 \ge 2\log_2(\lambda/\varepsilon) - O(1)$.

\subsection{Upper Bound from Random-Oracle Index Selection}\label{rc:shorten}

Start from a base sampling protocol satisfying~\eqref{eq:samp-goal} at accuracy $\varepsilon/2$ and soundness error $\epsilon_{\mathrm{base}}$ against $J$ queries to $\cO_{\mathrm{base}}$, where each accepted proof $M$ determines $N_0$ candidate outputs $\operatorname{out}_i(M)$ for $i \in [N_0]$ ($N_0$ a power of two; $N_0 = L_{\mathrm{out}}$ in Protocol~\ref{proto:sampling}). Adjoin a domain-separated sub-oracle $\cO_{\mathrm{idx}}$ (Section~\ref{sec:qrom}) assigning each common input and proof $M$ a tuple $\mathbf{i}_M = (i_{M,1}, \dots, i_{M,K_0}) \in [N_0]^{K_0}$ of independent uniform indices. The honest prover and public check query only $\cO_{\mathrm{base}}$; upon acceptance, the output-selection algorithm draws uniform $j \in [K_0]$ using $\log_2 K_0$ fresh public coins and outputs $\operatorname{out}_{i_{M,j}}(M)$.

\begin{proposition}[Soundness under Random-Oracle Index Selection]\label{rc:upper}
Let $K_0$ be a power of two and $1 \le k \le K_0$. The modified protocol with index selection using $\cO_{\mathrm{idx}}$ preserves the base public check and satisfies~\eqref{eq:samp-goal} at accuracy $\varepsilon$ against $J$-query provers with soundness error
\begin{equation}\label{rc:upper-bound}
  \epsilon_{\mathrm{snd}} = \epsilon_{\mathrm{base}} + (2J + 1)^2 \Bigl( \frac{4e k}{K_0 \varepsilon^2} \Bigr)^{k} .
\end{equation}
\end{proposition}

We first record a dimension-free operator moment bound.

\begin{lemma}[Dimension-Free Operator Moment Bound]\label{rc:moment}
Let $A_1, \dots, A_{K_0}$ be independent random Hermitian operators on $\cR$ with $\E[A_j] = 0$ and $\|A_j\| \le 1$. For $\bar{A} = K_0^{-1} \sum_j A_j$, $P_\delta = \Pi_{\ge \delta}(\bar{A})$ ($\delta > 0$), and every integer $1 \le k \le K_0$,
\[
  \E[P_\delta] \preceq \Bigl( \frac{e k}{K_0 \delta^2} \Bigr)^{k} I_{\cR}.
\]
\end{lemma}

\begin{proof}
By the spectral theorem, $P_\delta \preceq \bar{A}^{2k}/\delta^{2k}$. Expanding $\bar{A}^{2k} = K_0^{-2k} \sum_{j_1, \dots, j_{2k}} A_{j_1} \cdots A_{j_{2k}}$, any product containing an index $j$ with multiplicity~$1$ has expectation $0$ conditioned on $\{A_{j'}\}_{j' \ne j}$, since $\E[A_j] = 0$ and the factors before and after $A_j$ are fixed by this conditioning (even without commutativity). Every remaining term has operator norm at most~$1$ and uses at most $k$ distinct indices, so at most $\binom{K_0}{k} k^{2k}$ terms survive. Since $\binom{K_0}{k} (k/K_0)^{k} \le (1 + k/K_0)^{K_0} \le e^{k}$, we get $0 \preceq \E[\bar{A}^{2k}] \preceq (e k/K_0)^{k} I_{\cR}$, and dividing by $\delta^{2k}$ finishes the proof.
\end{proof}

\begin{proof}[Proof of Proposition~\ref{rc:upper}]
Compare two experiments with the same prover and public check: Experiment~1 outputs $\operatorname{out}_{i_{M,j}}(M)$ for uniform $j \in [K_0]$ (with subnormalized state on acceptance $\omega_{Y\cR}$), while Experiment~2 outputs $\operatorname{out}_i(M)$ for uniform $i \in [N_0]$ (with subnormalized state on acceptance $\sigma_{Y\cR}$, where $\sigma_{\cR} = \omega_{\cR}$ and $\Tr(\sigma_{Y\cR}) = p$). Conditioning on all sub-oracles outside $\cO_{\mathrm{base}}$ and applying base soundness at accuracy $\varepsilon/2$ gives
\begin{equation}\label{rc:base}
  \frac{1}{2} \bigl\| \sigma_{Y\cR} - \cD_C \otimes \omega_{\cR} \bigr\|_1 \le \frac{\varepsilon}{2}\, p + \epsilon_{\mathrm{base}}.
\end{equation}

Fix any oracle-independent measurement operators (effects) $0 \preceq \Gamma_y \preceq I_{\cR}$ and set $\Gamma = \sum_y \proj{y} \otimes \Gamma_y$ (a binary POVM element). Condition on all of $\cO$ outside the table $\mathbf{i} = (\mathbf{i}_M)_M$ for the fixed common input, fixing the accepted set $\mathsf{Acc}$. For $M \in \mathsf{Acc}$ and $u \in [N_0]^{K_0}$, define $\bar\Gamma_M = N_0^{-1} \sum_{i=1}^{N_0} \Gamma_{\operatorname{out}_i(M)}$ and $D_M(u) = K_0^{-1} \sum_{j=1}^{K_0} (\Gamma_{\operatorname{out}_{u_j}(M)} - \bar\Gamma_M)$. With $\delta = \varepsilon/2$ and $\Theta_M(u) = \Pi_{\ge \delta}(D_M(u))$, we have $D_M(u) \preceq \delta I_{\cR} + \Theta_M(u)$ and, by Lemma~\ref{rc:moment},
\[
  \E_u\bigl[\Theta_M(u)\bigr] \preceq \epsilon_\Theta I_{\cR}, \qquad
  \epsilon_\Theta = \Bigl( \frac{4e k}{K_0 \varepsilon^2} \Bigr)^{k}.
\]

Viewing $\mathbf{i} \colon M \mapsto \mathbf{i}_M$ as a single random function (each query to $\cO_{\mathrm{idx}}$ can be simulated by one query to $\mathbf{i}$), write $\ket{v_M(\mathbf{i})} = P_{\mathrm{out}, M}\ket{\psi_f(\mathbf{i})}$ for the purified $J$-query prover's output branch (Lemma~\ref{lem:raw}). Apply the single-input measure-and-reprogram theorem of Don, Fehr, and Majenz~\cite[Theorem~2]{DFM20} to the quantum predicate $V(M, u) = \Theta_M(u)$ on $\cR$, which neither the prover nor the simulator accesses. The probability that the prover outputs $M \in \mathsf{Acc}$ and passes $\Theta_M(\mathbf{i}_M)$ is then at most $(2J + 1)^2$ times the probability that a two-stage simulator first outputs $M$ and then passes $\Theta_M(u)$ for an independent uniform $u \in [N_0]^{K_0}$. Since $\E_u[\Theta_M(u)] \preceq \epsilon_\Theta I_{\cR}$ for every $M$, summing over $M \in \mathsf{Acc}$ gives
\[
  \E_{\mathbf{i}}\biggl[\sum_{M \in \mathsf{Acc}} \bigl\| \Theta_M(\mathbf{i}_M) \ket{v_M(\mathbf{i})} \bigr\|^2\biggr] \le (2J + 1)^2\, \epsilon_\Theta .
\]
Since $\Tr(\Gamma(\omega_{Y\cR} - \sigma_{Y\cR})) = \E_{\cO}[\sum_{M \in \mathsf{Acc}} \bra{v_M(\mathbf{i})} D_M(\mathbf{i}_M) \ket{v_M(\mathbf{i})}]$ and $D_M(\mathbf{i}_M) \preceq \delta I_{\cR} + \Theta_M(\mathbf{i}_M)$, we obtain $\Tr(\Gamma(\omega_{Y\cR} - \sigma_{Y\cR})) \le \frac{\varepsilon}{2} p + (2J + 1)^2 \epsilon_\Theta$. Maximizing over oracle-independent $\{\Gamma_y\}$ (Lemma~\ref{lem:block-td}) and combining with~\eqref{rc:base} proves~\eqref{rc:upper-bound}.
\end{proof}

\begin{proof}[Proof of Theorem~\ref{thm:coins}]
Appendix~\ref{rc:lower} gives the lower bound. For the upper bound, apply Proposition~\ref{rc:upper} to Protocol~\ref{proto:sampling} (run at accuracy $\varepsilon/2$) with $k = \lambda^2$ and $K_0$ the least power of two with $K_0 \ge 64\lambda^2/\varepsilon^2$. Then $4e k/(K_0 \varepsilon^2) < 1/4$, so $(2J + 1)^2 (4e k/(K_0 \varepsilon^2))^{k} = 2^{-\Omega(\lambda^2)}$ for all $J \le 2^\lambda$, matching Theorem~\ref{thm:sampling} while using $\log_2 K_0 = 2\log_2(\lambda/\varepsilon) + O(1)$ fresh public coins.
\end{proof}
\par

\section{Strict Polynomial-Time Witness Extraction}\label{app:strict}

We prove the three theorems of Section~\ref{sec:strict} (with Protocol~\ref{proto:anchored} using $\nu_{\mathrm{b}} = 4$ and $\ell_{\mathrm{full}} = 2m$), adapting Sections~\ref{sec:threebit}, \ref{sec:codesampler}, and~\ref{sec:qma} to the extended trine pattern. Appendix~\ref{app:strict-fourier} adapts the energy test, code, and phase-state preparation, Appendix~\ref{app:strict-protocol} covers completeness, zero knowledge, straight-line extraction, and soundness, and Appendix~\ref{app:strict-amp} proves strict-time amplification. Two arguments are new: commutation of witness projectors with query commutators on nonzero full-copy entries (Lemma~\ref{lem:strict-saturation}), and amplification without commutativity (Appendix~\ref{app:strict-amp-proof}).

\subsection{Extended Energy Test, Code, and Phase-State Preparation}\label{app:strict-fourier}\label{se-a:test}

\subsubsection{The Extended Energy Test}

Recall the single-copy trine energy test of Section~\ref{sec:test-single}, with $\Pi = \Pi_R^{\otimes m}$, $U_m = U^{\otimes m}$, $G_{\mathrm{wit}} = U_m G_0 U_m^\dagger$, $\Pi_\perp = \Pi - G_{\mathrm{wit}}$, weight operator $F$ (maximum weight $2m$, mean weight $\kappa = 3m/2$ on $\im(U_m)$), scaled energy $\widehat{H}$, midpoint $\tau_{\mathrm{E}}$, and gap $0 < \rho \le c_{\mathrm{reg}}$. Prepending one auxiliary $\ket{0}$ qubit with $\Pi_{\mathrm{full}} = \proj{-}$ to each copy, we set
\[
  F' = 2m\, \Pi_{\mathrm{full}} \otimes I + (I - \Pi_{\mathrm{full}}) \otimes F, \qquad
  \Pi' = \proj{0} \otimes \Pi, \qquad
  U'_m = \ket{0} \otimes U_m, \qquad
  G'_{\mathrm{wit}} = \Pi_{\mathrm{full}} \otimes G_{\mathrm{wit}} .
\]
Here $G'_{\mathrm{wit}}$ restricts to the $\ket{-}$ branch $\Pi_{\mathrm{full}}$ because straight-line extraction (Appendix~\ref{app:strict-forward}) decodes only nonzero full-copy entries. Note that $(U'_m)^\dagger F' U'_m = \kappa' I$ with $\kappa' = (2m + \kappa)/2 = 7m/4$, and $G'_{\mathrm{wit}} \not\preceq \Pi'$ when $G_{\mathrm{wit}} \ne 0$ (which Definition~\ref{def:cutoff} permits). Rescale the $N$-copy test by
\[
  \widehat{H}' = I \otimes \frac{\widehat{H}}{2}, \qquad
  \tau'_{\mathrm{E}} = m + \frac{\tau_{\mathrm{E}}}{2}, \qquad
  \rho' = \frac{\rho}{2}, \qquad
  K = \bigl\lceil N\kappa' + 4\rho' n \bigr\rceil,
\]
where $N = \Theta(\lambda^2/(\rho')^2)$ is a sufficiently large power of two and $n = mN$, so $\tau'_{\mathrm{E}} - \kappa' = (\tau_{\mathrm{E}} - \kappa)/2$, $\rho' N \ge 6$, $\rho' n \ge 6m \ge 2\ell_{\mathrm{full}}$, and $n < K < 2n$. Write $F'_N = \sum_{i=1}^N F'^{(i)}$, $\widehat{H}'_N = \sum_{i=1}^N \widehat{H}'^{(i)}$, $\Pi_{\le w_0} = \Pi_{\le w_0}(F'_N)$, and $\Pi_{\mathrm{cut}} = \Pi_{\le K + 2\rho' n}$. The predicate $A' \colon \bits^{4n + N} \to \bits$ accepts $z$ if every full-copy oracle bit is~$0$, every $4$-bit block lies in $R$, and $\widehat{H}'_N(z) \le N\tau'_{\mathrm{E}} - K$; its accepting computational-basis projector is $Q' = \Pi'^{\otimes N}\Pi_{\le N\tau'_{\mathrm{E}} - K}(\widehat{H}'_N)$.

\begin{lemma}[Completeness and Low-Weight Overlap Bound of the Extended Energy Test]\label{lem:strict-gap}
For the extended energy test defined above:
\begin{enumerate}
  \item Every state $\omega$ on the $N$ copies and a reference register $\cR$ whose copy marginal is supported on $\im((U'_m)^{\otimes N})$ satisfies $\Tr(((I - \Pi_{\le K - 2\rho' n}) \otimes I_{\cR})\,\omega) \le e^{-(\rho')^2 N/2}$.
  \item For any witness $\sigma$ with $\Tr(E_x \sigma) \ge 2/3$, measuring $(U'_m \sigma_{\mathrm{hist}} (U'_m)^\dagger)^{\otimes N}$ (Lemma~\ref{lem:ham}(4)) rejects under $A'$ with probability at most $e^{-9(\rho')^2 N/2}$.
  \item $Q'$ has low-weight overlap bound $\epsilon_* = e^{-(\rho')^2 N/24}$ in Definition~\ref{def:cutoff} for $F'$, $\Pi'$, $G'_{\mathrm{wit}}$, $K$, and $\rho'$.
\end{enumerate}
\end{lemma}

All three bounds $\epsilon_{\mathrm{tail}} = e^{-(\rho')^2 N/2}$, $\epsilon_A = e^{-9(\rho')^2 N/2}$, and $\epsilon_*^2 = e^{-(\rho')^2 N/12}$ are $2^{-\Omega(\lambda^2)}$, and item~(3) is invariant under conjugation by any mask $X^{k_{\mathrm{mask}}}$ (Lemma~\ref{lem:cutoff-vectors}) since $X$ fixes $\Pi_{\mathrm{full}} = \proj{-}$.

\begin{proof}
Items~(1) and~(2) follow by the same proofs as Theorem~\ref{thm:energy-test}(1)--(2), using $L = 2m$ in Lemma~\ref{lem:chord} (at $u_1 = \rho'/m$) and Hoeffding's inequality with $|\widehat{H}'(z_i)| \le m/2 \le m$ and gap $3\rho' n$. Item~(3) is the new argument.

\proofstep{Item~(3), Step~1: single-copy spectral estimate.}
Unlike in Theorem~\ref{thm:energy-test}, $G'_{\mathrm{wit}} = \Pi_{\mathrm{full}} \otimes G_{\mathrm{wit}}$ removes $\im(G_{\mathrm{wit}})$ only on the $\ket{-}$ branch. This halves the $t = 0$ coefficient on $\im(G_{\mathrm{wit}})$ from $1$ to $1/2$, leaving room to absorb the off-diagonal coupling between $\im(\Pi_\perp)$ and $\im(G_{\mathrm{wit}})$ using $2ab \le a^2 + b^2$. Set $t_0 = \rho'/(24m)$, $u = mt_0 = \rho'/24$, and $\tau'_{\mathrm{E},+} = \tau'_{\mathrm{E}} + 4\rho' m = m + (\tau_{\mathrm{E}} + 4\rho m)/2 \le 2m$ (Section~\ref{sec:test-single}). For $M = e^{-t_0 F'}(I - G'_{\mathrm{wit}})\Pi' e^{-t_0 \widehat{H}'}$, we show
\begin{equation}\label{se-a:single}
  \|M\|^2 \le 1 - 2t_0 \tau'_{\mathrm{E},+} + 16u^2 .
\end{equation}
Expanding $\ket{0} = (\ket{+} + \ket{-})/\sqrt{2}$ splits $M$ into two orthogonal branches on the auxiliary qubit: $\ket{+}$, where $F'$ reduces to $F$ and $G'_{\mathrm{wit}}$ vanishes, and $\ket{-}$, where $F' = 2m I$ and $(I - G_{\mathrm{wit}})\Pi = \Pi_\perp$:
\[
  M = \frac{1}{\sqrt{2}}\ketbra{+}{0} \otimes e^{-t_0 F}\Pi e^{-t_0 \widehat{H}/2}
  + \frac{1}{\sqrt{2}}\ketbra{-}{0} \otimes e^{-2mt_0}\Pi_\perp e^{-t_0 \widehat{H}/2}.
\]
Thus $M^\dagger M = \proj{0} \otimes \Sigma(t_0)$, where $\Sigma(t) = \frac{1}{2} e^{-t\widehat{H}/2} (\Pi e^{-2tF} \Pi + e^{-4mt}\Pi_\perp) e^{-t\widehat{H}/2}$ on $\im(\Pi)$, with
\[
  \Sigma(0) = \Pi_\perp + \frac{1}{2} G_{\mathrm{wit}}, \qquad
  \Delta = \Sigma'(0) = -\frac{1}{2}\bigl(\widehat{H} \Sigma(0) + \Sigma(0) \widehat{H}\bigr) - \Pi F \Pi - 2m\,\Pi_\perp .
\]
Across $\im(\Pi) = \im(\Pi_\perp) \oplus \im(G_{\mathrm{wit}})$, Lemma~\ref{lem:single-gap}(iii) gives $\Pi_\perp F G_{\mathrm{wit}} = 0$, while~\eqref{eq:gap}, $\|\widehat{H}\| \le m$, and $\kappa = 3m/2$ give
\[
  \Pi_\perp \Delta \Pi_\perp \preceq -2\tau'_{\mathrm{E},+}\,\Pi_\perp, \qquad
  G_{\mathrm{wit}} \Delta G_{\mathrm{wit}} \preceq -m\, G_{\mathrm{wit}}, \qquad
  \Pi_\perp \Delta G_{\mathrm{wit}} = -\frac{3}{4}\,\Pi_\perp \widehat{H} G_{\mathrm{wit}}.
\]
For any unit vector $\ket{\xi} \in \im(\Pi)$ with $\mu_1 = \|\Pi_\perp\ket{\xi}\|$ and $\mu_2 = \|G_{\mathrm{wit}}\ket{\xi}\|$ ($\mu_1^2 + \mu_2^2 = 1$), $t_0\|\widehat{H}\| \le u$ and $2ab \le a^2 + b^2$ give $2t_0 |\operatorname{Re}\bra{\xi}\Pi_\perp \Delta G_{\mathrm{wit}}\ket{\xi}| \le \frac{3}{2}u\mu_1\mu_2 \le \frac{9}{4}u^2\mu_1^2 + \frac{1}{4}\mu_2^2$, whence
\[
  \bra{\xi}\bigl(\Sigma(0) + t_0\Delta\bigr)\ket{\xi}
  \le \Bigl(1 - 2t_0\tau'_{\mathrm{E},+} + \frac{9}{4}u^2\Bigr)\mu_1^2 + \Bigl(\frac{3}{4} - u\Bigr)\mu_2^2
  \le 1 - 2t_0\tau'_{\mathrm{E},+} + \frac{9}{4}u^2
\]
(since $1 - 2t_0\tau'_{\mathrm{E},+} \ge 1 - 4u \ge 3/4$). As in Claim~\ref{cl:exp-taylor}, each of the two summands in $\Sigma(t_0)$ has total exponent norm at most $t_0\|\widehat{H}\| + 2t_0\|F\| \le 5u$, so $\|\Sigma(t_0) - \Sigma(0) - t_0\Delta\| \le \frac{25}{2} e^{5u} u^2 \le 13u^2$, which gives~\eqref{se-a:single}.

\proofstep{Item~(3), Step~2: product across copies.}
Apply Lemma~\ref{lem:factor} at $w_0 = K + 2\rho' n$, mean $\kappa'$, $t = t_0$, and $\Gamma = \Pi' e^{-t_0 \widehat{H}'}$ (so $\prod_{i=1}^N \Gamma(z_i)^{-1} \le e^{t_0(N\tau'_{\mathrm{E}} - K)}$ on $\im(Q')$). By~\eqref{se-a:single}, $1 + x \le e^x$, $F' \succeq 0$, and $\|\widehat{H}'\| \le m/2$, factors with $i \notin S$ have squared norm at most $e^{2t_0(\kappa' - \tau'_{\mathrm{E},+}) + 16u^2}$ and those with $i \in S$ have squared norm at most $e^{2t_0\kappa' + t_0 m}$. Squaring~\eqref{eq:factor} for $|S| \le 1$ and taking logarithms cancels $2t_0 N\kappa'$ and $2t_0 K$ while leaving $2t_0 N(\tau'_{\mathrm{E}} - \tau'_{\mathrm{E},+}) + 4t_0\rho' n = -4t_0\rho' n$:
\begin{align*}
  \log\bigl\|\Pi_{\le w_0}G_{\perp, S} Q'\bigr\|^2
  &\le -4t_0\rho' n + 16 N u^2 + |S|(2t_0\tau'_{\mathrm{E},+} + t_0 m) \\
  &\le -\frac{(\rho')^2 N}{6} + \frac{(\rho')^2 N}{36} + \frac{5|S|\rho'}{24}
   \le -\frac{(\rho')^2 N}{12} = \log\epsilon_*^2,
\end{align*}
using $2t_0\tau'_{\mathrm{E},+} + t_0 m \le 5u$, $t_0 = \rho'/(24m)$, $u = \rho'/24$, $|S| \le 1$, and $\rho' N \ge 6$.
\end{proof}

\begin{remark}[Number of Copies in the Extended Test]\label{rem:strict-copy-count}
The number of copies grows from $N = \Theta(\lambda^2/(m\rho^2))$ (Theorem~\ref{thm:energy-test}) to $N = \Theta(\lambda^2/(\rho')^2)$ because measuring each copy's auxiliary $\ket{0}$ in the Hadamard basis independently sets its weight to $2m$ (instead of mean $3m/2$) with probability~$1/2$. Letting $B \sim \operatorname{Bin}(N, 1/2)$ count the copies with outcome $\ket{-}$, this produces a total weight fluctuation of standard deviation $\Theta(m\sqrt{N})$. Conditioning on $B = \lceil N/2 + 6\rho' N + 4 \rceil$, Markov's inequality and~\eqref{eq:binom-mass} show that $\Pr[F'_N > K - 2\rho' n]$ on the honest state is at least $e^{-O(N(\rho')^2)} / \poly(N)$, so $N(\rho')^2 = \Omega(\lambda^2)$ is necessary for $2^{-\Omega(\lambda^2)}$ completeness error.
\end{remark}

\subsubsection{Extended Code Instantiation}\label{app:strict-code}

Starting from the trine pattern ($c = 1$, $m_0 = 2$, $\nu_{\mathrm{b}} = 4$) on $n = mN$ blocks partitioned into copies $I_i = \{(i - 1)m + 1, \dots, im\}$, we adjoin one full-copy oracle bit $(i, \mathrm{full})$ for each copy $i \in [N]$, whose query tuple in Definition~\ref{def:shape} lists all $2m$ triples $(i', 1, e_t)$ for $i' \in I_i$ and $t \in \{1, 3\}$ (where $e_1 = (1, 0)$ and $e_3 = (0, 1)$). This gives $\nu = 4n + N$ oracle bits, $\ell_{\max} = \ell_{\mathrm{full}} = 2m$, and full-copy oracle input $\mathsf{in}_{i,\mathrm{full}}(y) = ((y_{i', 1}, y_{i', 2}))_{i' \in I_i} \in \cB^{2m}$ querying an independent full-copy coordinate oracle $H_{i,\mathrm{full}} \colon \cB^{2m} \to \bits$. The extended sum-rank weight (Definition~\ref{def:shape}) matches $F'_N$:
\[
  w'(s) = \sum_{i=1}^N \Bigl( 2m\, s_{i,\mathrm{full}} + (1 - s_{i,\mathrm{full}}) \sum_{i' \in I_i} w(s_{i'}) \Bigr),
\]
leaving all $2m$ symbols of copy~$i$ unconstrained in $\cL_s$ whenever $s_{i,\mathrm{full}} = 1$. Since $\rho' = \rho/2 \le c_{\mathrm{reg}}$ and $\rho' n \ge \rho' N = \Omega(\lambda^2/\rho') \ge C_{\mathrm{reg}}\lambda^2$, the conditions of Definition~\ref{def:shape},~\eqref{code:budget},~\eqref{code:regime}, and $K + \rho' n \le 2n$ all hold, so Section~\ref{sec:codesampler} (Theorem~\ref{thm:code-sampler}(1), (2), (4) and Lemmas~\ref{code:rank}--\ref{code:phase} and~\ref{code:covariance}) applies with $\rho'$ in place of $\rho$. Next we construct $C_{\mathrm{prep}}$ for extended patterns, after which Theorem~\ref{thm:code-sampler}(3) applies as well.
\par

\subsubsection{Coherent Phase-State Preparation for Extended Patterns}\label{app:strict-sampler}

The circuit of Lemma~\ref{code:prepare} uncomputes each block's $\nu_{\mathrm{b}}$-bit string but not each copy's full-copy oracle bit. To uncompute it in polynomial time, we test membership in $\im(C_{\mathrm{blk}})$, where $C_{\mathrm{blk}}$ is the $m$-block preparation circuit of Lemma~\ref{code:prepare} on one copy (of image dimension $2^{\nu_{\mathrm{b}} m}$). When the full-copy bit is~$1$, the random full-copy oracle signs across $|\cB|^{\ell_{\mathrm{full}}}$ tuples map the state almost entirely into $\im(C_{\mathrm{blk}})^\perp$, distinguishing the two values of the bit.

\begin{lemma}[Coherent Phase-State Preparation for Extended Query Patterns]\label{se-b:prep}
Consider the extended query pattern built from a local pattern satisfying~\eqref{code:budget} with $\nu_{\mathrm{b}}$ bits in each block and $\ell_{\mathrm{full}} = c\,m_0 m$ symbols in each copy. Set $N_{\mathrm{b}} = 2^{\nu_{\mathrm{b}}}$ and $\epsilon_1 = 2\sqrt{N_{\mathrm{b}}}\,(N_{\mathrm{b}} - 1)\,|\cB|^{-1/2}$. There is a polynomial-time quantum circuit $C_{\mathrm{prep}}$ with zero-initialized ancillas that prepares the phase states with root-mean-square error
\begin{equation}\label{se-b:eq-prep}
  \epsilon_{\mathrm{prep}} \le n\, \epsilon_1 + \sqrt{2}\, N\, 2^{\nu_{\mathrm{b}} m}\, |\cB|^{-\ell_{\mathrm{full}}/2}
\end{equation}
in the sense of~\eqref{code:prep-error}. For the extended trine pattern ($\nu_{\mathrm{b}} = 4$, $\ell_{\mathrm{full}} = 2m$), this gives $\epsilon_{\mathrm{prep}} \le 120n|\cB|^{-1/2} + \sqrt{2}\, N\, 2^{4m} |\cB|^{-m}$.
\end{lemma}

\begin{proof}
Following Appendix~\ref{app:prepare} with one copy in place of one block, fix $i \in [N]$, let $C_{\mathrm{blk}}$ (with unitary implementation $V_{\mathrm{blk}}$) be the $m$-fold tensor product of the block isometries of Lemma~\ref{code:prepare} on copy~$i$, and let $\widetilde{C}_{\mathrm{blk}}$ be the product of ideal block maps. By Lemma~\ref{code:prepare} and Claim~\ref{cl:product}, $\E[\widetilde{C}_{\mathrm{blk}}^\dagger \widetilde{C}_{\mathrm{blk}}] = I$ and
\[
  \E\bigl[(C_{\mathrm{blk}} - \widetilde{C}_{\mathrm{blk}})^\dagger (C_{\mathrm{blk}} - \widetilde{C}_{\mathrm{blk}})\bigr] \preceq \epsilon_{\mathrm{blk}}^2 I
\]
with $\epsilon_{\mathrm{blk}} = m \epsilon_1$.

Let $\Sigma_{\mathrm{full}}$ be the diagonal unitary on $\cB^{\ell_{\mathrm{full}}}$ defined by $\Sigma_{\mathrm{full}}\ket{y} = \sigma_y \ket{y}$, where $\sigma_y = (-1)^{H_{i,\mathrm{full}}(y) \oplus (k_{\mathrm{mask}})_{i,\mathrm{full}}}$ are independent uniform signs given the block oracles, and set
\[
  \Pi_{\mathrm{blk}} = C_{\mathrm{blk}} C_{\mathrm{blk}}^\dagger = V_{\mathrm{blk}}(I \otimes \proj{0})V_{\mathrm{blk}}^\dagger.
\]
On computational-basis input $\ket{a}\ket{u}$ ($a \in \bits$, $u \in \bits^{\nu_{\mathrm{b}} m}$), define the copy isometry $C_{\mathrm{copy}}$ by: (1)~apply $C_{\mathrm{blk}}$ to $\ket{u}$; (2)~apply $\Sigma_{\mathrm{full}}$ controlled on $a = 1$; (3)~apply the unitary $U_{\mathrm{bit}}$ that flips the qubit holding $a$ controlled on the remaining registers lying in $\im(I - \Pi_{\mathrm{blk}})$ (implemented by applying $V_{\mathrm{blk}}^\dagger$, flipping $a$ when the ancilla is nonzero, and applying $V_{\mathrm{blk}}$).

\proofstep{Bounding the projection onto $\im(\Pi_{\mathrm{blk}})$.}
Take any state $\ket{v} = \sum_u \ket{u}\ket{v_u}$ on the $\nu_{\mathrm{b}} m$-qubit block-input register and a reference register. Writing $\ket{0_{\mathrm{prep}}}$ for the zeroed registers of $\widetilde{C}_{\mathrm{blk}}$ and expanding
\[
  \widetilde{C}_{\mathrm{blk}}\ket{v} = \sum_{y \in \cB^{\ell_{\mathrm{full}}}} \ket{0_{\mathrm{prep}}, y}\ket{\beta_y}
\]
with $\ket{\beta_y} = |\cB|^{-\ell_{\mathrm{full}}/2} \sum_u (-1)^{u \cdot \widetilde{z}_i(y)} \ket{v_u}$, Cauchy--Schwarz gives $\|\ket{\beta_y}\|^2 \le 2^{\nu_{\mathrm{b}} m} |\cB|^{-\ell_{\mathrm{full}}} \|\ket{v}\|^2$. Conditioned on the block oracles, $\Pi_{\mathrm{blk}}$ is fixed while $\{\sigma_y\}$ are independent mean-zero signs, so cross terms $y \ne y'$ vanish. Since $\sum_y \bra{0_{\mathrm{prep}}, y}\Pi_{\mathrm{blk}}\ket{0_{\mathrm{prep}}, y} \le \Tr(\Pi_{\mathrm{blk}}) = 2^{\nu_{\mathrm{b}} m}$, we obtain
\[
  \E_{\Sigma_{\mathrm{full}}}\Bigl[\bigl\|\Pi_{\mathrm{blk}} \Sigma_{\mathrm{full}} \widetilde{C}_{\mathrm{blk}} \ket{v}\bigr\|^2\Bigr]
  = \sum_{y \in \cB^{\ell_{\mathrm{full}}}} \bra{0_{\mathrm{prep}}, y}\Pi_{\mathrm{blk}}\ket{0_{\mathrm{prep}}, y}\, \|\ket{\beta_y}\|^2
  \le \frac{2^{2\nu_{\mathrm{b}} m}}{|\cB|^{\ell_{\mathrm{full}}}}\, \|\ket{v}\|^2.
\]

\proofstep{Error bound and tensoring across copies.}
Compare $C_{\mathrm{copy}}$ with $\widetilde{C}_{\mathrm{copy}} \colon \ket{a}\ket{u} \mapsto \ket{0}\,\Sigma_{\mathrm{full}}^a \widetilde{C}_{\mathrm{blk}}\ket{u}$ on any unit vector $\ket{\xi} = \ket{0}\ket{\xi_0} + \ket{1}\ket{\xi_1}$. Using $U_{\mathrm{bit}}(\ket{0}C_{\mathrm{blk}}\ket{\xi_0}) = \ket{0}C_{\mathrm{blk}}\ket{\xi_0}$ and $U_{\mathrm{bit}}(\ket{1}\ket{\eta}) = \ket{0}\ket{\eta} + (\ket{1} - \ket{0})\Pi_{\mathrm{blk}}\ket{\eta}$, we split $(C_{\mathrm{copy}} - \widetilde{C}_{\mathrm{copy}})\ket{\xi} = \ket{e_0} + \ket{e_1}$, where
\[
  \ket{e_0} = \ket{0}\,(C_{\mathrm{blk}} - \widetilde{C}_{\mathrm{blk}})\ket{\xi_0}, \qquad
  \ket{e_1} = U_{\mathrm{bit}}\bigl(\ket{1}\,\Sigma_{\mathrm{full}}(C_{\mathrm{blk}} - \widetilde{C}_{\mathrm{blk}})\ket{\xi_1}\bigr)
    + (\ket{1} - \ket{0})\,\Pi_{\mathrm{blk}} \Sigma_{\mathrm{full}} \widetilde{C}_{\mathrm{blk}} \ket{\xi_1} .
\]
By the error bound on $C_{\mathrm{blk}} - \widetilde{C}_{\mathrm{blk}}$, $\|\ket{1} - \ket{0}\| = \sqrt{2}$, the projection bound above, and the $L^2$ triangle inequality, $(\E[\|\ket{e_0}\|^2])^{1/2} \le \epsilon_{\mathrm{blk}}\|\ket{\xi_0}\|$ and
\[
  (\E[\|\ket{e_1}\|^2])^{1/2} \le (\epsilon_{\mathrm{blk}} + \sqrt{2}\, 2^{\nu_{\mathrm{b}} m}|\cB|^{-\ell_{\mathrm{full}}/2})\|\ket{\xi_1}\|.
\]

Since $\ket{e_0}$ is independent of $\Sigma_{\mathrm{full}}$ while $\ket{e_1}$ is homogeneous linear in the mean-zero signs $\{\sigma_y\}$, we have $\E[\braket{e_0}{e_1}] = 0$ (and likewise $\E[\widetilde{C}_{\mathrm{copy}}^\dagger \widetilde{C}_{\mathrm{copy}}] = I$), so
\[
  \E[\|(C_{\mathrm{copy}} - \widetilde{C}_{\mathrm{copy}})\ket{\xi}\|^2] \le (\epsilon_{\mathrm{blk}} + \sqrt{2}\, 2^{\nu_{\mathrm{b}} m}|\cB|^{-\ell_{\mathrm{full}}/2})^2.
\]
Tensoring $C_{\mathrm{prep}} = \bigotimes_{i=1}^N C_{\mathrm{copy}}^{(i)}$ across copies using Claim~\ref{cl:product} proves~\eqref{se-b:eq-prep}. Each copy invokes $V_{\mathrm{blk}}$ twice, $V_{\mathrm{blk}}^\dagger$ once, and one controlled query to $H_{i,\mathrm{full}}$, so $C_{\mathrm{prep}}$ runs in polynomial time.
\end{proof}

Running Algorithm~\ref{alg:coherent} with this circuit $C_{\mathrm{prep}}$ gives the extended sampler; Lemma~\ref{lem:ideal} and Theorem~\ref{thm:code-sampler}(3) apply for string length $\nu = 4n + N$ with $\epsilon_{\mathrm{prep}} = 2^{-\Omega(\lambda^2)}$ (Appendix~\ref{app:code}).

\subsection{Full-Copy Protocol and Straight-Line Query Analysis}\label{app:strict-protocol}

\subsubsection{Completeness, Zero Knowledge, and Oracle Simulation}\label{app:strict-oracle}

Protocol~\ref{proto:anchored} reuses the commitments, ZKBoo proof, Fiat--Shamir transform, and commitment-inversion routine (Lemma~\ref{lem:lookup}) of Section~\ref{sec:qma} for string length $\nu = 4n + N$, with $n_{\mathrm{in}} = \nu + \lambda$, $\ell_{\mathrm{com}} = 2n_{\mathrm{in}} + 8\lambda$, $\epsilon_{\mathrm{inv}} = O(r\, 2^{-4\lambda})$, and the same $\epsilon_{\mathrm{mpc}}(J)$ from Lemma~\ref{lem:nopad}. Completeness, MPC soundness, and zero knowledge follow by the same proofs as Theorem~\ref{thm:main} and Lemmas~\ref{lem:nopad} and~\ref{lem:zk} (using Lemma~\ref{lem:strict-gap}(1)--(2) in place of Theorem~\ref{thm:energy-test}(1)--(2)).

For a $J$-query prover $P^*$, both $V_{\mathrm{acc}}$ and $V_{\mathrm{fw}}$ (Algorithm~\ref{se-c:alg-fw}) simulate $\cO$ using Zhandry's compressed oracle (Section~\ref{sec:qrom},~\cite{Zha}). Let $J_{\mathrm{acc}}$ append zero-initialized workspace to $\mathcal{H}$, let $V_{\mathrm{acc}}$ run the purified prover $P^*$ followed by reversible verification that writes its decision into a dedicated output qubit, and let $\Pi_{\mathrm{acc}}$ project onto $\ket{1}$ on that qubit. Deferring the measurement of $\pi$ preserves the acceptance probability and gives
\[
  E_{\mathrm{acc}} = J_{\mathrm{acc}}^\dagger V_{\mathrm{acc}}^\dagger \Pi_{\mathrm{acc}} V_{\mathrm{acc}} J_{\mathrm{acc}}, \qquad
  \Tr(E_{\mathrm{acc}}\sigma) = \Pr_{\cO}\bigl[V^{\cO}(1^\lambda, x, \pi) = 1 \text{ for } \pi \leftarrow P^{*\cO}(1^\lambda, x, \sigma)\bigr] .
\]
\par

\subsubsection{Straight-Line Query Analysis}\label{app:strict-forward}

We now prove Theorem~\ref{thm:strict-forward} by adapting the commutator expansion of Lemma~\ref{lem:dual} to straight-line (non-rewinding) extraction, using Lemma~\ref{lem:strict-saturation} to commute witness projectors past query commutators. Fix a statement $x$ with $|x| \le \lambda$ (not necessarily satisfying the $\QMA$ promise), purify and pad $P^*$ to make exactly $J$ queries (Section~\ref{sec:ext-lookup}), and let $p(\ket{v}) = \bra{v} E_{\mathrm{acc}} \ket{v}$ for any unit vector $\ket{v} \in \mathcal{H}$. Writing $\lceil y \rceil_2$ for the least power of two at least $y \ge 1$, set $J_+ = \max\{1, J\}$, $N_a = \lceil J + 1 \rceil_2$, $N_j = \lceil r \rceil_2$, and $N_e = \lceil J_+ \rceil_2$. Call a full-copy oracle input \emph{valid} for $(\lambda, x)$ if it has the form $e = (\lambda, \salt, x, \mathsf{cm}, i, y_i)$ ($y_i \in \cB^{2m}$), and write $i(e) = i$ and $d(e)$ for the $4m$ coordinate-oracle inputs of copy~$i$ determined by $e$. We call such an $e$ a \emph{nonzero full-copy entry} (a valid full-copy entry in $D$) when the compressed-oracle database $D$ holds entry~$1$ (state $\ket{-}$) at $e$, and let $\Pi_e$ denote the corresponding projector.

\begin{qalgorithm}{Straight-Line Extraction Circuit $V_{\mathrm{fw}}$}{se-c:alg-fw}
\protoinput{Input and registers}{The prover registers holding $P^*$'s initial state, the sparse compressed-oracle database (initialized to empty), and zero-initialized ancillas.}
\begin{enumerate}
  \item \emph{Time.} Prepare a uniform superposition over $a \in \{1, \dots, N_a\}$, mark failure if $a > J + 1$, and otherwise execute $P^*$ through query $a$ if $a \le J$, or to completion if $a = J + 1$.
  \item \emph{Nonzero full-copy entry.} Prepare a uniform superposition over indices $u \in \{0, \dots, N_e - 1\}$ into the sorted list of valid full-copy entries in $D$, mark failure if $u$ is at least the number of such entries, copy the $u$-th entry $e$ into a dedicated register, and coherently uncompute $u$ by recounting entries preceding $e$.
  \item \emph{Committed mask.} Prepare a uniform superposition over $j \in \{1, \dots, N_j\}$, parse $(\salt, \mathsf{cm})$ from $e$, compute $k_j(\mathsf{cm})$ using Lemma~\ref{lem:lookup}, and mark failure if $j > r$ or $k_j(\mathsf{cm}) = \bot$.
  \item \emph{Retrieval.} Swap the $4m$ database entries at $d(e)$ out of the database into $4m$ fresh qubits, apply $\mathsf{H}^{\otimes 4m}$, and apply $X^{k_j^{(i)}}$, where $k_j^{(i)} \in \bits^{4m}$ restricts $k_j(\mathsf{cm})$ to the coordinate bits of copy $i = i(e)$ (leaving $e$ in the database).
  \item \emph{Witness test.} Apply the inverse encoding unitary to test membership in $\im(U_m)$ and decode the $m$ logical qubits, check that the clock register is in $\ket{0^T}$ and the ancillas of $J_0$ are in $\ket{0}$, prepare a uniform superposition over $b \in [\ell_0]$, run $K_{\mathrm{fil}}$ (Section~\ref{sec:filter}) on witness register~$b$, and swap register~$b$ into the output register.
\end{enumerate}
\protoinput{Output}{The output witness register and a success qubit set to $\ket{1}$ if and only if every step succeeded.}
\end{qalgorithm}

Keeping $(a, e, j, b)$ in dedicated registers (while Step~2 uncomputes $u$), let $V_{\mathrm{fw}}$ be Algorithm~\ref{se-c:alg-fw}, $J_{\mathrm{fw}}$ its ancilla-initialization isometry, $P_{\mathrm{succ}}$ the success-qubit $\ket{1}$ projector, $S_{\mathrm{fw}} = P_{\mathrm{succ}} V_{\mathrm{fw}} J_{\mathrm{fw}}$, and $E_{\mathrm{succ}} = S_{\mathrm{fw}}^\dagger S_{\mathrm{fw}}$. Since a $J$-query database holds at most $J \le N_e$ nonzero full-copy entries, Step~2 maps any state $\ket{\Phi}$ of the prover and database on its successful branch to
\begin{equation}\label{se-b:eq-selection}
  \frac{1}{\sqrt{N_e}} \sum_e \ket{e}\, \Pi_e \ket{\Phi} .
\end{equation}
In Step~4, retrieval needs no matrix $M$, since $e = (\lambda, \salt, x, \mathsf{cm}, i, y_i)$ determines $d(e)$, and swapping the $4m$ database entries at $d(e)$ (Section~\ref{sec:qrom}) leaves all other entries, including $e$, intact.

\paragraph{Conditioning on auxiliary sub-oracles and straight-line commutator expansion.}
For $\lambda$ large enough that $J' = 2(J_+ + 4m + 1) \le 2^\lambda$, set $L' = L_{J'}$, $S_0 = r(1 + J L')$, $C_{\mathrm{fw}} = 6(J + 1)\, L'\, N_a N_j N_e \ell_0 = O(J_+^3 r \ell_0 L')$, and
\[
  \epsilon_{\mathrm{lin}} = \epsilon_{\mathrm{mpc}} + 2^\lambda \epsilon_{\mathrm{code}} + 2(J + 1) S_0 \epsilon_*^2 + 2 C_{\mathrm{fw}} \epsilon_{\mathrm{inv}} = 2^{-\Omega(\lambda)}
\]
(for polynomial $J$). Condition on the truth tables $h_{\mathrm{aux}}$ of all auxiliary sub-oracles; call $h_{\mathrm{aux}}$ \emph{good} when Lemma~\ref{lem:lists} holds at every $\lambda$-bit salt, an event that fails with probability at most $\epsilon_{\mathrm{lr}} = 2^\lambda \epsilon_{\mathrm{code}}$. With $P_{\mathrm{out}, c}$, $Q_{cj}$, and $Q'_{cj}$ as in Section~\ref{sec:ext-lookup} for $A'$, let $p_{\mathrm{valid}}(h_{\mathrm{aux}}) = \sum_{c, j} \|Q'_{cj} P_{\mathrm{out}, c} \ket{\psi_f}\|^2$ be the conditional probability (given $h_{\mathrm{aux}}$) that $P^*$ outputs a candidate with a valid committed mask for $A'$. Since $Q'_{cj} \preceq Q_{cj}$, Lemma~\ref{lem:nopad} gives
\begin{equation}\label{se-c:mpc}
\begin{gathered}
  p_{\mathrm{valid}}(h_{\mathrm{aux}}) \le \sum_{c, j} \bigl\|Q_{cj} P_{\mathrm{out}, c} \ket{\psi_f}\bigr\|^2, \\
  p(\ket{v}) \le \epsilon_{\mathrm{mpc}} + \epsilon_{\mathrm{lr}} + \E_{h_{\mathrm{aux}}}\bigl[\ind\{h_{\mathrm{aux}}\text{ is good}\}\, p_{\mathrm{valid}}(h_{\mathrm{aux}})\bigr].
\end{gathered}
\end{equation}
Fix a good truth table $h_{\mathrm{aux}}$ throughout Claim~\ref{cl:strict-expansion}, Lemma~\ref{lem:strict-saturation}, and Claim~\ref{cl:strict-collapse}; we average over $h_{\mathrm{aux}}$ in the proof of Theorem~\ref{thm:strict-forward}.

Let $F'_{N, c}$ be the extended weight operator on candidate $c$'s $\nu$ entries (eigenvalue $w'_c(D)$ on $\ket{D}_X$), and set $w'_* = \lceil K + \rho' n \rceil + 2m - 1$, $\Pi'_c = \Pi_{\le w'_*}(F'_{N, c})$, and $\Pi_{\mathrm{cut}, c} = \Pi_{\le K + 2\rho' n}(F'_{N, c})$. Since $\rho' n \ge 6m > 2\ell_{\mathrm{full}}$ and flipping a single database entry changes $w'_c(D)$ by at most $2m$, any single-entry update changing $\Pi'_c(D)$ keeps both pre- and post-query weights in $[K + \rho' n,\, K + 2\rho' n]$.

Let $\ket{\psi_{a-}}$ and $\ket{\phi_a} = O_a \ket{\psi_{a-}}$ be the states before and after query $a \in [J]$, with $\ket{\phi_{J+1}} = \ket{\psi_f}$ and $U_{>a}$ denoting the unitary performed by $P^*$ after query $a$, and define the \emph{query commutators} $\Delta_{J+1, c} = \Pi'_c P_{\mathrm{out}, c}$ and $\Delta_{a,c} = O_a \Pi'_c O_a^\dagger - \Pi'_c$ ($a \in [J]$), so $[O_a, \Pi'_c]\ket{\psi_{a-}} = \Delta_{a,c}\ket{\phi_a}$. At each query $a \in [J]$, decompose the query registers into orthogonal branches $\beta$ (projector $\Pi_{a,\beta}$, $\ket{\phi_{a,\beta}} = \Pi_{a,\beta}\ket{\phi_a}$) fixing the query input in the computational basis and the answer qubit in the Hadamard basis:
\begin{itemize}
  \item On an \emph{active branch} querying coordinate-oracle entry $u$ for $(\lambda, x)$ with answer $\ket{-}$, $O_a$ flips entry $u$ in $D$, so $\Delta_{a,c}$ acts diagonally on post-query databases $D$ by
  \begin{equation}\label{se-c:cross}
    \Delta_{a,c,\beta}(D) = \Pi'_c(D \mathbin{\triangle} \{u\}) - \Pi'_c(D) \in \{-1, 0, +1\},
  \end{equation}
  and we set $S_{a,\beta} = \{i\} \subseteq [N]$, where $i$ is the copy index of $u$.
  \item On an \emph{inactive branch} (outside coordinate oracles for $(\lambda, x)$, or answer $\ket{+}$), $\Delta_{a,c,\beta} = 0$ and $S_{a,\beta} = \varnothing$.
\end{itemize}
At $a = J + 1$, take one trivial branch $\Pi_{J+1, \beta} = I$, $\Delta_{J+1, c, \beta} = \Delta_{J+1, c}$, and $S_{J+1, \beta} = \varnothing$. For every $a \in [J + 1]$ and branch $\beta$, set $\ket{w_{a,c,\beta}} = \Delta_{a,c,\beta}\ket{\phi_{a,\beta}}$.

\begin{claim}[Straight-Line Commutator Expansion and Branch Bounds]\label{cl:strict-expansion}
For every good truth table $h_{\mathrm{aux}}$:
\begin{enumerate}
  \item Every vector $\ket{w_{a,c,\beta}}$ satisfies $\Pi_{\mathrm{cut}, c}\ket{w_{a,c,\beta}} = \ket{w_{a,c,\beta}}$, each query term splits orthogonally as
  \begin{equation}\label{se-c:branch-orth}
    \bigl\|Q_{cj} \Delta_{a,c} \ket{\phi_a}\bigr\|^2 = \sum_\beta \bigl\|Q_{cj} \Delta_{a,c,\beta}\ket{\phi_{a,\beta}}\bigr\|^2 = \sum_\beta \bigl\|Q_{cj} \ket{w_{a,c,\beta}}\bigr\|^2,
  \end{equation}
  and
  \begin{equation}\label{se-c:cs}
    p_{\mathrm{valid}}(h_{\mathrm{aux}}) \le (J + 1) \sum_{a \in [J + 1]} \sum_{c, j} \bigl\|Q_{cj} \Delta_{a,c} \ket{\phi_a}\bigr\|^2 .
  \end{equation}
  \item For every branch $(a, \beta)$ and every vector $\ket{\xi}$ supported on coordinate-oracle databases of size at most $J + 4m$,
  \begin{equation}\label{se-c:count}
    \sum_c \bigl\|\Delta_{a,c,\beta} \ket{\xi}\bigr\|^2 \le L' \|\ket{\xi}\|^2, \qquad
    \sum_{a, c, j, \beta} \bigl\|\ket{w_{a,c,\beta}}\bigr\|^2 \le r(1 + J L') = S_0 .
  \end{equation}
\end{enumerate}
\end{claim}

\begin{proof}
For item~(1), apply Claim~\ref{cl:raw-expansion} with $P = \Pi'_c$ and $[O_a, \Pi'_c]\ket{\psi_{a-}} = \Delta_{a,c}\ket{\phi_a}$, multiply by $Q_{cj} P_{\mathrm{out}, c}$, and commute the computational-basis projector $Q_{cj}$ past $P_{\mathrm{out}, c}$ and $U_{>a}$ (as in Lemma~\ref{lem:raw}). Cauchy--Schwarz over the $J + 1$ terms then gives~\eqref{se-c:cs}. Since $\Pi_{a,\beta}$ acts on query-input and answer registers, it commutes with $Q_{cj}$, $\Pi'_c$, and $O_a$, giving~\eqref{se-c:branch-orth}; every database $D$ in the support of $\ket{w_{a,c,\beta}}$ has weight $w'_c(D) \in [K + \rho' n,\, K + 2\rho' n]$ for $a \in [J]$ and $w'_c(D) \le w'_* \le K + 2\rho' n$ for $a = J + 1$, so $\ket{w_{a,c,\beta}} \in \im(\Pi_{\mathrm{cut}, c})$.

For item~(2), at $a = J + 1$ orthogonality of $\{P_{\mathrm{out}, c}\}$ gives $\sum_c \|\Delta_{J+1, c, \beta}\ket{\xi}\|^2 \le \|\ket{\xi}\|^2$. For $a \in [J]$ on an active branch querying $u$, any $c$ with $\Delta_{a,c,\beta}(D) \ne 0$ must include $u$ among its $\nu$ oracle inputs (which fixes $(\salt, \mathsf{cm})$) and achieve extended sum-rank weight $w'_c(D \cup \{u\}) \ge K + \rho' n$ on $D \cup \{u\}$ of size at most $J + 4m + 1 \le J'$; Lemma~\ref{lem:lists} bounds the number of such $c$ by $L'$, proving the first inequality in~\eqref{se-c:count}. Summing over $\beta, a, j$ (using $|D| \le J$ on $\ket{\phi_{a,\beta}}$) gives the second bound in~\eqref{se-c:count}.
\end{proof}

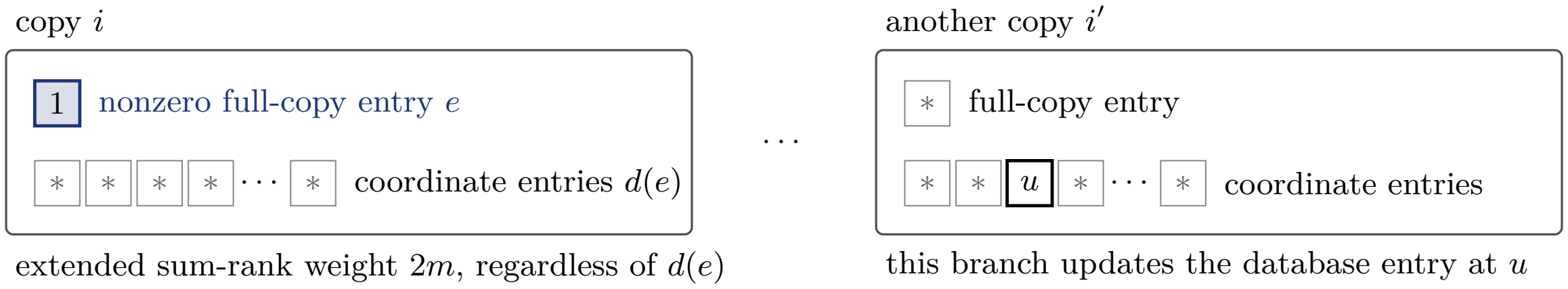
\begin{figure}[t]
\centering
\begin{tikzpicture}[x=1cm, y=1cm, font=\footnotesize,
    cell/.style={draw=black!45, line width=0.4pt, minimum size=0.44cm, inner sep=0pt, text=black!60},
    full/.style={draw=hlink, line width=0.9pt, fill=hlink!16, minimum size=0.44cm, inner sep=0pt},
    upd/.style={draw=black, line width=0.9pt, minimum size=0.44cm, inner sep=0pt},
    copy/.style={draw=black!70, line width=0.6pt, rounded corners=2pt},
    lab/.style={inner sep=1pt}]
  \draw[copy] (0,0) rectangle (6.7,1.8);
  \node[lab, anchor=south west] at (0.05,1.88) {copy $i$};
  \node[full] at (0.5,1.28) {$1$};
  \node[lab, anchor=west, text=hlink] at (0.86,1.28) {nonzero full-copy entry $e$};
  \foreach \k in {0,...,3} {
    \node[cell] at (0.5+0.5*\k,0.5) {$\ast$};
  }
  \node[lab] at (2.5,0.5) {$\cdots$};
  \node[cell] at (3.0,0.5) {$\ast$};
  \node[lab, anchor=west] at (3.36,0.5) {coordinate entries $d(e)$};
  \node[lab, anchor=north west] at (0.05,-0.12) {extended sum-rank weight $2m$, regardless of $d(e)$};
  \node[lab] at (7.6,0.9) {$\cdots$};
  \draw[copy] (8.5,0) rectangle (15.2,1.8);
  \node[lab, anchor=south west] at (8.55,1.88) {another copy $i'$};
  \node[cell] at (9.0,1.28) {$\ast$};
  \node[lab, anchor=west] at (9.36,1.28) {full-copy entry};
  \foreach \k in {0,1,3} {
    \node[cell] at (9.0+0.5*\k,0.5) {$\ast$};
  }
  \node[upd] at (10.0,0.5) {$u$};
  \node[lab] at (11.0,0.5) {$\cdots$};
  \node[cell] at (11.5,0.5) {$\ast$};
  \node[lab, anchor=west] at (11.86,0.5) {coordinate entries};
  \node[lab, anchor=north west] at (8.55,-0.12) {this branch updates the database entry at $u$};
\end{tikzpicture}
\caption{Compressed-oracle database entries of a candidate $c$ in a query branch that updates an input $u$ outside copy $i$ (where $1$ marks a nonzero database entry, $\ast$ denotes arbitrary entries, and $u$ marks the queried entry). Since copy $i$'s full-copy entry $e$ is nonzero, copy $i$ contributes extended sum-rank weight $2m$ regardless of its coordinate entries $d(e)$, so the copy-$i$ witness projector $\widehat{G}_{e,j}$ commutes with $\Delta_{a,c,\beta}$.}\label{fig:strict-branch}
\end{figure}

\paragraph{Decoupling coordinate bits on a nonzero full-copy entry.}
For any valid full-copy oracle input $e$ (with $i = i(e)$ and $\mathsf{cm}$ read from $e$) and $j \in [r]$, let $k_j^{(i)} \in \bits^{4m}$ be the coordinate mask bits of $k_j(\mathsf{cm})$ on copy~$i$, and define (setting both to zero if $k_j(\mathsf{cm}) = \bot$)
\[
  G_{e,j} = X^{k_j^{(i)}} G_{\mathrm{wit}} X^{k_j^{(i)}}, \qquad \widehat{G}_{e,j} = \Pi_e G_{e,j} .
\]
Write $e_i(c)$ for copy~$i$'s full-copy oracle input in candidate $c$. For every candidate $c$ with $e_i(c) = e$, the operator $\widehat{G}_{e,j}$ equals copy~$i$'s mask-conjugated extended witness projector $G'_{\mathrm{wit}}$. However, it depends only on $(e, j, h_{\mathrm{aux}})$ and not on $M$. By Lemma~\ref{lem:cutoff-vectors}~\eqref{eq:cutoff-vec-dual} and Lemma~\ref{lem:strict-gap}(3), every $\ket{w} \in \im(\Pi_{\mathrm{cut}, c})$ and $|S| \le 1$ satisfy
\begin{equation}\label{se-c:overlap}
  \bigl\|Q_{cj}\ket{w}\bigr\| \le \epsilon_* \|\ket{w}\| + \biggl(\sum_{i \notin S} \bigl\|\widehat{G}_{e_i(c), j}\ket{w}\bigr\|^2\biggr)^{1/2} .
\end{equation}
Applying~\eqref{se-c:overlap} to $\ket{w_{a,c,\beta}} = \Delta_{a,c,\beta}\ket{\phi_{a,\beta}}$ at $S = S_{a,\beta}$ (excluding the queried copy) gives the terms $\|\widehat{G}_{e_i(c), j} \Delta_{a,c,\beta}\ket{\phi_{a,\beta}}\|$. To sum over candidates using~\eqref{se-c:count}, $\Delta_{a,c,\beta}$ must sit on the outside acting on a $c$-independent vector. Lemma~\ref{lem:strict-saturation} therefore commutes $\widehat{G}_{e,j}$ past $\Delta_{a,c,\beta}$ (Figure~\ref{fig:strict-branch}).

\begin{lemma}[Commutation on a Nonzero Full-Copy Entry]\label{lem:strict-saturation}
Let $e$ be a valid full-copy oracle input for $(\lambda, x)$, $j \in [r]$, $(a, \beta)$ a query branch ($a \in [J + 1]$), and $c$ a candidate with $e_i(c) = e$ ($i = i(e)$). If $i \notin S_{a,\beta}$, then $[\widehat{G}_{e,j},\, \Delta_{a,c,\beta}] = 0$.
\end{lemma}

\begin{proof}
Since $i \notin S_{a,\beta}$, branch $\beta$ leaves $e$ unchanged and $G_{e,j}$ acts only on $d(e)$ (disjoint from $e$), so both $\Delta_{a,c,\beta}$ and $G_{e,j}$ commute with $\Pi_e$, and hence both $\widehat{G}_{e,j}\Delta_{a,c,\beta}$ and $\Delta_{a,c,\beta}\widehat{G}_{e,j}$ vanish on $\im(I - \Pi_e)$. On $\im(\Pi_e)$, $e$ holds database entry~$1$, so the extended sum-rank weight (Appendix~\ref{app:strict-code}) assigns copy~$i$ its maximum value $2m$ regardless of the database entries at $d(e)$: $w'_c(D) = 2m + \sum_{i' \ne i} w'_{c, i'}(D)$ depends only on entries outside $d(e)$. On an active branch querying $u$, $i \notin S_{a,\beta}$ places $u$ outside copy~$i$, so $D \mathbin{\triangle} \{u\}$ still contains $e$ and $\Delta_{a,c,\beta}(D)$ in~\eqref{se-c:cross} is independent of the database entries at $d(e)$ (and likewise for $a = J + 1$ or inactive branches). Restricted to $\im(\Pi_e)$, $\Delta_{a,c,\beta}$ therefore acts as the identity on $d(e)$ and commutes with $G_{e,j}$.
\end{proof}

Set
\[
  \mathcal{W}(h_{\mathrm{aux}}) = \sum_{a \in [J + 1]} \sum_{j=1}^r \sum_e \|\widehat{G}_{e,j}\ket{\phi_a}\|^2,
\]
a candidate-independent sum whose expectation, divided by $3 N_a N_j N_e \ell_0$, lower-bounds $V_{\mathrm{fw}}$'s success probability up to an additive $2\epsilon_{\mathrm{inv}}$.

\begin{claim}[Reducing Candidates to Nonzero Full-Copy Entries]\label{cl:strict-collapse}
For every good truth table $h_{\mathrm{aux}}$,
\begin{equation}\label{se-c:total}
  p_{\mathrm{valid}}(h_{\mathrm{aux}}) \le 2(J + 1)\bigl(\epsilon_*^2 S_0 + L'\, \mathcal{W}(h_{\mathrm{aux}})\bigr) .
\end{equation}
\end{claim}

\begin{proof}
For each branch $(a, \beta)$ and $j \in [r]$, reindexing $(c, i)$ ($i \notin S_{a,\beta}$) by $e = e_i(c)$ and applying Lemma~\ref{lem:strict-saturation} and~\eqref{se-c:count} (valid since $\widehat{G}_{e,j}$ acts only on the $4m$ entries in $d(e)$, so $\widehat{G}_{e,j}\ket{\phi_{a,\beta}}$ is supported on databases of size at most $J + 4m$) gives
\begin{equation}\label{se-c:group}
  \sum_c \sum_{i \notin S_{a,\beta}} \bigl\|\widehat{G}_{e_i(c), j}\ket{w_{a,c,\beta}}\bigr\|^2
  = \sum_{\substack{e \\ i(e) \notin S_{a,\beta}}} \;\sum_{c \,:\, e_i(c) = e} \bigl\|\Delta_{a,c,\beta} \widehat{G}_{e,j}\ket{\phi_{a,\beta}}\bigr\|^2
  \le L' \sum_e \bigl\|\widehat{G}_{e,j}\ket{\phi_{a,\beta}}\bigr\|^2 .
\end{equation}
Since $[\widehat{G}_{e,j}, \Pi_{a,\beta}] = 0$, summing over $\beta$ gives $\sum_\beta \|\widehat{G}_{e,j}\ket{\phi_{a,\beta}}\|^2 = \|\widehat{G}_{e,j}\ket{\phi_a}\|^2$. We substitute~\eqref{se-c:overlap} at $S = S_{a,\beta}$ into~\eqref{se-c:branch-orth}--\eqref{se-c:cs} using $(x + y)^2 \le 2x^2 + 2y^2$. Applying~\eqref{se-c:count} and~\eqref{se-c:group} then gives~\eqref{se-c:total}.
\end{proof}

\begin{proof}[Proof of Theorem~\ref{thm:strict-forward}]
Consider first an idealized version of Algorithm~\ref{se-c:alg-fw} replacing $\widehat{U}_{\mathrm{mask}}$ in Step~3 by exact lookup $U_{\mathrm{mask}}$ on $h_{\mathrm{aux}}$. Fixing $h_{\mathrm{aux}}$ and a unit vector $\ket{v}$, Steps~1--4 prepare orthogonal branches indexed by $(a, e, j)$ with amplitude $(N_a N_j N_e)^{-1/2}$, project onto $\Pi_e\ket{\phi_a}$ (by~\eqref{se-b:eq-selection}), retrieve the $4m$ entries at $d(e)$ into the computational basis, and apply $X^{k_j^{(i)}}$ while leaving $e$ in the database. Conjugating~\eqref{eq:slots-fil} by the Step~5 projectors, $U_m^\dagger$, and $X^{k_j^{(i)}}$ (as in~\eqref{eq:hit}) shows that the Step~5 acceptance POVM elements summed over $b \in [\ell_0]$ are at least $\frac{1}{3} G_{e,j}$ on $d(e)$. Since $G_{e,j}\Pi_e = \widehat{G}_{e,j}$ and distinct $(a, e, j, b)$ are orthogonal, averaging over $h_{\mathrm{aux}}$ gives idealized success probability at least $\E_{h_{\mathrm{aux}}}[\mathcal{W}(h_{\mathrm{aux}})] / (3 N_a N_j N_e \ell_0)$.

Replacing $U_{\mathrm{mask}}$ by $\widehat{U}_{\mathrm{mask}}$ (Lemma~\ref{lem:lookup}) shifts the success probability by at most $2\epsilon_{\mathrm{inv}}$ (with exact sparse retrieval from Section~\ref{sec:qrom}), so
\[
  \E_{h_{\mathrm{aux}}}[\mathcal{W}(h_{\mathrm{aux}})] \le 3 N_a N_j N_e \ell_0 (\bra{v} E_{\mathrm{succ}} \ket{v} + 2\epsilon_{\mathrm{inv}}).
\] Taking expectations of~\eqref{se-c:total} and substituting into~\eqref{se-c:mpc} gives $p(\ket{v}) \le C_{\mathrm{fw}}\bra{v} E_{\mathrm{succ}} \ket{v} + \epsilon_{\mathrm{lin}}$, proving~\eqref{se-c:linear}. Item~(2) follows from Lemma~\ref{lem:filter}(3) across the orthogonal branches $(a, e, j, b)$.
\end{proof}

\subsubsection{Adaptive Soundness of Protocol~\ref{proto:anchored}}\label{se-c:adaptive}

Claim~\ref{cl:strict-collapse} uses no computational bound on $P^*$. For an adaptive prover outputting $(x, \pi)$ with $|x| \le \lambda$ and each fixed $x \in \mathsf{L}_{\mathrm{no}}$, we restrict $P_{\mathrm{out}, c}$ to prover outputs with statement $x$, as in Section~\ref{sec:adaptivesound}. Since $x$ is a no-instance, $G_{\mathrm{wit}} = 0$ (Lemma~\ref{lem:ham}(2)) and hence $\mathcal{W}(h_{\mathrm{aux}}) = 0$, so~\eqref{se-c:total} for good $h_{\mathrm{aux}}$, together with the bound $\epsilon_{\mathrm{lr}}$ on the probability that $h_{\mathrm{aux}}$ is not good, bounds the probability of outputting $x$ and passing $A'$ under a committed mask by $2^\lambda\epsilon_{\mathrm{code}} + 2(J + 1)S_0\epsilon_*^2 = 2^{-\Omega(\lambda^2)}$. Summing over all $x \in \mathsf{L}_{\mathrm{no}}$ ($|x| \le \lambda$) and adding $\epsilon_{\mathrm{mpc}}$ (Lemma~\ref{lem:nopad}) bounds adaptive false acceptance by $2^{-\Omega(\lambda)}$, proving Theorem~\ref{thm:main}(2) for Protocol~\ref{proto:anchored}.

\subsection{Strict-Time Quantum Amplification}\label{app:strict-amp}

\subsubsection{Proof of Theorem~\ref{thm:strict-amp}}\label{app:strict-amp-proof}

We now construct and analyze the strict-time amplification circuit of Theorem~\ref{thm:strict-amp} under~\eqref{se-c:amp-hyp}. For $\lambda \ge 1$ and known $C_{\mathrm{fw}} \ge 1$, set
\[
  N_{\mathrm{att}} = \lceil 10 C_{\mathrm{fw}} \lambda \rceil, \qquad
  \delta = \frac{1}{32 N_{\mathrm{att}}}, \qquad
  \bar{k} = \lceil \lambda/\delta^2 \rceil, \qquad
  \epsilon_{\mathrm{trunc}} = \sqrt{2}\, e^{-2\bar{k}\delta^2} \le \sqrt{2}\, e^{-2\lambda}.
\]
On $\mathcal{H}$ and the workspace of $V_{\mathrm{acc}}$, set $Q_0 = V_{\mathrm{acc}}^\dagger \Pi_{\mathrm{acc}} V_{\mathrm{acc}}$ and $P_0 = J_{\mathrm{acc}} J_{\mathrm{acc}}^\dagger$. Starting in $\im(P_0)$, the single-attempt circuit $V_{\mathrm{att}}$ executes three steps:
\begin{enumerate}
  \item coherently record the outcomes of $\bar{k}$ alternating pairs of projective measurements of $\{Q_0, I - Q_0\}$ and $\{P_0, I - P_0\}$ into $2\bar{k}$ zero-initialized outcome qubits $s_1, \dots, s_{2\bar{k}}$ (of which only $s_{2\bar{k}}$ is checked by $\Pi_{\mathrm{att}}$);
  \item run $V_{\mathrm{fw}}$ on $\mathcal{H}$ with a fresh workspace;
  \item prepare an independent fair-coin qubit in $\ket{+}$.
\end{enumerate}
Its success projector $\Pi_{\mathrm{att}}$ projects onto $s_{2\bar{k}} = 1$ (confirming $V_{\mathrm{acc}}$'s workspace returned to $\ket{0}$), the fair-coin qubit being $\ket{1}$, and $\im(P_{\mathrm{succ}})$; the fair-coin qubit keeps the single-attempt success POVM element at most $I/2$. Writing $J_{\mathrm{att}}$ for the isometry appending the zero-initialized ancillas of $V_{\mathrm{att}}$ and $\Pi_{\mathrm{init}} = J_{\mathrm{att}} J_{\mathrm{att}}^\dagger$, our strict polynomial-time extractor runs Steps~2--3 of Algorithm~\ref{alg:ext} with $(V_{\mathrm{att}}, \Pi_{\mathrm{att}}, 2\Pi_{\mathrm{init}} - I)$, outputting the output register of $V_{\mathrm{fw}}$ upon the first success and $\bot$ after $N_{\mathrm{att}}$ failures.

\begin{proof}[Proof of Theorem~\ref{thm:strict-amp}]
For any unit vector $\ket{v} \in \mathcal{H}$, split $\ket{v} = \ket{v_-} + \ket{v_+}$ with $\ket{v_-} = \Pi_{\le 1/2}(E_{\mathrm{acc}})\ket{v}$ and $\ket{v_+} = \Pi_{> 1/2}(E_{\mathrm{acc}})\ket{v}$.

\proofstep{Step 1: single-attempt POVM and bound on $\Pi_{\mathrm{low}}$.}
Set $S_{\mathrm{att}} = \Pi_{\mathrm{att}} V_{\mathrm{att}} J_{\mathrm{att}}$ and $B_{\mathrm{att}} = S_{\mathrm{att}}^\dagger S_{\mathrm{att}}$. For each string $s \in \bits^{2\bar{k}}$ with $s_{2\bar{k}} = 1$ (convention $s_0 = 1$), let $\operatorname{agree}(s) = |\{i \in [2\bar{k}] : s_i = s_{i-1}\}|$, $\hat{\mu}_s = \operatorname{agree}(s)/(2\bar{k})$, and
\[
  K_s = J_{\mathrm{acc}}^\dagger P_0^{(s_{2\bar{k}})}Q_0^{(s_{2\bar{k}-1})} \cdots P_0^{(s_2)}Q_0^{(s_1)} J_{\mathrm{acc}}
\]
($P_0^{(1)} = P_0$, $P_0^{(0)} = I - P_0$, and likewise for $Q_0$). By the two-dimensional Jordan decomposition of $(Q_0, P_0)$~\cite[Theorem~3.3]{MW} (see also~\cite[Section~4.1]{CMSZ}), the consecutive-agreement indicators behave as $2\bar{k}$ independent $\operatorname{Bernoulli}(\mu)$ trials on each $\mu$-eigenspace of $E_{\mathrm{acc}}$:
\begin{equation}\label{se-c:amp-record}
  K_s = \eta_s\, E_{\mathrm{acc}}^{\operatorname{agree}(s)/2} (I - E_{\mathrm{acc}})^{\bar{k} - \operatorname{agree}(s)/2}
  \qquad (\eta_s \in \{\pm 1\}),
\end{equation}
and summing over all strings $s \in \bits^{2\bar{k}}$ with $s_{2\bar{k}} = 1$ (equivalently, an even number of disagreements $s_i \ne s_{i-1}$) gives
\begin{equation}\label{se-c:amp-return}
  E_{\mathrm{even}} = \sum_s K_s^\dagger K_s = \frac{I + (2E_{\mathrm{acc}} - I)^{2\bar{k}}}{2}, \qquad \frac{1}{2} I \preceq E_{\mathrm{even}} \preceq I .
\end{equation}
Since $s_{2\bar{k}} = 1$ resets the workspace of $V_{\mathrm{acc}}$ to $\ket{0}$, we have $S_{\mathrm{att}}\ket{v} = \frac{1}{\sqrt{2}} \sum_s \ket{s} \otimes S_{\mathrm{fw}}K_s\ket{v}$, whence
\begin{equation}\label{se-c:amp-attempt}
  0 \preceq B_{\mathrm{att}} = \frac{1}{2} \sum_s K_s^\dagger E_{\mathrm{succ}} K_s \preceq \frac{1}{2} I,
  \qquad \bigl\|\Pi_{\mathrm{low}} S_{\mathrm{att}} \ket{v}\bigr\|^2 \le \frac{1}{2} \zeta^2 \bra{v} E_{\mathrm{even}} \ket{v} .
\end{equation}
Substituting $E_{\mathrm{succ}} \succeq E_{\mathrm{acc}}/C_{\mathrm{fw}} - \epsilon_0 I$ (using $[K_s, E_{\mathrm{acc}}] = 0$) and~\eqref{se-c:amp-return} gives
\begin{equation}\label{se-c:amp-dom}
  B_{\mathrm{att}} \succeq \frac{E_{\mathrm{acc}} E_{\mathrm{even}}}{2C_{\mathrm{fw}}} - \frac{\epsilon_0 E_{\mathrm{even}}}{2} \succeq \frac{E_{\mathrm{acc}}}{4C_{\mathrm{fw}}} - \frac{\epsilon_0}{2} I .
\end{equation}
By the two-projector recurrence of Lemma~\ref{lem:rewind}, $N_{\mathrm{att}}$ consecutive failures correspond to the failure POVM element
\[
  f_{N_{\mathrm{att}}}(B_{\mathrm{att}}) = (I - B_{\mathrm{att}})(I - 2B_{\mathrm{att}})^{2N_{\mathrm{att}} - 2},
\]
and the branch succeeding for the first time at attempt $t$ applies $S_{\mathrm{att}}\, g_t(B_{\mathrm{att}})$ with $|g_t(\mu)| \le 2$ by~\eqref{amp:hit}. Together with~\eqref{se-c:amp-attempt} and $E_{\mathrm{even}} \preceq I$, this gives
\[
  \sum_{t=1}^{N_{\mathrm{att}}} \|\Pi_{\mathrm{low}} S_{\mathrm{att}} g_t(B_{\mathrm{att}})\ket{v}\|^2 \le 2N_{\mathrm{att}}\zeta^2,
\]
proving~\eqref{se-c:amp-leak} by convexity.

\proofstep{Step 2: approximate projective ($\mathsf{ValEst}$) truncation.}
Following the approximate projective implementation ($\mathsf{API}$) analysis of~\cite{Zha20} and the value-estimation ($\mathsf{ValEst}$) analysis of~\cite[Section~4.2]{CMSZ}, we truncate each branch $K_s$ to the eigenvalue window $[\hat{\mu}_s - \delta, \hat{\mu}_s + \delta]$ of $E_{\mathrm{acc}}$: set $\widetilde{K}_s = K_s\, \Pi_{[\hat{\mu}_s - \delta,\, \hat{\mu}_s + \delta]}(E_{\mathrm{acc}})$, and define the contractions $K\ket{v} = \sum_s \ket{s} \otimes K_s\ket{v}$ and $\widetilde{K}\ket{v} = \sum_s \ket{s} \otimes \widetilde{K}_s\ket{v}$. On each $\mu$-eigenspace of $E_{\mathrm{acc}}$, Hoeffding's inequality~\cite{Hoe} on $2\bar{k}$ $\operatorname{Bernoulli}(\mu)$ trials bounds the tail $|\hat{\mu}_s - \mu| > \delta$, giving
\begin{equation}\label{se-c:amp-stack}
  \|K - \widetilde{K}\|^2 = \biggl\|\sum_s (K_s - \widetilde{K}_s)^\dagger (K_s - \widetilde{K}_s)\biggr\| \le 2 e^{-4\bar{k}\delta^2} = \epsilon_{\mathrm{trunc}}^2 .
\end{equation}
Setting $\widetilde{B} = \frac{1}{2}\,\widetilde{K}^\dagger(I \otimes E_{\mathrm{succ}})\widetilde{K}$ and $\delta' = \epsilon_0/2 + \epsilon_{\mathrm{trunc}}$, writing
\[
  B_{\mathrm{att}} - \widetilde{B} = \frac{1}{2}\bigl((K - \widetilde{K})^\dagger (I \otimes E_{\mathrm{succ}}) K + \widetilde{K}^\dagger (I \otimes E_{\mathrm{succ}})(K - \widetilde{K})\bigr)
\]
with $\|K\|, \|\widetilde{K}\|, \|E_{\mathrm{succ}}\| \le 1$ gives $\|B_{\mathrm{att}} - \widetilde{B}\| \le \epsilon_{\mathrm{trunc}}$, and hence from~\eqref{se-c:amp-dom},
\begin{equation}\label{se-c:amp-trunc}
  0 \preceq \widetilde{B} \preceq I/2, \qquad \|B_{\mathrm{att}} - \widetilde{B}\| \le \epsilon_{\mathrm{trunc}}, \qquad \widetilde{B} \succeq \frac{E_{\mathrm{acc}}}{4C_{\mathrm{fw}}} - \delta' I .
\end{equation}
Note that truncation is what replaces commutativity. For any $\theta_0 \in [0, 1]$, if $\widetilde{K}_s$ is nonzero on $\im(\Pi_{\ge \theta_0}(E_{\mathrm{acc}}))$, then $\hat{\mu}_s \ge \theta_0 - \delta$ and hence $\im(\widetilde{K}_s^\dagger) \subseteq \im(\Pi_{\ge \theta_0 - 2\delta}(E_{\mathrm{acc}}))$. Since $\widetilde{B} = \frac{1}{2}\sum_s \widetilde{K}_s^\dagger E_{\mathrm{succ}} \widetilde{K}_s$, summing over $s$ shows that $I - 2\widetilde{B}$ lowers the $E_{\mathrm{acc}}$-eigenvalue support by at most $2\delta$ without requiring $[E_{\mathrm{succ}}, E_{\mathrm{acc}}] = 0$:
\[
  (I - 2\widetilde{B})\,\im\bigl(\Pi_{\ge \theta_0}(E_{\mathrm{acc}})\bigr) \subseteq \im\bigl(\Pi_{\ge \theta_0 - 2\delta}(E_{\mathrm{acc}})\bigr) .
\]

\proofstep{Step 3: low-acceptance regime ($E_{\mathrm{acc}} \le 1/2$).}
To pass from $B_{\mathrm{att}}$ to $E_{\mathrm{acc}}$ without commutativity, we dominate $f_{N_{\mathrm{att}}}$ by a matrix inverse. With $a = 4N_{\mathrm{att}} - 3$, every $\mu \in [0, 1/2]$ satisfies $f_{N_{\mathrm{att}}}(\mu) \le e^{-a\mu} \le (1 + a\mu)^{-1}$, so $f_{N_{\mathrm{att}}}(B_{\mathrm{att}}) \preceq A_1^{-1}$ for $A_1 = I + a B_{\mathrm{att}} \succeq I$. Setting $A_2 = A_1 + \frac{a\epsilon_0}{2} I \succeq I + \frac{a}{4C_{\mathrm{fw}}} E_{\mathrm{acc}}$ (by~\eqref{se-c:amp-dom}), the resolvent identity $A_1^{-1} - A_2^{-1} = A_1^{-1}(A_2 - A_1)A_2^{-1} \preceq \frac{a\epsilon_0}{2} I$ and the fact that matrix inversion reverses the Loewner order on positive definite operators give
\[
  f_{N_{\mathrm{att}}}(B_{\mathrm{att}}) \preceq \Bigl(I + \frac{a}{4C_{\mathrm{fw}}} E_{\mathrm{acc}}\Bigr)^{-1} + \frac{a \epsilon_0}{2} I .
\]
Since $N_{\mathrm{att}} \ge 10 C_{\mathrm{fw}}$ implies $a/(4C_{\mathrm{fw}}) \ge 2$ and $(1 + 2\mu)^{-1} \le 1 - \mu$ on $[0, 1/2]$, evaluating on $\ket{v_-}$ gives
\begin{equation}\label{se-c:amp-low}
  \bra{v_-} f_{N_{\mathrm{att}}}(B_{\mathrm{att}})\ket{v_-} \le \bra{v_-}(I - E_{\mathrm{acc}})\ket{v_-} + \frac{a \epsilon_0}{2} \|\ket{v_-}\|^2 .
\end{equation}

\proofstep{Step 4: high-acceptance regime ($E_{\mathrm{acc}} > 1/2$).}
Define truncated iterates $\ket{\xi_j} = (I - 2\widetilde{B})^j \ket{v_+}$ ($0 \le j \le N_{\mathrm{att}} - 1$). Since $2j\delta < 1/16$, iterating the $2\delta$ threshold bound of Step~2 keeps $\ket{\xi_j} \in \im(\Pi_{\ge 1/4}(E_{\mathrm{acc}}))$, so $\bra{\xi_j} E_{\mathrm{acc}} \ket{\xi_j} \ge \frac{1}{4}\|\ket{\xi_j}\|^2$.

Setting $\gamma = 1/(16C_{\mathrm{fw}})$,~\eqref{se-c:amp-trunc} gives $\|\ket{\xi_j}\| \le \|\ket{v_+}\|$ and
\[
  \|\ket{\xi_{j+1}}\|^2 \le \bra{\xi_j}(I - 2\widetilde{B})\ket{\xi_j} \le (1 - 2\gamma + 2\delta')\|\ket{\xi_j}\|^2.
\] Using $\sqrt{1 + x} \le 1 + x/2$ (valid since $x = -2\gamma + 2\delta' \ge -1/8 > -1$) gives the one-step recursion
\[
  \|\ket{\xi_{j+1}}\| \le (1 - \gamma)\|\ket{\xi_j}\| + \delta'\|\ket{v_+}\|.
\]
Iterating $N_{\mathrm{att}} - 1$ times and telescoping $\|(I - 2B_{\mathrm{att}})^{N_{\mathrm{att}}-1} - (I - 2\widetilde{B})^{N_{\mathrm{att}}-1}\| \le 2(N_{\mathrm{att}} - 1)\epsilon_{\mathrm{trunc}}$ gives
\begin{equation}\label{se-c:amp-high}
  \bigl\|f_{N_{\mathrm{att}}}(B_{\mathrm{att}})^{1/2}\ket{v_+}\bigr\|
  \le \bigl\|(I - 2B_{\mathrm{att}})^{N_{\mathrm{att}}-1}\ket{v_+}\bigr\|
  \le \epsilon_{\mathrm{high}}\, \|\ket{v_+}\|,
\end{equation}
where $\epsilon_{\mathrm{high}} = e^{-(N_{\mathrm{att}}-1)/(16C_{\mathrm{fw}})} + (N_{\mathrm{att}} - 1)(\epsilon_0/2 + 3\epsilon_{\mathrm{trunc}})$.

\proofstep{Step 5: combining subspaces and number of calls.}
We expand $\ket{v} = \ket{v_-} + \ket{v_+}$ and apply Cauchy--Schwarz with~\eqref{se-c:amp-high} and $\|\ket{v} + \ket{v_-}\| \le 2$ to obtain
\[
  \bra{v} f_{N_{\mathrm{att}}}(B_{\mathrm{att}})\ket{v} - \bra{v_-} f_{N_{\mathrm{att}}}(B_{\mathrm{att}})\ket{v_-} = \operatorname{Re}\bigl(\bra{v_+} f_{N_{\mathrm{att}}}(B_{\mathrm{att}})(\ket{v} + \ket{v_-})\bigr) \le 2\epsilon_{\mathrm{high}}.
\] Since $\bra{v_-}(I - E_{\mathrm{acc}})\ket{v_-} \le \bra{v}(I - E_{\mathrm{acc}})\ket{v}$, combining with~\eqref{se-c:amp-low} proves~\eqref{se-c:amp-success} with
\[
  \epsilon_{\mathrm{amp}} = \frac{(4N_{\mathrm{att}} - 3)\epsilon_0}{2} + 2\epsilon_{\mathrm{high}} = O(C_{\mathrm{fw}}\lambda\epsilon_0) + C_{\mathrm{fw}} \cdot 2^{-\Omega(\lambda)} .
\]
The $N_{\mathrm{att}}$-attempt loop invokes $V_{\mathrm{att}}^{\pm 1}$ at most $2N_{\mathrm{att}} - 1$ times, using at most $(2N_{\mathrm{att}} - 1)\bar{k} = O(C_{\mathrm{fw}}^3 \lambda^4)$ calls each to $V_{\mathrm{acc}}$ and $V_{\mathrm{acc}}^\dagger$ and at most $2N_{\mathrm{att}} - 1 = O(C_{\mathrm{fw}} \lambda)$ total calls to $V_{\mathrm{fw}}$ and $V_{\mathrm{fw}}^\dagger$.
\end{proof}

\subsubsection{Proof of Theorem~\ref{thm:strict}}\label{app:strict-finish}

\begin{proof}[Proof of Theorem~\ref{thm:strict}]
Items~(1)--(3) of Theorem~\ref{thm:main} hold by Appendices~\ref{app:strict-oracle} and~\ref{se-c:adaptive}. For strict polynomial-time extraction (outputting $\bot$ for the finitely many $\lambda$ with $J' > 2^\lambda$), instantiate Theorem~\ref{thm:strict-amp} with $(V_{\mathrm{acc}}, \Pi_{\mathrm{acc}})$, $(V_{\mathrm{fw}}, P_{\mathrm{succ}})$, $\Pi_{\mathrm{low}} = \Pi_{\le 13/24}$, $\epsilon_0 = \epsilon_{\mathrm{lin}}/C_{\mathrm{fw}}$, and $N_{\mathrm{att}} = \lceil 10 C_{\mathrm{fw}} \lambda \rceil$, which satisfies~\eqref{se-c:amp-hyp} by Theorem~\ref{thm:strict-forward}. Applying Lemma~\ref{lem:filter}(4) to the amplified output $\sigma_{\mathrm{succ}}$ gives $\Tr(\Pi_{\le 13/24}\sigma_{\mathrm{succ}}) \le 2N_{\mathrm{att}}\zeta^2$ and
\[
  \Pr[\text{success and } R_x \text{ accepts}] \ge p - \epsilon_{\mathrm{amp}} - (2N_{\mathrm{att}} + 1)\zeta^2, \qquad
  \Tr(E_x\sigma_{\mathrm{succ}}) \ge \frac{13}{24}\bigl(p - \epsilon_{\mathrm{amp}} - 2N_{\mathrm{att}}\zeta^2\bigr),
\]
where every additive loss is $\negl(\lambda)$ uniformly over $\sigma_{\mathrm{adv}}$. For complex $V_x$, measuring the conjugation qubit gives the conjugation bit. Since $C_{\mathrm{fw}}, N_{\mathrm{att}}, \bar{k}$, and each subroutine (Section~\ref{sec:qrom}, Lemma~\ref{lem:lookup}, Section~\ref{sec:filter}) have fixed polynomial size, the extractor runs in strict $\QPT$ (Remark~\ref{rem:impl}).
\end{proof}

\subsubsection{Fewer Calls by Randomized Amplitude Amplification}\label{app:strict-boost}

\begin{corollary}[Fewer Calls for Strict Polynomial-Time Extraction]\label{cor:boost}
In the setting of Theorem~\ref{thm:strict} (with $C_{\mathrm{fw}}$ from Theorem~\ref{thm:strict-forward}), the extractor can be implemented using $O(\sqrt{C_{\mathrm{fw}}}\,\lambda)$ calls to $V_{\mathrm{fw}}$ and $V_{\mathrm{fw}}^\dagger$ and $O(\lambda^4)$ calls to $V_{\mathrm{acc}}$ and $V_{\mathrm{acc}}^\dagger$, including controlled calls.
\end{corollary}

\begin{proof}
We apply $O(\sqrt{C_{\mathrm{fw}}})$ steps of randomized amplitude amplification~\cite{BBHT} to $V_{\mathrm{fw}}$ to multiply small eigenvalues of $E_{\mathrm{succ}}$ by $\Omega(C_{\mathrm{fw}})$, transfer the lower bound to $E_{\mathrm{acc}}$ without commutativity using the operator-monotone function $h(u) = u/(1 + u)$, and invoke Theorem~\ref{thm:strict-amp} with factor~$8$ in place of $C_{\mathrm{fw}}$.

\proofstep{Step 1: halving and randomized amplitude amplification.}
Adjoin a fair-coin qubit in $\ket{+}$ to $V_{\mathrm{fw}}$ and require it to be $\ket{1}$ in the success projector, giving $(\widetilde{V}_{\mathrm{fw}}, \widetilde{J}_{\mathrm{fw}}, \widetilde{P}_{\mathrm{succ}})$ and
\[
  \widetilde{S}_{\mathrm{fw}} = \widetilde{P}_{\mathrm{succ}} \widetilde{V}_{\mathrm{fw}} \widetilde{J}_{\mathrm{fw}}
\]
with $\widetilde{S}_{\mathrm{fw}}^\dagger \widetilde{S}_{\mathrm{fw}} = E_{\mathrm{succ}}/2 \preceq I/2$ and $\|\Pi_{\le 13/24} \widetilde{S}_{\mathrm{fw}}\| \le \zeta$. Let $R \ge 2$ be the least power of two with $R \ge \sqrt{2C_{\mathrm{fw}}}$.

Prepare a uniform superposition over $j \in \{0, \dots, R - 1\}$ in a dedicated register and run $j$ Grover iterates
\[
  Q = (2\widetilde{J}_{\mathrm{fw}} \widetilde{J}_{\mathrm{fw}}^\dagger - I)(I - 2\widetilde{V}_{\mathrm{fw}}^\dagger \widetilde{P}_{\mathrm{succ}} \widetilde{V}_{\mathrm{fw}})
\]
before the final $\widetilde{V}_{\mathrm{fw}}$, using at most $2R - 1 = O(\sqrt{C_{\mathrm{fw}}})$ calls to $V_{\mathrm{fw}}$ and $V_{\mathrm{fw}}^\dagger$ (including controlled calls). Write $S_{\mathrm{boost}}$ for the resulting amplified success operator. On every eigenstate of $E_{\mathrm{succ}}/2$ with eigenvalue $\mu = \sin^2\theta \in [0, 1/2]$, $j$ iterates scale $\widetilde{S}_{\mathrm{fw}}$ by the polynomial $p_j(\mu) = \sin((2j + 1)\theta)/\sin\theta$, which satisfies $|p_j(\mu)| \le 2j + 1 \le 2R$; thus $S_{\mathrm{boost}}$ satisfies $\|\Pi_{\le 13/24} S_{\mathrm{boost}}\| \le 2R\zeta$. By randomized amplitude amplification~\cite[Lemma~2]{BBHT}, the amplified POVM element $E_{\mathrm{boost}} = S_{\mathrm{boost}}^\dagger S_{\mathrm{boost}}$ has eigenvalue
\[
  \frac{1}{R} \sum_{j=0}^{R - 1} \sin^2\bigl((2j + 1)\theta\bigr)
  \ge \frac{1}{4}\min\bigl\{1,\, R^2 \mu\bigr\}.
\]

\proofstep{Step 2: operator-monotone transfer without commutativity.}
Set $M_{\mathrm{boost}} = R^2 E_{\mathrm{succ}}/2$ and $h(u) = 1 - (1 + u)^{-1} = u/(1 + u)$ ($u \ge 0$), which satisfies $h(u) \le \min\{1, u\}$, $h'(u) \le 1$ (so $h(u + \epsilon_{\mathrm{lin}}) \le h(u) + \epsilon_{\mathrm{lin}}$), and $h(u) \ge u/2$ on $[0, 1]$. By the spectral theorem, Step~1 gives $E_{\mathrm{boost}} \succeq h(M_{\mathrm{boost}})/4$. Since $R^2/2 \ge C_{\mathrm{fw}}$,~\eqref{se-c:linear} gives $M_{\mathrm{boost}} + \epsilon_{\mathrm{lin}} I \succeq E_{\mathrm{acc}}$; since matrix inversion reverses the Loewner order on positive definite operators (so $h$ is operator monotone) and $0 \preceq E_{\mathrm{acc}} \preceq I$,
\[
  h(M_{\mathrm{boost}}) + \epsilon_{\mathrm{lin}} I
  \succeq h(M_{\mathrm{boost}} + \epsilon_{\mathrm{lin}} I)
  \succeq h(E_{\mathrm{acc}})
  \succeq \frac{E_{\mathrm{acc}}}{2},
\]
which gives $E_{\mathrm{boost}} \succeq E_{\mathrm{acc}}/8 - (\epsilon_{\mathrm{lin}}/4) I$ with no commutativity assumption.

\proofstep{Step 3: applying Theorem~\ref{thm:strict-amp}.}
Applying Theorem~\ref{thm:strict-amp} to this amplified circuit (with $S_{\mathrm{boost}}$ in place of $S_{\mathrm{fw}}$), with factor~$8$ in place of $C_{\mathrm{fw}}$, additive error $\epsilon_{\mathrm{lin}}/4$, and filter bound $\|\Pi_{\le 13/24} S_{\mathrm{boost}}\| \le 2R\zeta$ sets $N_{\mathrm{att}} = 80\lambda$ and $\bar{k} = O(\lambda^3)$, using $O(\lambda^4)$ calls to $V_{\mathrm{acc}}, V_{\mathrm{acc}}^\dagger$ and $O(\sqrt{C_{\mathrm{fw}}}\,\lambda)$ calls to $V_{\mathrm{fw}}, V_{\mathrm{fw}}^\dagger$ (including controlled calls), with negligible losses as in Appendix~\ref{app:strict-finish}.
\end{proof}
\par

\section{Existence of Accepting Proofs on No-Instances}\label{app:preprocessing}\label{app:exist}

\begin{proof}[Proof of Proposition~\ref{prop:exist}]
\proofstep{Step 1: exhibiting an accepting string.}
We first exhibit a fixed string $z^* \in R^n$ passing the acceptance test unconditionally. For $A_K$ (Sections~\ref{sec:test-single}--\ref{sec:overlap}), set $z^* = (0000)^n$. Lemma~\ref{lem:single-gap}(i) and $K \le N(\kappa + 4\rho m) + 1$ give $N\tau_{\mathrm{E}} - K > 0$, so $A_K((0000)^n) = 1$ follows once $\widetilde{H}((0000)^m) < 0$. For any real $\{I, X, Z\}$-operator $L = \sum_P \alpha_P P$, extend the classical estimator linearly by $\widetilde{L}(z) = \sum_P \alpha_P \prod_{j=1}^m d_{P_j}(z_j)$. On $0000$ we have $(d_I, d_X, d_Z) = (1, 0, 2)$, so the single-qubit estimator at $0000$ maps $\proj{0} \mapsto 3/2$, $\proj{1} \mapsto -1/2$, and $X \mapsto 0$.

We now evaluate $\widetilde{H}_{\mathrm{FK}}((0000)^m)$ (Appendix~\ref{app:ham}, with $P_{\mathrm{rej}} = \proj{0}_{\mathrm{out}}$). Every clock, input, and output term evaluates to $(3/2)(-1/2) = -3/4$. In each propagation term $\frac{1}{2}B_t(I - X_{\mathrm{clk}, t} \otimes U_t)$, the $X_{\mathrm{clk}, t}$ component maps to~$0$, so only $\frac{1}{2}\widetilde{B}_t((0000)^m)$ remains. Each interior term ($2 \le t \le T - 1$) gives $-3/8$, and the boundary terms sum to~$1/2$ (whether $T = 1$ or $T \ge 2$). Thus $\widetilde{H}_{\mathrm{FK}}((0000)^m) \le -1/4$ for all $T \ge 1$. Since every term has locality at most~$6$, $|d_P(0000)| \le 2$, and rounding has $\ell_1$-error at most $b_0/10$ with $b_0 \le 1/400$ (Lemma~\ref{lem:ham}), we obtain $\widetilde{H}((0000)^m) \le -1/4 + 2^6 b_0/10 < 0$, so $A_K((0000)^n) = 1$.

For the local-term test $A_{\mathrm{loc}}$, every block of $z^* = r_X^n \in R^n$ decodes to basis~$X$. Since $T \ge 2$, every local check~(a)--(d) of Definition~\ref{def:violation} requires some clock block to decode to basis~$Z$, so $z^*$ passes $A_{\mathrm{loc}}$.

\proofstep{Step 2: existence of a preimage by the second moment.}
Fix $x$, $\salt$, $\mathsf{cm}$, and $k_{\mathrm{mask}}$ independently of $\{r_\tau\}$ and $\{H_\alpha\}$ at $(x, \salt, \mathsf{cm})$, and set $z_0 = z^* \oplus k_{\mathrm{mask}}$ and $N_{\mathrm{pre}} = |\{M \in \cM : z(M) = z_0\}|$. Fix $j \in [n]$ distinct blocks and one oracle bit $(i, t)$ in each block~$i$, and let $(i, c'_i, e_i)$ be the first entry in its query tuple (Definition~\ref{def:shape}). Taking the cell subspaces $\operatorname{span}(e_i)$ defines a basis matrix $B$ (Section~\ref{code:ranks}) of total dimension $j \le n < K - \rho n$. Whenever $M, M' \in \cM$ agree on the oracle inputs of all $j$ chosen bits, we have $B^{\top}(y(M) - y(M')) = 0$. By Lemma~\ref{code:rank}(2) at $S = \varnothing$, $(GB)^{\top}$ has full row rank $hj$, so $M \mapsto (GB)^{\top} M$ maps $\cM$ surjectively onto $\Fq^{hj \times d}$.

Let $M, M' \in \cM$ be independent and uniform. In $y(M) = G^{\top} M + G_*^{\top} M_*(M)$, for any fixed $(M, M')$, over $\mathbf{r} = (r_1, \dots, r_A)$ the difference $M_*(M) - M_*(M')$ is a mixture of $0$ and a uniform matrix $\Delta \in \Fq^{k_* \times d}$ independent of $(M, M')$. Bounding both mixture weights by~$1$ and averaging over the uniform difference $\Delta_M = M - M'$ (for fixed $\Delta$ in the second term) by surjectivity of $(GB)^{\top}$ give $\Pr[B^{\top}(y(M) - y(M')) = 0] \le 2q^{-hjd}$.

By independence of the $\nu = \nu_{\mathrm{b}} n$ coordinate oracles, $\E[N_{\mathrm{pre}}] = |\cM|\, 2^{-\nu}$ and $\E[N_{\mathrm{pre}}^2]/(\E[N_{\mathrm{pre}}])^2 = \E[2^{C(M, M')}]$, where $C(M, M')$ is the number of oracle coordinates $\alpha \in [\nu]$ with $\mathsf{in}_\alpha(y(M)) = \mathsf{in}_\alpha(y(M'))$. Let $E_i$ be the event that $M$ and $M'$ agree on at least one oracle input in block~$i$, and set $C_0 = \nu_{\mathrm{b}}(2^{\nu_{\mathrm{b}}} - 1) = O(1)$. The bound above gives $\Pr[\bigcap_{i \in S} E_i] \le 2\nu_{\mathrm{b}}^{|S|} q^{-h|S|d}$ for every nonempty $S \subseteq [n]$. Expanding $2^{C(M, M')} \le \prod_{i=1}^n (1 + (2^{\nu_{\mathrm{b}}} - 1)\ind\{E_i\})$ in Chebyshev's inequality gives
\[
  \Pr[N_{\mathrm{pre}} = 0]
  \le \frac{\operatorname{Var}(N_{\mathrm{pre}})}{(\E[N_{\mathrm{pre}}])^2}
  \le 2\sum_{j=1}^n \binom{n}{j}\bigl(C_0 q^{-hd}\bigr)^j
  \le 4C_0 n q^{-hd} \le 2^{-\lambda^2},
\]
since $q = n^{\Theta(1)}$ and $hd = \Omega(\lambda^2)$ (Appendix~\ref{app:code-params}). Setting $k_{\mathrm{mask}} = 0^{\nu}$ covers Protocols~\ref{proto:raw} and~\ref{proto:raw-exact}. For Protocol~\ref{proto:nizk}, sampling $(\salt, k_{\mathrm{mask}})$ with honest MPC shares and commitments $\mathsf{cm}$ independently of $\{r_\tau\}$ and $\{H_\alpha\}$ and running Steps~3--4 on any $M$ with $z(M) = z^* \oplus k_{\mathrm{mask}}$ produces an accepting proof for every Fiat--Shamir challenge.
\end{proof}
\par


\addcontentsline{toc}{section}{References}
\begin{thebibliography}{DFMS22a}

\bibitem[Aar14]{Aar14}
S.~Aaronson.
\newblock The equivalence of sampling and searching.
\newblock \emph{Theory of Computing Systems}, 55(2):281--298, 2014. \href{https://doi.org/10.1007/s00224-013-9527-3}{doi:10.1007/s00224-013-9527-3}. \arx{1009.5104}.

\bibitem[ABEM17]{ABEM17}
D.~Aharonov, M.~Ben-Or, E.~Eban, and U.~Mahadev.
\newblock Interactive proofs for quantum computations.
\newblock \arx{1704.04487}, 2017. Preliminary version by the first three authors in \emph{Proceedings of ICS 2010}, pages 453--469, 2010.

\bibitem[ACGH20]{ACGH}
G.~Alagic, A.~M.~Childs, A.~B.~Grilo, and S.-H.~Hung.
\newblock Non-interactive classical verification of quantum computation.
\newblock In \emph{Proceedings of TCC 2020}, 2020. \arx{1911.08101}.

\bibitem[ASS21]{ASS21}
A.~Acharya, S.~Saha, and A.~M.~Sengupta.
\newblock Shadow tomography based on informationally complete positive operator-valued measure.
\newblock \emph{Physical Review A}, 104(5):052418, 2021. \href{https://doi.org/10.1103/PhysRevA.104.052418}{doi:10.1103/PhysRevA.104.052418}. \arx{2105.05992}.

\bibitem[AV13]{AV13}
D.~Aharonov and U.~Vazirani.
\newblock Is quantum mechanics falsifiable? A computational perspective on the foundations of
quantum mechanics.
\newblock In B.~J.~Copeland, C.~J.~Posy, and O.~Shagrir, editors, \emph{Computability: Turing,
G\"odel, Church, and Beyond}, pages 329--350. MIT Press, 2013.
\newblock \href{https://doi.org/10.7551/mitpress/8009.003.0012}{doi:10.7551/mitpress/8009.003.0012}. \arx{1206.3686}.

\bibitem[BBBV97]{BBBV}
C.~H.~Bennett, E.~Bernstein, G.~Brassard, and U.~Vazirani.
\newblock Strengths and weaknesses of quantum computing.
\newblock \emph{SIAM Journal on Computing}, 26(5):1510--1523, 1997. \href{https://doi.org/10.1137/S0097539796300933}{doi:10.1137/S0097539796300933}. \arx{quant-ph/9701001}.

\bibitem[BBHT98]{BBHT}
M.~Boyer, G.~Brassard, P.~H{\o}yer, and A.~Tapp.
\newblock Tight bounds on quantum searching.
\newblock \emph{Fortschritte der Physik}, 46:493--506, 1998. \arx{quant-ph/9605034}.

\bibitem[BC18]{BC18}
J.~Bausch and E.~Crosson.
\newblock Analysis and limitations of modified circuit-to-Hamiltonian constructions.
\newblock \emph{Quantum}, 2:94, 2018. \href{https://doi.org/10.22331/q-2018-09-19-94}{doi:10.22331/q-2018-09-19-94}. \arx{1609.08571}.

\bibitem[BCC+20]{BCC20}
C.~Badertscher, A.~Cojocaru, L.~Colisson, E.~Kashefi, D.~Leichtle, A.~Mantri, and P.~Wallden.
\newblock Security limitations of classical-client delegated quantum computing.
\newblock In \emph{Proceedings of ASIACRYPT 2020}, LNCS 12492, pages 667--696, 2020.
\newblock \href{https://doi.org/10.1007/978-3-030-64834-3_23}{doi:10.1007/978-3-030-64834-3\_23}. \arx{2007.01668}.

\bibitem[BCM+21]{BCMVV21}
Z.~Brakerski, P.~Christiano, U.~Mahadev, U.~Vazirani, and T.~Vidick.
\newblock A cryptographic test of quantumness and certifiable randomness from a single quantum device.
\newblock \emph{Journal of the ACM}, 68(5):31:1--31:47, 2021. \href{https://doi.org/10.1145/3441309}{doi:10.1145/3441309}. \arx{1804.00640}.

\bibitem[BFK09]{BFK09}
A.~Broadbent, J.~Fitzsimons, and E.~Kashefi.
\newblock Universal blind quantum computation.
\newblock In \emph{Proceedings of FOCS 2009}, pages 517--526, 2009. \href{https://doi.org/10.1109/FOCS.2009.36}{doi:10.1109/FOCS.2009.36}. \arx{0807.4154}.

\bibitem[BFKW13]{BFKW13}
S.~Barz, J.~F.~Fitzsimons, E.~Kashefi, and P.~Walther.
\newblock Experimental verification of quantum computation.
\newblock \emph{Nature Physics}, 9(11):727--731, 2013. \href{https://doi.org/10.1038/nphys2763}{doi:10.1038/nphys2763}. \arx{1309.0005}.

\bibitem[BGMS25]{BGMS}
J.~Bartusek, A.~Gupte, S.~Mutreja, and O.~Shmueli.
\newblock Classical obfuscation of quantum circuits via publicly-verifiable QFHE.
\newblock \arx{2510.08400}, 2025.

\bibitem[BJRT25]{BJRT}
J.~Bartusek, R.~Jawale, J.~Raizes, and K.~Tomer.
\newblock A new approach to arguments of quantum knowledge.
\newblock \arx{2510.05316}, 2025.

\bibitem[BK25]{BK}
J.~Bartusek and D.~Khurana.
\newblock On the power of oblivious state preparation.
\newblock In \emph{Proceedings of CRYPTO 2025}, 2025. \arx{2411.04234}.

\bibitem[BKL+22]{BKL}
J.~Bartusek, Y.~T.~Kalai, A.~Lombardi, F.~Ma, G.~Malavolta, V.~Vaikuntanathan, T.~Vidick, and L.~Yang.
\newblock Succinct classical verification of quantum computation.
\newblock In \emph{Proceedings of CRYPTO 2022}, 2022. \arx{2206.14929}.

\bibitem[BKM06]{BKM}
A.~Bender, J.~Katz, and R.~Morselli.
\newblock Ring signatures: stronger definitions, and constructions without random oracles.
\newblock In \emph{Proceedings of TCC 2006}, 2006.

\bibitem[BL08]{BL08}
J.~D.~Biamonte and P.~J.~Love.
\newblock Realizable Hamiltonians for universal adiabatic quantum computers.
\newblock \emph{Physical Review A}, 78:012352, 2008. \href{https://doi.org/10.1103/PhysRevA.78.012352}{doi:10.1103/PhysRevA.78.012352}. \arx{0704.1287}.

\bibitem[BM22]{BM22}
J.~Bartusek and G.~Malavolta.
\newblock Indistinguishability obfuscation of null quantum circuits and applications.
\newblock In \emph{Proceedings of ITCS 2022}, LIPIcs 215, pages 15:1--15:13, 2022. \arx{2106.06094}.

\bibitem[BM26]{BM26}
J.~Bartusek and G.~Malavolta.
\newblock Succinct arguments for QMA from collapsing hash functions.
\newblock \arx{2609.35633}, 2026.

\bibitem[BMNY26]{BMNY}
M.~Barhoush, T.~Morimae, R.~Nishimaki, and T.~Yamakawa.
\newblock Separating non-interactive classical verification of quantum computation from falsifiable assumptions.
\newblock \arx{2602.18034}, 2026.

\bibitem[BP25]{BP25}
H.~Bartz and S.~Puchinger.
\newblock Fast decoding of interleaved linearized Reed--Solomon codes and variants.
\newblock \emph{Advances in Mathematics of Communications}, 20:151--198, 2026 (published online 2025). \href{https://doi.org/10.3934/amc.2025035}{doi:10.3934/amc.2025035}. \arx{2201.01339}.

\bibitem[Bro18]{Bro18}
A.~Broadbent.
\newblock How to verify a quantum computation.
\newblock \emph{Theory of Computing}, 14(11):1--37, 2018. \href{https://doi.org/10.4086/toc.2018.v014a011}{doi:10.4086/toc.2018.v014a011}.
\newblock \arx{1509.09180}.

\bibitem[CCKW19]{CCKW19}
A.~Cojocaru, L.~Colisson, E.~Kashefi, and P.~Wallden.
\newblock QFactory: classically-instructed remote secret qubits preparation.
\newblock In \emph{Proceedings of ASIACRYPT 2019}, LNCS 11921, pages 615--645, 2019.
\newblock \href{https://doi.org/10.1007/978-3-030-34578-5_22}{doi:10.1007/978-3-030-34578-5\_22}. \arx{1904.06303}.

\bibitem[CCY20]{CCY}
N.-H.~Chia, K.-M.~Chung, and T.~Yamakawa.
\newblock Classical verification of quantum computations with efficient verifier.
\newblock In \emph{Proceedings of TCC 2020}, 2020. \arx{1912.00990}.

\bibitem[CD23]{CD21}
X.~Caruso and A.~Durand.
\newblock Duals of linearized Reed--Solomon codes.
\newblock \emph{Designs, Codes and Cryptography}, 91:241--271, 2023. \arx{2110.12675}.

\bibitem[CGG+25]{CGGHHM}
B.~Cavalar, E.~Goldin, M.~Gray, T.~Hiroka, M.-H.~Hsieh, and T.~Morimae.
\newblock Cryptographic conditions for efficient testing of distributions and quantum states.
\newblock \arx{2510.05028}, 2025.

\bibitem[CGJV19]{CGJV19}
A.~Coladangelo, A.~B.~Grilo, S.~Jeffery, and T.~Vidick.
\newblock Verifier-on-a-leash: new schemes for verifiable delegated quantum computation, with quasilinear resources.
\newblock In \emph{Proceedings of EUROCRYPT 2019}, pages 247--277, 2019.
\newblock \href{https://doi.org/10.1007/978-3-030-17659-4_9}{doi:10.1007/978-3-030-17659-4\_9}. \arx{1708.07359}.

\bibitem[CH26]{CH}
A.~Chiesa and Z.~Hu.
\newblock Succinct arguments for QMA in the quantum random oracle model.
\newblock \arx{2609.37429}, 2026.

\bibitem[CKM+26]{CK}
A.~Coladangelo, D.~Khurana, S.~Mutreja, B.~Roberts, J.~Slote, and A.~Tal.
\newblock Unconditional certified randomness without structure.
\newblock \arx{2608.31112}, 2026.

\bibitem[CKT26]{CKT}
A.~Cakan, D.~Khurana, and K.~Tomer.
\newblock Impossibility of PKE from quantum random oracles via a strong Aaronson--Ambainis simulation theorem.
\newblock \arx{2612.06198}, 2026.

\bibitem[CL06]{CL}
M.~Chase and A.~Lysyanskaya.
\newblock On signatures of knowledge.
\newblock In \emph{Proceedings of CRYPTO 2006}, 2006.

\bibitem[Cle86]{Cle86}
R.~Cleve.
\newblock Limits on the security of coin flips when half the processors are faulty.
\newblock In \emph{Proceedings of STOC 1986}, pages 364--369, 1986. \href{https://doi.org/10.1145/12130.12168}{doi:10.1145/12130.12168}.

\bibitem[CLLW22]{CLLW}
K.-M.~Chung, Y.~Lee, H.-H.~Lin, and X.~Wu.
\newblock Constant-round blind classical verification of quantum sampling.
\newblock In \emph{Proceedings of EUROCRYPT 2022}, pages 707--736, 2022. \href{https://doi.org/10.1007/978-3-031-07082-2_25}{doi:10.1007/978-3-031-07082-2\_25}. \arx{2012.04848}.

\bibitem[CLN18]{CLN18}
L.~Caha, Z.~Landau, and D.~Nagaj.
\newblock The Feynman--Kitaev computer's clock: bias, gaps, idling and pulse tuning.
\newblock \emph{Physical Review A}, 97(6):062306, 2018. \href{https://doi.org/10.1103/PhysRevA.97.062306}{doi:10.1103/PhysRevA.97.062306}. \arx{1712.07395}.

\bibitem[CMSZ21]{CMSZ}
A.~Chiesa, F.~Ma, N.~Spooner, and M.~Zhandry.
\newblock Post-quantum succinct arguments: breaking the quantum rewinding barrier.
\newblock In \emph{Proceedings of FOCS 2021}, pages 49--58, 2021. \href{https://doi.org/10.1109/FOCS52979.2021.00014}{doi:10.1109/FOCS52979.2021.00014}. \arx{2103.08140}.

\bibitem[Coj26]{Coj}
A.~Cojocaru.
\newblock Classical eavesdroppers break public-key encryption from quantum random oracles.
\newblock \arx{2612.11454}, 2026.

\bibitem[CVZ20]{CVZ20}
A.~Coladangelo, T.~Vidick, and T.~Zhang.
\newblock Non-interactive zero-knowledge arguments for QMA, with preprocessing.
\newblock In \emph{Proceedings of CRYPTO 2020}, pages 799--828, 2020.
\newblock \href{https://doi.org/10.1007/978-3-030-56877-1_28}{doi:10.1007/978-3-030-56877-1\_28}. \arx{1911.07546}.

\bibitem[DFM20]{DFM20}
J.~Don, S.~Fehr, and C.~Majenz.
\newblock The measure-and-reprogram technique 2.0: multi-round Fiat--Shamir and more.
\newblock In \emph{Proceedings of CRYPTO 2020}, LNCS 12172, 2020.
\newblock \href{https://doi.org/10.1007/978-3-030-56877-1_21}{doi:10.1007/978-3-030-56877-1\_21}. \arx{2003.05207}.

\bibitem[DFMS19]{DFMS19}
J.~Don, S.~Fehr, C.~Majenz, and C.~Schaffner.
\newblock Security of the Fiat--Shamir transformation in the quantum random-oracle model.
\newblock In \emph{Proceedings of CRYPTO 2019}, pages 356--383, 2019.
\newblock \href{https://doi.org/10.1007/978-3-030-26951-7_13}{doi:10.1007/978-3-030-26951-7\_13}.

\bibitem[DFMS22a]{DFMS22a}
J.~Don, S.~Fehr, C.~Majenz, and C.~Schaffner.
\newblock Online-extractability in the quantum random-oracle model.
\newblock In \emph{Proceedings of EUROCRYPT 2022}, LNCS 13277, pages 677--706, 2022.
\newblock \href{https://doi.org/10.1007/978-3-031-07082-2_24}{doi:10.1007/978-3-031-07082-2\_24}. \arx{2103.03085}.

\bibitem[DFMS22b]{DFMS22b}
J.~Don, S.~Fehr, C.~Majenz, and C.~Schaffner.
\newblock Efficient NIZKs and signatures from commit-and-open protocols in the QROM.
\newblock In \emph{Proceedings of CRYPTO 2022}, LNCS 13508, pages 729--757, 2022.
\newblock \href{https://doi.org/10.1007/978-3-031-15979-4_25}{doi:10.1007/978-3-031-15979-4\_25}. \arx{2202.13730}.

\bibitem[DN06]{DN}
C.~M.~Dawson and M.~A.~Nielsen.
\newblock The Solovay--Kitaev algorithm.
\newblock \emph{Quantum Information and Computation}, 6(1):81--95, 2006. \arx{quant-ph/0505030}.

\bibitem[DNM+24]{DNM24}
P.~Drmota, D.~P.~Nadlinger, D.~Main, B.~C.~Nichol, E.~M.~Ainley, D.~Leichtle, A.~Mantri, E.~Kashefi, R.~Srinivas, G.~Araneda, C.~J.~Ballance, and D.~M.~Lucas.
\newblock Verifiable blind quantum computing with trapped ions and single photons.
\newblock \emph{Physical Review Letters}, 132(15):150604, 2024. \href{https://doi.org/10.1103/PhysRevLett.132.150604}{doi:10.1103/PhysRevLett.132.150604}. \arx{2305.02936}.

\bibitem[FHM18]{FHM18}
J.~F.~Fitzsimons, M.~Hajdu\v{s}ek, and T.~Morimae.
\newblock Post hoc verification of quantum computation.
\newblock \emph{Physical Review Letters}, 120(4):040501, 2018. \href{https://doi.org/10.1103/PhysRevLett.120.040501}{doi:10.1103/PhysRevLett.120.040501}. \arx{1512.04375}.

\bibitem[FK17]{FK17}
J.~F.~Fitzsimons and E.~Kashefi.
\newblock Unconditionally verifiable blind quantum computation.
\newblock \emph{Physical Review A}, 96(1):012303, 2017. \href{https://doi.org/10.1103/PhysRevA.96.012303}{doi:10.1103/PhysRevA.96.012303}.
\newblock \arx{1203.5217}.

\bibitem[FS86]{FS86}
A.~Fiat and A.~Shamir.
\newblock How to prove yourself: practical solutions to identification and signature problems.
\newblock In \emph{Proceedings of CRYPTO 1986}, pages 186--194, 1986.
\newblock \href{https://doi.org/10.1007/3-540-47721-7_12}{doi:10.1007/3-540-47721-7\_12}.

\bibitem[GGHL26]{GGHL}
A.~Gheorghiu, A.~Gupte, V.~Havl\'{\i}\v{c}ek, and Y.~Liu.
\newblock Verifiable quantum advantage and computation via quantum circuit obfuscation.
\newblock \arx{2609.40289}, 2026.

\bibitem[GJMZ23]{GJMZ}
S.~Gunn, N.~Ju, F.~Ma, and M.~Zhandry.
\newblock Commitments to quantum states.
\newblock In \emph{Proceedings of STOC 2023}, pages 1579--1588, 2023. \href{https://doi.org/10.1145/3564246.3585198}{doi:10.1145/3564246.3585198}. \arx{2210.05138}.

\bibitem[GKK19]{GKK19}
A.~Gheorghiu, T.~Kapourniotis, and E.~Kashefi.
\newblock Verification of quantum computation: an overview of existing approaches.
\newblock \emph{Theory of Computing Systems}, 63(4):715--808, 2019. \href{https://doi.org/10.1007/s00224-018-9872-3}{doi:10.1007/s00224-018-9872-3}. \arx{1709.06984}.

\bibitem[GKNV25]{GKNV}
S.~Gunn, Y.~T.~Kalai, A.~Natarajan, and \'{A}.~Vill\'{a}nyi.
\newblock Classical commitments to quantum states.
\newblock In \emph{Proceedings of STOC 2025}, 2025. \arx{2404.14438}.

\bibitem[GKW15]{GKW15}
A.~Gheorghiu, E.~Kashefi, and P.~Wallden.
\newblock Robustness and device independence of verifiable blind quantum computing.
\newblock \emph{New Journal of Physics}, 17(8):083040, 2015. \href{https://doi.org/10.1088/1367-2630/17/8/083040}{doi:10.1088/1367-2630/17/8/083040}. \arx{1502.02571}.

\bibitem[GMO16]{ZKBoo}
I.~Giacomelli, J.~Madsen, and C.~Orlandi.
\newblock ZKBoo: faster zero-knowledge for Boolean circuits.
\newblock In \emph{Proceedings of USENIX Security 2016}, 2016. \href{https://eprint.iacr.org/2016/163}{IACR ePrint 2016/163}.

\bibitem[GR08]{GR}
V.~Guruswami and A.~Rudra.
\newblock Explicit codes achieving list decoding capacity: error-correction with optimal redundancy.
\newblock \emph{IEEE Transactions on Information Theory}, 54(1):135--150, 2008.
\newblock \href{https://doi.org/10.1109/TIT.2007.911222}{doi:10.1109/TIT.2007.911222}. \arx{cs/0511072}.

\bibitem[Gri19]{Gri17}
A.~B.~Grilo.
\newblock A simple protocol for verifiable delegation of quantum computation in one round.
\newblock In \emph{Proceedings of ICALP 2019}, 2019. \arx{1711.09585}.

\bibitem[GV19]{GV19}
A.~Gheorghiu and T.~Vidick.
\newblock Computationally-secure and composable remote state preparation.
\newblock In \emph{Proceedings of FOCS 2019}, pages 1024--1033, 2019. \href{https://doi.org/10.1109/FOCS.2019.00066}{doi:10.1109/FOCS.2019.00066}. \arx{1904.06320}.

\bibitem[HBRM22]{HBRM22}
C.~Hadfield, S.~Bravyi, R.~Raymond, and A.~Mezzacapo.
\newblock Measurements of quantum Hamiltonians with locally-biased classical shadows.
\newblock \emph{Communications in Mathematical Physics}, 391(3):951--967, 2022. \href{https://doi.org/10.1007/s00220-022-04343-8}{doi:10.1007/s00220-022-04343-8}. \arx{2006.15788}.

\bibitem[HKEG19]{HKEG19}
D.~Hangleiter, M.~Kliesch, J.~Eisert, and C.~Gogolin.
\newblock Sample complexity of device-independently certified ``quantum supremacy''.
\newblock \emph{Physical Review Letters}, 122(21):210502, 2019. \href{https://doi.org/10.1103/PhysRevLett.122.210502}{doi:10.1103/PhysRevLett.122.210502}. \arx{1812.01023}.

\bibitem[HKP20]{HKP20}
H.-Y.~Huang, R.~Kueng, and J.~Preskill.
\newblock Predicting many properties of a quantum system from very few measurements.
\newblock \emph{Nature Physics}, 16:1050--1057, 2020. \href{https://doi.org/10.1038/s41567-020-0932-7}{doi:10.1038/s41567-020-0932-7}. \arx{2002.08953}.

\bibitem[HKSE17]{HKSE17}
D.~Hangleiter, M.~Kliesch, M.~Schwarz, and J.~Eisert.
\newblock Direct certification of a class of quantum simulations.
\newblock \emph{Quantum Science and Technology}, 2(1):015004, 2017. \href{https://doi.org/10.1088/2058-9565/2/1/015004}{doi:10.1088/2058-9565/2/1/015004}. \arx{1602.00703}.

\bibitem[HM15]{HM15}
M.~Hayashi and T.~Morimae.
\newblock Verifiable measurement-only blind quantum computing with stabilizer testing.
\newblock \emph{Physical Review Letters}, 115(22):220502, 2015. \href{https://doi.org/10.1103/PhysRevLett.115.220502}{doi:10.1103/PhysRevLett.115.220502}. \arx{1505.07535}.

\bibitem[Hoe63]{Hoe}
W.~Hoeffding.
\newblock Probability inequalities for sums of bounded random variables.
\newblock \emph{Journal of the American Statistical Association}, 58(301):13--30, 1963. \href{https://doi.org/10.1080/01621459.1963.10500830}{doi:10.1080/01621459.1963.10500830}.

\bibitem[IKOS07]{IKOS07}
Y.~Ishai, E.~Kushilevitz, R.~Ostrovsky, and A.~Sahai.
\newblock Zero-knowledge from secure multiparty computation.
\newblock In \emph{Proceedings of STOC 2007}, pages 21--30, 2007. \href{https://doi.org/10.1145/1250790.1250794}{doi:10.1145/1250790.1250794}.

\bibitem[IPW26]{IPW26}
M.~A.~Inajetovic, A.~Pappa, and P.~Wallden.
\newblock Verifiable sampling for delegated generative quantum machine learning.
\newblock \arx{2610.13211}, 2026.

\bibitem[JHB23]{JHB23}
T.~Jerkovits, F.~H\"ormann, and H.~Bartz.
\newblock On decoding high-order interleaved sum-rank-metric codes.
\newblock In \emph{Proceedings of Code-Based Cryptography (CBCrypto 2022)}, LNCS 13839, pages 90--109, 2023. \arx{2303.17454}.

\bibitem[JK24]{JK}
R.~Jawale and D.~Khurana.
\newblock Unclonable non-interactive zero-knowledge.
\newblock In \emph{Proceedings of ASIACRYPT 2024}, 2024. \arx{2310.07118}.

\bibitem[JMR26]{JMR}
S.~Jain, S.~Mutreja, and B.~Roberts.
\newblock Certified randomness with optimal rate.
\newblock \arx{2609.38945}, 2026.

\bibitem[JSW+25]{DQI}
S.~P.~Jordan, N.~Shutty, M.~Wootters, A.~Zalcman, A.~Schmidhuber, R.~King, S.~V.~Isakov, T.~Khattar, and R.~Babbush.
\newblock Optimization by decoded quantum interferometry.
\newblock \emph{Nature}, 646:831--836, 2025. \href{https://doi.org/10.1038/s41586-025-09527-5}{doi:10.1038/s41586-025-09527-5}. \arx{2408.08292}.

\bibitem[KKR26a]{KKR}
Y.~T.~Kalai, D.~Khurana, and J.~Raizes.
\newblock How to classically verify a quantum cat without killing it.
\newblock \arx{2602.09282}, 2026.

\bibitem[KKR26b]{KKRb}
Y.~T.~Kalai, D.~Khurana, and J.~Raizes.
\newblock The entire quantum computer on a classical leash.
\newblock \arx{2610.31775}, 2026.

\bibitem[KKRR26]{KKRR26}
A.~Krajenbrink, C.~Krawchuk, A.~Rosmanis, and M.~Rosenkranz.
\newblock Decoded quantum interferometry beyond Hamming: rank-metric and translation association schemes.
\newblock \arx{2606.04843}, 2026.

\bibitem[KMSW26]{KMSW}
A.~Kulpe, G.~Malavolta, S.~Schmidt, and M.~Walter.
\newblock Nonlocal sampling games and classical verification of quantum sampling.
\newblock \arx{2612.07873}, 2026.

\bibitem[KNVY26]{KNVY}
F.~Kitagawa, R.~Nishimaki, \'{A}.~Vill\'{a}nyi, and T.~Yamakawa.
\newblock Towards the impossibility of imperfectly complete key agreement in the QROM.
\newblock \arx{2608.17610}, 2026.

\bibitem[KRSW23]{KRSW}
S.~Kopparty, N.~Ron-Zewi, S.~Saraf, and M.~Wootters.
\newblock Improved decoding of folded Reed--Solomon and multiplicity codes.
\newblock \emph{SIAM Journal on Computing}, 52(3):794--840, 2023. \arx{1805.01498}.

\bibitem[KRT26]{KRT}
D.~Khurana, B.~Roberts, and A.~Tal.
\newblock Certified randomness without structure against shallow-query adversaries.
\newblock \arx{2608.24832}, 2026.

\bibitem[KSV02]{KSV}
A.~Yu.~Kitaev, A.~H.~Shen, and M.~N.~Vyalyi.
\newblock \emph{Classical and Quantum Computation}.
\newblock Graduate Studies in Mathematics~47. American Mathematical Society, 2002.

\bibitem[KW17]{KW17}
E.~Kashefi and P.~Wallden.
\newblock Optimised resource construction for verifiable quantum computation.
\newblock \emph{Journal of Physics A: Mathematical and Theoretical}, 50(14):145306, 2017. \href{https://doi.org/10.1088/1751-8121/aa5dac}{doi:10.1088/1751-8121/aa5dac}. \arx{1510.07408}.

\bibitem[LFKN92]{LFKN92}
C.~Lund, L.~Fortnow, H.~Karloff, and N.~Nisan.
\newblock Algebraic methods for interactive proof systems.
\newblock \emph{Journal of the ACM}, 39(4):859--868, 1992. \href{https://doi.org/10.1145/146585.146605}{doi:10.1145/146585.146605}.

\bibitem[Liu23]{Liu}
Q.~Liu.
\newblock Non-uniformity and quantum advice in the quantum random oracle model.
\newblock In \emph{Proceedings of EUROCRYPT 2023}, 2023. \arx{2210.06693}.

\bibitem[LL88]{LL88}
T.~Y.~Lam and A.~Leroy.
\newblock Vandermonde and Wronskian matrices over division rings.
\newblock \emph{Journal of Algebra}, 119(2):308--336, 1988. \href{https://doi.org/10.1016/0021-8693(88)90063-4}{doi:10.1016/0021-8693(88)90063-4}.

\bibitem[LMKO21]{LMKO21}
D.~Leichtle, L.~Music, E.~Kashefi, and H.~Ollivier.
\newblock Verifying BQP computations on noisy devices with minimal overhead.
\newblock \emph{PRX Quantum}, 2(4):040302, 2021. \href{https://doi.org/10.1103/PRXQuantum.2.040302}{doi:10.1103/PRXQuantum.2.040302}. \arx{2109.04042}.

\bibitem[LZ19]{LZ19}
Q.~Liu and M.~Zhandry.
\newblock Revisiting post-quantum Fiat--Shamir.
\newblock In \emph{Proceedings of CRYPTO 2019}, pages 326--355, 2019.
\newblock \href{https://doi.org/10.1007/978-3-030-26951-7_12}{doi:10.1007/978-3-030-26951-7\_12}.

\bibitem[Mah18]{Mah}
U.~Mahadev.
\newblock Classical verification of quantum computations.
\newblock In \emph{Proceedings of FOCS 2018}, pages 259--267, 2018. \href{https://doi.org/10.1109/FOCS.2018.00033}{doi:10.1109/FOCS.2018.00033}.
\newblock \emph{SIAM Journal on Computing}, 51(4):1172--1229, 2022. \href{https://doi.org/10.1137/20M1371828}{doi:10.1137/20M1371828}. \arx{1804.01082}.

\bibitem[Man26]{Man}
A.~Mantri.
\newblock Classical verification of quantum computation beyond the polynomial hierarchy.
\newblock \arx{2610.37635}, 2026.

\bibitem[Mar18]{Mar17}
U.~Mart\'{\i}nez-Pe\~nas.
\newblock Skew and linearized Reed--Solomon codes and maximum sum rank distance codes over any division ring.
\newblock \emph{Journal of Algebra}, 504:587--612, 2018. \href{https://doi.org/10.1016/j.jalgebra.2018.02.005}{doi:10.1016/j.jalgebra.2018.02.005}. \arx{1710.03109}.

\bibitem[McK16]{McK16}
M.~McKague.
\newblock Interactive proofs for BQP via self-tested graph states.
\newblock \emph{Theory of Computing}, 12(3):1--42, 2016. \href{https://doi.org/10.4086/toc.2016.v012a003}{doi:10.4086/toc.2016.v012a003}. \arx{1309.5675}.

\bibitem[MF13]{MF13}
T.~Morimae and K.~Fujii.
\newblock Blind quantum computation protocol in which Alice only makes measurements.
\newblock \emph{Physical Review A}, 87(5):050301, 2013. \href{https://doi.org/10.1103/PhysRevA.87.050301}{doi:10.1103/PhysRevA.87.050301}. \arx{1201.3966}.

\bibitem[MF16]{MF16}
T.~Morimae and J.~F.~Fitzsimons.
\newblock Post hoc verification with a single prover.
\newblock \arx{1603.06046}, 2016.

\bibitem[MK90]{MK90}
J.~J.~Metzner and E.~J.~Kapturowski.
\newblock A general decoding technique applicable to replicated file disagreement location and concatenated code decoding.
\newblock \emph{IEEE Transactions on Information Theory}, 36(4):911--917, 1990. \href{https://doi.org/10.1109/18.53757}{doi:10.1109/18.53757}.

\bibitem[MN26]{MN25}
H.~Ma and A.~Natarajan.
\newblock Two bases suffice for $\mathrm{QMA}_1$-completeness.
\newblock In \emph{Proceedings of ITCS 2026}, LIPIcs 362, pages 101:1--101:22, 2026. \arx{2509.24390}.

\bibitem[MNS16]{MNS16}
T.~Morimae, D.~Nagaj, and N.~Schuch.
\newblock Quantum proofs can be verified using only single-qubit measurements.
\newblock \emph{Physical Review A}, 93:022326, 2016. \href{https://doi.org/10.1103/PhysRevA.93.022326}{doi:10.1103/PhysRevA.93.022326}. \arx{1510.06789}.

\bibitem[MNZ24]{MNZ24}
T.~Metger, A.~Natarajan, and T.~Zhang.
\newblock Succinct arguments for QMA from standard assumptions via compiled nonlocal games.
\newblock In \emph{Proceedings of FOCS 2024}, 2024. \arx{2404.19754}.

\bibitem[Mor20]{Mor20}
T.~Morimae.
\newblock Information-theoretically-sound non-interactive classical verification of quantum computing with trusted center.
\newblock \arx{2003.10712}, 2020.

\bibitem[MW05]{MW}
C.~Marriott and J.~Watrous.
\newblock Quantum Arthur--Merlin games.
\newblock \emph{Computational Complexity}, 14(2):122--152, 2005. \arx{cs/0506068}.

\bibitem[MY22]{MY22}
T.~Morimae and T.~Yamakawa.
\newblock Classically verifiable NIZK for QMA with preprocessing.
\newblock In \emph{Proceedings of ASIACRYPT 2022}, LNCS 13794, pages 599--627, 2022.
\newblock \href{https://doi.org/10.1007/978-3-031-22972-5_21}{doi:10.1007/978-3-031-22972-5\_21}. \arx{2102.09149}.

\bibitem[NZ23]{NZ23}
A.~Natarajan and T.~Zhang.
\newblock Bounding the quantum value of compiled nonlocal games: from CHSH to BQP verification.
\newblock In \emph{Proceedings of FOCS 2023}, pages 1342--1348, 2023. \arx{2303.01545}.

\bibitem[PW91]{PW91}
A.~Peres and W.~K.~Wootters.
\newblock Optimal detection of quantum information.
\newblock \emph{Physical Review Letters}, 66(9):1119--1122, 1991. \href{https://doi.org/10.1103/PhysRevLett.66.1119}{doi:10.1103/PhysRevLett.66.1119}.

\bibitem[Reg09]{Reg09}
O.~Regev.
\newblock On lattices, learning with errors, random linear codes, and cryptography.
\newblock \emph{Journal of the ACM}, 56(6):34:1--34:40, 2009. \href{https://doi.org/10.1145/1568318.1568324}{doi:10.1145/1568318.1568324}.

\bibitem[RS26]{RS26}
S.~Ragavan and N.~Shutty.
\newblock Quantum algorithms for OPI variants beyond locality and classical decodability.
\newblock \arx{2610.00502}, 2026.

\bibitem[RUV13]{RUV13}
B.~W.~Reichardt, F.~Unger, and U.~Vazirani.
\newblock Classical command of quantum systems.
\newblock \emph{Nature}, 496(7446):456--460, 2013. \href{https://doi.org/10.1038/nature12035}{doi:10.1038/nature12035}. \arx{1209.0449}.

\bibitem[Sha92]{Sha92}
A.~Shamir.
\newblock $\mathrm{IP} = \mathrm{PSPACE}$.
\newblock \emph{Journal of the ACM}, 39(4):869--877, 1992. \href{https://doi.org/10.1145/146585.146609}{doi:10.1145/146585.146609}.

\bibitem[Sho97]{Sho97}
P.~W.~Shor.
\newblock Polynomial-time algorithms for prime factorization and discrete logarithms on a quantum computer.
\newblock \emph{SIAM Journal on Computing}, 26(5):1484--1509, 1997. \href{https://doi.org/10.1137/S0097539795293172}{doi:10.1137/S0097539795293172}.

\bibitem[ST26]{ST}
N.~Spooner and M.~Tromanhauser.
\newblock On removing interaction from quantum proofs.
\newblock \arx{2609.38387}, 2026.

\bibitem[TM18]{TM18}
Y.~Takeuchi and T.~Morimae.
\newblock Verification of many-qubit states.
\newblock \emph{Physical Review X}, 8(2):021060, 2018. \href{https://doi.org/10.1103/PhysRevX.8.021060}{doi:10.1103/PhysRevX.8.021060}. \arx{1709.07575}.

\bibitem[TZ25]{TZ}
K.~Tomer and M.~Zhandry.
\newblock On the cryptographic foundations of interactive quantum advantage.
\newblock \arx{2510.05082}, 2025.

\bibitem[Unr17]{Unr17}
D.~Unruh.
\newblock Post-quantum security of Fiat--Shamir.
\newblock In \emph{Proceedings of ASIACRYPT 2017}, LNCS 10624, pages 65--95, 2017. \href{https://eprint.iacr.org/2017/398}{IACR ePrint 2017/398}.

\bibitem[VZ20]{VZ20}
T.~Vidick and T.~Zhang.
\newblock Classical zero-knowledge arguments for quantum computations.
\newblock \emph{Quantum}, 4:266, 2020. \href{https://doi.org/10.22331/q-2020-05-14-266}{doi:10.22331/q-2020-05-14-266}. \arx{1902.05217}.

\bibitem[VZ21]{VZ}
T.~Vidick and T.~Zhang.
\newblock Classical proofs of quantum knowledge.
\newblock In \emph{Proceedings of EUROCRYPT 2021}, 2021. \arx{2005.01691}.

\bibitem[Wat09]{Wat09}
J.~Watrous.
\newblock Zero-knowledge against quantum attacks.
\newblock \emph{SIAM Journal on Computing}, 39(1):25--58, 2009. Preliminary version in \emph{Proceedings of STOC 2006}, pages 296--305, 2006. \arx{quant-ph/0511020}.

\bibitem[WC81]{WC81}
M.~N.~Wegman and J.~L.~Carter.
\newblock New hash functions and their use in authentication and set equality.
\newblock \emph{Journal of Computer and System Sciences}, 22(3):265--279, 1981. \href{https://doi.org/10.1016/0022-0000(81)90033-7}{doi:10.1016/0022-0000(81)90033-7}.

\bibitem[YZ22]{YZ}
T.~Yamakawa and M.~Zhandry.
\newblock Verifiable quantum advantage without structure.
\newblock In \emph{Proceedings of FOCS 2022}, pages 69--74, 2022. \href{https://doi.org/10.1109/FOCS54457.2022.00014}{doi:10.1109/FOCS54457.2022.00014}.
\newblock \emph{Journal of the ACM}, 71(3):20:1--20:50, 2024. \href{https://doi.org/10.1145/3658665}{doi:10.1145/3658665}. \arx{2204.02063}.

\bibitem[Zha19]{Zha}
M.~Zhandry.
\newblock How to record quantum queries, and applications to quantum indifferentiability.
\newblock In \emph{Proceedings of CRYPTO 2019}, 2019. \href{https://eprint.iacr.org/2018/276}{IACR ePrint 2018/276}.

\bibitem[Zha20]{Zha20}
M.~Zhandry.
\newblock Schr\"odinger's pirate: how to trace a quantum decoder.
\newblock In \emph{Proceedings of TCC 2020}, 2020. \href{https://eprint.iacr.org/2020/1191}{IACR ePrint 2020/1191}.

\bibitem[ZRA+26]{VRS}
Y.~W.~Zhu, S.~Rethinasamy, A.~Alexiades Armenakas, Y.~Satsangi, S.~Eloul, and R. Shaydulin.
\newblock Verifiable random sampling.
\newblock \arx{2607.26734}, 2026.

\end{thebibliography}
\end{document}